\pdfoutput=1
\documentclass[11pt,letterpaper]{article}
\usepackage[margin=1in]{geometry}
\usepackage[T1]{fontenc}
\usepackage{lmodern,microtype}
\usepackage{amsmath,amssymb,amsthm,mathtools}
\usepackage{enumitem,booktabs,array}
\usepackage{xcolor}
\usepackage{graphicx,tikz}
\usepackage[most]{tcolorbox}
\usetikzlibrary{arrows.meta,decorations.pathreplacing}
\usepackage[numbers,sort&compress]{natbib}
\usepackage{xurl}
\usepackage[hidelinks]{hyperref}
\hypersetup{pdftitle={Optimal Streaming Submodular Maximization over Matroids and Knapsacks},
  pdfauthor={MohammadTaghi Hajiaghayi, Danny Mittal, and Morteza Monemizadeh}}
\setlist{itemsep=2pt,topsep=4pt}

\newtheorem{theorem}{Theorem}[section]
\newtheorem{lemma}[theorem]{Lemma}
\newtheorem{proposition}[theorem]{Proposition}
\newtheorem{corollary}[theorem]{Corollary}
\newtheorem{claim}[theorem]{Claim}

\theoremstyle{definition}
\newtheorem{definition}[theorem]{Definition}
\newenvironment{restated}[1]{\par\medskip\noindent\textbf{Theorem~\ref*{#1} (full statement).}\itshape\ }{\par\medskip}
\newenvironment{restatedcor}[1]{\par\medskip\noindent\textbf{Corollary~\ref*{#1} (full statement).}\itshape\ }{\par\medskip}
\theoremstyle{remark}
\newtheorem{remark}[theorem]{Remark}

\newcommand{\E}{\mathbb E}
\renewcommand{\Pr}{\mathbb P}
\newcommand{\R}{\mathbb R}
\newcommand{\N}{\mathbb N}
\newcommand{\F}{\mathbb F}
\newcommand{\I}{\mathcal I}
\newcommand{\M}{\mathcal M}
\newcommand{\OPT}{\operatorname{OPT}}

\newcommand{\poly}{\operatorname{poly}}
\newcommand{\polylog}{\operatorname{polylog}}
\newcommand{\eps}{\varepsilon}
\newcommand{\ind}{\mathbf 1}
\newcommand{\rhostar}{\rho_\star}

\newtcolorbox{mainbox}{enhanced,breakable=false,colback=white,colframe=black,
  boxrule=0.6pt,arc=0pt,outer arc=0pt,left=6pt,right=6pt,top=4pt,bottom=4pt,
  drop shadow={black!75!white,opacity=1},before skip=10pt,after skip=10pt}

\title{\vspace{-1.0em}Optimal Streaming Submodular Maximization over Matroids and Knapsacks}

\author{MohammadTaghi Hajiaghayi\thanks{University of Maryland, College Park. Email: \texttt{hajiaghayi@gmail.com}.}
\and Danny Mittal\thanks{University of Maryland, College Park. Email: \texttt{dannymittal@gmail.com}.}
\and Morteza Monemizadeh\thanks{Eindhoven University of Technology. Email: \texttt{m.monemizadeh@gmail.com}.}}
\date{\today}

\begin{document}
\maketitle

\begin{abstract}
We study the maximization of a monotone submodular function subject to a
matroid constraint of rank $k$, when the elements arrive in adversarial order and
the algorithm may use memory close to linear in $k$. For a single pass,
the best known approximation ratio is $\rhostar\approx0.3178$, due to
Feldman, Liu, Norouzi-Fard, Svensson, and Zenklusen (\emph{Math.\ Oper.\ Res.}, 2026)~\cite{FLNSZ22}, while no
hardness result below $1/2$ was known; $1/2$ is tight for a cardinality
constraint (Feldman, Norouzi-Fard, Svensson, and Zenklusen, \emph{J.~ACM}, 2023)~\cite{FNSZ20}. We
show that $\rhostar$ is optimal: no single-pass algorithm with
$k\polylog(n)$ bits of memory achieves a ratio better than
$\rhostar+\eps$ for any fixed $\eps>0$. This holds already for coverage functions and partition matroids, and even if
the algorithm knows the set system in advance.

Under a knapsack constraint, we give a deterministic single-pass
$(1/2-\eps)$-approximation with memory linear in the largest size of a
feasible set, improving the ratio $2/5-\eps$ of Huang and Kakimura
(\emph{Algorithmica}, 2021)~\cite{HK21}; by the cardinality case,
$1/2$ is optimal.

With multiple passes, we show that $\Theta(1/\eps)$ passes are necessary
and sufficient for a $(1-1/e-\eps)$-approximation. Our algorithm makes
$O(1/\eps)$ passes and stores $3k+1$ elements, improving the $O(\eps^{-3})$
passes of Feldman et al. Conversely, every $p$-pass algorithm with memory
subquadratic in the rank and polynomially many value queries has
approximation ratio at most $1-1/e-\Omega(1/p)$, already for a cardinality
constraint.

For nonnegative submodular functions that need not be monotone, the
number of value queries matters. With polynomially many queries, the
optimal single-pass ratio over matroids is $C(\rhostar)\approx0.30649$,
where $C(s)=4s(1-s)/(2-s)^2$; more generally, for families of matroids
closed under adding elements independent of all others, a monotone hardness $s$ yields the
hardness $C(s)$. Under a cardinality constraint, $1/2$ was known to be
optimal for monotone objectives and, with unlimited queries, for
nonnegative ones (Alaluf, Ene, Feldman, Nguyen, and Suh, \emph{Math.\
Oper.\ Res.}, 2022)~\cite{AEFNS22}; we show that the remaining
combination has optimal ratio $4/9=C(1/2)$. With unlimited queries,
nonnegative objectives over matroids achieve $\rhostar$. Thus, over
matroids and cardinality constraints, losing monotonicity or limiting
queries does not lower the ratio by itself, but both together lower it
through the map $C$.

Knapsack constraints break this pattern when the weights are allowed to
be arbitrarily precise. For nonnegative objectives with
polynomially many queries, we give a single-pass
$(0.4289-\eps)$-approximation, improving about $0.176$ (Cui et al.,
\emph{POMACS}, 2022)~\cite{CHTHLL22}, and show that no ratio above $0.4317$
is achievable, strictly below $4/9$. In the case that weights have
polylogarithmically many bits, we give a single-pass
$(4/9-\eps)$-approximation, matching the cardinality case.

\end{abstract}

\section{Introduction}\label{sec:intro}
Submodular functions model diminishing returns: adding an element to a
set helps less when the set is already large. Many selection problems have
this form. In \emph{data summarization}, one selects a few documents,
sentences, or images to represent a large collection. A natural measure of
the quality of a summary is how much of the collection's content it
covers, and covering the same content a second time adds
nothing~\cite{LB11,BMKK14}. In \emph{influence maximization}, one selects a
few users of a social network as seeds for a campaign, to maximize the
expected number of users that the campaign eventually reaches. Kempe,
Kleinberg, and Tardos~\cite{KKT03} showed that in standard models of how
influence spreads through a network, this number is a submodular function
of the set of seeds. In both problems, as in many others in combinatorial
optimization and machine learning~\cite{KG14}, the goal is to maximize a
monotone submodular function subject to a constraint on the selected set.

In such applications the constraint is often more than a bound on the
size of the solution. A summary may contain at most a given number of
items from each topic, and a set of seed users for influence
maximization may be allowed at most a given number of users from each
region. Both are partition matroid constraints.\footnote{A partition
matroid divides the ground set into disjoint parts and assigns each part a
capacity. A set is independent if it respects every part's capacity.}
A cardinality constraint is the case of a single part.\footnote{Under a
cardinality constraint $k$, every set of at most $k$ elements is feasible.
This is the uniform matroid of rank $k$ when the ground set has at least
$k$ elements.}
When items have costs, such as the length of a sentence in a summary or
the payment a seed user requires, the natural constraint is instead a
\emph{knapsack}: each element has a nonnegative weight, and the selected
set must have total weight at most a given capacity.

Offline, greedy maximizes any nonnegative additive objective over a
matroid by considering elements in decreasing order of weight and adding
each element that preserves independence~\cite{Edm71}. For a monotone
submodular objective, the gain from an element depends on the elements
already chosen. Greedy now gives a $1/2$-approximation~\cite{FNW78}.
Continuous greedy and non-oblivious local search achieve
$1-1/e$~\cite{CCPV11,FW14}, the optimal ratio with polynomially many
value queries~\cite{NW78}. Even for coverage functions, improving on this
ratio in polynomial time would imply $\mathrm{P}=\mathrm{NP}$~\cite{Feige98}.

Documents, images, and user actions often arrive one at a time, in
collections too large to store. We therefore study a stream of $n$
elements arriving in adversarial order. The algorithm can make one or
more passes before returning an independent set of elements it has kept.
A matroid of rank $k$ allows a solution of size at most $k$, so we allow
memory close to linear in $k$, measured in words of $O(\log n)$ bits.
This budget includes both stored elements and any information the
algorithm retains about discarded elements. How close can the algorithm
come to the offline guarantee, and how many passes does it need?

Chakrabarti and Kale~\cite{CK15} gave a single-pass algorithm that keeps
an independent set $S$. It assigns each arriving element $u$ a weight
equal to its marginal gain $f(S\cup\{u\})-f(S)$ at arrival. If $u$ can
be added, the algorithm keeps it. If adding $u$ creates a conflict, it
considers the lightest element of $S$ whose removal would allow $u$ to
enter. It makes the exchange only if $u$ has at least twice that
element's recorded weight. Loops can be discarded immediately.
These exchanges guarantee at least $\OPT/4$.

Feldman, Liu, Norouzi-Fard, Svensson, and Zenklusen~\cite{FLNSZ22}
improved the single-pass guarantee for general matroids to
\[
  \rhostar=\max_{\alpha\ge0}\frac{1-e^{-\alpha}}{1+\alpha}=0.3178\ldots
\]
with $O(k)$ stored elements. Their algorithm can redistribute fractions
of elements during the pass and round the resulting solution to an
independent set. Chan, Huang, Jiang, Kang, and Tang~\cite{CHJKT18} had
obtained the same ratio for partition matroids in the preemptive online
model. There the algorithm must respect all part capacities at every
arrival, and an element it rejects or removes is lost permanently.

\begin{table}[ht]
\centering\small
\renewcommand{\arraystretch}{1.2}
\begin{tabular}{@{}>{\raggedright\arraybackslash}p{4.3cm}>{\raggedright\arraybackslash}p{5.2cm}>{\raggedright\arraybackslash}p{5.1cm}@{}}
\toprule
& Previous work & This paper\\
\midrule
\multicolumn{3}{@{}l}{\emph{Single pass, matroid: approximation ratio}}\\
Monotone &
$[0.3178,\,1/2]$~\cite{FLNSZ22,FNSZ20} &
$[\rhostar,\,\rhostar]$ (Theorem~\ref{thm:onepass})\\
Nonnegative, unlimited queries &
$[0.1921,\,1/2]$~\cite{FLNSZ22,FNSZ20} &
$[\rhostar,\,\rhostar]$ (Theorems~\ref{thm:nm-alg} and~\ref{thm:onepass})\\
Nonnegative, polynomially many queries &
$[0.1921,\,0.4705]$~\cite{FLNSZ22,AL26,FK26} &
$[C(\rhostar),\,C(\rhostar)]$ (Theorem~\ref{thm:nm-alg}, Corollary~\ref{thm:nm-hard})\\
\midrule
\multicolumn{3}{@{}l}{\emph{Single pass, cardinality: approximation ratio}}\\
Monotone &
$[1/2,\,1/2]$~\cite{BMKK14,FNSZ20} & ---\\
Nonnegative, unlimited queries &
$[1/2,\,1/2]$~\cite{AEFNS22,FNSZ20} & ---\\
Nonnegative, polynomially many queries &
$[0.2779,\,0.4705]$~\cite{AEFNS22,AL26} &
$[4/9,\,4/9]$ (Theorem~\ref{thm:nm-card})\\
\midrule
\multicolumn{3}{@{}l}{\emph{Single pass, knapsack: approximation ratio}}\\
Monotone &
$[2/5,\,1/2]$~\cite{HK21,FNSZ20} &
$[1/2,\,1/2]$ (Theorem~\ref{thm:knap})\\
Nonnegative, unlimited queries &
$[0.2439,\,1/2]$~\cite{CHTHLL22,FNSZ20} &
$[0.4289,\,1/2]$ (Theorem~\ref{thm:knap-nm})\\
Nonnegative, polynomially many queries &
$[0.1755,\,0.4705]$~\cite{CHTHLL22,BF19,AL26} &
$[0.4289,\,0.4317]$ (Theorem~\ref{thm:knap-nm})\\
\quad weights of $\polylog(n)$ bits &
$[0.1755,\,0.4705]$~\cite{CHTHLL22,BF19,AL26} &
$[4/9,\,4/9]$ (Theorems~\ref{thm:knap-nm}(c) and~\ref{thm:nm-card})\\
\midrule
\multicolumn{3}{@{}l}{\emph{Multiple passes, monotone: passes needed for $1-1/e-\eps$}}\\
Matroid &
$O(\eps^{-3})$~\cite{FLNSZ22} &
$\Theta(1/\eps)$ (Theorems~\ref{thm:mp-alg} and~\ref{thm:mp-lower})\\
Cardinality &
$O(1/\eps)$~\cite{HK22,NTMZMS18} &
$\Theta(1/\eps)$ (Theorem~\ref{thm:mp-lower})\\
\bottomrule
\end{tabular}
\caption{Streaming submodular maximization with memory close to linear in
the rank $k$. In the single-pass rows, an interval $[a,b]$ means that an
algorithm achieves ratio $a$ (up to an arbitrarily small $\eps$) and that
no algorithm achieves a ratio above $b$; here $\rhostar=0.31784\ldots$
and $C(\rhostar)=0.30649\ldots$ (see the map $C$ below). With polynomially many queries,
the previous hardness results for nonnegative objectives are those for
offline algorithms. For nonnegative objectives under a knapsack, the
previous ratios are those of the single-pass algorithm of Cui et
al.~\cite{CHTHLL22}, which achieves $1/(3.1+\alpha)$ when it uses an
offline $(1/\alpha)$-approximation on the stored elements, with exhaustive
search ($\alpha=1$) and with the $0.385$-approximation of Buchbinder and
Feldman~\cite{BF19}, respectively. In the knapsack rows, weights are arbitrary reals
unless their number of bits is bounded as indicated. The hardness results hold already for the instances
described in the cited theorems, and the algorithms work for all
instances.}\label{tab:results}
\end{table}

For a cardinality constraint, the single-pass threshold is $1/2$:
$O(k/\eps)$ stored elements suffice for $1/2-\eps$~\cite{BMKK14}, and
beating $1/2$ by a constant requires memory nearly linear in the stream
length~\cite{FNSZ20}. For partition matroids, Huang, Kakimura, Mauras, and
Yoshida~\cite{HKMY22} gave a lower bound in a model that counts stored
elements. Fix $\delta>0$. To guarantee $k/(2k-1)+\delta$ on every
rank-$k$ instance of length $n$, a single-pass algorithm must retain
$\Omega(n/k)$ elements on some instance. The threshold $k/(2k-1)$
approaches $1/2$ from above as $k$ grows. No previous lower bound for
general matroids placed the single-pass threshold below $1/2$.

Our first result is the first hardness result below $1/2$ for
matroid constraints, and it shows that the ratio $\rhostar$
of~\cite{FLNSZ22} is optimal
(Table~\ref{tab:results} compares all our results with previous work).

\begin{mainbox}
\begin{theorem}\label{thm:onepass}
For every $\eps>0$, every randomized single-pass algorithm using
$k\polylog(n)$ bits of memory has instances of arbitrarily large rank $k$
on which its output $S$ satisfies $\E[f(S)]<(\rhostar+\eps)\OPT$. This holds for unweighted
coverage under a partition matroid with capacity one in every part.
\end{theorem}
\end{mainbox}

\noindent Think of each element as a set of features. The goal is to
cover as many distinct features as possible by choosing at most one
element from each part. Even if the algorithm knows the entire set system
and partition in advance, it learns which elements are available only as
they arrive. Later arrivals reveal which early choices were valuable.
By then, even an algorithm with unlimited computation and oracle queries
has too little memory to recover enough of those choices. The instances
have $n=k^{1+o(1)}$ arrivals and $O_\eps(k\log k)$ features
(Section~\ref{sec:overview-proof}). Thus $\rhostar$ is the optimal
single-pass ratio for every family of matroids that contains the partition
matroids with capacity one, and in particular for general and for
partition matroids.

With several passes over the stream,
$1-1/e-\eps$ is achievable. For a cardinality constraint, $O(1/\eps)$
passes suffice~\cite{HK22,NTMZMS18}, but for general matroids the best
bound in adversarial order was $O(\eps^{-3})$
passes, with $O(k/\eps)$ stored elements~\cite{FLNSZ22}. Beating $1-1/e$
itself requires a number of passes linear in the length of the stream for
algorithms with small memory, already for coverage functions under a
cardinality constraint~\cite{MV19}; see~\cite[Section~5.3]{FLNSZ22}. We show that $\Theta(1/\eps)$ passes are
necessary and sufficient in adversarial order to approach $1-1/e$.
Under uniformly random arrival, one pass suffices for a cardinality
constraint at sufficiently large rank. For general matroids, whether one
pass suffices remains open (Section~\ref{sec:related}).

\begin{mainbox}
\begin{theorem}\label{thm:mp-alg}
For every $0<\eps\le1/2$ there is a randomized algorithm that makes
$O(1/\eps)$ passes over a stream in adversarial order, stores $3k+1$
elements, and outputs an independent set $S$ with
$\E[f(S)]\ge(1-1/e-\eps)\OPT$.
\end{theorem}
\end{mainbox}

\noindent More precisely, the algorithm makes at most $1000/\eps$
passes, the adversary may choose the order of each pass after seeing the
algorithm's previous random choices, and the algorithm also stores $O(k)$
numbers and makes $\poly(n,k,1/\eps)$ value and independence queries
(Section~\ref{sec:mp-alg}).

\noindent Besides the number of passes, Theorem~\ref{thm:mp-alg} also
improves the memory: the algorithm stores $3k+1$ elements, independently of
$\eps$, while the algorithm of~\cite{FLNSZ22} stores $O(k/\eps)$.

We next prove a lower bound on the number of passes. Even if every set
of at most $k$ elements is feasible, a fixed number of passes leaves a
gap below the offline guarantee.

\begin{mainbox}
\begin{theorem}\label{thm:mp-lower}
Fix $p\ge1$. For arbitrarily large $k$, every randomized $p$-pass
algorithm using at most $k^2/2^{64p}$ bits and polynomially many value
queries has a cardinality-constrained instance on which its output $S$
satisfies
\[
  \E[f(S)] < \left(1-\frac1e-\frac{1}{20000p}\right)\OPT .
\]
\end{theorem}
\end{mainbox}

\noindent The difficulty is deciding early which elements to keep.
In the hard instances, a later part of the stream reveals which earlier
group of elements matters. A second pass lets the algorithm revisit
that group. Nesting these choices makes several passes necessary, even
when each pass reads exactly the same stream.

To see the consequence for a target error $\eps$, fix $p$ and
take $k$ sufficiently large. The instances have $n=k^{O(p)}$ elements,
so the theorem's memory allowance eventually exceeds $k\polylog(n)$
bits. If $p<1/(20000\eps)$, the loss exceeds $\eps$. Thus a guarantee
of $1-1/e-\eps$ at every rank requires $\Omega(1/\eps)$ passes, matching
Theorem~\ref{thm:mp-alg} up to a constant. Section~\ref{sec:mp-lower}
gives the rank divisibility condition and the oracle model in full.

\paragraph{What changes when elements can be deleted?}
If each element is inserted at most once and at most $d$ elements are
deleted, we recover the guarantee of Theorem~\ref{thm:mp-alg} with one
extra pass and storage for $d$ identifiers
(Corollary~\ref{cor:bounded-deletions}). With unrestricted deletions,
even a constant approximation requires $\Omega(\log\log k)$ passes
with $k\polylog(n)$ bits, already for unweighted coverage under a
partition matroid (Corollary~\ref{cor:unrestricted-deletions}).
Section~\ref{sec:deletions} proves both results.

\paragraph{Objectives that are not monotone.} Many submodular objectives
are not monotone. Examples are cut functions of graphs, and objectives
that subtract from a coverage term a cost for each selected element. We
consider nonnegative submodular functions $f$, without assuming
monotonicity or $f(\varnothing)=0$. For such functions the number of
value queries becomes a second resource besides memory: the best known
single-pass algorithm for a cardinality constraint, due to Alaluf, Ene,
Feldman, Nguyen, and Suh~\cite{AEFNS22}, achieves the optimal ratio $1/2$
only by evaluating exponentially many subsets of the stored elements
after the pass. Under a cardinality constraint, the single-pass ratio
was known to be $1/2$ for monotone objectives~\cite{BMKK14,FNSZ20}, and,
with unlimited queries, also for nonnegative ones~\cite{AEFNS22,FNSZ20}.
We settle the cardinality case by resolving the remaining combination,
nonnegative objectives with polynomially many queries, which is the only
one whose answer is not $1/2$: it is $4/9$. Over matroids, we show that the
ratio with polynomially many queries is $C(\rhostar)=0.30649\ldots$, for
the map $C$ defined below, and that with unlimited queries it is
$\rhostar$, as for monotone objectives (Table~\ref{tab:results}).

All our ratios for nonnegative objectives come from the ratios for
monotone ones, through the map
\[
  C(s)=\frac{4s(1-s)}{(2-s)^2},
\]
which is increasing on $[0,2/3]$ and satisfies $C(s)<s$ for $s>0$. With
polynomially many queries, the matroid ratio is $C(\rhostar)$ and the
cardinality ratio is $C(1/2)=4/9$. With unlimited queries, the algorithm
of Theorem~\ref{thm:nm-alg}(a) achieves the ratio $\rhostar$ of the best
monotone algorithm, and the hardness of Theorem~\ref{thm:onepass}
applies, so $\rhostar$ is the ratio for both classes of objectives.

Table~\ref{tab:results} shows the same pattern for both constraints.
Consider the three combinations of objective and query regime other than
nonnegative objectives with polynomially many queries. All three have
ratio $1/2$ under a cardinality constraint and ratio $\rhostar$ over a
matroid. The fourth combination is strictly harder, and its ratio is the
image of the common ratio under $C$: $C(1/2)=4/9$ under a cardinality
constraint and $C(\rhostar)=0.30649\ldots$ over a matroid. Dropping
monotonicity, or restricting the algorithm to polynomially many queries,
thus does not change the single-pass ratio under either constraint;
doing both lowers it, by the same map in both cases. Knapsack
constraints break this pattern (Theorem~\ref{thm:knap-nm} below).

\begin{mainbox}
\begin{theorem}\label{thm:nm-alg}
For every $\eps>0$ there is a randomized single-pass algorithm that, for
every nonnegative submodular function, every matroid of rank $k$, and
every stream whose order is fixed in advance, stores $O_\eps(k)$
elements and outputs an independent set $S$ with
\begin{enumerate}[label=(\alph*),topsep=2pt]
  \item $\E[f(S)]\ge(\rhostar-\eps)\OPT$, using $\exp(O_\eps(k))+\poly(n)$
  value queries, or
  \item $\E[f(S)]\ge(C(\rhostar)-\eps)\OPT$, where
  $C(\rhostar)=0.30649\ldots$, using $\poly(n)$ value queries.
\end{enumerate}
\end{theorem}
\end{mainbox}

\noindent Our hardness result for matroids is an instance of a general
transfer from monotone to nonnegative objectives. Call a family of
matroids \emph{closed under free extension} if adding new elements that
are independent of everything else (taking the direct sum with a free
matroid) keeps a matroid in the family. All matroids, and the partition
matroids whose parts have capacity one, form such families; the uniform
matroids do not.

\begin{mainbox}
\begin{theorem}\label{thm:nm-transfer}
Let $\mathfrak F$ be a family of matroids that is closed under free
extension, and let $0<s<2/3$. Suppose that every randomized single-pass
algorithm using $k\polylog(n)$ bits of memory and polynomially many value
and independence queries has instances with a matroid in $\mathfrak F$ of arbitrarily large
rank $k$, a monotone submodular objective, and $n=2^{o(k)}$ elements, on
which $\E[f(S)]<s\,\OPT$. Then for every $\rho>C(s)$, every such
algorithm also has instances with a matroid in $\mathfrak F$ of
arbitrarily large rank and a nonnegative submodular objective $f$ with
$f(\varnothing)=0$, on which $\E[f(S)]<\rho\,\OPT$. If the hypothesis
holds for algorithms with unlimited queries, the conclusion holds for
algorithms that make up to $\exp(c\,k)$ queries, for a constant $c>0$
depending on $\rho$.
\end{theorem}
\end{mainbox}

\noindent Thus, for such families, any monotone hardness $s$ yields the
hardness $C(s)$ for nonnegative objectives with polynomially many
queries. Theorem~\ref{thm:onepass} holds with unlimited queries, for
capacity-one partition matroids and $n=k^{1+o(1)}$, and $C$ is
continuous; this gives the following.

\begin{mainbox}
\begin{corollary}\label{thm:nm-hard}
For every $\eps>0$, every randomized single-pass algorithm using
$k\polylog(n)$ bits of memory and polynomially many value queries has
instances of arbitrarily large rank $k$ on which its output $S$
satisfies $\E[f(S)]<(C(\rhostar)+\eps)\OPT$, for a nonnegative submodular objective $f$
with $f(\varnothing)=0$. This holds under a partition matroid with
capacity one in every part, and hence for general matroids.
\end{corollary}
\end{mainbox}

\noindent The hardness persists with $\exp(c_\eps k)$ queries for a
constant $c_\eps>0$. On the hard instances, which have $n=k^{1+o(1)}$
elements, every ratio strictly between $C(\rhostar)$ and $\rhostar$
therefore requires $\exp(\Theta(k))$ queries, with constants that depend on the ratio
(Section~\ref{sec:nm-separation}). Under a cardinality constraint, the
hardness of $4/9$ also persists with $\exp(c\,k)$ queries.

\begin{mainbox}
\begin{theorem}\label{thm:nm-card}
Under a cardinality constraint, the best single-pass ratio for
nonnegative submodular functions with polynomially many value queries
is $4/9$. For every $\eps>0$:
\begin{enumerate}[label=(\alph*),topsep=2pt]
  \item there is a randomized single-pass algorithm that stores
  $O_\eps(k\log(k+1))$ elements and numbers, makes $\poly(n)$ value
  queries, and on every stream whose order is fixed in advance outputs a
  set $S$ of at most $k$ elements with $\E[f(S)]\ge(4/9-\eps)\OPT$;
  \item every randomized single-pass algorithm using $k\polylog(n)$
  bits of memory and polynomially many value queries has instances of
  arbitrarily large rank $k$ on which $\E[f(S)]<(4/9+\eps)\OPT$.
\end{enumerate}
\end{theorem}
\end{mainbox}

\noindent Theorem~\ref{thm:nm-card} closes the last open combination for
cardinality constraints, so the single-pass ratio is now known in all
four. Previously, the best ratio with polynomially many queries was
$0.2779$~\cite{AEFNS22}. The constant in the memory bound of part~(a)
grows quickly with $1/\eps$ (Section~\ref{sec:nm-card}).

\paragraph{Knapsack constraints.} Under a knapsack constraint, each
element $e$ has a weight $w(e)\ge0$, revealed when $e$ arrives, and a set
is feasible if its total weight is at most a capacity $B$ known in
advance. We count memory in words, and each weight occupies one word,
however many bits it has; the algorithm may store any weight it has
seen. Unit weights give a cardinality constraint, so no single-pass
algorithm with memory close to linear in $k$ beats
$1/2$~\cite{FNSZ20}, where $k$ is now the largest number of elements in a
feasible set. The best single-pass ratio was
$2/5-\eps$, due to Huang and Kakimura~\cite{HK21}, with memory that
grows with the capacity; $1/2-\eps$ was known only with $O(1/\eps)$
passes~\cite{HK22,YZA20}. We close this gap.

\begin{mainbox}
\begin{theorem}\label{thm:knap}
For every $\eps>0$ there is a deterministic single-pass algorithm that,
for every monotone submodular function $f$ with $f(\varnothing)=0$ and
every knapsack constraint with real weights and known capacity, outputs a
feasible set $S$ with $f(S)\ge(1/2-\eps)\OPT$. It stores $O_\eps(k)$
elements and numbers, where $k$ is the largest number of elements in a
feasible set, and makes $O_\eps(1)$ value queries per arrival.
\end{theorem}
\end{mainbox}

\noindent The algorithm needs to know neither $n$ nor $k$, and its memory
does not depend on the capacity or on the precision of the weights
(Section~\ref{sec:knapsack}). The constant in the memory bound comes from
Ramsey's theorem and is very large.

For nonnegative objectives under a knapsack constraint, the
single-pass algorithm of Cui et al.~\cite{CHTHLL22} achieves
$1/(3.1+\alpha)$ when it ends by running an offline
$(1/\alpha)$-approximation on the stored elements. This gives about
$0.176$ with polynomially many queries, using the offline
$0.385$-approximation of Buchbinder and Feldman~\cite{BF19}, and $1/4.1$
with exhaustive search. With polynomially many queries, unit weights give
the hardness $4/9$ of Theorem~\ref{thm:nm-card}(b), and the monotone
ratio $1/2$ of Theorem~\ref{thm:knap} equals the cardinality ratio. One
might therefore expect the answer to be $C(1/2)=4/9$, as for a
cardinality constraint. We show that it is strictly smaller, and that
the difference comes from the precision of the weights.

\begin{mainbox}
\begin{theorem}\label{thm:knap-nm}
Consider nonnegative submodular objectives under a knapsack constraint
with real weights and known capacity, and let $k$ be the largest number
of elements in a feasible set.
\begin{enumerate}[label=(\alph*),topsep=2pt]
  \item For every $\eps>0$ there is a randomized single-pass algorithm
  that knows the number $n$ of elements in advance,
  stores $O_\eps(k\log^{11}n)$ elements and numbers, makes
  $\poly(n)$ value queries, and on every stream whose order is fixed in
  advance outputs a feasible set $S$ with
  $\E[f(S)]\ge(12584/29339-\eps)\OPT$, where
  $12584/29339=0.42891\ldots$.
  \item Every randomized single-pass algorithm that stores
  $O(k\polylog(n))$ elements and numbers, each weight counting as one
  number, and makes polynomially many value
  queries has instances on which $\E[f(S)]<0.431688\,\OPT$.
  \item If the weights are integers at most an integer capacity $B$ with
  $\log B\le\polylog(n)$, then for every $\eps>0$ a randomized
  single-pass algorithm with $\poly(n)$ value queries and
  $k\polylog(n)$ stored elements and numbers achieves
  $\E[f(S)]\ge(4/9-\eps)\OPT$, which is optimal by
  Theorem~\ref{thm:nm-card}(b). The same holds for capacity one and
  rational weights whose numerators and denominators are at most a bound
  $W$ known in advance with $\log W\le\polylog(n)$.
\end{enumerate}
\end{theorem}
\end{mainbox}

\noindent Part~(a) uses unrestricted real weights, and the hardness of
part~(b) holds even for objectives with $f(\varnothing)=0$, integer
weights, and answers of $O(\log n)$ bits. The hardness does not come
from the cost of storing a weight: weights of any precision fit in one
word, and the hardness of part~(b) holds also when the memory consists
of $O(k\polylog(n))$ words of $O(\log(nB))$ bits, for an integer capacity
$B$, even if the algorithm may compress the names of elements in any way;
a word then grows with the precision. It comes from the number of
elements the algorithm must keep. On the hard instances, the weights of
consecutive blocks differ by tiny amounts, and high precision allows
many such blocks; an algorithm that beats the hardness must hold
$\Omega(\sqrt n)$ elements or make exponentially many queries in $k$
(Section~\ref{sec:knm-hard}). Part~(c) shows that the hard
instances need weights with superpolylogarithmically many bits
(Section~\ref{sec:knap-nm}). More
precisely, the algorithm of part~(c) stores
$(k+1)\log^{O_\eps(1)}(nB)$ elements and numbers, and for every $d$, an
algorithm with $O(k\log^d n)$ words and polynomially many queries is
held below $0.431688$ by instances whose weights are integers of
$O(\log^{1+d}n)$ bits. Under a knapsack constraint, the precision of the weights thus
trades off against memory, as the number of queries does for
nonnegative objectives. With unlimited queries, part~(a)
remains the best ratio we know, and the hardness $1/2$ of the cardinality
case is the best upper bound; closing this gap and the gap between
parts~(a) and~(b) is left open.

\subsection{Techniques}\label{sec:techniques}

The proofs of the main theorems can be read independently. Sections~\ref{sec:overview}--\ref{sec:analysis} prove
Theorem~\ref{thm:onepass};
Section~\ref{sec:overview} gives an overview of this proof and explains
how the sections fit together. Section~\ref{sec:mp-alg} proves
Theorem~\ref{thm:mp-alg}, and Section~\ref{sec:mp-lower} proves
Theorem~\ref{thm:mp-lower}. Sections~\ref{sec:nm-overview}--\ref{sec:nm-card}
treat objectives that are not monotone; they use the single-pass
hardness only through the statement of Theorem~\ref{thm:onepass}.
Section~\ref{sec:knapsack} and Appendix~\ref{app:knap-check} prove
Theorem~\ref{thm:knap}, Section~\ref{sec:knm-hard} and
Appendix~\ref{app:knh-check} prove Theorem~\ref{thm:knap-nm}(b),
Section~\ref{sec:knm-alg} and Appendix~\ref{app:kna-check} prove
Theorem~\ref{thm:knap-nm}(a), and
Section~\ref{sec:knap-nm} proves
Theorem~\ref{thm:knap-nm}(c). We now explain the
idea behind each part.

\subsubsection*{The single-pass hardness result}

\paragraph{The approach.} To show that no algorithm with small memory does
well, we construct a random stream on which every such algorithm does
badly in expectation; by Yao's principle (Section~\ref{sec:prelim}), some
fixed stream is then bad for it. In our streams the objective is a
coverage function: each element covers a set of \emph{features}, each
feature has a weight, and the value of a set of elements is the total
weight of the features it covers. The matroid is a partition matroid whose
parts have capacity one, so a solution takes at most one element from each
part. The stream proceeds in time steps, called \emph{dates}, and several
elements arrive at each date. The construction must make the elements
that the optimum uses hard to identify, and all other elements worth
little.

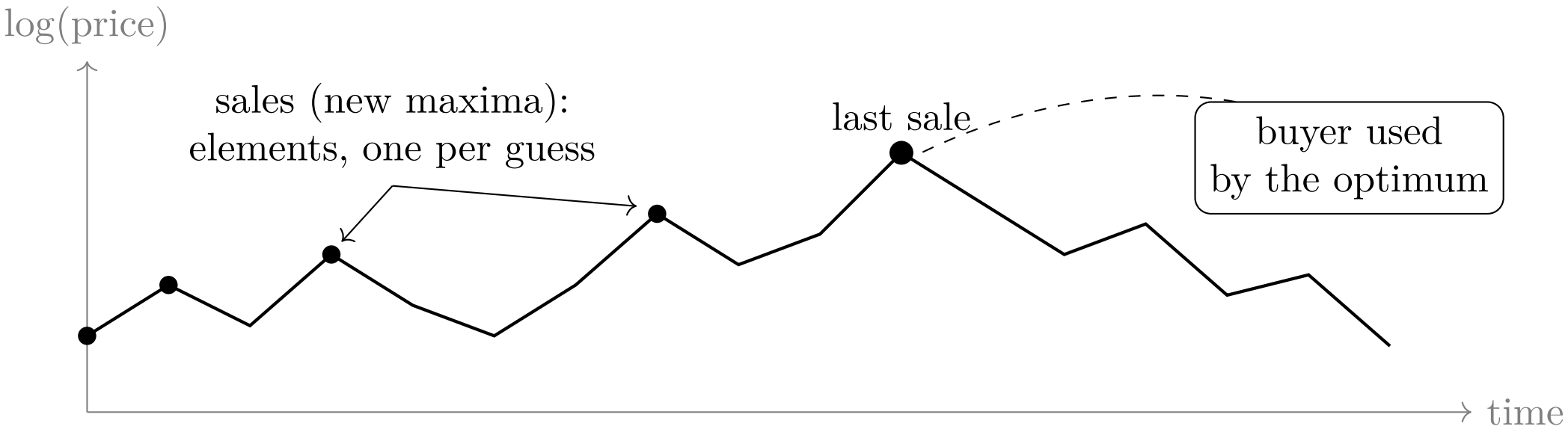
\begin{figure}[t]
\centering
\begin{tikzpicture}[x=0.9cm,y=0.45cm,font=\small]
  \draw[->,gray] (0,-0.5) -- (13.6,-0.5) node[right] {time};
  \draw[->,gray] (0,-0.5) -- (0,6.4) node[above] {$\log(\text{price})$};
  \draw[thick] (0,1) -- (0.8,2) -- (1.6,1.2) -- (2.4,2.6) -- (3.2,1.6) -- (4.0,1.0)
    -- (4.8,2.0) -- (5.6,3.4) -- (6.4,2.4) -- (7.2,3.0) -- (8.0,4.6) -- (8.8,3.6)
    -- (9.6,2.6) -- (10.4,3.2) -- (11.2,1.8) -- (12.0,2.2) -- (12.8,0.8);
  \foreach \x/\y in {0/1,0.8/2,2.4/2.6,5.6/3.4} \fill (\x,\y) circle (2.3pt);
  \fill[black] (8.0,4.6) circle (3pt);
  \node[above] at (8.0,4.75) {last sale};
  \node[above,align=center] at (3.0,4.0) {sales (new maxima):\\ elements, one per guess};
  \draw[->] (3.0,3.95) -- (2.5,2.85);
  \draw[->] (3.0,3.95) -- (5.4,3.55);
  \draw[dashed,->] (8.0,4.4) .. controls (9.5,6.0) and (11.0,6.0) .. (12.0,5.2);
  \node[draw,rounded corners,fill=white,align=center] at (12.4,4.5) {buyer used\\ by the optimum};
\end{tikzpicture}
\caption{A seller in the single-pass hard instance. Its price is a
martingale; at every new maximum it presents elements, one for each
guess of keys that are disclosed later. The optimum uses the element with
the correct guess at the last sale, which covers the features of the buyer
paired with the seller.}\label{fig:seller}
\end{figure}

\paragraph{Sellers.} Each part of the matroid belongs to a
\emph{seller}, and each seller owns several parts. A seller has a
\emph{price}, which performs a random walk over the dates; the walk is a
martingale, so the expected next price equals the current one. Whenever
the price reaches a new maximum, the seller makes a \emph{sale}: on that
date the stream presents elements in the seller's parts
(Figure~\ref{fig:seller}). An element presented at price $w$ can be worth
up to about $w$, so the seller's last sale, at its highest price, is the
valuable one, and the optimum takes elements from the last sale of every
seller. Not knowing whether a sale is the last one does not hurt an
algorithm: a seller has a bounded number of sales, so the algorithm can
keep an element from each and choose at the end. The difficulty lies in
recognizing which element of a sale to keep.

\paragraph{Buyers and the optimum.} The features are grouped into
\emph{buyers}. A buyer has a \emph{height} $w$, and its features have
total weight proportional to $w$; it also has a price walk of its own, with the same law as the sellers'
walks. On some dates a buyer makes an \emph{offer}; the elements presented
on a date can only cover features of buyers that make an offer on that
date. The last offer of a buyer is its \emph{designated} offer. The
optimum pairs each seller with a buyer whose height is the seller's
highest price and whose designated offer is on the date of the seller's
last sale. The element that the optimum takes from that sale covers the
features of this buyer, so the optimum collects about the sum of the
sellers' highest prices.

\paragraph{Hiding the optimum.} The stream involves random numbers, which
we call \emph{keys}, that are revealed to the algorithm only after the
elements depending on them have passed. A sale presents many elements,
one for each possible guess of the relevant keys, and only the element
whose guess turns out to be correct covers the features of the buyer
paired with the seller. So the useful element of a sale cannot be
recognized when it arrives, and an algorithm with $k\polylog n$ bits of
memory can keep it for only a negligible fraction of the sales
(Lemma~\ref{lem:information}).

\begin{figure}[t]
\centering
\begin{tikzpicture}[x=0.85cm,y=0.42cm,font=\small]
  \node[left] at (0,7.2) {seller $x$};
  \draw[thick] (0,6) -- (0.8,7) -- (1.6,6.4) -- (2.4,7.6) -- (3.2,6.8) -- (4.0,8.0)
     -- (4.8,7.2) -- (5.6,8.4) -- (6.4,7.4) -- (7.2,6.6) -- (8.0,7.8) -- (8.8,6.8) -- (9.6,7.2);
  \fill (4.0,8.0) circle (2.4pt);
  \node[above left] at (3.95,8.1) {sale at date $t$};
  \node[left] at (0,1.8) {buyer $y$};
  \draw[thick,gray] (0,2.6) -- (0.8,1.6) -- (1.6,2.2) -- (2.4,1.2) -- (3.2,1.8) -- (4.0,2.0);
  \draw[thick] (4.0,2.0) -- (4.8,1.2) -- (5.6,2.4) -- (6.4,1.4) -- (7.2,0.6) -- (8.0,1.8) -- (8.8,0.8) -- (9.6,1.2);
  \foreach \x in {3.4,3.7,4.0} \fill (\x,{2.0}) circle (1.6pt);
  \node[below left] at (3.75,1.6) {offers};
  \draw[dashed,gray] (4.0,-0.3) -- (4.0,9.4);
  \node[above] at (4.0,9.4) {$t$};
  \draw[->,dashed] (4.1,7.7) .. controls (4.6,5.2) and (4.6,4.2) .. (4.15,2.3);
  \node[right,align=left] at (4.6,4.6) {a wrong element of the sale\\ covers features of $y$};
  \draw[decorate,decoration={brace,amplitude=4pt}] (-0.4,3.1) -- (3.5,3.1)
    node[midway,above=4pt,align=center] {past of a buyer that the\\ optimum would use};
  \draw[decorate,decoration={brace,amplitude=4pt,mirror}] (4.2,-0.5) -- (9.6,-0.5)
    node[midway,below=4pt] {same moves as the seller's walk};
\end{tikzpicture}
\caption{Where a wrong element lands. The buyer $y$ that a wrong element
of a sale at date $t$ covers has the past of a buyer whose designated
offer is at date $t$, and after $t$ its price moves exactly as the
seller's. Whether $t$ remains the last offer of $y$ depends on this
walk.}\label{fig:wrong}
\end{figure}
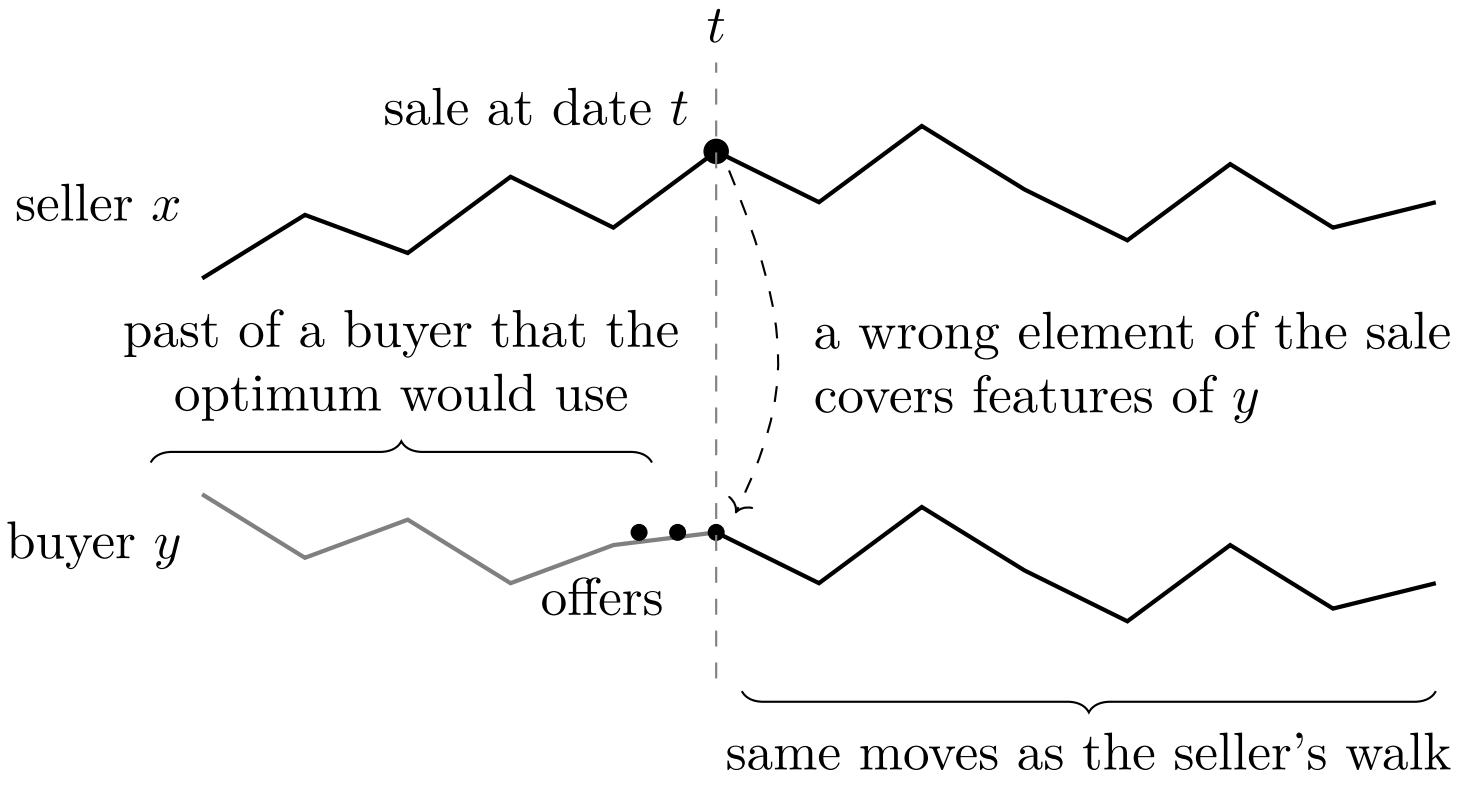

\paragraph{What wrong guesses are worth.} An element whose guess is wrong
still covers features, those of a buyer that the construction chooses for
it. This buyer makes an offer on the date of the sale; its walk up to that
date looks like that of a buyer that the optimum would pair with a seller
at this sale; and after that date its walk copies the seller's walk
(Figure~\ref{fig:wrong}). A buyer that is covered by elements at several of
its offers gains from them with diminishing returns.

\paragraph{The charging argument.} To bound the value of the algorithm's
output, we bound the coverage of each buyer by a linear function $a+b\cdot
z$ of the (suitably normalized) number $z$ of elements covering it, sum
the constants $a$ over all buyers, and charge each slope $b$ to the seller
whose sale supplied the elements. The constants do not depend on the
algorithm. The charges do, but a seller owns only a few parts, so it is
charged for only a few elements. The difficulty is that the algorithm may
choose the sales from which it takes them after seeing the whole stream,
including each seller's future. The bound is therefore useful only if the
expected slope of the buyer that an element covers is proportional to the
highest price that the seller \emph{will} reach after the sale, whatever
that future is. Then every choice of sales is charged at most a fixed
fraction of the optimum, and the bound holds simultaneously for all
outputs; this is why knowing the set system in advance does not help the
algorithm.

\paragraph{Offers on returns.} A buyer covered at an offer copies the
seller's walk from then on, so its slope must anticipate a future that
it cannot see: the slope has to equal a prescribed function of how much
higher the walk will still climb. We obtain this through the rule by
which a buyer makes further offers. Each offer of a buyer lowers its
slope by a constant factor, and a buyer makes its next offer only at a
\emph{return}, a date at which its price is one level below the price of
its previous offer. When the walk returns for the first time, the buyer
does not yet know whether it will return again, or climb higher first.
It therefore makes an offer with only the probability that would be
correct if this return were the last, and keeps the rest of the
probability for later returns, at each of which it fills the remaining
deficit. A new peak of the walk lowers the target and the earlier
contributions in the same proportion, so the deficit never becomes
negative, and at the last return the prescribed slope is met exactly,
conditioned on the entire walk (Lemma~\ref{lem:returns}).

\paragraph{Where the constant comes from.} With the slopes fixed in this
way, both the expected constants and the charges have closed forms in two
parameters: the factor $\gamma>1$ between price levels and a cutoff $D$:
an offer lowers the slope only if the walk will climb fewer than $D$
levels above it. Their sum is
an upper bound $U_{\gamma,D}$ on the ratio of every algorithm, and as
$\gamma\to1$ with $D\log\gamma\to\alpha_\star$, where
$e^{\alpha_\star}=2+\alpha_\star$, it tends to
$e^{-\alpha_\star}=\rhostar$ (Lemma~\ref{lem:limit}). This is the same
constant that the algorithm of Feldman et al.~\cite{FLNSZ22} achieves, so
the walk of prices in our instances exhibits exactly the losses that
their analysis accounts for. No numerical optimization is involved.

\paragraph{Organization.} Section~\ref{sec:overview} gives an overview of
the proof. Section~\ref{sec:process} defines the walk, the rule for
offers, and the constant $U_{\gamma,D}$, and proves the identities above.
Section~\ref{sec:marks} proves how a buyer's coverage grows with the
number of elements that reach it. Section~\ref{sec:instance} builds the
stream, and Section~\ref{sec:analysis} proves that no output does better
than $U_{\gamma,D}$.

\subsubsection*{The multi-pass algorithm}

Offline, local search achieves $1-1/e$ if it maximizes a suitable
\emph{non-oblivious} potential instead of $f$~\cite{FW14}. In a stream,
however, a pass can only test each arriving element against the current
solution, and local search needs many passes to converge. Our
algorithm instead introduces a family of potentials indexed by a
\emph{height}, and raises the height from pass to pass, so that every pass
makes measurable progress.

\paragraph{Potentials of bounded height.} For a set $A$ and $t\in[0,1]$,
let $R_t(A)$ be a random subset of $A$ that contains each element
independently with probability $t$. For a \emph{height} $H\in(0,1]$, our
potential is
\[
  P_H(A)=\int_0^He^t\,\E[f(R_t(A))]\,dt .
\]
It averages the values of random subsets of $A$ of density at most $H$.
(The potential of Filmus and Ward is also such an average, with a
different weight on $[0,1]$.)

\paragraph{One pass.} In a pass at height $H$, an arriving element
replaces an element of the current solution if its marginal contribution
to $P_H$ exceeds the contribution of the element it replaces by a factor
of at least $1+\theta$, for a \emph{threshold} $\theta>0$. The key lemma
(Lemma~\ref{lem:mp-onepass}) shows that after the pass, either $P_H$ has
grown, or the solution is nearly a local optimum for $P_H$, which gives a
lower bound on its value in terms of $\OPT$.

\begin{figure}[t]
\centering
\begin{tikzpicture}[x=0.55cm,y=2.6cm,font=\small]
  \draw[->,gray] (0,0) -- (21,0) node[right] {passes};
  \draw[->,gray] (0,0) -- (0,1.25) node[above] {height $H$};
  \draw[gray,dashed] (0,1) -- (20.5,1);
  \node[left] at (0,1) {$1$};
  \node[left] at (0,0.08) {$\approx\eps$};
  \draw[thick] (0,0.08)
    \foreach \i in {1,...,12} { -- ({\i},{0.08+0.92*(\i/12)^2}) };
  \draw[thick] (12,1) -- (20,1);
  \draw[decorate,decoration={brace,amplitude=5pt,mirror}] (0,-0.08) -- (12,-0.08)
    node[midway,below=6pt] {ascent: threshold $\theta\propto1/\sqrt H$};
  \draw[decorate,decoration={brace,amplitude=5pt,mirror}] (12,-0.08) -- (20,-0.08)
    node[midway,below=6pt,align=center] {endgame: $\theta$ grows\\ with the gain};
\end{tikzpicture}
\caption{The height schedule of the multi-pass algorithm (schematic). Each
pass performs threshold swaps against the potential $P_H$ at the current
height. Both phases take $O(1/\eps)$ passes.}\label{fig:ascent}
\end{figure}
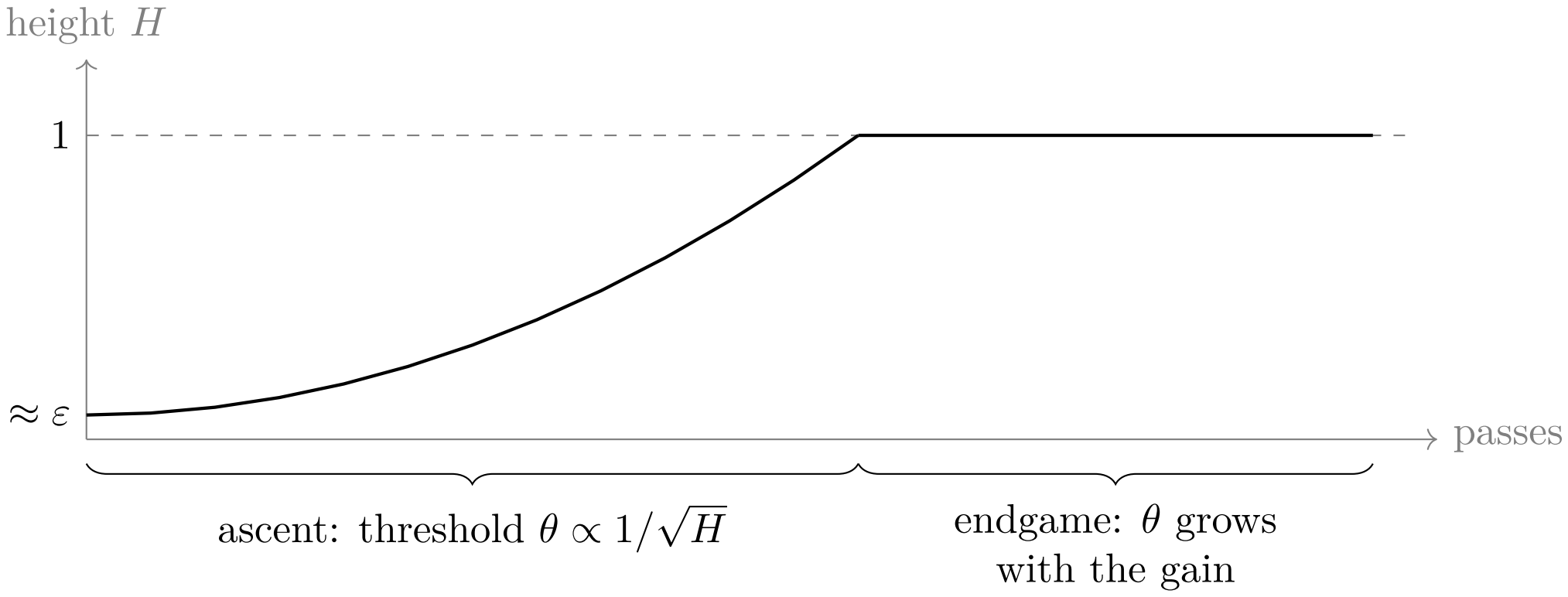

\paragraph{The ascent and the endgame.} The algorithm starts at a small
height and raises $H$ step by step (Figure~\ref{fig:ascent}). At small
heights the potential is cheap to increase, and a large threshold
$\theta\propto1/\sqrt H$ suffices, so this \emph{ascent} takes $O(1/\eps)$
passes. The certificates of the passes accumulate into the growth of
$P_H/H$, and a $(1-1/e)$-approximation follows once this growth reaches
$e-2$. At height $1$ an \emph{endgame} takes over, in which the threshold
is proportional to the potential gained so far; this gain grows like
$x\mapsto x+\Omega(x^2)$ from pass to pass, and so reaches a constant in
$O(1/\eps)$ passes, where a fixed threshold would need
$\Theta(\eps^{-1}\log(1/\eps))$ passes. Section~\ref{sec:mp-alg} treats the
potentials, one pass, the ascent, the endgame, and the estimation of the
potentials by sampling, in this order.

\subsubsection*{The multi-pass hardness result}

With small memory, a streaming algorithm must decide what to keep
before it knows which elements matter, and another pass is its only way
to correct such a decision. The instance makes this happen at every level
of a tree.

\begin{figure}[t]
\centering
\begin{tikzpicture}[font=\small,
  dot/.style={circle,fill,inner sep=1.6pt}]
  \node[dot,label=above:{node $v$}] (v) at (0,0) {};
  \foreach \i/\x in {1/-5,2/-3.8,4/-1.4,6/0.6} {
    \node[draw,minimum width=0.9cm,minimum height=0.5cm] (c\i) at (\x,-1.6) {};
    \draw (v) -- (c\i);
  }
  \node at (-0.4,-1.6) {$\cdots$};
  \node[draw,fill=black!22,minimum width=0.9cm,minimum height=0.5cm] (sel) at (-2.6,-1.6) {};
  \draw (v) -- (sel);
  \node[draw,fill=black!22,minimum width=1.2cm,minimum height=0.5cm] (suf) at (3.2,-1.6) {suffix};
  \draw (v) -- (suf);
  \node[left,align=right] at (-5.55,-1.6) {prefix\\ children};
  \draw[->,dashed] (suf.south) .. controls (3.0,-2.9) and (-2.4,-2.9) .. (sel.south);
  \node[below] at (0.3,-2.75) {the suffix reveals which prefix child is selected};
\end{tikzpicture}
\caption{A node of the multi-pass hard instance. The optimum uses the
selected prefix child (shaded) and the suffix child, but the selector is
revealed only after all prefix children have passed. Using the selected
child therefore requires another pass.}\label{fig:tree}
\end{figure}
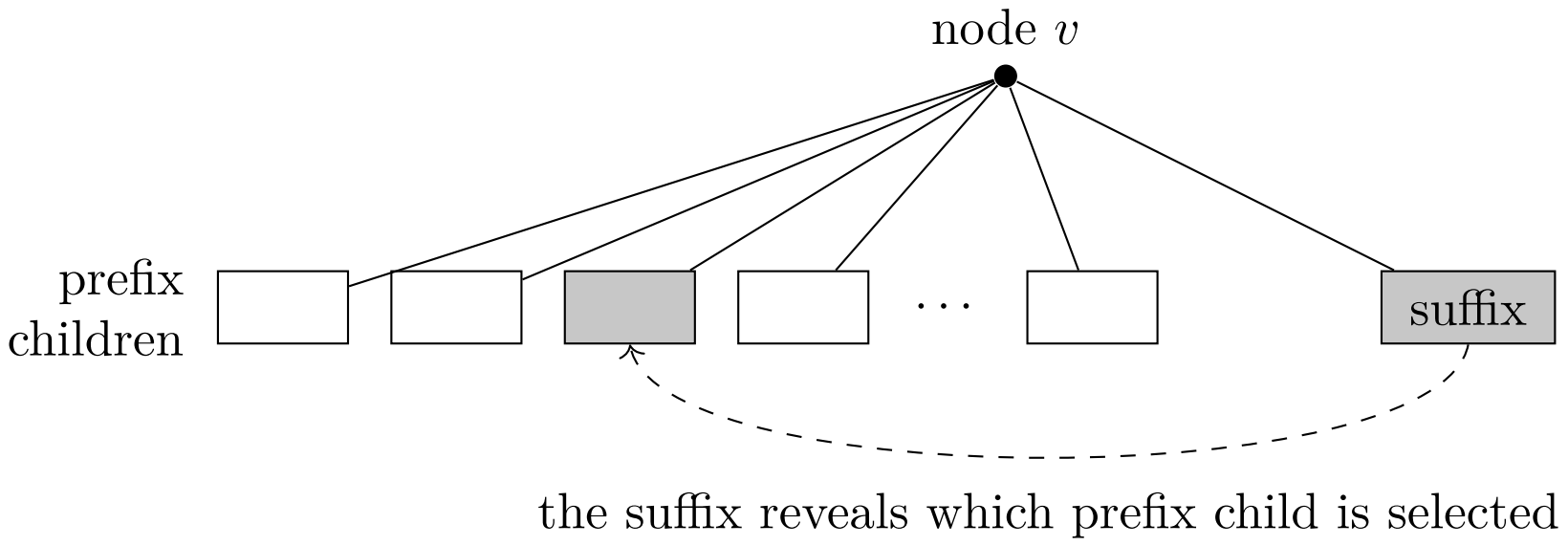

\paragraph{The instance.} The stream is a tree of depth $D=\Theta(p)$
(Figure~\ref{fig:tree}), read in depth-first order. Each internal node has
many \emph{prefix} children followed by one \emph{suffix} child, and a
\emph{selector}, a uniformly random prefix child, that is revealed only by
the identifiers of the suffix child. The optimum splits its budget evenly
between the selected prefix child (the \emph{left} step) and the suffix
child (the \emph{right} step), recursively. At the leaves we place the
functions of Li, Liu, and Vondr\'ak~\cite{LLV20}, whose optimum cannot be
found with polynomially many value queries; this prevents the algorithm
from finding good elements by querying instead of remembering.

\paragraph{Each left step costs a pass.} While the prefix children pass by,
the algorithm does not know which of them is selected, and with small
memory it cannot keep good elements from all of them. It learns the
selector in the suffix child, but the selected child is already gone; to
use it, the algorithm needs another pass. A simulation argument makes this
precise (Section~\ref{sec:mp-lower}): on root-to-leaf paths with at least
$p$ left steps, a $p$-pass algorithm places almost nothing. A random path
has about $D/2$ left steps, so for $D=32p$ this concerns most paths.

\paragraph{Leaked mass costs a quadratic loss.} Since the algorithm cannot
follow the optimum on these paths, part of its budget goes to prefix
children that the optimum does not use; we call it \emph{leaked}. The
objective weighs the two children of a node by a random coefficient
$T\in\{1/4,3/4\}$, which makes the loss from leaking mass $\varrho$ at a
node grow like $\varrho^2$. Leaking a constant total mass over $\Theta(p)$
levels therefore costs at least $\Omega(1/p)$ by convexity, which gives the
bound $1-1/e-\Omega(1/p)$.

\subsubsection*{Objectives that are not monotone}

\paragraph{A hidden cut.} Our hardness results attach a second group of
elements to a hard instance for monotone objectives. This group is split
into two halves by a hidden random partition, and its elements carry the
cut function of the complete bipartite graph between the halves. A hidden
partition of this kind underlies the query lower bound of Feige, Mirrokni,
and Vondr\'ak~\cite{FMV11} for unconstrained maximization. The new ingredient is a coupling: the value
of the monotone part is multiplied by $1-xy$, where $x$ and $y$ are the
fractions of the two halves that the solution contains. Taking one half
entirely keeps the monotone value and gains the whole cut. A solution that
cannot find the partition, because its queries reveal nothing about it,
takes similar fractions $x\approx y=z$ of both halves, gains only a
fraction $2z(1-z)$ of the cut, and loses a fraction $z^2$ of the monotone
value. Balancing the size of the cut against the monotone value turns
any single-pass hardness $s$ for monotone objectives into the hardness
$C(s)$ (Section~\ref{sec:nm-cut-idea}). The algorithm may adapt how much of
the second group it takes to the value it retained, and the value is
bounded by $s$ only on average; we handle this by running several
independent copies of the algorithm on the monotone instance.

\paragraph{Seeds and completions.} On the algorithmic side, a pass that
imitates a monotone algorithm with ratio $s$ produces a fractional
\emph{seed} worth at least $s\Gamma$, for a quantity $\Gamma$ such that the
pass also proves $\OPT\le\Gamma+\Delta$. Here $\Delta$ is the value that a
set $I$ of optimal elements adds to the seed. For a monotone objective
the analysis gives $\Gamma\ge\OPT$ directly; in general, $\Delta$ can be a
large part of the optimum, and the algorithm stores $I$ but cannot tell
it apart from the other stored elements. We use a comparison inequality
that extends one of Aggarwal and Lu~\cite{AL26}, in the spirit of the double greedy
algorithm of Buchbinder, Feldman, Naor, and Schwartz~\cite{BFNS15}. For a
weight $\omega>0$, it gives a \emph{completion} of the seed whose value is
at least $\bigl(G(I)+\omega\,G(\varnothing)\bigr)/(1+\omega+1/(4\omega))$
for every set $I$ simultaneously, up to a term that online gradient
ascent makes small, where $G(A)$ is the value of the seed together with
$A$. Since $G(I)+\omega G(\varnothing)\ge\Delta+(1+\omega)s\Gamma$, the
choice $\omega=1/s-1$ gives at least $C(s)\OPT$.

\paragraph{Room for the unknown set.} The completion adds up to a
fraction $s/(1-s)$ of a feasible solution on top of the seed, so the seed
must leave room for $I$ without knowing $I$. Under a cardinality
constraint, room is a matter of size, and the algorithm keeps the seed
small by closing \emph{bins} of thresholds once they are full; since
it cannot tell in which bins the optimal elements were skipped, it tries
all patterns of reopening bins in parallel, a constant number of
histories, and the analysis follows the right one. Over a matroid, room
depends on which elements $I$ contains. We extract the seed partly in the
matroid contracted by $I$, which is possible in the analysis because $I$
is a fixed set of stored elements; the loss from contraction is paid for
because the pass only needs to account for the optimum in the contracted
matroid. The algorithm itself does not know $I$, and finds a good seed and
completion jointly by online gradient ascent.

\paragraph{Exhaustive search.} With unlimited queries the completion is
not needed. The pass stores $O_\eps(k)$ elements, so after the pass the
algorithm can evaluate every independent subset of them. The analysis
shows that the seed together with a fraction of $I$ already forms a
fractional solution of value $(\rhostar-\eps)\OPT$, and exhaustive search
finds an independent set at least as good.

\subsubsection*{The knapsack algorithm}

A threshold on marginal density handles elements that are light compared
with the room left in the knapsack. It fails when a few heavy optimal
elements nearly fill the knapsack, since such an element may arrive when
it no longer fits. We show that unless the optimum has this form at
every one of a bounded number of scales, a density-based procedure with
branching at checkpoints, as in our algorithm of
Theorem~\ref{thm:nm-card}, achieves $1/2-\eps$. In the remaining case the
optimum consists of a bounded number of heavy \emph{targets} and light
elements that a density rule can replace.

\paragraph{Representatives and exact weights.} Following Feldman et
al.~\cite{FNSZ22b}, the algorithm stores, for every combination of
rounded marginal values on a bounded tree of earlier choices, the first
element with these values. Each target then has a stored
\emph{representative} with the same marginal values on the relevant sets,
and submodularity bounds the optimum by the values of two candidate sets.
One of them, which contains all representatives, is feasible only if the
representatives are not heavier in total than the targets, up to the room
left by the optimum, and this room can be smaller than any precision
fixed in advance. We use two remedies. When the targets' weights are
separated by gaps, a test can replace an expensive target by
representatives of cheaper ones; averaging over the ways to distribute a
count among a run of equal-weight targets makes the charges telescope,
which reduces the analysis to at most seven targets. When the weights are
nearly equal, the algorithm keeps for each type the lightest element seen
so far, and Ramsey's theorem bounds the number of improvements that
matter: it yields two lists for each target, one matching its marginal
values and one no heavier than it, that agree on all sets available when
they were built. In both cases the final comparisons are $59$ positive
combinations of inequalities proved in the text, which we found by linear
programming and check exactly (Appendix~\ref{app:knap-check}).

\subsubsection*{Nonnegative objectives under a knapsack}

\paragraph{Why weights hide information.} The hardness of
Theorem~\ref{thm:knap-nm}(b) combines the hidden cut with prices. The
stream begins with blocks of heavy elements whose weights decrease
slightly from block to block. One block contains three hidden
special elements; a set that contains only one of them has the same
value as if it were an ordinary element, so the specials look like the
others until the block has passed. Later \emph{selector} elements
reveal, through their weight, the block whose three specials fit in
the knapsack together with one selector, and a set of four heavy
elements that contains an element of an earlier, more expensive block
does not fit. An algorithm with small memory has rarely kept a special,
or any element of the hidden block, by then. The stream ends with light
elements of negligible weight that carry a hidden cut, as in the
cardinality case. If $h$ is the value of a set of heavy elements alone
and $g$ its value together with one whole side of the cut, taking the
same fraction $u$ of both sides gives $(1-u)^2h+2u(1-u)g$, which equals
$4(h+g)/9$ at $u=1/3$. In the cardinality case $g-h$ is constant; here
we construct $h$ and $g$, as functions of the numbers of elements of
each kind in the set, so that even the best $u$ gives less than $4/9$ on
every set that the algorithm can still afford. These values must be
small on the affordable sets while diminishing returns hold on all sets,
including the large infeasible ones that the oracle accepts; we find
the functions by linear programming and verify the resulting constant
$0.431688$ with an exact integer certificate.

\paragraph{Precision as a resource.} The weights of consecutive blocks
in this construction differ by tiny amounts. The hardness needs more
blocks than the algorithm can store elements, and $r$ blocks need
weights of $\Theta(r)$ bits, so an algorithm with $O(k\log^dn)$ words is
defeated by weights of $O(\log^{1+d}n)$ bits. Conversely, the number of
blocks that an algorithm must distinguish is limited by the number of
bits per weight, and Theorem~\ref{thm:knap-nm}(c) makes this precise. Its algorithm
summarizes the heavy elements by intervals of arrivals, merging two
intervals whenever one set of representatives serves every tuple of
targets inside them. If many intervals remained, their minimum weights
would form a sequence with geometrically growing differences, which a
weight of polylogarithmically many bits cannot support.

\paragraph{The algorithm for arbitrary weights.} The algorithm of
Theorem~\ref{thm:knap-nm}(a) combines the representatives and renewals
of Theorem~\ref{thm:knap} with the completion of
Theorem~\ref{thm:nm-alg}: a weighted double greedy pass over the light
elements, sorted by density, makes up for the unknown optimal light
elements without knowing them. The analysis compares each heavy purchase
with the optimum through the inequality $D(\lambda)W\ge f(A+Z)+\lambda
f(A)$ for the output value $W$, an anchor $A$, and a completion $Z$, and
it carries a credit: a lower bound on the completed value of the
purchases made so far, which a purchase either renews or exceeds. When
the optimum leaves little room, the representatives of an early heavy
target must be chosen before the algorithm knows which later targets it
must still afford. Price summaries record the prices of the heavy
elements at every scale of the free room, and a recursion on calls with
reserved weight classes, of depth at most ten, makes the unknown room
exact; this recursion costs the factor $\log^{11}n$ and needs $n$ in
advance. For four later targets, one continuation is shared by all
earlier purchases, so that the algorithm decides which comparisons it
needs before committing to a representative. The ratio
$12584/29339=(4/9)(1-1025/29339)$ is set by the purchase of a pair
followed by four remaining heavy targets. As in Theorem~\ref{thm:knap},
the final comparisons are positive combinations of proved inequalities,
found by linear programming and checked exactly
(Appendix~\ref{app:kna-check}).

\subsection{Related work}\label{sec:related}
\paragraph{Streaming, cardinality constraints.} In one pass, $1/2-\eps$ is
achievable~\cite{BMKK14} and $1/2$ is optimal~\cite{FNSZ20}; for
nonnegative functions that need not be monotone, Alaluf, Ene, Feldman,
Nguyen, and Suh~\cite{AEFNS22} obtained the optimal single-pass ratio
$1/2-\eps$ with $O(k/\eps^2)$ stored elements, using exponential time
after the pass, and the ratio $0.2779$ in polynomial time. For a uniformly random permutation of the stream, the one-pass
guarantee improves to $1-1/e-\eps$ for each fixed $\eps>0$ and
sufficiently large $k$~\cite{ASS19,LRVZ21}. To see the rank qualification,
apply the window algorithm of Liu et al.~\cite[Theorem~2.5]{LRVZ21}
with accuracy parameter $\eps/2$. Its expected ratio is at least
$1-1/e-\eps/2-o_k(1)$ using $O(k/\eps)$ memory. Once the last term is
at most $\eps/2$, this gives the claimed ratio. Every candidate it
returns has size at most $k$, which is precisely feasibility in the
uniform matroid. With $p$
passes, Norouzi-Fard et al.~\cite{NTMZMS18} achieve
$1-(p/(p+1))^p-\eps$, and Huang and Kakimura~\cite{HK22} achieve
$1-1/e-\eps$ with $O(1/\eps)$ passes.

\paragraph{Streaming, matroids and beyond.} Huang, Thiery, and
Ward~\cite{HTW21} obtained $1/2-\eps$ in $O(1/\eps)$ passes with $O(k)$
stored elements, and Buchbinder, Feldman, Liu, and Sarkar~\cite{BFLS26}
achieve $1-1/e-\eps$ in $O(\log(1/\eps))$ passes when the order of the
stream is random. In one random-order pass their polynomial-time
algorithm guarantees at least $1/1.972$ of the optimum and their
fixed-parameter algorithm at least $1/1.801$, up to an arbitrarily
small additive error in each ratio~\cite[Theorem~3.1]{BFLS26}.
The cardinality argument above allows any unused element to extend a
candidate of size less than $k$. A general matroid can forbid such an
extension even when the candidate has room to grow. For nonnegative objectives that need not be monotone, Feldman et
al.~\cite[Theorem~5]{FLNSZ22} gave a single-pass ratio of $0.1921$ over a
matroid. Offline, the best ratio for such objectives over a matroid is
$2\sqrt3-3\approx0.4641$, due to Aggarwal and Du~\cite{AD26}, improving
$4/9$ of Aggarwal and Lu~\cite{AL26}; no ratio above $0.4705$ is achievable
with polynomially many queries~\cite{AL26,FK26}. Chekuri, Gupta, and Quanrud~\cite{CGQ15} gave single-pass
algorithms for more general constraints such as $p$-matchoids, including
non-monotone functions. For submodular matching, an intersection of two
partition matroids, Feldman, Norouzi-Fard, Svensson, and
Zenklusen~\cite{FNSZ22b} showed hardness via a transfer from hardness
results for matching~\cite{Kap21}, and Hajiaghayi, Monemizadeh, and
Yang~\cite{HMY26} ruled out ratios above $1/3$; both constructions use the
two constraints at the endpoints of an edge in an essential way, while
our construction has a single partition constraint. Levin and
Wajc~\cite{LW21} gave single-pass algorithms for submodular matching.

\paragraph{Streaming, knapsack constraints.} In one pass, Huang,
Kakimura, and Yoshida~\cite{HKY20} obtained a ratio of about $0.363$ and
Huang and Kakimura~\cite{HK21} obtained $2/5-\eps$, both with memory that
depends on the capacity. With $O(1/\eps)$ passes, Huang and
Kakimura~\cite{HK22} and Yaroslavtsev, Zhou, and Avdiukhin~\cite{YZA20}
achieve $1/2-\eps$. Theorem~\ref{thm:knap} achieves $1/2-\eps$ in one pass.
For nonnegative objectives, single-pass ratios of $1/8-\eps$ were obtained
by Han et al.~\cite{HCZZ21} and, deterministically, by Sun, Zhang, and
Zhang~\cite{SZZ25}. Cui et al.~\cite{CHTHLL22} improved this to
$1/(3.1+\alpha)$ in one pass and $1/(2.05+\alpha)$ in two passes, where
$1/\alpha$ is the ratio of an offline algorithm applied to the stored
elements; they also treat several knapsacks, as do Mirzasoleiman,
Jegelka, and Krause~\cite{MJK18} together with other constraints. Theorem~\ref{thm:knap-nm} improves the ratio to
$0.4289$ and shows that, unlike for monotone objectives, the knapsack is
strictly harder than a cardinality constraint.

\paragraph{Online algorithms with free disposal.} Chan, Huang, Jiang, Kang,
and Tang~\cite{CHJKT18} showed that on uniform matroids $\rhostar$ is the
best ratio of a natural class of deterministic online algorithms with
free disposal. There an algorithm must keep a feasible set at all times
and the adversary adapts to it, whereas a streaming algorithm may keep
conflicting elements until the end and faces a fixed stream. Theorem~\ref{thm:onepass}
shows that the same constant bounds this much larger class of
algorithms.

\paragraph{Streams with insertions and deletions.} For an explicit coverage objective and a cardinality constraint, Chakrabarti,
McGregor, and Wirth~\cite{CMW24} give a $(1-1/e-\eps)$-approximation
for streams that insert and delete sets. With $m$ possible sets over $N$
features, their algorithm uses $O(\eps^{-1}\log m)$ passes and
$\eps^{-2}k\,\polylog(N,m)$ space.

For a general matroid there is a one-pass guarantee when at most $d$
elements are deleted, each element is inserted at most once, and the
update sequence is fixed independently of the algorithm's random choices.
Run the deletion-robust summary of D\"utting et al.~\cite{DFLNZ22} on
the insertions and record the identifiers of the deleted elements.
At the end, query the summary with this deletion set. Its guarantee
gives expected value at least $1/(5.582+O(\eps))$ times the optimum on the surviving elements.
Including the deletion list, the algorithm stores
$O(k+(d/\eps^2)\log(k/\eps))$ elements or identifiers.

\paragraph{Dynamic algorithms.} In the dynamic model, elements are
inserted and deleted, and the goal is to maintain a good solution with
small update time, measured in oracle queries. For a cardinality
constraint, Monemizadeh~\cite{Mon20} and Lattanzi, Mitrovi\'c,
Norouzi-Fard, Tarnawski, and Zadimoghaddam~\cite{LMNTZ20} gave the first
fully dynamic algorithms that maintain a $(1/2-\eps)$-approximation, with
amortized update time polynomial in $k$ and $\log n$, and polylogarithmic,
respectively, and
Chen and Peng~\cite{CP22} showed that beating $1/2$ requires update time
polynomial in $n$; they also gave $(1-1/e-\eps)$-approximations in the
insertion-only (incremental) dynamic setting, including under a matroid
constraint. For
matroids with insertions and deletions, D\"utting, Fusco, Lattanzi,
Norouzi-Fard, and Zadimoghaddam~\cite{DFLNZ23} and Banihashem, Biabani,
Goudarzi, Hajiaghayi, Jabbarzade, and Monemizadeh~\cite{BBGHJM23} maintain
constant-factor approximations.

\paragraph{Parallel and distributed algorithms.} In the MapReduce and MPC
models, the data is split among machines that communicate in rounds.
Mirzasoleiman, Karbasi, Sarkar, and Krause~\cite{MKSK13} gave a two-round
algorithm, Mirrokni and Zadimoghaddam~\cite{MZ15} introduced
randomized composable core-sets, Kumar, Moseley, Vassilvitskii, and
Vattani~\cite{KMVV15} adapted threshold greedy algorithms to MapReduce
and to streaming, and Barbosa, Ene, Nguyen, and Ward~\cite{BENW16} achieved
$1-1/e-\eps$ for a cardinality constraint in $O(1/\eps)$ rounds and
extended their approach to matroid constraints. A
related measure is \emph{adaptivity}, the number of rounds of parallel
oracle queries: Balkanski and Singer~\cite{BS18} showed that the
adaptive complexity of maximizing a monotone submodular function under a
cardinality constraint is logarithmic in $n$, up to lower-order factors, and Li, Liu, and Vondr\'ak~\cite{LLV20} proved lower bounds on the
number of rounds needed to approach $1-1/e$; we use their functions in
Section~\ref{sec:mp-lower}. Our multi-pass lower bound is of a similar
nature: it shows that the number of passes, like the number of adaptive
rounds, must grow as the approximation approaches $1-1/e$.

\section{Preliminaries}\label{sec:prelim}
\paragraph{Submodular functions.} Let $V$ be a finite ground set with
$n=|V|$ elements. For a set function $f:2^V\to\R_{\ge0}$, a set $A$, and an
element $u$, write $f(u\mid A)=f(A+u)-f(A)$ for the \emph{marginal value} of
$u$ with respect to $A$, where $A+u=A\cup\{u\}$. The function $f$ is
\begin{itemize}
  \item \emph{normalized} if $f(\varnothing)=0$;
  \item \emph{monotone} if $f(A)\le f(B)$ whenever $A\subseteq B$;
  \item \emph{submodular} if $f(u\mid A)\ge f(u\mid B)$ whenever
  $A\subseteq B$ and $u\notin B$, that is, marginal values decrease as the
  set grows.
\end{itemize}
A basic example is a \emph{coverage function}. It is given by a measure
space, the space of \emph{features}, and a measurable set $C_u$ of
features for each $u\in V$; it assigns to $A$ the measure of
$\bigcup_{u\in A}C_u$, the features \emph{covered} by $A$. When the measure
is the counting measure on a finite set, the coverage function is
\emph{unweighted}. Coverage functions are normalized, monotone, and
submodular.

\paragraph{Matroids.} A \emph{matroid} on $V$ is a pair $\M=(V,\I)$, where
$\I$ is a nonempty family of subsets of $V$, the \emph{independent sets},
such that
\begin{itemize}
  \item every subset of an independent set is independent, and
  \item if $A,B\in\I$ and $|A|<|B|$, then $A+u\in\I$ for some $u\in B\setminus A$.
\end{itemize}
Equivalently, matroids are exactly the downward-closed families on which
the greedy algorithm finds a maximum-weight independent set for every
additive weight function~\cite{Edm71}.
The maximal independent sets, the \emph{bases}, all have the same size,
the \emph{rank} $k$ of $\M$. A \emph{circuit} is a minimal dependent set;
if $S$ is a base and $u\notin S$, then $S+u$ contains exactly one circuit.
An element $u$ is a \emph{loop} if $\{u\}$ is dependent. For a set
$X\subseteq V$, the \emph{restriction} of $\M$ to $X$ has the independent
sets contained in $X$; a \emph{base of $X$} is a maximal independent subset
of $X$, and the \emph{span} of $X$ is the set of elements $u$ such that a
base of $X$ remains a base of $X+u$. This paper uses two
examples. In the \emph{uniform matroid} of rank $k$, the
independent sets are the sets of at most $k$ elements; this is a
\emph{cardinality constraint}. In a \emph{partition matroid}, $V$ is
partitioned into parts $V_1,\dots,V_m$ with capacities $c_1,\dots,c_m$,
and a set is independent if it contains at most $c_i$ elements of $V_i$
for every $i$. Our single-pass hard instances
use a partition matroid in which every part has capacity one.

The problem we study is to find an independent set $S$ that maximizes
$f(S)$, for a normalized monotone submodular function $f$ and a matroid
$\M$. Sections~\ref{sec:nm-overview}--\ref{sec:nm-card} consider
submodular functions that are nonnegative but need not be monotone or
normalized; Section~\ref{sec:nm-model} describes the changes to the model. We write $\OPT=\max_{S\in\I}f(S)$, and say that an algorithm is an
\emph{$\alpha$-approximation} if its output $S$ satisfies
$\E[f(S)]\ge\alpha\OPT$ on every instance.

\paragraph{Oracle access.} The function $f$ and the matroid $\M$ may be
too large to write down, so algorithms access them through oracles. A
\emph{value oracle} returns $f(A)$ for a given set $A$, and an
\emph{independence oracle} returns whether $A\in\I$. In the streaming
model, an algorithm can only ask about elements it has seen. Our algorithm
asks only about sets of elements that it currently stores, together with
the arriving element. Our hardness results allow more. In
Theorem~\ref{thm:onepass} the algorithm knows the whole set system in
advance (see below), so it needs no oracle at all. In
Theorem~\ref{thm:mp-lower} it may make value queries on any sets of
elements it holds, including sets that are not independent, adaptively;
each answer has $O(\log n)$ bits, and the total number of queries is
polynomial in $n$.

\paragraph{Streaming.} The elements of $V$ arrive one at a time, in an
order chosen by an adversary. In each pass the algorithm sees every
element once. At the end it must output an independent set of elements
that it has seen. For our algorithm we count memory as the number of
stored elements, together with a number of numerical registers. For our
hardness results we count memory in bits, of arbitrary content, between
consecutive arrivals; the algorithm may perform any computation between
arrivals, and it is charged neither for this computation nor for any
description of the set system that it is given in advance. In
Theorem~\ref{thm:onepass}, the elements of the instance are drawn from a
public set system, the \emph{catalogue}, and the algorithm knows the
objective on all subsets of the catalogue; the stream decides which
elements of the catalogue occur, and the benchmark $\OPT$ is the best
independent set of occurring elements.

\paragraph{Randomness and Yao's principle.} All approximation
guarantees are in expectation over the algorithm's random bits, on a fixed
instance. A randomized streaming algorithm can be viewed as a
probability distribution over deterministic streaming algorithms: fix all
its random bits in advance. A deterministic streaming algorithm with
$\mathsf s$ bits of memory is a rule that maps its current state and the
arriving element (and the answers to its queries) to a new state, together
with a rule that maps its final state to an output.

To prove that no algorithm achieves ratio $g$, we use Yao's
principle~\cite{Yao77}. Suppose that $\mathcal D$ is a probability
distribution over instances such that every deterministic algorithm $B$
with the given resources satisfies
\[
  \E_{I\sim\mathcal D}\bigl[f_I(B(I))-g\,\OPT_I\bigr]<0,
\]
where $f_I$ and $\OPT_I$ are the objective and the optimum of instance $I$,
and $B(I)$ is the output of $B$ on $I$. A randomized algorithm $A$ is a
distribution over such $B$, so averaging gives
$\E_{I\sim\mathcal D}\bigl[\E_A[f_I(A(I))-g\,\OPT_I]\bigr]<0$, and hence some fixed
instance $I$ in the support of $\mathcal D$ satisfies
$\E_A[f_I(A(I))]<g\,\OPT_I$. All our hardness results have this form: we
construct a random stream, fix an arbitrary deterministic algorithm, and
bound its expected value. The distribution may not depend on the
algorithm; in our constructions it depends only on the resource bounds: the memory, and in Section~\ref{sec:mp-lower} also the number of queries.

\paragraph{Relation to communication complexity.} The
standard way to prove streaming lower bounds is a reduction from
communication complexity: the stream is split among players, a streaming
algorithm with $\mathsf s$ bits of memory yields a protocol in which each
player sends $\mathsf s$ bits to the next, and a lower bound on the
communication of the protocol gives a lower bound on $\mathsf s$. The
$1/2$ bound of~\cite{FNSZ20} for a cardinality constraint is proved this
way. Our proofs use the same principle, that the memory state is the only
information that passes from one part of the stream to the next, but
apply it directly to the streams we construct, rather than through a
standard communication problem. In the single-pass result
(Lemma~\ref{lem:information}), we count the memory states: at most
$2^{\mathsf s}$ states must summarize which of many elements were
presented, so the algorithm can be sure of the presence of only
$O(\mathsf s/\eta)$ of them in each part of the stream, where $\eta$ is
the probability with which an element is replaced by a dummy. In the multi-pass result
(Section~\ref{sec:mp-lower}), a simulation argument passes the memory
state between parts of the stream, as in a protocol, and bounds the
information it carries about hidden selectors by mutual information.
We argue directly because of two features of our instances. In the
single-pass result the set system is public and known to the algorithm
in advance, and only the keys, disclosed during the stream, are hidden;
the hardness comes from the order in which elements and keys arrive, not
from a split of the input among players. In the multi-pass result the
value oracle's answers depend on hidden information, so the algorithm
also learns about the instance through its queries, which a reduction
from a standard communication problem would have to simulate.

\section{Overview of the single-pass hardness result}\label{sec:overview}

This section and Sections~\ref{sec:process}--\ref{sec:analysis} prove
Theorem~\ref{thm:onepass}. Section~\ref{sec:overview-informal} describes
the hard instance and the charging argument informally.
Section~\ref{sec:overview-proof} states the theorem in full, derives it
from two statements, and describes what each of
Sections~\ref{sec:process}--\ref{sec:analysis} does.

\subsection{The hard instance, informally}\label{sec:overview-informal}

This subsection refines the outline of Section~\ref{sec:techniques}.
Table~\ref{tab:glossary} lists the terms of the construction and where
they are defined.

\paragraph{Sellers.} The parts of the partition matroid are owned by
\emph{sellers}; each seller owns $L$ parts, where $L$ is a large constant.
A seller has a price that follows a martingale random walk, started at
$1$, which multiplies the price by $\gamma$ or $1/\gamma$ at each step.
Whenever the price reaches a new record, the seller makes a \emph{sale}:
the stream presents elements in the seller's parts. By the optional
stopping theorem, the walk ever reaches price $\gamma^j$ with probability
$\gamma^{-j}$, so the expected maximum price of a seller is infinite, but
its expected maximum truncated at $\gamma^J$ grows only linearly in $J$.
The optimum takes, for each seller, elements presented at its
\emph{terminal sale}, the first time its price reaches its overall
maximum, and these elements cover features of total measure equal to that
price. Not knowing at a sale whether it is terminal costs the algorithm
nothing: elements are presented only at sales below the price $\gamma^J$,
for a large constant $J$,
so a seller has at most $J$ such sales, and an algorithm can keep an
element from each of them and choose at the end of the stream. The
hardness comes entirely from the mechanism described next, which hides
\emph{which} element of a sale the optimum uses.

\paragraph{Buyers.} The features are owned by \emph{buyers}. A buyer has a
fixed \emph{height} $w$ and a feature set of measure proportional to $w$.
It also follows a random walk with the same law as the sellers' walks, and
it makes \emph{offers} on some of the dates of its life. An offer is an
opportunity for the algorithm: the elements presented on that date can
cover the buyer's features, as explained below. The buyer makes its first
offer when it is born. Every later offer is made at a date at which the
price is exactly a factor $\gamma$ below the price at the previous offer,
and the buyer chooses among these dates, using only the past of its walk,
by the rule described below. The last offer within a fixed lifetime is
\emph{designated}. At every date and price level, the buyers of height $w$
whose designated offer is at that date are matched with the sellers whose
terminal sale happens at that date at price $w$. A seller's terminal sale
is at price $w$ with probability proportional to $1/w$, and we start
buyers of height $w$ in proportion to $1/w$, so the masses on the two
sides agree up to negligible errors. In the optimum, the elements of a
seller's terminal sale cover the features of its matched buyer.

\paragraph{Keys and dummies.} The stream proceeds in \emph{dates}, and each
date is divided into $L$ \emph{slices}, one for each part of every seller.
Each element carries a \emph{guess} of random keys that are disclosed after
its slice or its date, and only an element whose
guess is correct covers the features of the matched buyer. A sale presents
one element for every possible guess, each replaced by a worthless dummy
with a small probability $\eta$. If an algorithm with $\mathsf s$ bits of memory
outputs an element from a slice of the stream, that element must have been
present in every presentation pattern that leads to the same memory state.
Counting states shows that the algorithm can be certain of only $O(\mathsf s/\eta)$
elements per slice, and each of them guesses correctly with probability
at most $2/T_0$, where $T_0$ is the number of possible keys. With
$\mathsf s=k\polylog k$ and $T_0=\exp(\Theta(\log^3\log k))$, the correct guesses
in the output are worth $o(\OPT)$ (Lemma~\ref{lem:information}).

\paragraph{Where a wrong element lands.} Most of the construction serves to
control the value of elements with wrong guesses. Such an element,
presented at a sale of seller $x$ at date $t$ and price $w$, covers features
of a buyer $y$ of height $w$ with two properties. First, the history of $y$
before date $t$ is that of a buyer whose designated offer is at date $t$,
so $y$ makes an offer at date $t$. Second, after date $t$ the walk of $y$
\emph{is} the walk of $x$, while the auxiliary draws that decide the later
offers of $y$ are fresh. To implement this, every agent reads its walk
from a long random string, through a set of positions selected by the
keys. The pairing of $x$ with $y$ changes the string of $y$ only on the
positions selected by the guessed key, and these overlap the positions
selected by the actual key in too few places to change what $y$ reads; so
under the actual keys, $y$ reads the walk of $x$
(Sections~\ref{sec:meetings} and~\ref{sec:wrong}). We say that the element
\emph{loads} $y$. If a buyer is loaded by $n$ wrong elements in total, it
is covered to a fraction of at most about $1-e^{-n/L}$: as with random
darts, each element hits it independently with probability about $1/L$.
This comes from a random marking of the tree of possible guesses
(Lemma~\ref{lem:marks}).

\paragraph{The charging argument.} For every $B\in(0,1]$, the function
$1-e^{-z}$ lies below its tangent $I(B)+Bz$ at $z=-\log B$, where
$I(B)=1-B+B\log B$ (Lemma~\ref{lem:majorant}). Choose such a line for
every buyer, with a slope $B$ that depends on the buyer's whole life.
Summing over buyers, the value of an output $A$ satisfies
\[
  f(A)\ \lesssim\ \sum_{\text{buyers }y}w_y\,I(B_y)\ +\ \sum_{e\in A}\frac{w_e}{L}\,B(\text{buyer loaded by }e).
\]
Here $w_y$ is the height of $y$, and an element $e$ at a sale at price
$w_e$ contributes $w_e/L$ because it reaches the features of its buyer
only through one of the $L$ slices. The first sum does not depend on the
algorithm. In the second, each seller has only $L$ parts, but an algorithm
may choose the sales from which it takes elements in hindsight, knowing
the seller's whole future. The second sum is comparable to $\OPT$ for
every output if the expected slope of the buyer loaded at a sale is
proportional to the price that the seller \emph{will} reach after the
sale, whichever sale the element comes from. The resulting bound on $f(A)$
then holds simultaneously for all outputs, which is why the algorithm's
knowledge of the set system does not help it.

\paragraph{Slopes from good offers.} The \emph{rise} at a time is the
number of levels by which the walk will still climb above its current
level. Fix an integer \emph{cutoff} $D\ge2$, and call an offer
\emph{good} if its rise is less than $D$. We take $B=\gamma^{-G}$, where
$G$ is the number of good offers of the buyer. Our rule for offers
ensures that, conditioned on the entire walk, the first offer of a buyer
satisfies
\[
  \E[B\mid\text{walk}]=r\gamma^{H}\qquad\text{if }H\le D,\qquad r=\gamma^{-D},
\]
where $H$ is the rise of the first offer (Lemma~\ref{lem:discount}). Thus a buyer that is loaded at its
first offer, at a sale of price $w$, has expected slope $r\gamma^H$, while
the seller will reach the price $w\gamma^H$. The buyer loaded by a wrong
element is at its designated offer, which may be preceded by earlier
offers, and its earlier good offers lower its slope further. Taking this
into account, the expected slope of a loaded buyer is at most
$cr\gamma^H$, for an explicit constant $c\le1$ (Lemma~\ref{lem:cost}).
So an element at a sale of price $w$ costs at most $cr/L$ times the
maximum price of its seller, and the second sum is at most about $cr\OPT$.

\paragraph{Offers on returns.} Write $V_j=1-r\gamma^j$ for $j\le D$ and
$V_j=0$ for $j\ge D$; the goal is $\E[1-B\mid\text{walk}]=V_H$. A good offer
multiplies $B$ by $1/\gamma$, so if $B'$ is the discount counted from the
next offer on, $1-B=(1-\gamma^{-1})+\gamma^{-1}(1-B')$. Since
$V_j=(1-\gamma^{-1})+\gamma^{-1}V_{j+1}$ for $j<D$, the goal at the first
offer follows from the goal at the next offer, provided that the next
offer is made with a probability and at a time for which the conditional
mean of its benefit $V$ is exactly $V_{H+1}$, whatever the future. The
next offer is made at a \emph{return}, a time at which the walk is one
level below the level of the current offer. At the first return, the rise
of the walk from then on is $H+1$ if the walk later climbs above its
previous maximum, and smaller otherwise. The rule therefore makes the
next offer at the first return only with the probability that would be
correct if no further return followed, and saves the rest of the
probability for later returns. At each return it computes the deficit
between the benefit that would be correct if this return were the last
one and the benefit supplied by the earlier returns, and fills the
deficit; a new peak lowers the target and the earlier contributions
alike, so the deficit is never negative. At the last return the identity
holds for the entire future, although the buyer never learns which
return is the last (Lemma~\ref{lem:returns} and
Figure~\ref{fig:returns}).

\paragraph{The constant.} The expected intercept of a buyer is
$\E[I(B)]$ per unit of height, and the total height of the buyers is
about $\OPT$; the charges contribute about $cr\OPT$. Hence every output
has value at most about $U_{\gamma,D}\OPT$, where
$U_{\gamma,D}=\E[I(B)]+cr$. Both terms have closed forms
(Lemma~\ref{lem:cost}). Let $\alpha_\star>0$ be the solution of
$e^{\alpha_\star}=2+\alpha_\star$, so that $\rhostar=e^{-\alpha_\star}$. As
$\gamma\to1$ with $D\log\gamma\to\alpha_\star$, the intercept tends to
$\rhostar/(1+\alpha_\star)$ and the charge to
$\alpha_\star\rhostar/(1+\alpha_\star)$, so $U_{\gamma,D}\to\rhostar$
(Lemma~\ref{lem:limit}).

\begin{table}[t]
\centering\small
\renewcommand{\arraystretch}{1.12}
\begin{tabular}{@{}>{\raggedright\arraybackslash}p{3.3cm}>{\raggedright\arraybackslash}p{9.4cm}l@{}}
\toprule
term & meaning & where\\
\midrule
seller, sale, terminal sale & owner of matroid parts; a new maximum of its price; the last one & \S\ref{sec:agents}\\
buyer, height & owner of features; the price at which it is matched & \S\ref{sec:agents}\\
rise & number of levels by which the walk will still climb & \S\ref{sec:walk}\\
offer, return & a date at which a buyer can be loaded; a date one level below the previous offer & \S\ref{sec:returns}\\
good offer, discount & an offer with rise below the cutoff $D$; $\gamma^{-(\text{number of good offers})}$ & \S\ref{sec:returns}\\
designated offer & the last offer of a buyer, matched with a terminal sale & \S\ref{sec:finite}, \S\ref{sec:agents}\\
date, slice, key, guess & time step; part of a date; random value disclosed later; an element's prediction of keys & \S\ref{sec:nests}, \S\ref{sec:stream}\\
load, target & an element with a wrong guess covers features of a buyer; that buyer & \S\ref{sec:meetings}, \S\ref{sec:wrong}\\
meeting, replica & a date and price level at which sellers and buyers are paired; a random choice of all pairings & \S\ref{sec:meetings}\\
nest, address & sets of sites selected by keys; the random string an agent reads & \S\ref{sec:nests}\\
harmonic marking & the random marking of a tree of guesses that hides features & \S\ref{sec:marks}\\
\bottomrule
\end{tabular}
\caption{Terms used in the single-pass construction.}\label{tab:glossary}
\end{table}

\subsection{Structure of the proof}\label{sec:overview-proof}

The proof has two parts. The first part, Section~\ref{sec:process},
studies a single buyer. For a rational $\gamma>1$ and an integer $D\ge2$
it defines the rule for offers, the discount $B$ of a buyer, the
probability $d$ that an offer is the last one, and the constants
$r=\gamma^{-D}$ and $c=d/(1-(1-d)/\gamma)$, and it sets
\[
  U_{\gamma,D}=\E[I(B)]+cr,\qquad I(B)=1-B+B\log B
\]
(equation~\eqref{eq:U}). Lemma~\ref{lem:limit} shows that $U_{\gamma,D}$
tends to $\rhostar$. The second part turns the rule into hard instances.

\begin{theorem}\label{thm:returns-to-bound}
Let $\gamma>1$ be rational, let $D\ge2$ be an integer, and let
$g>U_{\gamma,D}$. Then the conclusion of Theorem~\ref{thm:onepass}, as
stated below, holds for $g$.
\end{theorem}

\begin{restated}{thm:onepass}
Let $g>\rhostar$ and $c_1\ge0$ be constants, and consider any randomized
single-pass algorithm whose memory consists of $O(k\log^{c_1}n)$ words of
$O(\log n)$ bits when the rank is $k$ and the stream has $n$ elements. For
infinitely many $k$ there is a stream of $n=k^{1+o(1)}$ elements, a
partition matroid of rank $k$ whose parts all have capacity one, and an
unweighted coverage function $f$ on $O_g(k\log k)$ features, on which the
algorithm outputs an independent set $S$ of elements of the stream with
\[
  \E[f(S)]<g\,\OPT ,
\]
where $\OPT>0$ is the largest value of an independent set of elements of
the stream. In particular, $f$ is normalized, monotone, and submodular,
with integer values. This holds even if the algorithm has unbounded
computation and knows in advance the catalogue: all elements that may
occur, their parts, and the value of $f$ on every set of them. Hence it
holds for algorithms that make any number of value and independence
queries.
\end{restated}

\begin{proof}
By Lemma~\ref{lem:limit} there are a rational $\gamma>1$ and an integer
$D\ge2$ with $U_{\gamma,D}<g$. Apply Theorem~\ref{thm:returns-to-bound}.
\end{proof}

The rest of the proof is organized as follows.
\begin{itemize}
  \item Section~\ref{sec:process} defines the price walk and the rule by
  which a buyer makes offers on returns, and proves the identity behind it
  (Lemma~\ref{lem:returns}). It derives the conditional mean of the
  discount (Lemma~\ref{lem:discount}), computes the expected slope of a
  buyer whose future after an offer is imposed by a seller and the
  expected intercept (Lemma~\ref{lem:cost}), takes the limit
  (Lemma~\ref{lem:limit}), and truncates the life of a buyer to finitely
  many steps (Lemma~\ref{lem:finite}).
  \item Section~\ref{sec:marks} proves that a harmonic marking of a tree of
  guesses makes wrong elements behave like independent darts
  (Lemma~\ref{lem:marks}).
  \item Section~\ref{sec:instance} constructs the random stream, the
  partition matroid, and the coverage function.
  \item Section~\ref{sec:analysis} proves Theorem~\ref{thm:returns-to-bound}.
  It shows that the optimum is large (Lemma~\ref{lem:comparator}) and that
  correct guesses are worth little (Lemma~\ref{lem:information}). It then
  shows that a wrong element loads a buyer whose history before the sale
  is that of a designated buyer and whose walk after the sale is the
  seller's (Lemma~\ref{lem:target}), so that its expected discount is the
  quantity computed in Section~\ref{sec:process}
  (Lemma~\ref{lem:charge}). Combining this with the coverage bound for a
  buyer (Lemma~\ref{lem:buyer}) bounds the value of every output
  (Lemma~\ref{lem:total}); the proof ends by choosing the parameters and
  replacing the weighted coverage function by an unweighted one.
\end{itemize}

\section{Offers on returns}\label{sec:process}

This section studies a single buyer in isolation: its price walk, the rule
by which it makes offers, and the slope that the charging argument assigns
to it. Nothing here refers to streams or algorithms;
Sections~\ref{sec:instance} and~\ref{sec:analysis} make the connection.
Section~\ref{sec:walk} collects facts about the walk.
Section~\ref{sec:returns} gives the rule by which a buyer makes its offers
and proves the identity for which it is designed
(Lemma~\ref{lem:returns}); Section~\ref{sec:discount} deduces the
conditional mean of the discount of a buyer (Lemma~\ref{lem:discount}).
Section~\ref{sec:charge} computes the expected slope of a buyer whose
future after one of its offers is imposed from outside
(Lemma~\ref{lem:cost}), and the limit of the resulting bound
(Lemma~\ref{lem:limit}). Section~\ref{sec:finite} truncates the life of
a buyer to finitely many steps, as the instance requires
(Lemma~\ref{lem:finite}).

Throughout this section we fix a rational number $\gamma>1$ and an
integer $D\ge2$, the \emph{cutoff}, and put
\begin{equation}\label{eq:V}
  \sigma=1-\gamma^{-1},\qquad r=\gamma^{-D},\qquad
  V_j=\bigl(1-r\gamma^j\bigr)_+\quad(j=0,1,2,\dots).
\end{equation}
Thus $V_0=1-r$, the sequence $(V_j)$ is nonincreasing, and $V_j=0$ for
$j\ge D$. We call $V_j$ the \emph{benefit at rise $j$}; the rule of
Section~\ref{sec:returns} is built so that the expected value of $1-B$,
for the discount $B$ of a buyer, is the benefit at the rise of its walk.

\subsection{The price walk}\label{sec:walk}

The \emph{walk} is the Markov chain $(X_t)_{t\ge0}$ on the integers with
$X_0=0$ whose steps $X_{t+1}-X_t$ are independent and equal to $+1$ with
probability $1/(1+\gamma)$ and to $-1$ otherwise. We call $X_t$ the
\emph{level} and $\gamma^{X_t}$ the \emph{price} at time $t$; the step at
time $t$ is $X_{t+1}-X_t$. Since
$\E[\gamma^{X_{t+1}-X_t}]=\gamma\cdot\frac1{1+\gamma}+\gamma^{-1}\cdot\frac\gamma{1+\gamma}=1$,
the price is a martingale, and since the steps have negative mean,
$X_t\to-\infty$ almost surely. For integers $j\ge0$ and $a\ge1$, the price
stopped at the first visit to $\{j,-a\}$ is a bounded martingale, so the
walk visits $j$ before $-a$ with probability
$(1-\gamma^{-a})/(\gamma^j-\gamma^{-a})$. Letting $a\to\infty$,
\begin{equation}\label{eq:hit}
  \Pr\Bigl[\sup_{t\ge0}X_t\ge j\Bigr]=\gamma^{-j}\qquad(j\ge0).
\end{equation}

The \emph{rise} at time $t$ is $H_t=\max_{s\ge t}(X_s-X_t)$, the number of
levels by which the walk will still climb above its current level; we
write $H=H_0$. By the Markov property $H_t$ is independent of
$X_0,\dots,X_t$, and by~\eqref{eq:hit} it satisfies
$\Pr[H_t=j]=\sigma\gamma^{-j}$ for $j\ge0$. In particular the expected
benefit at the rise is
\begin{equation}\label{eq:Vbar}
  \bar V:=\E[V_H]=\sum_{j<D}\sigma\gamma^{-j}\bigl(1-r\gamma^j\bigr)=1-r-D\sigma r,
\end{equation}
and $\bar V\ge\sigma V_0>0$.

A \emph{record} is a time $t$ with $X_t>X_s$ for all $s<t$; time $0$ is a
record, and the record at level $j\ge0$, if it exists, is the first visit
to $j$. Given a horizon $N$, the \emph{terminal record} is the first time
$t\le N$ at which $X_t=\max_{s\le N}X_s$.

We call the law of the walk defined here, with independent steps, the
\emph{ordinary} law of the steps.

\paragraph{Auxiliary draws.} We attach to every time $t$ an
\emph{auxiliary draw} $\xi_t$, uniform on $[0,1)$, independent of the walk
and of the other draws. The \emph{strict past} at time $t$ consists of the
steps and the draws at times before $t$; it determines $X_0,\dots,X_t$ but
not the step at time $t$. A random time $\tau$ is \emph{admissible} if
the event $\{\tau=t\}$ is determined by the strict past at $t$ for every
$t$. By the strong Markov property, conditioned on $\{\tau=t\}$ and on the
strict past at $t$, the steps and draws at times $t,t+1,\dots$ are
independent with their original laws.

\subsection{The rule}\label{sec:returns}

A buyer makes its first offer at time $0$. After each offer it may make
another one, at a time chosen by a rule that is restarted at the time and
level of the current offer and that we now describe. An offer at time $t$
is \emph{good} if $H_t<D$, that is, if the price never rises later by a
factor $\gamma^D$ or more above its price at the offer. Let $G$ be the
number of good offers, and call
\[
  B=\gamma^{-G}
\]
the \emph{discount} of the buyer ($B=0$ if $G=\infty$; we show below
that $G<\infty$ almost surely). Whether an offer
is good depends on the future, while the decision to make an offer must
depend only on the strict past. Writing $X$ for the entire trajectory $(X_t)_{t\ge0}$, we aim at the
identity $\E[1-B\mid X]=V_H$, which says that $B$ has conditional mean $r\gamma^H$
whenever $H\le D$: the discount scales with the factor $\gamma^H$ by which
the price will still rise, which is what the charging argument needs
(Section~\ref{sec:overview-informal}).

The definition~\eqref{eq:V} gives the recursion
\begin{equation}\label{eq:recursion}
  V_j=\sigma+\gamma^{-1}V_{j+1}\qquad(0\le j<D),
\end{equation}
since $1-r\gamma^{j+1}\ge0$ for $j<D$. On the other hand, if the offer at
time $0$ is good and $B'$ denotes the discount counted from the next offer
on ($B'=1$ if there is none), then $1-B=\sigma+\gamma^{-1}(1-B')$. The
target identity at time $0$ therefore follows from the same identity at
the next offer, provided that the benefit of the next offer, counted as
$0$ if there is no next offer, has conditional mean $V_{H+1}$. The next
lemma constructs a rule with this property; we explain the idea after its
proof.

\begin{lemma}[Offers on returns]\label{lem:returns}
There is an admissible time $\tau\in\{1,2,\dots\}\cup\{\infty\}$ for the
next offer such that, for every trajectory of the walk with
$X_t\to-\infty$,
\begin{equation}\label{eq:release}
  \E\bigl[\ind_{\{\tau<\infty\}}V_{H_\tau}\bigm|X\bigr]=V_{H+1},
\end{equation}
the expectation being over the auxiliary draws. If $\tau<\infty$, then
$X_\tau=-1$ and $\max_{s\le\tau}X_s\le D-2$. For every $N$, the
probabilities used by the rule at times at most $N$ form a finite set of
rational numbers.
\end{lemma}

\begin{proof}
Fix a trajectory with $X_t\to-\infty$. Since the walk starts at $0$ and
moves by one level at a time, it visits $-1$, and it does so finitely
often. Let $s_1<s_2<\dots<s_R$ be the times at which $X_{s_i}=-1$; we
call them the \emph{returns}. For $\ell\le i$ define the peaks, measured
from level $-1$,
\[
  h_i=1+\max_{0\le t\le s_i}X_t,\qquad
  h_{\ell i}=1+\max_{s_\ell\le t\le s_i}X_t ,
\]
so that $h_{ii}=0$ and $h_{\ell i}\le h_i$. Define numbers $u_i$
recursively by
\begin{equation}\label{eq:fractions}
  u_i=\frac1{V_0}\Bigl(V_{h_i}-\sum_{\ell<i}u_\ell V_{h_{\ell i}}\Bigr),
  \qquad\text{that is,}\qquad
  \sum_{\ell\le i}u_\ell V_{h_{\ell i}}=V_{h_i}.
\end{equation}
The number $u_i$ will be the probability that the next offer is made at
$s_i$; it depends only on the walk up to time $s_i$.

We show by induction on $i$ that $u_i\ge0$ and $\sum_{\ell\le i}u_\ell\le1$.
For nonnegativity, $u_1=V_{h_1}/V_0\ge0$. Let $i\ge2$. If $h_i=h_{i-1}$,
then $h_{\ell i}\ge h_{\ell,i-1}$ for $\ell<i$, so
$V_{h_{\ell i}}\le V_{h_{\ell,i-1}}$, and
\[
  \sum_{\ell<i}u_\ell V_{h_{\ell i}}\le\sum_{\ell<i-1}u_\ell V_{h_{\ell,i-1}}+u_{i-1}V_0
  =V_{h_{i-1}}=V_{h_i}
\]
by the identity~\eqref{eq:fractions} at $i-1$, using $h_{i-1,i-1}=0$.
If $h_i>h_{i-1}$, the walk reaches its maximum over $[0,s_i]$ strictly
between $s_{i-1}$ and $s_i$, so $h_{\ell i}=h_i$ for all $\ell<i$ and the
numerator of $u_i$ equals $(1-\sum_{\ell<i}u_\ell)V_{h_i}\ge0$. For the
mass bound, every term of~\eqref{eq:fractions} satisfies
$V_{h_{\ell i}}\ge V_{h_i}$. If $V_{h_i}>0$, the identity gives
$(\sum_{\ell\le i}u_\ell)V_{h_i}\le V_{h_i}$; if $V_{h_i}=0$, the
identity and nonnegativity force $u_i=0$, and the sum does not change.

The rule is as follows. At each return $s_i$, if no offer has been made
since time $0$, make the next offer at $s_i$ if
$\xi_{s_i-1}<u_i/(1-\sum_{\ell<i}u_\ell)$ (with the ratio read as $0$ when
the denominator vanishes, in which case $u_i=0$). If no offer is made at
any return, put $\tau=\infty$. The decision at $s_i$ uses the walk up to
$s_i$ and the draw $\xi_{s_i-1}$, all in the strict past at $s_i$, so $\tau$
is admissible; along the fixed trajectory the next offer is made at $s_i$
with probability exactly $u_i$. An offer at $s_i$ requires $u_i>0$, hence
$V_{h_i}>0$, that is, $h_i<D$; this gives the bound on the maximum.

Consider the last return $s_R$. After it the walk stays at levels below
$-1$, so $h_R=1+\max_{t\ge0}X_t=H+1$, and $h_{\ell R}=1+\max_{t\ge s_\ell}X_t=H_{s_\ell}$
for every $\ell\le R$. Hence~\eqref{eq:fractions} at $i=R$ reads
$\sum_{\ell\le R}u_\ell V_{H_{s_\ell}}=V_{H+1}$, which
is~\eqref{eq:release}. Finally, $\gamma$ is rational, so every $V_j$ and
every $u_i$ is rational, and up to time $N$ there are finitely many
trajectories.
\end{proof}

\begin{figure}[t]
\centering
\begin{tikzpicture}[x=1.05cm,y=0.62cm,font=\small]
 \draw[gray!60] (-0.25,0) -- (8.7,0);
 \draw[gray,dashed] (-0.25,-1) -- (8.7,-1);
 \foreach \y in {-2,-1,0,1} \node[left,gray!80!black] at (-0.3,\y) {$\y$};
 \draw[very thick] (0,0)--(1,-1)--(2,0)--(3,-1)--(4,0)--(5,1)--(6,0)--(7,-1)--(8,-2);
 \draw[thick,dotted] (8,-2)--(8.5,-2.5);
 \foreach \x/\y in {0/0,2/0,4/0,5/1,6/0,8/-2} \fill (\x,\y) circle (1.8pt);
 \foreach \x/\i in {1/1,3/2,7/3} {
   \draw[fill=white] (\x,-1) circle (2.6pt);
   \node[below] at (\x,-1.15) {$s_{\i}$};
 }
 \node[above] at (0,0.1) {offer};
 \node[above] at (5,1.1) {new peak};
\end{tikzpicture}

\medskip
\begin{tabular}{@{}cccccc@{}}
\toprule
return & target $V_{h_i}$ & earlier contribution & deficit & $u_i$ & trial probability\\
\midrule
$s_1$ & $3/4$ & $0$ & $3/4$ & $6/7$ & $6/7$\\
$s_2$ & $3/4$ & $\frac67\cdot\frac34$ & $3/28$ & $6/49$ & $6/7$\\
$s_3$ & $1/2$ & $\frac{48}{49}\cdot\frac12$ & $1/98$ & $4/343$ & $4/7$\\
\bottomrule
\end{tabular}
\caption{The rule of Lemma~\ref{lem:returns} for $\gamma=2$ and $D=3$,
where $(V_0,V_1,V_2,V_3)=(7/8,3/4,1/2,0)$, on a walk that returns to
level $-1$ three times and then stays below it. An offer at $s_i$ has
benefit $V_0$ as seen at $s_i$, so $u_i$ is the deficit divided by $7/8$; the trial
probability is $u_i$ divided by the mass not yet used. At $s_3$ the new
peak has lowered the target, and every earlier contribution now uses the
same benefit $V_2=1/2$. The final identity is
$\frac{48}{49}\cdot\frac12+\frac4{343}\cdot\frac78=\frac12=V_{H+1}$, since
$H=1$.}\label{fig:returns}
\end{figure}

In words: at each return the rule compares the target $V_{h_i}$, which
would be correct if no further return followed, with the benefit that the
earlier returns supply as seen from now, and fills the deficit.
Figure~\ref{fig:returns} works out an example, and
Section~\ref{sec:overview-informal} explains why offering at the first
return alone does not suffice.

\subsection{The discount}\label{sec:discount}

After every offer the buyer applies the rule of Lemma~\ref{lem:returns}
afresh: after an offer at time $t$ it uses the walk $X_{t+s}-X_t$ and the
draws $\xi_{t+s}$, $s\ge0$. Since the rule uses only draws at times at least
$t$ after an offer at $t$, and offers are made at admissible times, the
strong Markov property shows that, conditioned on an offer at $t$ and on
the strict past at $t$, the process after $t$ is a copy of the process
started at time $0$. Let $p=\Pr[\tau<\infty]$ be the probability that an
offer is followed by another, and $d=1-p$. Conditioning on the time of the
next offer gives $\E[\ind_{\{\tau<\infty\}}V_{H_\tau}]=p\bar V$, while
by~\eqref{eq:release}, $\Pr[H=j]=\sigma\gamma^{-j}$ and $V_D=0$,
\[
  \E\bigl[\ind_{\{\tau<\infty\}}V_{H_\tau}\bigr]=\E[V_{H+1}]
  =\sum_{j\ge0}\sigma\gamma^{-j}V_{j+1}=\gamma\bigl(\bar V-\sigma V_0\bigr).
\]
Solving for $d$ with~\eqref{eq:Vbar} and $\gamma\sigma=\gamma-1$ gives
\begin{equation}\label{eq:p}
  d=1-p=\frac{(\gamma-1)D\sigma r}{\bar V}.
\end{equation}
Both $p$ and $d$ are positive: $d$ by~\eqref{eq:p}, and $p$ because
$\E[V_{H+1}]\ge\sigma V_1>0$ when $D\ge2$. The buyer makes at least $a+1$
offers with probability $p^a$, so it makes finitely many offers almost
surely, and the expected number of offers is $1/d$.

\begin{lemma}\label{lem:discount}
\begin{enumerate}
  \item[(a)] For every trajectory of the walk with $X_t\to-\infty$, the
  expectation of $1-B$ over the auxiliary draws is $V_H$.
  \item[(b)] If an offer at time $t$ is preceded by exactly $a$ offers
  and $H_t=j$, then exactly $\bigl(a-(j-D)_+\bigr)_+$ of the preceding
  offers are good.
\end{enumerate}
\end{lemma}

\begin{proof}
(b) Let $t<t'$ be consecutive offers. By Lemma~\ref{lem:returns},
$X_{t'}=X_t-1$ and the walk stays at most $D-2$ levels above $X_t$
between $t$ and $t'$, so
\[
  H_t=\max\{\mathsf m,\ H_{t'}-1\},\qquad \mathsf m=\max_{t\le s\le t'}(X_s-X_t)\le D-2.
\]
If $H_{t'}\ge D$, then $H_t=H_{t'}-1$; if $H_{t'}\le D$, then
$H_t\le D-1$ and the offer at $t$ is good. Going backwards from an offer
with rise $j>D$, the rises of the preceding offers are therefore
$j-1,j-2,\dots$ as long as they are at least $D-1$: the $j-D$ nearest
predecessors (or all of them, if there are fewer) have rises in
$\{D,\dots,j-1\}$ and are bad, and the offer before them has rise $D-1$
and is good, as are all earlier ones. If $j\le D$, all predecessors are
good. This proves~(b). In particular, every offer after a bad offer is
bad.

(a) Fix the trajectory. For $N\ge0$ let $G_N$ be the number of good offers
among the first $N$ offers (all of them if there are fewer). We show by
induction on $N$ that the expectation of $1-\gamma^{-G_N}$ over the draws
differs from $V_H$ by at most $\gamma^{-N}$, simultaneously for all
trajectories tending to $-\infty$. For $N=0$ this holds since $0\le V_H\le1$.
Let $N\ge1$. If the offer at time $0$ is bad, then all offers are bad and
$H\ge D$, so both quantities vanish. If it is good, then $H<D$ and
$1-\gamma^{-G_N}=\sigma+\gamma^{-1}(1-\gamma^{-G'_{N-1}})$, where
$G'_{N-1}$ counts good offers among the first $N-1$ offers from the next
one on ($G'_{N-1}=0$ if there is none). Conditioned on $\tau=s<\infty$, the
draws used after $s$ are independent of those before, so by the induction
hypothesis applied to the trajectory $(X_{s+t}-X_s)_{t\ge0}$ the
conditional expectation of $1-\gamma^{-G'_{N-1}}$ is within
$\gamma^{-(N-1)}$ of $V_{H_s}$. Averaging over $\tau$
with~\eqref{eq:release} and applying~\eqref{eq:recursion}, the expectation
of $1-\gamma^{-G_N}$ is within $\gamma^{-N}$ of
$\sigma+\gamma^{-1}V_{H+1}=V_H$. As $N\to\infty$, $\gamma^{-G_N}$ decreases
to $\gamma^{-G}=B$ for every outcome of the draws, so bounded convergence
proves~(a).
\end{proof}

\subsection{The slope at an offer}\label{sec:charge}

The charging argument bounds the coverage of a buyer by a line, using
the following elementary inequality.

\begin{lemma}\label{lem:majorant}
For $0<B\le1$ put $I(B)=1-B+B\log B$. Then $0\le I(B)<1$, and for all
$z\ge0$,
\[
  1-e^{-z}\le I(B)+Bz .
\]
\end{lemma}

\begin{proof}
The right side is the tangent of the concave function $1-e^{-z}$ at
$z=-\log B$. The function $I$ is decreasing on $(0,1]$, since
$I'(B)=\log B$, with $I(1)=0$ and $I(B)\to1$ as $B\to0$.
\end{proof}

We apply Lemma~\ref{lem:majorant} to each buyer with $B$ equal to its
discount. In the instance, an element can cover features of a buyer only
at one of its offers, and the buyer then behaves as follows
(Lemma~\ref{lem:target}): its life up to the offer is that of a buyer
whose \emph{last} offer is at that time, while from the offer on its walk
is the walk of a seller, which the algorithm may have chosen knowing its
future. We therefore compute the expected discount of a buyer with an
imposed future.

Let $y=(y_0,y_1,\dots)\in\{-1,1\}^{\N}$ be a sequence of steps whose
partial sums tend to $-\infty$, and let
$H(y)=\max_{n\ge0}\sum_{i<n}y_i$. For $t\ge0$ consider the following
experiment: the steps at times before $t$ are drawn from their ordinary
law, the step at time $s\ge t$ is $y_{s-t}$, and all auxiliary draws are
independent and uniform. Let $O_t$ be the event that the buyer makes an
offer at time $t$; it is determined by the strict past at $t$, so it has
the same probability as in the ordinary process. Let $\mu_t(y)$ be the
expectation of $\ind_{O_t}B$ in this experiment, and put
\[
  \Lambda(y)=d\sum_{t\ge0}\mu_t(y).
\]
Given an offer at $t$ and the strict past, the offer is the last one with
probability $d$, which does not depend on the strict past. Hence
$d\Pr[O_t]$ is the probability that the last offer is at time $t$, and
conditioning on this event does not change the law of the strict past at
$t$. So $\Lambda(y)$ is the expected discount of a buyer whose life
before its last offer is drawn from the ordinary law, and whose steps from
that offer on are replaced by $y$, with fresh draws. (With the steps $y$,
that offer need not be the last one; later offers are counted in $B$.) The series
converges, since $\mu_t(y)\le\Pr[O_t]$ and $\sum_t\Pr[O_t]=1/d$.

\begin{lemma}\label{lem:cost}
Put $c=d/(1-p/\gamma)$. Then $0<c\le1$, and the following hold.
\begin{enumerate}
  \item[(a)] For every $y$ as above, with $j=H(y)$,
  \begin{equation}\label{eq:slope}
    \Lambda(y)=\bigl(1-V_j\bigr)\bigl[1-(1-c)p^{(j-D)_+}\bigr]\le cr\gamma^{j}.
  \end{equation}
  \item[(b)] The expected intercept of a buyer is
  \begin{equation}\label{eq:intercept}
    \E[I(B)]=\bar V-\frac{D\sigma r\log\gamma}{1-p/\gamma}.
  \end{equation}
\end{enumerate}
\end{lemma}

\begin{proof}
From $1-c=p(\gamma-1)/(\gamma-p)$ we get $0\le1-c<1$.

(a) Fix $t$ and condition on an offer at $t$ preceded by exactly $a$
offers, and on the strict past at $t$. The rise at $t$ is $H(y)=j$, so by
Lemma~\ref{lem:discount}(b) exactly $(a-q)_+$ of the earlier offers are
good, where $q=(j-D)_+$. The offers from time $t$ on are made by the rule
applied to the steps $y$ and to fresh draws, and their good offers are
determined by $y$ and these draws; by Lemma~\ref{lem:discount}(a) the
discount counted from $t$ on has expectation $1-V_j$. Hence the
conditional expectation of $B$ is $\gamma^{-(a-q)_+}(1-V_j)$. The event of
an offer at $t$ with $a$ predecessors is determined by the strict past,
whose law is the ordinary one, and summing its probability over $t$ gives
the probability $p^a$ of at least $a+1$ offers. Therefore
\[
  \Lambda(y)=(1-V_j)\sum_{a\ge0}dp^a\gamma^{-(a-q)_+}
  =(1-V_j)\Bigl[1-p^q+\frac{dp^q}{1-p/\gamma}\Bigr]
  =(1-V_j)\bigl[1-(1-c)p^q\bigr].
\]
If $j\le D$, then $q=0$ and $1-V_j=r\gamma^j$, so $\Lambda(y)=cr\gamma^j$.
If $j=D+q$ with $q\ge1$, then $1-V_j=1$ and $r\gamma^j=\gamma^q$, and we
must show that $\gamma^{-q}[1-(1-c)p^q]\le c$. Equality holds at $q=0$,
and the left side is nonincreasing in $q$, because the inequality
$1-(1-c)p^{q+1}\le\gamma[1-(1-c)p^q]$ is equivalent to
$(1-c)(\gamma-p)p^q\le\gamma-1$, and $(1-c)(\gamma-p)p^q=(\gamma-1)p^{q+1}$.

(b) By Lemma~\ref{lem:discount}(a) and~\eqref{eq:Vbar}, $\E[1-B]=\bar V$.
Since $B\log B=-(\log\gamma)\,GB$, it remains to compute $\E[GB]$, which we
do by charging $B$ to each good offer. If an offer preceded by $a$ offers
is good, all its predecessors are good (Lemma~\ref{lem:discount}(b)), so
$B$ is $\gamma^{-a}$ times the discount counted from this offer on. Given
the strict past at such an offer, the future is fresh, and by
Lemma~\ref{lem:discount}(a) the expectation of $\ind_{\{H_t<D\}}$ times
the discount counted from $t$ on is
$\E[\ind_{\{H<D\}}(1-V_H)]=\sum_{j<D}\sigma\gamma^{-j}r\gamma^j=D\sigma r$.
Summing over $a$ with weights $p^a$,
$\E[GB]=\sum_{a\ge0}p^a\gamma^{-a}D\sigma r=D\sigma r/(1-p/\gamma)$.
\end{proof}

Lemma~\ref{lem:cost} shows that the expected discount of a buyer with an
imposed future is at most $cr$ times the factor $\gamma^{H(y)}$ by which the
imposed walk will still rise. This leads to the quantity
\begin{equation}\label{eq:U}
  U_{\gamma,D}=\E[I(B)]+cr
  =\bar V+r\,\frac{d-D\sigma\log\gamma}{1-p/\gamma},
\end{equation}
where the second expression follows from~\eqref{eq:intercept} and the
definition of $c$. Recall that $\rhostar=\max_{\alpha\ge0}(1-e^{-\alpha})/(1+\alpha)$.
The derivative of $(1-e^{-\alpha})/(1+\alpha)$ has the sign of
$e^{-\alpha}(2+\alpha)-1$, which is decreasing in $\alpha$ and changes sign
once. So the maximum is attained at the unique $\alpha_\star>0$ with
$e^{\alpha_\star}=2+\alpha_\star$, and $\rhostar=1/(2+\alpha_\star)=e^{-\alpha_\star}$.

\begin{lemma}\label{lem:limit}
As $\gamma\downarrow1$ and $D\to\infty$ with $D\log\gamma\to\alpha_\star$,
\[
  \E[I(B)]\to\frac{\rhostar}{1+\alpha_\star},\qquad
  cr\to\frac{\alpha_\star\rhostar}{1+\alpha_\star},\qquad
  U_{\gamma,D}\to\rhostar .
\]
In particular, for every $g>\rhostar$ there are a rational $\gamma>1$ and
an integer $D\ge2$ with $U_{\gamma,D}<g$.
\end{lemma}

\begin{proof}
In this limit $r=e^{-D\log\gamma}\to e^{-\alpha_\star}=\rhostar$, and both
$D\sigma$ and $D(\gamma-1)$ tend to $\alpha_\star$, since $\sigma$ and
$\gamma-1$ are $(1+o(1))\log\gamma$. By~\eqref{eq:Vbar},
$\bar V\to1-(1+\alpha_\star)e^{-\alpha_\star}=1-\frac{1+\alpha_\star}{2+\alpha_\star}=\rhostar$.
By~\eqref{eq:p}, $d/\sigma=(\gamma-1)Dr/\bar V\to\alpha_\star$, and hence
$(1-p/\gamma)/\sigma=1+d/(\gamma\sigma)\to1+\alpha_\star$. Writing
\[
  \E[I(B)]=\bar V-(D\log\gamma)\,r\,\frac{\sigma}{1-p/\gamma},\qquad
  cr=r\,\frac{d/\sigma}{(1-p/\gamma)/\sigma},
\]
we obtain the first two limits, and their sum is $\rhostar$. For the last
claim take $\gamma=1+1/n$ and $D=\lceil\alpha_\star/\log\gamma\rceil$ for
a large integer $n$.
\end{proof}

\subsection{A finite horizon}\label{sec:finite}

In the instance, a buyer lives for a fixed number $N_{\rm b}$ of steps: it
makes the offers of the process at times $0,\dots,N_{\rm b}$, and the last
of them is its \emph{designated} offer. We define the truncated
quantities accordingly. Let $H^\circ_t=\max_{t\le s\le N_{\rm b}}(X_s-X_t)$, let
$G^\circ$ be the number of offers at times $t\le N_{\rm b}$ with
$H^\circ_t<D$, and let $B^\circ=\gamma^{-G^\circ}$ be the
\emph{truncated discount}. Let $d_i=\Pr[\tau>i]$, so that $d_0=1$ and
$d_i\downarrow d$. Given an offer at time $t\le N_{\rm b}$ and the strict
past at $t$, the offer is designated if the next offer comes after time
$N_{\rm b}$, so
\begin{equation}\label{eq:designation}
  \Pr\bigl[\text{the offer at $t$ is designated}\bigm|\text{strict past at }t\bigr]=\ind_{O_t}\,d_{N_{\rm b}-t},
  \qquad
  \sum_{t=0}^{N_{\rm b}}\Pr[O_t]\,d_{N_{\rm b}-t}=1 ,
\end{equation}
the sum being the probability that some offer is designated. For a
sequence of steps $y$, let $\mu^\circ_t(y)$ be the expectation of
$\ind_{O_t}B^\circ$ in the experiment of Section~\ref{sec:charge}, and put
\[
  \Lambda^\circ(y)=\sum_{t=0}^{N_{\rm b}}d_{N_{\rm b}-t}\,\mu^\circ_t(y),\qquad
  H^\circ(y)=\max_{0\le n\le N_{\rm b}}\sum_{i<n}y_i,\qquad
  \operatorname{err}^\circ(y)=\bigl(\Lambda^\circ(y)-cr\gamma^{H^\circ(y)}\bigr)_+ .
\]
By~\eqref{eq:designation}, $\Lambda^\circ(y)$ is the expected truncated
discount of a buyer whose life before its designated offer is drawn from
the ordinary law and whose steps from that offer on are given by $y$.
These quantities depend only on $y_0,\dots,y_{N_{\rm b}-1}$. (In
$\mu^\circ_t(y)$ only the first $N_{\rm b}-t$ steps of $y$ matter, while
$H^\circ(y)$ looks $N_{\rm b}$ steps ahead; this only weakens the bound
below.) The nonnegative number $\operatorname{err}^\circ(y)$ is the amount by which
$\Lambda^\circ(y)$ exceeds the bound of Lemma~\ref{lem:cost}(a). Let
\[
  I^\circ=\E\bigl[I(B^\circ)\bigr],\qquad
  \epsilon^\circ=\E_y\bigl[\operatorname{err}^\circ(y)\bigr],
\]
where in $\epsilon^\circ$ the steps $y$ are drawn from their ordinary law.

\begin{lemma}\label{lem:finite}
For fixed $\gamma$ and $D$, $I^\circ\to\E[I(B)]$ and $\epsilon^\circ\to0$
as $N_{\rm b}\to\infty$.
\end{lemma}

\begin{proof}
Realize all horizons on one ordinary walk with its draws. The offers at
times up to $N_{\rm b}$ do not depend on $N_{\rm b}$. Almost surely there
are finitely many offers, and the maximum of the walk after each of them
is attained at a finite time; so $B^\circ=B$ for all large $N_{\rm b}$.
Since $I$ is bounded on $(0,1]$, bounded convergence gives the first claim
and $\E|B^\circ-B|\to0$.

Put $\mu^\circ_t=0$ for $t>N_{\rm b}$. For fixed $t$, integrating over
ordinary steps $y$ turns the experiment into the ordinary process, so
$\E_y|\mu^\circ_t(y)-\mu_t(y)|\le\E|B^\circ-B|\to0$; also
$d_{N_{\rm b}-t}\to d$. Moreover $\mu^\circ_t,\mu_t\le\Pr[O_t]$ and
$\sum_t\Pr[O_t]<\infty$. Hence
\[
  \E_y\bigl|\Lambda^\circ(y)-\Lambda(y)\bigr|
  \le\sum_{t\ge0}\E_y\bigl|d_{N_{\rm b}-t}\,\mu^\circ_t(y)-d\,\mu_t(y)\bigr|\longrightarrow0
\]
by dominated convergence over $t$, each term being at most $2\Pr[O_t]$.
By~\eqref{eq:slope}, $\Lambda(y)\le cr\gamma^{H(y)}$, and
$\Lambda(y)\le1$ because $c\le1$. Hence
$\operatorname{err}^\circ(y)\le|\Lambda^\circ(y)-\Lambda(y)|+\ind[H^\circ(y)\ne H(y)]$, and
the probability that $H^\circ(y)\ne H(y)$ tends to $0$.
\end{proof}

\paragraph{Finite alphabets.} For a fixed horizon $N_{\rm b}$ the process
needs only finitely many outcomes per time step. Write $\gamma=a_1/a_2$
with coprime positive integers. A step can be read from a uniform element
of $\mathbb Z_{a_1+a_2}$, going up if the element is less than $a_2$. By
Lemma~\ref{lem:returns}, the trials made by the rule at times up to
$N_{\rm b}$ use finitely many rational probabilities; let $q_{\rm aux}$ be
a common multiple of their denominators. A uniform element $\vartheta$ of
$\mathbb Z_{q_{\rm aux}}$ can then replace the draw: a trial with
probability $\theta$ succeeds if $\vartheta<\theta q_{\rm aux}$. With these
alphabets, the joint law of the steps and of the offers up to time
$N_{\rm b}$, and hence the laws of the designated offer and of $B^\circ$,
are the same as above.

\section{Coverage from harmonic marks}\label{sec:marks}

The hard instance hides the features of a buyer behind a random marking
of the tree of possible slice keys of a date: an element covers the
features only if the node of the tree that it guesses is marked. This
section proves the property of the marking that the analysis uses. Its
consequence is that wrong guesses hit a buyer like independent darts: if
a buyer receives $n$ wrong elements in total, spread over the $L$ slices
of its dates, it remains uncovered with probability about $e^{-n/L}$,
which is the form needed for Lemma~\ref{lem:majorant}.

Fix integers $1\le b<L$; the construction uses only $L$, and $b$ enters only the bound below.
Consider a rooted tree in which every node at depth less than $L$ has
children. A \emph{harmonic marking} of the tree marks nodes top-down: a
node at depth $\ell\in\{1,\dots,L\}$ that has no marked ancestor is marked
with probability $h_\ell=1/(L-\ell+1)$, independently of everything else,
and a node with a marked ancestor is not marked. Since
$\prod_{\ell'\le\ell}(1-h_{\ell'})=(L-\ell)/L$ and $h_L=1$, every path from
the root to depth $L$ carries exactly one mark, at a depth that is
uniform on $\{1,\dots,L\}$; and a fixed node at depth $\ell$ is marked with
probability $\frac{L-\ell+1}{L}\cdot h_\ell=\frac1L$.

\begin{lemma}\label{lem:marks}
Let $\mathcal T_1,\dots,\mathcal T_m$ be trees with independent harmonic
markings, and let $\pi_i$ be a path from the root of $\mathcal T_i$ to depth
$L$. For each $i$ let a finite list of nodes of $\mathcal T_i$ be given,
repetitions allowed, each of which is a child of a node of $\pi_i$, does not lie on $\pi_i$, and has depth at most $L-b$. If $n$ is
the total length of the lists, the probability that no listed node is
marked is at least $\exp\bigl(-(1+1/b)\,n/L\bigr)$.
\end{lemma}

\begin{proof}
Fix $i$ and let $n_{i\ell}$ be the number of listed nodes of $\mathcal T_i$
at depth $\ell$. Condition on the depth $j_i$ of the mark on $\pi_i$,
which depends only on the trials of the nodes of $\pi_i$. A listed node at
depth $\ell>j_i$ has a marked ancestor on $\pi_i$, and is not marked. A
listed node at depth $\ell\le j_i$ has all its ancestors on $\pi_i$ at
depths less than $j_i$, which are unmarked, so it is marked exactly when
its own trial succeeds, with probability $h_\ell$. Distinct listed nodes are
not ancestors of one another and have independent trials, and a node
listed several times only makes the event of missing it more likely than
the product of the corresponding factors. Hence, given $j_1,\dots,j_m$,
the probability that no listed node is marked is at least
\[
  \prod_i\prod_{\ell\le j_i}(1-h_\ell)^{n_{i\ell}}
  =\exp\Bigl(-\sum_i Y_i\Bigr),\qquad
  Y_i=\sum_{\ell\le\min\{j_i,L-b\}}n_{i\ell}\log\frac{L-\ell+1}{L-\ell}.
\]
The function $\exp$ is convex, so by Jensen's inequality the unconditional
probability is at least $\exp(-\sum_i\E[Y_i])$. Since
$\Pr[j_i\ge\ell]=(L-\ell+1)/L$ and $\log(1+x)\le x$, every
$\ell\le L-b$ satisfies
\[
  \Pr[j_i\ge\ell]\,\log\frac{L-\ell+1}{L-\ell}
  \le\frac{L-\ell+1}{L(L-\ell)}=\frac1L\Bigl(1+\frac1{L-\ell}\Bigr)\le\frac{1+1/b}{L},
\]
so $\sum_i\E[Y_i]\le(1+1/b)\,n/L$.
\end{proof}

\section{The hard instance}\label{sec:instance}

Fix a rational $\gamma>1$, an integer $D\ge2$, and a target ratio
$g>U_{\gamma,D}$. This section builds a random stream in which sellers
follow the walk of Section~\ref{sec:walk} and buyers make offers by the
rule of Section~\ref{sec:returns}; Section~\ref{sec:analysis} analyzes it.
The construction has several parameters. All except the last one, $N_0$,
are constants that are chosen in advance and do not grow with the rank;
we list them in the order in which Section~\ref{sec:limits} chooses them:
\begin{itemize}
  \item $\eta,\zeta$: the probability that an element is replaced by a
  dummy, and the sampling accuracy;
  \item $N_{\rm b}$: the number of steps for which a buyer makes offers;
  \item $J$: the number of price levels at which sellers and buyers meet;
  \item $L$: the number of slices of a date (the analysis also uses an
  integer $1\le b<L$, chosen just before $L$);
  \item $N_{\rm s}$: the number of steps for which a seller is observed;
  \item $F$: the number of birth dates;
  \item $N_0$: the number of sites, which drives the rank to infinity.
\end{itemize}
The stream has $P_0=F+N_{\rm s}+N_{\rm b}$ \emph{dates}. Sellers and
buyers meet at the dates $t$ with $t_0<t\le F$, where
$t_0=\max\{N_{\rm s},N_{\rm b}\}$; we assume $F>t_0$.

\subsection{Keys, nests, and addresses}\label{sec:nests}

Every agent, seller or buyer, reads its walk and its auxiliary draws from
a random string, its \emph{address}, through sets of positions selected by
the keys. The construction of this subsection and of
Section~\ref{sec:meetings} has to meet three requirements.
\begin{enumerate}
  \item[(R1)] For every fixed sequence of keys, the readings of the agents
  of a copy are distributed exactly as independent uniform readings, so
  that the masses in the analysis are exact probabilities.
  \item[(R2)] Under any hypothesis about the keys, the agents of a copy
  fall into classes (\emph{cells}) of equal size according to what they
  read, so that a cell of sellers can be mapped bijectively onto a cell of
  buyers.
  \item[(R3)] Changing an address on the positions selected by a wrong value
  of a key does not change what it reads under the actual value.
\end{enumerate}
Copies, readings, and cells are defined below. Plurality readings over
banks of letters give (R1) and (R2), and nests,
whose different branches overlap very little, give (R3). The date keys
determine what agents read. The slice keys play a different role: they
enter only the coverage function, through the markings of
Section~\ref{sec:objective}.

\paragraph{Keys.} Each date $t\in[P_0]$ consists of $L$ consecutive
\emph{slices}. After slice $\ell$ of date $t$ the stream discloses a
\emph{slice key} $\kappa_{t,\ell}$, and after the last slice it discloses a
\emph{date key} $\kappa_t$. All keys are independent and uniform in $[T_0]$,
where $T_0$ is defined below. We let the algorithm learn each key at the
moment it is disclosed, for free; this only strengthens the hardness result.

\paragraph{Nests.} The purpose of the following construction is that two
different values of a key select sets that overlap very little; this is
what will let a seller and a buyer read the same walk under the actual keys
although the buyer was paired with the seller under different keys
(Lemma~\ref{lem:target}). The date keys select a decreasing chain of sets of
\emph{sites}
$[N_0]=\mathsf M_0\supseteq\mathsf M_1\supseteq\dots\supseteq\mathsf M_{P_0}$,
where $\mathsf M_t$ is the branch of $\mathsf M_{t-1}$ indexed by $\kappa_t$
in the following family. For a set $X$ of sites with $|X|\ge2$, let $h$ be
the largest power of two with $h(h-1)\le|X|$, identify a subset of $X$
with $\F_h^*\times\F_h$, and let the \emph{branches} of $X$ be the graphs
$\{(y,q(y)):y\in\F_h^*\}$ of polynomials $q\in\F_h[y]$ of degree less than
$\lfloor\log_2^2h\rfloor$, indexed in a fixed way. Two distinct branches of
$X$ intersect in fewer than $\log_2^2 h\le\log_2^2N_0$ sites, since two
distinct polynomials of degree less than $\lfloor\log_2^2 h\rfloor$ agree on fewer
than $\log_2^2h$ points. Each branch has $h-1\ge\sqrt{|X|}/3$ sites when $|X|\ge 36$, so
every nest $\mathsf M_t$ has at least $N_0^{c}$ sites for a constant
$c=c(P_0)>0$ and all large $N_0$, and the number of branches at every level
is at least $\exp(\Omega(\log^3N_0))$. We let $T_0$ be a common lower bound
on these numbers, with $\log T_0=\Theta(\log^3N_0)$, and use only the first
$T_0$ branches of every set.

\paragraph{Addresses.} Let $\Sigma=\mathbb Z_{q_1}\times\mathbb Z_{q_2}$,
where $q_1=a_1+a_2$ for $\gamma=a_1/a_2$ in lowest terms, and $q_2$ is the
modulus $q_{\rm aux}$ of Section~\ref{sec:finite} for the horizon
$N_{\rm b}$. The first coordinate of a letter is its \emph{walk
coordinate} and the second its \emph{auxiliary coordinate}. Write
$q=|\Sigma|$. A \emph{bank} assigns to each site a letter of $\Sigma$ and a
linear order of $\Sigma$. An \emph{address} is a sequence of $P_0$ banks,
one per date; there are $Q_0=(q\cdot q!)^{N_0P_0}$ addresses, so
$\log Q_0=\Theta(N_0)$. The \emph{reading} of an address at date $t$ is the
plurality letter of its bank at date $t$ over the sites of $\mathsf M_t$,
with ties broken by the order stored at the first site of $\mathsf M_t$
(storing the orders makes the reading commute with translations even when
there are ties). Thus the reading at date $t$ is determined by
$\kappa_1,\dots,\kappa_t$, and is unknown until the end of date $t$. The
\emph{transcript} of an address is its sequence of readings, an element
of $\Sigma^{P_0}$.

Adding a constant $\alpha\in\Sigma$ to all letters of a bank, and
conjugating all its orders by the same translation, is called
\emph{translating} the bank by $\alpha$; it adds $\alpha$ to the
reading. Consequently, for every fixed key sequence the transcript of a
uniformly random address is uniform in $\Sigma^{P_0}$, and every transcript is
the transcript of exactly $Q_0q^{-P_0}$ addresses. The same holds for a
translation applied only to the sites of a set $X$ whenever the nests used
for reading lie inside $X$.

\subsection{Sellers and buyers}\label{sec:agents}

Addresses are organized in \emph{copies}. A copy is a set of $Q_0$
agents, one per address, all of the same kind and with the same birth date.
An agent born at date $\tau_0$ has \emph{age} $t-\tau_0$ at date $t$. It
reads a walk as in Section~\ref{sec:walk} from its transcript: its level
is $0$ at date $\tau_0$, and the walk coordinate of its reading at date
$t\ge\tau_0$ determines its step from date $t$ to date $t+1$ as in
Section~\ref{sec:finite}. The auxiliary coordinate of its reading at date
$t$ serves as its auxiliary draw at age $t-\tau_0$. The level of an agent
at date $t$ is determined by its readings before date $t$, and so is
known after date $t-1$.

\paragraph{Sellers.} For each birth date $\tau_0\in[F]$ there are $C_0$
copies of sellers, for a common integer $C_0$ fixed below. A seller is
observed at ages $0,\dots,N_{\rm s}$; a \emph{sale} is a record of its walk
at one of these ages, at the price $\gamma^j$ of its level $j$. The seller's
\emph{terminal sale} is its terminal record for the horizon $N_{\rm s}$,
provided its level is less than $J$. Each seller owns $L$ parts of the
matroid, one per slice.

\paragraph{Buyers.} For each birth date $\tau_0\in[F]$ and each level
$0\le j<J$ there are $C_0\sigma\gamma^{-j}$ copies of buyers of
\emph{height} $\gamma^j$; we take $C_0=a_1^J$, which makes these numbers
integers. A buyer makes offers at ages $0,\dots,N_{\rm b}$ by the rule of
Section~\ref{sec:returns}, applied to its walk and its auxiliary draws, and
its \emph{designated offer} is the last of them. Its \emph{discount} is
the truncated discount $B^\circ$ of Section~\ref{sec:finite}, computed from
its readings at ages less than $N_{\rm b}$. The height of a buyer does not
enter its walk, its offers, or its discount; it determines only the price
level at which the buyer can be paired with a seller, and the measure of
its features. Every decision to make an offer at a date $t$ uses readings
before $t$ only. For a uniformly random address, the life of a buyer has
exactly the law of Section~\ref{sec:finite}.

\subsection{Meetings and replicas}\label{sec:meetings}

This subsection pairs sellers with buyers. The optimum pairs each
seller's terminal sale with a buyer of the same height whose designated
offer has the same date; the date and the height form a \emph{meeting}.
The construction must also make the paired buyer the one that a wrong
element covers.

A \emph{hypothesis} is a complete sequence of date keys
$\pi=(\pi_1,\dots,\pi_{P_0})$. Under a hypothesis every address has a
transcript, and hence every agent has a walk, sales, offers, and a
designated offer. Partition each copy into \emph{cells}: two agents of a
copy are in the same cell under $\pi$ if their transcripts under $\pi$
coincide. A cell is identified by its \emph{label} (copy, transcript
$\in\Sigma^{P_0}$), and by Section~\ref{sec:nests} every cell has exactly
$Q_0q^{-P_0}$ agents. The set of labels and the cell sizes do not depend
on $\pi$; only the assignment of agents to cells does.

A \emph{meeting} is a pair $(t,j)$ with $t_0<t\le F$ and $0\le j<J$. Its
seller side consists of the seller cells whose transcript gives a terminal
sale at date $t$ at level $j$, and its buyer side consists of the cells of
buyers of height $\gamma^j$ whose transcript gives a designated offer at
date $t$. Both sides are determined by labels alone. A \emph{pairing}
chooses at every meeting a uniformly random matching between the two
sides that saturates the smaller side, independently across meetings.

For a seller $x$ whose terminal sale under a hypothesis $\pi$ is matched,
we define below the buyer $\Phi(x)$ whose features the elements of $x$ for
$\pi$ cover. Under $\pi$, $\Phi(x)$ is a buyer whose designated offer is
at the date of the sale. Under the actual keys, which differ from $\pi$ at
that date for a wrong guess, $\Phi(x)$ reads the walk of $x$ from then on:
the changes made in step~(iii) below touch only the few sites shared by
the two branches selected at that date, and they cannot change a reading
that has a clear plurality (Lemma~\ref{lem:target}).

For a hypothesis $\pi$ and a pairing, consider a seller cell $X$ paired
with a buyer cell $Y$ at meeting $(t,j)$. We define a bijection
$\Phi:X\to Y$, depending on additional independent uniform \emph{shifts}
$\lambda_{t'}\in\mathbb Z_{q_2}$, one for each date $t'\ge t$. Let
$\omega_X,\omega_Y\in\Sigma^{P_0}$ be the two transcripts. Given a seller
address in $X$, transform its banks date by date:
\begin{enumerate}
  \item[(i)] at each date $t'<t$, translate the bank by $\omega_Y(t')-\omega_X(t')$;
  \item[(ii)] at each date $t'\ge t$, translate the bank by
  $(0,\lambda_{t'})$, which leaves the walk coordinates unchanged (so
  that the buyer reads the walk of the seller, while its auxiliary draws
  become fresh);
  \item[(iii)] finally, at each date $t'\ge t$, translate the letters and
  orders at the sites of the branch of $\mathsf M_{t-1}$ selected by $\pi_t$
  (and only there) so that the reading under $\pi$ becomes $\omega_Y(t')$.
\end{enumerate}
Under $\pi$ every nest at a date $t'\ge t$ lies inside the branch selected
by $\pi_t$, so step (iii) is possible and the result lies in $Y$. Steps
(i) and (ii) are the same translations for every address of $X$, and every
address of $X$ reads $\omega_X(t')$ under $\pi$; so after them every
address reads $\omega_X(t')+(0,\lambda_{t'})$ at a date $t'\ge t$, and step
(iii) translates the sites of the branch by the same offset
$\omega_Y(t')-\omega_X(t')-(0,\lambda_{t'})$ for every address of $X$. Each
step is therefore a fixed invertible map, and $\Phi$ is a bijection from
$X$ onto $Y$, the two cells having the same size. Steps (i) and (ii)
depend only on the two labels and the shifts, and step (iii) depends on
$\pi$ only through $\pi_t$. A \emph{replica} $\rho$ consists of a pairing
together with the shifts for every pair of matched labels; since labels
do not depend on the hypothesis, one replica serves all hypotheses at
once. We give replicas the uniform distribution. Averaging over replicas
has two purposes: it makes the coverage function independent of the
keys, so that it can be public, and it makes the buyer covered by a wrong
element a uniformly random buyer with a fresh future
(Lemma~\ref{lem:charge}). In a replica, every seller agent $x$ and
hypothesis $\pi$ under which $x$ has a terminal sale that is matched
therefore have a \emph{target} $\beta_\rho(x,\pi)$, a buyer agent whose
height is the price of the sale.

\subsection{Elements and the stream}\label{sec:stream}

\paragraph{Elements.} Consider a seller $x$, a date $t$ with
$t_0<t\le F$, and a slice $\ell$. For every hypothesis $\pi$ that agrees
with the disclosed keys $\kappa_1,\dots,\kappa_{t-1}$ and under which $x$
has its terminal sale at date $t$, and for every \emph{slice guess}
$\chi=(\chi_1,\dots,\chi_\ell)\in[T_0]^\ell$ with
$\chi_{\ell'}=\kappa_{t,\ell'}$ for $\ell'<\ell$, there is an
\emph{element} $e=(x,t,\ell,\pi,\chi)$ in the part of $x$ for slice $\ell$.
Then $x$ has a sale at $t$ under the actual keys whenever such a $\pi$
exists, because a sale at date $t$ is determined by readings before $t$.
The element's \emph{current guesses} are $\pi_t$ and $\chi_\ell$; it
\emph{guesses correctly} if $\pi_t=\kappa_t$ or $\chi_\ell=\kappa_{t,\ell}$,
and it is \emph{wrong} otherwise. Most elements are wrong. An element
carries a whole hypothesis $\pi$, and not only its current guess, because
the buyer whose features it covers is determined by the cells under $\pi$,
and these depend on all the keys of the hypothesis. An element counts as
guessing correctly if either current guess is correct, because the
analysis of wrong elements needs both: a wrong date key makes the target
read the seller's walk (Lemma~\ref{lem:target}), and a wrong slice key
places the guessed node off the marked path (Lemma~\ref{lem:buyer}).

\paragraph{The stream.} In slice $\ell$ of date $t$ the stream presents,
in a fixed order and for each element $e$ of that slice, either $e$ itself,
with probability $1-\eta$, or a \emph{dummy} $\bar e$, with probability
$\eta$, independently. Before the first date, it presents one dummy in
every part. Dummies have value zero. Which elements are presented, and in
which part, depends only on the disclosed keys; the coins that replace
elements by dummies are independent of everything else. The matroid is the
partition matroid in which each of the $k=F C_0Q_0L$ parts has capacity
one; its rank on the stream is $k$ because of the initial dummies. A
seller has at most $T_0^{P_0+1}$ elements in each slice of a date, so the
number of elements is at most $k\cdot P_0T_0^{P_0+1}=k^{1+o(1)}$, as
$\log T_0=O(\log^3N_0)=O(\log^3\log k)$. The same bound holds for the
\emph{catalogue}, the set of all elements and dummies that can occur for
some choice of the keys.

\subsection{The objective}\label{sec:objective}

The objective is a coverage function defined by a measure space of
\emph{features}. It is convenient to describe the weighted version first;
Lemma~\ref{lem:unweighted} replaces it by an unweighted one. Write
$\nu=1/(C_0Q_0)$; this is the \emph{mass} of a single agent, so that each
birth date carries sellers of total mass $1$.

For every buyer agent $y$ of height $w$ and every replica $\rho$ there is
an interval $\mathcal F_{y,\rho}$ of features of measure $w\nu$ times the
probability of $\rho$. In addition, for each date $t'$ the buyer $y$ draws,
independently and as part of the definition of its features, a harmonic
marking (Section~\ref{sec:marks}) of the tree $[T_0]^{\le L}$ of slice
guesses of date $t'$. Formally, the feature space of $y$ and $\rho$ is
the product of $\mathcal F_{y,\rho}$ with the probability space of all
markings of $y$, so that each feature carries a realization of them.

An element $e=(x,t,\ell,\pi,\chi)$ \emph{covers} the features of
$\mathcal F_{y,\rho}$, for $y=\beta_\rho(x,\pi)$, whose marking of date $t$
marks the node $\chi$. The value $f(S)$ of a set $S$ of elements is the
measure of the features covered by some element of $S$. Thus $f$ is a
normalized monotone submodular function. It is public: it depends neither
on the keys nor on the dummy coins. Since the guessed node is marked with
probability $1/L$, an element at a sale of price $w$ covers features of
measure at most $w\nu/L$.

The buyers of height $\gamma^j$ born at one date have total height
$C_0Q_0\sigma$, so the total measure of all features is exactly $FJ\sigma$,
a constant.

\section{Analysis of the hard instance}\label{sec:analysis}

This section proves Theorem~\ref{thm:returns-to-bound}. The proof has five
steps. First, the optimum is large (Section~\ref{sec:comparator}).
Second, the elements that guess correctly are worth little, because
memory is small (Section~\ref{sec:information}). Third, a wrong element
covers features of a buyer whose life before the sale is that of a buyer
designated at the sale, and whose walk after the sale is the walk of the
seller; its expected discount is therefore the quantity $\Lambda^\circ$ of
Section~\ref{sec:finite} (Section~\ref{sec:wrong}). Fourth, the coverage of
each buyer is bounded by a line whose slope is its discount
(Section~\ref{sec:coverage}). Finally, summing over buyers bounds the value
of \emph{every} independent set by a quantity that does not depend on the
set (Section~\ref{sec:sum}), and we choose the parameters
(Section~\ref{sec:limits}).

Throughout this section, $\kappa$ denotes the actual keys. A set of agents
has \emph{mass} equal to its size times $\nu=1/(C_0Q_0)$. For every fixed
$\kappa$ the transcripts of the agents of a copy are uniformly distributed
(Section~\ref{sec:nests}), so the walks of sellers and the lives of buyers
follow exactly the laws of Section~\ref{sec:process}, and every mass below
is an exact probability times a number of copies.

\subsection{The comparator}\label{sec:comparator}

For $0\le j<J$ let $\varpi_j$ be the probability that the walk has its
maximum over the times $0,\dots,N_{\rm s}$ at level $j$. At a meeting
$(t,j)$ the seller side has mass $\varpi_j$: each birth date contributes
sellers of mass one, and as $t-N_{\rm s}\ge1$, every age at which a
terminal sale can occur corresponds to exactly one birth date. For the
same reason the buyer side has mass $\sigma\gamma^{-j}$: by~\eqref{eq:designation}
every buyer has exactly one designated offer, at an age in
$\{0,\dots,N_{\rm b}\}$, and $t-N_{\rm b}\ge1$. Let
\[
  \Pi_*=(F-t_0)\sum_{j<J}\min\bigl\{\gamma^j\varpi_j,\ \sigma\bigr\}
\]
be the total paired mass, weighted by price.

\begin{lemma}\label{lem:comparator}
For every $\kappa$, the expected optimum over the dummy coins is at least
$(1-\eta)\Pi_*$.
\end{lemma}

\begin{proof}
For each seller $x$ with a terminal sale at a date $t\in(t_0,F]$ under
$\kappa$, take the $L$ elements
$(x,t,\ell,\kappa,(\kappa_{t,1},\dots,\kappa_{t,\ell}))$, $\ell\in[L]$, that
are not replaced by dummies. They lie in distinct parts, so their union
over all $x$ is independent. Fix a replica $\rho$. If the cell of $x$ is
matched in $\rho$, the target $y=\beta_\rho(x,\kappa)$ has height equal to
the price of the sale, and distinct sellers have distinct targets because
each $\Phi$ is a bijection and different seller cells are matched to
different buyer cells. In each realization of the marking of $y$ at date
$t$, exactly one node on the path $(\kappa_{t,1},\dots,\kappa_{t,L})$ is
marked, so the element of the corresponding slice covers
$\mathcal F_{y,\rho}$ if it is not a dummy, which happens with probability
$1-\eta$. In every replica the matched sellers have total price $\Pi_*$
times $C_0Q_0$, so summing over $x$ and averaging over $\rho$ gives
$(1-\eta)\Pi_*$.
\end{proof}

\subsection{Correct guesses are rare}\label{sec:information}

Fix a randomized algorithm whose state between consecutive arrivals is
described by at most $\mathsf s$ bits, and that always outputs an
independent set of arrived elements. Its computation between arrivals,
and its access to the public description of the instance, are
unrestricted. Let $A$ be its output.

\begin{lemma}\label{lem:information}
The expected number of elements of $A$ that guess correctly is
$O(P_0L(\mathsf s+1)/(\eta T_0))$.
\end{lemma}

\begin{proof}
Fix the random bits of the algorithm; we may assume they are drawn in
advance, one string for each time step and state. Fix also a slice and
everything disclosed or presented before it, including the state of the
algorithm at its start. Within the slice, the presented items are
determined by the dummy coins of its elements; call the set of elements
that are presented the \emph{pattern}. The state $\mathsf a$ at the end of
the slice is a function of the pattern. For a state $\mathsf a'$, let
$\mathcal E(\mathsf a')$ be the intersection of all patterns that lead to
$\mathsf a'$.

We claim that every element of the slice that belongs to $A$ lies in
$\mathcal E(\mathsf a)$. Indeed, everything presented after the slice, including the
keys, is independent of the pattern, and the output is a function of the
state $\mathsf a$ and of what comes later. If an element $e$ is missing from
some pattern that leads to $\mathsf a$, then on that pattern the algorithm
would produce the same output, which then contains an element that did not
arrive.

Each element is presented independently with probability $1-\eta$, so for
every $\mathsf a'$ with $|\mathcal E(\mathsf a')|\ge r$ the probability that the
pattern contains $\mathcal E(\mathsf a')$ is at most $(1-\eta)^r$. Summing over the
at most $2^{\mathsf s}$ states,
$\Pr[|\mathcal E(\mathsf a)|\ge r]\le\min\{1,2^{\mathsf s}(1-\eta)^r\}$, and so
$\E[|\mathcal E(\mathsf a)|]=O((\mathsf s+1)/\eta)$. The current slice key and date
key are disclosed after the slice and are independent of $\mathsf a$, and
the elements of the slice depend only on keys disclosed earlier. Each
element of $\mathcal E(\mathsf a)$ therefore guesses correctly with probability at
most $2/T_0$. Summing over the $P_0L$ slices proves the lemma.
\end{proof}

An element covers features of measure at most $\gamma^J\nu$
(Section~\ref{sec:objective}), so the elements of $A$ that guess correctly
have expected value $O(P_0L\gamma^J\nu(\mathsf s+1)/(\eta T_0))$. With
$\nu=FL/k$ and $\mathsf s=k\polylog k$, this is $o(1)$ as $N_0\to\infty$,
since $\log T_0=\Theta(\log^3\log k)$.

\subsection{What a wrong guess covers}\label{sec:wrong}

Call a seller agent \emph{good} if at every date, for every two distinct
letters, the numbers of sites of $\mathsf M_t$ carrying them in its bank of
that date differ by more than $2\log_2^2N_0$.

\begin{lemma}\label{lem:good}
For every $\kappa$, the mass of sellers that are not good tends to $0$ as
$N_0\to\infty$, with all other parameters fixed.
\end{lemma}

\begin{proof}
For a uniformly random bank and fixed letters $\alpha\ne\alpha'$, condition
on the number $n$ of sites of $\mathsf M_t$ that carry $\alpha$ or
$\alpha'$. The number carrying $\alpha$ is then binomial with parameters
$n$ and $1/2$, whose largest atom is $O(1/\sqrt{n+1})$, so the two counts
differ by at most $2\log_2^2N_0$ with probability
$O(\log^2N_0/\sqrt{n+1})$. Since $|\mathsf M_t|\ge N_0^c$, the number $n$
is at least $|\mathsf M_t|/q$ except with exponentially small probability.
A union bound over the $q^2$ pairs and $P_0$ dates finishes the proof.
\end{proof}

We say that an element $e=(x,t,\ell,\pi,\chi)$ \emph{loads} its target. Its
date guess is wrong if $\pi_t\ne\kappa_t$; this holds in particular for
wrong elements.

\begin{lemma}\label{lem:target}
Let $e=(x,t,\ell,\pi,\chi)$ be an element of a good seller $x$ with
$\pi_t\ne\kappa_t$, and let $\rho$ be a replica in which
$y=\beta_\rho(x,\pi)$ is defined. Let $X\ni x$ be the cell of $x$ under
$\pi$, let $Y$ be its partner, and let $\lambda_{t'}$ be the shifts of the
pair. Then, under $\kappa$, the reading of $y$ at every date $t'<t$ is
$\omega_Y(t')$, and at every date $t'\ge t$ it is the reading of $x$ plus
$(0,\lambda_{t'})$.
\end{lemma}

\begin{proof}
At dates $t'<t$ the nests under $\pi$ and $\kappa$ coincide, since $\pi$
agrees with $\kappa$ before $t$, and step (iii) is not applied; so the
reading of $y$ is the reading of $x$ under $\pi$ translated by step (i),
which is $\omega_Y(t')$. At a date $t'\ge t$, the actual nest
$\mathsf M_{t'}$ lies inside the branch of $\mathsf M_{t-1}$ selected by
$\kappa_t$, while step (iii) changes only sites of the branch selected by
$\pi_t\ne\kappa_t$. These two branches share fewer than $\log_2^2N_0$
sites, so step (iii) changes fewer than $\log_2^2N_0$ sites of
$\mathsf M_{t'}$. A translation preserves the differences between letter
counts, and changing one site changes the lead of the plurality letter
over any other letter by at most $2$. Since $x$ is good, the actual
reading of $y$ at date $t'$ is therefore the actual reading of $x$
translated as in step (ii).
\end{proof}

For a seller $x$ and a date $t$ at which $x$ has age at most $N_{\rm s}$,
let $y_x(t)$ be the sequence of the $N_{\rm b}$ steps of $x$ at dates
$t,t+1,\dots,t+N_{\rm b}-1$ under $\kappa$. The next lemma identifies
the expected discount of the target of an element with the quantity
$\Lambda^\circ$ of Section~\ref{sec:finite}, evaluated at the actual
future of the seller; Lemma~\ref{lem:cost} then bounds it in terms of the
price that the seller will reach.

\begin{lemma}\label{lem:charge}
Let $e=(x,t,\ell,\pi,\chi)$ be an element of a good seller $x$ with
$\pi_t\ne\kappa_t$, and let $\E_\rho$ denote expectation over replicas,
with the discount taken to be $0$ when $\beta_\rho(x,\pi)$ is undefined.
Then
\[
  \E_\rho\bigl[B^\circ(\beta_\rho(x,\pi))\bigr]\le\Lambda^\circ\bigl(y_x(t)\bigr).
\]
\end{lemma}

\begin{proof}
It suffices to bound the conditional expectation given that the cell $X$
of $x$ under $\pi$ is matched. Under this condition, its partner $Y$ is
uniform among the buyer cells of the meeting, by the symmetry of the
uniform matching, and the shifts are independent of $Y$ and uniform.

We first find the law of the history of $y=\Phi(x)$. A buyer cell of the
meeting is given by a copy, with birth date $t-a$ for some age
$a\in\{0,\dots,N_{\rm b}\}$, and a transcript under which the buyer has its
designated offer at age $a$. All birth dates have the same number of
copies, and all transcripts are equally frequent. Hence, by~\eqref{eq:designation},
the age $a$ and the readings $\psi$ of $Y$ at the $a$ dates from its birth
to $t-1$ have the law
\[
  \Pr[a,\ \psi]=q^{-a}\,\ind_{O_a(\psi)}\,d_{N_{\rm b}-a},
\]
where $O_a(\psi)$ is the event that the readings $\psi$ lead to an offer at
age $a$. The factor $d_{N_{\rm b}-a}$ is the fraction of continuations of
the transcript after $\psi$ under which no further offer occurs by age
$N_{\rm b}$. These probabilities sum to $1$ by~\eqref{eq:designation}.

By Lemma~\ref{lem:target}, under $\kappa$ the buyer $y$ reads $\psi$
before date $t$, so it makes an offer at date $t$, at age $a$. From date
$t$ on, its walk coordinates are those of $x$, so its steps at ages
$a,\dots,N_{\rm b}-1$ are the first $N_{\rm b}-a$ entries of $y_x(t)$; and
its auxiliary coordinates are those of $x$ shifted by the independent
uniform $\lambda_{t'}$, so they are independent and uniform given $a$ and
$\psi$. The discount $B^\circ(y)$ is therefore distributed as in the
experiment defining $\mu^\circ_a(y_x(t))$, conditioned on the readings
before age $a$ being $\psi$. Averaging over $(a,\psi)$ gives
\[
  \E\bigl[B^\circ(y)\bigm|X\text{ matched}\bigr]
  =\sum_{a=0}^{N_{\rm b}}d_{N_{\rm b}-a}\,\mu^\circ_a\bigl(y_x(t)\bigr)
  =\Lambda^\circ\bigl(y_x(t)\bigr).\qedhere
\]
\end{proof}

\subsection{Coverage of a buyer}\label{sec:coverage}

Fix an integer $1\le b<L$. Let $A$ be a set of elements, and let $A'$ be
the set of wrong elements of $A$ that belong to good sellers and lie in
slices $\ell\le L-b$. For a buyer $y$ and a replica $\rho$, let
$n_\rho(y)$ be the number of elements of $A'$ whose target in $\rho$ is $y$.

\begin{lemma}\label{lem:buyer}
For every buyer $y$ and replica $\rho$, the measure of
$\mathcal F_{y,\rho}$ covered by $A'$ is at most
\[
  |\mathcal F_{y,\rho}|\Bigl[I\bigl(B^\circ(y)\bigr)+\Bigl(1+\frac1b\Bigr)\frac{n_\rho(y)}{L}\,B^\circ(y)\Bigr].
\]
\end{lemma}

\begin{proof}
An element $(x,t,\ell,\pi,\chi)$ of $A'$ guesses the slice keys
$\kappa_{t,1},\dots,\kappa_{t,\ell-1}$ correctly and $\kappa_{t,\ell}$
incorrectly, so its node $\chi$ is a child of a node of the actual path
$(\kappa_{t,1},\dots,\kappa_{t,L})$ of date $t$, does not lie on it, and
has depth $\ell\le L-b$. The markings of $y$ at different dates are
independent, so by Lemma~\ref{lem:marks} the features of
$\mathcal F_{y,\rho}$ are not covered with probability at least $e^{-z}$,
where $z=(1+1/b)n_\rho(y)/L$. Lemma~\ref{lem:majorant} with $B=B^\circ(y)$
bounds $1-e^{-z}$ by $I(B^\circ(y))+B^\circ(y)z$.
\end{proof}

\subsection{A bound for every output}\label{sec:sum}

For a seller $x$, let $X^x_a$ be its level at age $a$ under $\kappa$, and
\[
  W_x=\gamma^{\min\{J+N_{\rm b},\ M_x\}},\qquad M_x=\max_{0\le a\le N_{\rm s}+N_{\rm b}}X^x_a .
\]
This is the largest price that the seller reaches while it can sell or
impose its walk on a target, capped at $\gamma^{J+N_{\rm b}}$. Since
$\Pr[M_x\ge i]\le\gamma^{-i}$ by~\eqref{eq:hit},
\begin{equation}\label{eq:cap}
  \E[W_x]=1+\sum_{i=1}^{J+N_{\rm b}}(\gamma^i-\gamma^{i-1})\Pr[M_x\ge i]
  \le1+(J+N_{\rm b})\sigma .
\end{equation}
The bound of the following lemma holds for every independent set, even
one chosen with full knowledge of the keys: an element at a
sale of price $w$ is charged in proportion to $w\gamma^{H^\circ}$, the
price that the seller will reach, and this never exceeds $W_x$, whichever
sale the element comes from.

\begin{lemma}\label{lem:total}
Fix $\kappa$ and $1\le b<L$. For every independent set $A$ of elements,
\[
  \frac{f(A)}{FJ\sigma}\le I^\circ
  +\Bigl(\Bigl(1+\frac1b\Bigr)cr+\frac bL\Bigr)\Bigl(1+\frac{N_{\rm b}+1/\sigma}{J}\Bigr)
  +\Bigl(1+\frac1b\Bigr)\frac{\epsilon^\circ}{\sigma}
  +\epsilon_{\rm bad}+\frac{f(A_{\rm corr})}{FJ\sigma},
\]
where $A_{\rm corr}$ is the set of elements of $A$ that guess correctly,
and $\epsilon_{\rm bad}=\gamma^J m_{\rm bad}/(FJ\sigma)$ for the mass
$m_{\rm bad}$ of sellers that are not good.
\end{lemma}

\begin{proof}
Dummies cover nothing. Split the other elements of $A$ into $A_{\rm corr}$,
the set $A_{\rm bad}$ of wrong elements of sellers that are not good, the
set $A_{\rm late}$ of wrong elements of good sellers in the last $b$
slices, and $A'$. By subadditivity, $f(A)$ is at most the sum of the values
of these four sets. Every element of a seller $x$ is at a sale of $x$,
which is a record of its walk at an age at most $N_{\rm s}$ and a level
less than $J$; so its price $w$ satisfies $w\le W_x$, and it covers
features of measure at most $w\nu/L$. A seller owns $L$ parts, so it has
at most $L$ elements in $A$, of which at most $b$ lie in the last $b$
slices. Hence $f(A_{\rm bad})\le\gamma^Jm_{\rm bad}$, and
$f(A_{\rm late})\le\frac bL\sum_x\nu W_x$. Since the transcripts are uniform,
$\sum_x\nu W_x$ equals $F$ times $\E[W_x]$, which is bounded
by~\eqref{eq:cap}.

For $f(A')$, sum Lemma~\ref{lem:buyer} over $y$ and $\rho$. The buyers of
one birth date and one height have total height $\sigma$ (in units of mass),
and their discounts have the law of $B^\circ$, so the intercepts contribute
$FJ\sigma\,I^\circ$. The target of an element at a sale of price $w$ has
height $w$, so the slopes contribute
\[
  \Bigl(1+\frac1b\Bigr)\frac\nu L\sum_{e\in A'}w_e\,\E_\rho\bigl[B^\circ(\beta_\rho(x_e,\pi_e))\bigr]
  \le\Bigl(1+\frac1b\Bigr)\frac\nu L\sum_{e\in A'}w_e\Bigl(cr\gamma^{H^\circ(y_e)}+\operatorname{err}^\circ(y_e)\Bigr),
\]
where $e=(x_e,t_e,\ell_e,\pi_e,\chi_e)$, $w_e$ is the price of its sale,
$y_e=y_{x_e}(t_e)$, and the inequality is Lemma~\ref{lem:charge} together
with the definition of $\operatorname{err}^\circ$.

Consider a good seller $x$. Each of its elements in $A'$ is at a record of
its walk at some level $j<J$ and age at most $N_{\rm s}$, and
$w_e\gamma^{H^\circ(y_e)}$ is the largest price of $x$ in the $N_{\rm b}$
steps after that age; so $w_e\gamma^{H^\circ(y_e)}\le W_x$. The record at
level $j$ is the first visit $\tau^x_j$ of the walk of $x$ to $j$, so
$y_e$ is the sequence $y^x_j$ of the $N_{\rm b}$ steps after $\tau^x_j$. With
at most $L$ elements per seller, the slopes contribute at most
\[
  \Bigl(1+\frac1b\Bigr)\sum_x\nu\Bigl(cr\,W_x+\sum_{j<J}\ind\bigl[\tau^x_j\le N_{\rm s}\bigr]\gamma^j\operatorname{err}^\circ(y^x_j)\Bigr).
\]
Again by uniformity, the sum over $x$ is $F$ times an expectation over one
walk. The first term gives $F\,cr\,\E[W_x]$. For the second, the walk
visits $j$ with probability at most $\gamma^{-j}$ by~\eqref{eq:hit}, and
by the strong Markov property the steps after the first visit have the
ordinary law, so each $j$ contributes at most $\epsilon^\circ$, and the
term is at most $FJ\epsilon^\circ$. Collecting the bounds, using~\eqref{eq:cap},
and dividing by $FJ\sigma$ proves the lemma, since
$(1+(J+N_{\rm b})\sigma)/(J\sigma)=1+(N_{\rm b}+1/\sigma)/J$.
\end{proof}

\subsection{Choosing the parameters}\label{sec:limits}

The last step replaces the weighted coverage function by an unweighted
one.

\begin{lemma}\label{lem:unweighted}
Let $\zeta>0$. If $\Pi_*\ge FJ\sigma/2$, there is an unweighted coverage
function $\hat f$ on $O(k\log k)$ features, the constant depending on
$\zeta$, and a constant $c_0>0$, such that $|c_0\hat f(A)-f(A)|\le\zeta \Pi_*$
for every independent set $A$ of the catalogue.
\end{lemma}

\begin{proof}
The total measure of the features is $FJ\sigma$. Draw $m$ features
independently from the normalized feature measure, counting repeated draws
as distinct features, and let $\hat f(A)$ be the number of drawn features
covered by $A$, with $c_0=FJ\sigma/m$. For a fixed set $A$, Hoeffding's
inequality~\cite{Hoe63} gives
$\Pr[|c_0\hat f(A)-f(A)|>\zeta \Pi_*]\le2\exp(-m\zeta^2/2)$. The catalogue has
$k^{1+o(1)}$ elements, hence at most $k^{(1+o(1))k}$ independent sets, so for
$m=O(k\log k)$ some draw is good for all of them simultaneously.
\end{proof}

\begin{proof}[Proof of Theorem~\ref{thm:returns-to-bound}]
Fix an algorithm as in Theorem~\ref{thm:onepass}, and let
$\Delta=(g-U_{\gamma,D})/4>0$. Choose $\eta,\zeta>0$ with
$g\eta+(1+g)\zeta<\Delta$. The remaining parameters are chosen in the
order of Section~\ref{sec:instance}; ``small'' means small in terms of
$\Delta$ and of the parameters already chosen.

By Lemma~\ref{lem:finite}, choose $N_{\rm b}$ with
$I^\circ\le\E[I(B)]+\Delta/4$ and $\epsilon^\circ/\sigma\le\Delta/8$. Then
choose $J$ so large that $(N_{\rm b}+1/\sigma)/J$ is small, then $b$ so
large that $1/b$ is small, and then $L$ so large that $b/L$ is small, so
that, with $cr\le1$,
\[
  \Bigl(\Bigl(1+\frac1b\Bigr)cr+\frac bL\Bigr)\Bigl(1+\frac{N_{\rm b}+1/\sigma}{J}\Bigr)\le cr+\frac\Delta4 .
\]
By~\eqref{eq:U} and $1+1/b\le2$, the first three terms of
Lemma~\ref{lem:total} then sum to at most $U_{\gamma,D}+3\Delta/4=g-13\Delta/4$.
By~\eqref{eq:hit}, $\varpi_j\to\sigma\gamma^{-j}$ as $N_{\rm s}\to\infty$;
choose $N_{\rm s}$ and then $F$ so large that
$\Pi_*\ge(1-\delta)FJ\sigma$, where $0<\delta\le1/2$ satisfies
$g-13\Delta/4\le(1-\delta)(g-3\Delta)$. Finally let $N_0\to\infty$. By
Lemma~\ref{lem:good}, $\epsilon_{\rm bad}\to0$; by
Lemma~\ref{lem:information} and the remark after it, $\E[f(A_{\rm corr})]=o(1)$,
for an algorithm with $\mathsf s=k\polylog k$ bits of state. We take expectations in Lemma~\ref{lem:total}, use
$FJ\sigma(g-13\Delta/4)\le(g-3\Delta)\Pi_*$ (note $g-3\Delta>U_{\gamma,D}>0$),
and absorb the $o(1)$ terms into $\Delta\Pi_*$. For all large $N_0$, this gives
\[
  \E[f(A)]\le(g-2\Delta)\Pi_*\qquad\text{and}\qquad\E[\OPT_f]\ge(1-\eta)\Pi_*,
\]
where the expectations are over $\kappa$, the dummy coins, and the
algorithm's coins, $A$ is the output, $\OPT_f$ is the largest value under
$f$ of an independent set of presented elements, and the second bound is
Lemma~\ref{lem:comparator}; $\OPT_{\hat f}$ is defined in the same way. Take $\hat f$ from
Lemma~\ref{lem:unweighted}, fixed before the keys and the coins. Then
\[
  c_0\bigl(\E[\hat f(A)]-g\,\E[\OPT_{\hat f}]\bigr)\le(g-2\Delta)\Pi_*+\zeta \Pi_*-g(1-\eta-\zeta)\Pi_*<0 .
\]
The input distribution does not depend on the algorithm, so by Yao's
principle (Section~\ref{sec:prelim}) some fixed choice of the keys and the
dummy coins gives a stream on which the expected value of the algorithm
is less than $g$ times the optimum, which is therefore positive. This
stream has $n=k^{1+o(1)}$ elements, and an algorithm with $O(k\log^{c_1}n)$
words of $O(\log n)$ bits has $\mathsf s=k\polylog k$ bits of state, as
used in Lemma~\ref{lem:information}. The function $\hat f$ is an
unweighted coverage function on $O(k\log k)$ features, with integer
values; the constant in $O(k\log k)$ depends only on the parameters
other than $N_0$, which are functions of $g$.
As $N_0\to\infty$ with all other parameters fixed, $k=FC_0Q_0L\to\infty$.
\end{proof}

\section{An algorithm with \texorpdfstring{$O(1/\eps)$}{O(1/eps)} passes}\label{sec:mp-alg}

This section proves Theorem~\ref{thm:mp-alg}, whose full statement
follows.

\begin{restated}{thm:mp-alg}
For every $0<\eps\le1/2$ there is a randomized algorithm that makes at most
$1000/\eps$ passes over a stream whose order is chosen by an adversary in
each pass (possibly depending on the algorithm's previous random choices),
stores at most $3k+1$ elements and $O(k)$ numbers, makes
$\poly(n,k,1/\eps)$ value and independence queries, and outputs an
independent set $S$ with $\E[f(S)]\ge(1-1/e-\eps)\OPT$.
\end{restated}

\noindent Throughout, $f$ is a
normalized monotone submodular function on $V$, $\M=(V,\I)$ is a matroid
of rank $k$, and $O$ is an optimal base, so $f(O)=\OPT$. We write
$f(u\mid X)=f(X\cup\{u\})-f(X)$, $X+u=X\cup\{u\}$, and $X-u=X\setminus\{u\}$.
We may assume that $\M$ has no loops: a loop can be recognized by one
independence query on arrival and ignored.

\paragraph{Outline.} The algorithm performs local search against a
family of potentials $P_H$, raising the height $H$ between passes. We
define the potentials and prove their basic properties in
Section~8.1. Section~8.2 analyzes a single pass at a fixed height: it
shows that after the pass, either the potential has grown or the current
solution is nearly locally optimal (Lemma~\ref{lem:mp-onepass}).
Section~8.3 uses this lemma to raise the height from about $\eps$ to $1$
in $O(1/\eps)$ passes, and Section~8.4 finishes at height $1$ with a
threshold that grows with the gain already made. Throughout, we assume
exact access to the potentials; Section~\ref{sec:mp-sampling} and
Appendix~\ref{app:robust} show that estimates by sampling suffice.

\subsection{Potentials of bounded height}

For a set $A$ and $t\in[0,1]$, let $R_t(A)$ contain each element of $A$
independently with probability $t$, and let $F_A(t)=\E[f(R_t(A))]$ be the
multilinear extension of $f$ evaluated on the scaled indicator of $A$. It is
a nondecreasing polynomial with $F_A(0)=0$ and $F_A(1)=f(A)$. Our
algorithm moves along the following family of potentials: for a
\emph{height} $H\in(0,1]$ let
\[
  P_H(A)=\int_0^He^tF_A(t)\,dt,\qquad J_H(A)=\int_0^Hte^tF_A(t)\,dt,\qquad
  W_H=\int_0^Hte^t\,dt=(H-1)e^H+1 .
\]
Write $\psi(t)=te^t$. The \emph{cost} of an element $v$ of a set $A$ is
$\ell_v(A)=P_H(v\mid A-v)$. Since $F_{A+u}(t)-F_A(t)=t\,\E[f(u\mid R_t(A))]$ for
$u\notin A$, the marginal $P_H(u\mid A)$ is an average of
$\E[f(u\mid R_t(A))]$ with weight $\psi(t)$ on $[0,H]$. The non-oblivious
potential of Filmus and Ward~\cite{FW14}, whose local optima are
$(1-1/e)$-approximate, has marginals of the same form with weight $e^t$ on
$[0,1]$ instead. We do not use its local optimality; the analysis instead
tracks how $P_H$ grows as the height is raised.

\begin{lemma}\label{lem:mp-basic}
For $v\notin A$,
\[
  P_H(v\mid A)=\int_0^H\psi(t)\,\E[f(v\mid R_t(A))]\,dt,\qquad
  J_H(v\mid A)=\int_0^Ht\psi(t)\,\E[f(v\mid R_t(A))]\,dt\le P_H(v\mid A).
\]
Consequently $P_H$ and $J_H$ are monotone submodular, and
$0\le P_H(A)\le(e^H-1)f(A)$. Moreover
\[
  \sum_{v\in A}\ell_v(A)=He^HF_A(H)-P_H(A)-J_H(A).
\]
\end{lemma}

\begin{proof}
$R_t(A+v)$ is $R_t(A)$ together with $v$ with probability $t$, so
$F_{A+v}(t)-F_A(t)=t\,\E[f(v\mid R_t(A))]$; integrating against $e^t$ and
$te^t$ gives the two formulas, and $t\le1$ gives the inequality.
Submodularity follows by coupling $R_t(A)\subseteq R_t(A')$ for
$A\subseteq A'$. For the last identity, multilinearity gives
$F_A'(t)=\sum_{v\in A}\E[f(v\mid R_t(A-v))]$, so
$\sum_v\ell_v(A)=\int_0^H\psi F_A'\,dt$, and we integrate by parts using
$\psi(0)=0$ and $\psi'(t)=(1+t)e^t$.
\end{proof}

We also use the following standard exchange property.

\begin{lemma}\label{lem:mp-exchange}
Let $S$ be a base, $u\notin S$, $C$ the circuit of $S+u$, and $B$ a base
containing $u$. Then $B-u+v$ is a base for some $v\in C-u$.
\end{lemma}

\begin{proof}
Otherwise $C-u\subseteq\operatorname{span}(B-u)$, and since $C-u$ spans
$u$, so does $B-u$, contradicting the independence of $B$.
\end{proof}

\subsection{One pass}

A pass starts from a base $S_0$, and works at a fixed height $H$ with a
\emph{threshold} parameter $\theta\in(0,1/10]$; write $c=1+\theta$. In this
subsection we assume that the algorithm can compute every marginal
$P_H(v\mid A)$ exactly; Section~\ref{sec:mp-sampling} removes this
assumption.

\medskip\noindent\textsc{Pass}$(S_0,H,\theta)$:
\begin{enumerate}[label=\arabic*.]
  \item Set $S\gets S_0$.
  \item For each arriving element $u\notin S_0$: let $C$ be the circuit of
  $S+u$ and $s=\arg\min_{v\in C-u}\ell_v(S)$. If
  $P_H(u\mid S)\ge c\,\ell_s(S)$, replace $S$ by $S-s+u$.
  \item Return $S$.
\end{enumerate}

\noindent The pass stores $S_0$, $S$, and the arriving element. Let $S_f$ be
its output, let $\mathcal A$ be the set of accepted elements, and for
$u\notin S_0$ let $S_u$ be the base current at its arrival and
$g_u=P_H(u\mid S_u)$. Put $G=\sum_{u\in\mathcal A}g_u$ and
$\Delta=P_H(S_f)-P_H(S_0)$.

\begin{lemma}\label{lem:mp-gain}
Each exchange increases $P_H(S)$ by at least $(1-1/c)g_u$. Hence
$\Delta\ge0$ and $G\le(c/\theta)\Delta$.
\end{lemma}

\begin{proof}
$P_H(S-s+u)-P_H(S)=P_H(u\mid S-s)-\ell_s(S)\ge g_u-g_u/c$, by
submodularity and the acceptance rule.
\end{proof}

Lemmas~\ref{lem:mp-accounting}--\ref{lem:mp-history} compare $O$ with $S_f$. Over the pass, the
costs of elements that stay in $S$ can drop when other elements enter;
let
\[
  D=\sum_{\text{exchanges }S\to S'=S-s+u}\ \sum_{v\in S-s}\max\{0,\ell_v(S)-\ell_v(S')\}
\]
be the total drop.

\begin{lemma}\label{lem:mp-accounting}
$\displaystyle\frac1c\sum_{u\in O\setminus S_0}g_u+\sum_{u\in O\cap S_0}\ell_u(S_0)\le\sum_{v\in S_f}\ell_v(S_f)+2D.$
\end{lemma}

\begin{proof}
We maintain a set $X$ of \emph{introduced} elements with weights $w$.
Initially $X=S_0$ and $w=\ell(S_0)$ on $S_0$. When $u\notin S_0$ arrives it
is introduced with $w(u)=g_u/c$. After an exchange, the weights of the
elements of the new base are reset to their current costs; weights of
elements outside the current base never change. Thus $w(v)=\ell_v(S)$ for
$v\in S$ at all times, and the acceptance rule reads
$w(u)\ge\min_{C-u}w$. Let $\Lambda$ be the maximum weight of a base
contained in $X$, and $\mathrm{def}=\Lambda-w(S)\ge0$, initially $0$.

Introducing $u$ does not increase $\mathrm{def}$. If a heaviest base $B$ of
$X+u$ contains $u$, Lemma~\ref{lem:mp-exchange} gives $v\in C-u\subseteq X$
with $B-u+v$ a base of $X$, so $\Lambda$ grows by at most
$\max\{0,w(u)-\min_{C-u}w\}$. If this is positive, $u$ is accepted, and
$w(S)$ grows by exactly $w(u)-\min_{C-u}w$. Resetting weights after an
exchange raises $\Lambda$ by at most the total increase of weights on $S$,
which is also the increase of $w(S)$, and lowers $w(S)$ by the total
decrease. The decrease of the entering element is zero, since its new cost
is $P_H(u\mid S-s)\ge g_u\ge g_u/c$; so the total decrease is at most $D$,
and at the end $\mathrm{def}\le D$.

Every element of $O$ is in $X$, and the decreases of the weights, summed
over all elements and all exchanges, total at most $D$. Hence
$\sum_{u\in O}w_{\rm init}(u)\le\sum_{u\in O}w_{\rm final}(u)+D\le\Lambda+D\le w(S_f)+2D$.
\end{proof}

\begin{lemma}\label{lem:mp-influence}
$D\le3G$.
\end{lemma}

\begin{proof}
Fix an exchange $S\to S-s+u$ and let $q(t)=\E[f(u\mid R_t(S))]$, so that
$g_u=\int_0^H\psi q$. For $v\in S-s$, submodularity gives
$\ell_v(S-s+u)\ge P_H(v\mid S-v+u)$, and by Lemma~\ref{lem:mp-basic}
\[
  P_H(v\mid S-v)-P_H(v\mid S-v+u)=\int_0^H\psi(t)\,t\,\E\bigl[f(u\mid R)-f(u\mid R+v)\bigr]dt,
  \qquad R=R_t(S-v).
\]
These terms are nonnegative, so we may sum over all $v\in S$; by
multilinearity the sum of the expectations is $-q'(t)$. Integrating by parts,
the drop caused by the exchange is at most
$-\int_0^Ht\psi q'\,dt=-H\psi(H)q(H)+\int_0^H(2+t)\psi q\,dt\le3g_u$.
\end{proof}

\begin{lemma}\label{lem:mp-history}
Let $\mathcal Y=S_0\cup\mathcal A$. Then $J_H(\mathcal Y)\le J_H(S_f)+G/c$
and $\sum_{u\in O}P_H(u\mid\mathcal Y-u)\ge W_H\OPT-J_H(\mathcal Y)$.
\end{lemma}

\begin{proof}
At an exchange, $J_H(\mathcal Y)$ grows by at most $J_H(u\mid S)$, while
$J_H(S)$ grows by $J_H(u\mid S-s)-J_H(s\mid S-s)\ge J_H(u\mid S)-\ell_s(S)$,
and $\ell_s(S)\le g_u/c$. For the second claim,
$\sum_{u\in O}\E[f(u\mid R_t(\mathcal Y-u))]\ge\sum_{u\in O}\E[f(u\mid R_t(\mathcal Y))]\ge\OPT-F_{\mathcal Y}(t)$;
integrate against $\psi$.
\end{proof}

\begin{lemma}[One pass]\label{lem:mp-onepass}
$\displaystyle He^HF_{S_f}(H)\ \ge\ P_H(S_f)+\frac1c\Bigl(W_H\OPT-\frac9\theta\bigl(P_H(S_f)-P_H(S_0)\bigr)\Bigr).$
\end{lemma}

\begin{proof}
For $u\in O\setminus S_0$ we have $S_u\subseteq\mathcal Y-u$, so
$g_u\ge P_H(u\mid\mathcal Y-u)$; for $u\in O\cap S_0$,
$\ell_u(S_0)\ge P_H(u\mid\mathcal Y-u)$. So by
Lemma~\ref{lem:mp-history} the left side of
Lemma~\ref{lem:mp-accounting} is at least
$\frac1c(W_H\OPT-J_H(S_f)-G/c)$. Combining with
Lemmas~\ref{lem:mp-accounting} and~\ref{lem:mp-influence},
\[
  W_H\OPT\le c\sum_{v\in S_f}\ell_v(S_f)+J_H(S_f)+\Bigl(\frac1c+6c\Bigr)G .
\]
By Lemma~\ref{lem:mp-basic},
$c\sum_v\ell_v+J_H=c(He^HF_{S_f}(H)-P_H(S_f))-\theta J_H\le c(He^HF_{S_f}(H)-P_H(S_f))$,
and by Lemma~\ref{lem:mp-gain},
$(1/c+6c)G\le(1+6c^2)\Delta/\theta\le9\Delta/\theta$ for $\theta\le1/10$.
Divide by $c$.
\end{proof}

At height $H=1$, Lemma~\ref{lem:mp-onepass} says that
$ef(S_f)\ge P_1(S_f)+\frac1c(\OPT-\frac9\theta\Delta)$: if a pass makes
little progress, its output is good provided $P_1(S_f)$ is large. Since a
pass cannot lower the potential, the plan is to make $P_1(S)$ large first.
The potential $P_H$ is cheaper to raise at small heights, and the following
ascent raises it while moving $H$ from about $\eps$ to $1$.

\subsection{The ascent}

Let $0<\eps\le1/2$ and set $\alpha=\eps/20$ and $H_0=\eps/4$. Define
heights by $H_{i+1}=\min\{1,H_i(1+\theta_i/9)\}$ with
$\theta_i=\alpha/\sqrt{H_i}$, and let $N$ be the first index with $H_N=1$.
Note $\theta_i\le\sqrt\eps/10\le1/10$. Starting from any base $S_{-1}$
(found greedily in a first pass), the ascent runs
$S_i=\textsc{Pass}(S_{i-1},H_i,\theta_i)$ for $i=0,\dots,N-1$.

\begin{lemma}\label{lem:mp-ascent}
$N\le1+18.1/\alpha$, and $P_1(S_{N-1})\ge(e-2-H_0-2.46\alpha)\OPT$.
\end{lemma}

\begin{proof}
Write $\beta_i=H_{i+1}/H_i-1\le\theta_i/9\le1/90$, $c_i=1+\theta_i$,
$K_i=P_{H_i}(S_i)$, $\Delta_i=K_i-P_{H_i}(S_{i-1})\ge0$, and
$b_i=P_{H_i}(S_{i-1})/H_i$. Since $F_{S_i}$ is nondecreasing,
$P_{H_{i+1}}(S_i)\ge K_i+\beta_iH_ie^{H_i}F_{S_i}(H_i)$, and
Lemma~\ref{lem:mp-onepass} bounds the last term. Dividing by $H_{i+1}$,
and using $9\beta_i\le\theta_i$ to see that the terms in $\Delta_i$ have a
nonnegative total coefficient,
\[
  b_{i+1}\ \ge\ b_i+\frac{\beta_iW_{H_i}}{c_iH_{i+1}}\OPT .
\]
Now $W_H/H^2=\int_0^1se^{Hs}\,ds$ is nondecreasing in $H$, at most $1$, and
is the derivative of $(e^H-1)/H$. So
$\int_{H_0}^1W_H/H^2\,dH=e-1-(e^{H_0}-1)/H_0\ge e-2-H_0$. From the integral
formula, $W_{H(1+\beta)}\le(1+\beta)^2e^{\beta H}W_H$, whence
$\beta_iW_{H_i}/H_{i+1}\ge e^{-2\beta_i}\int_{H_i}^{H_{i+1}}W_H/H^2\,dH$.
Using $1/c_i\ge1-\theta_i$ and $1-e^{-2\beta}\le2\beta\le2\theta_i/9$, the
total loss compared with the integral is at most
$\frac{11}9\sum_i\theta_i(H_{i+1}-H_i)\le\frac{11}9\cdot2.012\,\alpha\le2.46\alpha$,
as $\theta_i=\alpha/\sqrt{H_i}\le(1+1/90)^{1/2}\alpha/\sqrt H$ for
$H\in[H_i,H_{i+1}]$ and $\int_0^1H^{-1/2}dH=2$. Since $b_0\ge0$ and the
last step may be truncated at $H=1$ without loss,
$b_N=P_1(S_{N-1})\ge(e-2-H_0-2.46\alpha)\OPT$. Finally,
$\sqrt{H_{i+1}}-\sqrt{H_i}=\sqrt{H_i}\beta_i/(\sqrt{1+\beta_i}+1)\ge\alpha/18.1$
for $i<N-1$, which bounds $N$.
\end{proof}

\subsection{The endgame}

The remaining passes run at height $1$, starting from $S_{N-1}$. Let $T_j$
be the total gain $\Delta$ of the first $j$ of these passes, so that the
potential after them is $P_1(S_{N-1})+T_j$; in particular
$0\le T_j\le(e-1)\OPT$ by Lemma~\ref{lem:mp-basic}.

\begin{lemma}\label{lem:mp-success}
Let $\nu=\eps/4$. If the $j$-th endgame pass, with threshold $\theta$
and gain $\Delta$, satisfies $\frac9\theta\Delta\le T_j+(\nu-\theta)\OPT$,
then its output $S$ satisfies $ef(S)\ge P_1(S_{N-1})+(1-\nu)\OPT$.
\end{lemma}

\begin{proof}
By Lemma~\ref{lem:mp-onepass} at $H=1$ and the hypothesis,
\[
  ef(S)\ge P_1(S_{N-1})+T_j+\tfrac1c(c\OPT-\nu\OPT-T_j)\ge P_1(S_{N-1})+(1-\nu)\OPT .
\]
\end{proof}

By Lemma~\ref{lem:mp-success}, the gain $T_j$ already collected at
height $1$ pays for a larger threshold: the threshold may be as large as $T_j/\OPT$
without loss. A fixed threshold of order $\eps$ would need
$\Theta(\eps^{-1}\log(1/\eps))$ passes; letting it grow with the gain
reduces this to $O(1/\eps)$. The schedule depends only on $\eps$:
\begin{itemize}
  \item \emph{Phase A:} $L_A=\lceil18\ln3/\nu\rceil$ passes with $\theta=\nu/2$.
  \item \emph{Phase B:} with $x_0=\nu$, $\theta_m=\min\{1/10,x_{m-1}/2\}$, and
  $x_m=x_{m-1}(1+\theta_m/18)$, pass $m=1,\dots,L_B$ uses $\theta=\theta_m$,
  where $L_B$ is the first $m$ with $x_m>e-1$.
\end{itemize}
The algorithm queries $f$ on the output of each endgame pass and keeps the
best one, which costs $k$ more stored elements.

\begin{lemma}\label{lem:mp-endgame}
Some endgame pass satisfies the hypothesis of Lemma~\ref{lem:mp-success}.
Moreover $L_B\le72/\nu+\log_2(1/\nu)+390$.
\end{lemma}

\begin{proof}
Suppose no pass does. In phase A, $\theta=\nu/2$ and failure means
$\Delta>\frac{\nu}{18}(T_j+\frac\nu2\OPT)$, so $V_j=T_j+\frac\nu2\OPT$
satisfies $V_j-V_{j-1}>\frac{\nu}{18}V_j$ and grows by a factor of at
least $e^{\nu/18}$ per pass. Hence after phase A, $V\ge3\cdot\frac\nu2\OPT$,
that is, $T\ge\nu\OPT=x_0\OPT$. In phase B we show $T\ge x_m\OPT$ after
pass $m$ by induction. As $\theta_m\OPT\le x_{m-1}\OPT/2\le T_{j-1}/2$,
failure gives, since $\nu\ge0$, $\Delta>\frac{\theta_m}9(T_j-\theta_m\OPT)\ge\frac{\theta_m}{18}T_{j-1}$,
so $T_j\ge(1+\theta_m/18)T_{j-1}\ge x_m\OPT$. At $m=L_B$ this contradicts
$T\le(e-1)\OPT$. For the bound on $L_B$: while $x<1/5$ the recursion is
$x\mapsto x+x^2/36$, which takes at most $36/(2^r\nu)+1$ steps to double
from $2^r\nu$; afterwards $x$ grows by a factor $1+1/180$ per step and
needs at most $389$ steps to pass $e-1$.
\end{proof}

\begin{proof}[Proof of Theorem~\ref{thm:mp-alg} with exact marginals]
By Lemmas~\ref{lem:mp-ascent}, \ref{lem:mp-success}, and~\ref{lem:mp-endgame},
the best endgame output $S$ satisfies
$ef(S)\ge(e-1-H_0-2.46\alpha-\nu)\OPT=(e-1-0.623\eps)\OPT$, so
$f(S)\ge(1-1/e-0.23\eps)\OPT$. The number of passes is
$1+N+L_A+L_B\le 3+362/\eps+80/\eps+288/\eps+\log_2(4/\eps)+390\le1000/\eps$.
The algorithm stores $S_0$, $S$, the best endgame set, and the arriving
element.
\end{proof}

\subsection{Estimating the marginals}\label{sec:mp-sampling}

Computing $P_H(v\mid A)$ exactly may take exponentially many queries, so
the algorithm estimates it. Draw $t$ uniform in $[0,H]$ and $R=R_t(A)$, and
return $3f(v\mid R)$ with probability $Hte^t/3\le1$ and $0$ otherwise; the
expectation is $\int_0^Ht e^t\,\E[f(v\mid R_t(A))]\,dt=P_H(v\mid A)$ by
Lemma~\ref{lem:mp-basic}. Let $M=\max_vf(\{v\})$, computed in the first
pass; if $M=0$ then $\OPT=0$ and any base is optimal, so assume $M>0$. The
estimate lies in $[0,3M]$, and $M\le\OPT$. The algorithm averages
$\lceil\frac{9M^2}{2\zeta^2}\ln\frac{2Q}{\delta}\rceil$ independent
estimates, where $Q=3000\,nk/\eps$ bounds the number of marginals it ever
estimates. By Hoeffding's inequality~\cite{Hoe63}, applied conditionally on
everything that happened before each estimate (which takes care of orders
that depend on the algorithm's coins), all estimates are within $\zeta$ of
the truth with probability at least $1-\delta$. Appendix~\ref{app:robust}
shows that on this event Lemma~\ref{lem:mp-onepass} holds with $W_H\OPT$
replaced by $W_H\OPT-11k^2\zeta$, for a version of \textsc{Pass} that uses
estimates. With $\zeta=\eps^2M/(2000k^2)$ and $\delta=\eps/4$ this proves
Theorem~\ref{thm:mp-alg}; the details are in
Appendix~\ref{app:robust}. The random reals used by the estimator can be
generated lazily from fair bits; the stored numbers are the $k$ estimated
costs of the current base and a few counters.

\section{A lower bound of \texorpdfstring{$\Omega(1/\eps)$}{Omega(1/eps)} passes}\label{sec:mp-lower}

This section proves Theorem~\ref{thm:mp-lower}, whose full statement
follows.

\begin{restated}{thm:mp-lower}
Let $p\ge1$, and fix a polynomial bound on the number of value queries.
Let $q$ be sufficiently large and $k=2^{32p}q$. For every randomized
algorithm that makes $p$ passes over a stream in a fixed order, keeps at most
$q^2=k^2/2^{64p}$ bits of memory, makes at most the given number of value queries, each
answered with $O(\log n)$ bits, and finally outputs a set $S$ of at most $k$
elements that it holds at the end, there is a normalized monotone
submodular function on $n=k^{O(p)}$ elements on which
\[
  \E[f(S)]<\Bigl(1-\frac1e-\frac{1}{20000\,p}\Bigr)\OPT .
\]
\end{restated}

\paragraph{Outline.} Section~9.1 constructs the instance: a tree in
which every node has many prefix children and one suffix child that
reveals which prefix child the optimum uses, with the functions
of~\cite{LLV20} at the leaves. Section~9.2 shows that, because the leaf
functions hide their optimum from polynomially many queries, the
algorithm behaves like a \emph{streaming machine} that sees only the
identifiers of the elements. Section~9.3 shows that such a machine with
$p$ passes and small memory places almost nothing below paths with at
least $p$ left steps. Section~9.4 shows that the mass it places elsewhere
costs a loss of $\Omega(1/p)$, and completes the proof.

\noindent Fix the number of passes
$p\ge1$, let $D=32p$, and let $q$ be a large integer. We set
\[
  b=q^4,\qquad k=2^Dq,\qquad \eta=10^{-6}/p,\qquad n=q^2(b+1)^D,
\]
so that the instance has $n$ elements and the constraint is $|S|\le k$.

\subsection{The instance}

The instance is a tree in which the optimum's choice at every node is
revealed only after the elements it concerns have passed. We describe
the shape of the tree, the stream, and the objective, in this order.

\paragraph{Shape.} The ground set is the set of leaf positions of a rooted
tree of depth $D$. Every internal node $v$ has $b+1$ children: $b$
\emph{prefix} children followed by one \emph{suffix} child, and it carries a
\emph{selector} $J_v$ uniform in $[b]$. Its \emph{left} child is the prefix
child $J_v$ and its \emph{right} child is the suffix child. Each leaf has
$q^2$ positions, a \emph{label} $\lambda$ uniform in $[b]$, and a uniformly
random partition of its positions into $q$ \emph{groups} of size $q$. All
selectors, labels, and partitions are independent. (The labels make the identifiers of
a leaf impossible to predict before the leaf arrives; they are used only in
the proof of Lemma~\ref{lem:lb-hit}.)

\paragraph{The stream.} The stream lists all positions, depth first: at a
node, the prefix children in order and then the suffix child. A position is
presented through an \emph{identifier} that records its path from the root,
its leaf's label, and its index in the leaf, where a step to the suffix child
of $v$ is recorded together with $J_v$. Thus the selector of $v$ appears in
the identifiers of the suffix child of $v$, and only there. Identifiers have
$O(D\log q)=O(\log n)$ bits. The order is the same in every pass.

\paragraph{The objective.} For a set $S$ of positions and a node $v$ of
height $h$, let $z_v=|S\cap v|/(2^hq)$, where $S\cap v$ denotes the
positions below $v$. At a leaf with groups $Y_1,\dots,Y_q$ let
$y_i=|S\cap Y_i|/q$, so that $z=\sum_iy_i$. Following Li, Liu, and
Vondr\'ak~\cite[Appendix~B]{LLV20}, let
$\Psi(u)=1-e^{-u}$ for $u\in[0,\eta]$ and
$\Psi(u)=1-e^{-\eta}(1-u+\eta)$ for $u\in[\eta,1]$; it is concave,
increasing, and continuously differentiable, with $\Psi(1)\ge1-\eta$. Define
the leaf values
\[
  g(S)=\min\Bigl\{1-\eta,\ 1-\prod_{i=1}^q\bigl(1-\Psi(y_i)\bigr)\Bigr\},
  \qquad g^0(S)=\min\{1-\eta,\ 1-e^{-z}\}.
\]
At an internal node $v$ with prefix children $1,\dots,b$, left child $L$,
and right child $R$, given values $g_j,g_R\in[0,1]$ of the children,
\[
  1-f_v=\E_T\Bigl[\bigl(T(1-g_L)+(1-T)(1-g_R)\bigr)\prod_{j\ne J_v}(1-Tg_j)\Bigr],
\]
where $T$ is uniform in $\{1/4,3/4\}$ and the expectation is part of the
definition. The objective $F$ is the value at the root when the leaves use
$g$, and the \emph{comparison objective} $F^0$ is the value when the leaves
use $g^0$.

\begin{lemma}\label{lem:lb-submod}
$F$ and $F^0$ are normalized monotone submodular functions. If at every
leaf $|y_i-z/q|\le\eta/2$ for all $i$, then $F(S)=F^0(S)$, for $q$ larger
than a constant depending on $p$.
\end{lemma}

\begin{proof}
At a leaf, adding a position of group $i$ raises
$1-\prod(1-\Psi(y_i))$ by $(\Psi(y_i+1/q)-\Psi(y_i))\prod_{i'\ne i}(1-\Psi(y_{i'}))$,
which decreases as $S$ grows by concavity of $\Psi$; capping a monotone
submodular function at a constant preserves submodularity. At an internal
node and for fixed $T$, $f_v=1-\prod_i(1-a_i)$ for the functions
$a_1=Tg_L+(1-T)g_R$ and $a_j=Tg_j$, which are normalized, monotone,
submodular, $[0,1]$-valued, and defined on disjoint sets of positions; such a
product is again normalized monotone submodular, and so is the average over
$T$.

For the second claim it suffices to compare $g$ and $g^0$ at each leaf. If
$z/q\le\eta/2$, all $y_i\le\eta$, so $\prod_i(1-\Psi(y_i))=e^{-z}$.
Otherwise all $y_i\ge z/q-\eta/2>0$ and $z>q\eta/2$; by concavity
$\Psi(u)\ge(1-\eta)u$, so both $\prod_i(1-\Psi(y_i))$ and $e^{-z}$ are at
most $e^{-(1-\eta)q\eta/2}<\eta$, and both values equal $1-\eta$.
\end{proof}

The value oracle returns
$A(S)=(\lfloor n^3F(S)\rfloor+|S|(2n-|S|))/n^3$, a rational with
$O(\log n)$ bits. It is normalized and monotone, and submodular because
each inequality of submodularity loses less than $2/n^3$ to the floors
while the concave term $|S|(2n-|S|)$ gains at least $2/n^3$; also
$F-n^{-3}\le A\le F+n^{-1}$. The comparison oracle $A^0$ is defined in the
same way from $F^0$. Because the selector of a node enters $F^0$ only
through its suffix child, and the identifiers of that child carry the
selector, \emph{$A^0(S)$ is a function of the identifiers in $S$ alone}:
if $S$ has no position below the suffix child of $v$, then $g_R=0$ and the
formula for $f_v$ does not depend on $J_v$.

\paragraph{The optimum.} Choose a whole group at every leaf reachable from
the root by left and right steps only; these are $2^D$ leaves, so this uses
$k$ positions. Each such leaf has value $1-\eta$, all other prefix
children are empty, and by induction $1-f_v\le\eta$ at every node on the
way. Hence $\OPT\ge1-\eta-n^{-3}$ with respect to $A$.

\subsection{The comparison run}

Fix an algorithm that makes $p$ passes, keeps at most $q^2$ bits of state
between arrivals, makes at most $n^{c}$ value queries for a constant $c$,
and outputs at most $k$ of the elements it has seen. Its queries may be
adaptive and may involve any sets of elements it holds. Compare its run
with oracle $A$ to its run with oracle $A^0$, using the same random bits.

\begin{lemma}\label{lem:lb-coupling}
The expected values $\E[A(S)]$ and $\E[A^0(S^0)]$ of the outputs of the two
runs differ by $o(1)$ as $q\to\infty$.
\end{lemma}

\begin{proof}
In the run with $A^0$, conditioned on the identifiers and the random bits,
every query and the output are determined, and they do not depend on the
hidden partitions. Fix such a set and a leaf. A fixed group $Y_i$ is a
uniformly random set of $q$ of the $q^2$ positions of the leaf, so the
number of positions of the set in $Y_i$ is the number of successes in $q$
draws without replacement, with mean $z$. By Hoeffding's inequality for
sampling without replacement~\cite{Hoe63}, it deviates from $z$ by more
than $\eta q/2$ with probability at most $2e^{-q\eta^2/2}$. A union
bound over the $q$ groups, the $(b+1)^D$ leaves, and the $n^c+1$ sets gives
an event of probability $1-o(1)$ on which, by Lemma~\ref{lem:lb-submod},
$A$ and $A^0$ agree on all these sets; on this event the two runs are
identical, by induction over the queries. All values lie in $[0,2]$.
\end{proof}

So it suffices to bound $\E[A^0(S^0)]$. Since $A^0$ is a function of the
identifiers, the run with $A^0$ is a \emph{streaming machine}: an algorithm
whose state is updated by arbitrary functions of the current state and the
current identifier, and whose output is an arbitrary function of its final
state, with no access to an oracle. We now show that such a machine rarely
puts elements into a leaf that lies below at least $p$ left steps.

\subsection{Each left step costs a pass}

Formally, an \emph{$r$-scan $m$-bit machine} on a stream of known length is
given by an initial state in $\{0,1\}^m$, a transition function for each
scan and each position of the stream, mapping the current state and the
current identifier to a new state, and an output function mapping the final
state to a list of at most $k$ identifiers. A randomized machine is a
probability distribution over such machines, independent of the input.

For a sequence $\pi\in\{\mathrm L,\mathrm R\}^h$ and a tree of height $h$,
let $\ell(\pi)$ be the leaf reached from the root by taking, at each step,
the left or right child as $\pi$ prescribes. We say that a machine
\emph{hits} $\ell(\pi)$ if its output contains an identifier of a position
of $\ell(\pi)$.

\begin{lemma}\label{lem:lb-hit}
Let $\pi\in\{\mathrm L,\mathrm R\}^h$ contain at least $r$ left steps. Every
randomized $r$-scan $m$-bit machine, run on the stream of a random tree of
height $h$, hits $\ell(\pi)$ with probability at most
\[
  \frac{k}{b}+r\sqrt{\frac{2^rm}{b}}.
\]
\end{lemma}

\begin{proof}
By averaging, it suffices to consider deterministic machines, and we may
let the machine receive any random advice that is independent of the
tree. We induct on $r$. If $r=0$ the output does not depend on the tree,
and the label of $\ell(\pi)$, which appears in all its identifiers, is
uniform in $[b]$ and independent of the output, so the probability of a
hit is at most $k/b$. Let $r\ge1$, so $h\ge1$, and let the root have
prefix subtrees $X_1,\dots,X_b$, suffix subtree $Y$, and selector $J$. We
build a machine $\mathcal N$ for the subtree containing $\ell(\pi)$ and
apply induction to it with the rest of $\pi$.

\emph{Right step.} If $\pi$ begins with R, let $\mathcal N$ receive
$X_1,\dots,X_b$ and $J$ as advice, sampled from their distribution. In each
scan, $\mathcal N$ first simulates the old machine on $X_1,\dots,X_b$ and
then on the genuine subtree, after adding the tag of the suffix step and $J$
to every identifier. Its output is the old output restricted to the
suffix subtree, with tags removed. The old run is reproduced exactly, so
the hit probability is unchanged, with the same number of scans and bits.

\emph{Left step.} If $\pi$ begins with L, the target lies in $X_J$. Let
$W$ be the state of the old machine after reading $X_1,\dots,X_b$ in its
first scan. It is a function of $(X_1,\dots,X_b)$, and it does not depend on
$J$, since the identifiers of prefix subtrees do not carry the selector. By
the chain rule, since $J$ is uniform and independent of $(X,W)$,
\[
  I(X_J;\,J,X_{<J},W)=\frac1b\sum_{j=1}^bI(X_j;W\mid X_{<j})=\frac1bI(X_1,\dots,X_b;W)\le\frac mb .
\]
The mutual information is measured in bits; in nats it is at most
$(m\ln2)/b$. By Pinsker's inequality, the joint law of $(X_J,J,X_{<J},W)$
is therefore within total variation distance
$\delta=\sqrt{(m\ln2)/(2b)}\le\sqrt{m/b}$ of the product of the law of a
single subtree with the law of $(J,X_{<J},W)$.

The machine $\mathcal N$ receives as advice $(J,X_{<J},W)$, drawn from its
marginal law, a suffix subtree $Y$, and, for every state $\sigma$, a list
$X^\sigma_{>J}$ of $b-J$ subtrees drawn from their prior law conditioned on
the event that the old first scan, started in state $\sigma$ just after
$X_J$, reaches $W$ after reading them (arbitrary if this event is
impossible, which under the true joint law happens with probability
zero). Let $\iota$ be the state of the old
first scan after $X_{<J}$, which $\mathcal N$ can compute from its advice.
If $r=1$, $\mathcal N$ makes no scan: it completes the old first scan by
running it from $W$ over $Y$, and outputs the old output restricted to the
prefix subtree $J$, with the tag removed. If $r\ge2$, the $s$-th genuine
scan of $\mathcal N$ simulates the old scan $s+1$: on $X_{<J}$ from advice,
then on the genuine subtree (tagged with $J$), then on $X^{\sigma}_{>J}$ and
$Y$. During its first scan, $\mathcal N$ also runs the old first scan from
$\iota$ over the genuine subtree, to obtain the state $\sigma$ that selects
$X^\sigma_{>J}$, and it remembers $\sigma$, so that the same
$X^\sigma_{>J}$ is used in all later scans. So $\mathcal N$ has $r-1$ scans
and at most $2m$ bits.

If $(J,X_{<J},W)$ were drawn jointly with the genuine subtree from the
true law, then, given the genuine subtree as $X_J$ and $(J,X_{<J},W)$, the
subtrees $X_{>J}$ would have exactly the law of $X^\sigma_{>J}$, because
they are independent of $X_{\le J}$ and constrained only by the transition
from $\sigma$ to $W$. So $\mathcal N$ would reproduce the old run exactly.
Under the product law it differs by at most $\delta$ in total variation,
and so does its probability of a hit. The induction hypothesis, applied with
$r-1$ scans and $2m$ bits, gives the bound, as
$\sqrt{m/b}+(r-1)\sqrt{2^{r-1}\cdot2m/b}\le r\sqrt{2^rm/b}$.
\end{proof}

\subsection{Mass that leaks to inactive children}

Fix the output $S$ of the comparison run, and for a node $v$ with prefix
children $j$ and left and right children $L,R$ write
$w_v=-\log(1-f^0_v)$, where $f^0_v$ is the value of $F^0$ at $v$, and
$\varrho_v=\sum_{j\ne J_v}z_j$ for the \emph{leaked} mass, normalized as $z$.
Counting positions gives $2z_v=z_L+z_R+\varrho_v$. At a leaf,
$w=\min\{z,\Lambda\}$ with $\Lambda=\log(1/\eta)$. Let
$d_v=z_v-w_v$. Since $F^0$ would be $1-e^{-z_{v_0}}$ if no mass leaked, $w_v$
is the ``effective'' mass at $v$, and $d_v$ measures how much the leaks
below $v$ (and the cap $\Lambda$ at the leaves) have cost; the goal is a lower bound on $d$ at the root. For
$\beta\in(0,1)$ let
$\kappa_\beta(u)=\beta u+\log(1-\beta+\beta e^{-u})$ and
$\bar h(\varrho)=\frac12\bigl(\kappa_{3/4}(\varrho/2)+\kappa_{1/4}(\varrho/2)\bigr)$.

\begin{lemma}\label{lem:lb-kappa}
$\bar h$ is convex with $\bar h(0)=0$, and $\bar h(\varrho)\ge3\varrho^2/(128e)$ for
$\varrho\in[0,2]$.
\end{lemma}

\begin{proof}
$\kappa_\beta(0)=\kappa_\beta'(0)=0$, and
$\kappa_\beta''(u)=\beta(1-\beta)e^{-u}/(1-\beta+\beta e^{-u})^2\ge\beta(1-\beta)e^{-u}\ge\frac3{16e}$
for $u\in[0,1]$ and $\beta\in\{1/4,3/4\}$. Hence
$\bar h''(\varrho)=\frac14\cdot\frac12(\kappa''_{3/4}+\kappa''_{1/4})(\varrho/2)\ge\frac{3}{64e}$
on $[0,2]$.
\end{proof}

\begin{lemma}\label{lem:lb-node}
At every node, $d_v\ge0$, and at internal nodes
$d_v\ge\frac12(d_L+d_R)+\bar h(\varrho_v)$.
\end{lemma}

\begin{proof}
At leaves $d\ge0$. Inductively, $w_j\le z_j$ for every child $j$, and by
convexity $1-Tg^0_j=(1-T)+Te^{-w_j}\ge e^{-Tw_j}\ge e^{-Tz_j}$, so the
product over $j\ne J_v$ is at least $e^{-T\varrho}$, where $\varrho=\varrho_v$. The first
factor in the definition of $f_v$ equals $\E[e^{-w_I}\mid T]$, where $I=L$
with probability $T$ and $I=R$ otherwise. So
$1-f^0_v\ge\E[e^{-w_I}e^{-T\varrho}]$. Here $I$ is uniform, and given $I=L$
(respectively $R$), $T=\frac14+\frac B2$ with $B$ Bernoulli with mean
$\beta=3/4$ (respectively $1/4$). By Jensen's inequality for $-\log$,
\[
  w_v\le\E_I\bigl[w_I-\log\E[e^{-T\varrho}\mid I]\bigr]
  =\E_I\bigl[w_I+\E[T\mid I]\varrho-\kappa_{\beta_I}(\varrho/2)\bigr]
  =\frac{w_L+w_R}2+\frac \varrho2-\bar h(\varrho).
\]
Subtracting this from $z_v=(z_L+z_R+\varrho)/2$ proves the claim, and
$d_v\ge0$ follows since $\bar h\ge0$.
\end{proof}

\begin{lemma}\label{lem:lb-root}
Pick $\pi\in\{\mathrm L,\mathrm R\}^D$ uniformly at random and let
$v_0,\dots,v_D$ be the path to $\ell(\pi)$. Let
$\epsilon_S=\E[z_{v_D};\,\pi\text{ has at least $p$ left steps}]$ and
$\varpi=\Pr[\pi\text{ has fewer than $p$ left steps}]$. If
$\epsilon_S+\Lambda\varpi\le1/8$, then $w_{v_0}\le1-3/(128eD)$.
\end{lemma}

\begin{proof}
Taking expectations along the path, Lemma~\ref{lem:lb-node} and the
counting identity give
$d_{v_0}\ge\sum_{i<D}\E[\bar h(\varrho_{v_i})]+\E[d_{v_D}]$ and
$z_{v_0}-\E[z_{v_D}]=\frac12\sum_{i<D}\E[\varrho_{v_i}]=:A$. By convexity of $\bar h$ on $[0,\infty)$,
$\sum_i\E[\bar h(\varrho_{v_i})]\ge D\bar h(2A/D)$, and the quadratic lower bound is
used only at the point $2A/D\le2/D$. At the leaf,
$z\le\Lambda+d$, so $\E[z_{v_D}]\le\epsilon_S+\Lambda\varpi+\E[d_{v_D}]$. Since
$|S|\le k$, $z_{v_0}\le1$. If $z_{v_0}\le1-1/D$ or $\E[d_{v_D}]\ge1/4$ we
are done, since $w\le z-d$. Otherwise $A\ge1-1/D-3/8\ge1/2$, and with
$2A/D\le2$, Lemma~\ref{lem:lb-kappa} gives
$d_{v_0}\ge3A^2/(32eD)\ge3/(128eD)$.
\end{proof}

\begin{proof}[Proof of Theorem~\ref{thm:mp-lower}]
The comparison run is a randomized $p$-scan machine with $q^2$ bits. For each
$\pi$ with at least $p$ left steps, Lemma~\ref{lem:lb-hit} shows that the
output hits $\ell(\pi)$ with probability $O_p(1/q)$, and
$z_{v_D}\le k/q=2^D$, so $\E[\epsilon_S]=o(1)$. By Hoeffding's inequality,
$\varpi\le e^{-2(15p)^2/D}=e^{-225p/16}$, so $\Lambda\varpi<10^{-4}$, and
by Markov's inequality $\epsilon_S+\Lambda\varpi\le1/8$ except with
probability $o(1)$. On that event Lemma~\ref{lem:lb-root} and convexity of
$x\mapsto e^x$ give
$F^0(S)=1-e^{-w_{v_0}}\le1-e^{-1}(1+x)$ with $x=3/(128eD)$, that is,
$F^0(S)\le1-1/e-1/(10088.5\,p)$. By Lemma~\ref{lem:lb-coupling} and the
bounds on the rounding, $\E[A(S)]\le1-1/e-1/(10089p)+o(1)$, whereas
$(1-1/e-\frac1{20000p})\OPT\ge1-1/e-\frac1{20000p}-\frac{10^{-6}}p-n^{-3}$.
The first is smaller for large $q$. The expectation is over the random
instance and the algorithm's coins, so some fixed instance has the same
property.
\end{proof}

\section{Streams with insertions and deletions}\label{sec:deletions}
Each pass reads the same sequence of updates. The output must be an
independent set of elements still present after the last update. Write
$\OPT_{\rm active}$ for the maximum value of such a set.

\begin{corollary}[Bounded deletions]\label{cor:bounded-deletions}
Suppose each element is inserted at most once and at most $d$ elements
are deleted. For $0<\eps\le1/2$, the algorithm of
Theorem~\ref{thm:mp-alg} achieves expected value at least
$(1-1/e-\eps)\OPT_{\rm active}$ with one additional pass and storage
for $d$ additional identifiers. In particular, when $d=O(k)$ it uses
$O(1/\eps)$ passes and $O(k)$ words.
\end{corollary}

\begin{proof}
In the first pass, record the identifiers in all deletion updates.
On each subsequent pass over the same update sequence, forward to the
algorithm only insertions whose identifiers are absent from this list.
Every surviving element is now seen exactly once per pass. Thus the
algorithm runs on the matroid restricted to the surviving elements,
whose rank is at most $k$, and its expected output value is at least
$(1-1/e-\eps)\OPT_{\rm active}$.
\end{proof}

\begin{corollary}[Unrestricted deletions]\label{cor:unrestricted-deletions}
Any randomized algorithm using $k\polylog(n)$ bits that guarantees a
constant approximation in expectation requires $\Omega(\log\log k)$
passes in the worst case. This holds for unweighted coverage under a
partition matroid with capacity one in every part.
\end{corollary}

\begin{proof}
Take the hard bipartite matching streams of Assadi et al.~\cite{ABKNS25},
with $k$ vertices on each side. Each possible edge is a ground element,
so $n=k^2$. Put the edges at each left vertex in a part of capacity one,
and let each edge cover the single feature named by its right endpoint.
An edge insertion or deletion becomes the same update to its element.
Any matching is feasible and covers one feature per edge. Conversely,
from any feasible set $S$ of surviving edges, keep one edge per covered
right vertex. Their left endpoints are already distinct, so this gives
a matching of size exactly $f(S)$. In particular, $\OPT_{\rm active}$
equals the maximum matching size.

This reduction preserves the number of passes and uses only
$O(k\log k)$ extra bits to recover the matching. If
$\E[f(S)]\ge c\,\OPT_{\rm active}$ for a constant $c>0$, then
$f(S)\le\OPT_{\rm active}$ implies that $f(S)\ge(c/2)\OPT_{\rm active}$
with probability at least $c/2$. The dynamic matching lower bound
of~\cite{ABKNS25} applies to precisely such a constant-probability
guarantee in $O(k\polylog k)$ space.
\end{proof}

\section{Objectives that are not monotone}\label{sec:nm-overview}

Sections~\ref{sec:nm-overview}--\ref{sec:nm-card} drop the assumption that
the objective is monotone. This section fixes the model, collects the
facts about the multilinear extension that we use, and isolates the two
ingredients behind the map $C$ of Theorem~\ref{thm:nm-alg}
and Corollary~\ref{thm:nm-hard}: a comparison inequality on the algorithmic side
(Section~\ref{sec:nm-comparison}) and a hidden cut on the hardness side
(Section~\ref{sec:nm-cut-idea}). Section~\ref{sec:nm-roadmap} describes
how the remaining sections use them.

\subsection{Model}\label{sec:nm-model}
The objective is a submodular function $f:2^V\to\R_{\ge0}$. It need not be
monotone, and $f(\varnothing)$ may be positive. We call such functions
\emph{nonnegative submodular}. The constraint is a matroid $\M=(V,\I)$ of
rank $k$, and $\OPT=\max_{S\in\I}f(S)$, where the maximum is over the
independent sets of elements of the stream. The elements arrive in an order
that is fixed in advance, independently of the algorithm's random choices.
The algorithm accesses $f$ and $\M$ through value and independence
oracles, and may only ask about sets of \emph{held} elements: the elements
it currently stores, together with the arriving element. At the end it
outputs an independent set of stored elements.

Two resources matter besides memory: the number of value queries, and,
for hardness results, which sets the algorithm may query. Our hardness
results allow arbitrary computation and adaptive queries on any sets of
held elements, including dependent ones, and bound only the number of
queries. We distinguish two regimes:
\begin{itemize}
  \item \emph{polynomially many queries}, in which the algorithm makes
  $\poly(n)$ value queries in total;
  \item \emph{unlimited queries}, in which the number of queries is not
  bounded. Theorem~\ref{thm:onepass} holds in this regime, since its
  algorithms may even know the objective on all subsets of the catalogue
  in advance.
\end{itemize}
For our algorithms, memory consists of stored elements and numerical
registers, as in Section~\ref{sec:prelim}. When the oracle's answers are
rationals of $O(\log n)$ bits, every register can be rounded to $O(\log
n)$ bits at the cost of an additive error that is absorbed by the
accuracy parameters; we do not repeat this routine step. Since monotone
functions are nonnegative submodular, every hardness result for monotone
objectives also holds for nonnegative ones; in particular
Theorem~\ref{thm:onepass} shows that no ratio above $\rhostar$ is
achievable even with unlimited queries.

\subsection{The multilinear extension}\label{sec:nm-multilinear}
For $x\in[0,1]^V$, let $R(x)$ be a random set that contains each $u\in V$
independently with probability $x_u$. The \emph{multilinear extension} of
$f$ is $F(x)=\E[f(R(x))]$. It agrees with $f$ on indicator vectors
$\ind_A$, it is affine in each coordinate, and its partial derivatives are
$\partial_uF(x)=\E[f(R(x)+u)-f(R(x)-u)]$, where $A-u=A\setminus\{u\}$; they
do not depend on $x_u$. We
write $x\vee y$ and $x\wedge y$ for the coordinatewise maximum and minimum,
$\|x\|_1=\sum_ux_u$ when $x\ge0$, and $\mathcal P(\M)$ for the
\emph{independence polytope} of $\M$, the convex hull of the indicator
vectors of independent sets; it consists of the vectors $x\ge0$ with
$\sum_{u\in X}x_u\le r(X)$ for every $X\subseteq V$, where $r(X)$ is the
size of a base of $X$. If $\M$ is the uniform matroid of rank $k$, then
$\mathcal P(\M)=\{x\in[0,1]^V:\|x\|_1\le k\}$.

\begin{lemma}\label{lem:nm-facts}
Let $f$ be nonnegative submodular with multilinear extension $F$.
\begin{enumerate}[label=(\alph*)]
  \item For $u\ne w$, the derivative $\partial_uF$ is nonincreasing in
  $x_w$. Hence if $x\le y$, then $\partial_uF(x)\ge\partial_uF(y)$.
  \item For $x\in[0,1]^V$ and a direction $d\ge0$, the function $t\mapsto
  F(x+td)$ is concave wherever it is defined. For $u\ne w$, the function
  $t\mapsto F(x+t(\ind_u-\ind_w))$ is convex.
  \item If $x\in[0,1]^V$ satisfies $x_u\le p$ for every $u\notin O$, then
  $F(x\vee\ind_O)\ge(1-p)f(O)$.
  \item For every $x\in\mathcal P(\M)$, a random independent set $S\subseteq
  \{u:x_u>0\}$ with $\E[f(S)]\ge F(x)$ can be computed in polynomial time
  with value and independence queries on subsets of $\{u:x_u>0\}$.
\end{enumerate}
\end{lemma}

\begin{proof}
Since $F$ is affine in each coordinate, $\partial_w\partial_uF(x)=
\E[f(R+u+w)-f(R+u-w)-f(R-u+w)+f(R-u-w)]$ with $R=R(x)$, which is at most
$0$ by submodularity. This gives~(a), and~(b) follows because the second
derivative of $t\mapsto F(x+td)$ is $\sum_{u\ne w}d_ud_w\partial_u
\partial_wF\le0$, while that of $t\mapsto F(x+t(\ind_u-\ind_w))$ is
$-2\partial_u\partial_wF\ge0$. For~(c), let $y$ be the restriction of $x$ to
$V\setminus O$ and let $\varphi(t)=F(\ind_O+ty/p)$ for $t\in[0,1]$; the
argument stays in $[0,1]^V$ because $y\le p$. By~(b), $\varphi$ is concave,
so $\varphi(p)\ge(1-p)\varphi(0)+p\varphi(1)\ge(1-p)f(O)$, using
$\varphi(1)\ge0$; and $\varphi(p)=F(x\vee\ind_O)$. For~(d), add $k$
dummy elements that do not change $f$, and let $\M'$ be the matroid
whose independent sets are the sets $A\cup B$ with $A\in\I$, $B$ a set
of dummies, and $|A|+|B|\le k$. Giving each dummy the value
$(k-\|x\|_1)/k$ turns $x$ into a point of the base polytope of $\M'$.
Pipage rounding~\cite{CCPV11} on this polytope only moves along
directions $\ind_u-\ind_w$, along which $F$ is convex by~(b), so its
output $S'$ satisfies $\E[f(S')]\ge F(x)$; removing the dummies gives
$S$.
\end{proof}

Part~(c) is the reason why algorithms for nonnegative objectives keep the
fractional weight of every element small: the optimum loses little
when it is combined with a point of small coordinates.

\subsection{The map \texorpdfstring{$C$}{C}}\label{sec:nm-map}
For $0\le s\le 2/3$ let
\begin{equation}\label{eq:C}
  C(s)=\frac{4s(1-s)}{(2-s)^2}.
\end{equation}
Its derivative is $4(2-3s)/(2-s)^3>0$, so $C$ is increasing, and
$s-C(s)=s^3/(2-s)^2$, so $C(s)<s$ for $s>0$. Our results use the values
$C(1/2)=4/9$ and $C(\rhostar)=0.30649\ldots$. The map enters both our algorithms and
our hardness results, as we now explain.

\paragraph{From the algorithms.} Writing $\omega=1/s-1$, we have
\begin{equation}\label{eq:D}
  \frac1{C(s)}=1+\omega+\frac1{4\omega}=:D(\omega).
\end{equation}
Our algorithms prove guarantees of the following shape. A single pass,
analyzed as in the monotone case, produces a fractional \emph{seed} $z$
whose value is at least $s\,\Gamma$, where $s$ is the ratio of the
monotone analysis ($s=\rhostar$ for matroids and $s=1/2$ under a
cardinality constraint) and $\Gamma$ is a quantity defined by the pass.
For a monotone objective, $\Gamma\ge\OPT$. For a nonnegative objective, the
pass only proves $\OPT\le\Gamma+\Delta$, where $\Delta$ is the gain from
adding to the seed a set $I$ of optimal elements that the algorithm
stores but cannot identify. The comparison inequality of
Section~\ref{sec:nm-comparison} produces, without knowing $I$, a point
whose value is at least $1/D(\omega)$ times $(s\Gamma+\Delta)+\omega
s\Gamma$. For $\omega=1/s-1$ this is $\Delta+\Gamma\ge\OPT$, so the ratio is
$1/D(1/s-1)=C(s)$.

\paragraph{From the hardness results.} Section~\ref{sec:nm-cut-idea}
attaches a \emph{hidden cut} to a hard instance for monotone objectives.
If no algorithm retains more than a fraction $s$ of the value of that
instance, then no algorithm that makes few queries achieves more than
$C(s)$ on the combined instance. Thus the same map transforms the monotone
ratios into the nonmonotone ones on both sides; since the monotone ratio
over matroids is exactly $\rhostar$, the nonmonotone ratio with
polynomially many queries is exactly $C(\rhostar)$.

\subsection{The comparison inequality}\label{sec:nm-comparison}
The inequality below compares a fractional point $v$ with every
integral point $o$ at once. It refines the analysis of the double greedy
algorithm of Buchbinder, Feldman, Naor, and Schwartz~\cite{BFNS15}, which
walks from the empty set and from the full set towards a common point.
Here the walks stop at the point $v$, which lies below $x/\omega$ and so
uses only a fraction $1/\omega$ of the capacity occupied by $x$; this is
what makes room for the completion in Section~\ref{sec:nm-map}. The order
of the coordinates matters because the walk from the full set can lose
value: visiting first the coordinates with small $x_j(1-x_j)$, where
this loss is cheap, bounds the total loss by $G(v)/(4\omega)$.

Let $J$ be a finite set, $g:2^J\to\R_{\ge0}$ a nonnegative submodular
function with multilinear extension $G$, and $\omega>0$. For
$x\in[0,1]^J$ define the point $v=v(x)$ and the order of
\emph{visiting} the coordinates by
\[
  v_j=\frac{x_j}{\omega+x_j},\qquad\text{coordinates visited in
  nondecreasing order of } x_j(1-x_j).
\]
Starting from three points, $\ind_\varnothing$, $\ind_J$, and an arbitrary
comparator $o\in\{0,1\}^J$, change the coordinates one at a time in the
visiting order, setting coordinate $j$ to $v_j$; all three paths end at
$v$. Just before coordinate $j$ is changed, let $\ell_j$ be the
derivative $\partial_jG$ at the current point of the path from
$\ind_\varnothing$, and let $h_j$ be $-\partial_jG$ at the current point of
the path from $\ind_J$. The \emph{field} at $x$ is the vector $d=d(x)$ with
\[
  d_j=(1-v_j)\ell_j-v_jh_j .
\]
It depends on $x$ but not on $o$. For $1/2\le\omega\le1$, the following
inequality is due to Aggarwal and Lu~\cite[Lemma~4.1]{AL26}, who state it
for continuous DR-submodular functions. We need it also for $\omega>1$, and
include the short proof, which is the same for all $\omega>0$.

\begin{lemma}\label{lem:comparison}
For every $x\in[0,1]^J$ and every $o\in\{0,1\}^J$,
\[
  G(o)+\omega\,G(\ind_\varnothing)\le D(\omega)\,G(v)+d\cdot(o-x),
  \qquad D(\omega)=1+\omega+\frac1{4\omega}.
\]
\end{lemma}

\begin{proof}
Number the coordinates in the visiting order, and let $L^j$, $U^j$, and
$O^j$ be the points of the three paths after $j$ steps. Coordinatewise
$L^{j-1}\le O^{j-1}\le U^{j-1}$, so by Lemma~\ref{lem:nm-facts}(a) the
derivative $\partial_jG(O^{j-1})$ lies between $-h_j$ and $\ell_j$. Step $j$
decreases the value along the comparator's path by
$(o_j-v_j)\partial_jG(O^{j-1})$, which is at most $(1-v_j)\ell_j$ if
$o_j=1$ and at most $v_jh_j$ if $o_j=0$. Let $\kappa_j=x_j(1-x_j)/\omega$.
The identities $x_j(1-v_j)=\omega v_j$ and $(1-x_j)v_j=\kappa_j(1-v_j)$
show that in both cases this bound equals
\[
  d_j(o_j-x_j)+\omega v_j\ell_j+\kappa_j(1-v_j)h_j .
\]
Summing over $j$ gives $G(o)-G(v)\le d\cdot(o-x)+\omega\sum_jv_j\ell_j+
\sum_j\kappa_j(1-v_j)h_j$. The first sum telescopes along the lower path:
$\sum_jv_j\ell_j=G(v)-G(\ind_\varnothing)$. Along the upper path,
$(1-v_j)h_j=G(U^j)-G(U^{j-1})$. Since $\kappa_j$ is nondecreasing in $j$
and lies in $[0,1/(4\omega)]$, and $G\ge0$, summation by parts gives
\[
  \sum_j\kappa_j\bigl(G(U^j)-G(U^{j-1})\bigr)
  =\kappa_mG(v)-\kappa_1G(\ind_J)-\sum_{j<m}(\kappa_{j+1}-\kappa_j)G(U^j)
  \le\frac{G(v)}{4\omega},
\]
where $m=|J|$. Collecting terms proves the lemma.
\end{proof}

The point $v$ satisfies $v\le x/\omega$, so for $\omega\ge1$ it lies in
every down-closed set containing $x$; for $\omega<1$ only the scaled point
$\omega v$ does. Since the field does not depend on $o$, an algorithm that
does not know $o$ can still make the error term $d\cdot(o-x)$ small on
average: online gradient ascent on $x$, with the field as gradient,
drives the average of $d\cdot(o-x)$ to a small number for every fixed $o$.
We use the following standard form~\cite{Zin03}.

\begin{lemma}\label{lem:oga}
Let $\mathcal P\subseteq[0,1]^m$ be convex and compact, $L,\eta>0$, and
$T\ge1$. Let $P_1\in\mathcal P$, and for $t=1,\dots,T$ let $\hat h_t\in\R^m$
satisfy $\|\hat h_t\|_2\le L$, and let $P_{t+1}\in\mathcal P$ be within
Euclidean distance $\varsigma\le1$ of the projection of $P_t+\eta\hat h_t$
onto $\mathcal P$. Then for every $P^*\in\mathcal P$,
\[
  \sum_{t=1}^T\hat h_t\cdot(P^*-P_t)\le\frac{m}{2\eta}+\frac{\eta TL^2}2
  +\frac{3T\varsigma\sqrt m}{2\eta}.
\]
\end{lemma}

\begin{proof}
Let $Y_t=P_t+\eta\hat h_t$ and let $\Pi$ be the projection onto $\mathcal
P$. Projection does not increase distances to points of $\mathcal P$, and
all points of $[0,1]^m$ are within distance $\sqrt m$ of each other, so
$\|P_{t+1}-P^*\|^2\le(\|\Pi Y_t-P^*\|+\varsigma)^2\le\|Y_t-P^*\|^2+
3\varsigma\sqrt m$. Expanding $\|Y_t-P^*\|^2=\|P_t-P^*\|^2-2\eta\hat h_t\cdot
(P^*-P_t)+\eta^2\|\hat h_t\|^2$ and summing over $t$ gives
$2\eta\sum_t\hat h_t\cdot(P^*-P_t)\le\|P_1-P^*\|^2+T\eta^2L^2+3T\varsigma
\sqrt m$, and $\|P_1-P^*\|^2\le m$.
\end{proof}

With $\eta=\sqrt m/(L\sqrt T)$ and $\varsigma\le\eta L/(3\sqrt{T})$ the
bound is at most $2L\sqrt{mT}$, so the average of $\hat h_t\cdot(P^*-P_t)$
is at most $2L\sqrt{m/T}$. The polytopes we use admit linear optimization
by one or two runs of the greedy algorithm. Over such a polytope, a point
within distance $\varsigma$ of a projection is found by the Frank--Wolfe
method~\cite{FW56} with $O(m/\varsigma^2)$ linear optimization steps: the
squared distance to the projection is at most twice the excess of the
objective $\frac12\|P-Y\|^2$, and the Frank--Wolfe method reduces this
excess to $O(m/H)$ after $H$ steps.

\subsection{The hidden cut}\label{sec:nm-cut-idea}
Let $D_1$ and $D_2$ be disjoint sets of $q$ elements each. The \emph{cut
function} of the complete bipartite graph between them assigns to
$T\subseteq D_1\cup D_2$ the normalized number of edges between $T$ and its
complement,
\[
  \frac{|T\cap D_1|\,|D_2\setminus T|+|T\cap D_2|\,|D_1\setminus T|}{q^2}
  =x(1-y)+y(1-x),\quad x=\frac{|T\cap D_1|}q,\ y=\frac{|T\cap D_2|}q .
\]
It is submodular and not monotone. The set $D_1$ cuts every edge, while a
set that contains the same fraction $z$ of both sides cuts only a
fraction $2z(1-z)\le1/2$. If the partition $\{D_1,D_2\}$ is random and
hidden, a query can distinguish it only by taking noticeably different
fractions of the two sides, which a set chosen without knowledge of the
partition does with exponentially small probability. Feige, Mirrokni, and
Vondr\'ak~\cite{FMV11} used a hidden random balanced partition in this way
to show that maximizing a nonnegative submodular function without
constraints requires exponentially many queries to beat $1/2$;
Vondr\'ak's symmetry gap~\cite{Von13} develops the idea in general.

We attach such a cut to a monotone instance $g$ through the product
$xy$, which is small on one side of the cut and equals $z^2$ on a set
with fraction $z$ of both sides. Ignoring smoothing, the combined
objective is
\[
  g(S)\,(1-xy)+\beta\,\Bigl(\frac{x+y}2-xy\Bigr),
\]
for a constant $\beta\ge0$; the second term is half the cut function. Taking
all of $D_1$ keeps all of $g(S)$ and gains $\beta/2$. A set with
fraction $z$ of both sides loses a fraction $z^2$ of $g(S)$ and gains only
$\beta(z-z^2)$. Normalize the optimum of $g$ to $1$ and write $\beta=2v$.
Suppose the algorithm retains at most a fraction $s$ of the optimum of
$g$ and, unable to find the partition, takes the same fraction $z$ of both
sides. It then obtains at most
\[
  \max_{z}\bigl(s(1-z^2)+2v(z-z^2)\bigr)=s+\frac{v^2}{s+2v}
  =\frac{(s+v)^2}{s+2v},
\]
while the optimum obtains $1+v$. The ratio $(s+v)^2/((s+2v)(1+v))$ is
minimized at $v=s^2/(2-3s)$, where it equals $C(s)$.
Section~\ref{sec:nm-hardness} turns this calculation into a proof. Two
points need care: the algorithm may correlate the fraction it takes with
the value it retained, and this value is bounded by $s$ only on average.

\subsection{Roadmap}\label{sec:nm-roadmap}
Section~\ref{sec:nm-hardness} proves the hardness results of
Theorem~\ref{thm:nm-transfer}, Corollary~\ref{thm:nm-hard}, and
Theorem~\ref{thm:nm-card}. It attaches the hidden
cut to the hard instances of Theorem~\ref{thm:onepass} for matroids, and to
those of Feldman, Norouzi-Fard, Svensson, and Zenklusen~\cite{FNSZ20} for a
cardinality constraint. Section~\ref{sec:nm-matroid} proves the
algorithms of Theorem~\ref{thm:nm-alg}. A single pass, adapted from the
algorithm of Feldman et al.~\cite{FLNSZ22}, keeps $O_\eps(k)$ elements;
exhaustive search over them gives $\rhostar-\eps$, and the comparison
inequality, combined with a contraction of the matroid by the unknown set
$I$, gives $C(\rhostar)-\eps$ with polynomially many queries.
Section~\ref{sec:nm-card} proves the algorithm of
Theorem~\ref{thm:nm-card} for a cardinality constraint, which applies the
comparison inequality with $\omega=1$.

\section{Hardness for nonnegative objectives}\label{sec:nm-hardness}

This section proves Theorem~\ref{thm:nm-transfer},
Corollary~\ref{thm:nm-hard}, and the hardness part of
Theorem~\ref{thm:nm-card}. Both proofs attach the hidden cut of
Section~\ref{sec:nm-cut-idea} to the end of a hard stream for monotone
objectives. Section~\ref{sec:nm-gadget} defines the combined objective
and proves that it is submodular (Lemma~\ref{lem:nm-gadget}), that an
algorithm making few queries cannot tell on which side of the cut an
element lies (Lemma~\ref{lem:nm-hiding}), and that an algorithm that
cannot tell and that retains little of the monotone instance obtains
little of the combined optimum (Lemma~\ref{lem:nm-value}).
Section~\ref{sec:nm-hard-matroid} applies this to any family of matroids
closed under adding free elements: a monotone hardness $\sigma$ for the
family yields the hardness $C(\sigma)$ for nonnegative objectives with few
queries (Theorem~\ref{thm:nm-transfer}). Since the monotone hardness bounds
the retained value only in expectation, Lemma~\ref{lem:nm-tail} converts
it into the bound with high probability that the argument needs.
Corollary~\ref{thm:nm-hard} is the case of the instances of
Theorem~\ref{thm:onepass}. Section~\ref{sec:nm-hard-card}
applies it to the instances of Feldman, Norouzi-Fard, Svensson, and
Zenklusen~\cite{FNSZ20} for a cardinality constraint.
Section~\ref{sec:nm-separation} discusses the resulting separation between
polynomially many and exponentially many queries.

\subsection{The hidden cut}\label{sec:nm-gadget}

Let $W$ be a finite set and $g:2^W\to\R_{\ge0}$ a monotone submodular
function. Let $Z$ be a set of $2q$ new elements and $D_1\subseteq Z$ a set
of $q$ of them; write $D_2=Z\setminus D_1$. For $T\subseteq Z$ let
\[
  x=\frac{|T\cap D_1|}q,\qquad y=\frac{|T\cap D_2|}q,\qquad
  m=\frac{x+y}2,\qquad d=\frac{x-y}2 .
\]
Thus $m=|T|/(2q)$ does not depend on $D_1$, while $d$ measures how
unevenly $T$ meets the two sides. Fix a \emph{smoothing parameter}
$\delta\in(0,1/2)$ and a \emph{bonus scale} $\beta\ge0$, and define
\begin{equation}\label{eq:nm-gadget}
  P(T)=m^2-\bigl((|d|-\delta)_+\bigr)^2,\qquad
  f(S\cup T)=g(S)\bigl(1-P(T)\bigr)+\beta\bigl(m-P(T)\bigr)
\end{equation}
for $S\subseteq W$ and $T\subseteq Z$, where $a_+=\max\{a,0\}$. Without
smoothing, $P=m^2-d^2=xy$, and~\eqref{eq:nm-gadget} is the objective of
Section~\ref{sec:nm-cut-idea}. The smoothing replaces $xy$ by $m^2$ when
$|d|\le\delta$, so that $P$, and hence $f$, depends on $T$ only through
$|T|$ as long as $T$ meets both sides almost equally; this is the device
of Feige, Mirrokni, and Vondr\'ak~\cite{FMV11}. We call $T$
\emph{balanced} if $|d|\le\delta$. The \emph{comparison objective} $f^0$
is defined by~\eqref{eq:nm-gadget} with $P(T)$ replaced by $m^2$; it does
not depend on $D_1$, and $f(S\cup T)=f^0(S\cup T)$ whenever $T$ is
balanced.

We view $P$ as a function of $(x,y)\in[0,1]^2$. Let $\chi(d)=\operatorname
{sgn}(d)(|d|-\delta)_+$; it is nondecreasing and $1$-Lipschitz, and the
derivative of $((|d|-\delta)_+)^2$ is $2\chi(d)$.

\begin{lemma}\label{lem:nm-gadget}
On $[0,1]^2$ the function $P$ satisfies $xy\le P\le m^2\le1$, it is
continuously differentiable with $\partial_xP=m-\chi(d)$ and
$\partial_yP=m+\chi(d)$, and both partial derivatives are nonnegative and
nondecreasing in $x$ and in $y$. Consequently $f$ and $f^0$ are
nonnegative and submodular, and $f(\varnothing)=g(\varnothing)$.
\end{lemma}

\begin{proof}
Since $0\le(|d|-\delta)_+\le|d|$, we have $m^2-d^2\le P\le m^2$, and
$m^2-d^2=xy$. The derivatives follow from $\partial_xm=\partial_xd=1/2$ and
$\partial_ym=-\partial_yd=1/2$. They are nonnegative because $|\chi(d)|\le
|d|\le m$. Raising $x$ by $\epsilon>0$ raises $m$ and $d$ by $\epsilon/2$
and $\chi(d)$ by an amount in $[0,\epsilon/2]$, so it does not decrease
$m-\chi(d)$ or $m+\chi(d)$; raising $y$ by $\epsilon$ raises $m$ by
$\epsilon/2$ and lowers $\chi(d)$ by an amount in $[0,\epsilon/2]$, with the
same conclusion. For the comparison objective, the same holds with
$\chi\equiv0$.

Adding an element of $D_1$ to $T$ raises $x$ by $1/q$, and the resulting
increase $\Delta_xP=\int_0^{1/q}\partial_xP(x+a,y)\,da$ of $P$ is
nonnegative and nondecreasing in $x$ and $y$; the same holds for $D_2$
and $y$. In particular $P$ is nondecreasing in $T$, so $0\le1-P\le1$, and
$m-P\ge m-m^2\ge0$; hence $f\ge0$. Now let $S\subseteq S'\subseteq W$,
$T\subseteq T'\subseteq Z$, and let $u\notin S'\cup T'$. If $u\in W$, then
$f(u\mid S\cup T)=g(u\mid S)(1-P(T))$, a product of two nonnegative
factors each of which does not increase when $S\cup T$ is replaced by
$S'\cup T'$. If $u\in D_1$, then
\[
  f(u\mid S\cup T)=\frac{\beta}{2q}-\bigl(g(S)+\beta\bigr)\,\Delta_xP(x,y),
\]
where $g(S)+\beta\ge0$ is nondecreasing in $S$ and $\Delta_xP\ge0$ is
nondecreasing in $T$; so the marginal value does not increase either. The
case $u\in D_2$ is symmetric, and the same argument applies to $f^0$.
Finally $P(\varnothing)=0$ and $m(\varnothing)=0$.
\end{proof}

The objective is not monotone: $f(Z)=0$, since $x=y=1$ gives $m=P=1$.
The next lemma states that the hidden side $D_1$ is invisible to an
algorithm that makes fewer than exponentially many queries. We state it
for algorithms that may query any sets, of any size, of the elements of
$W\cup Z$, and for any rule of producing an output from the answers.

\begin{lemma}\label{lem:nm-hiding}
Fix $g$, $\beta$, $\delta$, and a deterministic algorithm that makes value
queries adaptively and then outputs a set, and suppose that it makes at
most $Q$ queries when its oracle is $f^0$. Let $D_1$ be a uniformly random
subset of $Z$ of size $q$. With probability at least
$1-2(Q+1)e^{-2q\delta^2}$, the algorithm makes the same queries, receives
the same answers, and produces the same output with oracle $f$ as with
oracle $f^0$, and the parts in $Z$ of all its queries and of its output
are balanced.
\end{lemma}

\begin{proof}
Since $f^0$ does not depend on $D_1$, the queries $X_1,\dots,X_{Q'}$ ($Q'\le
Q$) of the run with oracle $f^0$ and its output $X_{Q'+1}$ are fixed sets.
Fix one of them, let $T$ be its part in $Z$ and $t=|T|$. The number
$|T\cap D_1|$ counts the elements of $T$ among $q$ draws without
replacement from the $2q$ elements of $Z$, so its mean is $t/2$, and
$d=(|T\cap D_1|-t/2)/q$. By Hoeffding's inequality for sampling without
replacement~\cite{Hoe63}, $|d|>\delta$ with probability at most
$2e^{-2q\delta^2}$. By a union bound, with the stated probability all the
fixed sets are balanced. On this event $f$ and $f^0$ agree on every query
of the run with $f^0$, so by induction over the queries the run with $f$
coincides with it.
\end{proof}

The value of the combined objective is governed by the function
\[
  \Phi_v(s)=s+\frac{v^2}{s+2v}=\frac{(s+v)^2}{s+2v},\qquad s\ge0,\ v>0 .
\]
As computed in Section~\ref{sec:nm-cut-idea}, $\Phi_v(s)/(1+v)$ is the
ratio left to an algorithm that keeps a fraction $s$ of the monotone
optimum and takes the same fraction of both sides of the cut. Below we use
that $\Phi_v$ is continuous and increasing in $s$, and
$\min_{v>0}\Phi_v(s)/(1+v)=C(s)$ for $0<s<2/3$, attained at
$v=s^2/(2-3s)$, where $C$ is the map~\eqref{eq:C}.

\begin{lemma}\label{lem:nm-value}
Let $\beta=2v\,\OPT_g$ for some $v>0$, where $\OPT_g$ is the maximum of $g$
over a down-closed family $\I_W$ of subsets of $W$, and suppose that
$D_1$ is independent in the constraint on $W\cup Z$ together with every
set of $\I_W$. Let $S\in\I_W$ and $T\subseteq Z$.
\begin{enumerate}[label=(\alph*)]
  \item $f(S\cup T)\le(1+v)\OPT_g$.
  \item If $T$ is balanced and $g(S)\le s\,\OPT_g$, then $f(S\cup
  T)\le\Phi_v(s)\,\OPT_g$.
  \item The optimum of $f$ is at least $(1+v)(1-2\delta)\OPT_g$.
\end{enumerate}
\end{lemma}

\begin{proof}
For~(a), $1-P\le1$, and $m-P\le m-xy=\frac12(x(1-y)+y(1-x))\le\frac12$
because $x(1-y)+y(1-x)$ is the probability that exactly one of two
independent events occurs. For~(b), $P=m^2$, so $f(S\cup T)\le
\OPT_g\bigl(s(1-m^2)+2v(m-m^2)\bigr)$, and the maximum over $m$ of
$s+2vm-(s+2v)m^2$ is $s+v^2/(s+2v)$. For~(c), let $S^*\in\I_W$ satisfy
$g(S^*)=\OPT_g$ and take $S^*\cup D_1$. Here $x=1$ and $y=0$, so $m=d=1/2$
and $P=\delta-\delta^2$, which gives $f(S^*\cup D_1)=\OPT_g\bigl((1-\delta+
\delta^2)+v(1-2\delta+2\delta^2)\bigr)\ge(1+v)(1-2\delta)\OPT_g$.
\end{proof}

\subsection{From monotone to nonnegative objectives}\label{sec:nm-hard-matroid}

The construction of this section applies to any family of matroids that
allows new elements to be added freely. For a matroid $\M$ and $m\ge1$,
let $\M\oplus\mathcal F_m$ be the direct sum of $\M$ with the free matroid on
$m$ new elements: a set is independent if and only if its elements of
$\M$ form an independent set of $\M$. A family $\mathfrak F$ of matroids is
\emph{closed under free extension} if $\M\oplus\mathcal F_m\in\mathfrak F$
for every $\M\in\mathfrak F$ and $m\ge1$. The family of all matroids and the
family of partition matroids whose parts have capacity one are closed
under free extension; the family of uniform matroids is not.

We formalize monotone hardness as follows. Let $0<\sigma<1$. A family
$\mathfrak F$ has \emph{monotone hardness $\sigma$ with polynomially many
queries} if for every constant $c\ge0$ and every randomized single-pass
algorithm whose memory consists of $O(k\log^cn)$ words of $O(\log n)$ bits,
which has unbounded computation, and which makes at most $p(n)$ value and
independence queries on sets of elements it holds on every run, for a
polynomial $p$, the following holds: for infinitely many $k$ there is a
matroid $\M\in\mathfrak F$ of rank $k$, a normalized monotone submodular
function whose values are rationals of $O(\log n)$ bits, and a stream of
$n$ elements with $k\le n\le2^{o(k)}$, on which the algorithm outputs an
independent set $S$ with $\E[f(S)]<\sigma\OPT$. The family has
\emph{monotone hardness $\sigma$ with unlimited queries} if the same holds
for algorithms that make any number of queries, with $n\ge k$ and no upper
bound on $n$. The second property implies the first when its streams
have $n=2^{o(k)}$ elements. By Theorem~\ref{thm:onepass}, the
family of capacity-one partition matroids has monotone hardness $\sigma$
with unlimited queries for every $\sigma>\rhostar$: the algorithms of
that theorem know the set system in advance, which is at least as strong
as unlimited queries, its objectives are unweighted coverage functions,
and its streams have $n=k^{1+o(1)}\ge k$ elements.

\begin{restated}{thm:nm-transfer}
Let $\mathfrak F$ be a family of matroids that is closed under free
extension, let $0<\sigma<2/3$ and $\rho>C(\sigma)$, and let $c\ge0$ be a
constant. Consider randomized single-pass algorithms whose memory
consists of $O(k\log^cn)$ words of $O(\log n)$ bits and which have
unbounded computation.
\begin{enumerate}[label=(\alph*)]
  \item If $\mathfrak F$ has monotone hardness $\sigma$ with polynomially
  many queries, then for every such algorithm that makes at most $p(n)$
  value and independence queries on every run, for a polynomial $p$, there are infinitely
  many $k$, a matroid in $\mathfrak F$ of rank $k$, a normalized
  nonnegative submodular function $f$ whose values are rationals of
  $O(\log n)$ bits, and a stream of $n$ elements with $k\le n\le2^{o(k)}$,
  on which the algorithm outputs an independent set $S$ with
  $\E[f(S)]<\rho\,\OPT$.
  \item If $\mathfrak F$ has monotone hardness $\sigma$ with unlimited
  queries, then there is a constant $c_\rho>0$ such that the conclusion
  of~(a) holds for every such algorithm that makes at most $e^{c_\rho k}$
  value queries on every run, with streams of $n\ge k$ elements.
\end{enumerate}
In both cases the conclusion holds even if the algorithm may query
arbitrary sets of elements it holds, and also if it knows the matroid in
advance, provided the hypothesis holds for algorithms that know the
matroid in advance. If
the streams witnessing monotone hardness have $n=k^{O(1)}$ elements, so do
these.
\end{restated}

\noindent In particular, any monotone hardness $\sigma$ for such a
family, with polynomially many queries or with unlimited ones, bounds the
ratio for nonnegative objectives with polynomially many queries by
$C(\sigma)$. The theorem says nothing
about families that are not closed under free extension. Under a
cardinality constraint, the new elements compete with the old ones for the
same capacity, and Section~\ref{sec:nm-hard-card} needs a different
argument; there the bound obtained from a monotone hardness $s$ is
$(2s+1)^2/(6(1+s))$, which agrees with $C(s)$ only at $s=1/2$.

The proof starts from a hard instance for monotone objectives: a matroid
$\M\in\mathfrak F$ of rank $K$, a monotone function $g$, and a stream whose
optimum we denote by $\OPT_g$. It appends a hidden cut on $2K$ new
elements, which form the free part of $\M\oplus\mathcal F_{2K}$, with
$\beta$ close to $2v\OPT_g$. During the original stream the algorithm sees
only $g$. At the end of it, the algorithm has retained some elements, and
by Lemma~\ref{lem:nm-value}(b) its value is at most $\Phi_v(s)\OPT_g$ if the
retained elements are worth at most $s\OPT_g$ and its choice in the cut is
balanced. Lemma~\ref{lem:nm-hiding} ensures the latter.

To ensure the former, an expectation bound $\E[g]<\sigma\OPT_g$ does not
suffice. The function $\Phi_v$ is convex, and an algorithm may choose how
much of the cut to take after seeing how much of $g$ it retained; such an
algorithm benefits from a retained value that is spread out. For example,
a retained fraction equal to $1$ with probability $\sigma$ and to $0$
otherwise yields $\E[\Phi_v(\cdot)]/(1+v)>\sigma$ for $\sigma=\rhostar$ and
$v=\sigma^2/(2-3\sigma)$. We therefore need an upper bound on the
probability that a run retains noticeably more than $\sigma\OPT_g$. The next
lemma derives one from the expectation bound, by applying it to an
algorithm that runs many independent copies and keeps the best result.

\begin{lemma}\label{lem:nm-tail}
Let $\OPT>0$ be the optimum of an instance, $t>\sigma>0$, and $L\ge1$. Let an
algorithm output a set $S$ with $\E[f(S)]<\sigma\OPT$, and suppose that
$f(S)\ge\max_{i\le L}f(S_i)$ for independent and identically distributed
random sets $S_1,\dots,S_L$. Then
\[
  \Pr[f(S_1)>t\OPT]<1-(1-\sigma/t)^{1/L}.
\]
\end{lemma}

\begin{proof}
Let $\pi=\Pr[f(S_1)>t\OPT]$. Since $f\ge0$, $\sigma\OPT>\E[f(S)]\ge
t\OPT\cdot\Pr[\max_if(S_i)>t\OPT]=t\OPT\bigl(1-(1-\pi)^L\bigr)$. Hence
$(1-\pi)^L>1-\sigma/t$.
\end{proof}

The right-hand side tends to $0$ as $L\to\infty$ for fixed $t>\sigma$.

\begin{proof}[Proof of Theorem~\ref{thm:nm-transfer}]
\emph{Parameters.} Choose a rational $v>0$ with $\Phi_v(\sigma)<\rho(1+v)$,
which exists because $\min_v\Phi_v(\sigma)/(1+v)=C(\sigma)<\rho$. Since
$\Phi_{v'}(t)$ and $(1+v')$ are continuous in $(t,v')$, we can choose
$t>\sigma$, a rational $\theta\in(0,1)$, a rational $\delta\in(0,1/2)$, and
$\gamma>0$ with
\[
  \Phi_{v'}(t)+2\gamma<\rho(1+v')(1-2\delta)\qquad\text{for all }
  v'\in[v,(1+\theta)v],
\]
and then an integer $L$ with $(1+2v)\bigl(1-(1-\sigma/t)^{1/L}\bigr)<\gamma$.
Let $c_\rho=\delta^2/2$. Fix $c$ and an algorithm $\mathcal A$ as in~(a) or~(b),
and let $Q(n)$ be its bound on the number of value queries: $Q(n)=p(n)$
in~(a) and $Q(n)=e^{c_\rho k}$ in~(b).

\emph{The extended instance.} Given an instance for monotone objectives,
with a matroid $\M\in\mathfrak F$ of rank $K$, a function $g$, and a stream
of $n_0\ge K$ elements, and given a number $\lambda>0$, we form an instance
of rank $k=3K$ with the matroid $\M\oplus\mathcal F_{2K}\in\mathfrak F$:
append the $2K$ new elements in a fixed order; choose $D_1$, a uniformly
random half of them; and let $f$ be~\eqref{eq:nm-gadget} with $q=K$ and
$\beta=2v\lambda$. By Lemma~\ref{lem:nm-gadget}, $f$ is normalized,
nonnegative, and submodular. A set is independent if and only if its old
elements are independent, so $D_1$ is independent together with every
independent set of old elements, as Lemma~\ref{lem:nm-value} requires.

\emph{A simulator.} Define a randomized single-pass algorithm $\mathcal S$
for the monotone instances. During the stream it runs $L$ independent
copies $\mathcal A_1,\dots,\mathcal A_L$ of $\mathcal A$ on the extended
instance, and it stores every element that some copy stores. Every query
of a copy during the original stream involves old elements only; for such
a set $S$, $T=\varnothing$ and $f(S)=g(S)$, which $\mathcal S$ obtains from
its own oracle, since the copy holds the elements of $S$. Independence
queries are answered in the same way. $\mathcal S$ also maintains
$\mu=\max g(\{u\})$ over the arrivals $u$ that are not loops. After the
last arrival, $\OPT_g$ lies in $[\mu,K\mu]$, by monotonicity and
subadditivity, so the grid
\[
  \Lambda=\bigl\{\mu(1+\theta)^j:0\le j\le\lceil\log_{1+\theta}K\rceil\bigr\}
\]
contains a number $\lambda^*$ with $\OPT_g\le\lambda^*<(1+\theta)\OPT_g$,
provided $\OPT_g>0$. For every $\lambda\in\Lambda$ and every $i\le L$, one
pair at a time, $\mathcal S$ draws a fresh set $D_1^{(\lambda,i)}$ and fresh random bits for
the rest of the run, continues $\mathcal A_i$ on the new elements with the
objective defined by $\lambda$ and $D_1^{(\lambda,i)}$, answering queries
on old elements with its oracle and computing the rest
from~\eqref{eq:nm-gadget}, and obtains an output $S_{\lambda,i}$. Since
$\mathcal A_i$ cannot store an old element it has discarded, the old
elements of $S_{\lambda,i}$ were stored by $\mathcal A_i$ at the end of the
original stream; they form an independent set. $\mathcal S$ outputs the set
of old elements of largest value among all $S_{\lambda,i}$; since it runs
the continuations one at a time and keeps only the best set found so far,
its memory after the last arrival also stays within the same bound. Altogether
$\mathcal S$ makes at most $L(|\Lambda|+1)Q(n_0+2K)$ value queries for the
copies and $2n_0$ further queries to compute $\mu$; in case~(a) this is a
polynomial in $n_0$, since $|\Lambda|=O(\log K)$ and $n_0\ge K$, and in
case~(b) the number of queries is not restricted. Between
arrivals, $\mathcal S$ stores the states of $L$ copies and $\mu$, which is
$O(LK\log^c(n_0+2K))=O(K\log^cn_0)$ words since $n_0\ge K$. The processing
after the last arrival is an arbitrary computation with queries on
stored elements, which the definition of monotone hardness allows. The
values of the extended objectives are rationals of $O(\log n)$ bits, where
$n=n_0+2K$, because $\mu$ is a value of $g$ and $(1+\theta)^j$ has $O(\log K)$
bits for $j=O(\log K)$.

\emph{Retained value.} Monotone hardness, applied to $\mathcal S$, gives
infinitely many $K$ and instances on which $\E[g(\mathcal S)]<\sigma\OPT_g$,
with $n_0\le2^{o(K)}$ in case~(a);
this forces $\OPT_g>0$. Fix such an instance, and let $v'=v\lambda^*/\OPT_g
\in[v,(1+\theta)v)$, so that $\beta=2v\lambda^*=2v'\OPT_g$ for
$\lambda=\lambda^*$. The copies $S_{\lambda^*,i}$ for $i\le L$ are
independent and identically distributed, and each has the law of the
output of $\mathcal A$ on the extended instance with $\lambda=\lambda^*$ and
a uniformly random $D_1$. By Lemma~\ref{lem:nm-tail}, the output $S$ of
$\mathcal A$ on this extended instance satisfies
\[
  \Pr\bigl[g(S\cap W)>t\OPT_g\bigr]<1-(1-\sigma/t)^{1/L},
\]
where $W$ is the set of old elements.

\emph{The value of $\mathcal A$.} Fix the random bits of $\mathcal A$. By
Lemma~\ref{lem:nm-gadget} with $\chi\equiv0$, the comparison objective is
itself an instance of the problem, so $\mathcal A$ makes at most
$Q(n)$ queries in the run with $f^0$, and by Lemma~\ref{lem:nm-hiding} the
new elements of its output are balanced except with probability at most
$\eta_K=2(Q(n)+1)e^{-2K\delta^2}$. In case~(b), $Q(n)=e^{3K\delta^2/2}$ and
$\eta_K\le4e^{-K\delta^2/2}$. In case~(a), $Q(n)=p(n_0+2K)=2^{o(K)}$. In
both cases $\eta_K\to0$ as $K\to\infty$. By Lemma~\ref{lem:nm-value}(b), applied with $v'$ in
place of $v$ and $s=t$, the output satisfies $f(S)\le\Phi_{v'}(t)\OPT_g$
unless it is unbalanced or retains more than $t\OPT_g$, and by
Lemma~\ref{lem:nm-value}(a) it always satisfies $f(S)\le(1+v')\OPT_g\le
(1+2v)\OPT_g$. Averaging over $D_1$ and the random bits,
\[
  \E[f(S)]\le\OPT_g\bigl(\Phi_{v'}(t)+(1+2v)(1-(1-\sigma/t)^{1/L})
  +(1+2v)\eta_K\bigr)<\OPT_g\bigl(\Phi_{v'}(t)+2\gamma\bigr)
\]
once $K$ is so large that $(1+2v)\eta_K<\gamma$. By
Lemma~\ref{lem:nm-value}(c) and the choice of the parameters, this is less
than $\rho(1+v')(1-2\delta)\OPT_g\le\rho\OPT$, where $\OPT$, the optimum of
the extended instance, is the same for every $D_1$ by symmetry. Some
fixed $D_1$ therefore gives $\E[f(S)]<\rho\OPT$. The stream has
$n=n_0+2K\ge k$ elements, and the rank is $k=3K$.
\end{proof}

We restate Corollary~\ref{thm:nm-hard} in full; it is the case of
capacity-one partition matroids, and hence holds for general matroids.

\begin{restatedcor}{thm:nm-hard}
Let $\rho>C(\rhostar)$. There is a constant
$c_\rho>0$ such that the following holds. Let $c\ge0$ be a constant, and
consider any randomized single-pass algorithm whose memory consists of
$O(k\log^cn)$ words of $O(\log n)$ bits when the rank is $k$ and the stream
has $n$ elements, and which makes at most $e^{c_\rho k}$ value queries on
every run. For infinitely many $k$ there is a stream of $n=k^{1+o(1)}$
elements, a partition matroid of rank $k$ whose parts all have capacity
one, and a normalized nonnegative submodular function $f$ whose values are
rationals of $O(\log n)$ bits, on which the algorithm outputs an
independent set $S$ with $\E[f(S)]<\rho\,\OPT$. This holds even if the
algorithm knows the partition in advance, may query arbitrary sets of
elements it holds, and has unbounded computation.
\end{restatedcor}

\begin{proof}
Choose $\sigma$ with $\rhostar<\sigma<2/3$ and $C(\sigma)<\rho$, which is
possible since $C$ is continuous. As noted above, the family of
capacity-one partition matroids has monotone hardness $\sigma$ with
unlimited queries, with streams of $n=k^{1+o(1)}$ elements, and it is
closed under free extension, since adding a free element amounts to
adding a part of capacity one. Part~(b) of Theorem~\ref{thm:nm-transfer}
gives the claim; its streams
have $n_0+2K=k^{1+o(1)}$ elements.
\end{proof}

\subsection{Cardinality constraints}\label{sec:nm-hard-card}

For a cardinality constraint we attach the hidden cut to the hard
instances of Feldman, Norouzi-Fard, Svensson, and Zenklusen~\cite{FNSZ20},
on which no streaming algorithm with small memory retains more than about
half of the optimum. Their bound is a bound on communication, and we use
the construction directly rather than through the statement of their
theorem. Two features of the cardinality setting require changes. First,
the algorithm may spend part of its budget of $k$ elements on the old
elements, more than the old optimum uses, so the retained value must be
bounded for sets larger than the old budget. Second, the old optimum is
not an integer, so we arrange the argument so that the algorithm never
needs to know it.

\begin{theorem}\label{thm:nm-card-hard}
For every $\rho>4/9$ there are constants $c_\rho,c'_\rho>0$ such that the
following holds for infinitely many $k$, with $n=\Theta(k^5)$. Let a
randomized single-pass algorithm, on every stream of $n$ elements whose
objective is a normalized nonnegative submodular function with rational
values of $O(\log n)$ bits, output a set $S$ of at most $k$ elements with
$\E[f(S)]\ge\rho\OPT$, where $\OPT$ is the maximum over sets of at most $k$
elements. Then on some instance it uses at least $c'_\rho n/k^3$ bits of
memory or makes more than $e^{c_\rho k}$ value queries. This holds even if
the algorithm may query arbitrary sets of elements it holds and has
unbounded computation.
\end{theorem}

Since $n/k^3=\Theta(k^2)$ and $\poly(n)=\poly(k)$, no algorithm with
$k\polylog(n)$ bits and polynomially many queries achieves a ratio better
than $4/9$.

\paragraph{The communication problem.} In the problem
$\mathrm{CHAIN}_p(r)$, introduced by Cormode, Dark, and
Konrad~\cite{CDK19}, there are $p$ players. For $i<p$, player $i$ holds a
string $x^i\in\{0,1\}^r$, and for $i\ge2$, player $i$ holds an index
$t^i\in[r]$. The input is promised to satisfy either
$x^i_{t^{i+1}}=0$ for all $i<p$, or $x^i_{t^{i+1}}=1$ for all $i<p$; we
call these the \emph{$0$-case} and the \emph{$1$-case}. Player $1$ sends a
message to player $2$, who sends one to player $3$, and so on; player $p$
announces the case. Feldman et al.~\cite[Theorem~3.3]{FNSZ20} show that
every randomized protocol that announces the correct case with probability
at least $2/3$ on every input has a message of at least $r/(36p^2)$ bits.

\paragraph{The functions.} Feldman et al.~\cite[Lemma~5.1 and
Section~5.2]{FNSZ20} construct, on a ground set $W=W_1\cup\dots\cup W_p$
with $|W_i|=r$, a family of normalized monotone submodular functions
$h_\mathbf o$ indexed by $\mathbf o=(o_1,\dots,o_p)$ with $o_i\in W_i$, with
the following properties.
\begin{itemize}
  \item For every $i$, if $o_j=o'_j$ for all $j<i$, then $h_\mathbf o$ and
  $h_{\mathbf o'}$ agree on all subsets of $W_1\cup\dots\cup W_i$. For
  $i=p$, this says that $h_\mathbf o$ does not depend on $o_p$.
  \item $h_\mathbf o(\{o_1,\dots,o_p\})\ge2p-H_p$ and
  $h_\mathbf o(W)\le2p$, where $H_p$ is the $p$-th harmonic number.
  \item Every set $U\subseteq W\setminus\{o_1,\dots,o_p\}$ with $|U|\le p$
  satisfies $h_\mathbf o(U)\le p+H_p^2$ \cite[Lemma~5.3]{FNSZ20}.
\end{itemize}
These are weighted fractional coverage functions whose weights are
irrational, whereas our model requires answers of $O(\log n)$ bits. As in
Section~\ref{sec:mp-lower}, we therefore replace them by rational
functions that remain monotone and submodular and keep the properties
above up to small errors. Let
$N=pr=|W|$, let $j=|S\cap W|$, and let
\[
  h'_\mathbf o(S)=\frac{\lfloor4N^2h_\mathbf o(S)\rfloor}{4N^2}+\frac{2Nj-j^2}{N^2}.
\]
The floor changes each marginal value by less than $1/(4N^2)$ and each
second difference $h(S+u+w)-h(S+u)-h(S+w)+h(S)$ by less than $1/(2N^2)$,
while for $j<N$ the second term has marginal values at least $1/N^2$ and
second differences $-2/N^2$. Hence $h'_\mathbf o$ is normalized, monotone,
and submodular, $h_\mathbf o-1/(4N^2)\le h'_\mathbf o\le h_\mathbf o+1$,
its values are rationals of $O(\log N)$ bits, and it has the first
property above, since it depends on $S$ only through $h_\mathbf o(S)$ and
$|S\cap W|$.

The construction requires a bound on the value of sets with more than $p$
elements.

\begin{lemma}\label{lem:nm-leak}
Let $h$ be a normalized submodular function and $U$ a set of $\ell\ge p$
elements. Some $p$-element subset $U'\subseteq U$ satisfies
$h(U')\ge(p/\ell)h(U)$.
\end{lemma}

\begin{proof}
Order $U$ as $u_1,\dots,u_\ell$ and let $U'$ be a uniformly random
$p$-element subset. For $u_j\in U'$, the elements of $U'$ preceding $u_j$
form a subset of $\{u_1,\dots,u_{j-1}\}$, so by submodularity
$h(U')\ge\sum_{u_j\in U'}h(u_j\mid\{u_1,\dots,u_{j-1}\})$. Each $u_j$ lies
in $U'$ with probability $p/\ell$, so the expectation of the right-hand
side is $(p/\ell)h(U)$.
\end{proof}

\paragraph{The streams.} Fix rationals $\alpha,\delta\in(0,1/2)$, let
$q=\lfloor\alpha p\rfloor$, $k=p+q$, and $r=p^4$. Write
$W_i=\{w^i_1,\dots,w^i_r\}$. An input of $\mathrm{CHAIN}_p(r)$ defines a
stream: for $i<p$, block $i$ consists of $r$ arrivals, the $j$-th of which
is $w^i_j$ if $x^i_j=1$ and a new \emph{dummy} element otherwise; block $p$
consists of the elements of $W_p$; and $2q$ new elements $Z$ follow. Let
$o_i=w^i_{t^{i+1}}$ for $i<p$ and let $o_p\in W_p$ be arbitrary. In the
$1$-case all of $o_1,\dots,o_p$ arrive, and in the $0$-case none of
$o_1,\dots,o_{p-1}$ does. The objective is~\eqref{eq:nm-gadget} with
$g(S)=h'_\mathbf o(S\cap W)$, $\beta=2p$, and a uniformly random set $D_1$
of $q$ elements of $Z$. Dummies do not affect the objective. The stream
has $n=pr+2q=\Theta(k^5)$ elements, and by Lemma~\ref{lem:nm-gadget} the
objective is normalized, nonnegative, and submodular, with rational values
of $O(\log n)$ bits.

Define
\[
  \tau_p=\frac{(1+q/p)(p+H_p^2)+1}{2p},\qquad
  Y_p=\Bigl(1-\frac{H_p+1}{2p}\Bigr)(1-\delta)+\frac12-\delta,\qquad
  \Psi(\tau)=\tau+\frac1{4(1+\tau)} .
\]
As $p\to\infty$, $\tau_p\to(1+\alpha)/2$ and $Y_p\to3/2-2\delta$. The
function $\Psi$ equals $\Phi_{1/2}$. The computation in the proof of
Lemma~\ref{lem:nm-value}(b), with $2p$ in place of $\OPT_g$, shows that a
set whose new part is balanced and whose old part is worth at most
$2p\tau$ has value at most $2p\Psi(\tau)$, because
$\tau(1-m^2)+(m-m^2)\le\tau+1/(4(1+\tau))$.

\begin{lemma}\label{lem:nm-card-cases}
In the $0$-case, every set $S$ of at most $k$ elements satisfies
$h'_\mathbf o(S\cap W)\le2p\tau_p$. In the $1$-case, $\OPT\ge2pY_p$.
\end{lemma}

\begin{proof}
In the $0$-case, let $U=S\cap W$, so $|U|\le k<r$. Since $h'_\mathbf o$ does
not depend on $o_p$, we may assume $o_p\notin U$; and
$o_1,\dots,o_{p-1}$ do not arrive. So $U$ avoids $\{o_1,\dots,o_p\}$, and
every subset of $U$ of at most $p$ elements has $h_\mathbf o$-value at most
$p+H_p^2$. By Lemma~\ref{lem:nm-leak}, $h_\mathbf o(U)\le\max\{1,|U|/p\}
(p+H_p^2)\le(1+q/p)(p+H_p^2)$, and $h'_\mathbf o\le h_\mathbf o+1$. In the
$1$-case, the set $\{o_1,\dots,o_p\}\cup D_1$ has $k$ elements; its old
part has value at least $2p-H_p-1$, and the new part has $P=\delta-\delta^2$
and $m-P=1/2-\delta+\delta^2$. So its value is at least
$(2p-H_p-1)(1-\delta)+2p(1/2-\delta)=2pY_p$.
\end{proof}

The bound in the $0$-case holds for every output, not only on average.
Therefore, unlike in Section~\ref{sec:nm-hard-matroid}, no tail bound is
needed: an algorithm that does well in the $1$-case must exceed the bound of
the $0$-case with constant probability, and this can be tested.

\begin{proof}[Proof of Theorem~\ref{thm:nm-card-hard}]
Fix $\rho>4/9$. Since $\Psi(1/2)=2/3=(4/9)(3/2)$ and $\Psi$ is continuous,
there are $\alpha,\delta,\xi>0$ and $p_0$ with
$\rho Y_p-\Psi(\tau_p)\ge4\xi$ for all $p\ge p_0$. Let $c_\rho=\alpha
\delta^2/2$ and $L=\lceil(\ln4)/\xi\rceil$. Consider an algorithm
$\mathcal A$ as in the theorem with at most $e^{c_\rho k}$ queries, and let
$\mathsf s$ be its memory in bits.

\emph{The $1$-case.} Fix an input in the $1$-case and consider $\mathcal
A$ on its stream with a uniformly random $D_1$. Let $S$ be the output and
$U=S\cap W$, and call the run \emph{high} if $h'_\mathbf o(U)>2p\tau_p$.
As in the proof of Corollary~\ref{thm:nm-hard}, Lemma~\ref{lem:nm-hiding}
applies, and the new elements of $S$ are unbalanced with probability at
most $\eta_p=2(e^{c_\rho k}+1)e^{-2q\delta^2}$; since $k\le2p$ and $q\ge
\alpha p-1$, $\eta_p\le4e^{2\delta^2-\alpha\delta^2p}\to0$. If the run is
neither high nor unbalanced, $f(S)\le2p\Psi(\tau_p)$. Always $f(S)\le
h'_\mathbf o(U)+2p(m-P)\le2p+1+p\le4p$. Hence, using the guarantee of
$\mathcal A$ and Lemma~\ref{lem:nm-card-cases},
\[
  2p\rho Y_p\le\E[f(S)]\le2p\Psi(\tau_p)+4p\bigl(\Pr[\text{high}]+\eta_p\bigr),
\]
so $\Pr[\text{high}]\ge2\xi-\eta_p\ge\xi$ for all large $p$.

\emph{The protocol.} As in the reduction of~\cite[Section~5.5]{FNSZ20},
the players simulate $L$ independent copies of $\mathcal A$. Player $i<p$ knows the
arrivals of block $i$, and if it knows the states of the copies before
block $i$, it can process block $i$: a query of a copy involves held
elements, which lie in $W_1\cup\dots\cup W_i$ or are dummies, and the
value of such a set depends only on $o_1,\dots,o_{i-1}$, which player $i$
knows from $t^2,\dots,t^i$. Player $i$ sends the $L$ states and
$t^2,\dots,t^i$ to player $i+1$. Player $p$ processes block $p$ and the
new elements, drawing $D_1$ independently for each copy, and announces the
$1$-case if and only if some copy is high. Player $p$ knows $h'_\mathbf o$
completely, since it does not depend on $o_p$; the players have unbounded
computation, so they can evaluate the floors in the definition of
$h'_\mathbf o$.

By Lemma~\ref{lem:nm-card-cases}, in the $0$-case no copy is ever high, so
the protocol always announces the $0$-case. In the $1$-case each copy is
high with probability at least $\xi$, independently, so the protocol
announces the $1$-case with probability at least $1-(1-\xi)^L\ge
1-e^{-\xi L}\ge3/4$. The copies use shared random bits. By Newman's
theorem~\cite{New91}, the protocol can be replaced by one with private
randomness whose messages are longer by $O(\log(pr))$ bits and whose
error probability is larger by at most $1/12$, hence at most $1/3$. Each message then has at most
$L\mathsf s+O(p\log r)$ bits, so
\[
  L\mathsf s+O(p\log p)\ge\frac{r}{36p^2}=\frac{p^2}{36}.
\]
For large $p$ this gives $\mathsf s\ge p^2/(40L)$, which is at least
$c'_\rho n/k^3$ for a constant $c'_\rho>0$, since $n/k^3=\Theta(p^2)$.
\end{proof}

\subsection{Queries and the ratio}\label{sec:nm-separation}

For nonnegative objectives over matroids, Corollary~\ref{thm:nm-hard} and the
algorithm of Theorem~\ref{thm:nm-archive}, proved in
Section~\ref{sec:nm-matroid}, show that the number of queries separates
two ranges of ratios. Let $C(\rhostar)<r<\rhostar$. By
Corollary~\ref{thm:nm-hard}, for every $c\ge0$ and every algorithm with
$O(k\log^cn)$ words that makes at most $e^{c_rk}$ value queries on every
run, there are streams of $n=k^{1+o(1)}$ elements, for arbitrarily large
ranks $k$, on which its ratio is less than $r$. The algorithm of
Theorem~\ref{thm:nm-archive} stores $O_r(k)$ elements and registers and
achieves ratio $r$ on every instance with $\poly_r(n)+2^{O_r(k)}$ queries,
which is $e^{O_r(k)}$ on these streams. Hence, on the streams of
Corollary~\ref{thm:nm-hard} and at arbitrarily large ranks, $e^{\Theta_r(k)}$
queries are necessary and sufficient for ratio $r$ with memory close to
linear in $k$. The constants in the exponent depend on $r$: the constant
$c_r$ of the hardness result tends to $0$ as $r$ decreases to
$C(\rhostar)$, and the constant of the algorithm grows without bound as
$r$ increases to $\rhostar$. Every ratio below $C(\rhostar)$ is achieved
with polynomially many queries by Theorem~\ref{thm:nm-alg}, so the number
of queries needed for ratio $r$ jumps from polynomial to exponential in
$k$ at $r=C(\rhostar)$.

\section{Algorithms for nonnegative objectives over a matroid}\label{sec:nm-matroid}

This section proves the algorithmic part of Theorem~\ref{thm:nm-alg}. Both
algorithms make the same single pass, which keeps an \emph{archive} of
$O_\eps(k)$ elements, each with a fractional weight; they differ in how they
extract a solution from the archive after the pass. Exhaustive search
over the independent subsets of the archive gives $\rhostar-\eps$
(Theorem~\ref{thm:nm-archive}), and a polynomial procedure based on the
comparison inequality of Section~\ref{sec:nm-comparison} gives
$C(\rhostar)-\eps$ (Theorem~\ref{thm:nm-poly}).

\paragraph{The pass.} The pass follows the price process of Feldman, Liu,
Norouzi-Fard, Svensson, and Zenklusen~\cite{FLNSZ22}. Each arriving element
receives a \emph{weight}, an estimate of its marginal value with respect to
the current fractional archive, and a \emph{threshold}, the largest price
level at which it is spanned by earlier elements of at least that price.
If the weight sufficiently exceeds the threshold, the element is admitted
with a small fractional mass and receives a price between the two. The
admitted elements of largest price form a basis that only improves over
time.

Prices serve as a certificate for the mass admitted. A parameter $u$ fixes
the exchange rate between mass and price: when element $i$ with weight
$w_i$ is admitted with mass $a_i$, its price exceeds its threshold
$\tau_i$ by $a_iw_i/u$, so the price of its position in the basis rises by
$1/u$ per unit of weight admitted. (In the notation of~\cite{FLNSZ22},
$u=1/\alpha$.) An optimal element that is rejected has weight at most
about its threshold, so the optimum is bounded by the admitted weight plus
the total price of a basis. Conversely, a basis whose prices rose by much
must have been paid for by admitted mass. A one-variable inequality, the
\emph{profile inequality}, converts these two facts into a fractional
point of weight $\lambda$ times the bound on the optimum, for every
$\lambda$ with $\lambda(1+1/u)\le1-e^{-1/u}$; the largest such $\lambda$
over all $u$ is $\rhostar$.

Two changes adapt the process to nonnegative objectives with an
archive of size $O_\eps(k)$. First, the mass of every element is capped at
a small number $p$, so that by Lemma~\ref{lem:nm-facts}(c) the archive
destroys at most a fraction $p$ of the optimum's value. Second, the
archive keeps, for each element of the current basis, only the last $Q$
elements that held its position. Prices along a position grow
geometrically, so the forgotten elements carry little weight.

\paragraph{What the pass certifies.} For a monotone objective, every optimal
element was either admitted or had a price below its threshold, and the
analysis of~\cite{FLNSZ22} turns this into a fractional point of value
$\rhostar$ times the optimum. For a nonnegative objective, the argument
fails for optimal elements admitted at the cap $p$ and kept in the archive.
Call their set $I$. The price process does not pay for the value $\Delta$
that these elements would add at full mass, and we cannot identify $I$. We
therefore contract the matroid by $I$: we extract a fractional seed from
the archive, part of it from the contracted matroid $\M/I$, so that $I$
can be added to the seed without violating independence.

In the terms of Section~\ref{sec:nm-map}, the pass certifies the template
with $s=\lambda$ and $\Gamma=f(\varnothing)+A+\Phi^I$, where $A$ is the
total weight of the archive's mass and $\Phi^I$ is the largest total price
of an independent set of $\M/I$. Up to small errors,
Lemma~\ref{lem:nm-optbound} gives $(1-p)\OPT\le\Gamma+\Delta$,
Lemmas~\ref{lem:base} and~\ref{lem:extraction} give a seed of value at
least $\lambda\Gamma$, and Lemma~\ref{lem:residual} shows that adding $I$
to the seed gains at least $\Delta$. With exhaustive search, the seed
together with a fraction $\lambda(1-p)$ of $I$ is a feasible point worth
about $\lambda\OPT$. In polynomial time, the comparison inequality
searches for the seed and the completion by $I$ simultaneously, which
costs the factor $C(\lambda)/\lambda$.

\paragraph{Organization.} Section~\ref{sec:nm-pass} describes the pass and
its parameters. Section~\ref{sec:nm-structure} proves the structural
lemmas: level sets of prices, the bound on forgotten weight, the base
inequality, the upper bound on the optimum, and the extraction of a seed
in the contracted matroid. Sections~\ref{sec:nm-exhaustive} and~\ref{sec:nm-polyproof} prove
the two theorems, and Section~\ref{sec:nm-implementation} counts
resources.

\subsection{The pass}\label{sec:nm-pass}

\paragraph{Parameters.} Fix rationals $u\in(0,1)$ and $\lambda\in(0,1/2)$
such that
\begin{equation}\label{eq:nm-profile-cond}
  \lambda\Bigl(1+\frac1u\Bigr)\le1-e^{-1/u},
\end{equation}
and let $\mu=\lambda/u$. Writing $\alpha=1/u$, condition~\eqref{eq:nm-profile-cond}
says $\lambda\le(1-e^{-\alpha})/(1+\alpha)$, so the supremum of admissible
$\lambda$ over all $u$ is $\rhostar$, attained at the maximizer
$\alpha_\star=1.146\ldots$ of $(1-e^{-\alpha})/(1+\alpha)$. Since the
parameters must be rational, the proofs below take a rational $u$ close to
$1/\alpha_\star$ and a rational $\lambda$ slightly below $\rhostar$.
Condition~\eqref{eq:nm-profile-cond}
is equivalent to $1-\lambda-\mu\ge e^{-1/u}$; in particular $\mu<1-\lambda$.
Fix further a \emph{cap} $p\in(0,u)$, an \emph{accuracy} $\eta\in(0,\min\{p/u,
\lambda/2\}]$, and let $Q$ be the least integer with
\begin{equation}\label{eq:nm-Q}
  \frac up\cdot\frac{1+\eta}{\eta}\,(1+\eta)^{-Q}\le\eta ,
\end{equation}
so that $Q=O(\eta^{-1}\log(1/(p\eta)))$.

\paragraph{State.} Identify each element with its arrival index
$i\in\{1,\dots,n\}$. The algorithm maintains an independent set $B$, the
\emph{basis}, and a partition of the elements admitted so far into
\emph{slots}, one for each element of $B$: every admitted element either
opens a new slot or replaces an element of $B$ and continues its slot,
so each slot is a chronological chain whose last element belongs to $B$.
For each slot the algorithm stores its last $Q$ elements together with
their weights, masses, and prices; the other elements of the slot are
\emph{forgotten}. The \emph{archive} $H$ is the set of stored elements, and
$x^{(i)}\in[0,1]^V$ denotes the vector of masses of the elements of the
archive just before arrival $i$, with zeros elsewhere. The algorithm also
stores the \emph{scale} $M_i=\max\bigl(\{f(\varnothing)\}\cup\{f(\{j\}):j\le
i,\ j\text{ not a loop}\}\bigr)$. Since $\varnothing$ and nonloops are
independent, $M_i\le\OPT$.

\paragraph{Processing an arrival.} When element $i$ arrives:
\begin{enumerate}
  \item If $i$ is a loop, discard it. Otherwise update the scale and let
  $\delta_i=\eta M_i/(i+1)^2$.
  \item \emph{Weight.} If $M_i=0$, let $w_i=0$. Otherwise compute an
  estimate $\hat\partial_i$ of $\partial_iF(x^{(i)})$ with additive error at
  most $\delta_i$, with failure probability at most $\eta/(i+1)^2$
  (Section~\ref{sec:nm-implementation}), and let
  $w_i=\max\{0,\hat\partial_i-\delta_i\}$.
  \item \emph{Threshold.} If $B+i$ is independent, let $\tau_i=0$. Otherwise
  let $\tau_i$ be the smallest price of an element of the unique circuit in
  $B+i$ other than $i$.
  \item \emph{Test.} If $w_i\le(1+\eta)\tau_i$, \emph{reject} $i$: its mass
  is $a_i=0$, and its price, used only in the analysis, is
  $v_i=\min\{w_i,\tau_i\}$. Otherwise \emph{admit} $i$ with
  \[
    a_i=\min\Bigl\{p,\ \frac{u(w_i-\tau_i)}{w_i}\Bigr\},\qquad
    v_i=\tau_i+\frac{a_iw_i}u .
  \]
  If $a_i=p$ we call $i$ \emph{capped}.
  \item \emph{Update.} If $i$ is admitted and $\tau_i=0$, add $i$ to $B$
  and open a new slot for it. If $i$ is admitted and $\tau_i>0$, replace by
  $i$ an element $e$ of price $\tau_i$ on the circuit, and append $i$ to the
  slot of $e$. If the slot now holds more than $Q$ stored elements,
  forget the oldest one.
\end{enumerate}
Rejected elements are never stored. Since a slot's last element is stored,
the basis $B$ is always contained in the archive, and the thresholds can be
computed from stored information.

For the analysis we extend the masses, weights, and prices to all
arrivals: a loop has $a_i=w_i=v_i=0$, and a forgotten element keeps the
mass, weight, and price it had when it was admitted. We write
$a\in[0,p]^V$ for this vector of masses, $a^{<i}$ for its restriction to
the arrivals before $i$, and
\[
  A=\sum_ia_iw_i .
\]
Forgetting is permanent, so $x^{(i)}\le a^{<i}$.

\paragraph{Basic facts about one admission.} If $i$ is admitted, then
$w_i>(1+\eta)\tau_i\ge0$, and:
\begin{itemize}
  \item $v_i\le w_i$, with equality if $i$ is not capped. Indeed $a_iw_i/u\le
  w_i-\tau_i$, with equality unless $a_i=p$.
  \item $v_i\ge(p/u)w_i$. If $i$ is capped then $v_i\ge pw_i/u$; otherwise
  $v_i=w_i$ and $p<u$.
  \item $v_i\ge(1+\eta)\tau_i$. Indeed $v_i-\tau_i=\min\{pw_i/u,\,w_i-\tau_i\}$,
  and both terms are at least $\eta\tau_i$, because $w_i-\tau_i>\eta\tau_i$
  and $pw_i/u\ge w_i\eta\ge\eta\tau_i$ by $\eta\le p/u$.
  \item If $\tau_i=0$, then $i$ is capped, because $u(w_i-\tau_i)/w_i=u>p$.
\end{itemize}

\paragraph{The good event.} Let $\mathcal G$ be the event that every
estimate of step~2 is within $\delta_i$ of $\partial_iF(x^{(i)})$. Since the
failure probability at arrival $i$ is at most $\eta/(i+1)^2$ given the past,
$\Pr[\mathcal G]\ge1-\eta\sum_{i\ge1}(i+1)^{-2}\ge1-\eta$. On $\mathcal G$,
for every $i$,
\begin{equation}\label{eq:nm-good}
  w_i\le\bigl(\partial_iF(x^{(i)})\bigr)_+\le w_i+2\delta_i ,
  \qquad\text{and}\qquad \sum_i\delta_i\le\eta\,\OPT ,
\end{equation}
where $(t)_+=\max\{t,0\}$; the case $M_i=0$ is covered because then
$f(R+i)-f(R)\le f(\{i\})-f(\varnothing)\le0$ for every $R$. In particular,
an element with $w_i>0$ satisfies $\partial_iF(x^{(i)})\ge w_i$. The rest of
the analysis assumes $\mathcal G$.

\subsection{Structure of the pass}\label{sec:nm-structure}

\paragraph{Level sets of prices.} For $\theta>0$, let $E_\theta=\{i:v_i\ge
\theta\}$ be the set of all arrivals of price at least $\theta$, and
$E_\theta^{<i}$ its restriction to arrivals before $i$. The thresholds
locate each arrival with respect to these sets, and the admitted elements
whose price interval $(\tau_i,v_i]$ contains $\theta$ form a basis of
$E_\theta$. These facts are implicit in~\cite{FLNSZ22}; we prove them for
our process. Let
\[
  B_\theta=\{i\text{ admitted}:\tau_i<\theta\le v_i\}.
\]

\begin{lemma}\label{lem:levels}
\begin{enumerate}[label=(\alph*)]
  \item At every time and for every $\theta>0$, the set $B\cap E_\theta$
  spans the set of arrivals so far of price at least $\theta$. Consequently,
  a nonloop arrival $i$ lies in the span of $E^{<i}_\theta$ if and only if
  $\theta\le\tau_i$. (Loops have price $0$ and lie in no $E_\theta$.)
  \item For every $\theta>0$, $B_\theta$ is a base of $E_\theta$; it may
  contain forgotten elements.
  \item Let $\Phi$ be the largest total price of an independent set. Then
  $\Phi=\int_0^\infty r(E_\theta)\,d\theta$, and $\Phi$ is the total price
  of the final basis.
\end{enumerate}
\end{lemma}

\begin{proof}
(a) The set $B$ is independent throughout. We check that the invariant is
preserved when $i$ is processed; it holds trivially at the start. Since
$B$ is independent, $i$ lies in the span of $B\cap E_\theta$ if and only if
$B+i$ contains a circuit and this circuit, apart from $i$, lies in
$E_\theta$, that is, if and only if $\theta\le\tau_i$ (and $\tau_i>0$). By the
invariant, the span of $B\cap E_\theta$ is the span of $E^{<i}_\theta$,
which proves the second claim of~(a) before $i$ is processed. If $i$ is
rejected, $v_i\le\tau_i$, so $i$ joins $E_\theta$ only for
$\theta\le\tau_i$, when it is already spanned. If $i$ is admitted with
$\tau_i=0$, then $B+i$ is independent and $i$ joins $E_\theta$ exactly when
it joins $B\cap E_\theta$. If $i$ is admitted with $\tau_i>0$ and replaces
$e$, where $v_e=\tau_i<v_i$, then for $\theta\le\tau_i$ the whole circuit lies
in $E_\theta$, so $(B\cap E_\theta)-e+i$ has the same span as $B\cap
E_\theta$ and spans $i$; for $\tau_i<\theta\le v_i$ the element $e$ is not in
$E_\theta$ and the new set is $(B\cap E_\theta)+i$; for $\theta>v_i$ nothing
changes.

(b) Build $E_\theta$ by adding its elements in order of arrival. By~(a), an
element $i\in E_\theta$ increases the rank if and only if $\theta>\tau_i$. A
rejected element has $v_i\le\tau_i$, so it never increases the rank, and an
admitted element of $E_\theta$ increases it exactly when $i\in B_\theta$.
The elements that increase the rank form a base.

(c) Let $B$ be the final basis. By~(a), $|B\cap E_\theta|=r(E_\theta)$ for
every $\theta$, so $\sum_{e\in B}v_e=\int_0^\infty|B\cap E_\theta|\,d\theta=
\int_0^\infty r(E_\theta)\,d\theta$. For every independent $S$,
$\sum_{e\in S}v_e=\int_0^\infty|S\cap E_\theta|\,d\theta\le\int_0^\infty r(E_\theta)
\,d\theta$.
\end{proof}

\paragraph{Forgotten weight.} Along a slot, every element replaces its
predecessor at the predecessor's price, so prices grow by a factor of at
least $1+\eta$ from one element of the slot to the next. Since weights are
at most $u/p$ times prices, the forgotten elements of a slot carry a small
fraction of the price of its last element.

\begin{lemma}\label{lem:forgotten}
At every time, $\sum_{i\text{ forgotten}}w_i\le\eta\Phi$.
\end{lemma}

\begin{proof}
Elements are only forgotten at the end of their slot's stored window, so
the elements forgotten at any time are forgotten at the end; we bound the
final sum. Consider a slot with elements $e_1,\dots,e_N$ in order, and let
$W=v_{e_N}$. For $j<N$, $e_{j+1}$ replaced $e_j$, so $\tau_{e_{j+1}}=v_{e_j}$
and $v_{e_{j+1}}\ge(1+\eta)v_{e_j}$. Hence $v_{e_{N-j}}\le(1+\eta)^{-j}W$. The
forgotten elements are $e_{N-j}$ with $j\ge Q$, and $w\le(u/p)v$ for
admitted elements, so their weights sum to at most
\[
  \frac upW\sum_{j\ge Q}(1+\eta)^{-j}=\frac up\cdot\frac{1+\eta}\eta\,(1+\eta)^{-Q}
  W\le\eta W
\]
by~\eqref{eq:nm-Q}. The last elements of the slots form the final basis,
whose total price is $\Phi$ by Lemma~\ref{lem:levels}(c).
\end{proof}

\paragraph{The base inequality.} The weights are lower estimates of
marginal values at the moment of admission, and the archive only loses
elements, so a fractional point inside the archive's masses is worth at
least its weight.

\begin{lemma}\label{lem:base}
For every $z\in[0,1]^V$ with $z\le a$ and $z_i=0$ for $i\notin H$,
$F(z)\ge f(\varnothing)+w\cdot z$.
\end{lemma}

\begin{proof}
Since $F$ is affine in each coordinate, adding the coordinates of $z$ in
order of arrival gives $F(z)=f(\varnothing)+\sum_iz_i\,\partial_iF(z^{<i})$,
where $z^{<i}$ is the restriction of $z$ to the arrivals before $i$. Let
$z_i>0$. Then $i$ was admitted, so $w_i>0$. The elements of the final
archive that arrived before $i$ were stored at time $i$ with their
masses, so $z^{<i}\le x^{(i)}$, and Lemma~\ref{lem:nm-facts}(a)
and~\eqref{eq:nm-good} give $\partial_iF(z^{<i})\ge\partial_iF(x^{(i)})\ge
w_i$.
\end{proof}

\paragraph{An upper bound on the optimum.} Fix an independent set $O$ with
$f(O)=\OPT$; it contains no loops. Let $J=\{i\in H:a_i=p\}$ be the set of
capped elements of the final archive, and $I=O\cap J$. Let $\M/I$ be the
contraction of $\M$ by $I$: its independent sets are the sets $S$ disjoint
from $I$ with $S\cup I\in\I$, and its rank function is $r_I(X)=r(X\cup
I)-r(I)$. Let $\Phi^I$ be the largest total price of an independent set of
$\M/I$; since every independent set of $\M/I$ is independent in $\M$,
$\Phi^I\le\Phi$. Finally, let
\[
  \Delta=F(a\vee\ind_O)-F(a\vee\ind_{O\setminus I})
\]
be the change of value when the elements of $I$ are raised from mass $p$ to
mass $1$ after the rest of $O$; it may be negative.

The inequality below compares the optimum with what the pass certifies.
Raising an optimal element $i\notin I$ to mass one gains at most its
weight, and its weight is at most its price, up to the factor $1+\eta$,
unless $i$ was capped. A capped element of $O$ outside $I$ was forgotten,
and Lemma~\ref{lem:forgotten} pays for it. The elements of $I$ are
accounted for by $\Delta$.

\begin{lemma}\label{lem:nm-optbound}
$(1-p)\OPT\le f(\varnothing)+A+\Phi^I+\Delta+2\eta\Phi+4\eta\OPT$.
\end{lemma}

\begin{proof}
All masses are at most $p$, so $F(a\vee\ind_O)\ge(1-p)\OPT$ by
Lemma~\ref{lem:nm-facts}(c). We write $F(a\vee\ind_O)=F(a)+[F(a\vee
\ind_{O\setminus I})-F(a)]+\Delta$ and bound the first two terms.

First, adding the coordinates of $a$ in order of arrival,
$F(a)=f(\varnothing)+\sum_ia_i\,\partial_iF(a^{<i})$. Since $a^{<i}\ge x^{(i)}$,
Lemma~\ref{lem:nm-facts}(a) and~\eqref{eq:nm-good} give
$\partial_iF(a^{<i})\le w_i+2\delta_i$, so $F(a)\le f(\varnothing)+A+
2\sum_i\delta_i$.

Second, raise the coordinates of $O\setminus I$ from $a_i$ to $1$, one at a
time. When $i$ is raised, all other coordinates are at least those of
$a$, hence of $x^{(i)}$, so the increase is at most
$(1-a_i)(\partial_iF(x^{(i)}))_+\le(1-a_i)w_i+2\delta_i$. We bound
$(1-a_i)w_i$ according to how $i$ was processed:
\begin{itemize}
  \item if $i$ was rejected, then $w_i\le(1+\eta)\tau_i$ and
  $v_i=\min\{w_i,\tau_i\}$, so $w_i\le(1+\eta)v_i$;
  \item if $i$ was admitted and not capped, then $w_i=v_i$;
  \item if $i$ was admitted and capped, then $i\notin H$, since otherwise
  $i\in O\cap J=I$; so $i$ was forgotten.
\end{itemize}
The set $O\setminus I$ is independent in $\M/I$ and prices are nonnegative,
so the first two cases contribute at most $(1+\eta)\Phi^I\le\Phi^I+\eta\Phi$,
and the third at most $\eta\Phi$ by Lemma~\ref{lem:forgotten}. Altogether
$F(a\vee\ind_{O\setminus I})-F(a)\le\Phi^I+2\eta\Phi+2\sum_i\delta_i$.
Combining and using $\sum_i\delta_i\le\eta\OPT$ proves the lemma.
\end{proof}

\paragraph{The gain from $I$.} The quantity $\Delta$ is measured at the
final masses $a$, which dominate every point the algorithm forms from the
archive. By submodularity, adding $I$ to a smaller point gains at least as
much.

\begin{lemma}\label{lem:residual}
Let $z\le a$ with $z_i=0$ for $i\notin H$, and $0\le\zeta\le1-p$. Then
$F(z+\zeta\ind_I)\ge F(z)+\frac{\zeta}{1-p}\Delta$.
\end{lemma}

\begin{proof}
The point $z+(1-p)\ind_I$ lies in $[0,1]^V$ because $z_i\le p$ on $I$.
Enumerate $I=\{i_1,\dots,i_{|I|}\}$ and raise these coordinates one at a
time by $1-p$, both starting from $z$ and, in the definition of $\Delta$,
from $a\vee\ind_{O\setminus I}$ (whose coordinates on $I$ equal $p$). The
$j$-th steps increase the two values by $(1-p)\,\partial_{i_j}F$ at points
that, apart from coordinate $i_j$, satisfy the first $\le$ the second, so by
Lemma~\ref{lem:nm-facts}(a) the first increase is at least the second.
Summing, $F(z+(1-p)\ind_I)-F(z)\ge\Delta$. The function $t\mapsto
F(z+t\ind_I)$ is concave on $[0,1-p]$ by Lemma~\ref{lem:nm-facts}(b), so
$F(z+\zeta\ind_I)\ge(1-\frac{\zeta}{1-p})F(z)+\frac{\zeta}{1-p}F(z+(1-p)\ind_I)$,
whatever the sign of $\Delta$.
\end{proof}

\paragraph{The profile inequality.} The extraction of a seed rests on two
one-dimensional inequalities from the analysis of~\cite{FLNSZ22}, which we
state for the \emph{profile}
\[
  \phi(q)=\min\{\mu,\ (1-q)_+-\lambda\},\qquad q\ge0 .
\]
The profile is nonincreasing, $\phi(0)=\mu$ because $\mu<1-\lambda$, and
$\phi\ge-\lambda$. Both inequalities are used only in the proof of
Lemma~\ref{lem:extraction}, which bounds the weight of the best seed by a
minimax formula involving an arbitrary weight vector $\ell$. The first,
Lemma~\ref{lem:jump}, says that an admitted element pays, through its mass,
for the profile over its price interval $(\tau_i,v_i]$. The second,
Lemma~\ref{lem:profile}, says that a position of the basis whose price
rose from $0$ to $W$ is paid for by the profile integrated over its
history together with a weight $\Lambda$, whatever $\Lambda$ is; it is
the only place where condition~\eqref{eq:nm-profile-cond} enters.

\begin{lemma}\label{lem:jump}
For every admitted $i$ and $0\le\ell\le w_i$,
$u\int_{\tau_i}^{v_i}\phi(\ell/\theta)\,d\theta\le a_i(w_i-\ell-\lambda w_i)$.
\end{lemma}

\begin{proof}
For $\theta\in(\tau_i,v_i]$ we have $\theta\le v_i\le w_i$, so
$\ell/\theta\ge\ell/w_i$, and $(1-\ell/\theta)_+\le1-\ell/w_i$ (if
$\ell/\theta\ge1$, the left side is $0$ and the right side is nonnegative).
Hence $\phi(\ell/\theta)\le1-\ell/w_i-\lambda$. The interval has length
$v_i-\tau_i=a_iw_i/u$.
\end{proof}

\begin{lemma}\label{lem:profile}
For all $\Lambda,W\ge0$, $\Lambda+u\int_0^W\phi(\Lambda/\theta)\,d\theta\ge\lambda W$.
\end{lemma}

\begin{proof}
Let $\psi(\Lambda)$ be the left side. At $\Lambda=0$ it equals $u\mu W=\lambda W$. The
profile is absolutely continuous, with derivative $-1$ on
$(1-\lambda-\mu,1)$ and $0$ elsewhere, so for $\Lambda>0$
\[
  \psi'(\Lambda)=1-u\int_{(0,W)}\ind\Bigl[1-\lambda-\mu<\frac\Lambda\theta<1\Bigr]
  \frac{d\theta}{\theta}\ge1-u\log\frac1{1-\lambda-\mu}\ge0,
\]
where the last step is~\eqref{eq:nm-profile-cond} in the form
$1-\lambda-\mu\ge e^{-1/u}$. The derivative bound is uniform, so $\psi$ is
Lipschitz and nondecreasing on $[0,\infty)$.
\end{proof}

\paragraph{Extraction of a seed.} We now extract, from the archive, a
fractional point below the masses $a$ whose weight is at least $\lambda$
times $A+\Phi$, the quantity that bounds the optimum for monotone
objectives. To leave room for $I$, a fraction $\zeta$ of the point comes
from the contracted matroid $\M/I$. This costs $\zeta\lambda(1+u)(\Phi-\Phi^I)$;
the upper bound of Lemma~\ref{lem:nm-optbound} involves only $\Phi^I$, not
$\Phi$, which more than compensates when $\zeta(1+u)\le1$.

For a vector $\ell\ge0$ on the arrivals, let $\Phi_\ell$ and $\Phi^I_\ell$
be the largest $\ell$-weight of an independent set of $\M$ and of $\M/I$.

\begin{lemma}\label{lem:extraction}
For every $\zeta\in[0,1]$ there are $y\in\mathcal P(\M)$ and $y'\in\mathcal
P(\M/I)$, both zero outside $H$, such that $z=a\wedge((1-\zeta)y+\zeta y')$
satisfies
\[
  w\cdot z\ge\lambda(A+\Phi)-\zeta\lambda(1+u)(\Phi-\Phi^I)-\eta\Phi .
\]
Moreover $z\in\mathcal P(\M)$, and $y'+\ind_I\in\mathcal P(\M)$.
\end{lemma}

\begin{proof}
\emph{Step 1: a minimax formula.} Work on the set of all arrivals. For
$X\ge0$ and each coordinate, $w_i\min\{a_i,X_i\}=\min_{0\le\ell_i\le w_i}
[a_i(w_i-\ell_i)+X_i\ell_i]$, since the bracket is affine in $\ell_i$ with
values $a_iw_i$ and $X_iw_i$ at the endpoints. The function
$(y,y',\ell)\mapsto a\cdot(w-\ell)+((1-\zeta)y+\zeta y')\cdot\ell$ is
bilinear on the product of the polytopes $\mathcal P(\M)\times\mathcal
P(\M/I)$ and the box $\{0\le\ell\le w\}$, so by the minimax
theorem~\cite{vNe28},
\[
  \max_{y,y'}\,w\cdot\bigl(a\wedge((1-\zeta)y+\zeta y')\bigr)
  =\min_{0\le\ell\le w}\Bigl[a\cdot(w-\ell)+(1-\zeta)\Phi_\ell+\zeta
  \Phi^I_\ell\Bigr],
\]
where we used that a linear function attains its maximum over an
independence polytope at an independent set. Fix $\ell$ with $0\le\ell\le
w$; it remains to bound the bracket from below.

\emph{Step 2: masses pay for the profile.} Summing Lemma~\ref{lem:jump}
over admitted elements (rejected elements have $a_i=0$) and exchanging sum
and integral,
\begin{equation}\label{eq:nm-jumpsum}
  a\cdot(w-\ell)\ge\lambda A+u\int_0^\infty\sum_{i\in B_\theta}
  \phi(\ell_i/\theta)\,d\theta .
\end{equation}

\emph{Step 3: the uncontracted level sets.} Let $\Lambda_1\ge\Lambda_2\ge\dots\ge
\Lambda_k$ be the $\ell$-weights of a greedy maximum-weight independent set,
padded with zeros, so that $\Phi_\ell=\sum_j\Lambda_j$. For any independent set,
its $j$-th largest $\ell$-weight is at most $\Lambda_j$: the elements of weight
at least that value contain an independent set of size $j$, so the greedy
set contains $j$ elements of at least that weight. By
Lemma~\ref{lem:levels}(b), $B_\theta$ is independent of size
$r(E_\theta)$, and $\phi$ is nonincreasing, so
$\sum_{i\in B_\theta}\phi(\ell_i/\theta)\ge\sum_{j\le r(E_\theta)}\phi(\Lambda_j/\theta)$.
Let $W_1\ge W_2\ge\dots\ge W_k$ be the prices of the final basis, padded
with zeros; by Lemma~\ref{lem:levels}(a), $r(E_\theta)=|\{j:W_j\ge\theta\}|$.
Integrating and applying Lemma~\ref{lem:profile} to each $j$,
\begin{equation}\label{eq:nm-uncontracted}
  \Phi_\ell+u\int_0^\infty\sum_{i\in B_\theta}\phi(\ell_i/\theta)\,d\theta
  \ge\sum_j\Bigl[\Lambda_j+u\int_0^{W_j}\phi(\Lambda_j/\theta)\,d\theta\Bigr]\ge\lambda
  \sum_jW_j=\lambda\Phi .
\end{equation}

\emph{Step 4: the contracted level sets.} Since $B_\theta$ spans $E_\theta$
in $\M$, the set $B_\theta\cup I$ spans $E_\theta\cup I$, so $B_\theta$
contains a base $B'_\theta$ of $E_\theta$ in $\M/I$, with
$|B'_\theta|=r_I(E_\theta)$. On the remaining $r(E_\theta)-r_I(E_\theta)$
elements of $B_\theta$ we use $\phi\ge-\lambda$. The bases $B'_\theta$ need
not be nested in $\theta$; only their sizes enter. The argument of Step~3,
applied in $\M/I$ to the independent sets $B'_\theta$, with the greedy
weights $\Lambda'_j$ of $\M/I$ and the prices $W'_j$ of a greedy maximum-price
independent set of $\M/I$ (so that $r_I(E_\theta)=|\{j:W'_j\ge\theta\}|$ and
$\sum_jW'_j=\Phi^I$, because a greedy maximum-price independent set of
$\M/I$ contains a base of every $E_\theta$ in $\M/I$), gives
\[
  \Phi^I_\ell+u\int_0^\infty\sum_{i\in B_\theta}\phi(\ell_i/\theta)\,d\theta
  \ge\lambda\Phi^I-u\lambda\int_0^\infty\bigl(r(E_\theta)-r_I(E_\theta)\bigr)
  \,d\theta=\lambda\Phi^I-u\lambda(\Phi-\Phi^I),
\]
because $\int_0^\infty r(E_\theta)\,d\theta=\Phi$ and $\int_0^\infty r_I(E_\theta)
\,d\theta=\Phi^I$.

\emph{Step 5: combination.} Adding $(1-\zeta)$ times~\eqref{eq:nm-uncontracted},
$\zeta$ times the inequality of Step~4, and~\eqref{eq:nm-jumpsum},
\[
  a\cdot(w-\ell)+(1-\zeta)\Phi_\ell+\zeta\Phi^I_\ell\ge\lambda A+(1-\zeta)
  \lambda\Phi+\zeta\lambda\Phi^I-\zeta u\lambda(\Phi-\Phi^I)
  =\lambda(A+\Phi)-\zeta\lambda(1+u)(\Phi-\Phi^I) .
\]
Let $(y,y')$ attain the maximum in Step~1.

\emph{Step 6: restriction to the archive.} Set the coordinates of $y$ and
$y'$ outside $H$ to zero. The polytopes are closed under decreasing
coordinates, so the new vectors remain feasible. Rejected elements have
$a_i=0$, and forgotten elements lose at most $\sum_{i\text{ forgotten}}a_iw_i
\le p\eta\Phi\le\eta\Phi$ by Lemma~\ref{lem:forgotten}.

Finally, $\mathcal P(\M/I)\subseteq\mathcal P(\M)$, so $(1-\zeta)y+\zeta y'\in
\mathcal P(\M)$, and $z$ lies below it. Every independent set $S$ of $\M/I$
satisfies $S\cup I\in\I$, so $y'+\ind_I$ is a convex combination of
indicator vectors of independent sets of $\M$.
\end{proof}

Taking $\zeta=0$ in Lemma~\ref{lem:extraction} bounds $\Phi$ by a multiple
of the optimum, so the error terms $\eta\Phi$ above are small.

\begin{corollary}\label{cor:phi}
$\lambda A+(\lambda-\eta)\Phi\le\OPT$; in particular $\Phi\le2\OPT/\lambda$.
\end{corollary}

\begin{proof}
For $\zeta=0$, the point $z$ of Lemma~\ref{lem:extraction} lies in
$\mathcal P(\M)$ and in the archive. By Lemma~\ref{lem:nm-facts}(d), some
independent set has value at least $F(z)$, and by Lemma~\ref{lem:base},
$F(z)\ge f(\varnothing)+w\cdot z\ge\lambda(A+\Phi)-\eta\Phi$. Use
$\eta\le\lambda/2$.
\end{proof}

\subsection{Exhaustive search}\label{sec:nm-exhaustive}

With unlimited queries, the algorithm can examine every independent
subset of the archive. It suffices to exhibit a good fractional point in
$\mathcal P(\M)$ supported on the archive: the seed of
Lemma~\ref{lem:extraction} with $\zeta=(1-p)\lambda$, plus $\zeta\ind_I$.

\begin{theorem}\label{thm:nm-archive}
For every $\eps>0$ there is a randomized single-pass algorithm for
maximizing a nonnegative submodular function over a matroid of rank $k$
that stores $O(k\eps^{-1}\log(1/\eps))$ elements and $O(k\eps^{-1}\log(1/\eps))$
numbers, makes polynomially many queries during the pass and at most
$\exp(O(k\eps^{-1}\log(1/\eps)))$ queries after it, and outputs an
independent set $S$ with $\E[f(S)]\ge(\rhostar-\eps)\OPT$.
\end{theorem}

\begin{proof}
Run the pass and output the best independent subset of the final archive
$H$, found by enumerating all subsets of $H$. Assume $\mathcal G$, and let
$\zeta=(1-p)\lambda$. Let $y,y',z$ be as in Lemma~\ref{lem:extraction}
for this $\zeta$, and let $Z=z+\zeta\ind_I$. On $I$ we have $z\le p$, so
$Z\le\ind$; and $Z\le(1-\zeta)y+\zeta(y'+\ind_I)$, which lies in
$\mathcal P(\M)$ by Lemma~\ref{lem:extraction}. Hence $Z\in\mathcal P(\M)$,
and $Z$ is zero outside $H$. By Lemmas~\ref{lem:residual}, \ref{lem:base},
and~\ref{lem:extraction},
\[
  F(Z)\ge F(z)+\lambda\Delta\ge f(\varnothing)+\lambda(A+\Phi)-\zeta\lambda(1+u)
  (\Phi-\Phi^I)-\eta\Phi+\lambda\Delta .
\]
By Lemma~\ref{lem:nm-optbound}, $\lambda\Delta\ge\lambda(1-p)\OPT-\lambda
f(\varnothing)-\lambda A-\lambda\Phi^I-2\lambda\eta\Phi-4\lambda\eta\OPT$.
Substituting,
\[
  F(Z)\ge(1-\lambda)f(\varnothing)+\lambda(\Phi-\Phi^I)\bigl(1-\zeta(1+u)\bigr)
  +\lambda(1-p)\OPT-(1+2\lambda)\eta\Phi-4\lambda\eta\OPT .
\]
The first two terms are nonnegative, because $\zeta(1+u)<2\lambda<1$. By
Corollary~\ref{cor:phi} and $\lambda<1/2$,
\[
  F(Z)\ge\Bigl(\lambda(1-p)-\eta\Bigl(\frac{2(1+2\lambda)}\lambda+4\lambda\Bigr)\Bigr)
  \OPT\ge\Bigl(\lambda-p-\frac{6\eta}\lambda\Bigr)\OPT .
\]
By Lemma~\ref{lem:nm-facts}(d), some independent subset of $H$ has value at
least $F(Z)$, and the algorithm finds the best one. Off $\mathcal G$ the
output has nonnegative value, so $\E[f(S)]\ge(1-\eta)(\lambda-p-6\eta/
\lambda)\OPT$.

It remains to choose the parameters. We may assume $\eps\le1/20$, since
the guarantee for a smaller $\eps$ implies the one for a larger $\eps$. The
function $u\mapsto u(1-e^{-1/u})/(1+u)$ is continuous and equals $\rhostar$ at
$u=1/\alpha_\star\approx0.8725$, so there is a rational $u\in(0.85,0.9)$ at
which it is at least $\rhostar-\eps/8$. Take a rational $\lambda\in
[\rhostar-\eps/4,\ u(1-e^{-1/u})/(1+u)]$; it
satisfies~\eqref{eq:nm-profile-cond} and $\lambda>0.3$. Take $p=\eps/4$
and $\eta=\eps/100$. Then $\eta\le\min\{p/u,\lambda/2\}$, and
$\lambda-p-6\eta/\lambda\ge\rhostar-\eps/2-\eps/5$, so
$(1-\eta)(\lambda-p-6\eta/\lambda)\ge\rhostar-\eps$. The archive has at most $kQ$ elements, and
$Q=O(\eta^{-1}\log(1/(p\eta)))=O(\eps^{-1}\log(1/\eps))$. The enumeration
makes at most $2^{|H|}$ value and independence queries.
Section~\ref{sec:nm-implementation} counts the queries of the pass.
\end{proof}

\begin{remark}\label{rem:nm-deterministic}
With unlimited queries the pass can be made deterministic. The point
$x^{(i)}$ is supported on at most $kQ$ stored elements, so
$\partial_iF(x^{(i)})$ is a sum over at most $2^{kQ}$ subsets of the archive
and can be computed exactly; rounding it down to a multiple of $\delta_i$
gives~\eqref{eq:nm-good} without a failure probability. The algorithm
then uses $n\cdot2^{O(kQ)}$ queries and guarantees $(\rhostar-\eps)\OPT$ on
every stream.
\end{remark}

\begin{remark}\label{rem:nm-bracket}
Consider, with unlimited queries, the supremum of the ratios achievable
in a single pass by algorithms with $k\polylog(n)$ bits of memory, on
instances whose oracle answers have $O(\log n)$ bits, in the limit of
large rank. For both monotone and nonnegative objectives this supremum
equals $\rhostar$. It is at least $\rhostar$ by Theorem~\ref{thm:nm-archive}
as $\eps\to0$; the bound on the bit length of answers lets the registers
of Theorem~\ref{thm:nm-archive} be rounded to $O(\log n)$ bits each. It is
at most $\rhostar$ by Theorem~\ref{thm:onepass}, whose hard instances have
integer values at most $O_\eps(k\log k)$ and so satisfy the restriction on
answers.
\end{remark}

\subsection{Polynomially many queries}\label{sec:nm-polyproof}

Exhaustive search finds the point $Z=z+\zeta\ind_I$ without knowing $I$.
In polynomial time we search instead over a product polytope that
contains a seed and a candidate for $I$, and compare against the fixed
but unknown point $(y,y',\ind_I)$ through the comparison inequality. The
completion produced by the comparison inequality is $v\le x/\omega$, and
with $\omega=1/\lambda-1$ it occupies a fraction $\lambda/(1-\lambda)$ of a
basis; this fraction of the seed is extracted from the contracted matroid,
so that $I$ fits.

\paragraph{Parameters.} In addition to~\eqref{eq:nm-profile-cond}, assume
$\lambda(2+u)\le1$; for $u\le0.9$ this holds for every $\lambda\le\rhostar$,
since $2.9\rhostar<0.93$. Let
\[
  \omega=\frac1\lambda-1\ge1,\qquad\zeta=\frac{(1-p)\lambda}{1-\lambda},
\]
so that $\zeta(1+u)\le1-p\le1$, because $\lambda(1+u)\le1-\lambda$, and
$(1+\omega)\lambda=1$. By~\eqref{eq:D}, $D(\omega)=1/C(\lambda)$.

\paragraph{The search space.} Let $H$ be the final archive and $J\subseteq H$
its capped elements. We write $\M|_H$ for the restriction of $\M$ to $H$,
whose independent sets are the independent sets of $\M$ contained in $H$. A \emph{trial point} is a triple $P=(y,y',x)$ with
$y,y'\in\R^H_{\ge0}$ and $x\in[0,1]^J$, and the \emph{search polytope}
$\mathcal S$ consists of the trial points with
\[
  y\in\mathcal P(\M|_H),\qquad y'+\bar x\in\mathcal P(\M|_H),
\]
where $\bar x$ extends $x$ by zeros to $H$. A linear function $\pi\cdot y+
\pi'\cdot y'+\pi''\cdot x$ is maximized over $\mathcal S$ by two runs of the
greedy algorithm on $\M|_H$: one with weights $\pi_+$ for $y$, and one with
weights $\max\{\pi'_j,\pi''_j\}_+$, where each chosen element $j$ is assigned
to $y'$ or $x$ according to the larger of $\pi'_j$ and $\pi''_j$. To a trial point we
associate:
\begin{itemize}
  \item the \emph{seed} $z(P)=a\wedge((1-\zeta)y+\zeta y')$, a vector on $H$;
  \item the function $g_P(X)=F(z(P)+(1-p)\ind_X)$ for $X\subseteq J$, with
  multilinear extension $G_P(q)=F(z(P)+(1-p)q)$;
  \item the point $v=v(x)$ and the field $d=d(x)$ of
  Section~\ref{sec:nm-comparison}, for $g=g_P$ and the weight $\omega$;
  \item the \emph{output point} $Z(P)=z(P)+(1-p)\bar v$.
\end{itemize}
The function $G_P$ is affine in each coordinate and agrees with $g_P$ on
indicator vectors, so it is the multilinear extension of $g_P$; its mixed
second derivatives are $(1-p)^2$ times those of $F$, so $g_P$ is
submodular, and it is nonnegative. The output point is feasible:
$v\le x/\omega$, so $(1-p)\bar v\le\zeta\bar x$, and
\begin{equation}\label{eq:nm-Zfeasible}
  Z(P)\le(1-\zeta)y+\zeta(y'+\bar x)\in\mathcal P(\M|_H).
\end{equation}

\paragraph{The comparator point.} Let $y^*,y'^*$ be given by
Lemma~\ref{lem:extraction} for the value of $\zeta$ above, and
$P^*=(y^*,y'^*,\ind_I)$. It lies in $\mathcal S$, because $y'^*+\ind_I\in
\mathcal P(\M)$ and both are supported on $H$. The point $P^*$ depends on
the pass and on $O$, which are fixed during the postprocessing, but the
algorithm does not know it.

\paragraph{The field inequality.} Let $\beta(P)=w\cdot z(P)$. As a minimum of
affine functions in each coordinate, $\beta$ is concave, and the vector
$\gamma(P)$ with entries $(1-\zeta)w_i$ on $y_i$ and $\zeta w_i$ on $y'_i$ if
$(1-\zeta)y_i+\zeta y'_i<a_i$, and $0$ otherwise (and $0$ on $x$), satisfies
$\beta(P^*)\le\beta(P)+\gamma(P)\cdot(P^*-P)$. Define the \emph{search
direction}
\[
  \Upsilon(P)=\bigl((1+\omega)\gamma(P),\ d(x)\bigr),
\]
where $d(x)$ occupies the coordinates of $x$.

\begin{lemma}\label{lem:nm-field}
For every trial point $P\in\mathcal S$,
\[
  D(\omega)\,F(Z(P))\ge(1-p)\OPT-c_\lambda\eta\OPT-\Upsilon(P)\cdot(P^*-P),
\]
where $c_\lambda=4+4/\lambda+2/\lambda^2$.
\end{lemma}

\begin{proof}
Write $z=z(P)$. Lemma~\ref{lem:comparison} with the comparator $o=\ind_I$
reads $G_P(\ind_I)+\omega G_P(0)\le D(\omega)G_P(v)+d\cdot(\ind_I-x)$. Here
$G_P(v)=F(Z(P))$; $G_P(0)=F(z)\ge f(\varnothing)+\beta(P)$ by
Lemma~\ref{lem:base}; and $G_P(\ind_I)=F(z+(1-p)\ind_I)\ge f(\varnothing)+
\beta(P)+\Delta$ by Lemmas~\ref{lem:residual} and~\ref{lem:base}. Hence
\[
  D(\omega)F(Z(P))\ge\Delta+(1+\omega)\bigl(f(\varnothing)+\beta(P)\bigr)-d\cdot
  (\ind_I-x)\ge\Delta+f(\varnothing)+(1+\omega)\beta(P^*)-\Upsilon(P)\cdot(P^*-P),
\]
using the supergradient inequality for $\beta$. By
Lemma~\ref{lem:extraction} and $(1+\omega)\lambda=1$,
\[
  (1+\omega)\beta(P^*)\ge A+\Phi-\zeta(1+u)(\Phi-\Phi^I)-\eta\Phi/\lambda\ge
  A+\Phi^I-\eta\Phi/\lambda ,
\]
because $\zeta(1+u)\le1$ and $\Phi^I\le\Phi$. Lemma~\ref{lem:nm-optbound}
gives $\Delta+f(\varnothing)+A+\Phi^I\ge(1-p)\OPT-2\eta\Phi-4\eta\OPT$, and
Corollary~\ref{cor:phi} gives $(2+1/\lambda)\eta\Phi\le(4/\lambda+2/\lambda^2)
\eta\OPT$.
\end{proof}

\paragraph{The postprocessing.} The algorithm runs online gradient ascent
(Lemma~\ref{lem:oga}) on $\mathcal S\subseteq[0,1]^m$, with $m=2|H|+|J|$,
from $P_1=0$, for $T$ rounds. In round $t$ it computes $\gamma(P_t)$ exactly
and an unbiased estimate $\hat d_t$ of $d(x_t)$: each $\ell_j$ and $h_j$ is
$1-p$ times a derivative of $F$ at a point supported on $H$, and
$f(R'+j)-f(R'-j)$, where $R'-j=R'\setminus\{j\}$, for a single random set
$R'$ drawn from that point is an unbiased estimate of the derivative. With
$\hat\Upsilon_t=((1+\omega)\gamma(P_t),\hat d_t)$, it computes $P_{t+1}$ by the Frank--Wolfe method as in
Section~\ref{sec:nm-comparison}. Before the first round it draws
$t^\circ$ uniformly from $\{1,\dots,T\}$; at the end it rounds $Z(P_{t^\circ})$
by Lemma~\ref{lem:nm-facts}(d), which applies by~\eqref{eq:nm-Zfeasible},
and outputs the resulting independent set.

\begin{theorem}\label{thm:nm-poly}
For every $\eps>0$ there is a randomized single-pass algorithm for
maximizing a nonnegative submodular function over a matroid of rank $k$
that stores $O(k\eps^{-1}\log(1/\eps))$ elements and
$O(k\eps^{-1}\log(1/\eps))$ numbers, makes polynomially many value and
independence queries, and outputs an independent set $S$ with
$\E[f(S)]\ge(C(\rhostar)-\eps)\OPT$, where $C(\rhostar)=0.30649\ldots$.
\end{theorem}

\begin{proof}
Assume $\mathcal G$ and fix the pass. Let $M=\max\{M_n,\ \max_{j\in H}f(\{j\})\}
\le\OPT$; if $M=0$ then $f\equiv0$ on the independent sets of the stream, by
subadditivity, and there is nothing to prove. Every derivative of $F$ at a
point supported on $H$ lies in $[-(|H|+2)M,M]$, because $f(X)\le
f(\varnothing)+\sum_{e\in X}f(\{e\})$; also $w_i\le M$. Hence every entry of
$\hat\Upsilon_t$ has absolute value at most $(1+\omega)(|H|+2)M$, and
$\|\hat\Upsilon_t\|_2\le L:=\sqrt m(1+\omega)(|H|+2)M$. The algorithm knows
$M$ and applies Lemma~\ref{lem:oga} to the vectors $\hat\Upsilon_t$ with
step size $\eta_{\rm OGA}=\sqrt m/(L\sqrt T)$, Frank--Wolfe accuracy
$\delta_{\rm FW}\le\eta_{\rm OGA}L/(3\sqrt T)$ (the accuracy called $\delta$ in
Lemma~\ref{lem:oga}), and $T=\lceil(2L\sqrt m/(\eta M))^2\rceil$ rounds:
\[
  \frac1T\sum_{t=1}^T\hat\Upsilon_t\cdot(P^*-P_t)\le2L\sqrt{\frac mT}\le\eta M\le
  \eta\OPT .
\]
Given the pass and $P_1,\dots,P_t$, the estimate $\hat\Upsilon_t$ has
expectation $\Upsilon(P_t)$, and $P^*$ is fixed; so taking expectations over the
postprocessing, $\frac1T\sum_t\E[\Upsilon(P_t)\cdot(P^*-P_t)]\le\eta\OPT$. By
Lemma~\ref{lem:nm-field}, averaged over $t$,
\[
  D(\omega)\,\E\bigl[F(Z(P_{t^\circ}))\bigr]\ge(1-p-(c_\lambda+1)\eta)\OPT ,
\]
and rounding does not decrease the expected value. Off $\mathcal G$ the
output has nonnegative value. Since $1/D(\omega)=C(\lambda)$,
\[
  \E[f(S)]\ge(1-\eta)\,C(\lambda)\,\bigl(1-p-(c_\lambda+1)\eta\bigr)\OPT .
\]
Given $\eps\le1/20$ (larger $\eps$ follow), choose rational $u\in(0.85,0.9)$
and $\lambda\in[\rhostar-\eps/4,\ u(1-e^{-1/u})/(1+u)]$ as in the proof of
Theorem~\ref{thm:nm-archive}; then~\eqref{eq:nm-profile-cond} and
$\lambda(2+u)\le1$ hold, and $\lambda>0.3$. The derivative of $C$ is
$4(2-3s)/(2-s)^3$, which decreases from $1$ at $s=0$, so $C$ is
$1$-Lipschitz on $[0,2/3]$ and $C(\lambda)\ge C(\rhostar)-\eps/4$. Take
$p=\eps/4$ and $\eta=\eps/200$. Since $\lambda>0.3$ gives $c_\lambda+1<41$,
we have $(1-\eta)(1-p-(c_\lambda+1)\eta)\ge1-0.47\eps$, and since
$C(\lambda)<1/2$ the bound is at least $C(\lambda)-0.24\eps\ge
C(\rhostar)-\eps$. The archive has $kQ=O(k\eps^{-1}\log(1/\eps))$ elements,
and the postprocessing stores $O(m)$ numbers. Queries are counted in
Section~\ref{sec:nm-implementation}.
\end{proof}

\subsection{Implementation and resources}\label{sec:nm-implementation}

\paragraph{Estimates during the pass.} At arrival $i$ the algorithm
estimates $\partial_iF(x^{(i)})=\E[f(R+i)-f(R)]$, where $R=R(x^{(i)})$ is a
random subset of the archive. Each sample $f(R+i)-f(R)$ lies in
$[-(|R|+1)M_i,M_i]$, because $f(R+i)-f(R)\le f(\{i\})-f(\varnothing)\le M_i$
and $f(R)\le f(\varnothing)+\sum_{e\in R}f(\{e\})$. With $|R|\le kQ$, Hoeffding's
inequality~\cite{Hoe63} shows that the average of
$N_i=O\bigl((kQ)^2(i+1)^4\eta^{-2}\log((i+1)/\eta)\bigr)$ independent samples
is within $\delta_i=\eta M_i/(i+1)^2$ of the expectation with probability at
least $1-\eta/(i+1)^2$. Each sample takes two value queries on held
elements. The threshold needs the fundamental circuit of $i$ with respect
to $B$, which consists of $i$ and the elements $e\in B$ with $B-e+i\in\I$; this
takes at most $k+1$ independence queries.

\paragraph{Queries and memory.} The pass makes $\sum_iO(N_i+k)=
\poly(n,k,1/\eta)$ queries. It stores at most $kQ$ elements, each with its
weight, mass, price, and slot, and the scale $M_i$: $O(kQ)$ elements and
numbers. The exhaustive postprocessing of Theorem~\ref{thm:nm-archive}
enumerates subsets of $H$ one at a time and keeps the best one found. The
postprocessing of Theorem~\ref{thm:nm-poly} keeps the current trial point,
the Frank--Wolfe iterate, and the current estimates, $O(m)=O(kQ)$ numbers in
all, and makes $O(m)$ value queries per round for the estimates, $T=
\poly(k,1/\eta)$ rounds, $\poly(k,1/\eta)$ greedy runs of $O(m)$ independence
queries per Frank--Wolfe projection, and polynomially many queries for the
final rounding.

\begin{remark}
The postprocessing of Theorem~\ref{thm:nm-poly} is polynomial, but of high
degree: each of the $T=\Theta(m^4(1+\omega)^2/\eta^2)$ rounds solves a
projection to accuracy $\delta_{\rm FW}=\Theta(\sqrt m/T)$ with
$O(m/\delta_{\rm FW}^2)$ greedy runs. Exact projections onto the search polytope, which can be
computed by submodular function minimization, or a projection-free online
method would reduce the degree; we have not optimized it.
\end{remark}

\section{A \texorpdfstring{$4/9$}{4/9} algorithm under a cardinality constraint}\label{sec:nm-card}

This section proves the algorithmic half of Theorem~\ref{thm:nm-card}.
Throughout, $f:2^V\to\R_{\ge0}$ is nonnegative submodular, the feasible
sets are the sets of at most $k\ge1$ elements, and $\OPT>0$ (otherwise
every output is optimal).

\begin{theorem}\label{thm:nm-card-alg}
For every $0<\eps<1$ there is a randomized single-pass algorithm that
outputs a set $S$ of at most $k$ stored elements with
$\E[f(S)]\ge(4/9-\eps)\OPT$. It stores $O(k\log(2k))$ elements and
numbers, where the constant in the $O$ is
$\exp(O(\eps^{-6}\log^2(1/\eps)))$, and it makes a number of value queries
and performs a number of operations polynomial in $n$ and $k$ for fixed
$\eps$.
\end{theorem}

\paragraph{From $1/2$ to $4/9$.} For a monotone objective, threshold
algorithms~\cite{BMKK14} achieve $1/2-\eps$: an element is kept if its
marginal value exceeds a threshold, and every optimal element that was
discarded is paid for by the kept elements, whose marginal values exceeded
the same threshold. For a nonnegative objective, we keep every admitted
element only with a small fractional weight $p$, so that by
Lemma~\ref{lem:nm-facts}(c) adding the optimum to the resulting
fractional \emph{seed} $x$ loses only a factor $1-p$. The same payment
argument then shows $\OPT\lesssim U+B$, where $B$ is the value of $x$ and
$U$ is its value after the set $I$ of optimal elements that were admitted is
raised to weight one. The algorithm cannot identify $I$, but
Lemma~\ref{lem:comparison} with $\omega=1$ produces, from a gradient
ascent that never refers to $I$, a point of value at least
$(U+B)/D(1)=\frac49(U+B)$. In the terms of Section~\ref{sec:nm-map},
the monotone ratio is $s=1/2$, the quantity $\Gamma$ is twice the value
$B$ of the seed, and $\Delta=U-B$ is the gain from raising $I$; the
inequality $\OPT\le\Gamma+\Delta$ is $\OPT\lesssim U+B$, and the weight
$\omega=1/s-1=1$ turns it into the ratio $C(1/2)=1/D(1)=4/9$.

\paragraph{Leaving room for $I$.} The completion adds up to $|I|$ units of
weight to $x$. This is only feasible if the seed leaves room for the
optimal elements that it already contains, that is, if $\|x\|_1+|I|$ is
at most about $k$. A single threshold does not achieve this: the kept
elements can use the whole budget. We therefore give each price range
(\emph{bin}) a batch of limited weight. When a batch is full, further
elements in its price range are skipped, and every optimal element skipped
in this way must later be paid for by a batch of the same price. Whether
to reopen a full bin, starting a new batch, should depend on how many
optimal elements of about that price remain unpaid, which the algorithm
cannot know. The right rule refers to the optimum: reopen a full bin
exactly when there are enough optimal elements of about its price, with
small remaining marginal value, to pay for a new batch. Decisions are
needed only at a bounded number of \emph{checkpoints}, which depends on
$\eps$ but not on $n$ or $k$, and at each checkpoint there are at most
$2^\ell$ choices for a constant number $\ell$ of bins. The algorithm
therefore runs all patterns of decisions in parallel, a constant number of
\emph{histories}, and stores the union of their admitted elements. The
analysis follows the history that the rule referring to the optimum would
have produced, and the postprocessing, which tries every history, does at
least as well. The checkpoints are placed so that the marginal values of
the skipped optimal elements change little between consecutive
decisions.

\paragraph{Organization.} Section~\ref{sec:card-copies} replaces
elements by copies. Section~\ref{sec:card-alg} describes the pass on a
fixed scale and the postprocessing. Section~\ref{sec:card-residual}
defines residuals and proves the two inequalities that control them.
Section~\ref{sec:card-trace} selects the branch, and
Section~\ref{sec:card-accounting} proves $U+B\ge(1-O(\zeta))\OPT$ on it.
Section~\ref{sec:card-proof} completes the proof of
Theorem~\ref{thm:nm-card-alg}, and Section~\ref{sec:card-unlimited}
discusses unlimited queries.

\subsection{Copies}\label{sec:card-copies}
Fix an accuracy $0<\zeta\le1/100$ and an integer $c$ (chosen in
Section~\ref{sec:card-alg}). We process each arriving element $u$ as $c$
consecutive \emph{copies} $(u,1),\dots,(u,c)$, and write $\widehat V$ for
the set of copies. For $y\in[0,1]^{\widehat V}$ let $\pi y\in[0,1]^V$
average the copies of each element, $(\pi y)_u=\frac1c\sum_{i}y_{(u,i)}$.
The \emph{copy objective} is $\hat g(A)=F(\pi\ind_A)$ for
$A\subseteq\widehat V$, and we write $\widehat F(y)=F(\pi y)$. Let
$\bar k=ck$ be the \emph{copy budget}. The analysis pays for each batch
of admitted weight $w$ with $w$ skipped optimal copies; for this to make
sense when $k$ is small, the weight $w$ of a batch, a small fraction of
the budget, must still be an integer of size at least one. Replacing each
element by $c$ copies multiplies the budget by $c$ and achieves this.

\begin{lemma}\label{lem:card-copies}
\begin{enumerate}[label=(\alph*)]
  \item $\hat g$ is nonnegative submodular, and $\widehat F$ is its
  multilinear extension.
  \item If $\|y\|_1\le \bar k$, then $\pi y\in\mathcal P(\M)$ for the uniform
  matroid $\M$ of rank $k$; hence a random set $S$ of at most $k$ elements
  of $\{u:(\pi y)_u>0\}$ with $\E[f(S)]\ge\widehat F(y)$ can be computed in
  polynomial time.
  \item For every $y\in[0,1]^{\widehat V}$,
  $\widehat F(y)\le(1+\|y\|_1/\bar k)\OPT$.
\end{enumerate}
\end{lemma}

\begin{proof}
(a) Each coordinate of $\pi y$ is a linear form in the copies of one
element, and $F$ is affine in each coordinate, so $\widehat F$ is affine in
each coordinate of $y$. It agrees with $\hat g$ on indicator vectors, and a
function that is affine in each coordinate is determined by its values on
$\{0,1\}^{\widehat V}$, so $\widehat F$ is the multilinear extension of
$\hat g$. For distinct copies $e=(u,i)$ and $e'=(u',i')$,
$\partial_e\partial_{e'}\widehat F=c^{-2}\partial_u\partial_{u'}F\le0$ if
$u\ne u'$, and $=0$ if $u=u'$ because $F$ is affine in $x_u$. Since
$\hat g(A+e+e')-\hat g(A+e)-\hat g(A+e')+\hat g(A)=\partial_e\partial_{e'}
\widehat F(\ind_A)$, $\hat g$ is submodular; it is nonnegative because
$f$ is. (b) $\|\pi y\|_1=\|y\|_1/c\le k$; apply
Lemma~\ref{lem:nm-facts}(d). (c) For disjoint sets $A,A'$,
submodularity and $f(\varnothing)\ge0$ give $f(A\cup A')\le f(A)+f(A')$.
Splitting a nonempty set $R$ into at most $\lceil|R|/k\rceil<1+|R|/k$ sets
of at most $k$ elements gives $f(R)\le(1+|R|/k)\OPT$, which also holds for
$R=\varnothing$. Take $R=R(\pi y)$, whose expected size is $\|y\|_1/c$.
\end{proof}

Fix an optimal set $O^*$, $|O^*|\le k$, $f(O^*)=\OPT$, and let
$O\subseteq\widehat V$ be the set of all copies of its elements. Then
$|O|\le \bar k$ and $\hat g(O)=\OPT$.

\subsection{The algorithm}\label{sec:card-alg}
\paragraph{Parameters.} Table~\ref{tab:card-params} lists the
parameters; all of them depend only on $\zeta$, except $\bar k=ck$. Let $\ell$
be the least integer with $\zeta(1+\zeta)^\ell\ge1/\zeta$, so that
$\ell=O(\zeta^{-1}\log(1/\zeta))$. The parameters satisfy
\begin{equation}\label{eq:card-params}
  \ell w\le\zeta \bar k,\qquad w\ge\frac{\zeta \bar k}{2\ell}\ge1,\qquad
  \zeta \bar k\ge2,\qquad \nu\le\zeta^2,\qquad
  \vartheta\le\frac{\zeta^4}{4\ell},\qquad \nu,p\le\frac{\vartheta}{200},
\end{equation}
and $w/p$ is an integer. Indeed $w=\lfloor\zeta \bar k/\ell\rfloor$ and
$\zeta \bar k/\ell\ge\zeta c/\ell\ge2$, so $w\ge\zeta \bar k/(2\ell)$; and
$\zeta \bar k\ge\zeta c\ge2$.

\begin{table}[t]
\centering\small
\renewcommand{\arraystretch}{1.2}
\begin{tabular}{@{}lll@{}}
\toprule
Symbol & Meaning & Value\\
\midrule
$\zeta$ & accuracy & at most $1/100$\\
$\ell$ & number of bins & least integer with $\zeta(1+\zeta)^\ell\ge1/\zeta$\\
$c$ & copies per element & $\lceil2\ell/\zeta\rceil+2$\\
$\bar k$ & copy budget & $ck$\\
$w$ & weight of a batch & $\lfloor\zeta \bar k/\ell\rfloor$\\
$\vartheta$ & value step between checkpoints & $\zeta^4/(2000\ell)$\\
$\nu$ & accuracy of estimates & $\vartheta/200$\\
$p$ & weight of one admission & $1/\lceil200/\vartheta\rceil$\\
$\Lambda$ & scale, a guess of $\OPT$ & a power of two\\
$q_j$ & lower price of bin $j$ & $\zeta(1+\zeta)^j\Lambda/\bar k$, $0\le j\le\ell$\\
$\gamma$ & final scaling & $1/(1+3\zeta)$\\
\bottomrule
\end{tabular}
\caption{Parameters of the algorithm of Section~\ref{sec:nm-card}.}
\label{tab:card-params}
\end{table}

\paragraph{Histories.} The pass runs a number of \emph{histories} for each
scale $\Lambda$. A history has a \emph{seed} $x\in\{0,p\}^{\widehat V}$,
initially $0$; a \emph{gain counter} $\phi$, initially $0$; and, for each
bin $j\in\{0,\dots,\ell-1\}$ (prices in $[q_j,q_{j+1})$), a \emph{current
batch}, which records the weight admitted to the bin since the batch was
opened. A batch is \emph{full} when this weight is $w$. When a copy $e$
arrives, the history obtains an estimate $m$ of
$(\partial_e\widehat F(x))_+$ (Section~\ref{sec:card-proof} describes
how) and acts as follows.
\begin{enumerate}
  \item If $m<q_0$, \emph{ignore} $e$.
  \item If $m\ge q_\ell$, \emph{admit} $e$; it is a \emph{high} admission.
  \item If $q_j\le m<q_{j+1}$: if the current batch of bin $j$ is not
  full, admit $e$ into it; otherwise \emph{skip} $e$.
\end{enumerate}
Admitting $e$ sets $x_e=p$ and adds $pm$ to $\phi$; an admission into bin
$j$ also adds $p$ to the weight of its batch. Coordinates of $x$ never
decrease. If $\phi\ge\Lambda$ after an admission, the history \emph{stops}:
it ignores the rest of the stream, and its seed is final.

A \emph{checkpoint} occurs right after an admission that fills a batch or
that increases $\lfloor\phi/(\vartheta\Lambda)\rfloor$ (one checkpoint if
both happen). At a checkpoint the history is replaced by one history for
every set $Z$ of currently full bins such that the total weight committed
so far, including $w|Z|$, is at most $\bar k$; in the history for $Z$, the
current batch of each bin in $Z$ is \emph{committed} and a new empty batch
is opened in that bin, while every other full bin stays \emph{closed} and
keeps skipping. All new histories inherit the seed and the counter.
Committing a batch does not remove its admissions from the seed.

The \emph{archive} $H$ of the scale is the set of copies admitted by at
least one of its histories. The algorithm stores, for each history, its
seed, counter, and batches, and stores the elements of $H$.

\begin{lemma}\label{lem:card-mass}
Along every history, $\|x\|_1\le W+\ell w+\zeta \bar k+p$, where $W$ is
the weight committed so far; in particular $\|x\|_1\le(1+3\zeta)\bar k$. A
history passes at most $1/\vartheta+1+2\ell/\zeta+\ell$ checkpoints, so each
scale has at most $2^{\ell(1/\vartheta+2+2\ell/\zeta+\ell)}=
\exp(O(\zeta^{-6}\log^2(1/\zeta)))$ histories, and each history admits at
most $(1+3\zeta)\bar k/p$ copies.
\end{lemma}

\begin{proof}
The weight of $x$ consists of committed batches (weight $W$), the
current batches (at most $\ell w$), and high admissions. Each high
admission adds at least $pq_\ell\ge p\Lambda/(\zeta \bar k)$ to $\phi$, and all
of them except possibly the last happen while $\phi<\Lambda$, so their
weight is less than $\zeta \bar k+p$. Since $W\le \bar k$, $\ell w\le\zeta \bar k$, and
$p\le1\le\zeta \bar k$, we get $\|x\|_1\le(1+3\zeta)\bar k$. Each checkpoint
caused by $\phi$ increases $\lfloor\phi/(\vartheta\Lambda)\rfloor$, which is
less than $1/\vartheta$ before the stop, so there are at most $1/\vartheta+1$
of them. Each filling fills a distinct batch, which is either committed
(at most $\bar k/w\le2\ell/\zeta$ batches) or current (at most $\ell$). There
are at most $2^\ell$ branches per checkpoint.
\end{proof}

\paragraph{Postprocessing.} For every scale, every final seed $x$, and every
integer $0\le r\le\min(\bar k,|H|)$, the algorithm considers the function
$g_x(A)=\widehat F(x\vee\ind_A)$ on $A\subseteq H$. It is nonnegative
submodular, and its multilinear extension is
$G_x(y)=\widehat F(x+(\ind-x)\circ y)$, where $\circ$ is the
coordinatewise product. Let $\mathcal Q_r=\{y\in[0,1]^H:\|y\|_1\le r\}$.
The algorithm runs projected gradient ascent on $\mathcal Q_r$ with the
field of Lemma~\ref{lem:comparison} for $g_x$ and $\omega=1$: starting from
$P_1=0$, it sets $P_{t+1}$ to the projection of $P_t+\eta\hat d_t$ onto
$\mathcal Q_r$, where $\hat d_t$ is an unbiased estimate of the field
$d(P_t)$ computed with fresh random samples, for $T$ rounds. It picks a
round $\tau$ uniformly at random, sets $v=v(P_\tau)$ (so
$v_j=(P_\tau)_j/(1+(P_\tau)_j)$) and $z=x+(\ind-x)\circ v$, and rounds
$\gamma z$ by Lemma~\ref{lem:card-copies}(b). It also rounds $\gamma x$.
The output is the candidate of largest value, evaluated exactly.

\subsection{Residuals}\label{sec:card-residual}
Fix the scale $\Lambda$ with $\OPT\le\Lambda\le2\OPT$, and let $H$ be its
archive. Let $I=O\cap H$ and let $T=O\setminus H$; the elements of $T$
are \emph{tokens}. Fix an order on $T$, and write $T_{<o}$ and $T_{\le o}$
for the tokens before $o$ and up to $o$. For a seed $x$ let
\[
  B(x)=\widehat F(x),\qquad U(x)=\widehat F(x\vee\ind_I),\qquad
  \varrho_o(x)=\widehat F(x\vee\ind_{I\cup T_{\le o}})
  -\widehat F(x\vee\ind_{I\cup T_{<o}})\quad(o\in T).
\]
The \emph{residual} $\varrho_o(x)$ is the value that token $o$ still adds
to the seed when the optimum is completed in the fixed order. No history
of the scale admits a token, so $x_o=0$ for every token and every seed,
and $\varrho_o(x)=\partial_o\widehat F(x\vee\ind_{I\cup T_{<o}})$. The
residuals may be negative; only upper bounds on them are used.

\begin{lemma}\label{lem:card-residual}
For every seed $x$ of a history of the scale:
\begin{enumerate}[label=(\alph*)]
  \item $\sum_{o\in T}\varrho_o(x)=\widehat F(x\vee\ind_O)-U(x)$, and
  $\widehat F(x\vee\ind_O)\ge(1-p)\OPT$;
  \item $\varrho_o(x)\le\partial_o\widehat F(x)$, and $\varrho_o$ is
  nonincreasing along a history.
\end{enumerate}
\end{lemma}

\begin{proof}
(a) The sum telescopes. All coordinates of $x$ are at most $p$, so
Lemma~\ref{lem:nm-facts}(c), applied to $\hat g$, gives $\widehat F(x\vee
\ind_O)\ge(1-p)\hat g(O)$. (b) Both claims follow from
Lemma~\ref{lem:nm-facts}(a), since $x\le x\vee\ind_{I\cup T_{<o}}$ and
seeds only increase along a history.
\end{proof}

The analysis works on the \emph{good event} $\mathcal G$ that every
estimate $m$ computed on the scale satisfies
$|m-(\partial_e\widehat F(x))_+|\le\nu\Lambda/\bar k$. On $\mathcal G$, every
admitted copy satisfies $\partial_e\widehat F(x)\ge m-\nu\Lambda/\bar k>0$
(since $m\ge q_0=\zeta\Lambda/\bar k>\nu\Lambda/\bar k$), so its admission raises
$\widehat F$ by $p\,\partial_e\widehat F(x)$, which differs from the
increase $pm$ of $\phi$ by at most $p\nu\Lambda/\bar k$. By
Lemma~\ref{lem:card-mass}, along a history the total difference between
$\phi$ and $\widehat F(x)-f(\varnothing)$ is at most $2\nu\Lambda$.

The next lemma bounds the total decrease of the residuals between two
times in terms of the increase of $\phi$; this is why the algorithm places
a checkpoint whenever $\phi$ crosses a multiple of $\vartheta\Lambda$.

\begin{lemma}[Drift]\label{lem:card-drift}
On $\mathcal G$, let $x'\le x''$ be seeds of one history at two times
between which $\phi$ increases by at most $\vartheta\Lambda$. Then
$\sum_{o\in T}(\varrho_o(x')-\varrho_o(x''))\le2\vartheta\Lambda$.
\end{lemma}

\begin{proof}
By Lemma~\ref{lem:card-residual}(a), the sum equals
$[U(x'')-U(x')]+[\widehat F(x'\vee\ind_O)-\widehat F(x''\vee\ind_O)]$.
An admission of $e$ at seed $y$ raises $U$ by $0$ if $e\in I$ and
otherwise by $p\,\partial_e\widehat F(y\vee\ind_I)\le p\,\partial_e
\widehat F(y)\le p(m+\nu\Lambda/\bar k)$. Summing, the first bracket is at most
$\vartheta\Lambda+2\nu\Lambda$. For the second, $x''\vee\ind_O=(x'\vee
\ind_O)+p\ind_A$, where $A$ is the set of copies outside $O$ admitted in
between (admitted copies in $O$ belong to $I$ and already have coordinate
one). The function $t\mapsto\widehat F(x'\vee\ind_O+t\ind_A)$ is
nonnegative and concave on $[0,1]$, so its value at $p$ is at least $1-p$
times its value at $0$, and the second bracket is at most
$p\widehat F(x'\vee\ind_O)$. By Lemmas~\ref{lem:card-copies}(c)
and~\ref{lem:card-mass}, $\widehat F(x'\vee\ind_O)\le(3+3\zeta)\OPT\le
4\Lambda$. Hence the sum is at most $(\vartheta+2\nu+4p)\Lambda\le2\vartheta\Lambda$
by~\eqref{eq:card-params}.
\end{proof}

\begin{lemma}[Skipped tokens]\label{lem:card-skip}
On $\mathcal G$, if a history skips a token $o$ in bin $j$ at seed $x$,
then $\varrho_o(y)\le(1+2\zeta)q_j$ for that seed and every later seed $y$
of the history.
\end{lemma}

\begin{proof}
The estimate satisfies $m<q_{j+1}=(1+\zeta)q_j$, so
$\varrho_o(x)\le\partial_o\widehat F(x)\le m+\nu\Lambda/\bar k<(1+\zeta)q_j+
\zeta q_j$, using $\nu\Lambda/\bar k\le\zeta^2\Lambda/\bar k=\zeta q_0$. Residuals
are nonincreasing along the history.
\end{proof}

\subsection{The traced history}\label{sec:card-trace}
We now select, after the pass, one root-to-leaf path in the tree of
histories of the scale, the \emph{trace}. It depends on $O$ and on $H$,
hence on the whole pass; this is legitimate because the algorithm runs all
histories, and the postprocessing uses fresh random bits. Every statement
below holds on $\mathcal G$ for every outcome of the pass.

The selection charges tokens to batches. Every token starts
\emph{uncharged}, and a charged token stays charged. A token is
\emph{outstanding} for bin $j$ if the traced history skipped it in bin $j$
and it is still uncharged. At a checkpoint of the trace with seed $x$, the
full bins are inspected in the order $j=0,1,\dots,\ell-1$. For bin $j$, a
token is \emph{eligible} if it is uncharged and $\varrho_o(x)\le(1+3\zeta)
q_j$; eligibility refers to all tokens, including those that have not yet
arrived and those that arrived before the scale was started. If at least
$w$ tokens are eligible, the trace commits bin $j$: it charges all tokens
outstanding for bin $j$ and, if fewer than $w$ tokens were charged in this
way, further eligible tokens until $w$ are charged. By
Lemma~\ref{lem:card-skip}, every outstanding token is eligible. The trace
continues in the history in which exactly the bins it committed at this
checkpoint are committed.

\begin{lemma}\label{lem:card-legal}
Every commitment of the trace charges at least $w$ tokens that were
uncharged before. Hence the weight committed along the trace is at most
$|T|\le \bar k-|I|$, the trace is a path of the tree, and every seed $x$ on it
satisfies
\begin{equation}\label{eq:card-room}
  \|x\|_1+|I|\le(1+3\zeta)\bar k .
\end{equation}
\end{lemma}

\begin{proof}
Committed batches have weight $w$ each, so the committed weight is at most
$|T|=|O|-|I|\le \bar k-|I|$, which respects the limit $\bar k$ in the branching
rule. The bound~\eqref{eq:card-room} follows from Lemma~\ref{lem:card-mass}
with $W\le \bar k-|I|$, as in its proof.
\end{proof}

The main step of the analysis shows that a bin that the trace keeps closed never
accumulates many more than $w$ outstanding tokens. Tokens skipped before
the last checkpoint were eligible there and are therefore few; tokens
skipped since then must have lost much of their residual, and
Lemma~\ref{lem:card-drift} limits the total loss.

\begin{lemma}\label{lem:card-key}
At every checkpoint of the trace, when a full bin $j$ is inspected, fewer
than $(1+\zeta)w$ tokens are outstanding for it. The same holds for every
full bin at the end of the stream, if the traced history has not stopped.
\end{lemma}

\begin{proof}
Let $t_2$ be the time of the checkpoint (or the end of the stream) and
$t_1$ the time of the previous checkpoint of the trace, if any. Skips in bin $j$ happen only while its
current batch is full, and when a batch is opened by a commitment all
tokens outstanding for the bin are charged.

\emph{Case 1: right after $t_1$ (or at the start, if there is no $t_1$), the
current batch of bin $j$ was not full.} Then it became full after $t_1$, by
an admission that is itself a checkpoint; so this admission caused $t_2$,
and $t_2$ is not the end of the stream. Since the batch was opened, at the
start or at a commitment, the bin skipped no token, and tokens skipped
before the opening were charged at the opening. So no token is outstanding.

\emph{Case 2: right after $t_1$, the current batch of bin $j$ was full.} Then
the trace did not commit bin $j$ at $t_1$, so when bin $j$ was inspected at
$t_1$, fewer than $w$ tokens were eligible. Split the tokens outstanding for
bin $j$ at the inspection at $t_2$ into the set $A_1$ of tokens that were
eligible at the inspection of bin $j$ at $t_1$, and the rest $A_2$. Tokens
in $A_1$ were uncharged at that inspection, so $|A_1|<w$. A token skipped
in bin $j$ before $t_1$ satisfied $\varrho_o\le(1+2\zeta)q_j$ at $t_1$ by
Lemma~\ref{lem:card-skip}, so if it is still outstanding at $t_2$ it belongs
to $A_1$. Hence every $o\in A_2$ was skipped at some time $t_o$ after $t_1$
and before the event that caused $t_2$; at $t_1$ its residual exceeded
$(1+3\zeta)q_j$, and at $t_o$ it was at most $(1+2\zeta)q_j$. Let $t^*$
be the latest $t_o$. No checkpoint occurs strictly between $t_1$ and $t_2$, so
$\phi$ crosses no multiple of $\vartheta\Lambda$ between $t_1$ and $t^*$ and
increases by at most $\vartheta\Lambda$. Residuals are nonincreasing, so by
Lemma~\ref{lem:card-drift}
\[
  |A_2|\,\zeta q_0<\sum_{o\in A_2}\bigl(\varrho_o(x_{t_1})-\varrho_o(x_{t_o})
  \bigr)\le\sum_{o\in T}\bigl(\varrho_o(x_{t_1})-\varrho_o(x_{t^*})\bigr)
  \le2\vartheta\Lambda ,
\]
where $x_t$ is the seed at time $t$. With
$q_0=\zeta\Lambda/\bar k$ this gives $|A_2|<2\vartheta \bar k/\zeta^2\le\zeta w$, by
$\vartheta\le\zeta^4/(4\ell)$ and $w\ge\zeta \bar k/(2\ell)$. Tokens charged to
other bins at $t_2$ only reduce the count.
\end{proof}

At the end of the stream, if the traced history has not stopped, we charge
the tokens outstanding for each full, uncommitted bin to its current batch,
the \emph{terminal} batch of the bin. Together with the commitments, this
charges every token to at most one batch, and by Lemma~\ref{lem:card-key}
each committed or terminal batch receives fewer than $(1+\zeta)w$ tokens.
A bin whose current batch is not full at the end has no outstanding tokens,
as in Case~1.

\subsection{Accounting}\label{sec:card-accounting}
Let $x$ be the final seed of the trace.

\begin{lemma}\label{lem:card-accounting}
On $\mathcal G$, either $B(x)\ge(1-2\nu)\OPT$, or
$U(x)+B(x)\ge(1-20\zeta)\OPT$.
\end{lemma}

\begin{proof}
If the traced history stopped, then $\phi\ge\Lambda$ and
$B(x)\ge f(\varnothing)+\phi-2\nu\Lambda\ge(1-2\nu)\OPT$. Otherwise,
consider a token $o$ and its final residual $\varrho_o(x)$.
\begin{itemize}
  \item If $o$ was charged to a committed or terminal batch of bin $j$, then
  it was eligible or outstanding when charged, so $\varrho_o(x)\le
  (1+3\zeta)q_j$.
  \item If $o$ is uncharged and arrived while the traced history was
  running, it was neither admitted (it is a token) nor skipped (a skipped
  token is charged by the end), so it was ignored with $m<q_0$:
  $\varrho_o(x)\le m+\nu\Lambda/\bar k<(\zeta+\nu)\Lambda/\bar k$.
  \item If $o$ is a copy of an element $u$ that arrived before the arrival
  at which the scale was started, then by Lemma~\ref{lem:card-residual}(b) and
  Lemma~\ref{lem:nm-facts}(a), $\varrho_o(x)\le\partial_o\widehat F(0)
  \le f(\{u\})/c<\zeta\Lambda/\bar k$; the last inequality is part of the
  description of the scales in Section~\ref{sec:card-proof}.
\end{itemize}
A committed or terminal batch of bin $j$ consists of admissions of weight
$w$ with estimates at least $q_j$, so it contributed at least $bq_j$ to
$\phi$; each batch receives fewer than $(1+\zeta)w$ tokens, and each
token is charged once. Since there are at most $\bar k$ tokens,
\[
  \sum_{o\in T}\varrho_o(x)\le(1+\zeta)(1+3\zeta)\phi+(2\zeta+\nu)
  \Lambda\le(1+5\zeta)\bigl(B(x)+2\nu\Lambda\bigr)+(2\zeta+\nu)\Lambda ,
\]
using $\phi\le\widehat F(x)-f(\varnothing)+2\nu\Lambda$. By
Lemma~\ref{lem:card-residual}(a) the left side is at least
$(1-p)\OPT-U(x)$. With $\Lambda\le2\OPT$ and~\eqref{eq:card-params} this
gives $U(x)+(1+5\zeta)B(x)\ge(1-5\zeta)\OPT$, and $B(x)\le(2+3\zeta)
\OPT\le3\OPT$ by Lemmas~\ref{lem:card-copies}(c) and~\ref{lem:card-mass}.
\end{proof}

\subsection{Proof of Theorem~\ref{thm:nm-card-alg}}\label{sec:card-proof}
\paragraph{Scales.} Let $M_t$ be the maximum of $f(\varnothing)$ and the
values $f(\{u\})$ of the elements that arrived up to time $t$. At the end,
$M\le\OPT\le kM$, since a nonempty optimal set has value at most the sum of
the values of its elements. At time $t$ the algorithm maintains the
histories of the scales $\Lambda$, powers of two, in the window
$[M_t,kM_t/\zeta]$. A scale is started, with a single empty history, when
it enters the window, and discarded when it leaves it; since $M_t$ only
increases, a scale leaves only through the bottom, when $\Lambda<M_t\le
\OPT$. A scale that enters the window at the arrival of $u$ is started
before $u$ is processed, so it processes the copies of $u$. The scale with $\OPT\le\Lambda\le2\OPT$ is in the window at the
end, since $2\OPT\le2kM\le kM/\zeta$, and it was never discarded. If it was
started at the arrival of $u$, then every element $u'$ that arrived
before $u$ satisfies $f(\{u'\})<\zeta\Lambda/k$, because the scale was not
yet in the window; this is the bound used in
Lemma~\ref{lem:card-accounting}. At most $\log_2(k/\zeta)+2$ scales are
active at any time.

\paragraph{Estimates.} For a copy $e=(u,i)$, $\partial_e\widehat F(x)=
\frac1c\E[f(R+u)-f(R-u)]$ with $R=R(\pi x)$, a random subset of the stored
elements. Every such $R$ satisfies $0\le f(R\pm u)\le(|H|+2)M_t$ by
subadditivity, and $M_t\le\Lambda$ on active scales. By Hoeffding's
inequality~\cite{Hoe63}, the average of $\poly(k,1/\zeta)\cdot\log(t/
\zeta)$ independent samples is within $\nu\Lambda/\bar k$ of
$\partial_e\widehat F(x)$ except with probability
$\zeta/(2Nt^2)$, where $N$ bounds the number of estimates made per arrival
(the number of active scales, histories, and copies); we use its positive
part. A union bound over all estimates gives $\Pr[\mathcal G]\ge1-\zeta$.

\paragraph{The traced trial.} Condition on the pass and assume $\mathcal
G$. If the first case of Lemma~\ref{lem:card-accounting} holds, the
rounding of $\gamma x$ gives expected value at least $\gamma\widehat
F(x)\ge\gamma(1-2\nu)\OPT$, by Lemma~\ref{lem:nm-facts}(b) (concavity
along $x$ and nonnegativity give $\widehat F(\gamma x)\ge\gamma\widehat
F(x)$) and Lemma~\ref{lem:card-copies}(b), which applies since
$\|\gamma x\|_1\le \bar k$. Otherwise consider the trial with the traced seed
$x$ and $r=|I|$. By Lemma~\ref{lem:comparison} with $\omega=1$, for every
$y\in\mathcal Q_r$,
\[
  \tfrac94\,G_x(v(y))\ge g_x(I)+g_x(\varnothing)-d(y)\cdot(\ind_I-y)
  =U(x)+B(x)-d(y)\cdot(\ind_I-y).
\]
The comparator $\ind_I$ lies in $\mathcal Q_r$, and it is fixed given the
pass, while the estimates $\hat d_t$ use fresh randomness, so
$\E[\hat d_t\cdot(\ind_I-P_t)]=\E[d(P_t)\cdot(\ind_I-P_t)]$. Each sampled
coordinate of the field is a difference of two values of $f$, so
$\|\hat d_t\|_2\le L:=2\sqrt{|H|}\,(n+1)\Lambda$. Projection onto
$\mathcal Q_r$ can be computed exactly (clip $Y-\theta\ind$ to $[0,1]^H$
for the least $\theta\ge0$ that meets the budget). By Lemma~\ref{lem:oga}
with exact projections, $\eta=\sqrt{|H|}/(L\sqrt T)$ and $T=(4|H|(n+1)/\zeta)^2$,
the average of $\E[d(P_t)\cdot(\ind_I-P_t)]$ is at most $\zeta\Lambda\le
2\zeta\OPT$. Hence $\frac94\E[G_x(v)]\ge(1-22\zeta)\OPT$. The point
$z=x+(\ind-x)\circ v$ satisfies $\|z\|_1\le\|x\|_1+\|v\|_1\le\|x\|_1+r\le
(1+3\zeta)\bar k$ by~\eqref{eq:card-room}, since $v\le P_\tau\in\mathcal Q_r$.
So $\gamma z$ can be rounded, and the rounded set has expected value at
least $\widehat F(\gamma z)\ge\gamma\widehat F(z)=\gamma G_x(v)$.

\paragraph{Conclusion.} The algorithm returns the best candidate, which
is at least the candidate of the traced trial. Conditioned on the pass, on
$\mathcal G$ its expected value is at least $\gamma\cdot\frac49(1-22\zeta)
\OPT$, and off $\mathcal G$ it is nonnegative. Hence
$\E[f(S)]\ge(1-\zeta)(1-3\zeta)\frac49(1-22\zeta)\OPT\ge(\frac49-12
\zeta)\OPT$. With $\zeta=\min(\eps/12,1/100)$ this is at least
$(4/9-\eps)\OPT$.

\paragraph{Resources.} Each scale has
$\exp(O(\zeta^{-6}\log^2(1/\zeta)))$ histories by
Lemma~\ref{lem:card-mass}, each storing a seed with at most
$(1+3\zeta)\bar k/p=O_\zeta(k)$ nonzero coordinates, a counter, and $\ell$
batch weights; the archive has at most as many copies as all histories
together. With $O(\log(k/\zeta))$ active scales, the memory is
$O(k\log(2k))$ elements and numbers, with the stated dependence on
$\zeta=\min(\eps/12,1/100)$. Each arrival costs $\poly(k,\log n)$ queries for fixed
$\eps$. The postprocessing tries $O(\log(k/\zeta))$ scales, a constant
number of final seeds per scale, and $O(\bar k)$ values of $r$, each with
$T=\poly(n,k)$ rounds; it can be carried out trial by trial in the same
memory. All queries are on sets of stored elements, together with the
arriving element during the pass.\qed

\subsection{Unlimited queries}\label{sec:card-unlimited}
\begin{remark}
With unlimited queries, the same pass gives $1/2-\eps$. In the second case
of the proof of Lemma~\ref{lem:card-accounting}, $U(x)+(1+5\zeta)B(x)\ge
(1-5\zeta)\OPT$ implies $\max(U(x),B(x))\ge(\frac12-4\zeta)\OPT$. Both
$\gamma x$ and $\gamma(x\vee\ind_I)$ have weight at most $\bar k$
by~\eqref{eq:card-room} and are supported on copies of stored elements, so
by Lemma~\ref{lem:card-copies}(b) some set of at most $k$ stored elements
has value at least $\gamma\max(U(x),B(x))$. Evaluating all such sets finds
it. This recovers the single-pass ratio $1/2-\eps$ of Alaluf, Ene,
Feldman, Nguyen, and Suh~\cite{AEFNS22} for nonnegative objectives with
exhaustive postprocessing. If the traced history stops, $B(x)$ alone suffices, as in the proof above.
\end{remark}

\begin{remark}
Offline, Aggarwal and Lu~\cite{AL26} obtain the ratio $4/9$ for
nonnegative submodular maximization over a matroid from the same
comparison inequality with $\omega=1$; the best offline ratio is now
$2\sqrt3-3\approx0.4641$~\cite{AD26}. Thus, under a cardinality
constraint and with polynomially many queries, a single pass with
near-linear memory achieves the guarantee that this comparison inequality
gives offline.
\end{remark}

\paragraph{All four regimes.} Under a cardinality constraint, the
single-pass ratio with $k\polylog(n)$ bits of memory was already known in
three of the four combinations of objective and query regime, and it is
$1/2$ in each. For monotone objectives, threshold
algorithms~\cite{BMKK14} achieve $1/2-\eps$ with polynomially many
queries, and no algorithm beats $1/2$ even with unlimited
queries~\cite{FNSZ20}. For nonnegative objectives with unlimited queries,
Alaluf et al.~\cite{AEFNS22} achieve $1/2-\eps$, and the bound of~\cite{FNSZ20}
applies since monotone functions are nonnegative.
Theorems~\ref{thm:nm-card-alg} and~\ref{thm:nm-card-hard} settle the
remaining combination, nonnegative objectives with polynomially many
queries, and show that it is the only one whose answer differs from
$1/2$: it is $4/9$.

\section{A knapsack constraint}\label{sec:knapsack}

\newcommand{\kw}[1]{\mathtt{#1}}
\newcommand{\kcmp}[1]{\textsf{C#1}}
\newcommand{\kcode}[1]{\texttt{#1}}

In this section every element has a weight, and a set is feasible if its
total weight is at most a capacity. We give a deterministic single-pass
algorithm that achieves $1/2-\eps$, which is the best possible ratio
(Remark~\ref{rem:knap-opt}), with memory linear in the largest size of a
feasible set.

\subsection{Model and result}\label{sec:knap-model}
Let $f:2^V\to\R_{\ge0}$ be normalized, monotone, and submodular, given by a
value oracle. Every element $e\in V$ has a \emph{weight} $w(e)\ge0$, an
arbitrary real number, and the \emph{capacity} $B\ge0$ is known in
advance. For $S\subseteq V$ we write $w(S)=\sum_{e\in S}w(e)$, and $S$ is
\emph{feasible} if $w(S)\le B$. Let
\[
  \OPT=\max\{f(S):w(S)\le B\},\qquad k=\max\{|S|:w(S)\le B\}.
\]
The elements arrive one at a time in an order chosen by an adversary, and
the weight of an element is revealed when it arrives. The algorithm makes
one pass and outputs a feasible set of elements that it stores at the end
of the stream. It knows neither $n$ nor $k$ in advance.

Since the weights are real numbers, we measure memory in \emph{words}. A
word holds an element, a weight, a value of $f$, or a real number computed
from these by arithmetic; arithmetic and comparisons are exact. A value
query asks for $f(S)$, where $S$ is a set of stored elements, possibly
together with the current arrival; $S$ need not be feasible. A bound of
the form $O_\eps(k)$ means at most $c_\eps\max\{k,1\}$, where $c_\eps$
depends only on $\eps$.

\paragraph{Why memory is measured against $k$.} The parameter $k$ plays
the role of the rank of a matroid. An algorithm stores the set that it
outputs, and $\Omega(k)$ words can be necessary for any constant ratio:
if the stream consists of $k$ elements of weight $B/k$ and $f$ counts
elements, every feasible set of value at least $\OPT/2$ has at least
$k/2$ elements. Previous single-pass algorithms for a knapsack constraint
assume integer weights and use memory that grows with the
capacity~\cite{HKY20,HK21}. For positive integer weights $k\le B$, so a
bound in terms of $k$ is never worse; for real weights the capacity can be
rescaled arbitrarily and carries no information about the size of a
solution. Our memory bound depends neither on $B$ nor on $n$ nor on the
precision of the weights.

\begin{restated}{thm:knap}
For every $\eps>0$ there is a deterministic single-pass algorithm with the
following guarantee. For every normalized monotone submodular function
$f$ given by a value oracle, every assignment of real weights $w(e)\ge0$
revealed on arrival, every capacity $B\ge0$ known in advance, and every order of arrival, it outputs a feasible set $S$ of stored elements with
$f(S)\ge(1/2-\eps)\OPT$. It stores $O_\eps(k)$ elements and numbers, where
$k$ is the largest number of elements in a feasible set, and it makes
$O_\eps(1)$ value queries per arrival and $O_\eps(1)$ further value
queries at the end of the stream. Every query is on a set of stored
elements, possibly together with the current arrival. The algorithm needs
to know neither the number of elements nor $k$.
\end{restated}

\begin{remark}[The ratio $1/2$ is optimal]\label{rem:knap-opt}
With unit weights and capacity $B=k$, the feasible sets are the sets of at
most $k$ elements, so Theorem~\ref{thm:knap} contains the case of a
cardinality constraint. For that case Feldman, Norouzi-Fard, Svensson, and Zenklusen~\cite{FNSZ20} proved that a single-pass algorithm achieving the
ratio $1/2+\delta$, for a constant $\delta>0$, needs memory (measured in
bits) nearly linear in the length of the stream, even if it is
randomized. Hence no single-pass algorithm whose memory in bits is bounded
by a function of $k$ improves on the ratio $1/2$ by a constant, and in
this sense Theorem~\ref{thm:knap} is optimal.
\end{remark}

\subsection{Overview}\label{sec:knap-overview}

\paragraph{Light elements and room.} Under a cardinality constraint, a
threshold rule achieves $1/2-\eps$~\cite{BMKK14}: keep each element whose
marginal value is at least about $\OPT/(2k)$. Either the kept elements
fill the budget and are worth $\OPT/2$, or every rejected optimal element
had a small marginal value. The analogue for a knapsack thresholds the
\emph{density} $f(e\mid S)/w(e)$. It handles elements that are light
compared with the room left in the knapsack, but a few heavy elements can
break it: a heavy optimal element may arrive when it no longer fits. The
best previous single-pass ratios are about $0.363$~\cite{HKY20} and
$2/5-\eps$~\cite{HK21}, both with memory that grows with the capacity; the ratio $1/2-\eps$ was known only with
$O(1/\eps)$ passes~\cite{HK22,YZA20}.

Our algorithm runs a bounded number of procedures in parallel and outputs
the best feasible set that any of them has tested. Let $O$ be an optimal
set. The first procedure (Section~\ref{sec:knap-room}) keeps light
elements in batches by density and branches over a bounded number of
decisions at checkpoints, much as the algorithm of
Section~\ref{sec:nm-card} does for a cardinality constraint. It achieves
$1/2-O(\eta)$ whenever, for a suitable scale $t$, the elements of $O$ of
weight at least $t^2$ leave room at least $t$ in the knapsack. If this
fails for all of a bounded number of scales, then $O$ has a simple
structure: a set $H$ of $m<1/\eta$ heavy elements, each of weight at least
some $a$, leaves room $\rho<a^2$, and all other elements of $O$ weigh
less than $a^4$ each and less than $\rho$ in total. A list $D$ of light
elements, kept by a density rule, replaces the light part of $O$ at a
negligible loss, and it remains to compare $f(H+D)$ with the best tested
feasible set. We call the elements of $H$ the \emph{targets}.

\paragraph{Representatives and exact feasibility.} Following the idea of
Feldman, Norouzi-Fard, Svensson, and Zenklusen~\cite{FNSZ22b}, the
algorithm stores, at each node of a tree of bounded size, the first
arrival of every \emph{type}; the type records a weight class and the
marginal values of the element, rounded to a fine grid, on all subsets of
the path to the node. Every target $h_j$ then has a \emph{representative}
$p_j$, stored no later than $h_j$, whose marginal values agree with those
of $h_j$ on all subsets of the preceding representatives up to a small
error $\Delta$. Writing $P_j=\{p_1,\dots,p_j\}$ and adding the targets one
by one to $D+P_{m-1}$, which contains every $P_{j-1}$, submodularity gives
\begin{equation}\label{eq:knap-path-intro}
  f(D+H)\le f(D+P_{m-1})+\sum_{j=1}^m f(h_j\mid P_{j-1})
        \le f(D+P_{m-1})+f(P_m)+m\Delta .
\end{equation}
If both sets on the right are feasible, the better one is worth about
$f(D+H)/2$. The first omits a heavy element, which frees weight at least
$a$, more than enough for the light list and for rounding errors. The
second has as many heavy elements as $H$, and it is feasible only if the
representatives exceed the targets in total weight by at most the room
$\rho$. Since the weights are arbitrary reals, $\rho$ can be smaller than
any precision fixed in advance, and then an arbitrarily small excess makes
$P_m$ infeasible. Comparisons that use only proper subsets of
representatives are always feasible, but they lose a constant factor when
three or more heavy elements nearly fill the knapsack. Handling this
exact-feasibility problem is the main contribution of this section. We use
two different remedies, according to how the weights of the targets are
spread.

\paragraph{Separated weights.} Suppose that the weights of the targets
fall into clusters separated by gaps much larger than the width of a
weight class. Then a test may replace an expensive target by a
representative of a cheaper target, or by several representatives of a
cheaper target, and the resulting set is feasible with a margin
proportional to the gap. These additional tests suffice for factor two,
but the comparisons must handle a run of targets of the same cluster of
arbitrary length. For a run of $q$ targets we keep a long list of
representatives for each, and we average over all ways to split a count
$s$ among the $q$ lists, that is, over the weak compositions of $s$. The
sum of the charges of the targets in stream order then telescopes
(Lemma~\ref{lem:knap-charge}), so a whole run behaves like a single
variable. This reduces all comparisons to at most seven targets.

\paragraph{Weights near the average.} If all targets weigh nearly $1/m$,
no weight class separates them, and only exact comparisons of weights
help. Here we keep, for each type, the lightest element seen so far as a
\emph{pivot}, and we pass every later element that is strictly lighter to
a child node. A target that fails this strict test has a stored pivot
that is no heavier and has the same marginal values. We fix such an
element as an \emph{anchor} before the remaining targets arrive and
recurse on fewer targets. A target that passes the test reaches a deeper
node. Since the weights are real numbers, there can be unboundedly many
strict improvements. We keep the depth bounded by Ramsey's theorem: a long
path of pivots contains many \emph{homogeneous} rounds, on which all
values of interest are independent of the choice of rounds. From them we
build two lists for each target. Entries of the \emph{early list} match
the marginal values of the target, and entries of the \emph{affordable
list} are no heavier than the target. By homogeneity the two lists have
the same values on all contexts available when they were built. Contexts
that contain the light list or later targets can distinguish them, so we
exchange the lists only in the last block of a test without light
elements. Finally, comparisons with thresholds of the form
$\mu+j(w(e)-\mu)$, where $\mu$ is the average weight of the remaining
targets and $e$ is a stored element, control weights at any distance from
the average, without a scale fixed in advance.

\paragraph{Finite comparisons.} In both regimes the guarantee follows from
finitely many \emph{comparisons}: for each pattern of weights we choose
which candidate sets the algorithm tests, and we prove factor two by a
positive combination of inequalities on averaged values of words of
representatives. There are $59$ such comparisons. Their integer
multipliers were found by linear programming and are checked by a short
exact verifier (Appendix~\ref{app:knap-check}); the algorithm itself never
solves a linear program.

\paragraph{Organization.} Section~\ref{sec:knap-prelim} fixes conventions
and estimates the optimum online. Section~\ref{sec:knap-split} reduces the
problem to the room case and to tight tuples, and proves
Theorem~\ref{thm:knap} assuming Lemma~\ref{lem:knap-room} on the room case
and Proposition~\ref{prop:knap-tight} on tight tuples.
Section~\ref{sec:knap-room} proves Lemma~\ref{lem:knap-room}.
Sections~\ref{sec:knap-reps} and~\ref{sec:knap-lists} construct
representatives and the two lists. Section~\ref{sec:knap-layers} sets up
the finite comparisons, and Sections~\ref{sec:knap-gap}
and~\ref{sec:knap-near} apply them to separated weights and to weights
near the average. Section~\ref{sec:knap-resources} completes the proof of
Proposition~\ref{prop:knap-tight} and bounds the resources.

\subsection{Conventions and an online estimate of the optimum}\label{sec:knap-prelim}

We write $S+T$ for $S\cup T$ and $S+e$ for $S\cup\{e\}$, and
$f(T\mid S)=f(S+T)-f(S)$. We use submodularity in the forms
$f(T\mid S)\le\sum_{e\in T}f(e\mid S)$ and $f(T\mid S')\le f(T\mid S)$ for
$S\subseteq S'$, and we use $f(S)\le\sum_{e\in S}f(e)$.

If $B=0$, the feasible sets are the sets of elements of weight zero; by
monotonicity the set of all of them is optimal, and the algorithm stores
it, using $k$ words. From now on $B>0$, and we divide all weights by $B$,
so that $B=1$. An element of weight greater than one belongs to no
feasible set and is discarded on arrival. We may assume $\eps<1/2$, and we
fix
\[
  \eta=\min\{10^{-4},\eps/100\},\qquad L=\lceil1/\eta\rceil .
\]
The algorithm runs a number of procedures in parallel, bounded in terms of
$\eta$. Each procedure \emph{tests} certain sets of stored elements: it
evaluates $f$ on a set only if the set is feasible, and it keeps the best
tested set with its value. The output is the best set tested by any
procedure, or the empty set. We write $R_*$ for the value of the output.

\paragraph{Estimating the optimum.} For the prefix of the first $i$
arrivals, let $\OPT_i$ be its optimum and $M_i$ the largest value of a
single element of weight at most one (zero if there is none). We maintain
a queue $W$ of elements, initially empty, and a number $s$, initially
zero. When an element $e$ with $w(e)\le1/2$ arrives, we compute
$v_e=f(e\mid W)$ and \emph{accept} $e$ if
\[
   v_e\ge 2s\,w(e).
\]
If $e$ is accepted, we append it to $W$, increase $s$ by $v_e$, and then
delete the oldest elements of $W$ until $w(W)\le1$. Deleted elements are
not subtracted from $s$. Let $Q_i=\max\{M_i,s/2\}$ after the $i$th
arrival.

\begin{lemma}\label{lem:knap-scale}
The sequence $Q_i$ is nondecreasing, the queue $W$ is feasible after every
update, and
\begin{equation}\label{eq:knap-scale}
  Q_i\le\OPT_i\le7Q_i .
\end{equation}
The estimate uses one value query per arrival and at most $k+1$ stored
elements.
\end{lemma}

\begin{proof}
Monotonicity of $Q_i$ is clear, and $W$ is feasible by the deletion rule,
so it has at most $k$ elements after each update. For the first
inequality we show $f(W)\ge s/2$. Order $W$ by arrival. When an element
$e$ of the current queue was accepted, the queue contained all elements
of the current queue that precede $e$, so its marginal value with respect
to them is at least $v_e$ by submodularity. Summing, $f(W)$ is at least
the sum of $v_e$ over the current queue. If no element was ever deleted,
this sum is $s$. Otherwise consider the last deletion. The last element
deleted weighs at most $1/2$ and was deleted while the queue weighed more
than one, so the queue weighed more than $1/2$ right afterwards. All of
these elements and all later accepted elements form the current queue.
Let $s_0$ be the sum of $v_e$ over the elements accepted before the first
element of the current queue. Each element $e$ of the current queue was
accepted when $s\ge s_0$, so $v_e\ge2s_0w(e)$, and the sum over the
current queue is at least $2s_0w(W)\ge s_0$. This sum is also $s-s_0$, so
$f(W)\ge\max\{s_0,s-s_0\}\ge s/2$. Since $W$ is feasible, $\OPT_i\ge s/2$,
and clearly $\OPT_i\ge M_i$.

For the second inequality let $A$ be the set of all elements accepted so
far; we never store $A$. Each accepted $e$ was accepted with respect to a
subset of the earlier accepted elements, so $f(A)\le s$ by submodularity.
A rejected element $e$ with $w(e)\le1/2$ satisfies
$f(e\mid A)\le f(e\mid W)<2s\,w(e)$, where $W$ is the queue at its
arrival. A feasible set contains at most one element heavier than $1/2$.
Hence for an optimal set $O_i$ of the prefix,
\[
  \OPT_i\le f(A+O_i)\le f(A)+\sum_{e\in O_i,\ w(e)\le1/2}f(e\mid A)+M_i
  \le s+2s+M_i\le 7Q_i .\qedhere
\]
\end{proof}

\paragraph{Guesses.} Let $\Lambda=32/\eta$. When $Q_i>0$ for the first
time, we start the \emph{grid} $Q_i,2Q_i,4Q_i,\dots$, and we restart it at
$Q_i$ whenever $Q_i>\Lambda Q_{i-1}>0$. A grid point $G$ is \emph{active}
at arrival $i$ if $Q_i\le G\le\Lambda Q_i$. For every active grid point we
run a copy of the procedures below, the \emph{run} of $G$, which starts
with the arrival at which $G$ becomes active and is discarded when $G$
becomes inactive. Since $Q_i$ is nondecreasing, a grid point is active
during an interval of arrivals, and at most $\log_2\Lambda+1$ grid points
are active at any time.

\begin{lemma}\label{lem:knap-guess}
Suppose $\OPT>0$. Some grid point $G$ with $\OPT\le G<2\OPT$ is active from
some arrival $i_0$ until the end of the stream, and every optimal set $O^*$
satisfies $f(O)\ge(1-\eta)\OPT$ for the set $O$ of elements of $O^*$ that
arrive at or after $i_0$. Every element of weight at most one that arrives
while $G$ is active has value at most $G$.
\end{lemma}

\begin{proof}
Let $G$ be the smallest point of the final grid with $G\ge\OPT$. The
final grid starts at some $Q_j\le\OPT$, so $G<2\OPT$. At the end of the
stream, $Q_n\le\OPT\le G<2\OPT\le14Q_n\le\Lambda Q_n$ by
\eqref{eq:knap-scale}, so $G$ is active at the end; since $G\ge Q_n$ and
$Q_i$ is nondecreasing, $G$ is active from the first arrival $i_0$ of the
final grid with $G\le\Lambda Q_{i_0}$ on. Just before $i_0$, either
$Q_{i_0-1}=0$, or the grid was restarted at $i_0$ and
$Q_{i_0-1}<Q_{i_0}/\Lambda\le G/\Lambda$, or $G>\Lambda Q_{i_0-1}$. In all
cases \eqref{eq:knap-scale} shows that the prefix before $i_0$ has optimum
at most $7G/\Lambda<14\OPT/\Lambda<\eta\OPT$, and subadditivity gives
$f(O)\ge f(O^*)-f(O^*\setminus O)\ge(1-\eta)\OPT$. Finally, while $G$ is
active, every element of weight at most one that has arrived has value at
most $M_i\le Q_i\le G$.
\end{proof}

If $\OPT=0$ every output is optimal. From now on we fix the grid point $G$
and the sets $O$ of Lemma~\ref{lem:knap-guess}, and analyze the run of
$G$; ``the run'' always refers to it. All elements mentioned below arrive
during the run, and all singleton values are at most $G$. In particular
every marginal value $f(e\mid S)$ of an element of weight at most one lies
in $[0,G]$.

\subsection{Room or a tight tuple}\label{sec:knap-split}

Let $t_0=\eta^6$ and $t_{i+1}=t_i^2$ for $0\le i<2L$. For each
$i\le2L$ the run contains the procedure of Section~\ref{sec:knap-room}
for the scale $t_i$, which gives the following guarantee.

\begin{lemma}[Room]\label{lem:knap-room}
Let $t=t_i$ for some $i\le2L$, and let $T$ be a feasible set of elements of
the run such that the elements of $T$ of weight at least $t^2$ have total
weight at most $1-t$. Then $R_*\ge f(T)/2-8\eta\OPT$. The procedure stores
$O_\eta(k)$ words and makes $O_\eta(1)$ value queries per arrival and at
the end.
\end{lemma}

\begin{lemma}\label{lem:knap-split}
One of the following holds.
\begin{enumerate}[label=(\alph*)]
\item There are a scale $t=t_i$ with $1\le i\le2L$ and a set $T\subseteq O$
with $f(T)\ge f(O)-\eta\OPT$ that satisfies the hypothesis of
Lemma~\ref{lem:knap-room}.
\item There is $0\le j<L$ such that, for $a=t_{2j}$, the sets
$H=\{e\in O:w(e)\ge a\}$ and $Z=O\setminus H$ satisfy
\[
  1\le m:=|H|<L,\qquad w(e)<a^4\ \text{for all }e\in Z,\qquad
  w(Z)\le\rho:=1-w(H)<a^2 .
\]
\end{enumerate}
\end{lemma}

\begin{proof}
Suppose first that at least $L$ elements of $O$ weigh at least $t_{2L}$.
Ordering $O$ arbitrarily, the marginal values of its elements on their
predecessors sum to $f(O)$, so one of these $L$ elements, say $e$, has
marginal value at most $f(O)/L\le\eta\OPT$, and $f(O-e)\ge f(O)-f(e\mid
O-e)\ge f(O)-\eta\OPT$ by submodularity. The set $T=O-e$ weighs at most
$1-t_{2L}$, so (a) holds with $t=t_{2L}$.

Otherwise fewer than $L$ elements of $O$ weigh at least $t_{2L}$, so one
of the $L$ disjoint intervals $[t_{2j+2},t_{2j})$, $0\le j<L$, contains no
weight of an element of $O$. Fix such $j$ and define $a,H,Z$ as in (b).
Every element of $Z$ weighs less than $t_{2j+2}=a^4$. If
$1-w(H)\ge a^2$, then (a) holds with $T=O$ and $t=a^2=t_{2j+1}$, since the
elements of $O$ of weight at least $t^2=a^4$ are exactly those of $H$.
Otherwise $\rho<a^2$, which forces $H\ne\varnothing$, and
$w(Z)\le1-w(H)=\rho$.
\end{proof}

In case (b) we speak of a \emph{tight tuple}. The algorithm does not know
$j$ and $m$; it runs the procedures below for every $a\in\{t_{2j}:0\le
j<L\}$ and every $1\le m<L$, and we analyze the procedures for the values
of case (b). We call elements of weight at least $a$ \emph{heavy}, and we
name the targets $h_1,\dots,h_m$ in arrival order. Since $H$ is feasible,
$ma\le1$. Note that $a\le\eta^6$.

\paragraph{The grid of values.} Throughout the tight case marginal values
are rounded to the grid of width
\[
  \Delta=\frac{\eta G}{\kappa_0(L+1)},
\]
where $\kappa_0$ is an absolute constant; the analysis accumulates errors
of the form $m\Delta+c\Delta$ with absolute constants $c$, and
$\kappa_0=10^{40}$ is more than enough. The \emph{bin} of a number
$x\ge0$ is $\lfloor x/\Delta\rfloor$. Two numbers in the same bin differ by
less than $\Delta$, and since marginal values lie in $[0,G]$, they fall
into at most $\kappa_0(L+1)/\eta+1$ bins.

\paragraph{Light lists.} For $0<d\le a/8$ the run keeps a \emph{light list}
$D_d$ of budget $d$, initially empty. An arriving element $e$ with
$w(e)\le d/2$ is appended if $w(D_d)+w(e)\le d$ and
\[
  f(e\mid D_d)\ge 2G\,w(e)/d .
\]

\begin{lemma}\label{lem:knap-light}
The list $D_d$ is feasible and satisfies $w(D_d)\le d/2$ at all times. If
$w(Z)\le d/2$, then $f(H+D_d)\ge f(O)-2G\,w(Z)/d$.
\end{lemma}

\begin{proof}
Feasibility is maintained by the rule. Summing the marginal values at
insertion, $f(D_d)\ge2G\,w(D_d)/d$; since $D_d$ is feasible,
$f(D_d)\le\OPT\le G$, so $w(D_d)\le d/2$. Consequently an element of
weight at most $d/2$ always fits, and it is rejected only if its marginal
value at arrival is below $2G\,w(e)/d$. If $w(Z)\le d/2$, every
$z\in Z\setminus D_d$ was rejected for this reason, and by submodularity
\[
  f(O)\le f(H+D_d+Z)\le f(H+D_d)+\sum_{z\in Z\setminus D_d}f(z\mid H+D_d)
  \le f(H+D_d)+2G\,w(Z)/d .\qedhere
\]
\end{proof}

The \emph{ordinary list} is $D_{a/8}$. Since $w(Z)<a^2\le a/16$, it loses
at most $2Ga^2/(a/8)=16aG\le\eta G$.

\paragraph{Weight resolution.} Every procedure of the tight case admits
only heavy elements whose weight lies in a prescribed \emph{window}, and
partitions the window into \emph{weight classes}, consecutive intervals
of a prescribed \emph{width}. For $m\le2$ the window is $[a,1]$ and the
width is $a/(100L)$. For $m\ge3$ let
\[
  \omega=\max_{h\in H}|w(h)-1/m|,\qquad \tau=\frac{a}{100L},
\]
and run both of the following procedures.
\begin{enumerate}[label=(\roman*)]
\item\label{knap:near} \emph{Near the average.} The window is
$\{x\ge a:|x-1/m|<\tau\}$, consisting of a single class. This procedure is
used in the analysis if $\omega<\tau$.
\item\label{knap:spread} \emph{Spread.} For every
$v\in\{\tau,2\tau,4\tau,\dots\}$ with $v<2$, the window is
$\{x\ge a:|x-1/m|\le2v\}$, and with
\[
  u=\min\{a,v\},\quad K=10^5L,\quad \gamma_i=\frac{u}{100K^i}\
  (0\le i\le L),\quad \sigma=\frac{\gamma_L}{10^5},\quad
  \delta=\frac{\eta\sigma}{10L},
\]
the width is $\delta$. The procedure keeps the ordinary list and the
light list $D_\sigma$. It is used in the analysis if $\omega\ge\tau$, for
the $v$ with $v\le\omega<2v$.
\end{enumerate}
In each case the window contains all targets. The number of classes is
bounded in terms of $\eta$: in case~\ref{knap:spread} it is at most
$4v/\delta+1$, and $v/u\le\max\{1,1/a\}$, where $a\ge t_{2L}$. The
\emph{indicated light list} $D$ is $D_\sigma$ in case~\ref{knap:spread}
when $\rho<\eta\sigma$, and the ordinary list in all other cases. By
Lemmas~\ref{lem:knap-guess} and~\ref{lem:knap-light}, and since $G<2\OPT$,
\begin{equation}\label{eq:knap-goal}
  f(H+D)\ge f(O)-2\eta G\ge(1-5\eta)\OPT .
\end{equation}
We write $\varpi$ for the class width of the procedure under analysis
($\varpi=2\tau$ in case~\ref{knap:near}, since the single class has this
width).

\begin{lemma}\label{lem:knap-fit}
Let $j<m$, and let $p_1,\dots,p_j$ be distinct admitted elements assigned
to distinct targets such that $w(p_l)\le w(h)+\varpi$ for the target $h$
assigned to $p_l$. Then $\{p_1,\dots,p_j\}+D$ is feasible. In
case~\ref{knap:near} every set of fewer than $m$ admitted elements
together with $D$ is feasible. In case~\ref{knap:spread} with
$\rho\ge\eta\sigma$, the conclusion of the first statement holds also for
$j=m$ without $D$.
\end{lemma}

\begin{proof}
The weight of the set in the first statement is at most
$w(H)-a+m\varpi+w(D)$, since at least one target is not assigned and every
target weighs at least $a$. Here $m\varpi\le a/50$ in all cases and
$w(D)\le a/16$, so the weight is at most $1$. In case~\ref{knap:near},
fewer than $m$ admitted elements weigh at most
$(m-1)(1/m+\tau)+a/16\le1-1/m+a/100+a/16<1$, since $a\le1/m$. In
case~\ref{knap:spread} with $\rho\ge\eta\sigma$, the weight of $m$
assigned elements is at most $w(H)+m\delta\le1-\rho+\eta\sigma/10<1$.
\end{proof}

\paragraph{Clusters.} In case~\ref{knap:spread} the weights of the targets
spread. Sort them and consider the $m-1<L$ differences of consecutive
weights. One of the $L$ intervals $[\gamma_{i+1},\gamma_i)$, $0\le i<L$,
contains none of these differences; fix such $i$ and let $\gamma=\gamma_i$.
The \emph{clusters} are the maximal runs of sorted weights in which
consecutive differences are less than $\gamma$, so consecutive clusters
are separated by at least $\gamma$.

\begin{lemma}\label{lem:knap-clusters}
In case~\ref{knap:spread} every cluster has diameter less than
$\gamma/10^5$, and if $\rho<\eta\sigma$ there are at least two clusters. Moreover
$\gamma\le a/100$, $\sigma\le\gamma/10^5$, and $L\delta\le\eta\sigma$.
\end{lemma}

\begin{proof}
Within a cluster all differences are below $\gamma_{i+1}=\gamma/K$, and
there are fewer than $L$ of them, so the diameter is less than
$L\gamma/K=\gamma/10^5$. Some target deviates from $1/m$ by
$\omega\ge v\ge u$, while the mean weight of the targets is
$(1-\rho)/m$, so this target deviates from the mean by at least
$u-\rho/m$. If $\rho<\eta\sigma$, this exceeds $u/2$, so the weights span
more than $u/2>\gamma/10^5$ and cannot form a single cluster. The
inequalities follow from the definitions.
\end{proof}

The clusters are used only in the analysis. The core of the tight case is
the following proposition, proved in Section~\ref{sec:knap-resources}.

\begin{proposition}\label{prop:knap-tight}
In case (b) of Lemma~\ref{lem:knap-split}, with the indicated light list
$D$, we have $f(H+D)\le2R_*+(m+c_1)\Delta$ for an absolute constant
$c_1$. The procedures of the tight case store $O_\eta(k)$ words and make
$O_\eta(1)$ value queries per arrival and at the end.
\end{proposition}

\begin{proof}[Proof of Theorem~\ref{thm:knap}]
In case (a) of Lemma~\ref{lem:knap-split}, Lemmas~\ref{lem:knap-room}
and~\ref{lem:knap-guess} give
$R_*\ge\frac12(f(O)-\eta\OPT)-8\eta\OPT\ge(1/2-9\eta)\OPT$. In case (b),
Proposition~\ref{prop:knap-tight} and~\eqref{eq:knap-goal} give
$R_*\ge\frac12(1-5\eta)\OPT-\frac12(m+c_1)\Delta\ge(1/2-4\eta)\OPT$, since
$(m+c_1)\Delta\le\eta G\le2\eta\OPT$ for $\kappa_0\ge c_1$. As
$9\eta\le\eps$, the output is a $(1/2-\eps)$-approximation. The algorithm
is deterministic. At any time there are at most $\log_2\Lambda+1$ runs,
each with $O_\eta(1)$ procedures, and each procedure stores $O_\eta(k)$
words and makes $O_\eta(1)$ queries per arrival and at the end, by
Lemmas~\ref{lem:knap-scale},~\ref{lem:knap-room}, and~\ref{lem:knap-light}, and by Proposition~\ref{prop:knap-tight}. All
queries are on stored elements and the current arrival. Neither $n$ nor
$k$ is used.
\end{proof}

\subsection{The room case}\label{sec:knap-room}

This section proves Lemma~\ref{lem:knap-room}. Fix the scale $t=t_i$. An
element is \emph{large} if its weight is at least $t^2$ and \emph{light}
if its weight is positive and less than $t^2$. The \emph{rounded weight}
of a large element is its weight rounded down to a multiple of $\eta t^3$,
and its \emph{class} is its rounded weight. A \emph{quota vector} assigns
a nonnegative integer to each class, with total at most $t^{-2}$; it
describes how many large elements of each class a solution may contain.
For a quota vector let $\theta$ be one minus the sum of the rounded
weights that it allows. The procedure runs the algorithm below for every
quota vector with $\theta\ge t$; there are $O_\eta(1)$ of them, since
$t\ge t_{2L}$.

Let $T$ be as in Lemma~\ref{lem:knap-room}, and consider the quota vector
that counts the large elements of $T$ by class. Its $\theta$ is at least
one minus the true weight of the large part of $T$, so $\theta\ge t$, and
the light part of $T$ weighs at most $\theta$. Moreover every set of large
elements within these quotas weighs at most
$1-\theta+t^{-2}\eta t^3\le1-\theta+\eta\theta$. We analyze the algorithm
for this quota vector.

\paragraph{Parameters.} Let
\[
 q_j=(1+\eta)^j\frac{\eta G}{\theta},\quad
 j^*=\min\Big\{j:q_j\ge\frac{G}{\eta\theta}\Big\},\quad
 \beta=\frac{\eta\theta}{j^*},\quad
 \xi=\min\Big\{\frac{\eta^3\beta}{\theta},\eta t^2\Big\},\quad
 \lambda=\eta t^2G .
\]
Here $j^*\le2\eta^{-3}$, and $t^2\le\eta\beta$ because $\theta\ge t$ and
$t\le\eta^6$. The numbers $q_0<\dots<q_{j^*}$ are the \emph{density
levels}, $\beta$ is the weight of a full batch, $\xi G$ is the granularity
of gain events, and $\lambda$ is the bin width for large elements.

\paragraph{The algorithm.} The algorithm grows a set $S$, starting from
the empty set, and branches at certain decisions; it simulates all
branches in parallel, and we call each branch a \emph{history}. A history
stops changing once $f(S)\ge G$. Elements of weight zero are always added
to $S$. The light elements are handled by \emph{batches}: for each
$0\le j<j^*$ there is one open batch for densities in $[q_j,q_{j+1})$. On
the arrival of a light element $e$, let $\phi=f(e\mid S)/w(e)$ be its
density. If $\phi<q_0$, it is skipped. If $\phi\ge q_{j^*}$, it is added
to $S$. Otherwise let $q_j\le\phi<q_{j+1}$: if the open batch of level $j$
weighs less than $\beta$, the element is added to $S$ and to this batch;
otherwise the batch is \emph{full} and the element is skipped.

A \emph{checkpoint} occurs right after any arrival at which a batch becomes
full, a large element is added, or $\lfloor f(S)/(\xi G)\rfloor$
increases, and once more at the end of the stream. At a checkpoint the
history branches over all subsets of the full batches to \emph{close},
subject to the rule that the total number of closings so far, multiplied
by $\beta$, is at most $\theta$. Closing a batch replaces it by an empty
open batch of the same level; its elements remain in $S$.

The \emph{key} of a large element is its class together with the bin of
width $\lambda$ of its marginal value $f(e\mid S)$. The history records
the keys of the large elements that arrived since the last checkpoint. On
the arrival of a large element whose key has not occurred since the last
checkpoint, the history branches: it skips the element, or, if adding it
respects the quota of its class, adds it to $S$. Large elements whose key
has occurred since the last checkpoint are skipped.

\paragraph{Trimming.} At the end, each history computes a feasible subset
$S'$ of $S$ and tests it. Record the marginal value of every element at
the time it was added, its \emph{profit}, and its \emph{insertion
density}, profit divided by weight. The set $S'$ contains all large
elements and all elements of weight zero of $S$. It then takes the light
elements of insertion density at least $q_{j^*}$, and then the light
elements of the levels $j^*-1,j^*-2,\dots,0$ in this order (within a level
in any order), and stops before the first element that would make the
total light weight exceed $(1-\eta)\theta$.

\begin{lemma}\label{lem:knap-trim}
The number of histories is $O_\eta(1)$, and each history stores $O_\eta(k)$
words. The set $S'$ is feasible and $f(S')\ge(1-8\eta)f(S)$.
\end{lemma}

\begin{proof}
In each history there are at most $\theta/\beta+j^*$ fillings of
batches, since each closing opens one new batch, at most $t^{-2}$ large
additions, and at most $1/\xi+1$ increases of
$\lfloor f(S)/(\xi G)\rfloor$ before the stop. Between two checkpoints a
history branches only at first occurrences of keys, and the first
addition causes a checkpoint, so each interval between checkpoints
multiplies the number of histories by at most the number of keys plus
one, which is $O_\eta(1)$ since marginal values lie in $[0,G]$. A
checkpoint multiplies it by at most $2^{j^*}$. Hence the number of
histories is $O_\eta(1)$.

Every batch weighs at most $\beta+t^2\le(1+\eta)\beta$, and at most
$\theta/\beta+j^*$ batches are ever opened, so the batches together weigh
at most $(1+\eta)(\theta+j^*\beta)=(1+\eta)^2\theta$. The light elements
of density at least $q_{j^*}$ weigh at most $\eta\theta+t^2$: before the
last of them was added, their profits summed to less than $G$, and each
profit is at least $G/(\eta\theta)$ times the weight. So the light part
of $S$ weighs at most $(1+5\eta)\theta\le2$; as light elements weigh less
than $t^2$, it splits into two feasible sets and has at most $2k$
elements. The elements of weight zero form a feasible set, and there are
at most $t^{-2}$ large elements, so a history stores $O_\eta(k)$ words.

The large elements of $S$ respect the quotas and weigh at most
$1-\theta+\eta\theta$, and the light part of $S'$ weighs at most
$(1-\eta)\theta$, so $S'$ is feasible. The light elements of density at
least $q_{j^*}$ weigh at most $\eta\theta+t^2<(1-\eta)\theta$, so they are
all taken. If no light element is omitted, $S'=S$. Otherwise the light
part of $S'$ weighs more than $(1-\eta)\theta-t^2\ge(1-2\eta)\theta$, and
every insertion density in $S'$ is at least $1/(1+\eta)$ times every
insertion density outside $S'$, because levels are taken in decreasing
order and densities within a level differ by a factor less than $1+\eta$.
Hence the average insertion density of the light part of $S'$ is at least
$1/(1+\eta)$ times that of the light part of $S$, and the light profit in
$S'$ is at least
\[
  \frac{(1-2\eta)\theta}{(1+\eta)(1+5\eta)\theta}
  \ge 1-8\eta
\]
times the light profit in $S$. All other profits are kept. Ordering $S'$
by insertion time, the marginal value of each element on its predecessors
in $S'$ is at least its profit, by submodularity. Since the profits in $S$
sum to $f(S)$, we get $f(S')\ge(1-8\eta)f(S)$.
\end{proof}

\paragraph{The analysis.} If a history reaches $f(S)\ge G$, then
$f(S')\ge(1-8\eta)G\ge f(T)/2$ by Lemma~\ref{lem:knap-trim}, as
$f(T)\le\OPT\le G$. We now select a history by specifying its decisions
in terms of $T$. If it stops, we are done; otherwise we show that it
satisfies
\begin{equation}\label{eq:knap-room}
  f(T)\le(2+4\eta)f(S)+3\eta G
\end{equation}
for its final set $S$. We call the elements of $T$ \emph{comparators}.
Fix an order of $T$ and define the \emph{residual} of a comparator $e$ as
$r_e=f(e\mid S+T_{<e})$, where $T_{<e}$ is the set of comparators
preceding $e$ in this order and $S$ is the current set. Residuals are
defined at all times, also before the comparator arrives. They
never increase, and they sum to $f(S+T)-f(S)$; since $f(S+T)$ never
decreases, the total decrease of all residuals during a period is at
most the increase of $f(S)$ during that period. A comparator in $S$ has
residual zero. During the analysis we \emph{charge} comparators, each at
most once, possibly before its arrival.

\emph{Large decisions.} At a first occurrence of a key, let $v$ be the
marginal value of the arriving large element. The selected history adds
it if some uncharged large comparator of the same class has residual at
most $v+2\lambda$, and then charges one such comparator. This respects the
quota of the class, since each addition charges a comparator of the class.

\emph{Closings.} At a checkpoint, the selected history considers the full
batches in a fixed order. For a batch of level $j$ with $q=q_j$, call an
uncharged light comparator $e$ \emph{eligible} if $r_e\le(1+2\eta)q\,w(e)$.
If the eligible comparators weigh at least $\beta$ in total, the history
closes the batch, charges first all uncharged comparators that were
skipped because this batch was full, and then further eligible
comparators until the charged weight is at least $\beta$. A comparator
skipped at a full batch of level $j$ had density less than $q_{j+1}$ at
that time, so its residual is less than $(1+\eta)q\,w(e)$: it is
eligible. Each closing charges at least $\beta$ of light comparator
weight, and different closings charge disjoint sets; since the light part
of $T$ weighs at most $\theta$, the rule on the number of closings is
respected. At the final checkpoint, the comparators skipped at a batch
that is still full and uncharged are charged to that batch.

\emph{Large comparators.} We claim that every large comparator $e$ is
charged or has residual zero at the end. Suppose that $e$ is uncharged
when it arrives. If its key occurs for the first time since the last
checkpoint, then $e$ itself qualifies, since $r_e\le f(e\mid S)=v$; so
the history adds an element, and $e$ is either charged or added, in which
case its residual becomes zero. Otherwise an element $e'$ with the same
key arrived since the last checkpoint, with marginal value $v'$ at that
time. Then $f(e\mid S)\le v'+\lambda$ at the arrival of $e$. Between the
two arrivals there was no checkpoint, so $f(S)$ increased by less than
$\xi G\le\lambda$, and the residual of $e$ at the arrival of $e'$ was at
most $f(e\mid S)+\xi G\le v'+2\lambda$. Hence at the arrival of $e'$ the
uncharged comparator $e$ qualified, the history added $e'$, and a
checkpoint followed, a contradiction. Each addition of a large element of
marginal value $v$ charges a comparator of residual at most $v+2\lambda$,
and there are at most $t^{-2}$ additions, so the final residuals of the
charged large comparators sum to at most the sum of the profits of the
large elements of $S$ plus $2\lambda t^{-2}=2\eta G$.

\emph{Light comparators.} We bound the weight charged to a batch. A batch
that becomes full at a checkpoint has no skipped comparators yet, and the
top-up exceeds $\beta$ by at most one light weight. Consider a batch that
was already full at the preceding checkpoint and was not closed there.
Then its eligible uncharged comparators weighed less than $\beta$ at that
checkpoint; in particular so did its skipped comparators that were
skipped by then, since these were eligible. A comparator skipped later but
not eligible at the preceding checkpoint had residual more than
$(1+2\eta)q\,w(e)$ then and less than $(1+\eta)q\,w(e)$ at its skip, so
its residual decreased by at least $\eta q\,w(e)$. Up to the last such
skip, $f(S)$ increased by less than $\xi G$ since the preceding
checkpoint, so these comparators weigh at most
\[
  \frac{\xi G}{\eta q}\le\frac{\xi G}{\eta q_0}=\frac{\xi\theta}{\eta^2}\le\eta\beta .
\]
Hence every batch is charged weight at most $(1+\eta)\beta$, and the
charged comparators have residual at most $(1+2\eta)q$ times their weight.
A charged batch is full, so the profits of its elements sum to at least
$q\beta$. Therefore the final residuals of the comparators charged to a
batch are at most $(1+2\eta)(1+\eta)\le1+4\eta$ times the profits of the
batch. Every light comparator that is not charged was added to $S$ or was
skipped with density less than $q_0$; the latter have total residual at
most $q_0\theta=\eta G$.

Summing, the residuals at the end are at most
$(1+4\eta)f(S)+2\eta G+\eta G$, since the profits of $S$ sum to $f(S)$.
Thus $f(T)\le f(S+T)\le(2+4\eta)f(S)+3\eta G$, which is
\eqref{eq:knap-room}.

\begin{proof}[Proof of Lemma~\ref{lem:knap-room}]
For the selected history, Lemma~\ref{lem:knap-trim}
and~\eqref{eq:knap-room} give
\[
  f(S')\ge(1-8\eta)\frac{f(T)-3\eta G}{2+4\eta}
  \ge\Big(\frac12-5\eta\Big)f(T)-\frac32\eta G\ge\frac{f(T)}2-8\eta\OPT,
\]
using $f(T)\le\OPT$ and $G<2\OPT$; histories that stop give the same bound.
The set $S'$ is tested, so $R_*\ge f(S')$. The resource bounds follow from
Lemma~\ref{lem:knap-trim}: each history makes one query per arrival, and
trimming uses recorded profits, so the final test is one query per
history.
\end{proof}

\subsection{Representatives}\label{sec:knap-reps}

From now on we are in case (b) of Lemma~\ref{lem:knap-split}, and we
analyze the procedure of the tight case that corresponds to $a$, $m$, and the weight resolution of Section~\ref{sec:knap-split}. Only admitted
elements, heavy elements in the window, are used as representatives. We
say that an element is \emph{held} if the run stores it at the end of the
stream, possibly inside one of the retained copies of a data structure
described below. At the end the run tests every set of at most $L+10$
held admitted elements, with and without the indicated light list; in
addition, some procedures below test sets during the stream. We first
dispose of the case that a target is held (Lemma~\ref{lem:knap-held}),
and afterwards assume that \emph{no target is held}.

\paragraph{Trees.} A \emph{tree} is started at some time with a
\emph{context} $E$, a set of held elements fixed at that time, a depth
bound, and a finite list $\Theta$ of real \emph{thresholds} fixed at that
time. A node $\nu$ of the tree is a sequence $P_\nu$ of distinct held
admitted elements of length at most the depth bound, and the root is the
empty sequence. The \emph{key} of an admitted element $e$ at $\nu$
consists of the weight class of $e$, the answers to the comparisons
$w(e)\le\vartheta$ for $\vartheta\in\Theta$, and the bins of $f(e\mid X)$
for all $X\subseteq E\cup P_\nu$. When an admitted element $e\notin
E\cup P_\nu$ arrives after the tree was started, then for every node
$\nu$ that existed before the arrival and is shorter than the depth bound
and has no child with the key of $e$ at $\nu$, the tree creates the child
$P_\nu+e$. Nodes are never removed. An arrival that creates a node is a
\emph{mark} of the tree. Since the depth and the number of keys are
bounded (the context will always have $O_\eta(1)$ elements), a tree has
$O_\eta(1)$ nodes and marks, and processing an arrival takes $O_\eta(1)$
value queries. The run keeps one \emph{ordinary tree}, with empty context
and no thresholds, started at the beginning of the run, with depth bound
$L+7r_0$ for a constant $r_0=r_0(\eta)$ fixed in
Section~\ref{sec:knap-layers}.

\begin{lemma}\label{lem:knap-match}
Let $\nu$ be a node that exists before an admitted element $x\notin
E\cup P_\nu$ arrives, and is shorter than the depth bound. When $x$ has
arrived, $\nu$ has a child $P_\nu+p$ with the key of $x$ at $\nu$. Either
$p=x$, or $p$ arrived before $x$, and then $p$ and $x$ have the same weight
class and threshold answers, and $|f(p\mid X)-f(x\mid X)|<\Delta$ for all
$X\subseteq E\cup P_\nu$. In the second case the child existed before $x$
arrived, so the statement can be applied again to the child.
\end{lemma}

\begin{proof}
If $\nu$ had no child with the key of $x$ before $x$ arrived, the tree
creates the child $P_\nu+x$. Otherwise the existing child has the
required properties, by the definition of keys.
\end{proof}

We say that $p$ \emph{matches} $x$ on a set $Y$ if
$f(x\mid X)\le f(p\mid X)+2\Delta$ for all $X\subseteq Y$ that will be
relevant; in Lemma~\ref{lem:knap-match} the child matches $x$ on
$E\cup P_\nu$, even with error $\Delta$.

\begin{lemma}[Prefix accounting]\label{lem:knap-prefix}
Let $c_1,\dots,c_s$ be held elements and $x_1,\dots,x_s$ distinct targets
such that $f(x_j\mid C_{j-1})\le f(c_j\mid C_{j-1})+\Delta$ for each $j$,
where $C_j=\{c_1,\dots,c_j\}$, and let $C=C_s$. Let $H'=H\setminus
\{x_1,\dots,x_s\}$ and write
\[
  F(X)=f(X\mid C),\qquad U=F(D+H'),\qquad R=R_*-f(C).
\]
Then
\begin{equation}\label{eq:knap-prefix}
  f(D+H)\le 2f(C)+U+s\Delta .
\end{equation}
If moreover $s\ge1$ and the sets $C$ and $D+H'+C_{s-1}$ are tested, then
$f(D+H)\le2R_*+s\Delta$.
\end{lemma}

\begin{proof}
By monotonicity and submodularity,
\[
 f(D+H)\le f(C+D+H')+\sum_{j=1}^sf(x_j\mid C+D+H')
 \le f(C)+U+\sum_{j=1}^s\big(f(c_j\mid C_{j-1})+\Delta\big),
\]
and the last sum is $f(C)+s\Delta$. For the second statement add the
targets $x_1,\dots,x_s$ in this order to $Y=D+H'+C_{s-1}$, which contains
every $C_{j-1}$:
$f(D+H)\le f(Y)+\sum_jf(x_j\mid C_{j-1})\le f(Y)+f(C)+s\Delta\le
2R_*+s\Delta$.
\end{proof}

Consequently it suffices to prove $U\le2R+c\Delta$ for a suitable prefix
$C$; this is the form of all comparisons below. Note that $R\ge F(X)$ for
every set $X$ such that $C+X$ is tested.

\begin{lemma}\label{lem:knap-held}
If some target is held, then $f(D+H)\le2R_*+m\Delta$. In
case~\ref{knap:spread} with $\rho\ge\eta\sigma$ the same bound holds
without assuming that a target is held.
\end{lemma}

\begin{proof}
Let $h$ be a held target. If $m=1$, then $f(D+h)\le f(D)+f(h)\le2R_*$.
Otherwise match the other targets, in arrival order, along the ordinary
tree: starting at the root, apply Lemma~\ref{lem:knap-match} to the
current node and the next target, and move to the child. Each node used
existed before the next target arrived, since it was created no later
than the previous target. This gives $c_1,\dots,c_{m-1}$ as in
Lemma~\ref{lem:knap-prefix} (possibly $c_j=x_j$), each in the weight class
of its target. The sets $C=C_{m-1}$ and $D+h+C_{m-2}$ consist of held
admitted elements and $D$, and they are feasible by
Lemma~\ref{lem:knap-fit}, since each omits at least one target. They are
tested, and Lemma~\ref{lem:knap-prefix} applies with $H'=\{h\}$. In
case~\ref{knap:spread} with $\rho\ge\eta\sigma$, match all $m$ targets in
the same way; $C_m$ is feasible by Lemma~\ref{lem:knap-fit}, and so is
$D+C_{m-1}$.
\end{proof}

\paragraph{Interleaving.} The next lemma explains the role of marks:
between two marks the tree contains every path that we may want.

\begin{lemma}\label{lem:knap-interleave}
Suppose no target is held. Let $x_1,\dots,x_q$ be targets, in arrival
order, such that no mark of a tree occurs between the arrivals of $x_1$
and $x_q$. Let $\nu$ be a node that exists before $x_1$ arrives, and let
$z_1z_2\cdots z_s$ be any sequence of these targets, with repetitions,
such that $|P_\nu|+s$ is at most the depth bound. Then there are nodes
$\nu=\nu_0,\nu_1,\dots,\nu_s$, all existing before $x_1$ arrives, such
that $\nu_l$ is a child of $\nu_{l-1}$ whose last element $p_l$ matches
$z_l$ on $E\cup P_{\nu_{l-1}}$ with error $\Delta$ and lies in the weight
class of $z_l$.
\end{lemma}

\begin{proof}
By induction on $l$. Since $\nu_{l-1}$ exists before $z_l$ arrives,
Lemma~\ref{lem:knap-match} gives a child with the key of $z_l$; its last
element is not $z_l$, since targets are not held, and it is a node
existing at the arrival of $z_l$. As no node is created between the
arrivals of $x_1$ and $x_q$, and the arrivals of the targets themselves
create no node, it existed before $x_1$ arrived.
\end{proof}

We call targets as in Lemma~\ref{lem:knap-interleave}
\emph{simultaneous}. For simultaneous targets we will use \emph{rounds}:
starting at $\nu$, append one representative of each target in a fixed
order, then again one of each, and so on. Each entry of a round matches
its target on all elements of the earlier rounds and earlier entries of
its own round, and on the context.

\paragraph{Cuts and anchors.} A tree has $O_\eta(1)$ marks, so the
algorithm can afford to act at each of them: at every mark it saves a
copy of prescribed data structures and starts prescribed procedures on the
subsequent stream. We say that the analysis \emph{cuts} at a mark. Each
tree also maintains, for every key at its root, the lightest element with
this key that has arrived since the tree was started (the earliest among
the lightest).

\begin{lemma}[Anchors]\label{lem:knap-anchor}
Suppose that a mark separates a target $x$ from all later targets that are
still to be handled. Then the lightest element $p$ with the root key of
$x$, among the elements that arrived before the mark, is held at the
mark, satisfies $w(p)\le w(x)$, has the same weight class and threshold
answers as $x$, and satisfies $|f(p\mid X)-f(x\mid X)|<\Delta$ for all
$X\subseteq E$.
\end{lemma}

\begin{proof}
The target $x$ arrived before the mark and has this key, so the lightest
such element is no heavier. Equal root keys give the remaining
properties.
\end{proof}

An element fixed in this way before all remaining targets is an
\emph{anchor}. More generally, any held element $p$ that arrived before
all remaining targets, with $w(p)\le w(x)$ and the same key on the context
as a target $x$, is an anchor for $x$, provided the procedure for the
remaining targets with $C+p$ in place of $C$ was started before the
remaining targets arrived. At every mark, the algorithm starts this
procedure (a \emph{continuation}) for the lightest element of every root
key.

\paragraph{One or two remaining targets.} Let $C$ be a set of held elements
fixed at some time $t_C$, and $F,U,R$ as in Lemma~\ref{lem:knap-prefix}.
The \emph{type} of an admitted element after $t_C$ consists of its weight
class, its threshold answers, and the bin of $f(e\mid C)$. The \emph{pair
test} for $C$ works as follows on the stream after $t_C$. It maintains
the lightest element of each type and the best feasible value of $C+e$
over all arrivals $e$. For every unordered pair of types $\{\kappa,
\kappa'\}$, possibly equal, it stores the \emph{first feasible pair}: on
the arrival of an element $e$ of type $\kappa$, if no pair of these types
is stored yet, it checks whether $w(C)+w(e)+w(e')\le1$ for the lightest
earlier element $e'$ of type $\kappa'$ (other than $e$), and if so stores
$\{e,e'\}$ permanently. Once the pair $\{p,p'\}$ of types $\kappa,\kappa'$
is stored, every later arrival of type $\kappa'$ is tested together with
$C+p$, and every later arrival of type $\kappa$ together with $C+p'$,
whenever feasible. At the end, $C+D+p$ is tested for every stored
endpoint $p$, if feasible.

\begin{lemma}[Pair test]\label{lem:knap-pair}
Let $i$ and $j$ be targets arriving after $t_C$ that are not held, with
$w(C)+w(i)+w(j)\le1$, and suppose that $C+D+p$ is feasible for every
admitted $p$ with $w(p)\le\max\{w(i),w(j)\}+\varpi$. Then
$F(D+i+j)\le2R+\Delta$. If $i$ is a target arriving after $t_C$ with
$w(C)+w(i)\le1$ and $C+D$ is tested, then $F(D+i)\le2R$.
\end{lemma}

\begin{proof}
The second statement is $F(D+i)\le F(D)+F(i)\le2R$. For the first, let
$\kappa_i,\kappa_j$ be the types of $i,j$. The stored pair is formed at
the first arrival after which the elements seen so far contain a feasible
pair of these types, since at that arrival the lightest earlier element of
the other type completes it. The targets $i,j$ form a feasible pair, so
the pair is formed no later than the arrival of $j$, and strictly earlier
since $j$ is not held; similarly it is not formed at the arrival of $i$.
Up to exchanging the names of $i$ and $j$, we find an endpoint $p$ of
type $\kappa_i$ such that $C+p+j$ was tested:
\begin{itemize}
\item If the pair $\{p_i,p_j\}$ was formed before $i$ arrived, then
$w(p_i)+w(j)$ and $w(p_j)+w(i)$ cannot both exceed $1-w(C)$, since
$w(p_i)+w(p_j)$ and $w(i)+w(j)$ are both at most $1-w(C)$. If
$w(C)+w(p_i)+w(j)\le1$, then $p_i$ was tested with $j$; otherwise $p_j$
was tested with $i$, and we exchange the names.
\item If it was formed by an arrival $e$ between $i$ and $j$ of type
$\kappa_j$, the other endpoint $p$ is the lightest earlier element of
type $\kappa_i$, so $w(p)\le w(i)$ and $p$ was tested with $j$.
\item If it was formed by an arrival $e$ between $i$ and $j$ of type
$\kappa_i$ only, the other endpoint $p'$ arrived before $e$. The elements
before $e$ contain no feasible pair of these types, and they include $i$
and $p'$, so $w(i)+w(p')>1-w(C)\ge w(e)+w(p')$. Thus $p=e$ is lighter than
$i$ and was tested with $j$.
\end{itemize}
In all cases $F(i)\le F(p)+\Delta$, since $p$ and $i$ have the same type,
and $C+D+p$ was tested. Hence
\[
 F(D+i+j)\le F(D+p)+F(i\mid D+p)+F(j\mid D+p+i)
 \le F(D+p)+F(p)+\Delta+F(j\mid p)\le 2R+\Delta,
\]
using $F(p)+F(j\mid p)=F(p+j)\le R$.
\end{proof}

\subsection{Two lists with exact weight bounds}\label{sec:knap-lists}

This section is needed only for case~\ref{knap:near}, where all admitted
elements form one weight class. We first recall Ramsey's theorem in the
form we use.

\begin{lemma}[Finite selection]\label{lem:knap-ramsey}
For all positive integers $q,r,p,c$ there is $N=N(q,r,p,c)$ with the
following property. Let $Y_1,\dots,Y_p$ be sequences of length at least
$N$, and let $\chi$ assign one of $c$ colors to every tuple
$(S_1,\dots,S_p)$ of sets $S_l\subseteq Y_l$ with $|S_l|\le q$. Then there
are subsequences $Y'_l$ of $Y_l$ of length $r$ such that
$\chi(S_1,\dots,S_p)$, for $S_l\subseteq Y'_l$, depends only on
$(|S_1|,\dots,|S_p|)$.
\end{lemma}

\begin{proof}
For $p=1$, apply Ramsey's theorem for hypergraphs~\cite{Ram30} to the sets
of size $1,2,\dots,q$ in turn; homogeneity is inherited by subsequences.
For $p>1$ we use induction. Let $c'=c^{q+1}$, and let
$n_1,\dots,n_{p-1}$ be lengths that suffice for $p-1$ sequences, target
length $r$, and $c'$ colors. Restrict $Y_1,\dots,Y_{p-1}$ to their first
$n_l$ entries. Color each $S_p\subseteq Y_p$ with $|S_p|\le q$ by the
function $(S_1,\dots,S_{p-1})\mapsto\chi(S_1,\dots,S_p)$; there are
finitely many such functions, so the case $p=1$ yields a subsequence
$Y'_p$ of length $r$ on which $\chi$ depends only on
$S_1,\dots,S_{p-1}$ and $|S_p|$. Finally color $(S_1,\dots,S_{p-1})$ by the
vector of colors $\chi(S_1,\dots,S_p)$ for $|S_p|=0,\dots,q$, which uses at
most $c'$ colors, and apply the induction hypothesis.
\end{proof}

\paragraph{Rounds and homogeneity.} Fix a set $E$ of held elements and a
set of one or two \emph{labels}. A \emph{round} is a vector with one held
admitted element per label; the entries of a round for different labels
may coincide. A sequence of rounds $Y_1,Y_2,\dots$ with pairwise disjoint
rounds defines \emph{words}: a word chooses indices $i_1<\dots<i_s$ and a
label $\ell_1,\dots,\ell_s$ for each, and selects the set of entries
$Y_{i_1,\ell_1},\dots,Y_{i_s,\ell_s}$; its \emph{label sequence} is
$(\ell_1,\dots,\ell_s)$. The sequence is \emph{homogeneous relative to $E$}
if
\begin{enumerate}[label=(H\arabic*)]
\item for every $X\subseteq E$ and every label sequence of length at most
ten, the bin of $f(X+\text{selected set})$ is the same for all words with
this label sequence;
\item for every label, all entries for this label have the same weight
class, threshold answers, and bins of $f(\cdot\mid X)$, $X\subseteq E$ (the
\emph{key on $E$});
\item for all labels $\ell,\ell'$, whether $w(Y_{i,\ell})>w(Y_{i',\ell'})$
is the same for all $i<i'$.
\end{enumerate}
These conditions refer only to values on held elements. The number of
possible colors is $O_\eta(1)$ when $|E|=O_\eta(1)$, since all values
involved are at most $(|E|+10)G$.

\begin{lemma}[Two lists]\label{lem:knap-two}
Fix a stored set $E$ with $|E|=O_\eta(1)$, a threshold list, an interval
of the stream that starts after $E$ is fixed, one or two labels, and an
integer $r\ge10$. There is a procedure on this interval, with
$O_\eta(1)$ words of storage and $O_\eta(1)$ value queries per arrival
(for fixed $r$ and $|E|$), with the following property. Let $x$ be a
target arriving in the interval (one label), or let $x,y$ be distinct
targets arriving in the interval, with $x$ given the first label and $y$
the second. At the end of the interval one of the following holds.
\begin{enumerate}[label=(O\arabic*)]
\item\label{knap:o1} One of the targets is held by the procedure.
\item\label{knap:o2} (Two labels.) There are a held element $p$ and
$z\in\{x,y\}$ such that $p$ is an anchor for $z$: $p$ has the same key on
$E$ as $z$, $w(p)\le w(z)$, and $p$ was fixed, and its continuation
started, before the arrival of the target in $\{x,y\}$ other than $z$.
\item\label{knap:o3} There are held sequences of rounds
$A=(A_1,\dots,A_r)$, the \emph{early list}, and
$\bar A=(\bar A_1,\dots,\bar A_r)$, the \emph{affordable list}, such that
the concatenation $A\bar A$ is homogeneous relative to $E$, and for each
label with target $z$:
 \begin{enumerate}
 \item every entry of $A$ and of $\bar A$ for this label has the key of
 $z$ on $E$;
 \item every entry of $\bar A$ for this label weighs at most $w(z)$;
 \item for every $X\subseteq E$, every word $W$ in $A$ of length at most
 nine, and every index $i'$ larger than the indices of $W$,
 $|f(z\mid X+W)-f(A_{i',z}\mid X+W)|<2\Delta$, where $A_{i',z}$ is the
 entry of $A_{i'}$ for the label of $z$.
 \end{enumerate}
 With two labels, in addition, either every entry of $\bar A$ weighs at
 most $\min\{w(x),w(y)\}$, or for some naming $\{z,z'\}=\{x,y\}$ we have
 $w(z)\le w(z')$ and every entry of $A$ for the label of $z$ weighs at
 most $w(z')$.
\end{enumerate}
The procedure may attach a prescribed continuation to every anchor that
it fixes; the storage of the continuations is counted separately, and at
any time $O_\eta(1)$ of them are retained.
\end{lemma}

The procedure keeps the lightest element of each type as a pivot and
passes strictly lighter elements down to a child. A target that is not
passed down has a pivot that is no heavier, and this pivot is an anchor.
Since an unbounded number of strict improvements is possible, the depth is
kept bounded by \emph{renewals}, which use Lemma~\ref{lem:knap-ramsey} to
certify the targets seen so far by two lists.

\begin{proof}
\emph{Nodes and states.} The procedure maintains a rooted tree of
\emph{nodes}. A node $\nu$ has a \emph{history} $P_\nu$, a sequence of
rounds, and an \emph{input}: some of the arrivals, each with a nonempty set
of labels for which it is \emph{eligible}. The root has empty history, its
input consists of all admitted arrivals in the interval, and every
arrival is eligible for every label. The key of an element at $\nu$ is its
key at the context $E$ and history $P_\nu$, defined as for trees, with the
thresholds of the procedure. A \emph{state} $\varsigma$ of $\nu$ is a
vector with one key per label; an input element of $\nu$ is \emph{counted}
for a label in $\varsigma$ if it is eligible for the label and has the
corresponding key. A state maintains, for each label, the lightest element
counted for this label since the state was created (the earliest among
the lightest), its \emph{running minima}. All states of a node are handled
in parallel; a state is created when the first element counted in it
arrives.

\emph{Boundaries and pivots.} The first arrival after which all running
minima of a state $\varsigma$ are defined is its first \emph{boundary}. At
a boundary, the vector of running minima becomes the \emph{pivot}
$\pi$ of $\varsigma$, the boundary arrival is stored, and a \emph{child}
node with history $P_\nu\pi$ is created. The child receives input from the
next arrival on. With one label, every later element counted in
$\varsigma$ is passed to the child. With two labels, a later element
counted in $\varsigma$ is passed to the child with the set of labels
$\ell$ for which it is counted and strictly lighter than $\pi_\ell$, if
this set is nonempty. With two labels, at every boundary the procedure
fixes each pivot entry as an anchor and starts its continuation right
after the boundary. The running minima continue to be updated after a
boundary. At any time, the \emph{current} pivots form paths: the pivot of a
state of the root, the pivot of a state of its current child, and so on.

\emph{Coverage.} Consider targets counted in $\varsigma$ (with two
labels, $x$ counted for the first label and $y$ for the second), and a
boundary $b$ of $\varsigma$ with pivot $\pi$, where $\pi$ is the vector of
running minima after the arrival at $b$. We say the targets are
\emph{before}, \emph{across}, or \emph{after} $b$ if both, exactly one (the
earlier), or none of them arrived at or before $b$.
\begin{itemize}
\item Across $b$: the earlier target $z$ is counted for its label $\ell$
before $b$, so $w(\pi_\ell)\le w(z)$, and $\pi_\ell$ has the key of $z$
on $E$. If $\pi_\ell=z$, then $z$ is held; otherwise $\pi_\ell$ is an
anchor for $z$, fixed at $b$, before the later target.
\item After $b$, two labels: if $w(x)\ge w(\pi_1)$, then $\pi_1$ is an
anchor for $x$, fixed before both targets; similarly for $y$. Otherwise
both targets are passed to the child, and they are counted in one of its
states.
\item After $b$, one label: the target is passed to the child.
\item Before the first boundary: then the later target arrived at the
boundary (otherwise the minima were defined earlier) and is stored.
\end{itemize}
Thus, as long as the boundary information is retained, all targets
counted in $\varsigma$ that are not before its current boundary are
covered by \ref{knap:o1}, \ref{knap:o2}, or recursively by the child.

\emph{Renewal.} Let $\varsigma$ be a state of a node $\nu$ with current
pivot $\pi$ and current boundary $b$. A \emph{certificate} for
$\varsigma$ consists of $r$ rounds $A$ of $P_\nu$ and $r$ further rounds
$\bar A$ on the current path through $\pi$, such that $A,\pi,\bar A$ in
path order (with one label, $\pi$ may be interspersed with $\bar A$; with
two labels $\bar A$ comes after $\pi$) is homogeneous relative to $E$, and
every entry of $\bar A$ weighs at most the entry of $\pi$ for the same
label. A \emph{renewal} of $\varsigma$ at an arrival $b'$ stores the
certificate (replacing any previous certificate of $\varsigma$), discards
the previously frozen part of $\varsigma$ if any, and \emph{freezes} the
current pivot, its boundary information, and the current child with its
entire subtree, as they stand. A frozen subtree receives no further input,
although continuations attached to its anchors keep running. Then $b'$
becomes the new current boundary: the new current pivot is the vector of
running minima after $b'$, and a new empty child is created, with anchors
and continuations as at any boundary.

We claim that a certificate covers all targets counted in $\varsigma$ that
are before $b$. Indeed, $\pi$ is the vector of running minima after $b$,
so $w(\pi_\ell)\le w(z)$ for the target $z$ of label $\ell$, and $z$ has
the key of $\pi_\ell$ at $E\cup P_\nu$. We verify \ref{knap:o3} for the
lists $A,\bar A$, or find an anchor. Property (a) holds by (H2), since
$\pi_\ell$ has the key of $z$ on $E$. Property (b) holds since entries of
$\bar A$ weigh at most $w(\pi_\ell)\le w(z)$. For (c), let $X\subseteq
E$ and let $W$ be a word in $A$ of length at most nine; then
$X\cup W\subseteq E\cup P_\nu$, so $|f(z\mid X+W)-f(\pi_\ell\mid
X+W)|<\Delta$, and by (H1) applied to the words $W\pi_\ell$ and
$WA_{i',\ell}$, which have the same label sequence,
$|f(\pi_\ell\mid X+W)-f(A_{i',\ell}\mid X+W)|<\Delta$. (If $z\in E\cup
P_\nu$, then $z$ is held.) With two labels, name the labels $1,2$ so that
$w(\pi_1)\le w(\pi_2)$, and let $z_1,z_2$ be the corresponding targets. If
an entry of label $1$ in an earlier round of $A\pi\bar A$ is heavier than
the entry of label $2$ in a later round, then by (H3) this holds for all
pairs of rounds, so every entry of $\bar A$ for label $2$ is lighter than
$w(\pi_1)$; entries of $\bar A$ for label $1$ are lighter than $w(\pi_1)$
too, because weights strictly decrease along a current path for each
label. Hence all entries of $\bar A$ weigh at most
$w(\pi_1)\le\min\{w(z_1),w(z_2)\}$. Otherwise every entry of $A$ for label
$1$ weighs at most $w(\pi_2)\le w(z_2)$. If $w(z_1)\le w(z_2)$ this is the
second alternative. If $w(z_1)>w(z_2)$, an entry of $A$ for label $1$ is
an anchor for $z_1$: it has the key of $z_1$ on $E$, it weighs at most
$w(z_2)<w(z_1)$, and it is the pivot entry of an ancestor state, fixed at
a boundary that precedes every input of $\nu$, hence both targets.

\emph{Coverage after renewals.} Let $b_0$ be the first boundary of
$\varsigma$ and $b_1<b_2<\dots$ the arrivals at which it renews; after
the renewal at $b_{j+1}$, the certificate covers the targets before
$b_j$, and the frozen part has boundary $b_j$. Consider targets counted in
$\varsigma$ after the renewal at $b_{j+1}$, and let $z$ be the earlier
one. If both arrived at or before $b_j$, the certificate covers them. If
$z$ arrived at or before $b_j$ and the other after $b_j$, they are across
$b_j$, whose boundary information is retained in the frozen part. If both
arrived after $b_j$ and at or before $b_{j+1}$, they are after $b_j$ and
covered by the frozen pivot and the frozen child, as they stood at
$b_{j+1}$. If $z$ arrived in $(b_j,b_{j+1}]$ and the other later, they are
across $b_{j+1}$. If both arrived after $b_{j+1}$, they are after the
current boundary. Before the first renewal the same argument applies with
$b_0$. By induction on the height of the subtree, the targets are covered,
and the information used is retained: a certificate uses an anchor of an
ancestor only while the ancestor is retained, because discarding the
ancestor discards the subtree containing the certificate.

\emph{Bounded depth.} Let $N$ be given by Lemma~\ref{lem:knap-ramsey} for
the sequence of rounds of a single path ($p=1$), sets of at most ten
rounds, target length $2r+1$, and the coloring of a set of rounds by all
the data in (H1)--(H3): for each label sequence and each $X\subseteq E$
the bin of $f(X+\text{selected set})$, for single rounds their keys on
$E$, and for pairs of rounds the weight comparisons. After each arrival,
while some current path has more than $N$ pivots, the procedure applies
Lemma~\ref{lem:knap-ramsey} to the first $N$ of them and obtains $2r+1$
homogeneous rounds. With two labels, the first $r$ form $A$, the next is
$\pi$, and the last $r$ form $\bar A$; weights strictly decrease along
the path for each label, so $\bar A$ is lighter than $\pi$. With one
label, the first $r$ form $A$, $\pi$ is a heaviest of the remaining $r+1$,
and the others form $\bar A$. The rounds of $A$ lie in the history of the
state of $\pi$, and $\pi$ is not the last pivot of the path, so the
renewal of its state freezes at least one current pivot and replaces it by
an empty child. Hence this loop terminates, and afterwards all current
paths have at most $N$ pivots. An arrival creates children only at
existing nodes, and new children receive input only from the next
arrival, so a path grows by at most one pivot per arrival. Thus all
current and frozen subtrees have depth at most $N+1$.

\emph{Resources.} At depth $d$ a node has $O_\eta(1)$ states, since keys
at $E\cup P_\nu$ involve $2^{|E|+2d}$ sets. Each state stores a current
and a frozen pivot with their boundary information, a certificate of
$2r+1$ rounds, and one current and one frozen child. By induction from
depth $N+1$ upwards, every subtree has $O_\eta(1)$ nodes, and the number of
retained boundaries, and hence of retained continuations, is
$O_\eta(1)$. Processing an arrival computes its keys at the current nodes
and, during renewals, the colors of sets of rounds on current paths, all
on held elements; this takes $O_\eta(1)$ queries. Rounds are pairwise
disjoint, since the input of a child starts after the boundary of its
parent. Ties are broken deterministically.
\end{proof}

\subsection{Words, layers and the finite comparisons}\label{sec:knap-layers}

This section develops the common framework for the comparisons of
Sections~\ref{sec:knap-gap} and~\ref{sec:knap-near}. Its result,
Lemma~\ref{lem:knap-cert}, turns a family of feasible tests into the
bound $U\le2R+O(\Delta)$; the finite part of the argument is verified in
Appendix~\ref{app:knap-check}.

\paragraph{Configurations.} A \emph{configuration} consists of the
following data.
\begin{itemize}
\item A set $C$ of held elements, fixed before the arrival of the
\emph{remaining targets} $H'$, where $M=|H'|\le7$; $F,U,R$ are as in
Lemma~\ref{lem:knap-prefix}.
\item A partition of $H'$ into \emph{blocks} $H_1,\dots,H_b$, in this
order, of sizes $b_1,\dots,b_b$. (Usually earlier blocks contain earlier
targets, but only the matching properties below are used.)
\item For each block a \emph{source} of representatives, of one of three
kinds. Let $E_i$ consist of $C$ and all elements of the sources of the
blocks before $i$.
 \begin{description}[leftmargin=1.5em,labelwidth=1em]
 \item[Ordered.] The targets of the block are ordered as $z_1,\dots,z_q$,
 and each $z_j$ has a list of held elements. An entry of the list of $z_j$
 \emph{matches} $z_j$: $f(z_j\mid X+W)\le f(e\mid X+W)+2\Delta$ for every
 $X$ contained in $E_i$ together with the lists of $z_1,\dots,z_{j-1}$, and
 every set $W$ of at most nine earlier entries of the list of $z_j$.
 \item[Simultaneous.] A sequence of rounds with one entry per target of
 the block, such that the entry of target $z$ in a round matches $z$:
 $f(z\mid X+W)\le f(e\mid X+W)+2\Delta$ for $X\subseteq E_i$ and every word
 $W$ of length at most nine in the earlier rounds.
 \item[Two lists.] An early list $A$ and an affordable list $\bar A$ of
 rounds, one label per target of the block (one or two targets), such
 that $A$ is a simultaneous source and $A\bar A$ is homogeneous relative to
 a set containing $E_i$.
 \end{description}
\item A light set $D$ such that $C+D$ is tested.
\end{itemize}
All lists and sequences of rounds have length at least $r_0$, a constant
depending only on $\eta$ that we fix now: $r_0$ is the number $N$ of
Lemma~\ref{lem:knap-ramsey} for $p=14$ sequences, $q=10$, $r=10$, and
the coloring described next.

\paragraph{Thinning.} In the analysis we apply
Lemma~\ref{lem:knap-ramsey} once more to the at most $14$ sequences of a
configuration (one per ordered target, one per simultaneous block, two
per two-list block). A tuple of sets of at most ten positions is colored
by the bins of $f(C+Y+X)$ over all assignments of labels to the chosen
positions of round sequences, all $Y\in\{\varnothing,D\}$ and all
$X\subseteq H'$, where $X$ also denotes the selected entries; these values
are at most $(L+20)G$, so the number of colors is $O_\eta(1)$. We keep
the resulting subsequences of length ten. Matching and homogeneity are
inherited by subsequences. From now on positions refer to the kept
subsequences, and we obtain:

\emph{Position independence.} Two selections of entries that use the same
numbers of positions in each sequence, with the same labels in the same
order within each round sequence, give values $f(C+Y+X)$ that differ by
less than $\Delta$, for all $Y$ and $X$ as above.

\paragraph{Words.} Each block has letters. An ordered or simultaneous
block $i$ has one letter, written $\kw a,\kw b,\kw c,\kw d$ for
$i=1,2,3,4$. A two-list block whose targets are named $x,y$ has the early
letters $\kw x,\kw y,\kw a$ and the affordable letters $\kw X,\kw Y,\kw
A$, where $\kw a$ and $\kw A$ stand for a uniformly random label; a
two-list block with a single target has one early and one affordable
letter, written in lower and upper case. A \emph{word} $w$ is a
concatenation of parts, one per block in order, where in the part of a
two-list block the early letters come first; $|w|\le10$. Its
\emph{realization} $P(w)$ is a random set of held elements, chosen
independently for different blocks:
\begin{itemize}
\item for an ordered block with $s$ letters, draw a uniformly random weak
composition $(t_1,\dots,t_q)$ of $s$, that is, nonnegative integers with
sum $s$, and take the first $t_j$ positions of the list of $z_j$;
\item for a simultaneous block with $s$ letters, take the first $s$
rounds, each with an independent uniform label;
\item for a two-list block, the early letters take the first rounds of $A$
in order and the affordable letters the first rounds of $\bar A$, each
with the label of its letter, or an independent uniform label for $\kw a$
and $\kw A$.
\end{itemize}
The \emph{layers} of a word are
\[
  h(w)=\E F(P(w)),\qquad g(w)=\E F(P(w)+D),\qquad
  u_I(w)=\E F\Big(P(w)+D+\textstyle\sum_{i\in I}H_i\Big)
\]
for nonempty $I\subseteq\{1,\dots,b\}$; we also write $u_\varnothing=g$.
We call $h$ the \emph{bare} layer. Note $h(\varnothing)=0$. The algorithm
never computes these averages; they are tools of the analysis.

\begin{lemma}[Layer inequalities]\label{lem:knap-layer}
Let $J$ be any layer, $w$ a word, and $w_i,w_j,w_{ij}$ the words obtained by
deleting the letters at distinct positions $i$, $j$, or both. Up to an
additive error of $O(\Delta)$:
\begin{enumerate}[label=(L\arabic*)]
\item\label{knap:L1} $J(w_i)\le J(w)$;
\item\label{knap:L2} $J(w)+J(w_{ij})\le J(w_i)+J(w_j)$;
\item\label{knap:L3} $h(w)\le g(w)\le u_I(w)$, and $g-h$ and $u_I-g$ do not
increase when a letter is added: $(g-h)(w)\le(g-h)(w_i)$ and
$(u_I-g)(w)\le(u_I-g)(w_i)$.
\end{enumerate}
Moreover, exactly,
\begin{enumerate}[label=(L\arabic*),resume]
\item\label{knap:L4} if $w$ contains $\kw a$ (or $\kw A$), and $w',w''$
replace one occurrence by $\kw x$ and by $\kw y$ (by $\kw X$ and $\kw Y$),
then $J(w)=\frac12(J(w')+J(w''))$;
\end{enumerate}
and, up to an error $\Delta$, for the bare layer only,
\begin{enumerate}[label=(L\arabic*),resume]
\item\label{knap:L5} if the last nonempty part of $w$ belongs to a two-list
block, then $h(w)=h(w')$, where $w'$ moves this part, with the same labels
in the same order, entirely into the early list, or entirely into the
affordable list.
\end{enumerate}
\end{lemma}

\begin{proof}
For \ref{knap:L1}--\ref{knap:L3} we couple the realizations of the words so
that deleting a letter deletes one selected element, up to position
independence; then the inequalities follow from monotonicity and
submodularity of $X\mapsto f(C+Y+X)$, applied to sets of the form $Q$,
$Q+e$, $Q+e'$, $Q+e+e'$. For a simultaneous or two-list block, deleting a
letter removes its round; the remaining selected rounds are not the first
ones, which costs less than $\Delta$ per value by position independence.
For an ordered block with $q$ targets we draw the labels of the $s$
letters one at a time: the next label is $j$ with probability
proportional to one plus the number of earlier labels equal to $j$. A
sequence of labels with counts $t_1,\dots,t_q$ then has probability
$\prod_jt_j!/(q(q+1)\cdots(q+s-1))$, which depends only on the counts, so
the sequence is exchangeable and its vector of counts is uniform over the
weak compositions of $s$. The $u$th label $j$ takes the next unused
position of the list of $z_j$. Deleting one or two letters deletes the
corresponding draws; by exchangeability the remaining draws have the
distribution for the shorter word, and the selected positions differ from
the first ones, which costs less than $\Delta$ per value.
\ref{knap:L4} is linearity of expectation. For \ref{knap:L5}, all other
selected elements and $C$ lie in a set relative to which the two-list
source of this block is homogeneous, so by (H1) the bins of $f(C+Q)$ agree
for the two realizations.
\end{proof}

\paragraph{The charge of a block.} For a word $w$ and a block $i$, let $v$
be the part of $w$ in the blocks before $i$, let $p$ be $v$ followed by the
early part of block $i$ (for ordered and simultaneous blocks, the whole
part), let $s=|p|-|v|$, and let $\kw e_i$ be the letter of block $i$ (the
uniform early letter for a two-list block). Define
\begin{align}
 d_i(w)&=b_i\big(h(p\kw e_i)-h(p)\big)
   &&\text{simultaneous or two lists,}\label{eq:knap-sim}\\
 d_i(w)&=\frac{b_i+s}{1+s}\big(h(p\kw e_i)-h(v)\big)-\big(h(p)-h(v)\big)
   &&\text{ordered.}\label{eq:knap-ord}
\end{align}
For a two-list block with targets $x,y$, \ref{knap:L4} gives the
equivalent form $d_i(w)=h(p\kw x)+h(p\kw y)-2h(p)$, which uses no uniform
letter. Note that the charge of a block never uses its affordable list.

\begin{lemma}[Charges]\label{lem:knap-charge}
For every word $w$ and block $i$,
$\sum_{z\in H_i}\E F(z\mid P(w))\le d_i(w)+O(\Delta)$. Consequently, for
every $I\subseteq\{1,\dots,b\}$,
\begin{align}
  U&\le u_I(w)+\sum_{i\notin I}d_i(w)+O(\Delta),\label{eq:knap-chargeU}\\
  u_I(w)&\le g(w)+\sum_{i\in I}d_i(w)+O(\Delta).\label{eq:knap-chargeI}
\end{align}
\end{lemma}

\begin{proof}
Under the natural coupling $P(p)\subseteq P(w)$, so
$F(z\mid P(w))\le F(z\mid P(p))$. For a simultaneous or two-list block,
the matching property, applied with $X$ the part of $C+P(p)$ outside
block $i$ and $W$ the selected early entries of block $i$, gives
$F(z\mid P(p))\le F(e_z\mid P(p))+2\Delta$, where $e_z$ is the entry of $z$
in round $s+1$. Summing over the $b_i$ targets and averaging over the
labels, $\sum_z\E F(e_z\mid P(p))=b_i(h(p\kw e_i)-h(p))$.

For an ordered block, condition on the selections in the earlier blocks
and, for a count vector $t=(t_1,\dots,t_q)$, let $\Phi(t)$ be the value of
$F$ on the earlier selections and the first $t_j$ positions of the list of
$z_j$ for all $j$, minus the value without the block. Let
$t_{\le j}=(t_1,\dots,t_j,0,\dots,0)$ and let $e_j$ be the $j$th unit
vector. By submodularity and the matching property, $F(z_j\mid P(p))$
for the composition $t$ is at most
$\Phi(t_{\le j}+e_j)-\Phi(t_{\le j})+2\Delta$ (the conditioning set
$t_{\le j}$ is a subset of $P(p)$, and position $t_j+1$ of the list of
$z_j$ matches $z_j$). Let $A_q(s)=\sum_{|t|=s}\Phi(t)$, the sum over weak
compositions of $s$ into $q$ parts. We claim
\begin{equation}\label{eq:knap-telescope}
  \sum_{|t|=s}\sum_{j=1}^q\big(\Phi(t_{\le j}+e_j)-\Phi(t_{\le j})\big)
  =A_q(s+1)-A_q(s).
\end{equation}
For $q=1$ both sides equal $\Phi(s+1)-\Phi(s)$. For $q>1$, split the inner
sum into $j<q$ and $j=q$. The terms with $j<q$ do not depend on $t_q$;
grouping the compositions by $t_q=s-u$ and applying the claim for $q-1$
to the first $q-1$ coordinates, with $A_{q-1}(u)=\sum\Phi(t)$ over
compositions with $t_q=0$ and $|t|=u$, they sum to
$\sum_{u=0}^{s}(A_{q-1}(u+1)-A_{q-1}(u))=A_{q-1}(s+1)-A_{q-1}(0)$. The
terms with $j=q$ sum to $\sum_{|t|=s}\Phi(t+e_q)-A_q(s)$, and
$\sum_{|t|=s}\Phi(t+e_q)=A_q(s+1)-A_{q-1}(s+1)$, since the compositions of
$s+1$ with $t_q\ge1$ are exactly the vectors $t+e_q$. As $A_{q-1}(0)=
\Phi(0)=0$, the claim follows. There are $\binom{s+q-1}{q-1}$ weak
compositions of $s$, and
$\binom{s+q}{q-1}/\binom{s+q-1}{q-1}=(q+s)/(1+s)$. Dividing
\eqref{eq:knap-telescope} by the number of compositions of $s$ and
averaging over the earlier blocks gives \eqref{eq:knap-ord}, since
$h(p)-h(v)$ and $h(p\kw e_i)-h(v)$ are the averages of $\Phi$ over the
compositions of $s$ and of $s+1$.

For \eqref{eq:knap-chargeU}, by monotonicity and submodularity,
$U\le F(P(w)+D+H')\le F(P(w)+D+\sum_{i\in I}H_i)+\sum_{i\notin
I}\sum_{z\in H_i}F(z\mid P(w))$; take expectations. The proof of
\eqref{eq:knap-chargeI} is the same with $D+P(w)$ in place of $D+H'$.
\end{proof}

\paragraph{Caps.} The third kind of inequality comes from tests. If
$C+P(w)$ is feasible for every realization (with the first positions), it
is a set of at most $L+10$ held admitted elements and is tested at the
end, so $h(w)\le R$. Likewise, if $C+P(w)+D$ is always feasible, then
$g(w)\le R$. By \ref{knap:L5}, if the last nonempty part of $w$ belongs to
a two-list block, it suffices for $h(w)\le R+\Delta$ that $C+P(w')$ is
always feasible, where $w'$ moves that part into the affordable list; we
use this to price a final run of letters at the weights of the targets.
The \emph{default caps} are $h(w)\le R$ and $g(w)\le R$ for all words with
$|w|<M$, which are feasible tests whenever any $M-1$ representatives fit
with $C$ and $D$.

\paragraph{Comparisons.} A \emph{comparison} specifies block sizes and
sources, a length limit $l\le10$, a list of extra sets $I$, and a family
of caps. Its \emph{rows} are the following inequalities, with all terms
moved to the left: \ref{knap:L1}--\ref{knap:L5} for words of length at
most $l$ in the bare layer, at most $l-1$ in $g$, and at most $l-2$ in the
extra layers $u_I$; \eqref{eq:knap-chargeU} and \eqref{eq:knap-chargeI}
for these words and layers; the caps of the family; and, in one
comparison, one further inequality proved in Section~\ref{sec:knap-near}.
Appendix~\ref{app:knap-check} lists the $59$ comparisons
$\kcmp{1}$--$\kcmp{59}$ used below and specifies the rows exactly.

\begin{lemma}[Finite comparisons]\label{lem:knap-cert}
For each comparison of Appendix~\ref{app:knap-check}, if all its rows hold
up to an additive error $E_0$, every entry $e$ of the sources satisfies
$F(e)\le R$, and $F(D)\le R$, then
\[
  U\le 2R+c_2E_0+20\Delta ,
\]
where $c_2$ is an absolute constant.
\end{lemma}

\begin{proof}
Appendix~\ref{app:knap-check} gives, for each comparison, positive integer
multipliers for some of its rows, such that the weighted sum of the rows,
after dropping $h(\varnothing)=0$, has the form
\[
  \alpha U-\beta R+\sum_zc_zz,
\]
where $z$ ranges over layer values of words and the coefficients satisfy
$\alpha>0$, $J\le\alpha$, and $\beta+20J\le2\alpha$ with
$J=\sum_z\max\{0,-c_z\}$, and the sum of the multipliers is at most
$c_2\alpha$. The weighted sum is at most
$c_2\alpha E_0$. Every layer value is nonnegative and at most $20(R+\Delta)$:
it is the value under $F$ of at most ten representatives, at most seven targets, and $D$, and by subadditivity this is at most $10R+7(R+2\Delta)+R$.
Here a single entry has value at most $R$ by assumption, and a target
$z$ has $F(z)\le R+2\Delta$, since an entry of the first round or first
position matches it on the empty set. Hence
$\sum_zc_zz\ge-20J(R+\Delta)$, and $\alpha U\le\beta R+20J(R+\Delta)+
c_2\alpha E_0\le2\alpha R+20\alpha\Delta+c_2\alpha E_0$, using
$J\le\alpha$.
\end{proof}

All rows of the comparisons hold with error $E_0=O(\Delta)$ by
Lemmas~\ref{lem:knap-layer} and~\ref{lem:knap-charge} and the caps that
we verify case by case. Thus each application of a comparison gives
$U\le2R+O(\Delta)$, with an absolute constant. The verifier checks the
arithmetic of the positive combinations only; the validity of the rows is
proved in this section and in the case analyses below.

\paragraph{An example.} The simplest comparison illustrates the method.
Let $H'$ consist of three simultaneous targets forming one block, and let
$h_i$ and $g_i$ denote the layers of the word with $i$ letters. Inequality
\eqref{eq:knap-chargeU} with $I=\varnothing$ for the words of length
$i=0,1,2$ gives $U\le g_i+3(h_{i+1}-h_i)$; the average over $i$ is
$U\le(g_0+g_1+g_2)/3+h_3$. By \ref{knap:L3}, $h_3\le g_3$, and by
\ref{knap:L2} for two deletions in the same block, $g_3\le2g_2-g_1$ and
$g_0+g_2\le2g_1$. Hence
\[
  U\le 2g_2-g_1+\frac{g_0+g_1+g_2}3\le 2g_2\le 2R
\]
up to $O(\Delta)$, where the last step is a default cap: any two
representatives fit with $C$ and $D$. Note that this comparison never
tests a set of three representatives. The comparisons of the appendix
have the same structure, with more blocks, other sources, and other cap
families.

\subsection{Separated weights}\label{sec:knap-gap}

In this section we prove Proposition~\ref{prop:knap-tight} in
case~\ref{knap:spread}. By Lemma~\ref{lem:knap-held} we may assume that
no target is held and that $\rho<\eta\sigma$, so $D=D_\sigma$ and the
clusters of Lemma~\ref{lem:knap-clusters} exist; consecutive clusters are
at distance at least $\gamma$. For a cluster $\kappa$ let $\omega_\kappa$
be the smallest weight of a target in $\kappa$; every target $z$ of
$\kappa$ satisfies $\omega_\kappa\le w(z)<\omega_\kappa+\gamma/10^5$. We
write $\omega(z)$ for $\omega_\kappa$ when $z\in\kappa$.

\paragraph{Configurations from the ordinary tree.} All configurations in
this section are built on the ordinary tree. A \emph{segment} is a set of
consecutive last targets, divided into blocks of consecutive targets of a
single cluster. We match each target before the segment once, in arrival
order, along the ordinary tree, which gives $C$ as in
Lemma~\ref{lem:knap-prefix}. From the node reached we continue: we match
the first target of the segment $r_0$ times in a row, then the second
target $r_0$ times, and so on (Lemma~\ref{lem:knap-match}; every node used
exists before the target being matched arrives, and the depth bound
$L+7r_0$ suffices). The repeated matches of a target form its list, and
every entry matches its target on all elements earlier on the path, so
the blocks are ordered sources. Every representative lies in the weight
class of its target, so it weighs less than $\delta$ more.

\begin{lemma}\label{lem:knap-gapcap}
In such a configuration, let $w$ be a word with $p_i$ letters in block $i$,
where all targets of block $i$ belong to the cluster $\kappa_i$. If
\[
  \sum_ip_i\,\omega_{\kappa_i}\le\sum_{z\in H'}\omega(z)-\gamma/100,
\]
then $C+P(w)+D$ is feasible for every realization.
\end{lemma}

\begin{proof}
The set $C$ weighs at most $w(H\setminus H')+m\delta$. The realization
weighs at most $\sum_ip_i(\omega_{\kappa_i}+\gamma/10^5+\delta)\le
w(H')-\gamma/100+10^{-4}\gamma+10\delta$, since $\omega(z)\le w(z)$ and
$|w|\le10$. Finally $w(D)\le\sigma/2$. The total is at most
$w(H)-\gamma/100+10^{-4}\gamma+(L+10)\delta+\sigma\le1$, by
Lemma~\ref{lem:knap-clusters}.
\end{proof}

We say that a word \emph{saves} $\Delta_w=\sum_{z\in
H'}\omega(z)-\sum_ip_i\omega_{\kappa_i}$, and we verify caps by showing
that the words of the family save at least $\gamma/100$. Since every
target weighs at least $a\ge100\gamma$, words with fewer letters than
targets in every block save at least $a$. In every case below the single
letters save at least $a$, so $F(e)\le R$ for every entry $e$, and $C+D$
is feasible. The comparisons are listed in
Appendix~\ref{app:knap-check}; their caps are given by a vector of
positive integer \emph{digits} $(c_1,c_2,\dots)$, one per block, and
consist of the words with $|w|\le M$ and $\sum_ic_ip_i<\sum_ic_ib_i$
(code $\kcode{P}$), possibly with the additional restriction $p_1\le1$
(code $\kcode{Q}$), or of the families described in words below.

Let $t$ be the length of the last run of targets, in arrival order, that
belong to one cluster. Since there are at least two clusters, at least one
target precedes this run.

\paragraph{A long final run.} If $t\ge7$, take the last seven targets as
the segment, in blocks of sizes $3,2,2$, with the default caps (code
$\kcode{plain}$, comparison $\kcmp{29}$). A word with at most six letters
on seven targets of one cluster saves at least $a$. The same comparison
is used in Section~\ref{sec:knap-near}.

\paragraph{A final run of length one.} Take the last three targets as the
segment, one per block, and assign digits to them according to their
clusters as follows; the comparison is the one of code $\kcode{P}$ with
the three digits in arrival order.
\begin{itemize}
\item If the two lighter targets belong to one cluster, give them digit
$1$ and the heaviest digit $2$. Since $t=1$, the heaviest is the second or
the third target, so the digits are $112$ or $121$ ($\kcmp1$,
$\kcmp2$). The words of the family put at most one letter on the heaviest
target, and use all three letters only on lighter targets. A word with
three letters on lighter targets saves the difference between the heavier
and the lighter cluster, at least $\gamma$; shorter words save at least
$a$.
\item If the two heavier targets belong to one cluster, give them digit
$3$ and the lightest digit $2$; since $t=1$, the digits are $323$ or $332$
($\kcmp{10}$, $\kcmp{11}$). Triples of the
family contain at least two letters on the lightest target and save at
least $\gamma$; all pairs are allowed.
\item If the three targets lie in three clusters, with cluster weights
$\omega_l<\omega_p<\omega_h$, give them digits $1,3,4$ respectively
($\kcmp3$--$\kcmp8$, one for each order of arrival). The family excludes
only the pair of two letters on the heaviest target among pairs, and the
triples are, up to order, $lll$, $llp$, $llh$, and $lpp$. These save at
least $\omega_h-\omega_l$, $\omega_h-\omega_l$, $\omega_p-\omega_l$, and $\omega_h-\omega_p$, and the pair $pp$ saves $\omega_l+\omega_h-\omega_p$.
\end{itemize}

\paragraph{A final run of length two to six.} Let $Y$ be the cluster
weight of the final run and $X$ the cluster weight of the target just
before it. If $X<Y$, take blocks of sizes $1$ and $t$, consisting of
these $t+1$ targets, with the default caps and, in addition, the words of
length $t+1$ with at least two letters in the first block (code
$\kcode{light}$, $\kcmp{12}$--$\kcmp{16}$ for $t=2,\dots,6$). Such a word
saves at least $Y-X\ge\gamma$, and shorter words save at least $X\ge a$.

Let $X>Y$ and $3\le t\le6$. If $X>9Y/4$, use blocks of sizes $1$ and $t$
with the words having one letter in the first block and at most $t$
letters in total, or no letter in the first block and at most $t+2$
letters (code $\kcode{large}$, $\kcmp{25}$--$\kcmp{28}$). The latter save
at least $X-2Y>Y/4$. If $X\le9Y/4$, split the run into two blocks, and use
blocks of sizes $(1,2,1)$, $(1,2,2)$, $(1,3,2)$, $(1,4,2)$ for
$t=3,4,5,6$ with digits $2,1,1$ ($\kcmp{21}$--$\kcmp{24}$). A word with
$i$ letters in the first block and $j$ in the others is in the family if
$i+j\le t+1$ and $2i+j\le t+1$; it saves at least $(1-i)X+(2i-1)Y$. This
is at least $X-Y\ge\gamma$ for $i=0$, and at least
$(2i-1)Y-\frac94(i-1)Y\ge Y/2$ for $1\le i\le3$; larger $i$ do not occur.

Let $X>Y$ and $t=2$, so the last three targets weigh about $X,Y,Y$. All
pairs except possibly two letters on the first target save at least $a$,
and three letters on the last two targets save $X-Y\ge\gamma$.
\begin{itemize}
\item If $X<2Y-\gamma/10$, use digits $3,2,2$ ($\kcmp{17}$), which adds the
pair of two letters on the first target, saving $2Y-X$.
\item If $X>2Y+\gamma/10$, use the words with one letter on the first
target and at most two letters, or no letter on the first target and at
most four (code $\kcode{border}$, $\kcmp{18}$). Four letters on the last
two targets save $X-2Y$.
\item If $|X-2Y|\le\gamma/10$ and another target precedes the target of
weight $X$, let $X'$ be its cluster weight, and write $i,j,k$ for the
numbers of letters on the targets of weights $X',X,Y$. If $X'\le5Y/4$,
take the four targets as singleton blocks with digits $1,2,1,1$
($\kcmp{19}$); the family requires $i+2j+k\le4$, and at $X=2Y$ the saving
is at least $X'$ for $i=0$ and at least $iY-(i-1)X'\ge Y/4$ for $1\le
i\le4$. If $X'>5Y/4$, take blocks of sizes $1,1,2$ with digits $2,2,1$
and the restriction $i\le1$ (code $\kcode{Q}$, $\kcmp{20}$); the family
requires $2i+2j+k\le5$, and at $X=2Y$ the saving is at least $X'-Y$ for
$i=0$ and at least $Y$ for $i=1$. In both cases replacing $2Y$ by the
true $X$ changes the saving by at most $\gamma/10$, since $j\le2$.
\item If $|X-2Y|\le\gamma/10$ and no target precedes, then $m=3$. If a mark
of the ordinary tree separates the first target from the other two, let
$c$ be the anchor of Lemma~\ref{lem:knap-anchor} for the first target,
and use the pair test for $C=\{c\}$, which the algorithm runs at every
mark for the lightest element of every root key. Since
$w(c)\le w(h_1)$, the hypotheses of Lemma~\ref{lem:knap-pair} hold (an
element $p$ in the class of $h_2$ or $h_3$ satisfies
$w(c)+w(p)+w(D)<w(h_1)+\max\{w(h_2),w(h_3)\}+\delta+\sigma<1$), and
with Lemma~\ref{lem:knap-prefix} for $s=1$ we get
$f(D+H)\le2R_*+2\Delta$. Otherwise the first two targets are
simultaneous, and by Lemma~\ref{lem:knap-interleave} we may build the
list of the second target first and then the list of the first target,
and then the list of the third. This gives three singleton ordered blocks
with cluster weights $Y,X,Y$, and the digits $1,2,1$ of $\kcmp2$ apply:
the family adds three letters on the two targets of weight $Y$, which
save $X-Y\ge\gamma$.
\end{itemize}

In every case the comparison applies: its rows hold with error $O(\Delta)$
by Lemmas~\ref{lem:knap-layer},~\ref{lem:knap-charge},
and~\ref{lem:knap-gapcap}, so Lemma~\ref{lem:knap-cert} gives
$U\le2R+O(\Delta)$, and~\eqref{eq:knap-prefix} gives
$f(D+H)\le2R_*+(m+O(1))\Delta$. This proves
Proposition~\ref{prop:knap-tight} in case~\ref{knap:spread}, apart from
the resource bounds.

\subsection{Weights near the average}\label{sec:knap-near}

In this section we prove Proposition~\ref{prop:knap-tight} in
case~\ref{knap:near}, where all admitted elements lie in one weight
class, and also for $m\le2$. By Lemma~\ref{lem:knap-held} we assume that
no target is held. In case~\ref{knap:near} the indicated light list is the
ordinary list, and by Lemma~\ref{lem:knap-fit} every set of fewer than $m$
admitted elements fits with $D$.

For $m=1$, the run tests $D$ and the best feasible single element, so
$f(D+h_1)\le f(D)+f(h_1)\le2R_*$. For $m=2$, the run executes the pair
test for $C=\varnothing$, and Lemma~\ref{lem:knap-pair} gives
$f(D+h_1+h_2)\le2R_*+\Delta$; its hypothesis holds by
Lemma~\ref{lem:knap-fit}. From now on $m\ge3$ and we are in
case~\ref{knap:near}.

\paragraph{Calls.} The procedure is recursive. A \emph{call} for a set $C$
of held admitted elements and a number $M\ge1$ of remaining targets is
started at the time when $C$ becomes fixed and runs on the subsequent
stream. Let $\mu=(1-w(C))/M$. We call a weight \emph{low} if it is at most
$\mu$ and \emph{high} otherwise. The call does the following.
\begin{itemize}
\item For $M\le2$ it runs the pair test for $C$, which also keeps the best
feasible set $C+e$ over the arrivals $e$.
\item For $M\ge3$ it keeps a tree, the \emph{call tree}, with context $C$,
threshold $\mu$, and depth bound $L+7r_0$. For $3\le M\le6$, at every mark
of the call tree and for every root key, it starts a call for $C+p$ and
$M-1$, where $p$ is the lightest element with this key so far.
\item For $3\le M\le5$ it runs, from its start, the two-label procedure of
Lemma~\ref{lem:knap-two} with context $C$, threshold $\mu$, and $r=r_0$,
attaching to every anchor $p$ the call for $C+p$ and $M-1$. At every mark
of the call tree it saves a copy of this procedure (whose continuations
keep running), and on the subsequent stream it starts:
 \begin{itemize}
 \item a \emph{suffix tree}, whose context $E'$ consists of $C$ and the
 elements held by the saved copy, and whose thresholds are $\mu$, the
 weights $w(e)$ for $e\in E'$, and the numbers $\mu+j(w(e)-\mu)$ for
 $e\in E'$ with $w(e)>\mu$ and $j=1,2,3,4$;
 \item a one-label procedure of Lemma~\ref{lem:knap-two} with context
 $E'$ and the same thresholds; at every mark of the suffix tree it saves
 a copy of the current one-label procedure and starts a new one, whose
 context and thresholds also include the elements held by the saved copy,
 and so on, at most $M-2$ times along any sequence of marks;
 \item if $M=5$, for every pair of distinct elements held by the saved
 copy, a call for $C$ plus this pair and $M-2=3$.
 \end{itemize}
\end{itemize}
The run starts a call for $C=\varnothing$ and $M=m$ at its beginning.

\begin{lemma}\label{lem:knap-local}
Let $C$ be a set of $m-M$ held admitted elements such that a call for $C$
and $M$ was started before the arrivals of a set $H'$ of $M$ targets
with $w(C)+w(H')\le1$, and suppose no target is held. Then, with $F,U,R$
as in Lemma~\ref{lem:knap-prefix},
\[
  U\le2R+(M+c_3)\Delta
\]
for an absolute constant $c_3$.
\end{lemma}

Applied to $C=\varnothing$ and $H'=H$, the lemma proves
Proposition~\ref{prop:knap-tight} in case~\ref{knap:near}, apart from the
resource bounds. The proof is by induction on $M$, and uses the following
step.

\paragraph{Anchoring.} Suppose that $p$ is an anchor for a target $i\in
H'$: $p$ is held, $w(p)\le w(i)$, $p$ has the key of $i$ on $C$, and a
call for $C+p$ and $M-1$ was started before the arrivals of $H'-i$. Then
$w(C+p)+w(H'-i)\le1$, and by monotonicity and submodularity,
\[
 U\le F(p)+F(D+H'-i\mid p)+F(i)\le 2F(p)+F(D+H'-i\mid p)+\Delta ,
\]
since $F(i)\le F(p)+\Delta$. The induction hypothesis for the call for
$C+p$, whose available value is $R-F(p)$, bounds the middle term by
$2(R-F(p))+(M-1+c_3)\Delta$, so $U\le2R+(M+c_3)\Delta$.

\begin{proof}[Proof of Lemma~\ref{lem:knap-local}]
For $M\le2$ this is Lemma~\ref{lem:knap-pair}; its hypotheses hold since
$C$ plus one admitted element has fewer than $m$ elements. Let $M\ge3$,
and let $z_1,\dots,z_M$ be the targets of $H'$ in arrival order. In all
comparisons below the default caps hold, since $C$ plus fewer than $M$
representatives has fewer than $m$ admitted elements; for the same reason
$F(e)\le R$ for every entry $e$ and $C+D$ is tested.

\emph{Seven or more targets.} If $M\ge7$, match $z_1,\dots,z_{M-7}$ once
each along the call tree, and build ordered lists for the last seven
targets by repeated matching, as in Section~\ref{sec:knap-gap}. With
blocks of sizes $3,2,2$ and the default caps, comparison $\kcmp{29}$ and
Lemma~\ref{lem:knap-cert} bound the value of the last seven targets above
$C$ and the first $M-7$ representatives, and Lemma~\ref{lem:knap-prefix}
applied to the function $F$ pays for the first $M-7$ targets at cost
$(M-7)\Delta$.

\emph{A mark between the first two targets.} If $3\le M\le6$ and a mark of
the call tree separates $z_1$ from $z_2$, the lightest element with the
root key of $z_1$ at this mark is an anchor for $z_1$
(Lemma~\ref{lem:knap-anchor}), and anchoring finishes the proof.

\emph{Simultaneous first targets.} Otherwise $z_1$ and $z_2$ are
simultaneous in the call tree. If $M=6$, take a simultaneous block
$\{z_1,z_2\}$ of rounds along the call tree, followed by ordered lists for
$z_3,\dots,z_6$ continuing the path, in blocks $\{z_3,z_4,z_5\}$ and
$\{z_6\}$; comparison $\kcmp{35}$ applies. If no mark separates $z_2$
from $z_3$ either, then $z_1,z_2,z_3$ form a simultaneous block. For
$M=3$, the example at the end of Section~\ref{sec:knap-layers} gives
$U\le2R+O(\Delta)$. For $M=4$ and $M=5$, ordered lists for the remaining
targets continue the path, and comparisons $\kcmp{30}$ (blocks $3,1$) and
$\kcmp{31}$ (blocks $3,1,1$) apply.

\emph{A cut after the first pair.} It remains to treat $3\le M\le5$ with a
mark of the call tree between $z_2$ and $z_3$ but none between $z_1$ and
$z_2$. Cut at such a mark. Apply Lemma~\ref{lem:knap-two} to the saved
copy of the two-label procedure, with $x=z_1$ and $y=z_2$. Outcome
\ref{knap:o1} is excluded. In outcome \ref{knap:o2} the anchor for $z_1$
or $z_2$ was fixed, with a call for $M-1$ remaining targets, before the
other target of the pair arrived, hence before all targets of $H'$ other
than the anchored one, and anchoring finishes the proof. In outcome
\ref{knap:o3} we obtain the early list $A$ and the affordable list $\bar
A$ of the pair. On the suffix after the mark, if two consecutive suffix
targets are not separated by a mark of the suffix tree, take them as a
simultaneous block of rounds along the suffix tree, and the other suffix
target, if any, as an ordered block; using $A$ as a simultaneous source
for the pair, comparisons $\kcmp{32}$ ($M=4$, blocks $2,2$), $\kcmp{33}$
($M=5$, blocks $2,2,1$), and $\kcmp{34}$ ($M=5$, blocks $2,1,2$) apply.
Otherwise every two consecutive suffix targets are separated by marks of
the suffix tree, and we take the chain of one-label procedures that were
started at these marks. Each suffix target is then a single target of its
procedure and is not held, so outcome \ref{knap:o3} gives it an early and
an affordable list. The early lists of a later suffix target match on
contexts containing all lists of the pair and of the earlier suffix
targets, and all lists are homogeneous relative to their contexts. These
configurations are treated by the price analysis below, which completes
the induction. The errors add up to $(M+O(1))\Delta$, because the
recursion has depth at most seven below the matching of the first $M-7$
targets.
\end{proof}

\paragraph{The price analysis.} We now have a configuration whose first
block is the pair $\{x,y\}=\{z_1,z_2\}$ with lists $A,\bar A$, followed by
one, two, or three singleton blocks $b,c,d$ (named in arrival order), each
with an early and an affordable list. We name the targets of the pair as
the alternatives of Lemma~\ref{lem:knap-two} require, and we use the
target names also for their weights. Recall that the budget for the
representatives is $1-w(C)=M\mu\ge w(H')$, so at least one target is low.
To verify a bare cap for a word, it suffices to assign its letters
injectively to targets, each letter to a target that is at least as heavy
as every entry the letter can select, or to show directly that the total
weight is at most $M\mu$. We use the following bounds, which hold for all
entries of the respective lists.
\begin{itemize}
\item An entry has the threshold answers of its target. In particular, an
entry of a low target is low, and a word of at most $M$ low letters
always fits. For the suffix targets the thresholds include $w(e)$ and
$\mu+j(w(e)-\mu)$ for every element $e$ of the lists of the pair.
\item An affordable entry weighs at most its target.
\item By \ref{knap:L5}, the letters of the last nonempty block of a word
may be priced as affordable entries, at the cost of $\Delta$.
\item With two labels, either every affordable entry of the pair weighs at
most $\min\{x,y\}$ (we say the pair is \emph{interchangeable}), or
$x\le y$ and every early entry of label $x$ weighs at most $y$
(\emph{one-way}). If exactly one of $x,y$ is low, we call it $x$, and the
pair is one-way.
\end{itemize}
For each case we give the comparison and the words of its additional
bare caps (code $\kcode{H}$); the default caps hold as noted above. We
write the words with the letters of Section~\ref{sec:knap-layers}: $\kw
x,\kw y,\kw a$ and $\kw X,\kw Y,\kw A$ for the pair, and $\kw b,\kw B$,
$\kw c,\kw C$, and $\kw d,\kw D$ for the singletons.

\paragraph{Three targets.} If $x$ and $y$ are low, use $\kcmp{36}$ with
$\kw{aaa}$. If both are high and the pair is interchangeable, then $b$ is
low; use $\kcmp{37}$ with $\kw{AAb}$ and $\kw{bbb}$: in the first word,
the two affordable pair entries fit $x$ and $y$, and the final $\kw b$
fits $b$ by~\ref{knap:L5}. Otherwise the pair is one-way. Order the three
weights $x,y,b$ nondecreasingly with $x$ before $y$, and assign the ranks
$0,1,2$ in this order. Use $\kcmp{38}$, $\kcmp{39}$, or $\kcmp{40}$ (codes
$\kcode{Jxyz}$, $\kcode{Jxzy}$, $\kcode{Jzxy}$, with $z=b$) according to
the position of $b$ in this order. These comparisons give the letters
$\kw x$, $\kw X$, $\kw Y$, and $\kw b$ the ranks of $y$, $x$, $y$, and $b$,
respectively, which bound the weights of their entries (for $\kw b$ by
\ref{knap:L5}), exclude $\kw y$, and cap every word of three letters whose
sorted ranks are coordinatewise at most $(0,1,2)$. For such a word the
letters can be assigned to the targets as required.

\paragraph{Four targets.} If $x,y$ are low, use $\kcmp{41}$ with
$\kw{aaaa}$. If exactly one of them, $x$, is low and one of $b,c$ is low,
use $\kcmp{42}$ or $\kcmp{43}$, with all words of four low letters
$\kw x^i\kw b^{4-i}$, or $\kw x^i\kw c^{4-i}$, $0\le i\le4$.

\emph{Both $x,y$ high, interchangeable.} Let $p$ be the largest weight of
an affordable entry of the pair, so $p\le\min\{x,y\}$; the element
attaining $p$ belongs to the context of the suffix, so its weight is a
threshold for $b$ and $c$. If $b\le p$, every entry of $b$ weighs at most
$p$; use $\kcmp{44}$ with $\kw{bbBc}$ and $\kw{AABc}$, assigning the first
two letters to $x,y$, then $b$, then $c$. If $b>p$, then $b$ is high
(affordable entries of high targets are high), so $c$ is low; use
$\kcmp{45}$ with $\kw{Accc}$, $\kw{ABcc}$, $\kw{AABc}$, $\kw{AAAc}$. An
$\kw A$ fits any of $x,y,b$, a $\kw B$ fits $b$, and the copies of $c$
fill the remaining targets.

\emph{Both $x,y$ high, one-way.} Let $q$ be the largest weight of an
affordable entry of label $x$ and $p$ the largest weight among the early
and affordable entries of label $x$ and the affordable entries of label
$y$, so $q\le x$ and $q\le p\le y$; both are thresholds for $b$ and $c$.
\begin{itemize}
\item If $b$ is low, use $\kcmp{46}$ with $\kw{bbBc}$, $\kw{bbbb}$,
$\kw{xbBc}$. An early $\kw b$ fits $x$ or $y$, and an initial $\kw x$
fits $y$.
\item Otherwise $c$ is low. If $b\le q$, use $\kcmp{47}$ with $\kw{bbBc}$
and $\kw{xbcc}$: an early $\kw b$ fits $x$ or $y$, and two copies of $c$
fit $b$ and $c$.
\item If $q<b\le p$, use $\kcmp{48}$ with $\kw{Xbcc}$, $\kw{XbBc}$,
$\kw{XXbc}$, $\kw{xXcc}$, $\kw{xXBc}$. Here $\kw X$ fits $x$ or $b$,
$\kw x$ and an early $\kw b$ fit $y$, $\kw B$ fits $b$, and the low $c$
fills the remaining targets.
\item If $b>p$, use $\kcmp{49}$ with $\kw{xBcc}$ and $\kw{xxcc}$; two
copies of $\kw x$ fit $y$ and $b$.
\end{itemize}

\emph{Only $x$ is low.} Let $p$ be the largest weight of an affordable
entry of label $y$. Every affordable entry of the pair weighs at most $p$,
since those of label $x$ are low and those of label $y$ are high.
\begin{itemize}
\item If $b\le p$, use $\kcmp{50}$ with $\kw{XbBc}$, $\kw{XXYc}$,
$\kw{XXYB}$, $\kw{xXbc}$. An early $\kw b$ fits $y$; one $\kw X$ takes
$x$, and an additional low letter takes a free high target.
\item If $b>p\ge c$, use $\kcmp{51}$ with the words
\[
  \kw{Xccc},\ \kw{XYcc},\ \kw{XYBc},\ \kw{xXcc},\ \kw{xXBc},\
  \kw{xXYc},\ \kw{xXYB},\ \kw{xxXB},\ \kw{xxya}.
\]
Each final $\kw c$ fits any of $c,b,y$, $\kw Y$ fits $y$, $\kw X$ fits
$x$, $\kw B$ fits $b$, and low letters fit any target. The last word is
priced as $\kw{XXYA}$ by \ref{knap:L5}, where $\kw A$ fits $b$.
\item If $b,c>p$, use $\kcmp{52}$ with $\kw{xXBc}$, $\kw{xyaa}$,
$\kw{yxaa}$. In the first, the low $\kw x$ fits $y$. The other two are
priced in the affordable list, where one $\kw X$ fits $x$, $\kw Y$ fits
$y$, and the entries of weight at most $p$ fit $b$ and $c$.
\end{itemize}

\paragraph{Five targets.} If $x,y$ are low, or $b$ is low, or $c$ is low,
use $\kcmp{53}$, $\kcmp{54}$, or $\kcmp{55}$ with $\kw{aaaaa}$,
$\kw{bbbbb}$, or $\kw{ccccc}$. If exactly one of $x,y$, say $x$, is low and
$d$ is low, use $\kcmp{56}$ with all words $\kw x^i\kw d^{5-i}$, $0\le
i\le5$. Otherwise $b$ and $c$ are high, and either $d$ is the only low
target or $x$ is.

\emph{Only $d$ is low.} Let $t=\mu-d$ and let $q$ be the largest excess
$w(e)-\mu$ over the affordable entries $e$ of the pair. These entries are
high, so $q>0$. The excesses $w(z)-\mu$ of the targets sum to at most
zero, so the four high excesses sum to at most $t$, and since
$q\le\max\{x,y\}-\mu$, we get $q+(b-\mu)\le t$. If $4q\le t$, use
$\kcmp{57}$ with $\kw A^i\kw d^{5-i}$, $0\le i\le4$: these weigh at most
$i(\mu+q)+(5-i)(\mu-t)\le5\mu$. If $4q>t$, let $j$ be the least integer
with $jq\ge b-\mu$; then $1\le j\le3$ and $jq<b-\mu+q\le t$. The element
attaining $q$ belongs to the context of $b$, so $\mu+jq$ is a threshold
for $b$, and every entry of $b$ weighs at most $\mu+jq\le\mu+t$. Use
$\kcmp{58}$ with $\kw{ddddd}$, $\kw{bdddd}$, $\kw{bbddd}$, which weigh at
most $5\mu$, $5\mu-3t$, and $5\mu-t$. Here a weight found in a preceding
list sets the precision of a later comparison, even when $b$ is
arbitrarily close to $\mu$.

\emph{Only $x$ is low.} Use $\kcmp{59}$ with $\kw{xxxxx}$ and
$\kw{xxxxy}$. Both fit when priced in the affordable list, using
$\kw X\le x$ for all targets other than $y$. The comparison uses one
further row:
\begin{equation}\label{eq:knap-V}
  U\le2R+h(\kw{xy})-2h(\kw x)+O(\Delta).
\end{equation}
To prove it, let $P$ consist of the early entry $e$ of label $x$ in the
first round of $A$ and the affordable entry $\bar e$ of label $x$ in the
first round of $\bar A$. Then $w(e)\le\mu<y$ and $w(\bar e)\le x$, so
$w(C+P)+w(b+c+d)\le1$. The call for $C+P$ and three targets was started at
the cut and sees $b,c,d$, so the induction hypothesis gives
$F(D+b+c+d\mid P)\le2(R-F(P))+O(\Delta)$. Adding $x$ and $y$ last and
using $e\in P$,
\[
  U\le F(P+D+b+c+d)+F(x\mid e)+F(y\mid e)
   \le 2R-F(P)+F(x\mid e)+F(y\mid e)+O(\Delta).
\]
By the matching property of the second round of $A$,
$F(x\mid e)+F(y\mid e)\le h(\kw{xx})+h(\kw{xy})-2h(\kw x)+4\Delta$, and
$F(P)=h(\kw{xX})\ge h(\kw{xx})-\Delta$ by \ref{knap:L5}. This
gives~\eqref{eq:knap-V}.

All cases are covered, which completes the proof of
Lemma~\ref{lem:knap-local}.

\subsection{Proof of Proposition~\ref{prop:knap-tight} and resources}\label{sec:knap-resources}

\paragraph{The guarantee.} If a target is held, or in
case~\ref{knap:spread} with $\rho\ge\eta\sigma$, Lemma~\ref{lem:knap-held}
gives $f(H+D)\le2R_*+m\Delta$. Otherwise, for $m\le2$ and in
case~\ref{knap:near} the bound follows from Section~\ref{sec:knap-near},
and in case~\ref{knap:spread} with $\rho<\eta\sigma$ from
Section~\ref{sec:knap-gap}. In all cases $f(H+D)\le2R_*+(m+c_1)\Delta$
for an absolute constant $c_1$.

\paragraph{The procedures of the tight case.} We collect what the run of
a grid point $G$ executes for given $a\in\{t_{2j}:j<L\}$, $1\le m<L$, and weight resolution. None of these instructions refers to the targets,
their order, the clusters, or the realizations used in the analysis.
\begin{enumerate}
\item The light lists $D_{a/8}$ and, in case~\ref{knap:spread},
$D_\sigma$.
\item The ordinary tree. For $m\le2$, the singleton and pair tests for
$C=\varnothing$. In case~\ref{knap:spread}, at every mark of the ordinary
tree and for every root key, the pair test for the lightest element with
this key.
\item In case~\ref{knap:near} with $m\ge3$, the call for $C=\varnothing$
and $M=m$ of Section~\ref{sec:knap-near}, with all calls, trees, and one- and two-label procedures that it starts.
\item At the end, the test of every set of at most $L+10$ held admitted
elements, with and without each light list.
\end{enumerate}

\paragraph{Constants.} The constant $r_0$ depends only on $\eta$, since
the coloring in Section~\ref{sec:knap-layers} has $O_\eta(1)$ colors. The
depth bounds of all trees are $L+7r_0$. A procedure of
Lemma~\ref{lem:knap-two} is started with a context consisting of $C$ and
the elements held by previously started structures; these are bounded in
terms of $\eta$, because the nesting is bounded: a call starts at most a
two-label procedure, a suffix tree with at most three one-label
procedures, and calls with fewer remaining targets, and calls with
$M\ge7$ start nothing. Hence all sizes are bounded by functions of
$\eta$, determined in the order in which the structures are started.

\paragraph{Storage.} Each light list is feasible and has at most $k$
elements. Every other structure of the tight case holds $O_\eta(1)$
elements and numbers: trees by their bounded depth and number of keys,
pair tests by the bounded number of types (they store the lightest
element of each type, one pair for each pair of types, and the best
tested sets, which have bounded size), and the procedures of
Lemma~\ref{lem:knap-two} by that lemma. The number of structures is
$O_\eta(1)$: trees have $O_\eta(1)$ marks, at each mark $O_\eta(1)$
structures are started, the procedures of Lemma~\ref{lem:knap-two} retain
$O_\eta(1)$ continuations, and calls nest to depth at most six. The
number of parameter choices $(a,m,\text{resolution})$ is $O_\eta(1)$.
Hence the tight case stores $O_\eta(k)$ words.

\paragraph{Queries.} On an arrival, every tree computes the keys of the
arrival at its $O_\eta(1)$ nodes, every pair test computes one type and
makes $O_\eta(1)$ tests, every procedure of Lemma~\ref{lem:knap-two} makes
$O_\eta(1)$ queries, and each light list makes one. At the end, the tests
of item 4 are $O_\eta(1)$ queries, since $O_\eta(1)$ admitted elements are
held. All queries are on stored elements, possibly with the current
arrival. This completes the proof of Proposition~\ref{prop:knap-tight}
and hence of Theorem~\ref{thm:knap}. \qed

The constants hidden in $O_\eta(\cdot)$ come from Ramsey's theorem and are
very large; our aim is to settle the optimal single-pass ratio, not to
optimize them.

\section{An algorithm for nonnegative objectives under a knapsack}\label{sec:knm-alg}

This section proves Theorem~\ref{thm:knap-nm}(a). The model is that of
Section~\ref{sec:knap-nm}: the objective $f:2^V\to\R_{\ge0}$ is
nonnegative submodular (it need not be monotone, and $f(\varnothing)$ may
be positive), every element $e$ has a real weight $w(e)\ge0$ revealed when
$e$ arrives, the capacity $B\ge0$ is known in advance, and a set $S$ is
feasible if $w(S)\le B$. As in Section~\ref{sec:knap-model}, $\OPT$ is the
largest value of a feasible set of elements of the stream, $k$ is the
largest number of elements in a feasible set, memory is counted in words
(an element, a weight, a value of $f$, or a real number computed from
these), and arithmetic, comparisons, and uniform sampling are exact and
have unit cost. Queries are on sets of held elements (the stored elements
and the current arrival); they need not be feasible.

\begin{theorem}\label{thm:kna-main}
For every $0<\eps<1$ there is a randomized single-pass algorithm with the
following guarantee. It is given the number $n\ge1$ of elements in advance.
For every nonnegative submodular $f$, every assignment of real weights,
every known capacity, and every order of arrival fixed in advance, it
outputs a feasible set $S$ of stored elements with
\[
  \E[f(S)]\ge\Bigl(\frac{12584}{29339}-\eps\Bigr)\OPT .
\]
It stores at most $c_\eps(k+1)\log^{11}(2n)$ words, including the
postprocessing, where $c_\eps$ depends only on $\eps$, and for fixed $\eps$
it makes a number of value queries and performs a number of operations
polynomial in $n$.
\end{theorem}

Theorem~\ref{thm:kna-main} is Theorem~\ref{thm:knap-nm}(a). The constant
$c_\eps$ comes from Ramsey's theorem and is enormous; the guarantee is
asymptotic in this sense, as for Theorem~\ref{thm:knap}. The algorithm
uses $n$ only to decide which elements are so light that all of them can be
stored (Section~\ref{sec:kna-dispatch}).

\subsection{Overview}\label{sec:kna-overview}

The algorithm runs many procedures in parallel and outputs the best
feasible set among their candidates. The analysis is by contradiction:
we assume that the expected value $W$ of the output, in units of $\OPT$,
satisfies $W\le c-\eps$ for
\[
  c=\frac{12584}{29339},
\]
and we derive an impossibility. The basic tool is the completion of
Section~\ref{sec:nm-comparison}. For a set $A$ of stored heavy elements and
the light elements that the algorithm keeps, a weighted double greedy pass
produces a candidate of expected value $U$ with
\begin{equation}\label{eq:kna-anchor-intro}
  D(\lambda)\,U\ge f(A\cup Z)+\lambda f(A),\qquad
  D(\lambda)=1+\lambda+\frac1{4\lambda},
\end{equation}
for every set $Z$ of light elements that fits with $A$, and for every
$\lambda>0$; here $D$ is the function of~\eqref{eq:D}. We call $A$ the
\emph{anchor}. For $\lambda=1$ this is the factor $4/9=1/D(1)$ of the
cardinality case: if $A$ had value $f(A)\ge\OPT-f(A\cup Z)$, the candidate
would be worth $4\OPT/9$. Write
\[
  c=\frac49(1-\delta),\qquad \delta=1-D(1)\,c=\frac{1025}{29339};
\]
thus $\delta$ is the loss, relative to $4/9$, that we can afford.

\paragraph{Room and tight tuples.} As for Theorem~\ref{thm:knap}, an
optimal set either leaves enough room for a density-based procedure, or it
consists of a bounded number of heavy \emph{targets} $H$ that nearly fill
the knapsack and light elements $Z$ of tiny total weight. In the first
case the residual batches of Section~\ref{sec:knap-nm} achieve
$f(Q)+\lambda f(\varnothing)\le D(\lambda)W$, which is impossible
(Section~\ref{sec:kna-core}). In the second case the light elements are
replaced by lists kept with a density threshold
(Section~\ref{sec:kna-light}), and the difficulty is to replace the
targets by stored \emph{representatives} with exactly the right total
weight, as in Theorem~\ref{thm:knap}. Since $f$ is not monotone,
representatives with large marginal values are not automatically good:
a candidate must contain few heavy elements that hurt the targets and the
light elements still to come.

\paragraph{Credit.} The targets are replaced block by block, in the order
of arrival. After some blocks are replaced, the analysis holds a
\emph{prefix} $E$ of representatives, with \emph{bare value} $b=f(E)$, and
the \emph{completed set} $T$, consisting of $E$, the remaining targets,
and the light elements. The invariant (Section~\ref{sec:kna-conv}) is
\[
  f(T)\gtrsim\OPT-b-e,\qquad 0\le e\lesssim C_j(b),
\]
where $e$ is the \emph{credit} spent so far and $C_j$ is an explicit
piecewise linear function of $b$ that depends on the number $j$ of
remaining targets. Initially $E=\varnothing$ and $e=0$. When no target
remains, the completion~\eqref{eq:kna-anchor-intro} with anchor $E$ gives
$D(\lambda)W\gtrsim\OPT-e+(\lambda-1)b$, and the choice of $C_j$ makes this
impossible for a suitable $\lambda$ (Lemma~\ref{lem:kna-margin}). So it
suffices to show that a block of targets can always be \emph{bought}:
replaced by representatives so that the invariant survives. A purchase
that fails gives a linear inequality between averaged values of sets of
representatives, and so does every candidate that omits one target, which
always fits.

\paragraph{Price summaries.} To buy a block, the algorithm must hold
representatives whose total price is at most that of the block. For blocks
of up to ten targets we build summaries that generalize the renewals of
Section~\ref{sec:knap-lists} (Section~\ref{sec:kna-prices}). A summary
keeps, for every vector of types, the lightest elements seen so far; it
starts a child summary at every strict improvement, and when a path of
improvements becomes long, Ramsey's theorem yields homogeneous rounds and
the path is cut back. For every tuple of targets, the summary yields either
a direct purchase, or a \emph{list comparison}: an early list $\mathcal A$
of rounds whose entries match the marginal values of the targets, and a
late list $\mathcal B$ whose entries are no heavier than the corresponding
\emph{pivot}, an element no heavier than the target. Section~\ref{sec:kna-list}
designs, for each pattern of prices in the rounds, a finite family of
tests: purchases of words, that is, of a few entries of the two lists, and
candidates that omit a target. The inequalities given by the failed tests,
together with inequalities that hold for all submodular functions, are
inconsistent. We found the positive combinations that prove this by linear
programming, and they are checked exactly (Appendix~\ref{app:kna-check}).

\paragraph{Where the constant comes from.} The binding comparisons are
those in which a block of two targets of nearly equal price is bought while
four targets remain. A summary can then hold many representatives whose
gains match those of the pair at the time of purchase, but the damage they
do to the optimum on the four later targets differs. We keep one
continuation for all choices of the pair (Section~\ref{sec:kna-six}) and
decide, before choosing a representative of the pair, which comparisons
this continuation needs. The constant $c$, the slopes of the functions
$C_j$, and the multipliers were found together by solving the linear
programs numerically; $c$ is a rational number at which all the
comparisons close. The margins are small: the purchase of the pair is
granted an extra credit of $0.043\,\delta$ that must expire after one
more purchase, and at the extreme bare value $b=9.68\,\delta$ the room for
this is only $0.068\,\delta-0.007\,b=2.4\cdot10^{-4}\delta$.

\paragraph{Exact prices at every scale.} A list comparison is useful only
if the late entries are no heavier than the targets, and the room left by
the targets may be smaller than any precision fixed in advance. As in
Section~\ref{sec:knap-split}, the light elements fill a room $r$ that is
tiny compared with the targets. For every scale $D$ of the room we also run
\emph{scaled} summaries, which record prices in narrow bins of width
$\xi D$. Each comparison at scale $D\approx r$ ends with one of two
outcomes. Either it saves room $\Omega(D/\zeta^3)$ compared with the
targets, and the saved room accommodates a density-based light procedure
started at this scale; or it shows that every target has a stored
\emph{witness} in its own narrow bin that arrived no later than the target.
In the second case the algorithm starts a new call in which the targets
are \emph{reserved}: each narrow bin of a target becomes a class with a
prescribed count, the free budget is reduced to about $r$, and the
residual batches of Section~\ref{sec:kna-core} handle the reserved
classes together with the light elements. The recursive call must find
an additional heavy target in the light part, so the number of reserved
targets grows by at least one at every level. Since there are at most ten
targets, there are at most ten levels, each multiplying the memory by
$O(\log n)$ scales; this is the exponent $11$.

\paragraph{Organization.} Section~\ref{sec:kna-conv} fixes conventions,
the credit, and the margins. Section~\ref{sec:kna-dg} gives the completions,
including a refinement for light elements (Lemma~\ref{lem:kna-bonus}).
Section~\ref{sec:kna-core} treats the room case with reserved classes,
Section~\ref{sec:kna-tight} the reduction to tight tuples, and
Section~\ref{sec:kna-light} the light elements. Section~\ref{sec:kna-trace}
explains how targets are traced on stored representatives and how purchases
preserve the credit. Section~\ref{sec:kna-prices} builds the price
summaries and reduces everything to list comparisons, which
Section~\ref{sec:kna-list} settles. Section~\ref{sec:kna-dispatch}
assembles the calls and the recursion, and Section~\ref{sec:kna-resources}
supplies the guess of $\OPT$ and bounds the resources.

\subsection{Conventions, credit, and margins}\label{sec:kna-conv}

\paragraph{Normalization.} Elements heavier than $B$ belong to no feasible
set and are discarded on arrival. If $B>0$ we divide all weights by $B$;
if $B=0$ all remaining weights are zero and we leave them unchanged. In
both cases the capacity is $\kappa=1$. We write $A+C=A\cup C$, also for
singletons, $f(A\mid K)=f(K+A)-f(K)$, and $A-C=A\setminus C$. By
submodularity $f(A\mid K)$ does not increase when $K$ grows, provided $A$
stays disjoint from $K$. Queries on infeasible sets of held elements are
allowed. Every procedure produces \emph{candidates}, feasible sets of
stored elements, and the output is the best candidate by exact evaluation;
the empty set and every feasible singleton are candidates.

\paragraph{The contradiction hypothesis.} If $\OPT=0$ every output is
optimal, so we assume $\OPT>0$ and measure values in units of $\OPT$ in
the analysis; thus $\OPT=1$. Fix $0<\eps<10^{-2}$ (smaller $\eps$ only
strengthen the theorem), let $W$ be the expected value of the output,
and suppose
\begin{equation}\label{eq:kna-hyp}
  W\le c-\eps,\qquad c=\frac{12584}{29339},\qquad
  \delta=1-D(1)\,c=\frac{1025}{29339}.
\end{equation}
Every candidate has expected value at most $W$. We fix an accuracy
$0<\zeta\le10^{-5}$, to be chosen small enough depending on $\eps$, and
write $X\lesssim Y$ if $X\le Y+O(\zeta)$ and $X\simeq Y$ if both $X\lesssim
Y$ and $Y\lesssim X$; the constants hidden in $O(\zeta)$ may depend on
$\eps$ but never on $\zeta$ or on the input. Thus it suffices to derive
$W\gtrsim c$. The analysis works with a designated guess $G\in[1,1+\zeta]$
of $\OPT$ and a comparator $Q$, a feasible set of elements of a suffix of
the stream with $f(Q)\ge1-O(\zeta)$; both are supplied in
Section~\ref{sec:kna-resources}. In actual units, value thresholds are
multiples of the guess. The choices of representatives made for the
analysis are deterministic functions of the stream and of the stored data;
randomness is used only inside the procedures of
Sections~\ref{sec:kna-dg} and~\ref{sec:kna-core}, which produce separate
candidates.

\paragraph{Deletions.} We use the following bound repeatedly.

\begin{lemma}\label{lem:kna-harm}
Let $K$ be a set and $D_1,\dots,D_s$ pairwise disjoint sets. Then
\[
  \sum_{i=1}^s\bigl[f(K)-f(K+D_i)\bigr]_+\le f(K).
\]
If moreover $D_i\subseteq K$ for all $i$, then
$\sum_i[f(K)-f(K-D_i)]_+\le f(K)$.
\end{lemma}

\begin{proof}
Let $D'_i=D_i-K$, so $K+D_i=K+D'_i$, and let $i_1,\dots,i_r$ be the indices
with $f(K+D_i)<f(K)$. Adding $D'_{i_1},\dots,D'_{i_r}$ to $K$ in turn,
each step changes the value by at most $f(K+D'_{i_q})-f(K)<0$, by
submodularity. The final value is nonnegative, which proves the first
claim. For the second, delete $D_{i_1},\dots,D_{i_r}$ from $K$ in turn; by
submodularity the $q$th deletion loses at least $f(K)-f(K-D_{i_q})$, and
again the final value is nonnegative.
\end{proof}

In particular, among $s$ pairwise disjoint candidates for an addition to
a context of value at most $M$, at most $M/\zeta$ cause a loss larger than
$\zeta$. We say that an addition is \emph{harmless} at a context if it
lowers the value of the context by at most $\zeta$.

\paragraph{Rates and credit.} Let
\[
  q=\frac{242}{25},\qquad t_*=\frac7{50},\qquad
  \mathcal R=\Bigl\{\frac i{100}:5\le i\le30\Bigr\}\cup
  \Bigl\{\frac18,\frac{17}{200}\Bigr\}\cup\Bigl\{\frac i{25}:0\le i\le10
  \Bigr\},
\]
and for $t\in\mathcal R$ let
\[
  a_t=t\,\frac c\delta\Bigl(1-\frac1{4(1+t)}\Bigr),\qquad\text{so that}
  \qquad D(1+t)\,c=1-(1-a_t)\delta .
\]
Indeed $D(1+t)-D(1)=t(1-\frac1{4(1+t)})$, and $c/\delta=12584/1025=52q/41$.
The numbers $t$ are \emph{rates}; a completion with $\lambda=1+t$ rewards
the bare value of its anchor at rate $t$. The algorithm runs every
completion for every $\lambda\in1+\mathcal R$. Let
\[
  R_2(b)=0.144\,\delta+0.089\,b,\qquad R_3(b)=0.111\,\delta+0.091\,b,
\]
and for an integer $j\ge0$ define the \emph{credit bound}
\[
  C_j(b)=\max\Bigl(\{0,\,0.098\,b\}\cup\bigl\{tb+(1-a_t)\delta:t\in\mathcal
  R,\ t\ge t_*\bigr\}\cup\bigl\{R_i(b):i\in\{2,3\},\ j\le i\bigr\}\Bigr).
\]
The lines $tb+(1-a_t)\delta$ are \emph{high}, the others \emph{low}. We
write $C_4^+$ for $C_4$ with the additional low line $0.098\,b+0.043\,
\delta$; it is used only once, in Section~\ref{sec:kna-six}. The low
lines satisfy $R_2\ge R_3\ge\max\{0,0.098b\}$ for $0\le b\le q\delta$, as one
checks at the endpoints, and $0.098b+0.043\delta\le R_3(b)$ for $b\le
q\delta$. At $b=q\delta$ the high line with $t=t_*$ exceeds $1.012\,\delta$,
which is more than every low line, and since $t_*$ exceeds all low slopes,
it dominates the low lines for $b\ge q\delta$.

\paragraph{The invariant.} In the tight case (Section~\ref{sec:kna-tight})
the comparator is $Q=H+Z$, where $H$ is a set of heavy targets and $Z$ a
set of light elements. The analysis maintains a \emph{prefix} $E$ of
stored heavy elements, initially empty, and the set $X\subseteq H$ of the
$j$ \emph{remaining} targets. Let $b=f(E)$ be the \emph{bare value} and
$T=E+X+Z$ the \emph{completed set}. The invariant is
\begin{equation}\label{eq:kna-shift}
  f(T)\gtrsim1-b-e,\qquad 0\le e\lesssim C_j(b)
\end{equation}
for a number $e$, the \emph{credit} spent so far. It holds initially with
$e=0$, since $T=Q$. The quantities $e$ and $C_j$ are used only in the
analysis. When the invariant is applied to a block of targets we use one
of the following upper bounds $\bar e$ on $e$ (up to $O(\zeta)$), which
together cover all cases by the comparisons above:
\begin{itemize}
\item \emph{ordinary}: $j\ge4$, $b\le q\delta$, and $\bar e=\max\{0,
0.098b\}$;
\item \emph{terminal}: $j\le3$, $b\le q\delta$, and $\bar e=R_{\max\{2,j\}}(b)$;
\item \emph{high}: $\bar e=t'b+(1-a_{t'})\delta$ for some rate $t'\ge t_*$,
the \emph{witness}.
\end{itemize}
In the ordinary and terminal cases we put, for $t\in\mathcal R$ and $h\ge0$,
\begin{equation}\label{eq:kna-Lt}
  L_t(h)=(1+t)h+tb+(1-a_t)\delta-\bar e,\qquad P(h)=\max_{t\in\mathcal
  R}L_t(h),
\end{equation}
and in the high case $P(h)=L_{t_*}(h)=(1+t_*)h$; since $L_{t'}(h)=(1+t')h$
there, this weakens the slope of the witness.

\begin{lemma}[Margins]\label{lem:kna-margin}
Assume~\eqref{eq:kna-hyp} and~\eqref{eq:kna-shift}, and let
$d_{1+t}=1-e+tb-D(1+t)W$. Then
\[
  \max_{t\in\mathcal R}d_{1+t}\ge2\eps-O(\zeta),\qquad
  \max_{t\in\mathcal R}\bigl((1+t)h+d_{1+t}\bigr)\ge P(h)+2\eps-O(\zeta)
  \quad(h\ge0).
\]
\end{lemma}

\begin{proof}
By~\eqref{eq:kna-hyp}, $D(1+t)W\le D(1+t)c-2\eps=1-(1-a_t)\delta-2\eps$,
since $D\ge2$. Hence $(1+t)h+d_{1+t}\ge(1+t)h+tb+(1-a_t)\delta-e+2\eps$,
which is at least $L_t(h)+2\eps-O(\zeta)$ because $e\lesssim\bar e$; in the
high case take $t=t'$ and use $L_{t'}(h)\ge(1+t_*)h$. For the first claim
take $h=0$; it remains to see $\max_tL_t(0)\ge0$. In the high case
$L_{t'}(0)=0$. In the ordinary and terminal cases take $t=0.09$:
$1-a_{0.09}>0.148$, and $0.148\delta+0.09b$ exceeds $R_2(b)$ and, for
$b\le q\delta$, also $0.098b$.
\end{proof}

The lemma is used as follows. Whenever the analysis exhibits, for every
rate $t$, a candidate of expected value $U_t$ with
$D(1+t)U_t\gtrsim1-e+tb+(1+t)h$, where $h\ge0$, then $D(1+t)W\ge
D(1+t)U_t$ gives $(1+t)h+d_{1+t}\lesssim0$ for all $t$, contradicting the
lemma. We call this a \emph{contradiction by margins}.

\paragraph{Calls with reservations.} Let
\[
  L=\lceil10^4/\eps\rceil,\qquad t_0=\zeta^6,\qquad t_{i+1}=t_i^2\
  (0\le i<2L),\qquad \rho=t_{2L}^4 .
\]
The algorithm consists of \emph{calls}. A call is given a substream, a
\emph{free budget} $0<d\le1$, and at most $21$ \emph{reserved classes}
with positive integer counts of sum $m_0\le21$. Each class is an interval
of weights contained in $[10d,1]$ of length at most $\rho d$; the classes
are disjoint; the sum of their upper endpoints, weighted by the counts, is
at most $1-d$, and the sum of their lower endpoints, weighted by the
counts, is at least $1-(1+\rho)d$. Every other element of the substream
weighs at most $2d$ and is called \emph{free}. The initial call has no
reserved class, $d=1$, and the whole stream. A call is \emph{designated}
if its substream contains the comparator $Q$ with exactly the prescribed
number of elements in each reserved class; then the free elements of $Q$
weigh at most $(1+\rho)d$ in total. The substream may start using a
reserved class at any time; a call needs the counts from its start, but
the interval of a class only from the first arrival in the class
(Section~\ref{sec:kna-dispatch}).

We prove the comparisons for the designated guess and the designated calls.
Feasibility is checked for every candidate in every call, so wrong guesses
never produce infeasible outputs. All procedures ignore elements whose
singleton value exceeds the guess $G$, and a call is suppressed if
$f(\varnothing)>G$; neither rule affects the designated guess.

\subsection{Completions}\label{sec:kna-dg}

All candidates of the tight case are produced by three completions. The
first is the randomized double greedy algorithm of Buchbinder, Feldman,
Naor, and Schwartz~\cite{BFNS15} with the weighted analysis behind
Lemma~\ref{lem:comparison}; it is used when all light elements fit
together with the anchor. The second is Lemma~\ref{lem:comparison} with
online gradient ascent, over a polytope given by several weight bounds.
The third refines the second when the comparator is a sampled anchor.

\begin{lemma}\label{lem:kna-dg}
Let $A$ be a set and $D$ a set disjoint from $A$ such that $A+D$ is
feasible, both stored. For every $\lambda>0$ a random set $A+X$ with
$X\subseteq D$ can be computed with $O(|D|)$ queries and words such that its
expected value $U$ satisfies $D(\lambda)\,U\ge f(A+T)+\lambda f(A)$ for every
$T\subseteq D$.
\end{lemma}

\begin{proof}
Let $g(S)=f(A+S)$, and start with $X=\varnothing$ and $Y=D$. For each $i\in
D$ in turn let $\alpha=[g(i\mid X)]_+$ and $\beta=[g(Y-i)-g(Y)]_+$; add $i$
to $X$ with probability $\alpha/(\alpha+\beta)$ and otherwise remove it
from $Y$ (if $\alpha=\beta=0$, either choice). Throughout $X\subseteq Y$,
and at the end $X=Y$. Track the set $O=(T+X)\cap Y$, which starts as $T$
and ends as $X$. If $i\in T$, removing $i$ from $Y$ lowers $g(O)$ by at most
$g(i\mid X)\le\alpha$, by submodularity; if $i\notin T$, adding $i$ to $X$
lowers $g(O)$ by at most $g(Y-i)-g(Y)\le\beta$. Hence the conditional
expected decrease of $g(O)$ is at most $\alpha\beta/(\alpha+\beta)$ (zero if
$\alpha=\beta=0$). The conditional expected increase of $\lambda g(X)+
g(Y)/(4\lambda)$ is $(\lambda\alpha^2+\beta^2/(4\lambda))/(\alpha+\beta)$,
which is at least $\alpha\beta/(\alpha+\beta)$ (when $\alpha+\beta>0$, both
raw gains are then the positive parts, and if one of them is negative, the
corresponding move has probability zero). Summing over the steps,
$g(T)-\E g(X)\le\lambda(\E g(X)-g(\varnothing))+(\E g(X)-g(D))/(4\lambda)$,
and $g(D)\ge0$.
\end{proof}

\paragraph{Weight bounds on parts.} Let $J$ be a finite set partitioned
into \emph{parts}, each with nonnegative weights $\mu_i$ ($i$ in the part)
and a bound $r_{\rm part}\ge0$, and let $\mathcal K\subseteq[0,1]^J$ be the
set of vectors $x$ with $\sum_{i\in\text{part}}\mu_ix_i\le r_{\rm part}$
for every part. The Euclidean projection onto $\mathcal K$ is computed
part by part: on a part, it has coordinates $\min\{1,\max\{0,y_i-\gamma
\mu_i\}\}$ for the least $\gamma\ge0$ meeting the bound, and $\gamma$ is
found exactly by sorting the breakpoints of this piecewise linear
function, as in Section~\ref{sec:knm-completion}.

\begin{lemma}\label{lem:kna-sorted}
Let $g:2^J\to\R_{\ge0}$ be submodular with multilinear extension $\widehat
g$, let $\mathcal K$ be as above, $\lambda\ge1$, and $M>0$. Suppose unbiased
estimates of the partial derivatives of $\widehat g$ at any point, with
absolute values at most $M$, can be drawn, independently of earlier draws.
Then in time and with a number of estimates polynomial in $|J|$ and
$M/\zeta$, using $O(|J|)$ words, one can compute a random $v\in\mathcal K$
with
\[
  D(\lambda)\,\E[\widehat g(v)]\ge g(J')+\lambda g(\varnothing)-\zeta M
  \qquad\text{for every }J'\subseteq J\text{ with }\ind_{J'}\in\mathcal K.
\]
\end{lemma}

\begin{proof}
Run the online gradient ascent of Lemma~\ref{lem:oga} on $\mathcal K$ with
exact projections, starting at $0$, for $T=\lceil(4|J|^2/\zeta)^2\rceil$
rounds, using as gradient an unbiased estimate of the field $d(x)$ of
Lemma~\ref{lem:comparison} with $\omega=\lambda$; each coordinate of the
field is a combination of two derivatives with coefficients in $[0,1]$, so
the estimates have norm at most $2\sqrt{|J|}M$. Return $v=v(x)$ for the
point $x$ of a uniformly random round. Since $\lambda\ge1$, $v\le x$, so
$v\in\mathcal K$. Lemma~\ref{lem:oga} bounds the average of $\hat d\cdot
(\ind_{J'}-x)$ by $\zeta M$ on every outcome, and given the past the
estimate has expectation $d(x)$, so the average of $\E[d(x)\cdot(\ind_{J'}
-x)]$ is at most $\zeta M$. Lemma~\ref{lem:comparison} with $o=\ind_{J'}$,
averaged over the rounds, gives the claim.
\end{proof}

\paragraph{An upper path estimate.}

The proof of Lemma~\ref{lem:comparison} discards a nonnegative term in a
summation by parts. When the comparator of the completion is an average
over anchors, this term can be bounded below, and the next lemma keeps
it. It is used only in Section~\ref{sec:kna-longwords}.

Let $C$ be a stored set of at most $30$ elements, and let $\mathcal D$ be
a family of $j\le250$ pairwise disjoint \emph{bundles}, each a stored set
of at most two elements, disjoint from $C$; let $1\le r'\le j$. Subsets of
$\mathcal D$ are evaluated on the union of their bundles, which preserves
submodularity. Let $I$ be a stored feasible set of \emph{light} elements,
disjoint from $C$ and the bundles, and suppose that $C+A$ is feasible for
every $A\subseteq\mathcal D$ of size $r'$; the \emph{common light capacity}
is the least room $1-w(C+A)$ over these $A$. Define, for $U\subseteq I$,
\[
  g(U)=\mathop{\mathrm{avg}}_{A\subseteq\mathcal D,\,|A|=r'}f(C+A+U),\qquad
  \Psi(U)=f(C+\textstyle\bigcup\mathcal D+U),\qquad
  \Phi(U)=\min_{P\subseteq U}\Psi(P).
\]

\begin{lemma}\label{lem:kna-bonus}
For every $\lambda\in1+\mathcal R$ and $\theta\in\{0,\frac1{20},\dots,
\frac{10}{20}\}$ there is a candidate procedure, using $O(|I|)$ words and
polynomially many queries for fixed $\zeta$, such that for every $Z\subseteq
I$ of weight at most the common light capacity,
\begin{equation}\label{eq:kna-bonus}
  D(\lambda)\,W\gtrsim g(Z)+\lambda g(\varnothing)
  +\beta\bigl((\theta-\theta^2)\Psi(\varnothing)-2\theta(\Phi(Z)-\Phi(I))
  \bigr),\qquad \beta=\frac{r'}{j(1+\lambda)} .
\end{equation}
Moreover, for every element $y_0$ outside $C$, the bundles, and $I$,
\begin{equation}\label{eq:kna-phi}
  \Phi(Z)-\Phi(I)\le f(C+\textstyle\bigcup\mathcal D+Z+y_0).
\end{equation}
\end{lemma}

The procedure does not need to know $Z$. Its candidate is $C+A+L$ for a
uniformly random $A$ of size $r'$ and a light set $L$ chosen independently
of $A$; every such set is feasible.

\begin{proof}
The function $\Phi$ is nonnegative and nonincreasing, and it is
submodular: if $P$ and $P'$ minimize $\Psi$ on $U$ and $U'$, then
$\Phi(U\cup U')+\Phi(U\cap U')\le\Psi(P\cup P')+\Psi(P\cap P')\le
\Phi(U)+\Phi(U')$. Fix $x$ in the light knapsack polytope and order $I$
by decreasing $x_i$; let $m_i$ be the increments of $\Phi$ along the
prefixes of this order. Then $m\le0$, $\sum_i(-m_i)=\Psi(\varnothing)-
\Phi(I)\le\Psi(\varnothing)$, and $\Phi(U)\ge\Psi(\varnothing)+m\cdot
\ind_U$ for all $U$, with equality for $U=I$, since a greedy vector of a
submodular function lies below it.

Apply the proof of Lemma~\ref{lem:comparison} to $g$ with $\omega=\lambda$.
The summation by parts there discards the nonnegative quantity
\[
  \kappa_1\widehat g(U^0)+\sum_{j'<|I|}(\kappa_{j'+1}-\kappa_{j'})
  \widehat g(U^{j'})+\Bigl(\frac1{4\lambda}-\kappa_{|I|}\Bigr)\widehat
  g(U^{|I|})=\int_0^{1/(4\lambda)}\widehat g(U(s))\,ds,
\]
where $U(s)$ is the point of the upper path after all coordinates with
$\kappa_i=x_i(1-x_i)/\lambda<s$ have been updated. Let $U'$ be the set of
coordinates not yet updated at $s$; at $U(s)$ they equal one, and all
updated coordinates are $v_i\le1/(1+\lambda)$. For every fixed $P\subseteq
I$ we have $g(P)\ge(r'/j)\Psi(P)$: the average of $f(C+A+P)$ over
$|A|=s'$ is concave in $s'$ by submodularity, and nonnegative at $s'=0$.
By concavity of $\widehat g$ on the increasing line from $\ind_{U'}$
through $U(s)$ to the point that multiplies the updated coordinates by
$1+\lambda$, and nonnegativity at its end,
\[
  \widehat g(U(s))\ge\frac\lambda{1+\lambda}\,g(U')\ge
  \frac{\lambda r'}{(1+\lambda)j}\,\Phi(U')\ge
  \frac{\lambda r'}{(1+\lambda)j}\bigl(\Psi(\varnothing)+m\cdot\ind_{U'}
  \bigr).
\]
Coordinate $i$ stays in $U'$ for $s\le\kappa_i$, so integrating gives at
least $\beta(\Psi(\varnothing)/4+\sum_im_ix_i(1-x_i))$. Since $x_i(1-x_i)\le
2\theta(1-x_i)+(\frac12-\theta)^2$ and $m\le0$, the discarded term is at
least
\[
  \beta\bigl((\theta-\theta^2)\Psi(\varnothing)+2\theta\,m\cdot(\ind-x)
  \bigr).
\]
For $o=\ind_Z$, $m\cdot(\ind-o)\ge\Phi(I)-\Phi(Z)$ by the properties of
$m$, and $m\cdot(\ind-x)=m\cdot(\ind-o)+m\cdot(o-x)$. Hence the
inequality of Lemma~\ref{lem:comparison} improves to
\begin{equation}\label{eq:kna-sorted-type}
  g(Z)+\lambda g(\varnothing)+\beta\bigl((\theta-\theta^2)\Psi(\varnothing)
  -2\theta(\Phi(Z)-\Phi(I))\bigr)\le D(\lambda)\,\widehat g(v)
  +(d-2\theta\beta m)\cdot(o-x).
\end{equation}

\emph{Computing the field.} The vector $m$ depends on $x$ but not on $Z$.
We compute it up to $O(\zeta/(|I|+1))$ per coordinate. For a prefix
$P_0$, minimize $\Psi$ over subsets of $P_0$ by projected subgradient
descent on the Lov\'asz extension of $\Psi$ on $[0,1]^{P_0}$, the average
of $\Psi$ over the threshold sets $\{i:y_i\ge s\}$, $s$ uniform in $[0,1]$:
the greedy increments of $\Psi$ in decreasing order of $y$ form a
subgradient, its coordinates are at most $(|I|+600)G$ in absolute value by
subadditivity (the sets involved have at most $|I|+531$ elements), and the
computation of Lemma~\ref{lem:oga} with $a^2$ steps, $a=\lceil(|I|+600)^3/
\zeta\rceil$, gives an average excess at most $(|I|+600)(|I|+1)G/a$ over
the minimum; the best threshold set encountered, including $\varnothing$, is
at least as good. This is deterministic and uses $O(|I|)$ words. Running
the gradient ascent of Lemma~\ref{lem:kna-sorted} with the direction
$\hat d-2\theta\beta\hat m$, whose coordinates are bounded by
$5(|I|+600)G$, changes the error term by $O(\zeta)$. Unbiased derivative
estimates of $g$ are obtained by sampling a uniform $A$ together with the
random light set.

\emph{Rounding.} The point $v$ must be rounded within the common light
capacity without losing the bonus. Let $P\subseteq Z$ be obtained by
taking, as long as possible, an element of $Z$ whose expected gain at the
current $P$, sampled at rate $1/(1+\lambda)$ and evaluated through $g$,
exceeds $\zeta G$. Every step raises this expectation by more than $\zeta
G/(1+\lambda)$, so $|P|\le\lceil(1+\lambda)/\zeta\rceil$. The procedure
tries all subsets $P$ of $I$ of at most this size, forces $x_i=1$ on $P$ in
the initialization and all projections (so $v_i=1/(1+\lambda)$ there),
and sets to zero every other coordinate whose expected gain at the sampled
$P$ exceeds $\zeta G$. The comparator $Z$ remains available, and the
argument above, which retains the excluded coordinates in $\Phi$, is
unchanged. Finally it reserves the full weight of $P$ and rounds the other
coordinates by pairwise exchanges that preserve weight, as in
Lemma~\ref{lem:knm-round}, independently of the sample of $P$; elements of
weight zero are rounded independently, and the last fractional coordinate
is dropped, which costs at most $\zeta G$ in expectation by diminishing
returns, even though its identity is random. Pairwise exchanges preserve
the expectation by convexity along exchange directions
(Lemma~\ref{lem:nm-facts}(b)). The resulting set fits within the common
light capacity, which proves~\eqref{eq:kna-bonus}.

For~\eqref{eq:kna-phi} let $P$ minimize $\Psi$ on $I$. By submodularity
$\Psi(P+Z)\le\Psi(P)+\Psi(Z)-\Psi(P\cap Z)\le\Phi(I)+\Psi(Z)-\Phi(Z)$, and by
diminishing returns and nonnegativity $f(y_0\mid C+\bigcup\mathcal D+Z)\ge
f(y_0\mid C+\bigcup\mathcal D+Z+P)\ge-\Psi(P+Z)$. Adding the two
inequalities gives~\eqref{eq:kna-phi}.
\end{proof}

\subsection{The room case with reserved classes}\label{sec:kna-core}

The following lemma extends the residual batches of
Section~\ref{sec:knap-nm} to calls with reserved classes and to all
completion weights $\lambda\in1+\mathcal R$. It handles every comparator
that leaves room for the free elements of moderate weight.

\begin{lemma}\label{lem:kna-core}
Consider a call with free budget $d$, and let $0<t\le\zeta^6$ with
$\rho\le t^2$. Let $P$ be a feasible set of elements of the substream that
has exactly the reserved counts, free weight at most $(1+\rho)d$, and
\begin{equation}\label{eq:kna-room}
  1-\frac1d\sum_{i\in P\text{ free},\ w(i)\ge t^2d}w(i)\ \ge\ t .
\end{equation}
The call has candidates with $D(\lambda)W\gtrsim f(P)+\lambda f(\varnothing)$
for every $\lambda\in1+\mathcal R$. For a fixed guess they use $O_{\zeta,t}
(k+1)$ words, and $O_{\zeta,t}(1+d/\tau)$ words while all elements so far
weigh at least $\tau>0$; the numbers of queries and operations are
polynomial in $n$ for fixed $\zeta$ and $t$.
\end{lemma}

\begin{proof}
\emph{Parts.} Free elements of weight at least $t^2d$ are \emph{medium};
their \emph{bin} is $w(i)/d$ rounded up to a multiple of $t^4$. The
procedure guesses the number of elements of $P$ in every bin (at most
$1/t^2$ in total, by~\eqref{eq:kna-room}) and ignores bins guessed empty.
There is a \emph{count part} for every bin of positive count and for every
reserved class, limiting the number of chosen elements to the count, and a
\emph{small part} containing the free elements of weight below $t^2d$,
with the weight limit
\[
  K=d\Bigl(1-\sum_{\rm bins}(\text{count})(\text{rounded weight})-t^2\Bigr).
\]
Only guesses with $K\ge td/2$ are run. In the right guess the rounding
adds at most $t^2d$ to the medium weight, so~\eqref{eq:kna-room} gives
$K\ge(t-2t^2)d$, and the small weight of $P$ exceeds $K$ by at most
$(\rho+2t^2)d$. Every set that respects the count parts and exceeds $K$ by
at most $t^2d$ in the small part is feasible: the reserved classes
contribute at most $1-d$ by their upper endpoints, and the bins and the
small part at most $d(1-t^2)+t^2d$. These tests need no information about
reserved classes that have not been used yet.

\emph{Masses and copies.} In a count part an element has mass one over
the count; in the small part it has mass $w(i)/K\le1$. To the mass of the
element that is the $j$th arrival of the call we add $\zeta^2/(j+1)^2$,
so that every mass is positive and at least inverse polynomial. The mass
of $P$ in each part is at most $1+\zeta$, since $(\rho+2t^2)d/K\le6t$ and
$6t+\zeta^2\le\zeta$. Let $s$ be the number of parts, $\theta=\zeta/(s+1)$,
$H'$ the least positive integer with $\theta(1+\zeta)^{H'}\ge1/\zeta$, and
\[
  a=\zeta/H',\qquad N_c=\lceil2/(\zeta^2a)\rceil,\qquad
  \sigma=\zeta^3\theta/(4H'),\qquad p=\sigma/20,\qquad \nu=\sigma/(8s).
\]
Each element is processed as $N_c$ consecutive \emph{copies} of equal mass,
so every copy has mass at most $\zeta^2a$. As in
Section~\ref{sec:card-copies}, the function $L_0(x)$, the multilinear
extension of $f$ evaluated at the averages of $x$ over the copies of each
element, is the multilinear extension of a nonnegative submodular function
on copies; in particular Lemma~\ref{lem:nm-facts} applies to it. For a
part $\varpi$ let $\mathrm{ms}_\varpi(x)$ be the sum of $\mu_ix_i$ over the
copies $i$ in $\varpi$.

\emph{Rounding.} If $\mathrm{ms}_\varpi(x)\le1$ for every part, a feasible
set of expected value at least $L_0(x)$ is obtained as follows. On the
averages over copies, repeatedly pick two fractional coordinates of the same
part and move along the direction that preserves their sum (count part)
or their weight (small part, two positive weights) to an endpoint chosen
with the probabilities that preserve the mean; by convexity
(Lemma~\ref{lem:nm-facts}(b)) the expectation does not decrease. Round the
last fractional coordinate of each part, and all coordinates of weight
zero, independently. Multilinearity preserves the expectation, the
integer counts are respected, and the small part exceeds $K$ by less than
$t^2d$. All operations use stored elements.

\emph{Histories.} The pass is that of Section~\ref{sec:knm-pass} without
heavy elements, run separately in every part. A history keeps a seed $x$,
initially $0$, and a counter $\phi$, initially $0$. Each part has $H'$
bins of densities with endpoints $q_i=\theta(1+\zeta)^iG$, $0\le i\le H'$,
each with a current batch. When a copy $i$ arrives, the history estimates
the density $(\partial_iL_0(x)/\mu_i)_+$ by a number $m_i\ge0$. It ignores
the copy if $m_i<q_0$, admits it if $m_i\ge q_{H'}$, and otherwise admits
it into the current batch of its bin unless this batch is full, in which
case it skips the copy. An admission sets $x_i=p$ and adds $p\mu_im_i$ to
$\phi$; a batch is full once its mass $\sum p\mu_i$ reaches $a$, so a full
batch has mass $\beta<(1+\zeta^2)a$. The history stops with its seed if
$\phi\ge G$. A checkpoint occurs at every filling, whenever $\phi$ crosses
a positive integer multiple of $\sigma G$, and at the end; at a checkpoint
the history branches over the sets of full batches to commit, subject to
committed mass at most $1+\zeta$ in each part. The archive $\mathcal H$
consists of the copies admitted by some history. In every history and part
the seed mass is at most
\[
  (1+\zeta)+H'(1+\zeta^2)a+\zeta+\zeta^2a\le1+4\zeta,
\]
for the committed batches, the current batches, and the high admissions
(each adds at least $p\mu_iG/\zeta$ to $\phi$, which is below $G$ before
the last one). The number of checkpoints, and hence of histories, is
bounded in terms of $\zeta$ and $t$, as in Lemma~\ref{lem:knm-size}.

\emph{Residuals.} Work on the event $\mathcal G$ that all estimates have
error at most $\nu G$; it has probability at least $1-\zeta$ (see below).
Every admitted copy has positive derivative, and its true gain
$p\,\partial_iL_0(x)$ differs from the increase of $\phi$ by at most
$p\mu_i\nu G$; over any stretch of a history these differences sum to at
most $s(1+4\zeta)\nu G\le\sigma G/4$. Let $O$ be the set of copies of $P$,
$I=O\cap\mathcal H$, and $T=O-I$ the \emph{tokens}, ordered arbitrarily.
For a token $i$ let $\varrho_i(x)=L_0(x\vee\ind_{I\cup T_{\le i}})-L_0(x
\vee\ind_{I\cup T_{<i}})$. As in Lemma~\ref{lem:card-residual},
$\varrho_i(x)\le\partial_iL_0(x)$, $\varrho_i$ is nonincreasing along a
history, and $\sum_i\varrho_i(x)=L_0(x\vee\ind_O)-L_0(x\vee\ind_I)$. If the
counter increases by at most $\sigma G$ between two points $x'\le x''$ of a
history, then
\[
  \sum_{i\in T}\bigl(\varrho_i(x')-\varrho_i(x'')\bigr)\le2\sigma G .
\]
Indeed $L_0(\cdot\vee\ind_I)$ increases by at most the true increase of
the seed, at most $5\sigma G/4$, and $L_0(\cdot\vee\ind_O)$ decreases by at
most $pL_0(x'\vee\ind_O)$ by concavity along the increment (scaled by
$1/p$, which stays in the box) and nonnegativity; and $L_0(x'\vee\ind_O)\le
L_0(x')+f(P)\le4G$ by submodularity on the box (evaluate the same random
set with and without $O$) and the counter bound.

\emph{The traced path.} The trace commits bins exactly as in
Section~\ref{sec:knm-trace}: at each checkpoint it inspects the full bins in
a fixed order; for a bin of lower endpoint $q'$, a token of its part is
eligible if it is uncharged and $\varrho_i(x)\le(1+3\zeta)q'\mu_i$; if the
eligible mass is at least the batch mass $\beta$, the trace commits the
bin, charges all outstanding tokens of the bin (uncharged tokens skipped
there; they are eligible, since $\nu\le\zeta\theta$ and residuals do not
increase), and further eligible tokens until the charged mass reaches
$\beta$. Thus every committed batch is backed by charged mass at least
$\beta$, the committed mass in part $\varpi$ is at most $1+\zeta-
\mathrm{ms}_\varpi(\ind_I)$, the traced path exists, and
\begin{equation}\label{eq:kna-coremass}
  \mathrm{ms}_\varpi(x)+\mathrm{ms}_\varpi(\ind_I)\le1+4\zeta
  \qquad\text{for every part }\varpi .
\end{equation}
The proof of Lemma~\ref{lem:knm-key}, with the displayed drift bound in
place of Lemma~\ref{lem:knm-drift}, shows that a commitment charges mass
at most $\beta+\zeta a$: tokens that were ineligible at the previous
inspection and were skipped since lost at least $\zeta q_0\mu_i$ of
residual during a stretch with counter increase at most $\sigma G$, so
their mass is at most $2\sigma/(\zeta\theta)\le\zeta a$; the last added
token adds at most $\zeta^2a$. At the end, outstanding tokens are charged
to their terminal batches.

\emph{The two values.} Let $x$ be the final seed of the traced path and
suppose it did not stop. Charged tokens have final residual sum at most
$(1+3\zeta)(1+\zeta)\phi$, since a batch of mass $\beta$ in a bin of lower
endpoint $q'$ added at least $q'\beta$ to $\phi$; uncharged tokens were
ignored, with total residual at most $2s(1+\zeta)\theta G\le3\zeta G$. With
$\mathcal U=L_0(x\vee\ind_I)$ and $\mathcal B=L_0(x)\gtrsim f(\varnothing)
+\phi$, and $L_0(x\vee\ind_O)\ge(1-p)f(P)$ by Lemma~\ref{lem:nm-facts}(c),
we get $\mathcal U\gtrsim f(P)-\phi$, so that, since $\phi<G$ and
$\lambda\ge1$,
\[
  \mathcal U+\lambda\mathcal B\gtrsim f(P)+\lambda f(\varnothing).
\]
If the traced path stops, $\mathcal B\gtrsim G\ge\max\{f(P),f(\varnothing)
\}$, and $D(\lambda)\mathcal B\ge(1+\lambda)\mathcal B$ gives the same
bound for the seed alone.

\emph{Postprocessing.} For every terminal history the procedure rounds
its seed divided by $1+4\zeta$, which loses at most this factor by
concavity on the segment from $0$. For an unstopped history it also
applies Lemma~\ref{lem:kna-sorted} on $\mathcal H$ to $g(A)=L_0(x\vee
\ind_A)$, whose multilinear extension at $v$ is $L_0(x+(\ind-x)\circ v)$,
with the part bounds $\mathrm{ms}_\varpi(v)\le1+4\zeta-\mathrm{ms}_\varpi(x)$,
and rounds $(x+(\ind-x)\circ v)/(1+4\zeta)$. On the traced path $\ind_I$
satisfies these bounds by~\eqref{eq:kna-coremass}, so the expected value is
at least $(\mathcal U+\lambda\mathcal B)/D(\lambda)-O(\zeta)$. The
postprocessing uses fresh randomness, and off $\mathcal G$ every candidate
is nonnegative; this proves the inequality of the lemma.

\emph{Implementation.} A derivative of $L_0$ in a copy is estimated by
sampling a set at the current averages on the other elements and taking
the difference of the values with and without the element, divided by
$N_c$; the estimate of the density divides an average of such samples by
$\mu_i$. At the $j$th arrival $\mu_i\ge\zeta^2/(N_c(j+1)^2)$, and the
differences are at most $(j+2)G$ in absolute value by subadditivity, so
polynomially many samples give error at most $\nu G$ except with
probability $\zeta/(2j^2)$ divided by the number of estimates per arrival,
by Chebyshev's inequality, conditioned on the past; a union bound gives
$\Pr[\mathcal G]\ge1-\zeta$. In a count part a seed holds a bounded number
of copies, since its mass without the factor $p$ is at most
$(1+4\zeta)/p$. In the small part the elements represented in a seed weigh
at most $N_cK(1+4\zeta)/p$ in total, and each weighs less than $d/2$, so
they split into $O_{\zeta,t}(1)$ feasible sets, each of at most $k$
elements; if all weights are at least $\tau$, there are also at most
$O_{\zeta,t}(d/\tau)$ of them. The number of histories and of guesses of
counts is bounded, and the postprocessing uses linear workspace.
\end{proof}

\subsection{The tight case}\label{sec:kna-tight}

Every call runs Lemma~\ref{lem:kna-core} with $t=t_{2i+1}$ for $0\le i<L$
and with $t=t_{2L}/2$. Consider a designated call.

If at least $L$ free elements of $Q$ weigh at least $t_{2L}d$, then by
Lemma~\ref{lem:kna-harm} one of them, $e$, satisfies $f(Q-e)\ge f(Q)-1/L$.
The set $Q-e$ satisfies~\eqref{eq:kna-room} with $t=t_{2L}/2$, since
$t_{2L}-\rho\ge t_{2L}/2$, so $D(1+t)W\gtrsim1-1/L+(1+t)f(\varnothing)$ for
all rates. With $E=\varnothing$, $b=f(\varnothing)$ and $e=0$ this gives
$d_{1+t}\lesssim1/L<2\eps$ for all $t$, a contradiction by margins
(Lemma~\ref{lem:kna-margin}).

Otherwise some band $[t_{2i+2}d,t_{2i}d)$ with $0\le i<L$ contains no free
element of $Q$. Fix such $i$ and put $a=t_{2i}$. The \emph{heavy} elements
are the reserved elements and the free elements of weight at least $ad$.
Write $Q=H+Z$, where $H$ is the set of the $m$ heavy elements of $Q$, the
\emph{targets}, so that every $x\in Z$ has $w(x)<a^4d$. The call treats all
values of $a$ in parallel. If~\eqref{eq:kna-room} holds with $t=a^2$,
Lemma~\ref{lem:kna-core} gives a contradiction by margins as above.
Otherwise the free heavy weight exceeds $(1-a^2)d$, so some free element
is heavy, and with the lower bound on the reserved weight,
\begin{equation}\label{eq:kna-tight}
  m_0<m<L+21,\qquad 0\le w(Z)\le r:=1-w(H)<(a^2+\rho)d .
\end{equation}
We call $r$ the \emph{room}. From now on we assume~\eqref{eq:kna-tight}.

\paragraph{Basic types.} The \emph{basic type} of a heavy element consists
of its \emph{weight class} and the bin of its singleton value. Each
reserved class is one weight class (its length $\rho d$ is less than
$\omega=ad/(10^4L)$), and $[ad,2d]$ is divided into classes of length at
most $\omega$ for free heavy elements. All value bins, including signed
bins for marginal values, have width $\zeta G$. On a context of $s$ held
elements, marginal values lie in $[-(s+2)G,(s+2)G]$ by subadditivity and
nonnegativity, so the number of types is bounded in terms of $\zeta$ even
when the bins of marginal values on all subsets of a bounded context are
added to the key; equal bins give agreement within $\zeta G\le2\zeta$.

\paragraph{Proper sets.} The comparisons use sets of heavy elements
together with a light set of weight at most $ad/4$. Consider a prefix $E$
and a set $X$ of remaining targets with
\[
  |E|+|X|\le m+10,\qquad E\cap X=\varnothing,\qquad w(E+X)\le1+100\omega .
\]
A set consisting of $E$, of representatives assigned injectively to a
\emph{proper} subset of $X$, each no heavier than its target plus
$3\omega$, and of a light set of weight at most $ad/4$, is feasible, since
\begin{equation}\label{eq:kna-fit}
  1+100\omega-ad+3m\omega+ad/4<1 .
\end{equation}
We call such a set \emph{proper}. The allowance $100\omega$ on $w(E+X)$ is
used only for temporary prefixes; final purchases are checked exactly.

\subsection{Light elements}\label{sec:kna-light}

\paragraph{Lists.} Let $R_\ell=\lceil1/\zeta\rceil$. For a budget
$0<b_0\le1$ and a substream of elements of weight at most $b_0/(2R_\ell)$,
the algorithm keeps $R_\ell$ disjoint lists of budget $b_0/R_\ell$ each. An
arrival is appended to the first list into which it fits and on which its
marginal value is at least $2R_\ell G/b_0$ times its weight. Write
$D_1,\dots,D_{R_\ell}$ for the lists and $D$ for their union; this is the
\emph{archive} of the budget. On the designated guess every list weighs at
most $b_0/(2R_\ell)$ at all times, by telescoping its gains and
feasibility, so the fit condition never rejects an arrival. Hence for
every set $Z$ of elements of this substream with $w(Z)\le\zeta^3b_0$, the
positive marginal values of the elements of $Z-D$ on any list, or on any
larger context that contains the list and avoids these elements, sum to at
most $2R_\ell G\zeta^3=O(\zeta)$, by their failed tests and diminishing
returns; this includes elements of weight zero. This archive is that of
Alaluf, Ene, Feldman, Nguyen, and Suh~\cite{AEFNS22}, with densities in
place of marginal values.

For the tight case take $b_0=ad/4$ and all arrivals of weight below $a^4d$;
then $a^4d\le b_0/(2R_\ell)$ and $(a^2+\rho)d\le\zeta^3b_0$. For every stored
set $A$ of heavy elements such that $A+D$ is feasible, the algorithm runs
Lemma~\ref{lem:kna-dg} with anchor $A$ on $D$, for every $\lambda\in1+
\mathcal R$.

\begin{lemma}\label{lem:kna-single}
If $A+D$ is feasible and $w(A+Z)\le1$, then for every $\lambda\in1+\mathcal R$,
\begin{equation}\label{eq:kna-single}
  D(\lambda)\,W\gtrsim f(A+Z)+\lambda f(A).
\end{equation}
In particular this holds for every proper set $A$ of heavy elements.
\end{lemma}

\begin{proof}
Let $I=Z\cap D$. By Lemma~\ref{lem:kna-harm} applied to the disjoint lists
at the context $A+Z$, whose value is $O(1)$, some list $D_i$ lowers
$f(A+Z)$ by $O(\zeta)$. By the bound on missing elements, $f(A+I+D_i)\gtrsim
f(A+Z+D_i)\gtrsim f(A+Z)$. Lemma~\ref{lem:kna-dg} with $T=I+D_i$ gives the
claim, since the output is at least as good as the completion.
\end{proof}

\paragraph{Archives at smaller scales.} For a \emph{scale} $0<D_0\le
(a^2+\rho)d$ let
\[
  K_*=100/\zeta^3,\qquad \xi=\rho/1000,\qquad b_0=K_*D_0/4 .
\]
An archive of budget $b_0$ is started when the scale is activated
(Section~\ref{sec:kna-dispatch}) and processes all later elements of
weight at most $(1+\xi)D_0$. Since $b_0\le ad/4$ and $(1+\xi)D_0\le
\zeta^3b_0\le b_0/(2R_\ell)$, the proof of Lemma~\ref{lem:kna-single} shows
that for every stored set $C$ of at most $21$ heavy elements with
\begin{equation}\label{eq:kna-saving}
  1-w(C)\ge K_*D_0/4,
\end{equation}
inequality~\eqref{eq:kna-single} holds with anchor $C$ for every set $Z$ of
elements that arrive after the activation of the scale with $w(Z)\le
(1+\xi)D_0$. We say that $C$ \emph{saves room} at this scale.

\paragraph{Stored remainders.} The algorithm also completes anchors over
sets of light elements that it stores entirely.

\begin{lemma}\label{lem:kna-held}
Let $C$ be a stored feasible set of at most $21$ heavy elements and $R_0$ a
stored set disjoint from $C$. For every $Z\subseteq R_0$ with $C+Z$
feasible, inequality~\eqref{eq:kna-single} holds with anchor $C$, using
polynomial time and $O(|R_0|)$ additional words for fixed $\zeta$. This
includes the case of zero remaining capacity.
\end{lemma}

\begin{proof}
The procedure enumerates the feasible extensions of $C$ by at most
$\lceil1/\zeta\rceil$ elements of $R_0$. One of them, $C'$, is obtained by
repeatedly adding an element of $Z$ with marginal value greater than
$\zeta G$ until there is none; there are fewer than $1/\zeta$ additions.
Among the remaining elements of $R_0$, it keeps those that fit
individually with $C'$ and have marginal value at most $\zeta G$ on $C'$,
and applies Lemma~\ref{lem:kna-sorted} to $g(S)=f(C'+S)$ on this ground
set, with the single weight bound $1-w(C')$ and $\lambda$; the comparator
$Z-C'$ is available and fits. It rounds by pairwise exchanges preserving
weight, rounds weight-zero coordinates independently, and drops the last
fractional coordinate of positive weight, which costs at most $\zeta G$ by
diminishing returns. Since $f(C'+Z)=f(C+Z)$ and $f(C')\ge f(C)$, this
proves~\eqref{eq:kna-single}.
\end{proof}

\subsection{Tracing targets and buying blocks}\label{sec:kna-trace}

Throughout, \emph{bounded} means bounded by a function of $\zeta$ alone
(recall that $\eps$, and hence $L$, is a function of the fixed accuracy).
Let $N_0=\lceil10^{20}L^2/\zeta^2\rceil$.

\paragraph{Choosing harmless representatives.} Many structures below keep,
for a given key, the first $N_0$ elements with this key, or the $N_0$
lightest (ties broken by arrival). Suppose a target $x$ has this key.
Either $x$ itself is kept, or we can choose a kept element $p\ne x$ outside
$H$ and outside a given set of at most $2L+100$ elements, such that adding
$p$ lowers the value of each of up to $2L+100$ prescribed \emph{contexts}
by at most $\zeta$. Indeed the contexts consist of parts of the comparator
and at most $L+40$ further heavy elements, so they have value at most
$2L+100$ by subadditivity, and by Lemma~\ref{lem:kna-harm} each of them
excludes at most $(2L+100)/\zeta$ of the kept elements; $N_0$ is larger
than the number of excluded elements. We call such a $p$ a \emph{harmless
match} of $x$.

\paragraph{The continuation tree.} Heavy elements kept by the price
summaries of Section~\ref{sec:kna-prices} are called \emph{marked}; an
element is marked continuously from its arrival until all structures that
keep it have released it. The algorithm maintains a tree whose nodes are
increasing sequences of heavy elements of length at most $L+100$. Every
node that exists when a heavy element arrives and is shorter than the depth
bound keeps, for every key, the first $N_0$ children with this key; the key
consists of the basic type and the bins of the marginal values on every
subset of the node, as in~\cite{FNSZ22b} and Section~\ref{sec:knap-reps}.
In addition, every marked arrival is appended as a child of every node,
and this branch is kept while the mark and its parent live. Thus every
set of at most $21$ simultaneously marked elements is a node, in arrival
order, and can serve as a prefix for later targets. At the end the
algorithm completes (Lemma~\ref{lem:kna-single}) every stored set of at
most $L+100$ heavy elements whose union with the archive fits, and it
completes every stored set of at most $21$ heavy elements that saves room
at a scale (\eqref{eq:kna-saving}), testing feasibility each time.

\paragraph{Records for later comparisons.} For every price summary,
together with its attachments (Section~\ref{sec:kna-prices}), regarded as
one system, the algorithm keeps the following \emph{records}. For every set
$R$ of its simultaneously marked elements, while all of them survive, it
keeps the first $N'$ and the lightest $N'$ subsequent heavy elements of
every key, where the key records the basic type, the bins of marginal
values on every subset of $R$, and the comparisons of the price with that
of every member of $R$ (including equality). Each sequence of first choices
is extended recursively in the same way, with $R$ enlarged by the sequence
and starting right after its last member, to a bounded depth fixed in
Section~\ref{sec:kna-list}. The root records start when the last member of
$R$ arrives (at the start for $R=\varnothing$); they use the marks alive just
before each arrival and are kept to the end for surviving sets. The number
of simultaneous marks of one system is bounded by a number $M$ that
depends only on $\zeta$ and not on these records; records create no marks.
Their elements are included in the completions of the previous paragraph.
The numbers $N'$ and the depth are fixed after $M$.

\paragraph{The local comparison.} Consider a prefix $E$ of marked elements
and $j\ge1$ remaining targets $X\subseteq H$ such that every element of
$E$ arrived before every element of $X$, $|E|+j\le m+10$, and $w(E+X)\le
1+100\omega$. Suppose
\begin{equation}\label{eq:kna-local}
  b=f(E),\qquad T=E+X+Z,\qquad f(T)\gtrsim1-b-e,
\end{equation}
where $b$ and $e$ satisfy~\eqref{eq:kna-shift}. The first instance is
$E=\varnothing$, $X=H$, $e=0$. The arguments below do not require $E+X+Z$ to
be feasible.

We \emph{trace} $X$ on the continuation tree, starting at the node $E$.
Process the targets $x_1,x_2,\dots$ of $X$ in order of arrival, and let $U$
be the set of choices made so far. If $f(x_i\mid E+U)<0$, \emph{skip}
$x_i$. Otherwise choose a child $p_i$ of the node $E+U$ with the key of
$x_i$: the target itself if it is kept, and otherwise a harmless match
outside $H$ for the contexts $T+U'$, where $U'$ is $U$ or $U$ minus one
element. The chosen child arrived no later than $x_i$, so the node $E+U+
p_i$ existed before the next target, and the trace continues. Let $S$ be
the final set of choices. By telescoping, adding $S$, or $S$ minus one
element, to $T$ lowers the value by $O(\zeta)$; chosen targets already
belong to $T$.

\begin{lemma}\label{lem:kna-trace}
Under~\eqref{eq:kna-local} and the hypothesis~\eqref{eq:kna-hyp}, no target
is skipped. Writing $p_1,\dots,p_j$ for the choices,
\[
  l_i=f(p_i\mid E+p_1+\dots+p_{i-1}),\qquad A_i=E+S-p_i,\qquad P_i=f(A_i),
\]
we have, for every $\lambda\in1+\mathcal R$,
\begin{equation}\label{eq:kna-omit}
  D(\lambda)W\gtrsim1-e-l_i+(\lambda-1)P_i,\qquad P_i\ge f(E+S)-l_i,\qquad
  \sum_il_i=f(E+S)-b,
\end{equation}
and
\begin{equation}\label{eq:kna-positive}
  f(x_i\mid E)\gtrsim l_i\gtrsim\eps\qquad\text{for every }i.
\end{equation}
\end{lemma}

\begin{proof}
For a target $x_i$ write $U_i$ for the set of choices made before it. The
key at the node $E+U_i$ records marginal values on every subset of $E+U_i$,
so $f(x_i\mid E+U')\simeq f(p_i\mid E+U')$ for every $U'\subseteq U_i$.

Suppose some target is skipped. Then $E+S$ is proper. Add the targets to
$E+S+Z$ in order of arrival; the marginal value of $x_i$ is at most
$f(x_i\mid E+U_i)$ by diminishing returns (it is zero if $x_i\in S$), which
is negative for skipped targets and matches the nonnegative gain of $p_i$
otherwise. The gains of the choices telescope to $f(E+S)-b$, so
\[
  1-b-e\lesssim f(T)\lesssim f(T+S)\lesssim f(E+S+Z)+f(E+S)-b .
\]
The gains of the choices are nonnegative up to error, so $f(E+S)\gtrsim b$,
and Lemma~\ref{lem:kna-single} gives $D(1+t)W\gtrsim1-e+t\,f(E+S)\ge1-e+tb$
for every rate, a contradiction by margins.

Without skips, fix $i$ and add the targets to $A_i+Z$. The target $x_i$
costs at most $f(x_i\mid E+U_i)\simeq l_i$, since $E+U_i\subseteq A_i$. For
$r\ne i$, the marginal value of $x_r$ is at most $f(x_r\mid E+U_r-p_i)$,
which matches $f(p_r\mid E+U_r-p_i)$ and is nonnegative, since it is at
least $f(x_r\mid E+U_r)\ge0$; the matched gains telescope to $P_i-b$.
Since $T+A_i$ is $T$ plus $S$ minus one element, $f(A_i+Z)\gtrsim
f(T)-(P_i-b)-l_i\gtrsim1-e-P_i-l_i$. As $A_i$ is proper,
Lemma~\ref{lem:kna-single} gives the first inequality
of~\eqref{eq:kna-omit}. The second is $f(p_i\mid A_i)\le l_i$, and the
third is telescoping. The matched gains are nonnegative, so $P_i\gtrsim
b$, and the first inequality gives $d_{1+t}\lesssim l_i-t(P_i-b)\lesssim
l_i$ for every rate. Lemma~\ref{lem:kna-margin} yields $l_i\gtrsim2\eps$,
and $f(x_i\mid E)\ge f(x_i\mid E+U_i)\simeq l_i$.
\end{proof}

\begin{lemma}\label{lem:kna-ten}
In a designated call, $m\le10$.
\end{lemma}

\begin{proof}
Apply Lemma~\ref{lem:kna-trace} with $E=\varnothing$, $X=H$, and $e=0$; the
caps $L+100$ and $m+10$ allow this initial trace, which uses the
continuation tree from the empty node and needs no summary. Average the
first inequality of~\eqref{eq:kna-omit} over $i$, with $\lambda=1.1$ and
$s=f(S)$: using $P_i\ge s-l_i$ and $\sum_il_i=s-b$,
\[
  D(1.1)W\gtrsim1+(\lambda-1)b+(s-b)\Bigl(\lambda-1-\frac\lambda m\Bigr).
\]
If $m\ge11$, the last coefficient is nonnegative, and $s\gtrsim b$, so
$D(1.1)W\gtrsim1$. But $D(1.1)c=1-(1-a_{0.1})\delta<1$, contradicting
$W\le c-\eps$.
\end{proof}

\paragraph{Buying blocks.} Let $J\subseteq X$ be nonempty, and let $U$ be a
set of marked elements, disjoint from $E+(X-J)+Z$, all of which arrived
before every target of $X-J$. Replacing $J$ by $U$ is a \emph{purchase}.
Let
\[
  h=f(E+U)-b,\qquad \ell=f(T)-f(E+U+(X-J)+Z),\qquad j'=j-|J| .
\]
The purchase is a \emph{transfer} if $h\gtrsim\eps$ and
\begin{equation}\label{eq:kna-transfer}
  \ell\lesssim R(h):=h+C_{j'}(b+h)-\bar e .
\end{equation}
A transfer restores~\eqref{eq:kna-shift} for the prefix $E+U$, the
remaining targets $X-J$, and the credit $e'=[e+\ell-h]_+$. The
alternatives in $R$ include $h+0.098(b+h)-\bar e$, the lines $L_t(h)$ for
$t\ge t_*$, and $h+R_i(b+h)-\bar e$ for $i\in\{2,3\}$ with $j'\le i$; in
the high case $R(h)\gtrsim(1+t_*)h$. Always $R(h)\gtrsim h$, since $C_{j'}$
is nondecreasing in its argument, does not decrease when $j'$ decreases,
and dominates $\bar e$ at $b$. When the special bound $C_4^+$ is in force
(Section~\ref{sec:kna-six}), it is used at the input of a purchase and the
ordinary bound at its output.

A single target $x\in X$ can always be bought, by itself or by a marked
harmless match $p$ outside $H$ that matches its marginal value at $E$:
then $\ell\le f(x\mid T+p-x)+\zeta\lesssim f(x\mid E)\simeq h$ by
diminishing returns, and $h\gtrsim\eps$ by~\eqref{eq:kna-positive}. The
same holds for successive single purchases, each matching the true
marginal value on the grown prefix, as long as the conditions on order and
temporary weight of~\eqref{eq:kna-local} continue to hold and the marks
survive.

\subsection{Price summaries}\label{sec:kna-prices}

By Lemma~\ref{lem:kna-ten} at most ten targets remain. This section builds
bounded structures that buy blocks of consecutive targets. A
\emph{summary} works on an interval of heavy arrivals and can be read at
any time; the time at which it is read is its \emph{reading boundary}. It
is given a marked prefix $E$, all of whose elements arrived before the
interval, together with the number $m-j$ of targets already processed
(carried along each branch of the algorithm), where $|E|\le2(m-j)$, and a
\emph{length} $1\le l\le j$, but no targets. There are two versions. An
\emph{ordinary} summary has no scale. A \emph{scaled} summary has a scale
$0<D_0\le(a^2+\rho)d$, uses the parameters
\[
  \xi=\rho/1000,\qquad \chi=\xi D_0\le\omega,\qquad K_*=100/\zeta^3,
\]
and records prices in \emph{narrow bins}, the intervals of a fixed grid of
width $\chi$, clipped to $[0,1]$. For an ordinary summary put $\chi=0$.
When a block of $c$ targets is bought, the count of processed targets
increases by $c$, whatever the size of the purchase; since purchases have
between one and two elements per target, $|E|\le2(m-j)$ persists, and all
prefixes and their continuations have at most $20$ heavy elements.

\begin{proposition}\label{prop:kna-summary}
Assume~\eqref{eq:kna-hyp} and consider a summary of length $l$ with prefix
$E$, run with the attachments and records described below and with the
schedule of Section~\ref{sec:kna-dispatch}. Suppose that at the reading
boundary exactly $l$ targets $J$ arrived in the interval and the other
remaining targets $Y$ arrive after the boundary, and that
\eqref{eq:kna-local} holds for $X=J+Y$ with $w(E+X)\le1+(m-j)\chi$. In the
ordinary version assume also $w(E+X)\le1-r$ and that $Z$ is stored; in the
scaled version assume that the archive of the scale covers $Z$, with
$w(Z)\le(1+\xi)D_0$. Then there is a set $U$ of between one and $2l$
elements, marked in the interval and kept until the end (possibly inside a
snapshot), such that
\[
  b'=f(E+U)\gtrsim b+\eps,\qquad f(E+U+Y+Z)\gtrsim1-b'-e',
\]
where $b'$ and $e'$ satisfy the credit condition with $j'=|Y|$. In the
ordinary version $w(U)\le w(J)$. In the scaled version $w(U)\le
w(J)+l\chi$, and at least one of the following holds:
\begin{enumerate}[label=(\roman*)]
\item\label{kna:save} $w(U)\le w(J)+l\chi-K_*D_0$;
\item\label{kna:wit} every target of $J$ has a surviving mark in its own
narrow bin, marked from an arrival no later than the target.
\end{enumerate}
In outcome~\ref{kna:wit} the purchase need not be feasible. The size of a
summary and its work per arrival, excluding attachments and the
computation of grid indices, are bounded.
\end{proposition}

All comparisons in the proposition and its proof concern the actual
targets, which may be selected after the pass. Marks used at a reading
boundary are kept either to the end or in the snapshot in which the
comparison is made. The rest of this section describes the summaries and
reduces the proposition to a claim about list comparisons, which
Section~\ref{sec:kna-list} proves. The primary table below generalizes the
renewals in the proof of Lemma~\ref{lem:knap-two} to up to ten labels, to
$N_0$ lightest elements in place of one, and to narrow bins.

\paragraph{Rounds, words, and colors.} A \emph{round} has one entry for
each of $l$ \emph{labels}; entries of one round may coincide, and rounds
on a path are disjoint. A \emph{word} chooses some rounds in increasing
order and one entry in each. The \emph{color} of a set of at most $320$
rounds records, for every assignment of labels to positions, the bins of
the values of the selected sets with $E$ adjoined; for single rounds the
basic types and the bins of marginal values on subsets of $E$; the
comparisons of prices within a round and between rounds; for rounds $i<j$
and labels $x,y,z$ the comparisons
\[
  (p'+1)\,w(i,x)\le p'\,w(j,z)+w(j,y)\qquad(1\le p'\le7),
\]
where $w(i,x)$ is the price of the entry of label $x$ in round $i$; for
rounds $i<j<k$ and labels $x,y,z$ the comparisons
\[
  w(i,x)-w(j,y)\le w(j,y)-w(k,z);
\]
and for rounds $i<j<k$ the comparison $8(P_i-P_j)\le P_j-P_k$ of the total
prices $P$ of the rounds. The number of colors is bounded independently
of the depth of the path. A sequence of rounds is \emph{homogeneous} if the
color of every set of rounds depends only on its size. By
Lemma~\ref{lem:knap-ramsey} every sufficiently long sequence has a
homogeneous subsequence of any prescribed length, and the same holds for
two sequences simultaneously, with colors on pairs of sets. We fix a
bounded length $N$, specified in Section~\ref{sec:kna-list}, for each side
of a middle round, and $4M_0+100$ spare positions, where $M_0=\lceil
100/\eta_0\rceil$ and $\eta_0=\zeta^{20}$.

\paragraph{The primary table.} A \emph{node} has a history of ancestor
rounds. At the root every arrival of the interval is eligible for every
label; other nodes receive arrivals together with a set of eligible
labels. For every vector of keys, one per label, a node runs a separate
\emph{state}; the key consists of the basic type and the bins of the
marginal values on all subsets of $E$ together with the elements of the
history. A state \emph{counts} an arrival for a label if it is eligible for
it and has the corresponding key. For each label the state keeps the $N_0$
lightest elements counted so far (all of them if there are fewer); the
\emph{threshold} of the label is the $N_0$th lightest price, or $\infty$.
A scaled state also keeps, for every narrow bin whose lower endpoint is at
most the current threshold plus $K_*D_0$, the first $N_0$ elements counted
in it. Thresholds only decrease, so this needs no retrieval; before a
threshold is finite fewer than $N_0$ elements are kept, and afterwards
fewer than $N_0$ lie below the bin of the threshold and the rest occupy
$O(1+K_*/\xi)$ bins.

The \emph{first boundary} of a state is the first arrival after which all
thresholds are finite and their sum is at most $1-w(E)+21\chi$. At this
update the state also saves its lists as of just before this arrival, as
part of the snapshot of the boundary. At a boundary the \emph{pivot} is the
round of threshold elements; the state saves a snapshot of its lists, the
boundary arrival, and the pivot, and starts a \emph{child} node after the
boundary, with the pivot appended to the history. The child receives a
counted arrival with the labels for which it is counted and strictly
cheaper than the pivot entry. The parent keeps updating its lists. A
scaled state also keeps, for each label, the first $N_0$ counted elements
after the boundary in every narrow bin meeting $[\pi,\pi+K_*D_0]$, where
$\pi$ is the pivot price of the label; this \emph{window} stays fixed when
the threshold falls. Every pivot on a path has total price at most
$1-w(E)+21\chi$, since all nodes use the same prefix and prices decrease
along paths.

\paragraph{Renewal.} After an update, consider the paths of current pivots,
excluding frozen subtrees. On a sufficiently long path, leaving out the
last pivot, select $2N+1$ homogeneous rounds; call the middle one $\pi$,
with boundary $t$, the earlier ones the list $\mathcal A$ and the later
ones the list $\mathcal B$. The state of $\pi$ is \emph{renewed} at the
current time $t'$: it saves the two lists, the pivot, and its boundary
snapshot as its \emph{certificate}, replacing all earlier certificates and
frozen data; it freezes the pivot with its data through $t'$ and its child
subtree as they stand, keeping their marked elements but sending them no
more input; and it uses $t'$ as its new boundary, with a fresh pivot from
the running lists and a new child from the next arrival. This is repeated
until all current paths are short. As in the proof of
Lemma~\ref{lem:knap-two}, a renewal removes at least one pivot from the
current tree, prices decrease strictly along a path in each label, rounds
are disjoint, a path grows by at most one per arrival, every state has at
most one frozen and one current child, and the number of keys at bounded
depth is bounded; so the table, including the search for homogeneous
rounds, has bounded size and cost. Ties are broken deterministically. The
elements of the table are marked while they are kept; an element in a new
snapshot or certificate is already stored, so its lifetime only extends.

\paragraph{Coverage.} Consider a tuple of targets at the reading boundary,
named by the labels in a fixed order, and assume first that no surviving
primary mark arrived between the first and the last target, inclusive.
\begin{itemize}
\item \emph{Before the first boundary.} At the arrival just before the
first boundary, every target of the tuple is either among the kept
lightest elements of its label or at least as heavy as the threshold. If
all were at least as heavy, the thresholds would be finite with sum at
most the total price of the tuple, which is at most $1-w(E)+21\chi$, and
the boundary would have come earlier. So some target is kept in the saved
snapshot and is a surviving mark, which is excluded.
\item \emph{After a pivot boundary, before the next renewal.} If some
target is at least as heavy as its pivot entry, the pivot snapshot holds
$N_0$ elements of its label and key that are no heavier than the pivot and
arrived before all the targets; we choose a harmless match outside $H$
among them, which has the marginal values of the target on $E$. In a scaled
summary we do so only if the target exceeds the pivot by at least
$K_*D_0$; otherwise we use the window after the pivot: the target is
unmarked, so the first $N_0$ elements of its narrow bin in the window
arrived before it, hence before the first target (they are marks), and a
harmless match among them costs at most $\chi$ more than the target and
witnesses its narrow bin. If every target is strictly lighter than its
pivot entry, the child receives the tuple, and we recurse.
\item \emph{Covered by a certificate.} Consider a tuple counted by the
state through the boundary $t$ of the pivot of its certificate. Each target
is at least as heavy as its pivot entry, since otherwise it would be in
the snapshot. In a scaled summary, if some target exceeds its pivot entry
by less than $K_*D_0$, the snapshot bin through $t$ supplies an early
harmless match as above. Otherwise we have a \emph{list comparison}:
\begin{enumerate}
\item $\mathcal A$ precedes every target, and $\mathcal B$ follows every
target and lies in the interval. Every price in $\mathcal B$ is at most the
pivot price of its label, and every target is at least as heavy as its
pivot entry, by at least $K_*D_0$ in a scaled summary.
\item The sequence $\mathcal A,\pi,\mathcal B$ is homogeneous. Every label
has the basic type of its target. On $E$ together with any word of fewer
than $320$ entries of $\mathcal A$, the marginal value of each target
matches, up to $O(\zeta)$, that of its label at any later position of
$\mathcal A$.
\end{enumerate}
Indeed the rounds of $\mathcal A$ belong to the history of the state, the
target and its pivot entry have the same marginal values on all subsets of
$E$ and the history, and homogeneity moves the pivot entry to a later
position of $\mathcal A$. The rounds of $\mathcal B$ come from descendants
after $t$.
\end{itemize}
Every tuple is covered in this way, by induction, exactly as in the proof
of Lemma~\ref{lem:knap-two}: right after a renewal at $t'$, tuples through
$t$ use the certificate, tuples after $t$ through $t'$ use the frozen pivot
and child, and later tuples use the fresh pivot and child; a tuple that
crosses a boundary contains a surviving boundary mark. The same applies
inside a snapshot, with its last update as reading boundary.

\paragraph{Attachments.} The following bounded recursion on $l$ handles
tuples that contain surviving marks. Attachments do not produce primary
marks of their parent, but their marks count for the continuation tree and
for the records. They use the same version and scale.
\begin{itemize}
\item For each $1\le c<l$, a summary of length $c$ runs from the start of
the interval with prefix $E$. At the arrival $t$ of every primary mark, a
snapshot of these shorter summaries just before $t$ is saved, and for every
set of between one and $2c$ of their marked elements, regarded as a
purchase, a summary of length $l-c$ is started with this purchase adjoined
to $E$, beginning \emph{with} the arrival $t$. The snapshot and these
continuations are kept while the primary mark lives.
\item If $l>1$, for every primary mark a summary of length $l-1$ is started
with this element adjoined to $E$, right \emph{after} its arrival, and kept
while the mark lives.
\end{itemize}
Frozen primary data keep their attachments, which receive input until the
end of the interval. In a snapshot of a whole shorter summary only its
marked elements and their information through its reading boundary need
to be kept. Attachments are started online: the data from before an
update are kept until the new marks of the arrival are known, and the
arrival is then processed by all new inclusive continuations, in
decreasing order of length. Each length uses boundedly many shorter
summaries, so size and work are bounded by induction. Prefixes may be
infeasible; marginal values are binned using the absolute bound given by
the number of singletons.

\paragraph{Proof of Proposition~\ref{prop:kna-summary}, given the list
claim.} We use induction on $l$. If a surviving primary mark arrived after
the first target and no later than the last, it splits the tuple into a
nonempty earlier part and the rest. The earlier part is bought by
induction on the snapshot of the summary of its size, and the rest by
induction on the continuation started at the mark with this purchase
adjoined to $E$. If the first target is itself marked, it is bought by
itself (Section~\ref{sec:kna-trace}) and the second attachment handles the
rest. Otherwise one of the three cases of the coverage argument applies;
an early harmless match buys its target by itself, again followed by the
second attachment or by a recursive call, and in a list comparison we use
the claim below. When a recursive application has no later targets, the
conditions of Section~\ref{sec:kna-dispatch} are inherited. In the
ordinary version every purchase costs at most the true weight of its
targets, and every final block uses marks present at the outer reading
boundary, possibly through a snapshot, so the same completions apply. In
the scaled version every purchased target costs at most $\chi$ more than
its target, so every recursive call satisfies $w(E+X)\le1+(m-j)\chi$;
extra costs and savings add up, and either a saving of $K_*D_0$ occurs, or
every target has a witness in time. Every transfer preserves the invariant
with a gain of at least $\eps-O(\zeta)$. For $l=1$, a list comparison buys
the label of $\mathcal B$ by any harmless match.

\begin{claim}[List claim]\label{cl:kna-list}
In a list comparison with $l\ge2$, all $l$ targets can be bought by between
one and $2l$ entries of $\mathcal A$ and $\mathcal B$, possibly in
successive steps, at total price at most the sum of the pivot prices, with
a transfer.
\end{claim}

Since such a purchase covers the whole block, the remaining targets follow
all the entries of $\mathcal B$. The claim finishes the induction, and it
is proved in Section~\ref{sec:kna-list}.

\subsection{What two lists can buy}\label{sec:kna-list}

This section proves Claim~\ref{cl:kna-list}. We fix a list comparison with
$l\ge2$ targets $J$, prefix $E$, and later targets $Y$, and assume that no
purchase described below is a transfer. We first thin the lists and
analyze prices to decide which purchases (\emph{tests}) are available;
then we prove that the inequalities given by the failed tests are
inconsistent. The block $J$ is the \emph{old} block when later targets are
discussed.

\paragraph{Substitutes for one later target.} Suppose exactly one target
$y_0$ follows the block. It is \emph{stored} if it is kept to the end by
this system, including its records and the continuation tree. Otherwise
let $R$ consist of $E$ and all elements of both lists before thinning;
they are marked before $y_0$ and kept to the end by the snapshot rule. Let
$m_*$ be a length that suffices, by Lemma~\ref{lem:knap-ramsey}, to leave
thirteen homogeneous positions for colors on up to thirteen positions that
record the bins of the values of their union with every subset of $R$ and
every subset of the targets, with or without $Z$ (the number of colors is
bounded in terms of $M$, $L$, and $\zeta$). The records use depth $m_*+1$
and $N'=\lceil2^{2(M+L+m_*+100)}/\zeta^2\rceil$. For the analysis form a
sequence of $m_*$ first-list choices from the records of $R$, each matching
$y_0$ on all subsets of $R$ together with the preceding choices; all of
them arrived before $y_0$, since otherwise $y_0$ would be stored. Each is
chosen outside $H$ and harmless at all contexts consisting of subsets of
$R$, preceding choices, and $H$, with or without $Z$; there are at most
$2^{M+m_*+L+22}$ such contexts, each of value at most $M+m_*+L+22$, so
Lemma~\ref{lem:kna-harm} and the size of $N'$ allow this. Thin the
sequence to thirteen positions, the \emph{substitutes} $r_1,\dots,r_{13}$.
For $0\le i\le5$ choose also a \emph{light match} $p_i$ of price at most
$w(y_0)$ from the lightest list of the records after the original sequence
through $r_i$ (the root if $i=0$), harmless on the same contexts and
outside $H$ and the retained substitutes; since $y_0$ is not stored, this
list has $N'$ entries no heavier than $y_0$. The light matches may arrive
after $y_0$ and are used separately; we write $r_0=p_0$ in single-match
tests. In thinning the old positions below we include the colors also with
any subset of $r_1,\dots,r_{13}$ adjoined, and with any one $p_i$ adjoined
alone or with preceding substitutes. This multiplies the number of contexts
per word by a fixed factor, independent of $M$, $m_*$, and $N'$, so we can
fix the old list lengths first, then $M$, then the record parameters.

\paragraph{Thinning.} First omit the rounds of $\mathcal A$ and $\mathcal B$
that meet $H$; by Lemma~\ref{lem:kna-ten} there are at most ten. Then thin
$\mathcal A$ and $\mathcal B$ by Lemma~\ref{lem:knap-ramsey} for two
sequences, for the analysis only, with colors recording the bins of the
values of $E$ with any subset of the targets, with or without $Z$, and with
every assignment of labels to at most $320$ positions in total. These
colors make values independent, up to $O(\zeta)$, of the positions
\emph{within} each list; the original colors still allow positions to move
\emph{between} the lists, in order, when only $E$ and the selected entries
are evaluated. In each thinned list keep $2000+4M_0+N_0$ \emph{usable}
positions, with at least $N_0$ further thinned positions in every gap
between them and at the ends, and keep $4M_0$ extra usable early positions
before the main tests and after any preliminary choices and reserved gaps.
These requirements determine $N$.

For evaluations in the new colors, adding a usable entry to a prescribed
word lowers the value by $O(\zeta)$. Indeed, move this entry alone within
its adjacent gap, keeping its label; the alternatives are disjoint, so by
Lemma~\ref{lem:kna-harm} one of them lowers the value by at most $\zeta$,
and position independence transfers this to the original position. The
argument also works after fixing a few earlier positions as part of the
prefix. All words used have length at most $320$. Hence every bounded
addition in the words below is harmless up to $O(\zeta)$.

\subsubsection{Prices of the tests}\label{sec:kna-pricetests}

\paragraph{Long blocks.} For $l\ge6$, and optionally for $l=5$, the
\emph{full} test buys one entry of $\mathcal B$ for each label, and
\emph{proper} tests buy words with distinct labels, fewer than $l$, with any
split between $\mathcal A$ and $\mathcal B$. Each entry costs at most its
target plus $\omega$, so~\eqref{eq:kna-fit} applies to proper tests.

\paragraph{Price groups.} For $2\le l\le5$ we group labels by price. By
homogeneity the order of the labels by price within a round (ties broken by
label) does not depend on the round. Let $x_i$ be the smallest price in
round $i$ of the homogeneous sequence, including the pivot. The \emph{low}
labels are those whose price in every round $j$ is at most $x_i$ for all
$i<j$; there is at least one, since prices decrease strictly in each label.
Let $p$ be their number and $X_i$ the largest low price in round $i$, so
$X_j\le x_i$ for $i<j$. Every other (\emph{higher}) label, with prices
$y_i$, satisfies
\begin{equation}\label{eq:kna-sep}
  y_j>X_i\qquad(i<j),
\end{equation}
since otherwise $y_j\le X_i$ for all $i<j$, and for $i<j<k$ we would get
$y_k\le X_j\le x_i$, making the label low. Low prices at the rounds used
differ from every low pivot price by at most $3\omega$: $X_i\ge x_i\ge
X_{i+1}$, and all prices of one label lie in a weight class of length
$\omega$ (we may keep a spare last round).

\paragraph{Preliminary purchases.} For each higher label we test
\begin{equation}\label{eq:kna-cheap}
  (p+1)X_i\le p\,x_j+y_j\qquad(i<j),
\end{equation}
which is part of the color. Every higher label that fails this \emph{cheap
test} is bought first, by its own match at a separate early position of
$\mathcal A$, in order. These are single purchases
(Section~\ref{sec:kna-trace}): each gain matches the true marginal value on
the prefix with the earlier choices, the damage bound holds after
thinning, and the temporary increase of price is at most $7\omega$ since
basic types match, so the hypotheses of~\eqref{eq:kna-local}, including
$w(E+X)\le1+100\omega$, persist. We then use the enlarged prefix and the
remaining labels, with positions of $\mathcal A$ after the preliminary
choices; $n$ denotes the number of remaining higher labels, and $l=p+n$ is
reset. The conditions on gains and colors still hold, since the
preliminary word is fixed before every later word.

The excess of the preliminary purchases over the corresponding pivot
prices, the \emph{premium}, is paid from the low prices. Let $B_0=X_1-
x_2>0$ at the first two usable positions of $\mathcal A$, before the
preliminary choices. For a failing label $y_2-X_1<pB_0$, so its premium at
a later preliminary position is at most $pB_0$, by~\eqref{eq:kna-sep}. For
$r\ge3$ with two further positions, using a failing label,
\[
  X_r-X_{r+2}\ge X_r-x_{r+1}>(y_{r+1}-X_r)/p\ge B_0/p,
\]
since $X_r\le x_2$ and $y_{r+1}>X_1$. We reserve a position $i_0$ after
the preliminary purchases, followed by $500$ usable positions before the
main tests in $\mathcal A$, and $500$ positions of $\mathcal B$ after the
pivot before the tests in $\mathcal B$. Since $7p^2<249$, the $249$
two-step decreases give: $X_{i_0}$ exceeds every main low price in
$\mathcal A$ by more than $7pB_0$, and the smallest low pivot price exceeds
every main low price in $\mathcal B$ by more than $7pB_0$. Without
preliminary purchases the corresponding weak inequalities follow from the
order.

\paragraph{The basic tests.} The following purchases cover the premium in
addition to their own prices, measured against pivot prices.
\begin{enumerate}
\item Buy the block in $\mathcal B$ with $p$ low entries, labels repeated
arbitrarily, and one entry of each higher label. The low entries pay the
premium. This also covers $n=0$.
\item If $n>0$, buy one higher target by a low entry of $\mathcal A$ and the
rest in $\mathcal B$ as in the first test; the early entry costs at most
$X_{i_0}$, less than the higher pivot price.
\item If $n>0$, buy the block with $p+1$ low entries of $\mathcal A$ and
$n-1$ distinct higher entries of $\mathcal B$; by~\eqref{eq:kna-cheap}
from $i_0$ to the pivot, $(p+1)X_{i_0}$ is at most the sum of the low pivot
prices and the pivot price of the remaining higher label.
\end{enumerate}
Higher entries of $\mathcal B$ are for their own labels; the second and
third tests allow arbitrary low labels. Proper tests use any split of any
word of length less than $l$ with at most $n$ higher entries, of distinct
labels; a low entry beyond the $p$th is assigned to a higher target
by~\eqref{eq:kna-sep}. All these tests are proper sets
by~\eqref{eq:kna-fit}, by the width of the low prices and the basic types
of the higher labels.

\paragraph{Two higher labels.} For $(p,n)=(1,2)$ order the two higher
labels by price. If the more expensive one in any later round costs at
most the cheaper one in any earlier round, we are in case \emph{32}:
either higher label may be repeated in the tests above, up to two higher
positions. In a full test the higher entries are late and can be assigned
to either higher pivot target; in proper tests the two higher labels have
prices within $3\omega$ of either higher pivot price, by the interlacing
argument used for low labels. Otherwise, by homogeneity, the cheaper higher
label at an early position costs less than the expensive one at the pivot;
this is case \emph{3C}, with letters $\mathtt a,\mathtt b,\mathtt c$ for
the low, middle, and highest labels. Its proper words have length at most
two with at most one $\mathtt c$ (two middle entries are allowed, since one
can be assigned to the highest target). Its full words are all
permutations of the three letters in $\mathcal B$; two lows and either
higher letter, with an early prefix of one or two lows and the rest late;
and an early middle followed by a late low and a late middle in either
order, where the early middle is assigned to the highest pivot target and
the late middle to its own, and the late low covers the premium.

\paragraph{Groups of higher labels.} For four targets with one low and
three higher labels we sometimes partition the higher labels into
\emph{interlacing groups}: in increasing price order, two labels are in the
same group if the larger at any later position costs at most the smaller at
any earlier one. This is an equivalence relation (for transitivity insert
an intermediate round and use homogeneity), its classes are intervals,
and different groups are strictly separated as in~\eqref{eq:kna-sep}. The
cases \emph{43}, \emph{4B}, \emph{4C}, \emph{4D} have group sizes $(1,3)$,
$(1,2,1)$, $(1,1,2)$, $(1,1,1,1)$, including the low group. In these cases
and in 3C draws within each group are independent. A proper assignment may
use any letter for a weakly higher target, by the width and separation
bounds. In a full assignment an early letter must go to a strictly higher
target and late letters to weakly higher targets, which includes a late
low that pays the premium; we also allow two early lows and late higher
letters assignable to distinct weakly higher targets, using the cheap test
for the unassigned higher target. For example, with one early low and a
second low late, the first is charged to the unused higher target and the
second to the low target.

\paragraph{Three targets, one low label.} For case \emph{31} the extra
full tests are two late higher letters (\emph{u}) or four lows, all early or
all late (\emph{v}); these replace three targets. With $Y_i$ the highest
price in round $i$, put $B_i=2X_i$ in case 31, and in case 3C let $B_i$ be
the sum of the low and middle prices; the following comparisons are part
of the color. If $2Y_k\le Y_i+B_j$ for $i<j<k$, take $i$ the pivot and $j$
a spare late position after the premium gap; then two late highest entries
fit, including the premium (option u, or option i in 3C). Otherwise
$Y_k>B_j$, and in 3C two late lows and two late middles fit (option j),
since one pair is covered by the highest pivot price and the other covers
the premium. In case 31 in the latter situation we test $4X_i\le Y_j+2X_k$
for $i<j<k$. If it holds, take $j$ the pivot, $k$ a spare late position,
and $i$ before the early tests; this pays for option v. If it fails, we buy
the block directly by two early entries and a final late low. To see that
prices decrease enough, take a spare position $h_0$ right after the
preliminary purchases and a spare position $i_1$ after the early premium
gap. For $s<s'$ after $i_1$, with spare positions between them,
$X_s-X_{s'}>X_{h_0}-X_s$, since $4X_s>Y_{j'}+2X_{s'}$ for $s<j'<s'$ and
$Y_{j'}>2X_{h_0}$; also $Y_{i_1}<4X_{h_0}-2X_{s'}$ for $h_0<i_1<s'$. Take a
position $s'$ right after the pivot with enough gaps, and put
$D'=X_{h_0}-X_{s'}$. The two early entries after $i_1$ exceed their pivot
prices by at most $D'$ (low) and $2D'$ (high, whose pivot price exceeds
$2X_{h_0}$), and the premium is at most $D'$. Six separated pairs after
$s'$ give a decrease of more than $6D'$ from $X_{s'}$, so the final late
low pays all premiums. All three entries match in succession, as in the
direct purchases below, and their basic types bound the temporary weight
before the final entry.

\paragraph{Four targets with an unstored later target.} For case 42 with
one unstored later target we distinguish interlaced higher labels (case
42, in which either higher letter may be repeated as in 32) from two
separated higher labels (case \emph{4E}, group sizes $(2,1,1)$). In 4E
early letters go to strictly higher targets and late letters to weakly
higher ones, so both low targets get late lows; proper tests need only weak
assignments.

\paragraph{A gap between prices.} We sometimes compare two adjacent groups
at the pivot: the letters $\mathtt a,\mathtt b$ in cases 21, 32, and 41,
and $\mathtt b,\mathtt c$ in 3C and 4E. The case is \emph{close} if the
smallest pivot price of the upper group exceeds the largest of the lower
group by at most $100\omega$. In a close case, in the common omission
argument with nonempty $Y$ we may replace one lower letter by an upper one
at any split, using the existing independent draws: this needs at most
$110\omega$ extra, and every such test omits a target, so~\eqref{eq:kna-fit}
still holds since $ad=10^4L\omega$. In a \emph{far} case we may instead
replace one upper letter by a lower one at any split; the saving exceeds
all temporary premiums, including preliminary ones, since ordinary entries
cost at most $3\omega$ extra each and there are at most ten targets, so we
obtain a full purchase. With one unstored later target we can even add
$r_1$ to the purchased word and $Z$, since $r_1$ costs at most $\omega$
more than $y_0$. In case 21 the same saving allows a full early pair of
further substitutes with the old word $\mathtt{aa}$ in the product of
Section~\ref{sec:kna-product}.

\paragraph{Early words.} Use the total-price color on the original block,
before preliminary purchases; let $j_0$ be the index of the pivot and
$P_i$ the total price of round $i$. For five targets with distinct labels
the early word uses every label once, and the bound below follows directly
from decreasing prices. Suppose first that $8(P_i-P_{i'})\le P_{i'}-P_{i''}$
holds for $i<i'<i''$. Then we buy all original labels once, at distinct
early positions, and last at a single late position $k_0$ the label whose
price falls most from $j_0$ to $k_0$. This fall is at least $(P_{j_0}-
P_{k_0})/5$, hence at least $P_i-P_{j_0}$ for every earlier $i$ by the
triple comparison, which pays all early premiums: at most five labels
occur, and their total premium is at most $P_i-P_{j_0}$ for a position $i$
before the purchases. All gains match the corresponding true marginal
values on the preceding early prefix, also at the final late position by
homogeneity, and they are at least $\eps-O(\zeta)$
by~\eqref{eq:kna-positive}, since the temporary price condition holds and
direct charging and harmlessness give the credit after each step. So this
purchase suffices, and it is a \emph{direct} purchase.

Otherwise $8(P_i-P_{i'})>P_{i'}-P_{i''}$ for $i<i'<i''$. Take a spare early
position $t_0$ before the preliminary choices, preceded by $M_0$ separated
ordered pairs $i<i'$. For each pair, $P_i-P_{i'}>(P_{i'}-P_{j_0})/8\ge
(P_{t_0}-P_{j_0})/8$, and the sum of these differences telescopes to at
most $s_0+21\chi$, where $s_0=1-w(E_{\rm orig})-P_{j_0}$ and $E_{\rm orig}$
is the prefix before preliminary purchases. Hence every all-early word with
$p$ lows and one entry of each remaining higher label, together with the
preliminary purchases, costs at most $P_{t_0}\le P_{j_0}+\eta_0(s_0+21\chi)$:
interlacing allows any repetitions on the low positions after $t_0$, charged
to distinct low entries at $t_0$, and likewise for the two higher positions
in case 32 and within any interlacing group; in 3C we use one entry of
each label. The room left is therefore at least
\begin{equation}\label{eq:kna-slack}
  s_0-\eta_0(s_0+21\chi).
\end{equation}
For $Y=\varnothing$, $s_0\ge r$ in an ordinary summary, and $s_0\ge K_*D_0-
21\chi$ in a scaled summary, which leaves at least $K_*D_0/4$. When a later
target is omitted, only~\eqref{eq:kna-fit} is needed; early entries cost
at most $3\omega$ more per target than their assigned prices.

We have obtained the listed tests, either with $5\le l\le10$ and distinct
labels, or with $2\le l\le5$, $p$ low and $n$ higher labels. In both cases
$J$ denotes the present $l$ targets, $X=J+Y$, and $T=E+J+Y+Z$, after any
preliminary purchases. Tests together with preliminary purchases use
between one and two elements per target bought. The two exceptions to
equal counts, which exchange three targets for two or four elements, are
used only in full purchases, where the total price comparison suffices; a
direct completion that omits a later target weighs at most the original
total minus $ad$, plus the same temporary allowances. All heavy sets have
at most $2m+1\le21$ elements.

\subsubsection{Values on split words}\label{sec:kna-rows}

The inequalities below compare purchases of words. A word $w=xy$ consists
of an \emph{early} part $x$, read on $\mathcal A$, and a \emph{late} part
$y$, read on $\mathcal B$, with distinct increasing usable positions in
each list, one per letter; all words have length at most $300$. A letter
stands for a random label, drawn according to the case: the letter
$\mathtt a$ draws uniformly from the low labels and independently for each
position, a higher letter draws from the higher labels of its group,
independently or without replacement as specified for the case
(Appendix~\ref{app:kna-check}), and for $l\ge5$ with distinct labels the
single letter $\mathtt a$ draws uniformly without replacement from all $l$
labels. The draws of both parts form one sample for the whole word, and
deleting positions gives the distribution for the shorter word. These are
averages in the analysis only.

Let $D=D(x,y)$ be the resulting set of entries, $M=E+Y+Z$, $T=M+J$, and
$S=\sum_{i\in J}f(i\mid E)$. Define
\[
  h(w)=\E f(E+D(w,\varnothing))-b,\qquad F(x,y)=\E f(E+D+J)-b,\qquad
  V(x,y)=S+\E f(M+D)-f(T).
\]
We write $\varnothing$ also for the empty word. The function $V$ is a shifted
completed value. By the original homogeneity, $\E f(E+D)-b\simeq h(w)$ for
every split of $w$; for $F$ and $V$ positions may move only within a side.
Matching at the empty word gives $S\simeq p\,h(\mathtt a)+n\,h(\mathtt b)$
(with the obvious changes for several higher groups, and $S\simeq
l\,h(\mathtt a)$ for distinct labels). Every first letter has gain at least
$\eps-O(\zeta)$ by~\eqref{eq:kna-positive}, and further insertions are
harmless up to error.

For $\Theta\in\{h,F,V\}$ write $\Theta_i$ and $\Theta_{ii'}$ for its values
after deleting position $i$, or positions $i\ne i'$, keeping the sides.
Then
\begin{equation}\label{eq:kna-shape}
  \Theta_i\lesssim\Theta,\qquad \Theta+\Theta_{ii'}\lesssim\Theta_i+\Theta_{i'},
  \qquad\text{and for }\Theta\in\{F,V\}:\quad \Theta-\Theta_i\lesssim h-h_i .
\end{equation}
For the first two, couple the draws by deletion, use harmlessness and
submodularity on the realized sets, and move the remaining positions within
their lists. For the third, adding $J$ or $Y+Z$ to the context of a
representative can only decrease its marginal value. Also $V(\varnothing,
\varnothing)\ge0$, since $f(T)-f(M)\le S$ by charging $J$ at $E$, and so
$V(x,y)\gtrsim0$. The mixed differences, including those of $V$ for an
early and a late position, let the same comparison serve partial and
complete purchases.

\paragraph{Charging the targets.} For a letter $\sigma$ let $g(\sigma,x)=
h(x\sigma)-h(x)$. Define $C(x)$ as a sum over the groups of labels: a group
of size $r$ drawn independently contributes $r\,g(\sigma,x)$, and a group
drawn without replacement whose letter occurs $s$ times in $x$ contributes
\[
  (r-s)\,g(\sigma,x)+\sum_{j:\,x[j]=\sigma}g(\sigma,x_j),
\]
where $x_j$ is $x$ with position $j$ deleted. Up to error, $C(x)$ bounds the
expected sum of the marginal values of the individual targets at
$E+D(x,\varnothing)$: a fresh early position matches the true marginal value
on the preceding early word; an unused label is charged by a draw from the
unused labels; and a used label is charged after deleting its
representative (by diminishing returns), since given the other early draws
the deleted label is uniform on the labels unused by the shortened word.
Late draws are marginalized out. This gives three inequalities, named by
their tags in Appendix~\ref{app:kna-check}:
\begin{align}
  F(x,y)&\lesssim h(w)+C(x) &&(\mathrm U)\label{eq:kna-U}\\
  h(w)+S&\lesssim V(x,y)+F(x,y) &&(\mathrm L)\label{eq:kna-L}\\
  S&\lesssim C(x)+V(x,\varnothing) &&(\mathrm T)\label{eq:kna-T}
\end{align}
For (U), drop the late entries when bounding the marginal values of $J$.
For (L), submodularity gives $f(E+D+J)+f(M+D)\ge f(T+D)+f(E+D)$, and
$f(T+D)\gtrsim f(T)$ by harmlessness. (T) combines the first two at the
empty late word.

\paragraph{Proper tests.} For every proper assignment of
Section~\ref{sec:kna-list}, in particular for $|w|<l$ with at most $n$
higher letters (at most one $\mathtt c$ in 3C),
\begin{equation}\label{eq:kna-proper}
  P(h(w))+V(x,y)\lesssim S .
\end{equation}
Indeed both lists precede $Y$. For each realization of $D$, trace $Y$ on the
continuation tree from $E+D$ as in Section~\ref{sec:kna-trace}, skipping
negative marginal values and choosing matches harmless at $M+D$ with the
earlier choices. For the resulting heavy set $A$,
\[
  f(A+Z)\gtrsim f(M+D)-f(A)+f(E+D),\qquad f(A)\gtrsim f(E+D),
\]
by adding the choices to $M+D$ and charging the missing targets at their
earlier prefixes, whose nonnegative terms match the telescoping gains. The
set $A$ is proper even without a skip, so~\eqref{eq:kna-single} gives
$D(1+t)W\gtrsim f(M+D)+(1+t)f(E+D)$. Averaging, using~\eqref{eq:kna-local}
and $D(1+t)W\le1-(1-a_t)\delta$, gives $L_t(h(w))+V(x,y)-S\lesssim0$ for
every rate (with the witness in the high case). In general, whenever an
anchor has mean value $b+a'$ and its mean value with $Z$ is at least
$f(T)-S+g'-O(\zeta)$, we get
\begin{equation}\label{eq:kna-affine}
  L_t(a')+g'-S\lesssim0\qquad\text{for every rate }t .
\end{equation}
All comparisons below use this affine calculation before averaging, so
the algorithm only needs individual candidates.

\paragraph{Full tests.} Besides the tests listed below we use all full
assignments described above, including those of length two or four for
three targets. For $|w|=l$ we use the splits with $x$ empty and $n$ higher
letters in $y$, and, if $n>0$, with $x=\mathtt a$ or $x=\mathtt a^{p+1}$
and $n-1$ higher letters in $y$; in 3C exactly the full words listed
there. For every realization the gain above $E$ is at least $\eps-
O(\zeta)$, since the first entry matches a true marginal value on $E$ and
later additions are harmless. Since the test fails, the loss $f(T)-f(M+D)$
exceeds each affine branch of $R$ at that gain, up to error, and averaging
each branch separately gives
\begin{equation}\label{eq:kna-full}
  R(h(w))+V(x,y)\lesssim S .
\end{equation}
(Equivalently, take a realization minimizing the loss minus the largest
branch; if this is positive for all realizations the averages hold, and
otherwise the minimizer is a transfer.) If $|Y|\le1$, full tests also
satisfy~\eqref{eq:kna-proper}. For $Y=\varnothing$ apply~\eqref{eq:kna-single}
directly to the purchased prefix. For $Y=\{y_0\}$ add the stored $y_0$ or
the light match $r_0$ when the corresponding true marginal value is
positive, and otherwise omit it; as for a proper test, the missing element
costs at most its marginal value at the anchor, up to error. In these
arguments a full test, with the preliminary purchases, costs at most the
original pivot total, so in an ordinary summary the remaining room covers
$Z$ even with the match, and in a scaled summary at least $K_*D_0-21\chi$
remains, by the list saving and the bound on the prefix; so
Lemma~\ref{lem:kna-held} or the archive of the scale applies. This is why
the light matches need only match on $R$, and why all scales are started
at the beginning of a call.

\paragraph{One true target.} For $l\le4$ and $n=0$ let $i$ be an
independent uniform target of $J$ and $G(r,s)=\E f(E+D+i)-b$ for $x=
\mathtt a^r$ and $y=\mathtt a^s$. In each index, with the other fixed, the
sequence is concave up to error, by the deletion argument with $i$ fixed;
the same proof gives the mixed second difference, monotonicity up to
error, and domination of increments by those of $h$, as for $F$. Moreover
\[
  F(x,y)+(l-1)h(w)\lesssim l\,G(r,s),\qquad G(r,s)\lesssim h(w)+g(\mathtt
  a,x),\qquad G(r,0)\simeq h(\mathtt a^{r+1}),
\]
\[
  G(r,s)-G(r,s-1)\lesssim h(\mathtt a^{r+s})-h(\mathtt a^{r+s-1})\quad(s>0).
\]
The first sums the individual marginal values of $J$; the second drops the
late entries and matches $i$ on the early word, with equality up to error
when there are no late entries; the last drops $i$ when bounding the final
gain.

\paragraph{Independent groups.} When the groups are drawn independently,
let $A_\sigma(x,y)$ be the mean of $f(E+D+i)-b$ for an independent uniform
target $i$ of the group of $\sigma$. Then
\[
  A_\sigma(x,y)\lesssim h(w)+g(\sigma,x),\qquad A_\sigma(x,\varnothing)\simeq
  h(x\sigma),\qquad F(x,y)+(l-1)h(w)\lesssim\sum_\sigma r_\sigma
  A_\sigma(x,y),
\]
where $r_\sigma$ is the size of the group. Deleting the late entries from
the context of a true marginal value only increases it, and on the early
context it matches a new draw; the last inequality sums the individual
marginal values. Each $A_\sigma$ satisfies the shape inequalities of $F$,
including $A_\sigma-(A_\sigma)_i\lesssim h-h_i$, by the same coupling with a
fixed target adjoined, and the increments of $F$ are bounded by those of
each $A_\sigma$, by dropping the other targets from the context of a
representative. The independence of the draws on both sides is essential
for the equalities. These relations keep constraints on the curvature of
each individual contribution even where the sum bound on $F$ has slack.

\subsubsection{Omission and deletion tests}\label{sec:kna-omission}

For $2\le l\le5$ let $w$ be a word with exactly the prescribed numbers of
letters, all early (when $Y\ne\varnothing$ any split may be used, the same
in every deletion, since omitting a later target only needs a proper fit;
we write the all-early case). In 3C take one letter of each kind. Put
\[
  B_t(x,y)=L_t(h(xy))+V(x,y)-S,
\]
with $L_{t_*}(h)=(1+t_*)h$ and only $t=t_*$ in the high case. Then there is
a number $z_w\ge0$ for the full word such that for every word $v$ obtained
by deleting one position and all tested rates $s,t$,
\begin{equation}\label{eq:kna-common}
  B_s(w,\varnothing)\lesssim\bigl(1-(d_0-1)s\bigr)z_w,\qquad
  B_t(v,\varnothing)+\alpha_tz_w\lesssim0,
\end{equation}
where $d_0$ is any integer with $1\le d_0\le\max\{1,|Y|\}$ and
$\alpha_t=d_0t$; if $Y$ is empty or consists of one stored target, we may
take $\alpha_t=1+t$ (and $d_0=1$).

\emph{Proof for $Y\ne\varnothing$.} Fix the draws and let $A$ be $E$ with the
full early purchase. Trace $Y$ from $A$ on the continuation tree as in
Section~\ref{sec:kna-trace}, requiring harmlessness also at the completed
contexts for every deletion of one old position, and with any one earlier
substitute omitted at the full prefix; these are the contexts $A'+Y+Z$
with the preceding choices, where $A'$ is $A$ or a deletion, fewer than
$2L+100$ per step. Keys test all subsets, so the same choices match when a
position is omitted. If a target is skipped, the result is proper and gives
the first inequality with charge zero, and the second follows from the
proper tests~\eqref{eq:kna-proper}. Otherwise let $l_i\ge0$ be the true
marginal value of the $i$th target of $Y$ at the prefix before its choice,
and let $z=\min_il_i$; omit the choice for a minimizing target. The proof
of~\eqref{eq:kna-omit}, with $A$ fixed, shows that the reduced anchor $A'$
satisfies
\[
  f(A'+Z)\gtrsim f(A+Y+Z)-z-f(A')+f(A),\qquad f(A')\gtrsim f(A)+(|Y|-1)z,
\]
since each of the $|Y|-1$ retained choices still gains at least $z-O(\zeta)$
after the omission. The set $A'$ is proper, so~\eqref{eq:kna-single} with
$\lambda=1+s$ gives $D(1+s)W\gtrsim f(A+Y+Z)+(1+s)f(A)-z+s(|Y|-1)z$.
At a deletion of an old position keep the entire trace; all choices are
stored, and each still gains at least $z-O(\zeta)$ by diminishing returns.
The proper test for the deletion together with the trace therefore earns
the extra amount $t|Y|z$ (also for the high witness). If $Y$ is a single
stored target, use the target itself; then nothing is missing and the
deletion test earns $(1+t)z$. Averaging over the draws, with
$z_w=\E z$ and deletion consistency, proves~\eqref{eq:kna-common}.

\emph{An extra deletion for case 21.} In case 21, far, with $|Y|\ge2$,
start from $w=\mathtt{ab}$ or $\mathtt{ba}$, all early, delete the higher
letter, and append another early low. Use the same trace; for this the
records of Section~\ref{sec:kna-trace} for the whole original set of marks
are used to depth at least ten, so the matches cover these contexts (a
target is used when it is kept; otherwise matches are also harmless with
each possible extra low at the deletion, which only increases $N'$). If
$z>0$, the total bare gain of the trace at the deletion is at least
$d_0z-O(\zeta)$. Choose the appended low after the trace among $N_0$ spare
usable positions following both original positions, harmless at the bare
deletion with the whole trace (Lemma~\ref{lem:kna-harm}); its addition
lowers the total gain by at most its own gain at the bare deletion, which
is $h(\mathtt{aa})-h(\mathtt a)$ up to error since the low label is unique.
Replay the trace with the appended low, skipping negative gains, which
only increases the total by diminishing returns; matching and harmlessness
still hold on these subcontexts, and all choices fit by the gap. Hence
\[
  B_t(\mathtt{aa},\varnothing)+t\bigl(d_0z_w-h(\mathtt{aa})+h(\mathtt a)
  \bigr)\lesssim0 .
\]
If $z=0$ trace directly at the new word. The choice of the extra position
does not affect the averages, by thinning.

\emph{Proof for $Y=\varnothing$.} A scaled summary uses~\eqref{eq:kna-slack}
and the archive of the scale with charge zero. In an ordinary summary $Z$
is stored, and $A$ leaves room at least $(1-\eta_0)r$. If $Z$ fits, the
charge is zero. Otherwise $r>0$. If some $i\in Z$ weighs at least $\eta_0
r$, remove it and let $z=[f(i\mid A)]_+$, which bounds the loss by
diminishing returns; at each deletion of an old position with $z>0$, add
$i$ to the anchor, which gains at least $z$ and leaves the completed set
unchanged, fits by~\eqref{eq:kna-fit}, and uses Lemma~\ref{lem:kna-held}
with this additional anchor element. If there is no such element, split
$Z$ into consecutive batches of weight at least $\eta_0r$, each lighter
than $2\eta_0r$; since $w(Z)>(1-\eta_0)r$ there are at least $1/\zeta$
complete batches, and by Lemma~\ref{lem:kna-harm} one of them can be
deleted from $A+Z$ at cost $O(\zeta)$, which gives charge zero up to error.
Averaging as before proves~\eqref{eq:kna-common}.

\paragraph{One unstored later target.} If $Y=\{y_0\}$ and $y_0$ is not
stored, put
\[
  \Gamma(x,y)=\E f(r_1+r_2\mid E+D(x,y)),
\]
which is nonnegative up to error by construction. The split function
$h(xy)+\Gamma(x,y)$ satisfies the shape inequalities, including domination
of increments by those of $h$, by the extra thinning and diminishing
returns. For every proper and every tested full word,
\begin{equation}\label{eq:kna-joint}
  B_t(x,y)+t\,\Gamma(x,y)/2\lesssim0 .
\end{equation}
Indeed the light match $r_0$ can be used as in a full test, which earns
$t$ times the positive part of the true marginal value of $y_0$ at
$E+D$; this is at least half the joint gain of $r_1,r_2$, since $r_1$
matches $y_0$ on $E+D$ and $r_2$ matches it on $E+D+r_1$. Let
$z=[f(y_0\mid A)]_+$ at the all-early word and $z_w=\E z$,
in~\eqref{eq:kna-common}. At every deletion $v$, also
\begin{equation}\label{eq:kna-second}
  B_t(v,\varnothing)+(2+t)z_w-\Gamma(v,\varnothing)\lesssim0 .
\end{equation}
To see this, let $A'$ be $A$ with the position deleted, $g'=f(y_0\mid A')$,
and $p'=f(y_0\mid A'+r_1)$. Use $r_1$ at $A'$, which is proper. Since $r_1$
is harmless at $A'+y_0+Z$, dropping $y_0$ costs at most $p'$, and the
anchor gains $g'$ by matching; so the extra term is at least $(1+t)g'-p'$
up to error. Moreover $g'\gtrsim z$ by diminishing returns, $g'\gtrsim0$,
and $g'+p'\simeq f(r_1+r_2\mid A')$ by the second match. The joint gain is
used even for words whose prices rule out buying both substitutes.

\subsubsection{Chains of substitutes}\label{sec:kna-chain}

This comparison is used for two to five targets with one unstored later
target $y_0$, with ordinary or terminal credit (the high case has its own
certificates); labels and prefix include the preliminary purchases. For
each split let $D=D(x,y)$, $R_i=\{r_1,\dots,r_i\}$ with $R_0=\varnothing$, and
\[
  \mathsf A_i(x,y)=\E f(E+D+R_i)-b,\qquad
  \mathsf G_i(x,y)=S+\E f(E+D+R_i+Z)-f(T),
\]
for $i\le13$ and $i\le12$ respectively. Then $\mathsf A_0\simeq h$,
$\mathsf A_1\simeq\E f(E+D+y_0)-b$, and $\mathsf A_2\simeq h+\Gamma$; the
$\mathsf G_i$ may be negative. Under the unstored-target charge,
$z_w\lesssim\mathsf A_1-h$ at every deletion of the charged word, by
diminishing returns and the nonnegative first match.

\emph{Shape.} Both arrays are nondecreasing and have nonpositive second
differences, up to $O(\zeta)$, for steps that insert an old position or
increase $i$, including two increments of $i$ and mixed steps; each
increment of $\mathsf G$ is at most the corresponding increment of
$\mathsf A$; and
\begin{equation}\label{eq:kna-chain}
  V(x,y)\lesssim\mathsf G_i(x,y)+\mathsf A_{i+1}(x,y)-\mathsf A_i(x,y)
  \qquad(0\le i\le12).
\end{equation}
The increments of $V$ in old positions are bounded by those of $\mathsf G_0$
and by those of $\mathsf A_1$. Indeed we couple by deleting old positions
or substitutes, since thinning gives agreement up to $O(\zeta)$ under
reindexing on each side; diminishing returns gives the second differences,
and adjoining $Z$ decreases increments; harmlessness of old positions in
the enlarged colors, and of substitutes at contexts with earlier choices,
gives the first differences. For~\eqref{eq:kna-chain}, adding $R_i$ at
$E+D+y_0+Z$ is harmless, and adding $y_0$ at $E+D+R_i+Z$ gains at most its
gain without $Z$, which matches that of $r_{i+1}$. For the increments of
$V$, drop $y_0$ or $Z$ and use the first match. No assumption on the sign
of the marginal value of $y_0$ with $Z$ is used.

\emph{Tests common to both price modes.} At every proper or full test
\[
  L_t(h)+V-S+t(\mathsf A_1-h)\lesssim0,
\]
by the $r_0$ test of~\eqref{eq:kna-joint} before weakening the first gain
to half the joint gain. At proper words we may instead use $r_1$ with $Z$,
which gives $L_t(\mathsf A_1)+\mathsf G_1-S\lesssim0$. At proper words, and
at every split of a word with exactly the prescribed counts,
$L_t(h)+\mathsf G_0-S\lesssim0$, since omitting $y_0$ gives a proper set.
All of these hold for every rate, by~\eqref{eq:kna-affine}.

\emph{The price cut.} Choose a spare late position after the $500$
positions of the premium argument and before all late tests, and let
$P^\circ$ be its largest low price. Every tested late low costs at most
$P^\circ$, which is at most the smallest low pivot price, with the premium
discount when needed; one more usable round provides this position. The
comparison of $w(y_0)$ with this entry belongs to the keys, since the entry
belongs to the unthinned lists. If $w(y_0)\ge P^\circ$ (mode \emph{X}), buy a
word entirely late with one extra low and the original number of higher
letters, charging the extra low to $y_0$; the other entries still pay the
premium, so $L_t(h)+\mathsf G_0-S\lesssim0$ for these words of length
$l+1$. Otherwise (mode \emph{L}) every earlier substitute costs at most
$P^\circ$. For $2\le i\le5$ and a word of length $s'$ with at most the
prescribed number of higher letters,
\begin{align}
  L_t(\mathsf A_i)+\mathsf G_i-S&\lesssim0&&(s'+i\le l),\label{eq:kna-shortchain}\\
  L_t(\mathsf A_i)+\mathsf G_{i-1}-S&\lesssim0&&(s'+i=l+1,\ x=\varnothing).
  \label{eq:kna-longchain}
\end{align}
For the first line take $D+R_i$ after $E$; one substitute is assigned to
$y_0$ by basic type and the others like late lows, which is proper since
$s'+i\le l$ and there are $l+1$ targets. For the second take
$D+R_{i-1}+p_{i-1}$: the light match $p_{i-1}$ is assigned to $y_0$ at no
price increase, each higher entry to its own pivot label, and the $p$ low
pivot targets are covered by the remaining entries, each of price at most
$P^\circ$, which also pays the premium. As for a full test, the total price
in modes X and L leaves room for $Z$ in an ordinary summary and for the
archive of the scale in a scaled one, and these tests use no more heavy
elements than targets covered. The last match has the same bare gain as
$r_i$ up to $O(\zeta)$, since both match $y_0$ on $E+D+R_{i-1}$, but at
$E+D+R_{i-1}+Z$ we only know that it is harmless; this gives exactly the
index $i-1$ of $\mathsf G$ in~\eqref{eq:kna-longchain}. The difference
matters, since the last match need not belong to the homogeneous sequence.

In case 54 the chain is used through $i=6$ (the last light match needed is
$p_5$). In 4E a higher subword assignable to the two higher targets is
used, with at most one letter $\mathtt c$. In both cases in mode L the
second chain test also allows one early low when exactly one higher target
is not used by the higher letters; that low is assigned to the spare higher
target by~\eqref{eq:kna-sep}, and the remaining late lows and substitutes
cover the low targets. At length $l$ with a weak assignment we use
$L_t(h)+\mathsf G_0-S\lesssim0$ at every split, by omission of $y_0$, and
hence $B_t\lesssim\mathsf A_1-h$ by~\eqref{eq:kna-chain}. In case 54L we keep
the individual low mean $A_{\mathtt a}$ although the higher draws are
without replacement; in the bound on $F$ we may replace $h+g(\mathtt a,x)$
by $A_{\mathtt a}$, charging the low target with the late positions
present.

\emph{The true block in the chain.} Let $\mathsf Z_i=\E f(E+D+J+R_i)-b$ for
$0\le i\le12$, so $\mathsf Z_0=F$. These satisfy the same first and second
difference bounds as $\mathsf G_i$, including domination of increments by
those of $\mathsf A_i$, with the same proof using $J$ in place of $Z$, and
\[
  S\lesssim\mathsf Z_i-\mathsf A_i+\mathsf G_i+\mathsf A_{i+1}-\mathsf A_i,
\]
since $E+D+J+R_i+Z+y_0$ has value at least $f(T)-O(\zeta)$ by harmlessness:
starting at $E+D+R_i+Z$, adding $J$ costs at most $\mathsf Z_i-\mathsf A_i$
on average, and then $y_0$ at most $\mathsf A_{i+1}-\mathsf A_i$ by
matching.

\subsubsection{Long words and the light completion}\label{sec:kna-longwords}

In cases 20L, 21L, 21X, 30L, and 30X we use Lemma~\ref{lem:kna-bonus}.
The same light comparator is needed for all words, so we first fix it. In
an ordinary summary the ground set $I$ consists of all stored elements of
weight below the threshold $\tau$ of Section~\ref{sec:kna-dispatch} (and
below $ad$) outside the heavy sets under discussion; it is feasible by the
choice of $\tau$ and contains $Z$. In a scaled summary $I$ is the union of
the archive of the scale. For this last block comparison with one
unstored later target we then replace $Z$ throughout by $(Z\cap I)+D_i$ for
a single list $D_i$ of that archive, harmless at the original prefix and
the full true comparator; by the bound on missing elements the comparator
loses $O(\zeta)$, and the new $Z$ fits within the archive budget, which
suffices for all proper and full choices here by the saving at the original
pivot. The replacement is made for the price types 20, 21, and 30 with one
unstored later target before deciding between L and X, which is known
from the homogeneous price colors before the value thinning, and before
choosing substitutes and thinning. Preliminary choices preserve the new
invariant by the same argument as before. If a direct purchase of the whole
original block is available, we use the original comparison instead.

With one unstored later target only direct comparisons are needed in this
calculation: in the ordinary and terminal cases every branch of $R$ is
dominated by $P$, since $L_{0.1}(h)\ge h+0.098(b+h)-\bar e$,
$L_{0.09}(h)\ge h+R_2(b+h)-\bar e$, $L_{0.09}(h)\ge h+R_3(b+h)-\bar e$ for
$b+h\le37\,\delta$, $L_{t_*}(h)\ge h+R_3(b+h)-\bar e$ for $b+h\ge9.25\,
\delta$, and the high branches are lines $L_t$; in the high case the witness
gives the weakened slope directly. So no transfer with the
modified light set is needed, and the completion of
Lemma~\ref{lem:kna-bonus} with the archive as ground set applies, since the
whole archive fits in each use. The preliminary trace and the positivity
arguments use only proper fits, which still hold.

Take $j$ late independent low draws, $26\le j\le250$, forming $D_j$, and let
$h_j=h(\mathtt a^j)$ and $V_j=V(\varnothing,\mathtt a^j)$. In the following
tests the anchor consists of $E$, a uniform $r'$-subset of these draws,
and fixed additional elements:
\begin{enumerate}
\item for the full single-match test with the term $t(\mathsf A_1-h)$, take
$r'=l$ and add $p_0$; put $k'=\mathsf A_1-h$ at the all-late word of length
$l$;
\item in~\eqref{eq:kna-longchain} with $1\le r'=l+1-i<l$, add $R_{i-1}+
p_{i-1}$; put $k'=\mathsf A_i-h$ at the all-late word of length $r'$;
\item in 30X, for the extra low test, take $r'=4$ and no additional
elements; put $k'=0$.
\end{enumerate}
All anchors leave room for the same comparator. In the notation of
Lemma~\ref{lem:kna-bonus}, $C$ consists of $E$ and the fixed additions,
and the bundles are the single draws. Then $\E\Psi(\varnothing)\gtrsim
b+h_j$ by harmlessness, and by~\eqref{eq:kna-phi}, dropping the additional
elements from the context of $y_0$ as needed,
\[
  \E\bigl(\Phi(Z)-\Phi(I)\bigr)\lesssim f(T)-S+V_j+k' :
\]
start at $E+D_j+Z+y_0$ and add the fixed elements, bounding their gain by
their gain at $E$ with just the sampled subset, which averages to $k'$ by
matching and deletion consistency. Write $t$ for the rate and $\theta$ for
the parameter in twentieths. The completion test before weakening has
coefficient one on $f(T)$, and the bonus subtracts at most this
coefficient, so $f(T)\ge1-b-\bar e$ may still be substituted. Hence we may
add $r'B_{r'}/(2+t)$ to the left side of each indicated inequality, where
$B_{r'}$ is the maximum of zero and the quantities
\begin{equation}\label{eq:kna-bonusvar}
  \frac1j\Bigl[(\theta-\theta^2)(b+h_j)-2\theta\Bigl(\bigl(1+\tfrac{117q}{41}
  \bigr)\delta-b-\bar e-S+V_j+k'\Bigr)\Bigr],
\end{equation}
and $(1+117q/41)\delta=1$. The option zero is the original comparison. No
candidate needs to know the maximizing parameters. In 30L and 30X the same
bonus, with no extra elements and $k'=0$, is added to the $\mathsf G_0$
tests at all-late words of positive length up to three, multiplied by the
length; the upper bound still uses $V_j$, by~\eqref{eq:kna-phi}.

In 21L and 21X, consider $w=\mathtt{ab}$ or $\mathtt{ba}$, entirely late,
and either the single-match test ($k'=\mathsf A_1-h$) or the $\mathsf G_0$
test ($k'=0$), with $r'=1$ and either of the following choices of bundles:
\begin{enumerate}
\item $j$ successive bundles spelling $w$ each, with $h_j=h(w^j)$ and
$V_j=V(\varnothing,w^j)$;
\item writing $w$ as a letter $\sigma$ and the other letter $o$, in either
order, fix the occurrence of $o$ before or after all $j$ copies of $\sigma$,
as in $w$, and sample one copy of $\sigma$; then $h_j=h(\sigma^j)$ and
$V_j=V(\varnothing,\sigma^j)+V(\varnothing,w)-V(\varnothing,\sigma)$.
\end{enumerate}
In the second choice the lower bound on the bare value drops the fixed
letter by harmlessness, and the upper bound on the completed value charges
the fixed letter in the presence of one copy of $\sigma$ and $E+y_0+Z$, by
diminishing returns, and then the match as before. Each test uses the best
of the resulting bonuses. The bundle unions have at most $240$ positions,
and the shape inequalities use up to $242$; concavity and increment bounds
along repeated bundles follow by deleting whole bundles. Finally, for words
$v,u$ drawn with replacement,
\[
  S-V(\varnothing,u)\lesssim h(vu)-h(u)+C(v),
\]
since $h(u)+S-V(\varnothing,u)\lesssim F(\varnothing,u)\lesssim F(v,u)\lesssim
h(vu)+C(v)$ by~\eqref{eq:kna-L}, \eqref{eq:kna-shape}, and~\eqref{eq:kna-U}.
For $v=w^{k''}$ in the first choice, $C(v)\lesssim h(w^{k''})-h(w^{k''-1})$,
by charging the two next draws at the contexts before their positions in
the last bundle; for $v=\sigma^{k''}$ use the two individual next gains,
the gain of the other letter being nonincreasing in $k''$. The analogous
one-letter bound is used for blocks with one label group.

\subsubsection{Two later targets}\label{sec:kna-product}

Suppose the old block consists of two or three lows and no higher label,
or of one low and one higher label, and $|Y|=2$. Besides the transfer and
omission tests we use the following comparison. Let $P^\circ$ be the total
pivot price before preliminary purchases, $E_0$ the prefix before them, and
\[
  B'=1-w(E_0)-P^\circ+21\chi ,
\]
so that $w(Y)\le B'$. An \emph{auxiliary} ordinary summary of length two
runs on the stream after the old marks with initial budget $B'$ (in place of
$1-w(E)$ in the first-boundary test); the saving of a scaled summary was
already obtained at the old block.

\emph{Implementation.} For every set of simultaneously live old marks, the
auxiliary table starts right after the last arrival in the set, for each
choice of $E_0$ and each sum of pivot prices from these marks (repetitions
allowed); it is kept while the marks survive and receives the subsequent
heavy stream until the end of the call, also after an enclosing snapshot.
We use the set containing $E_0$, both old lists, and their pivot. All
specified marks are added to the context of the keys and colors, with all
subsets, also when values of words are recorded; thus one table serves
every simulated old purchase simultaneously. For single purchases, for
each of its marks, the table keeps the lightest $N'$ subsequent elements
of every basic type and bins of marginal values on every subset of that
mark and the specified old marks, and such lists from the start without a
first purchase; in these root lists, and in each of their snapshots, the
subsequent lists of every live entry are kept from its arrival. These
records serve evaluation and create no old marks. Pool sizes are large
enough to avoid targets and to obtain harmlessness on all subsets of the
specified marks and targets, with or without $Z$, and, for the second
purchase, with the first choice, by Lemma~\ref{lem:kna-harm}, with bounds
depending on the number of old marks.

\emph{Successive matches.} The coverage argument for the pair gives two
possibilities. First, both targets may have successive matches paying at
most their total price: a marked first target is taken itself; a mark
splitting the pair allows a first match before it from the lightest list
through the preceding arrival (a snapshot is saved at each mark, and its
elements count as possible first purchases, with their own subsequent
lists); and a single match given by a failed price test precedes the pair
and costs no more than its target. In all cases the remaining target is
matched by its subsequent list, using the target if listed and harmlessness
otherwise; this works even if the first matched target is the second true
one, since the match then precedes both. In a list comparison with a
successful total-price triple test we likewise have successive matches,
one early and one late, and if the cheap test fails, the preliminary
purchase followed by a late low gives the same. In each such case, at the
old all-late purchase $D$, take the two matches, skipping negative gains;
matching also covers the context with an earlier choice omitted. The proof
for a skip in Lemma~\ref{lem:kna-trace} (now valid without a skip, since the
full purchase fits with the light elements) gives
\[
  L_t(h)+V-S\lesssim0\quad\text{for every rate }t, \tag{f}
\]
since the completed value loses at most the total chosen gain relative to
$f(E+D+Y+Z)$, which cancels at rate zero, and at positive rates the
remaining bonus is nonnegative. The price leaves room, since $w(E_0)+
P^\circ+w(Y)\le1-r$ in an ordinary summary, and by the old saving in a
scaled one. For 21 we take the all-late word in the order $\mathtt{ab}$; we
need (f) only in this order and for the tested words $\mathtt{aa}$, where it
follows by tracing both remaining targets using the far gap. In all mixed
products we likewise take the old all-late word in the order
$\mathtt{ab}$. This is the alternative \emph{f} of the certificates.

\emph{Lists for the pair.} Otherwise the two later targets give early and
late lists of their own, with either one interlacing group or two separated
labels passing the cheap test. We use the same selection and harmlessness
rules, first thinning the pair lists for all old contexts and then the old
lists, including the needed pair words among the colors. There is no
circular length requirement: the final pair lists need boundedly many
usable positions and gaps, independently of the original summary size, and
the tested words are short even though there are many old contexts. We
choose the old list requirements with these final lengths included, then
the bound on old marks, then the auxiliary table sizes. All value colors
include arbitrary subsets of targets, with or without $Z$, and are chosen
before any preliminary old positions, which can then be included in every
old context.

Let $\varsigma$ be an early pair word, with letters $\mathtt b,\mathtt c$ in
increasing price order (only $\mathtt b$ for one group), and let
$\sigma_1\sigma_2$ be the prescribed word ($\mathtt{bc}$ or $\mathtt{bb}$).
With $P_\varsigma$ the realized set and the old split suppressed, let
\[
  K(\varsigma)=\E f(E+D+P_\varsigma)-b,\quad
  \Upsilon(\varsigma)=S+\E f(E+D+P_\varsigma+Z)-f(T),\quad
  \mathsf R(\varsigma)=\E f(E+D+P_\varsigma+Y)-b .
\]
Here $K(\varnothing)=h$. If $\E f(E+D+Y)<b+h$ at the full all-late old word,
dropping $Y$ increases the mean completed value there, which gives (f) at
all rates. Otherwise $\mathsf R$ is nonnegative up to error everywhere: the
mean gain of $Y$ is then nonnegative also at $E$, and all insertions are
harmless. $K$ is nonnegative, and $\Upsilon$ is shifted by a common offset
in the certificates. All three satisfy the insertion and second difference
bounds jointly in old and pair positions, including mixed differences, and
the increments of $\Upsilon$ and $\mathsf R$ are dominated by those of $K$, by
the deletion coupling on the two independent samples. Moreover
\[
  V-\Upsilon(\varsigma)\lesssim\mathsf R(\varsigma)-K(\varsigma)\lesssim
  K(\varsigma\sigma_1)+K(\varsigma\sigma_2)-2K(\varsigma):
\]
for the first adjoin $P_\varsigma$ harmlessly at $E+D+Y+Z$ and drop $Z$ when
bounding the gain of $Y$; for the second use the two individual gains,
which match further early draws. For $|w|\le l$ with at most the prescribed
number of higher letters, $|\varsigma|\le2$ with at most one $\mathtt c$,
and $|w|+|\varsigma|<l+2$, the set is proper by assignment to the
corresponding targets (two early lower letters are allowed), so
\[
  L_t(K(\varsigma))+\Upsilon(\varsigma)-S\lesssim0 .
\]
Let also $\mathsf Z^*(\varsigma)=\E f(E+D+P_\varsigma+J+Y)-b$. It is
nonnegative up to error: otherwise $f(E+J+Y)<b$ up to error by
harmlessness, and dropping $J+Y$ from $T$ gives $f(E+Z)\gtrsim f(T)$ by
diminishing returns, which is impossible by margins. It satisfies the same
shape inequalities, with increments bounded by those of $\mathsf R$ and, in
old positions, of $F$, and
\[
  S-\Upsilon(\varsigma)\lesssim\mathsf Z^*(\varsigma)-K(\varsigma),\qquad
  \mathsf Z^*(\varsigma)-\mathsf R(\varsigma)\lesssim F-h,\qquad
  S-V\lesssim\mathsf Z^*(\varnothing)-\mathsf R(\varnothing).
\]
For the first add $J+Y$ to $E+D+P_\varsigma+Z$, reaching $f(T)-O(\zeta)$,
and drop $Z$ from the context; the second drops $P_\varsigma+Y$ from the
context of $J$; the third adds $J$ at $E+D+Y+Z$ and drops $Z$. The
increments of $V$ in old positions are bounded by those of $\mathsf R(
\varnothing)$ and $\Upsilon(\varnothing)$, by dropping $Z$ or $Y$.

Finally we apply the two-target comparisons with $Y$ as the block, at the
full all-late old purchase $D$, averaging over $D$ as well. The parameters
and fields, now primed, are
\[
  b'=b+h,\quad \bar e'=\bar e+S-V-h,\quad S'=K(\sigma_1)+K(\sigma_2)-2h,
  \quad h'(\varsigma)=K(\varsigma)-h,
\]
\[
  F'(\varsigma,\varnothing)=\mathsf R(\varsigma)-h,\qquad
  V'(\varsigma,\varnothing)=\Upsilon(\varsigma)-V+S' .
\]
Indeed the mean of $f(E+D+Y+Z)$ is $f(T)+V-S\gtrsim1-b'-\bar e'$. We use
only the shape, charging, direct proper and full tests, and the common
omission with empty suffix. No credit invariant is needed for the primed
quantities: the tests are affine before averaging, and the last lower
bound is used only after averaging. The primed single-target means are
nonnegative above $b'$ up to error, by matching harmless early draws, and
$F'$ has this sign by the check at the empty word. For the early omission
test, the pair pivot sum $P'$ is at most $w(Y)$, and its early purchase
costs at most $P'+\eta_0(B'-P')$ by the telescoping argument; the actual
room before this purchase is at least $B'-21\chi$ by the old purchase
price. So in an ordinary summary at least $(1-\eta_0)r$ remains, and in a
scaled summary the old saving gives $B'-P'\ge K_*D_0$; this is the required
slack in both versions. The two list alternatives give the certificate
alternatives \emph{q} and \emph{p}, for one and two groups.

\subsubsection{Four later targets after two lows}\label{sec:kna-six}

We now describe the special rule \emph{W}, used when a list comparison has
been reduced to two low labels and $|Y|=4$; this is the case of six
targets in total. Ordinary credit applies (high credit has its own
certificates). If a purchase is a transfer, the claim holds; we show that
otherwise the four later targets give a contradiction. All arguments
concern actual stored candidates, also when the old interval was read at a
snapshot.

\paragraph{One continuation for all old purchases.} With $B'$ and the start
times of Section~\ref{sec:kna-product}, computed from the old marks before
thinning and preliminary purchases, the algorithm runs an ordinary
summary of length four with its attachments on the entire later heavy
stream, with $B'$ as its initial allowance in place of $1-w(E)$; the prices
of purchases within the four targets are subtracted as they occur, and the
old prefix is a parameter with no debit beyond the one made in $B'$. All
subsets of the old specified marks are included in every key of marginal
values and every value color of this summary, also at descendants, and the
membership of targets in keys uses their marginal values on all these
subsets. Hence every structural cut of this summary is valid
simultaneously for all old purchases. The new marks are included, with
the old ones, in the records and the completions, and the records for new
comparisons include the old contexts. The two-target construction of
Section~\ref{sec:kna-product} may be attached inside this summary, with
starting allowance the remaining allowance less the new pivot total; there
is no recursion back to four targets, since fewer remain.

Since $w(Y)\le B'$, an old purchase within the pivot total leaves room at
least $B'-21\chi$, and $B'-w(Y)\ge r$ in an ordinary summary, while
$B'-w(Y)\ge K_*D_0$ in a scaled one by the old saving. Every settled
purchase inside the continuation costs at most the corresponding true
total, so all proper fits, and all full tests with $Z$ or with the archive
of the scale, apply. In an early omission with no later targets, if the
remaining allowance minus the current pivot total is $s_0$, at least
$(1-\eta_0)s_0-21\chi$ remains, which suffices by the same estimates, also
inside the attached two-target calculation. A modified light set needed in
a later terminal comparison uses the original scale and archive. A
transfer through all four targets is impossible, by the final completion
and margins.

The common continuation is used only for old comparisons that leave
exactly four targets, so its mark counts never enter its own input bounds.
For a fixed tuple, the elements of the old lists, the pivot, and $E_0$ all
precede $Y$, even when the old interval ended at a snapshot, so the
appropriate continuation was started in time. Continuations are run for
bounded sets of live marks and kept through their lifetimes, also after
snapshots; they create no primary marks of the old system. Sizes are fixed
in order: the numbers of finally used positions and gaps in each product
are fixed independently of the ancestor table sizes; we choose enough old
positions for thinning with these fixed, then the old mark bound, and then
the continuation sizes, so that the new positions can be thinned first
with every old subset fixed. This is the product selection of
Section~\ref{sec:kna-product}, also with the thirteen substitutes when
needed. As in the other summaries, the first thinning (movement across the
pivot) uses neither later targets nor $Z$ in its colors and the second
(movement within a side) does; in products the second thinning is done on
the new positions before the old ones and before taking preliminary old
entries.

\paragraph{The first purchase.} Follow the coverage argument for the four
later targets up to their first purchase, descending through cuts of
earlier parts before making choices, and decide from the tables which rule
applies, including the price preparation. In particular the type of a first
list, and whether a later single target is stored in this system, do not
depend on the old purchase. The first purchase is either
\begin{itemize}
\item a single matching step, possibly the first of several, including a
preliminary step or a direct total-price match; or
\item a list purchase on a first block of two, three, or four targets with
no preliminary steps.
\end{itemize}
Except for a list purchase on a first pair, or on a first triple of type 30
followed by an unstored target, we use the certificate \texttt{20W146}. It
shows that some old purchase is a transfer to the bound $C_4^+$, by
including its extra branch $0.098(b+h)+0.043\delta$. A following single
step then uses~\eqref{eq:kna-positive}, and since $0.098b+0.043\delta\le
R_3(b)$ for $b\le q\delta$ it restores the ordinary credit at once. For a
first list, the certificates of mode C at lengths four and three, and of
mode B at length three, include the special credit, by domination or
explicitly. If high credit applies, it is used directly. In every case,
after that purchase the ordinary induction applies and gives the
contradiction above; the induction is on the number of remaining targets,
and the results for at most four targets inside this construction never
use rule W.

\paragraph{A first pair.} Let $J'$ be the first pair and $Y'$ the last two
targets of $Y$. Apply the product of Section~\ref{sec:kna-product} to the
old block and $J'$, with $Y'+Z$ in place of $Z$ in the fields; thus
$\mathsf R$ uses $J'$ and $\mathsf Z^*$ uses $J+J'$. The sign proof for
$\mathsf Z^*$ now traces $Y'$ at $E$ after dropping $J+J'$, a proper test,
and every product purchase covering fewer than four targets traces $Y'$ on
the resulting prefix; the proper inequalities are unchanged, by the proof
of~\eqref{eq:kna-proper}. The first pair has both lists, since singles and
direct sequences were treated above. If $\mathsf R(\varnothing)<h$ on the old
all-late word, drop $J'$ there and trace $Y'$, which gives (f) at all rates;
this suffices by the certificate \texttt{f20D45}, since $L_{0.09}$ dominates
$h+R_2(b+h)-\bar e$ and $P$ dominates the ordinary line, and its common
omission with $d_0=2$ is allowed. Otherwise we use the primed fields, with
the same sign checks, and mode D for the primed pair; the common omission
traces the last two targets, and so do proper purchases. For a full primed
purchase we use the transfer lines to two remaining targets. To justify this
without a primed credit invariant, consider the realized combined old and
new purchase. Its gain over $E$ is at least $\eps-O(\zeta)$, by the old
first entry and harmless additions. If its completed value is at least
$1-b''-C_2(b'')$ up to error, where $b''$ is its bare value, the
continuation for the last two targets gives a contradiction (the first block
of two was reached by a cut, so the continuations of its purchases are
among the attachments). Otherwise averaging the failure for each affine
branch gives exactly the primed transfer rows, since $\bar e'=\bar e+S-V-
h$; these rows need no comparison of $b'$ with $q\delta$. This gives the
certificates \texttt{q20W36} and \texttt{p20W46}.

\paragraph{A first triple of type 30 and an unstored target.} Let $J'$ be
the triple and $y_0$ the last target. We use the chain for an unstored
target with the new lists and all specified old marks, with the original
$Z$ and no long-word bonus. Let $P_{u'}$ be $u'$ independent early draws on
the new list, $R_{j''}$ the first $j''$ substitutes for $y_0$, $D$ the old
word (split suppressed), and $v^\circ=V(x,y)$. Put
\begin{align*}
  K_{u'j''}&=\E f(E+D+P_{u'}+R_{j''})-b,&
  \Upsilon_{u'j''}&=S+\E f(E+D+P_{u'}+R_{j''}+Z)-f(T),\\
  \mathsf R^*_{u'j''}&=\E f(E+D+P_{u'}+R_{j''}+J')-b,&
  V^*_{u'}&=S+\E f(E+D+P_{u'}+y_0+Z)-f(T).
\end{align*}
Here $K_{00}\simeq h$. If $\mathsf R^*_{00}<h$ at the old all-late purchase,
drop $J'$ by diminishing returns and use the light match for $y_0$ if its
true gain is positive; this gives (f) at every rate and the same
contradiction as for a first pair. Otherwise $\mathsf R^*$ is nonnegative
up to error. All four fields satisfy the joint deletion inequalities in
old positions, new positions, and substitutes; the insertions of $\Upsilon$
and $\mathsf R^*$ are bounded by those of $K$, and those of $V^*$ by those
of $K_{u'1}$, by the first match. These follow by deletion coupling, using
independent uniform labels for the early count and homogeneity of the chain
for the substitute count. Moreover
\begin{align*}
  v^\circ&\lesssim\Upsilon_{u'j''}+\mathsf R^*_{u'j''}-K_{u'j''}+
  K_{u',j''+1}-K_{u'j''},\\
  V^*_{u'}&\lesssim\Upsilon_{u'j''}+K_{u',j''+1}-K_{u'j''},\\
  v^\circ-V^*_{u'}&\lesssim\mathsf R^*_{u'0}-K_{u'0}\lesssim3(K_{u'+1,0}-
  K_{u'0}).
\end{align*}
For the first, add $P_{u'}+R_{j''}$ harmlessly and charge the absent triple
and last target separately at the bare context, using the next match for
the last target; the second adds only the substitutes and charges the last
target; the third adds $P_{u'}$ and charges the triple, whose three
individual gains match further early draws before any substitute is
present. When $|D|\le2$, $u'\le3$, $j''\le1$, and $|D|+u'+j''<6$, the proper
assignment gives $L_t(K_{u'j''})+\Upsilon_{u'j''}-S\lesssim0$ directly.
Finally, at the old all-late purchase apply the primed comparisons for the
triple with one unstored target (mode B), with
\[
  b'=b+h,\quad \bar e'=\bar e+S-v^\circ-h,\quad S'=3(K_{10}-h),\quad
  h'(\mathtt a^{u'})=K_{u'0}-h,
\]
and, at the early new split, primed $F$, $V$, and $\Gamma$ equal to
$\mathsf R^*_{u'0}-h$, $V^*_{u'}-v^\circ+S'$, and $K_{u'2}-K_{u'0}$; other
splits use the same primed definitions on their own draws. These are the
earlier direct comparisons averaged over old purchases, justified as for
the primed two-target calculation; full tests use the light match, and
common omission omits one of the last four targets, with the original
saving available. No transfer and no lower bound on a primed singleton is
needed. This is the certificate \texttt{w20W30}, which completes rule W.

\subsubsection{Conclusion of the list comparison}\label{sec:kna-conclusion}

Every case of the list comparison is described by a code: the number $l$
of targets, the price pattern, the mode determined by the later targets,
and the flags for close cases and the alternatives above.
Appendix~\ref{app:kna-check} lists the codes, explains why they cover all
cases, and describes the exact verification. For each code with ordinary
or terminal credit, a positive integer combination of the inequalities
derived above (each of the form ``a linear form in the averaged values is
at most $O(\zeta)$'') yields a positive multiple of $\delta$ on the left
side, up to terms that are bounded since all values are bounded; this is
impossible for small $\zeta$. For each code with high credit, the
combination yields $h(\mathtt a)\lesssim0$, which
contradicts~\eqref{eq:kna-positive}. Thus some purchase is a transfer,
which proves Claim~\ref{cl:kna-list} and hence
Proposition~\ref{prop:kna-summary}.

\subsection{Calls, scales, and the recursion}\label{sec:kna-dispatch}

\paragraph{Elements stored entirely.} Let $\tau=1/(2n)$. Every element of
weight below $\tau$ is stored to the end; together they weigh less than
$1/2$, so they form a feasible set and there are at most $k$ of them. Stream
order is preserved, also on these elements. (The empty stream needs only
the empty candidate.)

\paragraph{Summaries in a call.} In every call, for every heavy threshold
$a$, the algorithm runs ordinary summaries of lengths one through ten with
empty prefix, for every total number of targets from the length to ten, and
scaled summaries at every \emph{grid point}
\[
  D_0=(a^2+\rho)d(1+\xi)^{-i},\qquad i=0,1,\dots,\qquad (1+\xi)D_0\ge\tau,
\]
where $\xi=\rho/1000$; there are $O_\zeta(\log(2n))$ grid points. All grid
points, including their archives (Section~\ref{sec:kna-light}), are
activated before the first element of the call. Each summary, with its
attachments, has its own continuation tree and records, so the mark bound
$M$ used for one later target does not depend on $n$. For
Lemma~\ref{lem:kna-held} the algorithm tries every indicated anchor among
the stored heavy elements, including matches from the records, with all
elements of the call below $\tau$ outside the anchor as $R_0$, and also
with one such light element added to the anchor, as needed in the
omission tests.

\paragraph{The designated call.} By Sections~\ref{sec:kna-core}
and~\ref{sec:kna-tight} and Lemma~\ref{lem:kna-ten}, we may
assume~\eqref{eq:kna-tight} with $m\le10$. If $r<\tau$, then $Z$ is stored.
Apply Proposition~\ref{prop:kna-summary}, in the ordinary version, to the
whole tuple $H$, read at the end of the stream, with $E=\varnothing$. The
resulting purchase $U$ leaves room for $Z$, so Lemma~\ref{lem:kna-held}
gives, for all rates,
\[
  D(1+t)W\gtrsim f(U+Z)+(1+t)f(U)\gtrsim1-e'+t\,f(U),
\]
a contradiction by margins with no remaining target. Otherwise let $D_0$
be the largest grid point with $D_0\le r$, so $D_0\le r\le(1+\xi)D_0$, and
apply the scaled proposition to the whole tuple. If it gives a saving, the
purchase $U$ leaves room at least $K_*D_0-21\chi\ge K_*D_0/4$, and the
archive of the scale gives the same contradiction, since $Z$ arrived after
the activation. Otherwise surviving marks witness the narrow bin of every
target in time. We then discard the purchase and keep $Q=H+Z$.

\paragraph{Changing the free budget.} The algorithm runs a child call with
free budget $d'=(1-23\xi)D_0\ge D_0/2$, whose reserved classes are the
distinct narrow bins of $H$ with the numbers of targets in them as counts;
they replace all earlier reservations. Each class has lower endpoint at
least $ad-\xi D_0\ge10d'$ and length at most $\xi D_0\le\rho d'$, and the
endpoint conditions hold, since $w(H)=1-r\le1-D_0$ gives
\[
  w(H)+21\xi D_0\le1-d',\qquad w(H)-21\xi D_0\ge1-(1+22\xi)D_0\ge
  1-(1+\rho)d' .
\]
The free elements of the child are all arrivals of weight at most
$(1+\xi)D_0\le2d'$ from the activation of the grid point on, subject to the
usual filters; they include $Z$. The child receives the reserved classes
from their authorization times, described next. It then contains $H+Z$
with all the prescribed counts, and its own tight case requires
$m>m_0=|H|$.

\paragraph{Authorization.} At each grid point, for each scaled system, the
algorithm guesses every ordered list of positive counts with sum larger
than $m_0$ and at most ten. For each list it starts a simulation of a child
call, initially fed only free elements, with the corresponding number of
labeled reserved classes. The simulation can process the stream before the
intervals of the classes are known: the residual procedure uses only the
counts, basic types use class labels for reserved elements, and all other
operations use $d'$, the given parameters, and the elements seen. Guesses
whose endpoint conditions cannot yet be checked are allowed, and the
feasibility of their candidates is checked. Whenever a summary with this
scale and empty prefix (including its attachments) makes a new mark, every
existing shorter history of authorizations is extended by a copy that
authorizes the next class at the narrow bin of this mark, if this bin is
new and contained in $[10d',1]$; the unextended history is kept. The copy is
made from the state just before the current arrival, which is then fed by
the extended rule, so the authorizing element itself can be a target. A
history receives every later element of an authorized bin and every later
free element, under the filters, and never an element twice. It is kept,
with its descendants, while all its authorizing marks live (a marked element
may be kept until its last record is released, and a mark cannot be created
at a past arrival). For the designated tuple use, for every narrow bin of
$H$, a surviving mark no later than the first target in the bin, and order
the guess by these marks, which have distinct arrival times; the
corresponding simulation survives and contains all of $H$. The number of
simultaneous histories at one grid point is bounded, since they use
sequences of at most ten live marked elements and bounded counts, and all
copies are made from live states.

\paragraph{Depth.} The total count of reserved targets increases strictly
from a call to its designated child, and it is at most ten, so after at
most ten levels the tight case is impossible. All comparisons along this
descent use the same $Q$, and every other outcome gives a contradiction.
This proves that~\eqref{eq:kna-hyp} fails for the designated guess.

\subsection{The guess of the optimum and resources}\label{sec:kna-resources}

\paragraph{A constant-factor estimate.} In this paragraph we use original
values. We maintain a deterministic estimate $M_i$ of the optimum $\OPT_i$
of the first $i$ arrivals with
\begin{equation}\label{eq:kna-estimate}
  M_i\le\OPT_i\le60M_i .
\end{equation}
Start with $M_0=f(\varnothing)$. While the estimate is zero, wait for the
first positive feasible singleton and set the estimate to its value. When
the estimate $M$ is positive, a \emph{phase} starts with two empty lists.
Every arriving element of weight at most $1/2$ is appended to the first list
on which its marginal value is at least $4M$ times its weight, if any. At
every arrival the algorithm compares with $2M$ the value of the feasible
singleton, the values of both lists, and the values of deterministic double
greedy on both lists (below). If one of them reaches $2M$, the largest
becomes the new estimate, the lists are discarded, and a new phase starts.
A list always fits: when its weight would exceed $1/2$, its value exceeds
$2M$ by telescoping, and the phase ends at once; so it weighs at most $1$.
Hence $M_i$ is nondecreasing and at most $\OPT_i$.

Deterministic double greedy is the procedure of Lemma~\ref{lem:kna-dg} with
$A=\varnothing$ that always makes the move with the larger raw gain. This gain
is nonnegative (the two raw gains sum to a nonnegative number) and bounds
the loss of the tracked set by the same two bounds, so telescoping gives a
value at least one third of the best subset of the list. Consequently,
during a phase and before its terminating arrival, every subset of a list
has value less than $6M$. Consider a feasible set $O'$ of elements of the
phase, before its terminating arrival. Its parts in the two lists have
value at most $6M$ each, its at most one element of weight above $1/2$ has
value at most $2M$, and its remaining part $R'$ was rejected by both lists
$A_1,A_2$, so $f(R'+A_l)\le f(A_l)+4M\le6M$ by diminishing returns; since
the lists are disjoint, $f(R')\le f(R'+A_1)+f(R'+A_2)\le12M$. By
subadditivity $f(O')\le26M$, also through the current arrival of an
unfinished phase. The terminating arrival of a phase is charged as a
singleton to the next phase, at most the next estimate, and likewise the
first positive singleton. A prefix with zero estimate has optimum zero, by
subadditivity. Positive estimates at least double from phase to phase, so
summing over phases gives~\eqref{eq:kna-estimate}. The lists and the
computations use $O(k+1)$ words.

\paragraph{Boundedly many live guesses.} Let $\Lambda=200/\zeta$. An
\emph{epoch} starts at the first positive estimate, possibly at time zero,
and again whenever $M_i>\Lambda M_{i-1}$; old runs are then released. Within
an epoch the guesses are the initial estimate of the epoch times the
nonnegative powers of $1+\zeta$, and the algorithm maintains a run of all
the procedures above for every guess currently in $[M_i,\Lambda M_i]$,
starting and retiring runs before the arrival is processed. The endpoints
are nondecreasing, so a guess is active during an interval of arrivals,
and boundedly many guesses are active at a time. In the final epoch let
$G$ be the first guess with $G\ge\OPT$; then $G\le(1+\zeta)\OPT$, and $G$ is
active at the end since $\OPT\le60M_n$. If its run starts at arrival $i>1$,
then $M_{i-1}<G/\Lambda$ by the activation or the epoch rule, so the
elements of an optimal set that arrived before $i$ form a feasible set of
value at most $60M_{i-1}<\zeta\OPT$, and by subadditivity the remaining
elements form a comparator $Q$ in the suffix of the run with $f(Q)\ge
(1-\zeta)\OPT$. This is the designated guess. If $\OPT=0$ the empty
candidate suffices.

\paragraph{Work and randomness.} Every active grid point is at least
$1/(2n(1+\xi))$, so narrow bins can be identified by scanning $O_\zeta(n)$
boundaries without storing a table; all other bins lie in bounded ranges at
the local scale or are labeled by reserved class. All finite selection
bounds are computable in advance for fixed $\zeta$. Each simulation starts
polynomially many direct children over $n$ arrivals, including copies that
are later discarded, since the number of live states is polynomial, and
copying takes polynomial work; the depth is constant. Each local stream
consists of distinct elements in input order. The guesses, marks,
authorizations, and copies are deterministic; copies inherit the earlier
random decisions of residual procedures and use fresh randomness afterwards,
so every comparison on a designated stream has the stated marginal
guarantee. The choices of heavy representatives in the proof are
deterministic functions of the stream and the stored data and never use
the randomness of the residual procedures, so no completion bound is
conditioned on its own outcome. Queries involve only stored elements and
the current arrival, and a running best feasible candidate suffices.

\paragraph{Space.} A call has $O_\zeta(\log(2n))$ simultaneous child
simulations, including partially authorized copies, and uses
$O_\zeta((k+1)\log(2n))$ words of its own: the residual procedures and the
archives use $O_\zeta(k+1)$ words per grid point, the summaries, trees, and
records $O_\zeta(1)$ per grid point, and the elements below $\tau$ at most
$k$. These bounds hold also for wrong guesses, since lists check fit and
the residual procedure uses bounded counts and the mass bound of its small
part, independently of unknown endpoints. Summing over at most ten levels
gives $O_\eps((k+1)\log^{11}(2n))$ words, and the postprocessing of stored
sets reuses linear workspace sequentially.

\paragraph{Proof of Theorem~\ref{thm:kna-main}.} The errors hidden in
$O(\zeta)$ are uniform: each comparison uses at most $L+100$ targets and
choices in a trace, words of bounded length, the fixed coefficients of the
finite combinations, and at most ten levels of descent; thinning costs the
width of a bin per evaluation; no loss is summed over histories, scales,
renewals, or arrivals; and the errors of the residual procedures and
archives are $O(\zeta)$ independently of the local scale. Choosing $\zeta$
small enough depending on $\eps$, the analysis of the designated guess
contradicts~\eqref{eq:kna-hyp}, so $\E[f(S)]>(c-\eps)\OPT$. Every candidate
is feasible on every outcome, and the resource bounds were proved above.
\qed

\section{Hardness for nonnegative objectives under a knapsack}\label{sec:knm-hard}

This section proves Theorem~\ref{thm:knap-nm}(b), together with the
statements about memory and precision in the remark that follows
Theorem~\ref{thm:knap-nm}. The model is that of
Section~\ref{sec:knap-nm}: the objective is nonnegative submodular, a set
is feasible if its total weight is at most a capacity $B$ known in
advance, $k$ is the largest number of elements in a feasible set, and the
algorithm queries $f$ on sets of held elements, the elements it stores
together with the arriving one. Our hardness results allow more than
this. The algorithm may query arbitrary sets of held elements, including
infeasible ones, it may know the construction below and all its
parameters, its computation is unbounded, and we bound only the number
of elements it stores, not the numbers. Section~\ref{sec:knh-proofs}
also treats a model in which all memory is counted in bits.

Section~\ref{sec:knh-overview} explains the construction.
Section~\ref{sec:knh-stream} defines the streams and analyzes their
prices, Section~\ref{sec:knh-counts} constructs the values of sets of
heavy elements from a finite table, and Section~\ref{sec:knh-objective}
attaches a hidden cut to them. Section~\ref{sec:knh-coupling} compares
the run of an algorithm with a run on an instance that hides nothing,
and Section~\ref{sec:knh-proofs} draws the conclusions:
Proposition~\ref{prop:knh-quant} is a quantitative form of the hardness,
from which Theorem~\ref{thm:knap-nm}(b) and the statements of the remark
follow.

\subsection{Overview}\label{sec:knh-overview}

\paragraph{Two values of a heavy set.} Unit weights make a knapsack
constraint a cardinality constraint, so the hardness $4/9$ of
Theorem~\ref{thm:nm-card}(b) applies. Its proof, like that of
Theorem~\ref{thm:nm-transfer}, attaches the hidden cut of
Section~\ref{sec:nm-gadget} to a monotone hard instance. Write $h$ for
the monotone function in~\eqref{eq:nm-gadget}. A set $S$ of old elements
is then worth $h(S)$ alone and, up to the smoothing, $h(S)+\beta/2$
together with one whole side of the cut. Write $g(S)$ for the second
value. A set that takes the same fraction $u$ of both sides of the cut
is worth
\begin{equation}\label{eq:knh-quad}
  (1-u)^2h(S)+2u(1-u)g(S),
\end{equation}
and in~\eqref{eq:nm-gadget} the difference $g-h$ is the constant
$\beta/2$. Our construction lets $g-h$ depend on $S$. An algorithm that
cannot locate the cut takes about the same fraction of both sides, and
it can choose $u$ after seeing $h(S)$ and $g(S)$; its best value is
\[
  \Lambda(h,g)=\max_{0\le u\le1}\bigl((1-u)^2h+2u(1-u)g\bigr),
\]
while the optimum, a set $O$ with $g(O)=1$ together with one whole side
of the cut, is worth about $1$. At $u=1/3$ the
expression~\eqref{eq:knh-quad} equals $4(h+g)/9$, so an algorithm that
can afford a set with $h+g\ge1$ obtains $4/9$. The construction must
keep $\Lambda$ below $4/9$ on every set the algorithm can afford, and
the combined objective must be submodular on all sets; for the latter it
suffices that $h$, $g$, and $h-g$ be nondecreasing, that $h$ and $g$ be
submodular, and that $0\le h\le2g$ (Lemma~\ref{lem:knh-submod}).

\paragraph{The heavy elements.} The stream consists of \emph{heavy}
elements, followed by $2q$ \emph{light} elements of negligible weight
that carry the hidden cut. The heavy elements form $r$ \emph{blocks},
followed by $r$ \emph{selectors}. The elements of block $j$ all have the
same weight, slightly above a quarter of the capacity, and the weight
decreases with $j$. A uniformly random block $I$ contains three
uniformly random \emph{special} elements, and the selectors all have the
weight that makes the three specials and one selector fill the knapsack
exactly. So the weight of the selectors reveals $I$, but only after the
block has passed. Since the weights decrease, a set of four heavy elements
that contains an element of an earlier block does not fit. One uniformly
random selector $\sigma$ is \emph{marked}, and the optimum takes the
three specials, $\sigma$, and one side of the cut.

The values of heavy sets depend only on the numbers of elements of each
kind. Through the end of block $I$, the value of a set that contains
only one special does not depend on which of its elements are special,
so an algorithm can locate the specials only by querying two of them
together. With few stored elements it rarely does, and it has rarely
kept a special by the end of the block, or any element of block $I$ by
the time the selectors reveal $I$. Similarly, the marked selector differs
from the others only in $g$, so it is hidden until the light elements
arrive. Lights are hidden by the smoothing of
Section~\ref{sec:nm-gadget}. In the end, the algorithm can afford only
sets that avoid block $I$ and $\sigma$, and among those only sets with at
most three block elements and at most four heavy elements, and with at
most three heavy elements if one of them comes from a block before $I$
(Lemma~\ref{lem:knh-prices}).

\paragraph{The counts and the certificate.} We choose $h$ and $g$ as
functions of five counts, by solving a linear program on a finite part
of the grid of counts and extending the solution by a geometric tail.
The value of the hardness is the largest value of $\Lambda$ on an
affordable set of counts; it is
\[
  C=\frac{2164535927048808860634299856200}{5014125642387351645902217727151}
  =0.4316876\ldots<0.431688,
\]
attained by three block elements after block $I$ together with an
unmarked selector, where $h\approx0.3458$ and $g\approx0.6242$. The
table has $15{,}225$ rows. An exact verifier checks every condition on
the finite part (Appendix~\ref{app:knh-check}), and the tail is checked
by hand.

\paragraph{Prior work.} Hiding a hard element in a block of the stream,
to be identified by a later part of the stream, is the idea behind the
hard instances of Feldman, Norouzi-Fard, Svensson, and
Zenklusen~\cite{FNSZ20}. The hidden cut and its smoothing go back to
Feige, Mirrokni, and Vondr\'ak~\cite{FMV11} and Vondr\'ak~\cite{Von13}.
The new ingredients are the prices, which reveal the hidden block only
after it has passed and make the earlier blocks unaffordable, and the
pair of functions $h,g$ whose difference varies with the set.

\subsection{The streams}\label{sec:knh-stream}

The construction has integer parameters $q\ge1$, $r\ge q$, and
$n\ge r^2+r+2q$. Let $K=2^{4r+8}$ and $B=4K^2$; note that $2q\le K$.

\begin{definition}[Streams]\label{def:knh-stream}
The stream has $n$ elements, which arrive in the following order.
\begin{enumerate}[label=(\arabic*)]
  \item \emph{Block elements}, in $r$ consecutive \emph{blocks}. Blocks
  $1,\dots,r-1$ have $r$ elements each, and block $r$ has the remaining
  $n-r^2-2q\ge r$ elements. Every element of block $j$ has \emph{price}
  $\pi_j=1/4+\epsilon_j$, where $\epsilon_j=2^{-4j-8}$.
  \item $r$ \emph{selectors}.
  \item A set $Z$ of $2q$ \emph{light} elements.
\end{enumerate}
The hidden choices are a uniformly random block $I\in\{1,\dots,r\}$, a
uniformly random set $T$ of three elements of block $I$, the
\emph{specials}, a uniformly random selector $\sigma$, the \emph{marked}
selector, and a uniformly random set $D_1\subseteq Z$ of $q$ elements;
we write $D_2=Z\setminus D_1$. These choices are independent, except that
$T$ depends on $I$. Every selector has price $1-3\pi_I=1/4-3\epsilon_I$.
Block elements and selectors are \emph{heavy}. The weight of a heavy
element is $(B-K)$ times its price, and the weight of a light element is
$1$. The capacity is $B$.
\end{definition}

All prices are multiples of $1/K$, so all weights are positive integers,
at most $B$, and there are at most $r+2$ distinct weights. The
\emph{price} of a set is the sum of the prices of its heavy elements.

\begin{lemma}\label{lem:knh-prices}
For every choice of $I$, $T$, and $\sigma$:
\begin{enumerate}[label=(\alph*)]
  \item A set is feasible if and only if its price is at most $1$.
  \item A feasible set has at most four heavy elements, at most three of
  which are block elements, and $k=2q+4$.
  \item The set $T\cup\{\sigma\}\cup D_1$ is feasible.
  \item Let $S$ be a feasible set that contains no element of block $I$
  and not $\sigma$, and let $a$, $b$, and $c$ be the numbers of its
  elements in blocks $1,\dots,I-1$, in blocks $I+1,\dots,r$, and among
  the selectors. Then $(a,b,c)$ belongs to
  \[
    \mathcal L=\bigl\{(a,b,c)\in\N^3:\ a+b\le3,\ a+b+c\le4,\ \text{and }
    a+b+c\le3\text{ if }a\ge1\bigr\}.
  \]
\end{enumerate}
\end{lemma}

\begin{proof}
(a) If the price of $S$ is at most $1$, its heavy elements weigh at most
$B-K$ and its light elements at most $2q\le K$. Otherwise its price is at
least $1+1/K$, so its heavy elements weigh at least
$(B-K)(1+1/K)=B+3K-1>B$.

(b) Every heavy price exceeds $1/4-3/4096>1/5$, so five heavy elements
cost more than $1$, and four block elements cost more than $1$. Four
selectors cost $1-12\epsilon_I<1$, and together with all light elements
they form a feasible set of $2q+4$ elements.

(c) The price of $T\cup\{\sigma\}$ is $3\pi_I+1-3\pi_I=1$.

(d) By~(b), $a+b\le3$ and $a+b+c\le4$. If $a\ge1$ and $a+b+c=4$, then
$1\le c\le3$, and $S$ contains an element of a block $j<I$, for which
$\epsilon_j\ge16\epsilon_I$. The price of $S$ is then at least
$1+\epsilon_j-3c\epsilon_I\ge1+16\epsilon_I-9\epsilon_I>1$, so $S$ is not
feasible.
\end{proof}

Thus the specials and $\sigma$ fill the knapsack exactly, and once block
$I$ is gone, the affordable sets are those of $\mathcal L$: at most three
block elements and at most four heavy elements, with at most three heavy
elements if one of them precedes block $I$. The element counts $k$ and
$n$ and the capacity do not depend on the hidden choices.

\subsection{Count functions}\label{sec:knh-counts}

For a set $S$ of heavy elements, its \emph{count vector}
$\kappa(S)=(a,b,t,i,z)$ records the number $a$ of nonspecial elements of
$S$ in blocks $1,\dots,I$, the number $b$ of its elements in blocks
$I+1,\dots,r$, the number $t=|S\cap T|$ of specials, the number $i$ of
unmarked selectors, and the indicator $z$ of $\sigma\in S$. The values of
heavy sets are functions of their count vectors, defined on the grid
\[
  \mathcal G=\{(a,b,t,i,z)\in\N^5:\ t\le3,\ z\le1\}.
\]
A function $\varphi$ on $\mathcal G$ induces the set function
$S\mapsto\varphi(\kappa(S))$ on heavy sets. Adding an element raises one
coordinate of the count vector by one, so the marginal value of an
element is a first difference of $\varphi$, and the change of a
marginal value caused by adding another element is a second difference.
Hence the set function is nondecreasing if all first differences
$\varphi(p+e_l)-\varphi(p)$ are nonnegative, and submodular if all second
differences
\[
  \varphi(p+e_l+e_j)-\varphi(p+e_l)-\varphi(p+e_j)+\varphi(p)
\]
are nonpositive, for all directions $l,j$, including $l=j$, whenever the
points involved lie in $\mathcal G$.

\begin{definition}[Admissible pairs]\label{def:knh-pair}
A pair of functions $h,g:\mathcal G\to\R$ is \emph{admissible} if
\begin{enumerate}[label=(P\arabic*)]
  \item\label{knh:P1} $0\le h\le2g\le2$, $h(0,0,0,0,0)=0$, and
  $g(0,0,3,0,1)=1$;
  \item\label{knh:P2} $h$, $g$, and $h-g$ have nonnegative first
  differences, and $h$ and $g$ have nonpositive second differences;
  \item\label{knh:P3} $h(a,b,t,i,z)$ depends on $(i,z)$ only through
  $i+z$, and there is a sequence $(H_s)$ with $h(a,b,0,0,0)=H_{a+b}$ and
  $h(a,0,1,0,0)=H_{a+1}$ for all $a,b$.
\end{enumerate}
\end{definition}

Condition~\ref{knh:P3} expresses what an algorithm can observe before
the light elements arrive. Before the selectors, a set of block elements
with no special has the value $H_s$, where $s$ is its number of elements,
and so does a set of $s$ elements from blocks $1,\dots,I$ of which one is
special; and $h$, the value of a heavy set without light elements, does
not distinguish $\sigma$ from the other selectors. Condition~\ref{knh:P1} makes the specials and $\sigma$, with
one side of the cut, worth $1$.

For $(a,b,c)\in\mathcal L$, write $h(a,b,c)$ and $g(a,b,c)$ for the
values at $(a,b,0,c,0)$, the count vector of a set of $c$ unmarked
selectors, $a$ nonspecial elements of blocks $1,\dots,I$, and $b$ elements
of later blocks. The next lemma
evaluates $\Lambda$ in closed form.

\begin{lemma}\label{lem:knh-lambda}
If $g>h\ge0$, then $\Lambda(h,g)=g^2/(2g-h)$, attained at
$u=(g-h)/(2g-h)$.
\end{lemma}

\begin{proof}
The expression $(1-u)^2h+2u(1-u)g$ is a concave quadratic in $u$, since
its leading coefficient is $h-2g<0$. Its derivative
$2\bigl((1-u)(g-h)-ug\bigr)$ vanishes at $u=(g-h)/(2g-h)\in(0,1)$, where
$1-u=g/(2g-h)$ and the value is
$\bigl(g^2h+2g^2(g-h)\bigr)/(2g-h)^2=g^2/(2g-h)$.
\end{proof}

\begin{lemma}\label{lem:knh-table}
There is an admissible pair with $\Lambda(h(a,b,c),g(a,b,c))\le C$ for
every $(a,b,c)\in\mathcal L$.
\end{lemma}

\paragraph{The representation.} We describe the pair through five
fields. Let $s^*=173$, $J=12$, and $N=10000085802492954$. For every
$(a,b)\in\N^2$ and $c\in\N$ there are five numbers $A$, $E$, $V$, $Q_0$,
and $Q_3$, functions of $(a,b,c)$, with $V$ independent of $c$; we set
\begin{align*}
  3N\,h(a,b,t,i,z)&=3A+tE,\\
  3N\,g(a,b,t,i,z)&=3N-(3-t)V-(1-z)\bigl((3-t)Q_0+tQ_3\bigr),
\end{align*}
where the fields are read at $(a,b,i+z)$. The fields have the
following meaning. A special adds $E/(3N)$ to $h$, and adds $V/(3N)$
to $g$ if $\sigma$ is present. Adding $\sigma$ to a set with $i$
unmarked selectors raises $i+z$ from $i$ to $i+1$ and adds
$((3-t)Q_0+tQ_3)/(3N)$ to $g$, with the fields read at $c=i$; so $Q_0/N$
and $Q_3/N$ are the gains of $\sigma$ in $g$ with no special and with all
three specials. Once $\sigma$ is present, unmarked selectors add nothing
to $g$. By construction, $h$ depends on $(i,z)$ only through $i+z$.

For $a+b\le s^*$ and $c\le J$, the fields are integers, which are
listed in an ancillary file described in Appendix~\ref{app:knh-check}; for $c>J$ the fields are those of $c=J$,
and $Q_0=Q_3=0$ at $c=J$. On the row $a+b=s^*$, every column equals
$(H^*,e^*,e^*,0,0)$ for integers $H^*,e^*\ge0$ with $H^*+2e^*\le2N$. For
$a+b=s\ge s^*$ the fields are $(A_s,e_s,e_s,0,0)$ in every column,
where
\begin{equation}\label{eq:knh-tail}
  A_{s^*}=H^*,\quad e_{s^*}=e^*,\qquad A_{s+1}=A_s+e_s/3,\quad
  e_{s+1}=5e_s/6 .
\end{equation}
Thus beyond the table, every block element and every special gains
geometrically less, and selectors gain nothing.

\begin{proof}[Proof of Lemma~\ref{lem:knh-table}]
Conditions~\ref{knh:P1}--\ref{knh:P3} hold on the finite part of the
grid by an exact computation. For every $(a,b)$ with $a+b\le s^*$, every
$t\le3$, $i\le J$, and $z\le1$, the verifier of
Appendix~\ref{app:knh-check} checks the size bounds $0\le h\le2g\le2$ at
$p=(a,b,t,i,z)$; if moreover $a+b<s^*$, it checks at $p$ every first
difference of $h$, $g$, and $h-g$ and every second difference of $h$
and $g$. These differences involve points with $a+b\le s^*+1$, where
the fields are given by the table and by the first step
of~\eqref{eq:knh-tail}. Points with $i>J$ need no check, because the
values at $i\ge J$ agree with those at $i=J$ for both values of $z$;
so a difference based at $i>J$ equals the same difference based at
$i=J$, or vanishes if it involves the direction $i$. The verifier also
checks $h(0,0,0,0,0)=0$, $g(0,0,3,0,1)=1$, $h(a,b,0,0,0)=h(a+b,0,0,0,0)$,
and $h(a,0,1,0,0)=h(a+1,0,0,0,0)$, which give~\ref{knh:P3} on the finite
part with $H_s=h(s,0,0,0,0)$; the dependence on $i+z$ is built into the
representation.

For $a+b\ge s^*$, the fields do not depend on $a$, $b$, $c$, or $z$, and
\[
  3N\,h=3A_s+te_s,\qquad 3N\,g=3N-(3-t)e_s.
\]
By~\eqref{eq:knh-tail}, $A_s+2e_s$ does not depend on $s$, so it equals
$H^*+2e^*\le2N$. In units of $1/(3N)$, adding a block element raises $h$
by $e_s-te_s/6=(6-t)e_s/6$ and $g$ by $(3-t)e_s/6$; these gains satisfy
$(6-t)e_s/6\ge(3-t)e_s/6\ge0$, and they do not increase when $s$ or $t$
grows. Adding a special raises both $h$ and $g$ by $e_s$, which does not
increase when $s$ grows and does not depend on $t$. Selectors add
nothing. Hence all first differences of $h$, $g$, and $h-g$ are
nonnegative and all second differences of $h$ and $g$ are nonpositive at
points with $a+b\ge s^*$. Also $3Nh\ge0$, $g\le1$, and
$3N(h-2g)=3(A_s+2e_s)-te_s-6N\le0$. Finally $h(a,b,0,0,0)=A_s/N$ and
$3Nh(a,0,1,0,0)=3A_s+e_s=3A_{s+1}$ for $s=a$, so~\ref{knh:P3} holds on
the whole grid, with $H_s=A_s/N$ for $s\ge s^*$; at $s=s^*$ the two
definitions agree.

The verifier finally checks, for each of the $24$ triples of $\mathcal
L$, that $X=3Nh$ and $Y=3Ng$ at $(a,b,0,c,0)$ satisfy $Y>X\ge0$, and, by
Lemma~\ref{lem:knh-lambda}, that $\Lambda=Y^2/(3N(2Y-X))$ is at most
$C$, with equality only at $(0,3,1)$. All these entries have $a+b\le3$
and $c\le4$, so they lie in the finite part.
\end{proof}

From now on, $(h,g)$ denotes the admissible pair of
Lemma~\ref{lem:knh-table}. We extend $h$ and $g$ to sets of heavy
elements through their count vectors. Since the specials number three
and $\sigma$ is a single element, every count vector lies in $\mathcal G$,
so by~\ref{knh:P2}, $h$ and $g$ are nondecreasing submodular functions of
the heavy set, and $h-g$ is nondecreasing.

\subsection{The objective}\label{sec:knh-objective}

We attach the hidden cut of Section~\ref{sec:nm-gadget} to the light
elements, with the side $D_1$ and the half size $q$. For a set $W$ of
elements, let $S=W\setminus Z$ be its heavy part and $T_W=W\cap Z$ its
light part, and let $x$, $y$, $m$, $d$, and $P(T_W)$ be as in
Section~\ref{sec:nm-gadget}, for a smoothing parameter
$\delta\in(0,1/2)$: thus $m=|T_W|/(2q)$, $d$ measures the difference of
the fractions of $D_1$ and $D_2$ in $T_W$, and $P(T_W)=m^2$ if $T_W$ is
balanced, that is, if $|d|\le\delta$. Define
\begin{equation}\label{eq:knh-F}
  F(W)=\bigl(1-2m+P(T_W)\bigr)h(S)+2\bigl(m-P(T_W)\bigr)g(S).
\end{equation}
If $T_W$ is balanced, then $F(W)=(1-m)^2h(S)+2m(1-m)g(S)$, which
is~\eqref{eq:knh-quad} at $u=m$. If $g-h$ is a constant $\beta/2$,
then $F$ is the objective~\eqref{eq:nm-gadget} with $h$ in place of the
monotone function. The next lemma shows that the conditions of
Definition~\ref{def:knh-pair} suffice for a varying difference.

\begin{lemma}\label{lem:knh-submod}
Let $h$ and $g$ be nondecreasing submodular functions on the heavy sets
such that $h-g$ is nondecreasing and $0\le h\le2g\le2$. Then $F$ is
nonnegative and submodular, $F\le2$, and $F(\varnothing)=h(\varnothing)$.
The same holds for the function $F^0$ defined by~\eqref{eq:knh-F} with
$P(T_W)$ replaced by $m^2$.
\end{lemma}

\begin{proof}
By Lemma~\ref{lem:nm-gadget}, $xy\le P\le m^2\le1$, and $P$ is
continuously differentiable with partial derivatives $\partial_xP$ and
$\partial_yP$ that are nonnegative and nondecreasing in $x$ and in $y$.
They are also at most $1$: they equal $m\mp\chi(d)$ with
$|\chi(d)|\le|d|$, and $m+|d|=\max\{x,y\}\le1$. The coefficients
in~\eqref{eq:knh-F} are nonnegative, since $1-2m+P\ge1-x-y+xy=(1-x)(1-y)$
and $m-P\ge m-m^2\ge0$, and their sum is $1-P\le1$. Hence $0\le
F\le\max\{h,g\}\le2$, and $F(\varnothing)=h(\varnothing)$ because
$m=P=0$ for the empty light part.

Let $v\notin W$. If $v$ is heavy, its marginal value is
$(1-2m+P)\,h(v\mid S)+2(m-P)\,g(v\mid S)$. For a fixed light part this
does not increase when $S$ grows, since both coefficients are fixed and
nonnegative and both marginal values of $h$ and $g$ do not increase. If
$v\in D_1$, adding it raises $x$ by $1/q$ and $m$ by $1/(2q)$, and
raises $P$ by $\theta/q$, where $\theta$ is the average of $\partial_xP$
over the segment from $(x,y)$ to $(x+1/q,y)$. Thus $0\le\theta\le1$, and
$\theta$ does not decrease when $T_W$ grows. The marginal value of $v$ is
\[
  \frac1q\bigl((\theta-1)h(S)+(1-2\theta)g(S)\bigr)
  =\frac1q\bigl((1-\theta)(g-h)(S)-\theta\,g(S)\bigr).
\]
The right-hand side does not increase when $S$ grows, because $g-h$ is
nonincreasing, $g$ is nondecreasing, and $0\le\theta\le1$. As a function
of $\theta$ it has derivative $(h-2g)(S)/q\le0$, so it does not increase
when $T_W$ grows either. The case $v\in D_2$ is symmetric, with $y$ in
place of $x$. Thus every marginal value of a light element does not
increase when $W$ grows, and neither does the marginal value of a heavy
element when the light part is fixed. The remaining comparison, of the
marginal value of a heavy element before and after adding a light
element $w$, has the same second difference
$F(W+v+w)-F(W+v)-F(W+w)+F(W)$ as that of $w$ before and after adding
$v$, which we have shown to be nonpositive. Hence $F$ is submodular. For
$F^0$ the same argument applies with $\chi\equiv0$.
\end{proof}

\paragraph{Answers of few bits.} The values of $F$ on large sets
involve the tail~\eqref{eq:knh-tail}, whose denominators grow
exponentially, so we round them as in Section~\ref{sec:nm-hard-card}.
Let
\[
  f(W)=\frac{\lfloor n^4F(W)\rfloor+|W|\,(2n-|W|)}{n^4},
\]
and define $f^0$ from $F^0$ in the same way.

\begin{lemma}\label{lem:knh-round}
The functions $f$ and $f^0$ are nonnegative and submodular, $f(\varnothing)=
f^0(\varnothing)=0$, their values are rationals of $O(\log n)$ bits, and
$F\le f\le F+n^{-2}$ and $F^0\le f^0\le F^0+n^{-2}$.
\end{lemma}

\begin{proof}
For a set $W$ and elements $v\ne w$ outside it, consider the second
difference $f(W+v)+f(W+w)-f(W)-f(W+v+w)$, measured in units of $n^{-4}$.
For $F$ it is nonnegative by Lemma~\ref{lem:knh-submod}. Rounding the four
values down changes it by less than $2$, and the second term of $f$, a
concave function of $|W|$ with second differences $-2$, adds exactly
$2$. So $f$ is submodular. For $1\le|W|\le n$ the second term lies in
$[1,n^2]$, which gives the bounds on $f$; also $f(\varnothing)=0$ since
$F(\varnothing)=h(\varnothing)=0$. The numerators are integers of
absolute value at most $2n^4+n^2$, since $F\le2$. The same argument
applies to $f^0$.
\end{proof}

The instances of Definition~\ref{def:knh-stream} use the objective $f$
with a fixed $\delta\in(0,1/2)$. The next lemma bounds the optimum from
below and the value of the sets that an algorithm can still afford from
above.

\begin{lemma}\label{lem:knh-values}
\begin{enumerate}[label=(\alph*)]
  \item $\OPT\ge1-2\delta$.
  \item If a feasible set $W$ contains no element of block $I$, does not
  contain $\sigma$, and has a balanced light part, then $f(W)\le
  C+n^{-2}$.
\end{enumerate}
\end{lemma}

\begin{proof}
(a) The set $W=T\cup\{\sigma\}\cup D_1$ is feasible by
Lemma~\ref{lem:knh-prices}(c), and its heavy part has the count vector
$(0,0,3,0,1)$, so $g(W\setminus Z)=1$ by~\ref{knh:P1}. Its light part
has $x=1$ and $y=0$, so $m=d=1/2$ and $P=\delta-\delta^2$. Hence
$F(W)\ge2(m-P)g(W\setminus Z)=1-2\delta+2\delta^2$, and $f\ge F$.

(b) The heavy part of $W$ has the count vector $(a,b,0,c,0)$, with $a$,
$b$, and $c$ as in Lemma~\ref{lem:knh-prices}(d), so
$(a,b,c)\in\mathcal L$. Since the light part is balanced,
$F(W)=(1-m)^2h(a,b,c)+2m(1-m)g(a,b,c)\le\Lambda(h(a,b,c),g(a,b,c))\le C$
by Lemma~\ref{lem:knh-table}, and $f(W)\le F(W)+n^{-2}$.
\end{proof}

\subsection{The comparison run}\label{sec:knh-coupling}

\paragraph{Comparison instances.} For each $I$, the \emph{comparison
instance} has the same elements, order, weights, and capacity as the
instances of Definition~\ref{def:knh-stream}, but it hides nothing
except $I$. Its objective $f^0_I$ is the rounding, as in
Lemma~\ref{lem:knh-round}, of
\[
  F^0_I(W)=(1-m)^2h(a',b,0,c,0)+2m(1-m)g(a',b,0,c,0),
\]
where $a'$ is the number of elements of $W$ in blocks $1,\dots,I$, $b$ the
number in blocks $I+1,\dots,r$, and $c$ the number of selectors. That is,
specials count as ordinary elements of their block, $\sigma$ counts as an
ordinary selector, and the light part enters through $m$ alone. This is
again an instance of the problem with the same $n$, $k$, and $B$: the
functions $W\mapsto h(a',b,0,c,0)$ and $W\mapsto g(a',b,0,c,0)$ satisfy
the hypotheses of Lemma~\ref{lem:knh-submod}, by~\ref{knh:P1}
and~\ref{knh:P2} on the face $t=z=0$ of $\mathcal G$, so
Lemmas~\ref{lem:knh-submod} and~\ref{lem:knh-round} apply.
Moreover, on sets of block elements $f^0_I(W)$ depends only on $|W|$,
since $h(a',b,0,0,0)=H_{a'+b}$ and $m=0$. The comparison instance does
not depend on $T$, $\sigma$, or $D_1$, and through the end of the block
elements neither its weights nor its answers depend on $I$.

\paragraph{Two models of memory.} Fix a randomized algorithm. We say
that the algorithm \emph{uses} an element at some time if the element
belongs to a query made at that time or to the output. A
\emph{boundary} is a time between two consecutive arrivals, after all
processing of the first. We consider two ways of measuring memory.
\begin{itemize}
  \item In the \emph{held-element model}, which is the model of
  Theorem~\ref{thm:knap-nm}, the algorithm can use only held elements. We assume that it stores at most $R$ elements
  at every boundary, on every instance with these parameters, together
  with any amount of other information.
  \item In the \emph{bit model}, every element arrives as a \emph{name}
  together with its weight. The name of the element at position $j$ of
  the stream is the pair $(j,\tau_j)$, where $\tau_j\in\{0,1\}^\ell$ is
  a \emph{tag}; in our instances the tags are independent and uniformly
  random. Between two arrivals the algorithm keeps a state from a set of
  at most $2^{\mathsf s}$ states, of arbitrary content; it has a random
  tape that is not counted, and arbitrary computation. Its queries and
  its output are sets of names, and every name it uses must be the name
  of an element that has already arrived. The answers of the oracle
  depend on names only through positions. We write $R=\mathsf s/\ell$.
\end{itemize}
In the bit model, the algorithm may compress the names of the elements
it wants to keep in any way, and it may reconstruct positions by
counting arrivals; only the tags are expensive. The next lemma bounds
the number of earlier elements that can be used after a boundary, even
in a union over several possible continuations of the stream.

\begin{lemma}\label{lem:knh-count}
Fix a boundary, the random bits of the algorithm, and, in the bit model,
all the input except the tags of the elements that arrive before the
boundary. Let $\mathcal K$ be a finite family of \emph{continuations},
each consisting of the arrivals after the boundary and an objective,
such that each continuation, combined with the arrivals before the
boundary, is an instance on which the algorithm satisfies its memory
bound, and all these objectives agree on sets of elements that arrive
before the boundary. Let $U$ be the set of positions before the boundary
that are used after the boundary in the run on at least one
continuation. In the held-element model, $|U|\le R$. In the bit model,
$\E|U|\le R$, the expectation being over the tags before the boundary.
\end{lemma}

\begin{proof}
The run up to the boundary is the same for all continuations, since the
objectives agree on the sets queried before it. In the held-element
model, an element used after the boundary must be stored at the
boundary, so $U$ consists of the at most $R$ elements stored there.

In the bit model, let $\mu$ be the number of positions before the
boundary. The tags before the boundary determine the state at the
boundary. From a given state $\varsigma$, the run on each continuation is
determined, because the random bits and the future arrivals are fixed
and the answers depend only on positions; so the set $U_\varsigma$ of
earlier positions used in some continuation, and the names used for
them, are determined by $\varsigma$. Every name used must be genuine
for every tag vector that leads to $\varsigma$, so all such tag vectors
agree on the tags of the positions in $U_\varsigma$, and at most
$2^{\ell(\mu-|U_\varsigma|)}$ of the $2^{\ell\mu}$ tag vectors lead to
$\varsigma$. Hence the state $\varsigma$ reached by uniform tags satisfies
\[
  \E\bigl[2^{\ell|U_\varsigma|}\bigr]\le\sum_{\varsigma}
  2^{-\ell|U_\varsigma|}\,2^{\ell|U_\varsigma|}\le2^{\mathsf s},
\]
and by Jensen's inequality $2^{\ell\E|U|}\le2^{\mathsf s}$, that is,
$\E|U|\le\mathsf s/\ell=R$.
\end{proof}

\paragraph{Coupling.} Run the algorithm on an instance of
Definition~\ref{def:knh-stream} and, with the same random bits, the
same names, and the same $I$, on the comparison instance; we call these
the \emph{actual run} and the \emph{comparison run}. We assume that the
algorithm makes at most $Q$ value queries in expectation on every
instance with these parameters. The light part of a query or output is
\emph{unbalanced} if it is not balanced. Consider the following events,
all defined in terms of the comparison run.
\begin{enumerate}[label=(E\arabic*)]
  \item\label{knh:E1} A query made before the first arrival after block
  $I$ contains two or more specials.
  \item\label{knh:E2} A special is used after block $I$, that is, after
  the boundary that follows its last element.
  \item\label{knh:E3} An element of block $I$ is used after the last
  block element.
  \item\label{knh:E4} The marked selector $\sigma$ is used after the
  last selector.
  \item\label{knh:E5} A query or the output has an unbalanced light
  part.
\end{enumerate}

\begin{lemma}\label{lem:knh-events}
The events \ref{knh:E1}--\ref{knh:E4} have total probability at most
$11R/r$, and \ref{knh:E5} has probability at most
$2(Q+1)e^{-2q\delta^2}$.
\end{lemma}

\begin{proof}
We fix the random bits of the algorithm throughout. In the bit model,
Lemma~\ref{lem:knh-count} bounds an expectation over the tags before a
boundary, for fixed tags after it, and hence also the expectation over
all tags. We use that the comparison run does not depend on $T$,
$\sigma$, or $D_1$.

\ref{knh:E1}: Fix $I$, and let $M\ge r$ be the size of block $I$. For
the $j$-th element of block $I$, $2\le j\le M$, apply
Lemma~\ref{lem:knh-count} at the boundary just before it, with the
remainder of the comparison run as the only continuation: in
expectation, at most $R$ earlier elements of block $I$ are used from the
arrival of the $j$-th element on. If a query contains two specials, the
earlier of the two is such an element for the later one. So the expected
number of pairs of elements of block $I$ that occur together in a query
before the next block is at most $(M-1)R$. Given $I$, the set $T$ is
uniform and independent of the comparison run, and each pair lies in $T$
with probability $3\cdot2/(M(M-1))$. Hence \ref{knh:E1} has probability
at most $6R/M\le6R/r$.

\ref{knh:E2}: At the boundary after block $I$, at most $R$ elements of
block $I$ are used later, in expectation, and each is special with
probability $3/M$, independently of the comparison run. This gives
$3R/r$.

\ref{knh:E3}: Apply Lemma~\ref{lem:knh-count} at the boundary after the
last block element, with the $r$ continuations given by the comparison
instances for the $r$ values of $I$. Up to this boundary, all of them
have the same arrivals, and their objectives agree on sets of block
elements, so the run up to the boundary does not depend on $I$. In
expectation at most $R$ block elements are used afterwards in some
continuation; they lie in at most $R$ blocks, and this set of blocks is
independent of $I$. So block $I$ is among them with probability at most
$R/r$.

\ref{knh:E4}: At the boundary after the last selector, at most $R$
selectors are used later, in expectation, and $\sigma$ is uniform and
independent of the comparison run. This gives $R/r$.

\ref{knh:E5}: The comparison run determines its queries and output
independently of $D_1$, and their number has expectation at most $Q+1$.
For a fixed set $T'\subseteq Z$, the number $|T'\cap D_1|$ counts the
elements of $T'$ among $q$ draws without replacement from $Z$, so, as in
the proof of Lemma~\ref{lem:nm-hiding}, Hoeffding's
inequality~\cite{Hoe63} shows that $T'$ is unbalanced with probability
at most $2e^{-2q\delta^2}$. A union bound over the queries and the
output, followed by an expectation over the comparison run, gives the
claim.
\end{proof}

\begin{lemma}\label{lem:knh-agree}
Outside the events \ref{knh:E1}--\ref{knh:E5}, the actual run makes
the same queries, receives the same answers, and produces the same
output $S$ as the comparison run, and $f(S)\le C+n^{-2}$.
\end{lemma}

\begin{proof}
We show by induction over the queries of the comparison run that the
actual oracle gives the same answer, so that the two runs coincide; it
suffices to show $F(W)=F^0_I(W)$ for every query $W$, where $F^0_I$ is
the unrounded comparison objective, since the rounding depends only on
$F$ and $|W|$. A query made through the end of block $I$ contains only
block elements, and by~\ref{knh:E1} at most one special. With no
special its value is $H_s$ in both runs, $s$ being its size. With one
special, all its elements lie in blocks $1,\dots,I$, so its count
vector is $(s-1,0,1,0,0)$ and its value is $H_s$ by~\ref{knh:P3}, as in
the comparison run. After block $I$, no special occurs in a query
by~\ref{knh:E2}, so the count vectors in the two runs differ at most in
the split of the selectors into $i$ and $z$. Before the light elements
arrive the value of a query is $h$, which depends on $(i,z)$ only
through $i+z$. After the last selector, $\sigma$ does not occur
by~\ref{knh:E4}, so the count vectors agree, and every light part is
balanced by~\ref{knh:E5}, so that $P(T_W)=m^2$ and $F(W)=F^0_I(W)$.

The output $S$ of the comparison run is therefore also the output of
the actual run. It is feasible, it contains no element of block $I$
by~\ref{knh:E3} and not $\sigma$ by~\ref{knh:E4}, and its light part is
balanced by~\ref{knh:E5}. Lemma~\ref{lem:knh-values}(b) gives $f(S)\le
C+n^{-2}$.
\end{proof}

\subsection{Proofs of the hardness results}\label{sec:knh-proofs}

\begin{proposition}\label{prop:knh-quant}
For every $\rho>C$ there are constants $\alpha,\beta>0$ and $q_0$ such
that the following holds for all integers $q\ge q_0$, $r\ge q$,
$n\ge r^2+r+2q$, and $\ell\ge1$. Let a randomized single-pass algorithm,
on every instance with $n$ elements and capacity $B=2^{8r+18}$, make at
most $e^{\beta q}$ value queries in expectation, and either store at most
$\alpha r$ elements at every boundary or, in the bit model with tags of
$\ell$ bits, have at most $2^{\alpha r\ell}$ states. Then on some instance of
Definition~\ref{def:knh-stream} its output $S$ satisfies
$\E[f(S)]<\rho\OPT$. These instances have $k=2q+4$, integer weights at
most $B$ with at most $r+2$ distinct values, and an objective $f$ with
$f(\varnothing)=0$ whose values are rationals of $O(\log n)$ bits.
\end{proposition}

\begin{proof}
Choose $\delta\in(0,1/2)$ with $\gamma=\rho(1-2\delta)-C>0$, and let
$\alpha=\gamma/100$ and $\beta=\delta^2$. By assumption $R\le\alpha r$
in both models. Draw the hidden choices, and in the bit model the tags,
at random. By Lemma~\ref{lem:knh-agree}, $f(S)\le C+n^{-2}$ outside the
events \ref{knh:E1}--\ref{knh:E5}, and always $f(S)\le2+n^{-2}\le3$ by
Lemmas~\ref{lem:knh-submod} and~\ref{lem:knh-round}. By
Lemma~\ref{lem:knh-events} with $Q=e^{\beta q}$, and by
Lemma~\ref{lem:knh-values}(a),
\[
  \E\bigl[f(S)-\rho\OPT\bigr]\le C+n^{-2}+\frac{33R}r
  +6\bigl(e^{\delta^2q}+1\bigr)e^{-2\delta^2q}-\rho(1-2\delta)
  \le-\gamma+\frac{33\gamma}{100}+q^{-4}+12e^{-\delta^2q},
\]
using $n\ge q^2$. For $q$ larger than a constant depending on $\rho$,
the right-hand side is negative. Some fixed choice of the hidden
choices and the tags therefore gives $\E[f(S)]<\rho\OPT$, the
expectation being over the random bits of the algorithm. The properties
of the instances were shown in Lemmas~\ref{lem:knh-prices}
and~\ref{lem:knh-round}.
\end{proof}

\begin{proof}[Proof of Theorem~\ref{thm:knap-nm}(b)]
Consider an algorithm that, on every instance with $n\ge2$ elements,
stores at most $c\,k\log^cn$ elements at every boundary and makes at
most $n^c$ value queries in expectation, for a constant $c$; it may
store any amount of other information. Let $\rho=0.431688>C$, and let $\alpha$, $\beta$, and
$q_0$ be as in Proposition~\ref{prop:knh-quant}. Take $r=q^2$ and
$n=r^2+r+2q$, so that $k=2q+4$ and $n\le4q^4$. Then
$c\,k\log^cn=O(q\log^cq)<\alpha r$ and $n^c\le(4q^4)^c<e^{\beta q}$ for
all large $q$, and Proposition~\ref{prop:knh-quant} gives an instance on
which $\E[f(S)]<0.431688\,\OPT$.
\end{proof}

The proof gives more. With $r=q^2$, the instances have $n=\Theta(k^4)$
elements, and Proposition~\ref{prop:knh-quant} shows that an algorithm
with ratio $\rho>C$ on these instances must store $\alpha r=\Omega(\sqrt
n)$ elements at some boundary, or make $e^{\beta q}=e^{\Omega(k)}$ value
queries in expectation, on some instance. The bit model leads to the
same conclusion, as follows.

\begin{corollary}\label{cor:knh-bits}
In the bit model with tags of $\lceil\log_2B\rceil$ bits, so that names,
weights, and answers have $O(\log(nB))$ bits, every randomized
single-pass algorithm whose states have $O(k\polylog(n)\log(nB))$ bits,
that is, $O(k\polylog(n))$ words of $O(\log(nB))$ bits, and that makes
polynomially many value queries in expectation has instances on which
$\E[f(S)]<0.431688\,\OPT$.
\end{corollary}

\begin{proof}
Use the instances of the proof of Theorem~\ref{thm:knap-nm}(b), with
$\ell=\log_2B=8r+18$. Since $\log_2n=O(\log q)\le\ell$, a state of at
most $c\,k\log^c(n)\log_2(nB)\le2c\,k\log^c(n)\,\ell$ bits, for a
constant $c$, gives
$R\le2c\,k\log^cn<\alpha r$ for large $q$, and
Proposition~\ref{prop:knh-quant} applies.
\end{proof}

Finally, the hardness needs many blocks, more than the number of
elements that the algorithm stores, and the prices of $r$ blocks have
$\Theta(r)$ bits. The parameters can be chosen so that the number of
bits of the weights is as small as the memory allows.

\begin{corollary}\label{cor:knh-precision}
Let $d\ge0$ and $c\ge1$ be constants, write $L=\log_2n$, and consider a
randomized single-pass algorithm that, on every instance with $n$
elements, makes at most $n^c$ value queries in expectation and either
stores at most $c\,(k+1)L^d$ elements at every boundary or, in the bit
model with tags of $\lceil\log_2B\rceil$ bits, has states of at most
$c\,(k+1)L^d\log_2(nB)$ bits.
\begin{enumerate}[label=(\alph*)]
  \item For all sufficiently large $n$ there is an instance with $n$
  elements, $k=\Theta(L)$, and integer weights at most a capacity $B$
  with $\log_2B=O(L^{1+d})$, on which $\E[f(S)]<0.431688\,\OPT$; the
  constants depend on $c$ and $d$.
  \item For every function $A(n)$ that tends to infinity and all
  sufficiently large $n$, there is an instance with $n$ elements and
  integer weights at most a capacity $B$ with $\log_2B\le A(n)\,L^{1+d}$,
  on which $\E[f(S)]<0.431688\,\OPT$.
\end{enumerate}
\end{corollary}

\begin{proof}
Let $\rho=0.431688$ and let $\alpha$, $\beta$, and $q_0$ be as in
Proposition~\ref{prop:knh-quant}. In both parts we choose $q$ and $r$
with $L\le q\le r$ and $r^2+r+2q\le n$, and use the freedom in the size
of the last block to obtain exactly $n$ elements. Then $k=2q+4$ and, in
the bit model, $\ell=8r+18\ge L$, so a state of at most
$c(k+1)L^d\log_2(nB)\le2c(k+1)L^d\ell$ bits gives
$R\le2c(k+1)L^d\le10c\,qL^d$; in the held-element model
$R\le c(k+1)L^d\le5c\,qL^d$ as well. Proposition~\ref{prop:knh-quant}
applies if $q\ge q_0$, $10c\,qL^d\le\alpha r$, and $n^c\le e^{\beta q}$,
that is, $\beta q\ge cL\ln2$; in both parts, $q\ge q_0$ holds for
large $n$.

(a) Take $q=\lceil c_1L\rceil$ and $r=\lceil c_2qL^d\rceil$ with
$c_1=\max\{1,c\ln2/\beta\}$ and $c_2=10c/\alpha$. Then $r=O(L^{1+d})$, so
$r^2+r+2q\le n$ for large $n$, $k=\Theta(L)$, and $\log_2B=8r+18=
O(L^{1+d})$.

(b) Let $a_n=\min\{A(n),L\}$, $q=\lceil L\sqrt{a_n}\,\rceil$, and
$r=\lfloor a_nL^{1+d}/16\rfloor$. As $n\to\infty$, $a_n\to\infty$, so
$r/(qL^d)\to\infty$ and $q/L\to\infty$; hence $10c\,qL^d\le\alpha r$
and $\beta q\ge cL\ln2$ for large $n$. Also $r\le L^{2+d}$, so
$r^2+r+2q\le n$ for large $n$, and $\log_2B=8r+18\le
a_nL^{1+d}/2+18\le A(n)L^{1+d}$ for large $n$.
\end{proof}

Some growth of the precision with $d$ is necessary: by
Theorem~\ref{thm:knap-nm}(c), for weights of $O(\log^{d'}n)$ bits with
a fixed $d'$, the ratio $4/9-\eps$ is achievable with $k\polylog(n)$
words, where the exponent of the logarithm depends on $d'$ and $\eps$.

\section{Nonnegative objectives under a knapsack with weights of few bits}\label{sec:knap-nm}

This section proves Theorem~\ref{thm:knap-nm}(c). The objective
$f:2^V\to\R_{\ge0}$ is nonnegative submodular, as in
Section~\ref{sec:nm-model}: it need not be monotone, and $f(\varnothing)$
may be positive. Every element $e$ has a weight $w(e)\ge0$, revealed when
$e$ arrives, and a set $S$ is feasible if $w(S)=\sum_{e\in S}w(e)$ is at
most the capacity, which is known in advance. As in
Section~\ref{sec:knap-model}, $\OPT$ is the largest value of a feasible
set of elements of the stream, $k$ is the largest number of elements in
a feasible set, and memory is counted in words, each holding an element,
a weight, a value of $f$, or a real number computed from these; arithmetic
and comparisons are exact. The order of the stream is fixed in advance,
independently of the algorithm's random choices, and the algorithm queries
$f$ only on sets of held elements, as in Section~\ref{sec:nm-model}.

\paragraph{Capacity one.} Both classes of instances in
Theorem~\ref{thm:knap-nm}(c) reduce to capacity one. If the weights are
integers in $[0,B]$ for an integer capacity $B\ge1$, dividing all weights
by $B$ gives capacity one and weights $a/B$ with $0\le a\le B$; if $B=0$,
all weights are zero, every set is feasible, and capacity one describes the
same instance. We therefore prove the following theorem, in which every
weight is a fraction with bounded numerator and denominator.

\begin{theorem}\label{thm:knm-alg}
For every $0<\eps<1$ there is a randomized single-pass algorithm with the
following guarantee. It is given in advance an integer $W\ge1$. The
capacity is one, every weight has the form $a/b$ for integers $0\le a\le
b\le W$ (the denominators may differ), and $f$ is nonnegative submodular.
On every stream whose order is fixed in advance, the algorithm outputs a
feasible set $S$ of stored elements with $\E[f(S)]\ge(4/9-\eps)\OPT$. It
stores at most $c_\eps(k+1)\log^{c_\eps}(2nW)$ elements and numbers,
where $c_\eps$ depends only on $\eps$, and for fixed $\eps$ it makes a number of
value queries and performs a number of operations polynomial in $n$ and
$\log W$. It needs to know neither $n$ nor $k$.
\end{theorem}

\paragraph{From Theorem~\ref{thm:knm-alg} to Theorem~\ref{thm:knap-nm}(c).}
For integer weights we apply Theorem~\ref{thm:knm-alg} with $W=\max\{B,1\}$
after the normalization above. If $\log B\le\polylog(n)$, or $\log
W\le\polylog(n)$ in the second class, then $c_\eps(k+1)\log^{c_\eps}(2nW)\le
k\polylog(n)$, since $k\ge1$ whenever $n\ge1$ (every single element is
feasible), and $\poly(n,\log W)=\poly(n)$. Unit weights with capacity $k$
are integer weights with $\log B\le\log n$, so the hardness of
Theorem~\ref{thm:nm-card}(b) shows that $4/9$ cannot be improved. This
proves Theorem~\ref{thm:knap-nm}(c) given Theorem~\ref{thm:knm-alg}, and
the rest of this section proves Theorem~\ref{thm:knm-alg}.

\subsection{Overview}\label{sec:knm-overview}

The algorithm of Section~\ref{sec:nm-card} keeps a fractional seed of
admitted elements, paid for by thresholds on marginal values, and finishes
with the comparison inequality (Lemma~\ref{lem:comparison}) for
$\omega=1$. Under a knapsack constraint the natural analogue thresholds the
\emph{density}, the marginal value per unit of weight. This handles
elements that are light compared with the room left in the knapsack, but
not a few heavy optimal elements, which may arrive when they no longer fit.
We therefore split an optimal set into a bounded number of heavy
\emph{targets} $H$ and a set $Z$ of elements that are light compared with
the room $R=1-w(H)$ that the targets leave (Lemma~\ref{lem:knm-split}).

\paragraph{Light elements.} The elements of $Z$ are handled as in
Section~\ref{sec:nm-card}, with the size of an element replaced by its
\emph{mass}, essentially $w(e)/r$ for a guess $r\approx R$. The seed takes
admitted elements with a small probability $p$, bins of densities have
batches of bounded mass, and the algorithm branches over which full
batches to reopen at a bounded number of checkpoints. The accounting of
Section~\ref{sec:card-accounting} carries over with masses in place of
counts.

\paragraph{Heavy elements and exact prices.} Following Feldman,
Norouzi-Fard, Svensson, and Zenklusen~\cite{FNSZ22b}, as in
Section~\ref{sec:knap-reps}, a target is replaced by a stored
\emph{representative} whose marginal value on the earlier representatives,
rounded to a \emph{color}, is at least that of the target. The output must
contain all representatives together with light elements that use the
room $R$, and $R$ can be much smaller than the weight of any target. So
the representatives must weigh at most as much as the targets, exactly,
and they must be chosen online. Lemma~\ref{lem:knm-paths} achieves this
for a bounded number of targets. It summarizes the stream by consecutive
\emph{segments} of arrivals, and merges two adjacent segments whenever one
stored sequence of representatives serves every tuple of targets inside
them that is not covered otherwise. If many segments survived, the sums of
the minimum weights seen so far would form a sequence whose differences
grow geometrically; selecting by pigeonhole over colors then produces one of the
merges that were refused. Since distinct sums of a bounded number of
weights differ by at least $W^{-O(1)}$, a geometric sequence has
$O(\log W)$ terms, and $\polylog(W)$ segments suffice. Apart from the
$O(\log W)$ guesses of the room $R$, this is the only place where the
precision of the weights enters, and Theorem~\ref{thm:knap-nm}(b) shows
that some dependence on it is unavoidable.

\paragraph{Labels and frozen contexts.} The summary must know which
arrivals may be targets, and of which kind. The algorithm routes every
element at random: to one of $t$ heavy \emph{labels} with probability
$\zeta/t$ each, and otherwise to the light procedure. With a probability
that depends only on $\zeta$ the targets receive distinct prescribed
labels, and a bounded number of independent repetitions makes this
likely. Optimal light elements that are routed to a heavy label are
lost, and wrongly routed elements in the output do little damage, since
each element is heavy with probability at most $\zeta$. Marginal values of
heavy elements are taken with respect to the seed, which grows during the
stream. The colors are therefore computed against the seed as it was at
the last checkpoint. The seed gains little value between two checkpoints,
and the error is paid only when a nonempty set of representatives is
inserted, at most a bounded number of times.

\paragraph{Completion.} At the end, the seed $y$ and the stored light
elements are completed by the comparison inequality with $\omega=1$, over
a knapsack polytope instead of a cardinality polytope, and the fractional
completion is rounded to a feasible set by pairwise exchanges that
preserve mass.

\paragraph{Organization.} Section~\ref{sec:knm-prelim} collects
conventions and elementary facts, and fixes the scales and the split of an
optimal set. Section~\ref{sec:knm-paths} proves
Lemma~\ref{lem:knm-paths} on representatives with exact prices.
Section~\ref{sec:knm-pass} describes the pass, and
Section~\ref{sec:knm-trace} traces an optimal set through it.
Section~\ref{sec:knm-completion} gives the completion and the rounding,
and Section~\ref{sec:knm-proof} proves Theorem~\ref{thm:knm-alg}.

\subsection{Preliminaries}\label{sec:knm-prelim}

\paragraph{Conventions.} From now on the capacity is one, every weight is
$a/b$ with integers $0\le a\le b\le W$, and $0<\eps<1$. If $\OPT=0$ every
output is optimal, so we assume $\OPT>0$ in the analysis. We use the
multilinear extension $F$ of $f$ and Lemma~\ref{lem:nm-facts}. We identify
a set with its indicator vector; for vectors with disjoint supports, $y+z$
is their sum, and $y\vee\ind_S$ raises the coordinates of $S$ to one.
Every single element is feasible, so $f(\{e\})\le\OPT$ for every $e$, and
\begin{equation}\label{eq:knm-marg}
  \partial_eF(y)\le f(\{e\})-f(\varnothing)\le\OPT
  \qquad\text{for all }y\in[0,1]^V,
\end{equation}
by Lemma~\ref{lem:nm-facts}(a). We use three further consequences of
Lemma~\ref{lem:nm-facts}(b). First, if $y,y+z\in[0,1]^V$ and $z\ge0$, then
concavity on the segment and $F(y+z)\ge0$ give
\begin{equation}\label{eq:knm-concave}
  F(y+\lambda z)\ge(1-\lambda)F(y)\qquad(0\le\lambda\le1).
\end{equation}
Second, $F(\lambda y)\ge\lambda F(y)$ for $0\le\lambda\le1$, by concavity
on the segment from $0$ to $y$ and $F(0)\ge0$. Third, for distinct $i,j$
and $\alpha,\beta\ge0$, the function $s\mapsto F(y+s(\alpha\ind_i-\beta
\ind_j))$ is convex, since its second derivative is
$-2\alpha\beta\,\partial_i\partial_jF\ge0$.

\paragraph{Elementary bounds.} For nonnegative submodular $f$ and any sets
$A,B$, $f(A\cup B)\le f(A)+f(B)-f(A\cap B)\le f(A)+f(B)$. A set $X$ of
elements of weight at most $1/2$ each splits into at most $1+2w(X)$
feasible sets: take maximal feasible prefixes in any order, and note that
every prefix except the last weighs more than $1/2$. Hence for feasible
sets $P,Z$,
\begin{equation}\label{eq:knm-cover}
  f(P\cup X)\le(2+2w(X))\OPT,\qquad f(P\cup X\cup Z)\le(3+2w(X))\OPT .
\end{equation}
Finally we need the following lemma of Buchbinder, Feldman, Naor, and
Schwartz~\cite{BFNS14}; we include its short proof.

\begin{lemma}\label{lem:knm-damage}
Let $a:2^N\to\R_{\ge0}$ be nonnegative submodular and let $D\subseteq N$ be
a random set with $\Pr[i\in D]\le\zeta$ for every $i$, not necessarily
independently. Then $\E[a(D)]\ge(1-\zeta)a(\varnothing)$.
\end{lemma}

\begin{proof}
Order $N$ as $i_1,\dots,i_m$ with $\pi_s=\Pr[i_s\in D]$ nonincreasing, and
let $A_s=\{i_1,\dots,i_s\}$. By submodularity,
$a(D)\ge a(\varnothing)+\sum_s\ind[i_s\in D]\,(a(A_s)-a(A_{s-1}))$, since
each term on the right is a marginal value on a subset of
$D\cap A_{s-1}$. Taking expectations and summing by parts,
$\E[a(D)]\ge(1-\pi_1)a(\varnothing)+\sum_{s<m}(\pi_s-\pi_{s+1})a(A_s)
+\pi_ma(N)\ge(1-\zeta)a(\varnothing)$.
\end{proof}

\paragraph{Parameters.} Table~\ref{tab:knm-params} lists the parameters.
All of them depend only on $\eps$, except the scale $\Lambda$ and the
residual guess $r$. They satisfy
\begin{equation}\label{eq:knm-params}
  \ell\le\zeta^{-2},\qquad b\ge\zeta^3,\qquad \tau\le\zeta^2b,\qquad
  \nu=p\le\frac\vartheta{200},\qquad \frac{2\vartheta}{\zeta^2}\le\zeta b .
\end{equation}
Indeed $\ln(1+\zeta)\ge\zeta/2$ gives $\ell\le1+4\zeta^{-1}\ln(1/\zeta)\le
\zeta^{-2}$ for $\zeta\le10^{-3}$, and the other inequalities follow.

\begin{table}[t]
\centering\small
\renewcommand{\arraystretch}{1.2}
\begin{tabular}{@{}lll@{}}
\toprule
Symbol & Meaning & Value\\
\midrule
$\zeta$ & accuracy & $\min\{\eps/20,\,10^{-3}\}$\\
$\tau$ & bound on light weights, relative to the room & $\zeta^6$\\
$\bar t$ & largest number of targets & $\lceil1/\zeta\rceil+\lceil4/\tau^2\rceil$\\
$\ell$ & number of bins & least integer with $(1+\zeta)^\ell\ge\zeta^{-2}$\\
$b$ & mass of a batch & $\zeta/\ell$\\
$\vartheta$ & value step between checkpoints & $\zeta^6b/(100\bar t)$\\
$\nu$ & accuracy of estimates & $\vartheta/200$\\
$p$ & probability of an admitted light element & $\nu$\\
$K$ & largest color & $\lceil2/\nu\rceil$\\
$\gamma$ & final scaling & $(1-\tau)/(1+6\zeta)$\\
$\Lambda$ & scale, a guess of $\OPT$ & a power of two\\
$q_j$ & lower density of bin $j$ & $\zeta(1+\zeta)^j\Lambda$, $0\le j\le\ell$\\
$r$ & guess of the room $1-w(H)$ & $0$ or $(1+\zeta)^{-j}$\\
\bottomrule
\end{tabular}
\caption{Parameters of the algorithm of Section~\ref{sec:knap-nm}.}
\label{tab:knm-params}
\end{table}

\paragraph{Scales.} Let $M_i$ be the maximum of $f(\varnothing)$ and the
values $f(\{e\})$ of the first $i$ arrivals. At arrival $i$, after
updating $M_i$, a power of two $\Lambda$ is \emph{active} if $M_i>0$ and
$M_i\le\Lambda\le4iM_i/\zeta$. A scale is started, with fresh runs of the
procedure of Section~\ref{sec:knm-pass}, when it becomes active, before the
current arrival is processed, and discarded when it stops being active. At
most $\log_2(4i/\zeta)+1$ scales are active at arrival $i$. Let
$\Lambda^*$ be the least power of two with $\Lambda^*\ge\OPT$, the
\emph{designated scale}.

\begin{lemma}\label{lem:knm-scale}
The designated scale is active at every arrival from some arrival $i_0$
to the end of the stream. If $O^*$ is an optimal set and $O\subseteq O^*$
consists of its elements that arrive at or after $i_0$, then $f(O)\ge
(1-\zeta/2)\OPT$.
\end{lemma}

\begin{proof}
A nonempty set $X$ satisfies $f(X)\le f(\varnothing)+\sum_{e\in
X}(f(\{e\})-f(\varnothing))\le(|X|+1)M_n$, so $M_n\le\OPT\le(k+1)M_n\le
2nM_n$, and $\Lambda^*<2\OPT\le4nM_n/\zeta$; thus $\Lambda^*$ is active at
the end. Both conditions for activity are monotone in $i$: $M_i$ and
$4iM_i/\zeta$ do not decrease, and $\Lambda^*\ge M_n\ge M_i$. So the
arrivals at which $\Lambda^*$ is active form a final interval, starting at
some $i_0$. If $i_0>1$, then $\Lambda^*$ was not active at $i_0-1$, so every
element $e$ that arrived before $i_0$ has $f(\{e\})\le M_{i_0-1}\le\zeta
\Lambda^*/(4(i_0-1))\le\zeta\OPT/(2(i_0-1))$. By submodularity $f(O^*)\le
f(O)+\sum_{e\in O^*\setminus O}f(\{e\})$, and $O^*\setminus O$ has at most
$i_0-1$ elements.
\end{proof}

\paragraph{Splitting an optimal set.} Fix an optimal set $O^*$ and let $O$
be as in Lemma~\ref{lem:knm-scale}. The restriction of $f$ to subsets of
$O^*$ is monotone: for $A\subseteq O^*$ and $e\in O^*\setminus A$,
$f(e\mid A)\ge f(O^*)-f(O^*-e)\ge0$, since $O^*-e$ is feasible.

\begin{lemma}\label{lem:knm-split}
There are disjoint sets $H,Z\subseteq O$ such that $Q=H\cup Z$ satisfies
\[
  f(Q)\ge(1-2\zeta)\OPT,\qquad |H|\le\bar t,\qquad w(Z)\le R:=1-w(H),
  \qquad w(e)\le\tau R/2\quad(e\in Z).
\]
\end{lemma}

\begin{proof}
Start with $H=\varnothing$ and repeatedly move to $H$ an element of
$O\setminus H$ of weight greater than $(\tau/2)(1-w(H))$, until there is
none or $J=\lceil1/\zeta\rceil$ elements have been moved. In the first
case let $Z=O\setminus H$; then $Q=O$, $|H|\le J$, every element of $Z$
weighs at most $\tau R/2$, and $w(Z)\le R$ since $O$ is feasible.

In the second case let $e_1,\dots,e_J$ be the moved elements. Telescoping
and submodularity give $\sum_s\bigl(f(O)-f(O-e_s)\bigr)\le
f(O)-f(O\setminus\{e_1,\dots,e_J\})\le\OPT$, so some $e=e_s$ has
$f(O-e)\ge f(O)-\zeta\OPT$. When $e$ was moved, the room $\rho=1-w(\{e_1,
\dots,e_{s-1}\})$ satisfied $w(e)>\tau\rho/2$, and the elements of $O$
never moved weigh at most $\rho-w(e)<2w(e)/\tau$. Let $H$ consist of
$e_1,\dots,e_J$ except $e$, together with the never moved elements of
weight greater than $\tau w(e)/2$, of which there are fewer than
$4/\tau^2$; let $Z$ be the remaining never moved elements. Then
$Q=O-e$ and $|H|\le\bar t$. Since $H+e\subseteq O$ is feasible, $R=1-w(H)
\ge w(e)$, so every element of $Z$ weighs at most $\tau w(e)/2\le\tau
R/2$, and $w(Z)\le1-w(H)-w(e)\le R$. In both cases $f(Q)\ge f(O)-\zeta\OPT
\ge(1-2\zeta)\OPT$ by Lemma~\ref{lem:knm-scale}.
\end{proof}

We fix $H$, $Z$, $Q$, and $R$ for the analysis. The elements of $H$ are
the \emph{targets}.

\paragraph{Residual guesses.} The set $\mathcal R$ consists of $0$ and the
numbers $(1+\zeta)^{-j}$ for $0\le j\le j_W$, where $j_W$ is the least
integer with $(1+\zeta)^{-j_W}\le W^{-\bar t}$; thus
$|\mathcal R|=O(\zeta^{-1}\bar t\log(2W))$. If $R>0$, then $R=1-\sum_{h\in
H}w(h)$ is a fraction whose denominator divides the product of at most
$\bar t$ denominators, so $R\ge W^{-\bar t}$. Hence some $r^*\in\mathcal
R$ satisfies
\begin{equation}\label{eq:knm-res}
  r^*\le R\le(1+\zeta)r^*,
\end{equation}
with $r^*=0$ if $R=0$. In the same way, two distinct sums of at most $\bar
t$ weights differ by at least $\Delta_W=W^{-2\bar t}$.

\subsection{Representatives with exact prices}\label{sec:knm-paths}

This subsection is self-contained; it uses neither submodularity nor
randomness. The stream consists of \emph{items}. Each item $e$ has a
\emph{label} $\lambda(e)$ from a set $\mathcal L$ of $t$ labels and a
\emph{price} $w(e)\in[0,1]$. A \emph{path} is a sequence of items with
distinct labels, in increasing order of arrival. There is a fixed
\emph{initial path} $\pi_0$, possibly empty, whose items arrive before the
stream; every path is understood to follow $\pi_0$, and its price $w(\pi)$
is the sum of the prices of its own items. A \emph{coloring rule} assigns
to a path $\pi$ and an item $e$ that arrives after all items of $\pi$ and
whose label does not occur in $\pi$ a \emph{color} $c_\pi(e)\in\{0,\dots,
K\}$. It may depend on $\pi_0$, on $\pi$, and on the colors of the steps of
$\pi$. We assume only that it can be evaluated when $e$ arrives, if the
items of $\pi_0$ and $\pi$ are held at that time, and that the procedure
stores the answer, so that each pair $(\pi,e)$ receives one color.

A \emph{tuple} is a family $X=(x_l)_{l\in\mathcal L}$ of items with
$\lambda(x_l)=l$. A path $\pi=(p_1,\dots,p_t)$ with all $t$ labels
\emph{represents} $X$ if $w(\pi)\le\sum_lw(x_l)$ and, for every $s$,
writing $\pi_{<s}=(p_1,\dots,p_{s-1})$ and $l=\lambda(p_s)$, the item $x_l$
arrives after $p_1,\dots,p_{s-1}$, its color $c_{\pi_{<s}}(x_l)$ has been
evaluated, and $c_{\pi_{<s}}(p_s)\ge c_{\pi_{<s}}(x_l)$. The order of the
steps may differ from the order of the tuple, and $p_s$ may arrive before
or after $x_l$.

\begin{lemma}[Ordered representatives]\label{lem:knm-paths}
Let $t,K\ge0$ be integers and $0<\Delta\le1$, and suppose that any two
distinct sums of at most $t$ prices of items differ by at least $\Delta$.
There is a deterministic procedure that holds, after every arrival, a list
of paths such that every tuple of items that have arrived is represented
by a path on the list. It holds at most $c\,(1+\log(2/\Delta))^c$ items
and numbers and performs at most $c\,(1+\log(2/\Delta))^c$ evaluations of
the coloring rule and other operations per arrival, where $c$ depends only
on $t$ and $K$. It evaluates colors only of the current arrival, and only
for held paths.
\end{lemma}

The difficulty is the requirement $w(\pi)\le\sum_lw(x_l)$ without any
slack. Storing, for every pattern of colors, the cheapest item seen so far
handles one label, but with several labels a cheap item may arrive after
the target of an earlier step, too late to serve as a context for it. The
procedure below cuts the stream into segments. A tuple that crosses a cut
is handled by combining a summary of the part before the cut with a
procedure for fewer labels after it. A tuple inside one segment is either
cheap enough to be handled by the cut before the segment, or it uses items
that improve the minimum price of every label; for those, the segment
stores a single \emph{certificate} path. Segments are merged when a
certificate exists, and the main step bounds the number of segments that
cannot be merged.

\begin{proof}
We use induction on $t$; the induction hypothesis is applied with various
initial paths. For $t=0$ the empty path represents the empty tuple. For
$t=1$ the procedure holds, for every color $c$, the cheapest item $e$
with $c_{\pi_0}(e)=c$ seen so far (the earliest one among equal prices).
For a tuple $(x_l)$ with $c=c_{\pi_0}(x_l)$, this item is no more expensive
than $x_l$ and has the same color, so it represents the tuple.

Let $t\ge2$. The \emph{initial color} of an item $e$ is
$c_{\pi_0}(e)$, the color of $e$ as the first step of a path; it is
evaluated on arrival. For every vector $(c_l)_{l\in\mathcal L}$ of initial
colors we run a separate procedure on the \emph{substream} of items $e$
with initial color $c_{\lambda(e)}$; every tuple lies in one substream. In
the rest of the proof we describe the procedure for one substream, which
we call the stream; any two items of the same label have the same
initial color.

\paragraph{Segments and cuts.} The procedure keeps a partition of the
stream into \emph{segments} of consecutive items. Each arrival is appended
as a new singleton segment; segments are merged as described below. A
\emph{cut} is the boundary between two consecutive segments; its
\emph{prefix} consists of the items before it, which are fixed when the cut
is created, and its \emph{suffix} of all later items, present and future.
When a cut is created, just before an item is processed as a singleton,
the procedure stores the following for it.
\begin{enumerate}[label=(\Alph*)]
\item\label{knm:cutA} For every label $l$ present in the prefix, a
cheapest prefix item $m_l$ of label $l$, and a run of the procedure for
the labels $\mathcal L-l$ on the suffix with initial path $\pi_0m_l$.
\item\label{knm:cutB} For every nonempty proper subset $S\subset\mathcal
L$, the list $\Pi_S$ held at the time of the cut by a run of the procedure
for the labels $S$ on the whole stream with initial path $\pi_0$, and,
for every $\rho\in\Pi_S$, a run of the procedure for the labels $\mathcal
L\setminus S$ on the suffix with initial path $\pi_0\rho$.
\end{enumerate}
The runs for proper subsets $S$ on the whole stream are kept throughout,
so that their lists are available when a cut is created. By induction,
the list of each run in~\ref{knm:cutA} represents every tuple of its
labels in the suffix, with colors relative to $\pi_0m_l$; prefixing $m_l$
gives a path that represents every tuple $X$ in the suffix with
$w(x_l)\ge w(m_l)$, because $m_l$ is no more expensive than $x_l$ and, by
the definition of the substream, has the same initial color. Similarly,
concatenating $\rho\in\Pi_S$ with a path of the run started for $\rho$
represents every tuple whose items of labels in $S$ lie in the prefix and
whose other items lie in the suffix: the prices add, and all items of the
second part arrive after all items of $\rho$.

For a segment $\Sigma$ and a label $l$, let $U_l(\Sigma)$ be the minimum
price of an item of label $l$ before $\Sigma$, or $2$ if there is none.
Every segment stores a \emph{certificate}, a finite set of paths that
represents every tuple $X$ inside $\Sigma$ with $w(x_l)<U_l(\Sigma)$ for all
$l$. A singleton has no tuple inside it, since $t\ge2$, and its
certificate is empty. The output list consists of all certificates and
all paths obtained from~\ref{knm:cutA} and~\ref{knm:cutB} at the cuts.
It represents every tuple $X$: if $X$ meets two segments, it crosses a cut
and is handled by~\ref{knm:cutB}; if $X$ lies in one segment $\Sigma$ and
$w(x_l)\ge U_l(\Sigma)$ for some $l$, then $U_l(\Sigma)<2$, so $\Sigma$ is not
the first segment, and $X$ is handled by~\ref{knm:cutA} at the cut before
$\Sigma$, whose prefix minimum for $l$ is $U_l(\Sigma)$; otherwise the
certificate of $\Sigma$ represents $X$. Merging two segments does not change
$U_l$ for any other segment, so it suffices to give the merged segment a
valid certificate.

\paragraph{The library.} Let $\Sigma_1,\dots,\Sigma_a$ be the current
segments. For every $s\le t$, indices $j_1<\dots<j_s$, distinct labels
$l_1,\dots,l_s$, and colors $c_1,\dots,c_s$, the \emph{library} contains
the \emph{record} $(e_1,\dots,e_s)$ defined as follows, if it exists: for
$r=1,\dots,s$, the item $e_r$ is the cheapest item of $\Sigma_{j_r}$ with
label $l_r$ and color $c_{(e_1,\dots,e_{r-1})}(e_r)=c_r$, the earliest one
among equal prices. The record does not exist if some step has no such
item. There are at most $(a+1)^t(t(K+1))^t$ records. When an item arrives
as a new singleton, the procedure evaluates its color against every
record of length less than $t$, and adds the records that end in the new
segment; the other records are unchanged.

We claim that every record is, as a sequence of items, a record at every
time since its last item arrived, and that after a merge the new library
can be computed from the old one. Consider the merge of $\Sigma_j$ and
$\Sigma_{j+1}$ into $\Sigma'$. A new record that does not use $\Sigma'$ is
an old record. If it uses $\Sigma'$ at step $r$, its first $r-1$ steps form
an old record, and its $r$th step is the cheaper of the $r$th steps of the
two old records that continue the same first $r-1$ steps in $\Sigma_j$ and
in $\Sigma_{j+1}$, respectively (with ties broken by position); in
particular it does not exist if neither of them does. Its later steps then
coincide with those of the old record that uses the chosen segment. Hence
every new record is an old record, and the claim follows by induction over
arrivals and merges. As a consequence, if an item $x$ arrives after the
items of a record $\pi$ of length less than $t$, then $c_\pi(x)$ has been
evaluated, since $\pi$ was a record when $x$ arrived.

From the library we read off the following quantity. For a record $\pi$
of length less than $t$, all of whose items lie before a set $\Omega$ of
consecutive segments, a label $l$ not used by $\pi$, and a threshold $U$,
the \emph{maximum color} is the largest $c$ such that some item $x\in\Omega$
of label $l$ with $w(x)<U$ has $c_\pi(x)=c$. It equals the largest $c$ for
which one of the records extending $\pi$ by label $l$, color $c$, and a
segment of $\Omega$ has a last item of price less than $U$; the cheapest
of these last items is a \emph{witness}, and $\pi$ followed by it is a
record.

\paragraph{Merging.} A \emph{window} is the union $\Omega$ of two consecutive
segments $\Sigma_j,\Sigma_{j+1}$. Let $U_l(\Omega)=U_l(\Sigma_j)$, let
$L_l(\Omega)$ be the minimum price of an item of label $l$ up to and
including $\Omega$ (or $2$), and let $V(\Omega)=\sum_lL_l(\Omega)$. An item
$x\in\Omega$ is \emph{eligible} if $w(x)<U_{\lambda(x)}(\Omega)$. The
procedure merges the two segments in the following two cases, and repeats
until neither case applies to any window.
\begin{enumerate}[label=(\roman*)]
\item\label{knm:merge1} $L_l(\Omega)=U_l(\Omega)$ for some $l$. Then no tuple
inside $\Omega$ has $w(x_l)<U_l(\Omega)$, and the merged segment gets an
empty certificate.
\item\label{knm:merge2} Some full record $\pi=(p_1,\dots,p_t)$ has its
first $t-1$ items in segments before $\Omega$ and its last item in a
segment after $\Omega$, satisfies $w(\pi)\le V(\Omega)$, and for every $s$
has $c_{\pi_{<s}}(p_s)$ at least the maximum color of eligible items of
label $\lambda(p_s)$ in $\Omega$ against $\pi_{<s}$. The merged segment gets
a copy of $\pi$ as its certificate, which is kept with its items and
colors even if the library changes later.
\end{enumerate}
In case~\ref{knm:merge2} the certificate is valid. Let $X$ be a tuple inside
$\Omega$ with $w(x_l)<U_l(\Omega)$ for all $l$. All items of $X$ are
eligible, and $w(x_l)\ge L_l(\Omega)$, so $\sum_lw(x_l)\ge V(\Omega)\ge
w(\pi)$. For every $s$, the item $x_{\lambda(p_s)}$ lies in $\Omega$ and
hence arrives after the items of $\pi_{<s}$; its color against
$\pi_{<s}$ has been evaluated, by the consequence of the claim above, and
it is at most the maximum color, hence at most $c_{\pi_{<s}}(p_s)$. So
$\pi$ represents $X$.

\paragraph{The number of segments.} Consider the partition when no merge
applies, and group its segments into disjoint windows
$\Omega_1,\Omega_2,\dots,\Omega_N$ of two consecutive segments each, from
the start, omitting the last two or three segments. Every window has a
segment after it, and neither case applies to it. Write
$U_{i,l}=U_l(\Omega_i)$, $L_{i,l}=L_l(\Omega_i)$, and $V_i=V(\Omega_i)$.
Since case~\ref{knm:merge1} fails, $L_{i,l}<U_{i,l}$ for all $l$, so every
$L_{i,l}$ is the price of an item and every label has an eligible item in
every window. Since the windows are consecutive, $U_{i+1,l}=L_{i,l}$, so
$V_1>V_2>\dots>V_N$, and these are distinct sums of $t$ prices in $[0,t]$,
hence separated by at least $\Delta$.

\begin{claim}\label{cl:knm-geom}
Let $N_0=2(K+1)$ and $N_{a+1}=(K+1)(N_a+1)$, and let $D_0=2tN_{t-1}$.
There are no indices $i_0<i_1<\dots<i_{D_0}$ with
$V_{i_0}-V_{i_{s+1}}\ge(t+1)(V_{i_0}-V_{i_s})$ for $1\le s<D_0$.
\end{claim}

\begin{proof}
Suppose such indices exist, write $0$ for $i_0$ and $\bar L_l=L_{0,l}$, and keep
only $i_2,i_4,\dots,i_{D_0}$; call these windows \emph{retained}. For
retained $i<j$, the window $i'$ that follows $i$ in the original sequence
satisfies $i<i'<j$ and $V_0-V_{i'}\ge(t+1)(V_0-V_i)$. For a retained $j$
choose a label $l$ that maximizes $\bar L_l-U_{j,l}$. Since $\sum_lU_{j,l}=
V_{j-1}\le V_{i'}$ for every retained $i<j$,
\begin{equation}\label{eq:knm-geomgap}
  \bar L_l-U_{j,l}\ge\frac1t\Bigl(V_0-\sum_{l'}U_{j,l'}\Bigr)
  \ge\frac{t+1}t(V_0-V_i)\ge V_0-V_i .
\end{equation}
Keep a largest class $\mathcal C$ of retained windows that chose the same
label $l_*$; it has at least $N_{t-1}$ windows.

We build a path whose last label is $l_*$. Order the other labels as
$l_1,\dots,l_{t-1}$. With $\pi_{<1}$ empty, for $s=1,\dots,t-1$ in turn,
group the windows of $\mathcal C$ by the maximum color of eligible items
of label $l_s$ against $\pi_{<s}$, keep a largest group, let $p_s$ be a
witness in the first window of the group, set $\pi_{<s+1}=\pi_{<s}p_s$,
and replace $\mathcal C$ by the rest of the group. By the choice of $N_a$,
after $t-1$ steps at least $N_0$ windows remain. Group them by the maximum
color of eligible items of label $l_*$ against $\pi_{<t}$, take two
windows $i<j$ in the same group, and let $p_t$ be a witness in $j$. The
path $\pi=(p_1,\dots,p_t)$ is a record whose first $t-1$ items lie in
windows before $i$ and whose last item lies in $j$, after $i$. For every
$s$, the color of $p_s$ is the maximum color of eligible items of its
label in the window from which it was taken, and this maximum is the same
in window $i$. Every $p_s$ is eligible in its window, which comes after
window $0$, so $w(p_s)$ is less than the minimum price of its label before
that window, and $w(p_s)<\bar L_{\lambda(p_s)}$; and $w(p_t)<U_{j,l_*}
\le\bar L_{l_*}-(V_0-V_i)$ by~\eqref{eq:knm-geomgap}. Hence $w(\pi)<\sum_l\bar L_l
-(V_0-V_i)=V_i$, and case~\ref{knm:merge2} applies to window $i$, a
contradiction.
\end{proof}

\begin{claim}\label{cl:knm-count}
Let $D\ge0$ and let $Y\subset\R$ be a finite set of span at most $\sigma$,
with distinct points at distance at least $\Delta$, such that for every
$x\in Y$ there are no $D+1$ points $x<y_1<\dots<y_{D+1}$ of $Y$ with
$y_{s+1}-x\ge(t+1)(y_s-x)$ for all $s$. Then $|Y|\le\bigl(2+(t+1)\ln(1+
\sigma/\Delta)\bigr)^D$.
\end{claim}

\begin{proof}
Write $c_\sigma=2+(t+1)\ln(1+\sigma/\Delta)$. For $D=0$ no point has a
larger point in $Y$, so $|Y|\le1$. Let $D\ge1$, let $y^-$ and $y^+$ be the
least and largest points of $Y$, $s_0=y^+-y^-$, and let $I=[y^-,y^-+s_0/(t+1)]$.
If $x\le y$ are points of $Y\cap I$ and $x-y^-=\delta$, then $y^+-x=s_0-\delta
\ge(t+1)(s_0/(t+1)-\delta)\ge(t+1)(y-x)$. So a sequence as in the
hypothesis inside $Y\cap I$ extends by $y^+$ (if $s_0>0$), and $Y\cap I$
satisfies the hypothesis with $D-1$. The rest $Y\setminus I$ has span at
most $ts_0/(t+1)$. Repeating the split on the rest, after at most
$1+(t+1)\ln(1+\sigma/\Delta)$ splits the span is less than $\Delta$ and at
most one point remains. By induction on $D$, $|Y|\le(c_\sigma-1)
c_\sigma^{D-1}+1\le c_\sigma^D$.
\end{proof}

Apply Claim~\ref{cl:knm-count} to $Y=\{-V_i:1\le i\le N\}$, with span at
most $t$; by Claim~\ref{cl:knm-geom} the hypothesis holds with $D=D_0-1$.
Hence $N\le(2+(t+1)\ln(1+t/\Delta))^{D_0}$, and the number of segments is
at most $2N+3$, which is at most $c_1(1+\log(2/\Delta))^{D_0}$ for a
constant $c_1$ depending on $t$ and $K$. Before the merges triggered by an
arrival, there is at most one more segment.

\paragraph{Resources.} Let $S_t(\Delta)$ bound the items and numbers held
by the procedure for $t$ labels, and let $a$ bound the number of segments.
Per substream, the procedure holds the library, $(a+1)^{O(t)}$ records;
the certificates, one path per segment; at most $2^t$ runs for proper
subsets on the whole stream; and at each of at most $a$ cuts, at most
$t+\sum_S|\Pi_S|\le t+2^tS_{t-1}(\Delta)$ runs for fewer labels. There are
$(K+1)^t$ substreams. Hence $S_t(\Delta)\le(K+1)^t\bigl((a+1)^{O(t)}+
(a+1)(t+2^tS_{t-1}(\Delta)+1)S_{t-1}(\Delta)\bigr)$, which is at most
$c(1+\log(2/\Delta))^c$ by induction. On an arrival, the procedure
evaluates the colors of the arrival against all records and inside all
runs, and then performs at most $a+1$ merges; each test of
case~\ref{knm:merge2} enumerates the full records and computes maximum
colors from the library, and each merge rebuilds the library from the old
one. All of this takes a number of operations polynomial in $a$ and in
the bound for fewer labels. The output list consists of the stored
certificates and the paths formed at the cuts, whose items are held.
\end{proof}

\subsection{The pass}\label{sec:knm-pass}

For every active scale $\Lambda$, every $t\in\{0,1,\dots,\bar t\}$, every
$r\in\mathcal R$, and every repetition index $\rho\in\{1,\dots,c_\zeta\}$,
where $c_\zeta=\lceil(\bar t/\zeta)^{\bar t}\ln(1/\zeta)\rceil$, the
algorithm executes a \emph{run} of the procedure described in this
subsection. Runs share nothing but the stream.

\paragraph{Routing.} In a run with $t\ge1$, every arriving element is
routed independently: to the heavy label $l\in\{1,\dots,t\}$ with
probability $\zeta/t$ for each $l$, and to the light procedure with the
remaining probability $1-\zeta$. If $t=0$, every element is routed to the
light procedure. An element routed to a heavy label is \emph{heavy} in
the run and is never used as a light element; elements routed to the
light procedure with $w(e)\le\tau r$ are \emph{light}, and the other
elements are ignored by the run.

\paragraph{Masses.} A light element $e$ that arrives as the $i$th element
of the stream has \emph{mass}
\begin{equation}\label{eq:knm-mass}
  \mu_e=\max\Bigl\{\frac{w(e)}r,\ \frac\tau{2i^2}\Bigr\},
\end{equation}
where $w(e)/r$ is read as $0$ if $r=0$ (and then $w(e)=0$). Thus
$\mu_e\le\tau$ and $w(e)\le r\mu_e$. For a vector $x$ supported on light
elements let $\mathrm{mass}(x)=\sum_e\mu_ex_e$. The term $\tau/(2i^2)$ gives
elements of weight zero a positive mass while adding at most
$\tau\sum_i1/(2i^2)<\tau$ over all elements.

\paragraph{Histories.} The run maintains a tree of \emph{histories}. A
history consists of
\begin{itemize}
\item a set $P$ of heavy elements, the \emph{taken representatives}, and a
set of \emph{used} labels, initially empty;
\item a \emph{seed} $x\in\{0,p\}^V$ supported on light elements, initially
$0$, a \emph{gain counter} $\phi$, initially $0$, and the
\emph{committed mass}, initially $0$;
\item for every bin $j\in\{0,\dots,\ell-1\}$, of densities $[q_j,q_{j+1})$,
a \emph{current batch}, which records the mass admitted to the bin since
the batch was opened; it is \emph{full} when this mass is at least $b$;
\item the seed $x^0$ at the start of the current \emph{interval}, the
stretch of the stream since the last checkpoint (or since the start of
the run), and the summaries of the interval described below.
\end{itemize}
We write $y=P+x$ for the point that has coordinate one on $P$ and agrees
with $x$ elsewhere. All estimates below are computed by sampling
(Section~\ref{sec:knm-proof}); in the analysis, the \emph{good event}
$\mathcal G$ is that every estimate made by the run has the stated
accuracy.

\paragraph{Light elements.} When a light element $e$ arrives, the history
computes an estimate $\hat a$ of $\partial_eF(y)$ with
$|\hat a-\partial_eF(y)|\le\nu\mu_e\Lambda$ and the \emph{density}
$m_e=\hat a_+/\mu_e$. It then acts as follows.
\begin{enumerate}
\item If $m_e<q_0$, it \emph{ignores} $e$.
\item If $m_e\ge q_\ell$, it \emph{admits} $e$; this is a \emph{high}
admission.
\item If $q_j\le m_e<q_{j+1}$, it admits $e$ into the current batch of bin
$j$ if this batch is not full, and otherwise it \emph{skips} $e$.
\end{enumerate}
Admitting $e$ sets $x_e=p$ and adds $p\mu_em_e$ to $\phi$; an admission into
bin $j$ also adds $p\mu_e$ to the mass of its batch. If $\phi\ge\Lambda$
after an admission, the history \emph{stops}: it ignores the rest of the
stream and keeps $P$ and $x$ for the postprocessing.

\paragraph{Heavy elements.} During an interval $P$ does not change, and
colors are computed against the \emph{frozen} function
\[
  \psi(S)=F\bigl((P+x^0)\vee\ind_S\bigr)\qquad(S\text{ a set of heavy
  elements}).
\]
For every set $\Gamma$ of unused labels, the history runs the procedure of
Lemma~\ref{lem:knm-paths} for the labels $\Gamma$, with empty initial path,
on the heavy elements of the interval whose label is in $\Gamma$, with
prices $w(e)$ and $\Delta=\Delta_W$. For a path $\pi$ let $S_\pi$ be the
set of its items of positive color. The coloring rule computes an estimate
$\hat a$ of $\psi(S_\pi+e)-\psi(S_\pi)=\partial_eF((P+x^0)\vee\ind_{S_\pi})$
with $|\hat a-\partial_eF((P+x^0)\vee\ind_{S_\pi})|\le\nu\Lambda$, and sets
\[
  c_\pi(e)=\min\bigl\{K,\ \lfloor\hat a_+/(\nu\Lambda)\rfloor\bigr\}.
\]
An item of a path with positive color $c$ is \emph{taken}, and $c\nu\Lambda$
is its \emph{recorded gain}; items of color zero serve only for the
comparison of prices. On $\mathcal G$, by~\eqref{eq:knm-marg} and
$\Lambda^*\ge\OPT$, the cap $K$ is never reached on the designated scale.
Hence if $p_s$ is the item of a path $\pi$ at step $s$ and $e'$ is an item
with $c_{\pi_{<s}}(p_s)\ge c_{\pi_{<s}}(e')$, then
\begin{equation}\label{eq:knm-color}
  \partial_{e'}F\bigl((P+x^0)\vee\ind_{S_{\pi_{<s}}}\bigr)
  \le g_s+2\nu\Lambda,\qquad
  \partial_{p_s}F\bigl((P+x^0)\vee\ind_{S_{\pi_{<s}}}\bigr)\ge g_s-\nu\Lambda ,
\end{equation}
where $g_s$ is the recorded gain of $p_s$ ($0$ if its color is $0$); the
second inequality is needed only for taken items.

\paragraph{Checkpoints.} A \emph{checkpoint} occurs right after an
admission that fills a batch or increases $\lfloor\phi/(\vartheta
\Lambda)\rfloor$, unless the history stops, and at the end of the stream;
simultaneous events cause one checkpoint. At a checkpoint the history is
replaced by one child for every combination of the following choices.
\begin{enumerate}
\item A set $\Gamma$ of unused labels and a path $\pi$ on the current list
of the procedure for $\Gamma$ (the empty path if $\Gamma=\varnothing$), such
that $w(P)+w(S_\pi)\le1-r$. The child adds $S_\pi$ to $P$ and marks the
labels of $\Gamma$ as used. We call this the \emph{insertion} of $S_\pi$.
\item A set of full current batches whose masses, added to the committed
mass, give at most $1+2\zeta$. The child \emph{commits} these batches: it
adds their masses to the committed mass and opens a new empty batch in
each of these bins. The admissions of a committed batch stay in the seed;
every other full batch stays full and keeps skipping.
\end{enumerate}
Each child starts a new interval, with $x^0$ the current seed and new
procedures of Lemma~\ref{lem:knm-paths}; the old ones are discarded.

\paragraph{The archive and the output.} The \emph{archive} $\mathcal H$ of
the run is the set of light elements admitted by at least one of its
histories. At the end of the stream, for every leaf history, the run forms
candidate sets by the postprocessing of Section~\ref{sec:knm-completion}.
The algorithm outputs the candidate of largest value over all runs, or the
empty set.

\begin{lemma}\label{lem:knm-size}
In every history, whether or not the estimates are accurate,
\begin{equation}\label{eq:knm-seedmass}
  \mathrm{mass}(x)\le W_c+\ell(1+\zeta^2)b+\zeta+\tau\le W_c+3\zeta
  \le1+6\zeta\le2 ,
\end{equation}
where $W_c\le1+2\zeta$ is the committed mass. A history passes at most
$\chi=(1+2\zeta)/b+\ell+1/\vartheta+2$ checkpoints, and its seed has at
most $(1+4/p)k$ nonzero coordinates. Each run has at most
$(\log(2W))^{c'}$ histories and its archive at most $(k+1)(\log(2W))^{c'}$
elements, where $c'$ depends only on $\zeta$.
\end{lemma}

\begin{proof}
The mass of $x$ consists of the committed batches, the current batches,
each of mass less than $b+p\tau\le(1+\zeta^2)b$ by~\eqref{eq:knm-params},
and the high admissions. A high admission adds at least $p\mu_eq_\ell\ge
p\mu_e\Lambda/\zeta$ to $\phi$, and all high admissions except possibly the
last happen while $\phi<\Lambda$, so their mass is less than $\zeta+p\tau$.
With $\ell b=\zeta$ this gives~\eqref{eq:knm-seedmass}. A filling fills a
batch that is later committed, at most $(1+2\zeta)/b$ of them, or remains
current, at most $\ell$; the counter crosses at most $1/\vartheta$
multiples of $\vartheta\Lambda$ before the history stops; and there is one
checkpoint at the end. For the support, every admitted element has
$w(e)\le r\mu_e$, so the admitted elements weigh at most
$r\,\mathrm{mass}(x)/p\le2/p$; they weigh at most $\tau\le1/2$ each, so
they split into at most $1+4/p$ feasible sets, each of at most $k$
elements. At a checkpoint the number of children is at most
$2^\ell$ times the number of paths on the lists of the at most $2^{\bar t}$
procedures of Lemma~\ref{lem:knm-paths}, which is at most
$c(1+\log(2/\Delta_W))^c$ with $c$ depending on $\bar t$ and $K$; and
$\log(2/\Delta_W)\le1+2\bar t\log W$. The depth of the tree is at most
$\chi$, a constant, which gives the bound on histories, and every
admission belongs to a root-to-leaf path of the tree.
\end{proof}

\subsection{Tracing an optimal set}\label{sec:knm-trace}

Fix the designated scale $\Lambda=\Lambda^*$, the parameters $t=|H|$ and
$r=r^*$ of~\eqref{eq:knm-res}, and number the targets $h_1,\dots,h_t$ in
order of arrival. Call a repetition \emph{successful} if its routing sends
$h_l$ to label $l$ for every $l$; this has probability $(\zeta/t)^t$, so
some repetition succeeds with probability at least $1-\zeta$. We analyze
the first successful repetition, the \emph{designated run}; by
Lemma~\ref{lem:knm-scale} it processes all elements of $O\supseteq Q$.
Let $Z'\subseteq Z$ be the set of elements of $Z$ routed to the light
procedure, and $Q'=H\cup Z'$. Every element of $Z$ weighs at most
$\tau R/2\le\tau r$ by~\eqref{eq:knm-res}, so $Z'$ consists of light
elements, and
\begin{equation}\label{eq:knm-Zmass}
  \mathrm{mass}(Z')\le\frac{w(Z)}r+\tau\le\frac Rr+\tau\le1+2\zeta
\end{equation}
(if $r=0$, then $R=0$ and $\mathrm{mass}(Z')\le\tau$). In this subsection we
assume $\mathcal G$ and select, after the pass, one root-to-leaf path in
the tree of histories of the designated run, the \emph{trace}. It depends
on the whole pass, which is legitimate because the algorithm keeps all
histories, as in Section~\ref{sec:card-trace}.

\paragraph{Heavy choices.} At a checkpoint that ends an interval, let
$\Gamma$ be the set of labels of the targets that arrived in the
interval. These labels are unused on the trace, since a label becomes
used only at the end of the interval in which its target arrives. The
trace chooses a path on the list of the procedure for $\Gamma$ that
represents the tuple of these targets, which exists by
Lemma~\ref{lem:knm-paths} (the empty path if $\Gamma=\varnothing$). Its price
is at most the total weight of these targets, and $w(S_\pi)\le w(\pi)$.
Summing over the intervals, $w(P)\le w(H)=1-R\le1-r$ on the trace, so the
chosen child exists. Let $D$ be the sum of the recorded gains of all items
taken on the trace.

\begin{lemma}\label{lem:knm-base}
At every point of the trace, $F(y)\ge\phi+D-\zeta\Lambda$, where $\phi$,
$D$, and $y$ refer to the current history. In particular, if the traced
history stops, then $F(y)\ge(1-\zeta)\Lambda$.
\end{lemma}

\begin{proof}
On $\mathcal G$, an admitted light element has $m_e\ge q_0=\zeta\Lambda>
\nu\Lambda$, so $\partial_eF(y)\ge\mu_e(m_e-\nu\Lambda)>0$; its admission
raises $F$ by $p\,\partial_eF(y)$, which differs from the increase
$p\mu_em_e$ of $\phi$ by at most $p\mu_e\nu\Lambda$. Over the history these
differences sum to at most $\nu\Lambda\,\mathrm{mass}(x)\le2\nu\Lambda$
by~\eqref{eq:knm-seedmass}. Also, a single increase of $\phi$ is at most
$p\mu_e(\OPT+\nu\Lambda)\le2p\Lambda$ by~\eqref{eq:knm-marg}, so during one
interval $\phi$ increases by at most $\vartheta\Lambda+2p\Lambda$, and the
true gain of the light admissions of the interval is at most
$\vartheta\Lambda+4p\Lambda$.

Consider a nonempty insertion at the end of an interval, with seed $x^0$
at the start and $x^1$ at the end of the interval, and let $P'=P+S_\pi$.
By~\eqref{eq:knm-color} and telescoping in the frozen function,
$F(P'+x^0)-F(P+x^0)$ is at least the sum of the recorded gains of $\pi$
minus $\nu\Lambda$ per taken item. The vector $x^1-x^0$ is $p$ times an
indicator vector of light elements, so~\eqref{eq:knm-concave}
and~\eqref{eq:knm-cover}, with $\mathrm{mass}(x^0)\le2$ and hence
$\E[w(R(x^0))]\le2$, give $F(P'+x^1)\ge(1-p)F(P'+x^0)\ge F(P'+x^0)-6p\Lambda$;
and $F(P+x^1)-F(P+x^0)\le\vartheta\Lambda+4p\Lambda$ by the first paragraph.
Hence the insertion raises $F$ by at least the recorded gains of $\pi$
minus $(\vartheta+10p)\Lambda+|S_\pi|\nu\Lambda$. There are at most $\bar t$
nonempty insertions and at most $\bar t$ taken items, so
$F(y)\ge f(\varnothing)+\phi-2\nu\Lambda+D-\bar t(2\vartheta+\nu)\Lambda
\ge\phi+D-\zeta\Lambda$. If the history stops, then $\phi\ge\Lambda$ and
$D\ge0$.
\end{proof}

\begin{lemma}\label{lem:knm-heavy}
If the traced history does not stop and $y$ is its final point, then
$F(y\vee\ind_{Q'})-F(y\vee\ind_{Z'})\le D+2\bar t\nu\Lambda$.
\end{lemma}

\begin{proof}
Add the targets that are not in $P$ to $y\vee\ind_{Z'}$ one at a time; the
increase of $F$ is the sum of the marginal values $\partial_hF$ at the
intermediate points, and targets in $P$ contribute nothing. Let $h$ be a
target, arriving in an interval with heavy set $P_h$ and initial seed
$x^0_h$, and let $p_s$ be the item at the step of the chosen path $\pi$
with label $\lambda(h)$. Since $\pi$ represents the tuple, $h$ arrives
after the items of $\pi_{<s}$, so $h\notin P_h\cup S_{\pi_{<s}}$, and
$c_{\pi_{<s}}(p_s)\ge c_{\pi_{<s}}(h)$. The point at which $h$ is added
dominates $(P_h+x^0_h)\vee\ind_{S_{\pi_{<s}}}$ coordinatewise, since $P_h\cup
S_{\pi_{<s}}\subseteq P$ and the seed only grows. By
Lemma~\ref{lem:nm-facts}(a) and~\eqref{eq:knm-color}, the marginal value of
$h$ is at most the recorded gain of $p_s$ plus $2\nu\Lambda$. Distinct
targets correspond to distinct items of the chosen paths, and recorded
gains are nonnegative.
\end{proof}

\paragraph{Residuals.} Let $I=Z'\cap\mathcal H$ be the set of elements of
$Z'$ admitted by some history of the run, and call the elements of
$Z'\setminus I$ \emph{tokens}; no history of the run admits a token. Fix an
order of the tokens, and write $T_{<o}$ for the set of tokens before $o$.
For a point $y$ of a history define
\[
  U(y)=F(y\vee\ind_I),\qquad
  \varrho_o(y)=\partial_oF\bigl(y\vee\ind_{I\cup T_{<o}}\bigr)
  \quad(o\in Z'\setminus I).
\]
These are the quantities of Section~\ref{sec:card-residual}, with the seed
replaced by $y$. Since tokens have coordinate zero in every history,
\begin{equation}\label{eq:knm-telescope}
  \sum_o\varrho_o(y)=F(y\vee\ind_{Z'})-U(y),
\end{equation}
and by Lemma~\ref{lem:nm-facts}(a), $\varrho_o(y)\le\partial_oF(y)$, and
$\varrho_o$ is nonincreasing along a history, since insertions and
admissions only raise coordinates.

\begin{lemma}[Drift]\label{lem:knm-drift}
Let $y'$ and $y''$ be points of one history at two times between which
there is no insertion and $\phi$ increases by at most $\vartheta\Lambda$.
Then $\sum_o(\varrho_o(y')-\varrho_o(y''))\le2\vartheta\Lambda$.
\end{lemma}

\begin{proof}
This is Lemma~\ref{lem:card-drift} with masses. By~\eqref{eq:knm-telescope}
the sum equals $[U(y'')-U(y')]+[F(y'\vee\ind_{Z'})-F(y''\vee\ind_{Z'})]$.
An admission of $e$ at a point $y$ raises $U$ by $0$ if $e\in I$, and
otherwise by $p\,\partial_eF(y\vee\ind_I)\le p\,\partial_eF(y)$, its true
gain, which is positive; so the first bracket is at most $\vartheta\Lambda+
2\nu\Lambda$, as in the proof of Lemma~\ref{lem:knm-base}. For the second,
$y''\vee\ind_{Z'}=y'\vee\ind_{Z'}+p\ind_A$ for the set $A$ of elements
outside $Z'$ admitted in between, so by~\eqref{eq:knm-concave}
and~\eqref{eq:knm-cover} the bracket is at most $pF(y'\vee\ind_{Z'})\le
7p\Lambda$. The total is at most $(\vartheta+9\nu)\Lambda\le2\vartheta
\Lambda$.
\end{proof}

\begin{lemma}[Skipped tokens]\label{lem:knm-skip}
If a history skips a token $o$ in bin $j$ at a point $y$, then
$\varrho_o(y')\le(1+2\zeta)q_j\mu_o$ for $y$ and every later point $y'$ of
the history.
\end{lemma}

\begin{proof}
The density satisfies $m_o<q_{j+1}=(1+\zeta)q_j$, so $\varrho_o(y)\le
\partial_oF(y)\le\mu_o(m_o+\nu\Lambda)<\mu_o((1+\zeta)q_j+\zeta q_j)$, using
$\nu\Lambda\le\zeta^2\Lambda=\zeta q_0$; and $\varrho_o$ is nonincreasing.
\end{proof}

\paragraph{Light choices.} The trace selects commitments as in
Section~\ref{sec:card-trace}, with masses in place of counts. Tokens start
\emph{uncharged}, and a charged token stays charged. A token is
\emph{outstanding} for bin $j$ if the traced history skipped it in bin $j$
and it is still uncharged. At every checkpoint of the trace, after the
insertion, the full bins are inspected in the order $j=0,\dots,\ell-1$, at
the current point $y$. For bin $j$, a token is \emph{eligible} if it is
uncharged and $\varrho_o(y)\le(1+3\zeta)q_j\mu_o$; this refers to all
tokens, including those that have not yet arrived. Let $\beta$ be the mass
of the full current batch of bin $j$, so $b\le\beta\le(1+\zeta^2)b$. If the
eligible tokens have total mass at least $\beta$, the trace commits bin
$j$: it charges all tokens outstanding for bin $j$ (they are eligible by
Lemma~\ref{lem:knm-skip}) and, if their mass is less than $\beta$, further
eligible tokens until the charged mass is at least $\beta$. The trace
continues in the child that commits exactly the bins committed in this
way, and whose insertion was chosen above.

\begin{lemma}\label{lem:knm-legal}
The trace is a path in the tree of histories, and every point $y=P+x$ on
it satisfies
\begin{equation}\label{eq:knm-room}
  \mathrm{mass}(x)+\mathrm{mass}(\ind_I)\le1+6\zeta .
\end{equation}
\end{lemma}

\begin{proof}
Every commitment charges tokens of total mass at least the mass of the
committed batch, and each token is charged at most once, so the committed
mass on the trace is at most the mass of the tokens, which is
$\mathrm{mass}(Z')-\mathrm{mass}(\ind_I)\le1+2\zeta-\mathrm{mass}(\ind_I)$
by~\eqref{eq:knm-Zmass}. This respects the limit $1+2\zeta$ of the
branching rule, and~\eqref{eq:knm-seedmass} gives~\eqref{eq:knm-room}.
\end{proof}

\begin{lemma}\label{lem:knm-key}
At every checkpoint of the trace, when a full bin $j$ is inspected, the
tokens outstanding for it have total mass less than $\beta+\zeta b$, where
$\beta$ is the mass of its current batch. Hence every committed batch is
charged tokens of total mass at most $(1+\zeta)\beta$.
\end{lemma}

\begin{proof}
The proof of Lemma~\ref{lem:card-key} applies with masses; we give it with
the changes. Let $t_2$ be the checkpoint and $t_1$ the previous checkpoint
of the trace (if there is none, the batch was opened at the start of the
run and Case~1 below applies). Skips in bin $j$ happen only while its
current batch is full, and opening a batch by a commitment charges all
tokens outstanding for the bin.

\emph{Case 1: right after $t_1$, the current batch of bin $j$ was not
full.} Then it was filled by the admission that caused $t_2$. Since it was
opened, bin $j$ skipped nothing, so no token is outstanding.

\emph{Case 2: right after $t_1$, the current batch was full.} Then the
trace did not commit bin $j$ at $t_1$, so the tokens eligible for bin $j$
at its inspection at $t_1$ had mass less than $\beta$. Let $A_1$ be the
tokens outstanding at $t_2$ that were eligible at $t_1$, and $A_2$ the
rest; then $\mathrm{mass}(\ind_{A_1})<\beta$. A token skipped in bin $j$
before $t_1$ satisfied $\varrho_o\le(1+2\zeta)q_j\mu_o$ at $t_1$, by
Lemma~\ref{lem:knm-skip}, so it lies in $A_1$ if it is still outstanding.
So every $o\in A_2$ was skipped at a time $t_o$ after $t_1$ and before the
event that caused $t_2$; at $t_1$, after the insertion, $\varrho_o>(1+3\zeta)
q_j\mu_o$, and at $t_o$, $\varrho_o\le(1+2\zeta)q_j\mu_o$. Let $t^*$ be the
latest $t_o$. Between the inspection at $t_1$ and $t^*$ there is no
checkpoint, hence no insertion, and $\phi$ crosses no multiple of
$\vartheta\Lambda$, so it increases by less than $\vartheta\Lambda$. Since
residuals are nonincreasing, Lemma~\ref{lem:knm-drift} gives
\[
  \zeta q_0\,\mathrm{mass}(\ind_{A_2})
  <\sum_{o\in A_2}\bigl(\varrho_o(y_{t_1})-\varrho_o(y_{t_o})\bigr)
  \le\sum_o\bigl(\varrho_o(y_{t_1})-\varrho_o(y_{t^*})\bigr)\le
  2\vartheta\Lambda ,
\]
where $y_s$ is the point at time $s$. With $q_0=\zeta\Lambda$
and~\eqref{eq:knm-params}, $\mathrm{mass}(\ind_{A_2})<2\vartheta/\zeta^2\le
\zeta b$.

A commitment charges the outstanding tokens, of mass less than
$\beta+\zeta b$, and adds further tokens only while the charged mass is
below $\beta$, each of mass at most $\tau\le\zeta^2b$. In both cases the
charged mass is at most $\beta+\zeta b\le(1+\zeta)\beta$.
\end{proof}

At the end of the stream, if the traced history has not stopped, we
charge the tokens outstanding for each full uncommitted bin to its
current batch, the \emph{terminal} batch of the bin. By
Lemma~\ref{lem:knm-key}, applied to the checkpoint at the end, a terminal
batch of mass $\beta$ is charged mass less than $(1+\zeta)\beta$. A bin whose
current batch is not full at the end has no outstanding tokens, as in
Case~1.

\begin{lemma}\label{lem:knm-two}
If the traced history does not stop and $y=P+x$ is its final point, then
\[
  F(y)+U(y)\ge(1-p)f(P\cup Q')-9\zeta\Lambda .
\]
\end{lemma}

\begin{proof}
We bound the final residuals of the tokens, as in
Lemma~\ref{lem:card-accounting}.
\begin{itemize}
\item A token charged to a committed or terminal batch of bin $j$ was
eligible or outstanding when it was charged, so $\varrho_o(y)\le(1+3\zeta)
q_j\mu_o$.
\item An uncharged token arrived during the run, by
Lemma~\ref{lem:knm-scale}, and was neither admitted nor skipped, since
skipped tokens are charged by the end. So it was ignored, with
$m_o<q_0$, and $\varrho_o(y)\le\mu_o(m_o+\nu\Lambda)<\mu_o(\zeta+\nu)
\Lambda$.
\end{itemize}
A committed or terminal batch of bin $j$ and mass $\beta$ consists of
admissions with densities at least $q_j$, so it contributed at least
$q_j\beta$ to $\phi$; it is charged tokens of mass at most $(1+\zeta)\beta$;
and every token is charged at most once. With~\eqref{eq:knm-Zmass},
\[
  \sum_o\varrho_o(y)\le(1+3\zeta)(1+\zeta)\phi+(\zeta+\nu)(1+2\zeta)\Lambda
  \le(1+5\zeta)\phi+2\zeta\Lambda .
\]
By~\eqref{eq:knm-telescope} and Lemma~\ref{lem:knm-heavy},
$F(y\vee\ind_{Q'})\le U(y)+(1+5\zeta)\phi+2\zeta\Lambda+D+2\bar t\nu\Lambda$.
Lemma~\ref{lem:knm-base} gives $\phi+D\le F(y)+\zeta\Lambda$, and $\phi<
\Lambda$ since the history did not stop. Finally $F(y\vee\ind_{Q'})\ge
(1-p)f(P\cup Q')$ by Lemma~\ref{lem:nm-facts}(c), since the coordinates of
$y$ outside $P\cup Q'$ are at most $p$.
\end{proof}

\subsection{Completion and rounding}\label{sec:knm-completion}

\paragraph{Rounding.} The following lemma turns a fractional point into a
feasible set; it replaces Lemma~\ref{lem:nm-facts}(d) for a knapsack
constraint.

\begin{lemma}\label{lem:knm-round}
Consider a run with residual guess $r$, a set $P$ of heavy elements with
$w(P)\le1-r$, and a vector $z\in[0,1]^V$ supported on light elements with
$\mathrm{mass}(z)\le1+6\zeta$. A random set $S\supseteq P$ of elements of
$P$ and of the support of $z$, with $w(S)\le1$ on every outcome and
$\E[f(S)]\ge\gamma F(P+z)$, can be computed in polynomial time.
\end{lemma}

\begin{proof}
Let $z^0=\gamma z$, so $\mathrm{mass}(z^0)\le1-\tau$, and $F(P+z^0)\ge\gamma
F(P+z)$ by concavity on the segment from $P$ to $P+z$ and $F\ge0$. While
two coordinates $i,j$ of the current point $z'$ are fractional, move along
the direction $\mu_j\ind_i-\mu_i\ind_j$, which preserves mass, to one of the
two points where a coordinate of $i$ or $j$ becomes $0$ or $1$, choosing
each endpoint with the probability that preserves the expectation of the
point. By convexity along this direction (Section~\ref{sec:knm-prelim}),
the expectation of $F(P+z')$ does not decrease. When at most one
coordinate is fractional, round it to $1$ with probability equal to its
value and to $0$ otherwise; by multilinearity this preserves the
expectation of $F$, and it raises the mass by at most $\tau$. The final
light set $L$ has mass at most $1$, so $w(L)\le r\,\mathrm{mass}(\ind_L)\le
r$, and $S=P\cup L$ satisfies $w(S)\le1$.
\end{proof}

\paragraph{Postprocessing.} Consider a run and one of its leaf histories,
with final heavy set $P$, seed $x$, and point $y=P+x$. The run rounds
$x$ by Lemma~\ref{lem:knm-round}, which applies by~\eqref{eq:knm-seedmass},
and the result is a candidate. If the history did not stop and $\mathcal
H\ne\varnothing$, it also computes a completion. Let
\[
  g(S)=F(y\vee\ind_S)\quad(S\subseteq\mathcal H),\qquad
  G_y(v)=F\bigl(y+(\ind-y)\circ v\bigr)\quad(v\in[0,1]^{\mathcal H}),
\]
where $\circ$ is the coordinatewise product. As in
Section~\ref{sec:card-alg}, $g$ is nonnegative submodular and $G_y$ is its multilinear extension. Let
\[
  \mathcal Q=\bigl\{v\in[0,1]^{\mathcal H}:\mathrm{mass}(v)\le1+6\zeta-
  \mathrm{mass}(x)\bigr\},
\]
which contains $0$ by~\eqref{eq:knm-seedmass}. The run applies online
gradient ascent (Lemma~\ref{lem:oga}) on $\mathcal Q$ with the field
$d(\cdot)$ of Lemma~\ref{lem:comparison} for $g$ and $\omega=1$: starting
from $P_1=0$, it sets $P_{s+1}$ to the projection of $P_s+\eta_{\rm
o}\hat d_s$ onto $\mathcal Q$, for $s=1,\dots,T$, where $\hat d_s$ is an
unbiased estimate of $d(P_s)$ computed with fresh random samples. Each
quantity $\ell_j$ and $h_j$ in the field is a derivative of $G_y$,
that is, $1-y_j$ times a derivative of $F$ at a point supported on
$P\cup\mathcal H$, and $(1-y_j)(f(R+j)-f(R-j))$ for a single random set
$R$ drawn from that point is an unbiased estimate. The projection of a
point $a'$ onto $\mathcal Q$ is the point with coordinates
$\min\{1,\max\{0,a'_j-\lambda\mu_j\}\}$ for the least $\lambda\ge0$ that meets
the mass bound; this follows from the optimality conditions of the
separable convex program, and $\lambda$ is found exactly by sorting the
breakpoints. The run draws a round $s^\circ$ uniformly from
$\{1,\dots,T\}$, sets $v=v(P_{s^\circ})$, so $v_j=(P_{s^\circ})_j/(1+
(P_{s^\circ})_j)$, and $z=x+(\ind-x)\circ v$, and rounds $z$ by
Lemma~\ref{lem:knm-round}; this is a second candidate. Since $v\le
P_{s^\circ}\in\mathcal Q$, $\mathrm{mass}(z)\le\mathrm{mass}(x)+\mathrm{mass}(v)
\le1+6\zeta$, so the lemma applies, and $F(P+z)=G_y(v)$.

Let $a=|\mathcal H|$. The scale $\Lambda$ of the run is active at the
end, so $M_n\le\Lambda$, and every value of $f$ on a subset $X$ of
$P\cup\mathcal H$ lies in $[0,(|X|+1)M_n]\subseteq[0,(a+\bar t+1)\Lambda]$, so every
coordinate of $\hat d_s$ has absolute value at most $(a+\bar t+1)\Lambda$
and $\|\hat d_s\|_2\le L_{\rm o}:=\sqrt a\,(a+\bar t+1)\Lambda$. The run uses
$T=\lceil(2a(a+\bar t+1)/\zeta)^2\rceil$ and $\eta_{\rm o}=\sqrt a/(L_{\rm
o}\sqrt T)$.

\begin{lemma}\label{lem:knm-completion}
Condition on the pass, on the designated run, and assume $\mathcal G$ and
that the traced history does not stop. If $\mathcal H\ne\varnothing$, the
completion of the traced leaf satisfies $\tfrac94\E[G_y(v)]\ge
F(y)+U(y)-\zeta\Lambda$, the expectation being over the postprocessing.
\end{lemma}

\begin{proof}
By Lemma~\ref{lem:knm-legal}, $\ind_I\in\mathcal Q$. Lemma~\ref{lem:oga},
with exact projections and the choice of $\eta_{\rm o}$ and $T$, gives
$\frac1T\sum_s\hat d_s\cdot(\ind_I-P_s)\le2L_{\rm o}\sqrt{a/T}\le\zeta
\Lambda$ on every outcome. Given the pass and $P_1,\dots,P_s$, the estimate
$\hat d_s$ has expectation $d(P_s)$, and $\ind_I$ is fixed, so
$\frac1T\sum_s\E[d(P_s)\cdot(\ind_I-P_s)]\le\zeta\Lambda$. By
Lemma~\ref{lem:comparison} with $\omega=1$, $D(1)=9/4$, and $o=\ind_I$, for
every $s$,
\[
  \tfrac94\,G_y(v(P_s))\ge g(I)+g(\varnothing)-d(P_s)\cdot(\ind_I-P_s)
  =U(y)+F(y)-d(P_s)\cdot(\ind_I-P_s).
\]
Averaging over $s$ proves the lemma.
\end{proof}

\subsection{Proof of Theorem~\ref{thm:knm-alg}}\label{sec:knm-proof}

\paragraph{Estimates.} Every estimate of the pass is the average of
independent samples $f(A+e)-f(A-e)$, where $A$ is a random set of held
elements drawn from the relevant point and $e$ is the current arrival. At
arrival $i$, on an active scale, every value of $f$ on a set $X$ of
elements that have arrived lies in $[0,(|X|+1)M_i]\subseteq[0,(|X|+1)
\Lambda]$. The $j$th estimate of a run is required to have accuracy
$\delta\ge\nu\tau\Lambda/(2i^2)$ (light) or $\delta=\nu\Lambda$ (heavy). By
Hoeffding's inequality~\cite{Hoe63}, $\lceil2(h+2)^2\Lambda^2\delta^{-2}
\ln(4j^2/\zeta)\rceil$ samples, where $h$ is the number of held elements,
give this accuracy except with probability $\zeta/(2j^2)$, even conditioned
on everything that happened before. A union bound over $j$ gives
$\Pr[\mathcal G]\ge1-\zeta$ for the designated run, conditioned on its
routing.

\paragraph{The guarantee.} Fix the designated scale and parameters.
Conditioned on the event that some repetition succeeds, consider the
first successful one. Success depends only on the routing of the targets,
so in this repetition every element outside $H$ is still routed to a heavy
label with probability at most $\zeta$, independently of the targets, and
the estimates use fresh randomness. On $\mathcal G$ let $P$ be the final
heavy set of the trace (with fixed tie rules), and on the complement of
$\mathcal G$ let $P=\varnothing$. Then $P$ is feasible, $Q'$ is feasible,
and every element outside $Q$ belongs to $P$ with probability at most
$\zeta$, since it must be routed to a heavy label.

Lemma~\ref{lem:knm-damage} applied to $a(S)=f(Q\cup S)$ and $D=P\setminus
Q$ gives $\E[f(Q\cup P)]\ge(1-\zeta)f(Q)$. Every element of $Z$ belongs to
$Z'$ with probability at least $1-\zeta$, every target belongs to $Q'$, and $f$ is monotone on subsets of $Q$, so
ordering $Q$ and summing the nonnegative marginal values of the elements
of $Q'$ on their predecessors in $Q$ gives $\E[f(Q')]\ge(1-\zeta)f(Q)$.
Submodularity and monotonicity on subsets of $Q$ give, pointwise,
$f(Q'\cup P)+f(Q)\ge f(Q\cup P)+f(Q'\cup(P\cap Q))\ge f(Q\cup P)+f(Q')$.
With Lemma~\ref{lem:knm-split},
\begin{equation}\label{eq:knm-damage}
  \E[f(Q'\cup P)]\ge(1-2\zeta)f(Q)\ge(1-2\zeta)^2\OPT,\qquad
  f(Q'\cup P)\le f(Q')+f(P)\le2\OPT .
\end{equation}

Assume $\mathcal G$ and condition on the pass. If the traced history
stops, its seed candidate has expected value at least $\gamma F(y)\ge
\gamma(1-\zeta)\Lambda\ge(1-8\zeta)\OPT\ge\frac49f(Q'\cup P)$, by
Lemmas~\ref{lem:knm-base} and~\ref{lem:knm-round}
and~\eqref{eq:knm-damage}. Otherwise, by Lemmas~\ref{lem:knm-round},
\ref{lem:knm-completion}, and~\ref{lem:knm-two}, the completion candidate
has expected value at least
\[
  \gamma\,\E[G_y(v)]\ge\tfrac49\gamma\bigl((1-p)f(P\cup Q')-10\zeta
  \Lambda\bigr)\ge\tfrac49f(P\cup Q')-16\zeta\OPT ,
\]
using $\gamma(1-p)\ge1-8\zeta$, $\Lambda<2\OPT$, and $f(P\cup Q')\le2\OPT$.
If $\mathcal H=\varnothing$, then $I=\varnothing$, $U(y)=F(y)$, and the seed
candidate gives $\gamma F(y)\ge\frac\gamma2((1-p)f(P\cup Q')-9\zeta\Lambda)$,
which is at least the same bound (if $(1-p)f(P\cup Q')<9\zeta\Lambda$, that
bound is negative). The output is at least as good as every
candidate. Off $\mathcal G$ the output is nonnegative and
$\frac49f(Q'\cup P)\le\frac89\OPT$, which costs at most $\frac89\zeta\OPT$
in expectation. Taking expectations with~\eqref{eq:knm-damage} and then
accounting for the probability $1-\zeta$ of success,
\[
  \E[f(S)]\ge(1-\zeta)\Bigl(\tfrac49(1-2\zeta)^2-16\zeta-\tfrac89\zeta\Bigr)
  \OPT\ge\Bigl(\tfrac49-20\zeta\Bigr)\OPT\ge\Bigl(\tfrac49-\eps\Bigr)\OPT .
\]
Every candidate is feasible on every outcome by Lemma~\ref{lem:knm-round},
whether or not the estimates are accurate.

\paragraph{Resources.} At arrival $i$ there are $O(\log(i/\zeta))$ active
scales, and for each of them $(\bar t+1)|\mathcal R|c_\zeta=O_\zeta(\log
(2W))$ runs. By Lemma~\ref{lem:knm-size} a run has $(\log(2W))^{c'}$
histories, each storing at most $\bar t$ taken representatives, a seed
with $O_\zeta(k)$ nonzero coordinates (with $x^0$ stored as a prefix of
the list of admissions), $O_\zeta(1)$ numbers, and at most $2^{\bar t}$
procedures of Lemma~\ref{lem:knm-paths}, each holding $(\log(2W))^{O_\zeta(1)}$
items and numbers; the archive has $(k+1)(\log(2W))^{c'}$ elements. In
total the algorithm stores $c_\eps(k+1)\log^{c_\eps}(2nW)$ elements and
numbers for a constant $c_\eps$. On an arrival, each history makes one light
estimate or, through Lemma~\ref{lem:knm-paths}, $(\log(2W))^{O_\zeta(1)}$
heavy estimates; colors of the current arrival are cached within each
procedure. Each estimate uses a number of samples polynomial in $i$, the
memory, $1/\zeta$, and $\log j$, where $j$ is polynomial in $n$ and $\log
W$. The postprocessing uses, for each run and leaf, $T=\poly(n,\log W)$
rounds with $O(a)$ samples each, followed by the rounding and exact
evaluations of the candidates, and can be carried out leaf by leaf. Hence
the numbers of queries and operations are polynomial in $n$ and $\log W$
for fixed $\eps$. The algorithm uses $i$, the index of the current
arrival, but neither $n$ nor $k$. All queries are on sets of held
elements, possibly with the current arrival. This proves
Theorem~\ref{thm:knm-alg}, and hence Theorem~\ref{thm:knap-nm}(c). \qed

\section*{AI use statement}
The results of this paper were obtained with extensive use of AI systems
(Claude Opus 5.5, GPT-6.2 Astra, and GPT-6.3 Astra), which proposed and checked proofs under
the direction of the authors. In addition, the results on multiple passes,
Theorems~\ref{thm:mp-alg} and~\ref{thm:mp-lower}, have been formally
verified in the Lean proof assistant, as has a weaker form of
Theorem~\ref{thm:onepass} with the bound $0.31857$ in place of $\rhostar$,
obtained from an earlier version of our construction with a numerical
certificate; the formal proofs were written with GPT-6.2 Astra.
Theorem~\ref{thm:onepass} itself, the knapsack results of
Theorems~\ref{thm:knap} and~\ref{thm:knap-nm}, and the results on objectives that are
not monotone, Theorems~\ref{thm:nm-alg}, \ref{thm:nm-transfer},
and~\ref{thm:nm-card} and Corollary~\ref{thm:nm-hard}, have not been
formally verified. These systems were also used, through detailed
prompts from the authors, to write and revise the manuscript. The authors
directed the work and are responsible for the arguments and their
presentation.

\bibliographystyle{abbrvnat}
\bibliography{refs}

@article{FLNSZ22,
  author        = {Moran Feldman and Paul Liu and Ashkan Norouzi-Fard and Ola Svensson and Rico Zenklusen},
  title         = {Streaming Submodular Maximization Under Matroid Constraints},
  journal       = {Mathematics of Operations Research},
  volume        = {51},
  number        = {1},
  pages         = {299--332},
  year          = {2026},
  doi           = {10.1287/moor.2023.0276},
  eprint        = {2107.07183},
  archivePrefix = {arXiv},
  note          = {Preliminary version in ICALP 2022, LIPIcs vol.~229, 59:1--59:20, doi:10.4230/LIPIcs.ICALP.2022.59}
}

@article{CK15,
  author  = {Amit Chakrabarti and Sagar Kale},
  title   = {Submodular Maximization Meets Streaming: Matchings, Matroids, and More},
  journal = {Mathematical Programming},
  volume  = {154},
  number  = {1--2},
  pages   = {225--247},
  year    = {2015},
  doi     = {10.1007/s10107-015-0900-7},
  note    = {Preliminary version in IPCO 2014, LNCS vol.~8494, pp.~210--221}
}

@inproceedings{BMKK14,
  author    = {Ashwinkumar Badanidiyuru and Baharan Mirzasoleiman and Amin Karbasi and Andreas Krause},
  title     = {Streaming Submodular Maximization: Massive Data Summarization on the Fly},
  booktitle = {Proceedings of the 20th {ACM} {SIGKDD} International Conference on Knowledge Discovery and Data Mining ({KDD})},
  pages     = {671--680},
  year      = {2014},
  doi       = {10.1145/2623330.2623637}
}

@article{FNSZ20,
  author        = {Moran Feldman and Ashkan Norouzi-Fard and Ola Svensson and Rico Zenklusen},
  title         = {The One-Way Communication Complexity of Submodular Maximization with Applications to Streaming and Robustness},
  journal       = {Journal of the {ACM}},
  volume        = {70},
  number        = {4},
  pages         = {1--52},
  year          = {2023},
  doi           = {10.1145/3588564},
  eprint        = {2003.13459},
  archivePrefix = {arXiv},
  note          = {Preliminary version in STOC 2020, pp.~1363--1374}
}

@article{HKMY22,
  author        = {Chien-Chung Huang and Naonori Kakimura and Simon Mauras and Yuichi Yoshida},
  title         = {Approximability of Monotone Submodular Function Maximization under Cardinality and Matroid Constraints in the Streaming Model},
  journal       = {SIAM Journal on Discrete Mathematics},
  volume        = {36},
  number        = {1},
  pages         = {355--382},
  year          = {2022},
  doi           = {10.1137/20M1357317},
  eprint        = {2002.05477},
  archivePrefix = {arXiv}
}

@article{CHJKT18,
  author        = {T.-H. Hubert Chan and Zhiyi Huang and Shaofeng H.-C. Jiang and Ning Kang and Zhihao Gavin Tang},
  title         = {Online Submodular Maximization with Free Disposal},
  journal       = {{ACM} Transactions on Algorithms},
  volume        = {14},
  number        = {4},
  pages         = {1--29},
  year          = {2018},
  doi           = {10.1145/3242770},
  eprint        = {1610.07770},
  archivePrefix = {arXiv},
  note          = {Preliminary version in SODA 2017 as ``Online Submodular Maximization with Free Disposal: Randomization Beats 1/4 for Partition Matroids'', pp.~1204--1223}
}

@article{MV19,
  author  = {Andrew McGregor and Hoa T. Vu},
  title   = {Better Streaming Algorithms for the Maximum Coverage Problem},
  journal = {Theory of Computing Systems},
  volume  = {63},
  number  = {7},
  pages   = {1595--1619},
  year    = {2019},
  doi     = {10.1007/s00224-018-9878-x},
  note    = {Preliminary version in ICDT 2017, LIPIcs vol.~68, 22:1--22:18}
}

@inproceedings{NTMZMS18,
  author    = {Ashkan Norouzi-Fard and Jakub Tarnawski and Slobodan Mitrovi{\'c} and Amir Zandieh and Aidasadat Mousavifar and Ola Svensson},
  title     = {Beyond 1/2-Approximation for Submodular Maximization on Massive Data Streams},
  booktitle = {Proceedings of the 35th International Conference on Machine Learning ({ICML})},
  series    = {Proceedings of Machine Learning Research},
  volume    = {80},
  pages     = {3829--3838},
  publisher = {PMLR},
  year      = {2018},
  url       = {https://proceedings.mlr.press/v80/norouzi-fard18a.html}
}

@article{HK22,
  author        = {Chien-Chung Huang and Naonori Kakimura},
  title         = {Multi-Pass Streaming Algorithms for Monotone Submodular Function Maximization},
  journal       = {Theory of Computing Systems},
  volume        = {66},
  number        = {1},
  pages         = {354--394},
  year          = {2022},
  doi           = {10.1007/s00224-021-10065-6},
  eprint        = {1802.06212},
  archivePrefix = {arXiv}
}

@misc{BFLS26,
  author        = {Niv Buchbinder and Moran Feldman and Siyue Liu and Sherry Sarkar},
  title         = {Semi-Streaming Algorithms for Submodular Maximization under Random Arrival Order},
  year          = {2026},
  eprint        = {2605.14296},
  archivePrefix = {arXiv},
  howpublished  = {arXiv:2605.14296}
}

@misc{HMY26,
  author        = {MohammadTaghi Hajiaghayi and Morteza Monemizadeh and Xinchen Yang},
  title         = {The Complexity of Submodular Matching in One-Pass Streams},
  year          = {2026},
  eprint        = {2611.35129},
  archivePrefix = {arXiv},
  howpublished  = {arXiv:2611.35129}
}

@inproceedings{FNSZ22b,
  author        = {Moran Feldman and Ashkan Norouzi-Fard and Ola Svensson and Rico Zenklusen},
  title         = {Submodular Maximization Subject to Matroid Intersection on the Fly},
  booktitle     = {30th Annual European Symposium on Algorithms ({ESA} 2022)},
  series        = {LIPIcs},
  volume        = {244},
  pages         = {52:1--52:14},
  publisher     = {Schloss Dagstuhl -- Leibniz-Zentrum f{\"u}r Informatik},
  year          = {2022},
  doi           = {10.4230/LIPIcs.ESA.2022.52},
  eprint        = {2204.05154},
  archivePrefix = {arXiv}
}

@inproceedings{HTW21,
  author        = {Chien-Chung Huang and Theophile Thiery and Justin Ward},
  title         = {Improved Multi-Pass Streaming Algorithms for Submodular Maximization with Matroid Constraints},
  booktitle     = {Approximation, Randomization, and Combinatorial Optimization. Algorithms and Techniques ({APPROX/RANDOM} 2020)},
  series        = {LIPIcs},
  volume        = {176},
  pages         = {62:1--62:19},
  publisher     = {Schloss Dagstuhl -- Leibniz-Zentrum f{\"u}r Informatik},
  year          = {2020},
  doi           = {10.4230/LIPIcs.APPROX/RANDOM.2020.62},
  eprint        = {2102.09679},
  archivePrefix = {arXiv}
}

@inproceedings{LW21,
  author    = {Roie Levin and David Wajc},
  title     = {Streaming Submodular Matching Meets the Primal-Dual Method},
  booktitle = {Proceedings of the 2021 {ACM-SIAM} Symposium on Discrete Algorithms ({SODA})},
  pages     = {1914--1933},
  year      = {2021},
  doi       = {10.1137/1.9781611976465.114}
}

@article{AEFNS22,
  author  = {Naor Alaluf and Alina Ene and Moran Feldman and Huy L. Nguyen and Andrew Suh},
  title   = {An Optimal Streaming Algorithm for Submodular Maximization with a Cardinality Constraint},
  journal = {Mathematics of Operations Research},
  volume  = {47},
  number  = {4},
  pages   = {2667--2690},
  year    = {2022},
  doi     = {10.1287/moor.2021.1224},
  note    = {Preliminary version in ICALP 2020}
}

@article{KMVV15,
  author  = {Ravi Kumar and Benjamin Moseley and Sergei Vassilvitskii and Andrea Vattani},
  title   = {Fast Greedy Algorithms in {MapReduce} and Streaming},
  journal = {{ACM} Transactions on Parallel Computing},
  volume  = {2},
  number  = {3},
  pages   = {1--22},
  year    = {2015},
  doi     = {10.1145/2809814},
  note    = {Preliminary version in SPAA 2013, pp.~1--10}
}

@inproceedings{CGQ15,
  author    = {Chandra Chekuri and Shalmoli Gupta and Kent Quanrud},
  title     = {Streaming Algorithms for Submodular Function Maximization},
  booktitle = {Automata, Languages, and Programming -- 42nd International Colloquium ({ICALP} 2015), Part {I}},
  series    = {Lecture Notes in Computer Science},
  volume    = {9134},
  pages     = {318--330},
  publisher = {Springer},
  year      = {2015},
  doi       = {10.1007/978-3-662-47672-7_26}
}

@incollection{FNW78,
  author    = {Marshall L. Fisher and George L. Nemhauser and Laurence A. Wolsey},
  title     = {An Analysis of Approximations for Maximizing Submodular Set Functions---{II}},
  booktitle = {Polyhedral Combinatorics},
  series    = {Mathematical Programming Study},
  volume    = {8},
  pages     = {73--87},
  publisher = {Springer},
  year      = {1978},
  doi       = {10.1007/BFb0121195}
}

@article{NW78,
  author  = {George L. Nemhauser and Laurence A. Wolsey},
  title   = {Best Algorithms for Approximating the Maximum of a Submodular Set Function},
  journal = {Mathematics of Operations Research},
  volume  = {3},
  number  = {3},
  pages   = {177--188},
  year    = {1978},
  doi     = {10.1287/moor.3.3.177}
}

@article{CCPV11,
  author  = {Gruia Calinescu and Chandra Chekuri and Martin P{\'a}l and Jan Vondr{\'a}k},
  title   = {Maximizing a Monotone Submodular Function Subject to a Matroid Constraint},
  journal = {SIAM Journal on Computing},
  volume  = {40},
  number  = {6},
  pages   = {1740--1766},
  year    = {2011},
  doi     = {10.1137/080733991},
  note = {Preliminary version in IPCO 2007}
}

@article{FW14,
  author  = {Yuval Filmus and Justin Ward},
  title   = {Monotone Submodular Maximization over a Matroid via Non-Oblivious Local Search},
  journal = {SIAM Journal on Computing},
  volume  = {43},
  number  = {2},
  pages   = {514--542},
  year    = {2014},
  doi     = {10.1137/130920277},
  note = {Preliminary version in FOCS 2012}
}

@article{Feige98,
  author  = {Uriel Feige},
  title   = {A Threshold of $\ln n$ for Approximating Set Cover},
  journal = {Journal of the {ACM}},
  volume  = {45},
  number  = {4},
  pages   = {634--652},
  year    = {1998},
  doi     = {10.1145/285055.285059}
}

@inproceedings{LLV20,
  author        = {Wenzheng Li and Paul Liu and Jan Vondr{\'a}k},
  title         = {A Polynomial Lower Bound on Adaptive Complexity of Submodular Maximization},
  booktitle     = {Proceedings of the 52nd Annual {ACM} {SIGACT} Symposium on Theory of Computing ({STOC})},
  pages         = {140--152},
  year          = {2020},
  doi           = {10.1145/3357713.3384311},
  eprint        = {2002.09130},
  archivePrefix = {arXiv}
}

@inproceedings{Kap21,
  author        = {Michael Kapralov},
  title         = {Space Lower Bounds for Approximating Maximum Matching in the Edge Arrival Model},
  booktitle     = {Proceedings of the 2021 {ACM-SIAM} Symposium on Discrete Algorithms ({SODA})},
  pages         = {1874--1893},
  year          = {2021},
  doi           = {10.1137/1.9781611976465.112},
  eprint        = {2103.11669},
  archivePrefix = {arXiv}
}

@article{Hoe63,
  author  = {Wassily Hoeffding},
  title   = {Probability Inequalities for Sums of Bounded Random Variables},
  journal = {Journal of the American Statistical Association},
  volume  = {58},
  number  = {301},
  pages   = {13--30},
  year    = {1963},
  doi     = {10.1080/01621459.1963.10500830}
}

@inproceedings{KKT03,
  author    = {David Kempe and Jon M. Kleinberg and {\'E}va Tardos},
  title     = {Maximizing the Spread of Influence through a Social Network},
  booktitle = {Proceedings of the Ninth {ACM} {SIGKDD} International Conference on Knowledge Discovery and Data Mining ({KDD})},
  pages     = {137--146},
  year      = {2003}
}

@inproceedings{LB11,
  author    = {Hui Lin and Jeff A. Bilmes},
  title     = {A Class of Submodular Functions for Document Summarization},
  booktitle = {Proceedings of the 49th Annual Meeting of the Association for Computational Linguistics ({ACL})},
  pages     = {510--520},
  year      = {2011}
}

@incollection{KG14,
  author    = {Andreas Krause and Daniel Golovin},
  title     = {Submodular Function Maximization},
  booktitle = {Tractability: Practical Approaches to Hard Problems},
  publisher = {Cambridge University Press},
  pages     = {71--104},
  year      = {2014}
}

@inproceedings{Mon20,
  author    = {Morteza Monemizadeh},
  title     = {Dynamic Submodular Maximization},
  booktitle = {Advances in Neural Information Processing Systems 33 ({NeurIPS})},
  year      = {2020}
}

@inproceedings{LMNTZ20,
  author    = {Silvio Lattanzi and Slobodan Mitrovi{\'c} and Ashkan Norouzi-Fard and Jakub Tarnawski and Morteza Zadimoghaddam},
  title     = {Fully Dynamic Algorithm for Constrained Submodular Optimization},
  booktitle = {Advances in Neural Information Processing Systems 33 ({NeurIPS})},
  year      = {2020}
}

@inproceedings{CP22,
  author    = {Xi Chen and Binghui Peng},
  title     = {On the Complexity of Dynamic Submodular Maximization},
  booktitle = {Proceedings of the 54th Annual {ACM} {SIGACT} Symposium on Theory of Computing ({STOC})},
  pages     = {1685--1698},
  year      = {2022}
}

@inproceedings{DFLNZ23,
  author    = {Paul D{\"u}tting and Federico Fusco and Silvio Lattanzi and Ashkan Norouzi-Fard and Morteza Zadimoghaddam},
  title     = {Fully Dynamic Submodular Maximization over Matroids},
  booktitle = {Proceedings of the 40th International Conference on Machine Learning ({ICML})},
  pages     = {8821--8835},
  year      = {2023}
}

@misc{BBGHJM23,
  author        = {Kiarash Banihashem and Leyla Biabani and Samira Goudarzi and MohammadTaghi Hajiaghayi and Peyman Jabbarzade and Morteza Monemizadeh},
  title         = {Dynamic Algorithms for Matroid Submodular Maximization},
  year          = {2023},
  eprint        = {2306.00959},
  archivePrefix = {arXiv},
  note          = {arXiv:2306.00959}
}

@inproceedings{MKSK13,
  author    = {Baharan Mirzasoleiman and Amin Karbasi and Rik Sarkar and Andreas Krause},
  title     = {Distributed Submodular Maximization: Identifying Representative Elements in Massive Data},
  booktitle = {Advances in Neural Information Processing Systems 26 ({NIPS})},
  pages     = {2049--2057},
  year      = {2013}
}

@inproceedings{BENW16,
  author    = {Rafael da Ponte Barbosa and Alina Ene and Huy L. Nguyen and Justin Ward},
  title     = {A New Framework for Distributed Submodular Maximization},
  booktitle = {Proceedings of the 57th Annual {IEEE} Symposium on Foundations of Computer Science ({FOCS})},
  pages     = {645--654},
  year      = {2016}
}

@inproceedings{BS18,
  author    = {Eric Balkanski and Yaron Singer},
  title     = {The Adaptive Complexity of Maximizing a Submodular Function},
  booktitle = {Proceedings of the 50th Annual {ACM} {SIGACT} Symposium on Theory of Computing ({STOC})},
  year      = {2018}
}

@inproceedings{Yao77,
  author    = {Andrew Chi-Chih Yao},
  title     = {Probabilistic Computations: Toward a Unified Measure of Complexity},
  booktitle = {Proceedings of the 18th Annual Symposium on Foundations of Computer Science ({FOCS})},
  pages     = {222--227},
  year      = {1977}
}

@article{Edm71,
  author  = {Jack Edmonds},
  title   = {Matroids and the Greedy Algorithm},
  journal = {Mathematical Programming},
  volume  = {1},
  pages   = {127--136},
  year    = {1971}
}

@inproceedings{MZ15,
  author    = {Vahab S. Mirrokni and Morteza Zadimoghaddam},
  title     = {Randomized Composable Core-sets for Distributed Submodular Maximization},
  booktitle = {Proceedings of the 47th Annual {ACM} Symposium on Theory of Computing ({STOC})},
  pages     = {153--162},
  year      = {2015}
}

@inproceedings{ASS19,
  author    = {Shipra Agrawal and Mohammad Shadravan and Cliff Stein},
  title     = {Submodular Secretary Problem with Shortlists},
  booktitle = {10th Innovations in Theoretical Computer Science Conference ({ITCS} 2019)},
  series    = {LIPIcs},
  volume    = {124},
  pages     = {1:1--1:19},
  year      = {2019}
}

@inproceedings{LRVZ21,
  author    = {Paul Liu and Aviad Rubinstein and Jan Vondr{\'a}k and Junyao Zhao},
  title     = {Cardinality Constrained Submodular Maximization for Random Streams},
  booktitle = {Advances in Neural Information Processing Systems 34 ({NeurIPS})},
  year      = {2021}
}

@inproceedings{CMW24,
  author    = {Amit Chakrabarti and Andrew McGregor and Anthony Wirth},
  title     = {Improved Algorithms for Maximum Coverage in Dynamic and Random Order Streams},
  booktitle = {32nd Annual European Symposium on Algorithms (ESA 2024)},
  year      = {2024},
  doi       = {10.4230/LIPIcs.ESA.2024.40}
}

@inproceedings{DFLNZ22,
  author    = {Paul D{\"u}tting and Federico Fusco and Silvio Lattanzi and Ashkan Norouzi-Fard and Morteza Zadimoghaddam},
  title     = {Deletion Robust Submodular Maximization over Matroids},
  booktitle = {Proceedings of the 39th International Conference on Machine Learning},
  volume    = {162},
  pages     = {5671--5693},
  year      = {2022},
  url       = {https://proceedings.mlr.press/v162/duetting22a.html}
}

@inproceedings{ABKNS25,
  author    = {Sepehr Assadi and Soheil Behnezhad and Christian Konrad and Kheeran K. Naidu and Janani Sundaresan},
  title     = {Settling the Pass Complexity of Approximate Matchings in Dynamic Graph Streams},
  booktitle = {Proceedings of the 2025 Annual {ACM-SIAM} Symposium on Discrete Algorithms ({SODA})},
  year      = {2025},
  doi       = {10.1137/1.9781611978322.25}
}

@misc{AL26,
  author       = {Vaneet Aggarwal and Yiyang Lu},
  title        = {Geometry-Dependent Online and Offline Approximation for Non-Monotone {DR}-Submodular Maximization},
  howpublished = {arXiv:2610.00545},
  year         = {2026},
  note         = {Version 3}
}

@misc{AD26,
  author       = {Vaneet Aggarwal and Donglei Du},
  title        = {A $(2\sqrt{3}-3)$-Approximation for Online and Offline Non-Monotone {DR}-Submodular Maximization},
  howpublished = {arXiv:2610.21072},
  year         = {2026}
}

@misc{FK26,
  author       = {Moran Feldman and Alan Kuhnle},
  title        = {Stronger Hardness for Submodular Maximization Subject to a Matroid Constraint},
  howpublished = {arXiv:2610.07387},
  year         = {2026}
}

@article{FMV11,
  author  = {Uriel Feige and Vahab S. Mirrokni and Jan Vondr{\'a}k},
  title   = {Maximizing Non-monotone Submodular Functions},
  journal = {SIAM Journal on Computing},
  volume  = {40},
  number  = {4},
  pages   = {1133--1153},
  year    = {2011},
  doi     = {10.1137/090779346}
}

@article{Von13,
  author  = {Jan Vondr{\'a}k},
  title   = {Symmetry and Approximability of Submodular Maximization Problems},
  journal = {SIAM Journal on Computing},
  volume  = {42},
  number  = {1},
  pages   = {265--304},
  year    = {2013},
  doi     = {10.1137/110832318}
}

@article{BFNS15,
  author  = {Niv Buchbinder and Moran Feldman and Joseph Naor and Roy Schwartz},
  title   = {A Tight Linear Time (1/2)-Approximation for Unconstrained Submodular Maximization},
  journal = {SIAM Journal on Computing},
  volume  = {44},
  number  = {5},
  pages   = {1384--1402},
  year    = {2015},
  doi     = {10.1137/130929205}
}

@inproceedings{BFNS14,
  author    = {Niv Buchbinder and Moran Feldman and Joseph Naor and Roy Schwartz},
  title     = {Submodular Maximization with Cardinality Constraints},
  booktitle = {Proceedings of the Twenty-Fifth Annual {ACM-SIAM} Symposium on Discrete Algorithms ({SODA})},
  pages     = {1433--1452},
  year      = {2014},
  doi       = {10.1137/1.9781611973402.106}
}

@inproceedings{Zin03,
  author    = {Martin Zinkevich},
  title     = {Online Convex Programming and Generalized Infinitesimal Gradient Ascent},
  booktitle = {Proceedings of the 20th International Conference on Machine Learning ({ICML})},
  pages     = {928--936},
  year      = {2003}
}

@inproceedings{CDK19,
  author    = {Graham Cormode and Jacques Dark and Christian Konrad},
  title     = {Independent Sets in Vertex-Arrival Streams},
  booktitle = {46th International Colloquium on Automata, Languages, and Programming ({ICALP} 2019)},
  series    = {LIPIcs},
  volume    = {132},
  pages     = {45:1--45:14},
  year      = {2019},
  doi       = {10.4230/LIPIcs.ICALP.2019.45}
}

@article{FW56,
  author  = {Marguerite Frank and Philip Wolfe},
  title   = {An Algorithm for Quadratic Programming},
  journal = {Naval Research Logistics Quarterly},
  volume  = {3},
  number  = {1--2},
  pages   = {95--110},
  year    = {1956},
  doi     = {10.1002/nav.3800030109}
}

@article{vNe28,
  author  = {John von Neumann},
  title   = {Zur {T}heorie der {G}esellschaftsspiele},
  journal = {Mathematische Annalen},
  volume  = {100},
  pages   = {295--320},
  year    = {1928},
  doi     = {10.1007/BF01448847}
}

@article{New91,
  author  = {Ilan Newman},
  title   = {Private vs. Common Random Bits in Communication Complexity},
  journal = {Information Processing Letters},
  volume  = {39},
  number  = {2},
  pages   = {67--71},
  year    = {1991},
  doi     = {10.1016/0020-0190(91)90157-D}
}

@article{HK21,
  author  = {Chien-Chung Huang and Naonori Kakimura},
  title   = {Improved Streaming Algorithms for Maximizing Monotone Submodular Functions under a Knapsack Constraint},
  journal = {Algorithmica},
  volume  = {83},
  number  = {3},
  pages   = {879--902},
  year    = {2021},
  doi     = {10.1007/s00453-020-00786-4},
  note    = {Preliminary version in WADS 2019, pp.~438--451}
}

@article{HKY20,
  author  = {Chien-Chung Huang and Naonori Kakimura and Yuichi Yoshida},
  title   = {Streaming Algorithms for Maximizing Monotone Submodular Functions under a Knapsack Constraint},
  journal = {Algorithmica},
  volume  = {82},
  number  = {4},
  pages   = {1006--1032},
  year    = {2020},
  doi     = {10.1007/s00453-019-00628-y},
  note    = {Preliminary version in APPROX 2017, LIPIcs vol.~81, 11:1--11:14}
}

@inproceedings{YZA20,
  author        = {Grigory Yaroslavtsev and Samson Zhou and Dmitrii Avdiukhin},
  title         = {``{B}ring Your Own Greedy''+{M}ax: Near-Optimal $1/2$-Approximations for Submodular Knapsack},
  booktitle     = {Proceedings of the 23rd International Conference on Artificial Intelligence and Statistics ({AISTATS})},
  series        = {Proceedings of Machine Learning Research},
  volume        = {108},
  pages         = {3263--3274},
  publisher     = {PMLR},
  year          = {2020},
  eprint        = {1910.05646},
  archivePrefix = {arXiv}
}

@article{Ram30,
  author  = {Frank P. Ramsey},
  title   = {On a Problem of Formal Logic},
  journal = {Proceedings of the London Mathematical Society},
  volume  = {s2-30},
  number  = {1},
  pages   = {264--286},
  year    = {1930},
  doi     = {10.1112/plms/s2-30.1.264}
}

@article{HCZZ21,
  author  = {Kai Han and Shuang Cui and Tianshuai Zhu and Enpei Zhang and Benwei Wu
             and Zhizhuo Yin and Tong Xu and Shaojie Tang and He Huang},
  title   = {Approximation Algorithms for Submodular Data Summarization with a Knapsack Constraint},
  journal = {Proceedings of the ACM on Measurement and Analysis of Computing Systems},
  volume  = {5}, number = {1}, pages = {1--31}, year = {2021},
  doi     = {10.1145/3447383}
}

@article{SZZ25,
  author  = {Xiaoming Sun and Jialin Zhang and Shuo Zhang},
  title   = {Deterministic streaming algorithms for non-monotone submodular maximization},
  journal = {Frontiers of Computer Science},
  volume  = {19}, number = {6}, pages = {196404}, year = {2025},
  doi     = {10.1007/s11704-024-40266-4}
}

@article{CHTHLL22,
  author  = {Shuang Cui and Kai Han and Jing Tang and He Huang and Xueying Li and Zhiyu Li},
  title   = {Streaming Algorithms for Constrained Submodular Maximization},
  journal = {Proceedings of the ACM on Measurement and Analysis of Computing Systems},
  volume  = {6}, number = {3}, pages = {1--32}, year = {2022},
  doi     = {10.1145/3570615}
}

@inproceedings{MJK18,
  author    = {Baharan Mirzasoleiman and Stefanie Jegelka and Andreas Krause},
  title     = {Streaming Non-Monotone Submodular Maximization: Personalized Video Summarization on the Fly},
  booktitle = {Proceedings of the 32nd AAAI Conference on Artificial Intelligence},
  pages     = {1379--1386}, year = {2018},
  doi       = {10.1609/aaai.v32i1.11529}
}

@article{BF19,
  author  = {Niv Buchbinder and Moran Feldman},
  title   = {Constrained Submodular Maximization via a Nonsymmetric Technique},
  journal = {Mathematics of Operations Research},
  volume  = {44}, number = {3}, pages = {988--1005}, year = {2019}
}

\appendix
\section{The algorithm with estimated marginals}\label{app:robust}

This appendix completes the proof of Theorem~\ref{thm:mp-alg}. Fix the
accuracy $\zeta>0$ and put $\zeta_0=8k\zeta$. The pass with estimates is as
follows; $\hat P$ denotes a fresh estimate as in
Section~\ref{sec:mp-sampling}, and the \emph{good event} is that every
estimate is within $\zeta$ of the true value.

\medskip\noindent\textsc{Pass}$(S_0,H,\theta)$ with estimates:
\begin{enumerate}[label=\arabic*.]
  \item Set $S\gets S_0$ and store $p_v\gets\hat P_H(v\mid S-v)$ for $v\in S$.
  \item For each arriving $u\notin S_0$: let $C$ be the circuit of $S+u$ and
  $s=\arg\min_{v\in C-u}p_v$. Compute $\hat g_u=\hat P_H(u\mid S)$ and
  $\nu_u=(\hat g_u-\zeta_0)/c$. If $\nu_u\ge p_s$, replace $S$ by $S-s+u$ and
  recompute $p_v\gets\hat P_H(v\mid S-v)$ for all $v$ in the new $S$.
  \item Return $S$.
\end{enumerate}
We keep the notation $S_u$, $g_u=P_H(u\mid S_u)$, $\mathcal A$, $G$,
$\Delta$, and $D$ of Section~\ref{sec:mp-alg}, all defined with true
marginals, and let $n_{\rm ex}=|\mathcal A|$.

\begin{lemma}\label{lem:rob-gain}
On the good event, every exchange has $g_u\ge c\,\ell_s(S_u)$ and increases
$P_H(S)$ by at least $\max\{(1-1/c)g_u,\,6k\zeta\}$. Hence $\Delta\ge0$,
$G\le(c/\theta)\Delta$, and $n_{\rm ex}\le\Delta/(6k\zeta)$.
\end{lemma}

\begin{proof}
Acceptance means $\hat g_u\ge cp_s+\zeta_0$, so
$g_u\ge c\ell_s+\zeta_0-(c+1)\zeta\ge c\ell_s$, since $\zeta_0\ge(c+1)\zeta$.
The increase is $P_H(u\mid S-s)-\ell_s\ge g_u-\ell_s$, which is at least
$(1-1/c)g_u$, and also at least $(c-1)p_s+\zeta_0-2\zeta\ge6k\zeta$.
\end{proof}

\begin{lemma}\label{lem:rob-accounting}
On the good event,
$\displaystyle\frac1c\sum_{u\in O\setminus S_0}g_u+\sum_{u\in O\cap S_0}\ell_u(S_0)\le\sum_{v\in S_f}\ell_v(S_f)+2D+\frac23\Delta+10k^2\zeta.$
\end{lemma}

\begin{proof}
Run the argument of Lemma~\ref{lem:mp-accounting} with initial weights
$w=p$ on $S_0$, the weight $w(u)=\nu_u$ for an introduced element, and
resets to the new estimates $p_v$. The acceptance rule is again
$w(u)\ge\min_{C-u}w$, so introductions do not increase $\mathrm{def}$, and at
the end $\mathrm{def}\le\hat D$, the total decrease at resets. At a reset
after $S\to S'=S-s+u$, a continuing element $v$ has old weight within
$\zeta$ of $\ell_v(S)$ (true costs change only when the base changes) and
new weight within $\zeta$ of $\ell_v(S')$, so it decreases by at most
$\max\{0,\ell_v(S)-\ell_v(S')\}+2\zeta$. The entering element has old
weight $\nu_u\le\hat g_u\le g_u+\zeta$ and new weight at least
$P_H(u\mid S-s)-\zeta\ge g_u-\zeta$, so it decreases by at most $2\zeta$.
Thus $\hat D\le D+2k\zeta\,n_{\rm ex}\le D+\Delta/3$ by
Lemma~\ref{lem:rob-gain}. As before,
$\sum_{u\in O}w_{\rm init}(u)\le w(S_f)+2\hat D$. Finally
$w_{\rm init}(u)=\nu_u\ge(g_u-\zeta-\zeta_0)/c$ for $u\in O\setminus S_0$,
$w_{\rm init}(u)\ge\ell_u(S_0)-\zeta$ for $u\in O\cap S_0$, and
$w(S_f)\le\sum_{v\in S_f}\ell_v(S_f)+k\zeta$; the errors total
$k(\zeta+\zeta_0)+k\zeta\le10k^2\zeta$.
\end{proof}

Lemmas~\ref{lem:mp-influence} and~\ref{lem:mp-history} hold verbatim on the
good event, since they use only true marginals and the inequality
$g_u\ge c\,\ell_s$. Repeating the proof of Lemma~\ref{lem:mp-onepass} with
Lemma~\ref{lem:rob-accounting} in place of Lemma~\ref{lem:mp-accounting}
gives
\[
  W_H\OPT\le c\sum_{v\in S_f}\ell_v(S_f)+J_H(S_f)+\Bigl(\frac1c+6c\Bigr)G+\frac{2c}3\Delta+10ck^2\zeta,
\]
and since $(1+6c^2)/\theta+2c/3\le(8.26+0.08)/\theta\le9/\theta$ and $10c\le11$,
\begin{equation}\label{eq:rob-onepass}
  He^HF_{S_f}(H)\ \ge\ P_H(S_f)+\frac1c\Bigl(W_H\OPT-\frac9\theta\bigl(P_H(S_f)-P_H(S_0)\bigr)-\zeta_1\Bigr),
  \qquad \zeta_1=11k^2\zeta .
\end{equation}

In the ascent, the recursion of Lemma~\ref{lem:mp-ascent} becomes
$b_{i+1}\ge b_i+\frac{\beta_i}{c_iH_{i+1}}(W_{H_i}\OPT-\zeta_1)$, and
$\sum_i\beta_i/(c_iH_{i+1})\le\sum_i(1/H_i-1/H_{i+1})\le1/H_0$, so
$P_1(S_{N-1})\ge(e-2-H_0-2.46\alpha)\OPT-\zeta_1/H_0$. In the endgame,
Lemma~\ref{lem:mp-success} holds with an additional $-\zeta_1$ on the right,
and Lemma~\ref{lem:mp-endgame} is unchanged. Therefore, on the good event,
\[
  ef(S)\ \ge\ (e-1-0.623\eps)\OPT-\zeta_1(1+4/\eps).
\]
With $\zeta=\eps^2M/(2000k^2)$ and $\eps\le1/2$ we get
$\zeta_1(1+4/\eps)\le11\cdot4.5\,\eps M/2000\le0.025\eps\OPT$, so
$f(S)\ge(1-1/e-0.24\eps)\OPT$. The good event fails with probability at
most $\delta=\eps/4$, so $\E[f(S)]\ge(1-\eps/4)(1-1/e-0.24\eps)\OPT\ge(1-1/e-\eps)\OPT$.
Each pass estimates at most $k+n(k+1)\le3nk$ marginals, which justifies the
choice of $Q$, and each estimate uses $O(k^4\eps^{-4}\log(nk/\eps))$ value
queries.

\section{The finite comparisons for the knapsack algorithm}\label{app:knap-check}

\providecommand{\kw}[1]{\mathtt{#1}}
\providecommand{\kcmp}[1]{\textsf{C#1}}
\providecommand{\kcode}[1]{\texttt{#1}}

This appendix describes the finite part of the proof of
Lemma~\ref{lem:knap-cert}: for each of the comparisons
$\kcmp1$--$\kcmp{59}$ used in Sections~\ref{sec:knap-gap}
and~\ref{sec:knap-near}, a positive integer combination of rows. The
multipliers and an exact verifier are provided as the ancillary files
\texttt{knapsack\_weights.txt} and \texttt{knapsack\_check.py}. The
combinations use $13{,}674$ multipliers in total, and we do not reproduce
them here.

\paragraph{What the check proves.} The rows are the inequalities of
Section~\ref{sec:knap-layers}: \ref{knap:L1}--\ref{knap:L5},
\eqref{eq:knap-chargeU}, \eqref{eq:knap-chargeI}, the caps of the
comparison, and, in $\kcmp{59}$, inequality~\eqref{eq:knap-V}. Each of
them was proved in the text for every normalized monotone submodular
function, every assignment of real weights, and every configuration of the
stated kind, up to an additive error $O(\Delta)$. The verifier treats the
quantities $U$, $R$, and the layer values $h(w)$, $g(w)$, and $u_I(w)$ as
formal variables. For each comparison it generates the rows, forms the
weighted sum of the selected rows with the given multipliers, and checks
four conditions on the resulting coefficients in exact rational
arithmetic. Thus the check concerns only coefficients of inequalities
proved in the text, and it restricts neither the functions nor the
weights to which the inequalities apply. The multipliers were found by
linear programming, but the check does not depend on how they were found,
and it uses no floating point arithmetic.

Write the weighted sum, after dropping the variable $h(\varnothing)=0$, as
$\alpha U-\beta R+\sum_zc_zz$, where $z$ ranges over the layer variables,
and let $J=\sum_z\max\{0,-c_z\}$ be the total negative coefficient of
layer variables. The verifier asserts
\[
  \alpha>0,\qquad J\le\alpha,\qquad \beta+20J\le2\alpha,\qquad
  \text{sum of the multipliers}\le10^6\alpha .
\]
These are exactly the conditions used in the proof of
Lemma~\ref{lem:knap-cert}, with $c_2=10^6$. A negative coefficient on a
layer variable is allowed because every layer value lies in
$[0,20(R+\Delta)]$; this makes it possible to round the multipliers of a
numerical solution to integers. In $16$ of the $59$ comparisons $J=0$.

\paragraph{Headers.} Each comparison is given by a header with six fields:
the block sizes, the sources (one letter per block), the length limit
$l$, the extra layers, the cap family, and the factor $2$. For example,
$\kcmp{12}$ has the header
\begin{center}
\texttt{12 oo 5 1,2 light 2}.
\end{center}
The source letters are $\kcode{o}$ for ordered blocks, $\kcode{s}$ for
simultaneous blocks, and $\kcode{w}$, $\kcode{v}$, $\kcode{u}$,
$\kcode{r}$, $\kcode{f}$, $\kcode{t}$, $\kcode{l}$ for two-list blocks.
The two-list letters all have the meaning of Section~\ref{sec:knap-layers};
they differ only in the finite set of words that the verifier enumerates.
With $\kcode{w}$ the words use the uniform letters, with any split between
the early and the affordable list; $\kcode{v}$ allows at most one
affordable letter; $\kcode{u}$, $\kcode{r}$, $\kcode{f}$, and $\kcode{t}$
add words with specified labels from finite families (function
\texttt{first\_words} of the verifier); and $\kcode{l}$ uses specified
labels throughout, with the charge written as
$h(p\kw x)+h(p\kw y)-2h(p)$. Rows for words outside these families are
simply not generated, which only weakens the hypotheses. The field of
extra layers lists the sets $I$ for the layers $u_I$, each written as a
string of block numbers (\texttt{13} stands for $I=\{1,3\}$), separated
by commas, and \texttt{-} if there are none. The cap codes are those of
Sections~\ref{sec:knap-gap} and~\ref{sec:knap-near}: \kcode{P} and
\kcode{Q} followed by digits, \kcode{light}, \kcode{large},
\kcode{border}, \kcode{plain} (default caps only), \kcode{H} followed by
the words of the additional bare caps, \kcode{J} followed by an order of
$x,y,z$ (the rank rule of the three-target case), and \kcode{V}, which
adds the row~\eqref{eq:knap-V}. Except for \kcode{P}, \kcode{Q},
\kcode{large}, and \kcode{border}, the family contains the default caps.

\paragraph{Rows.} The function \texttt{rows} of the verifier generates the
rows of a comparison in a fixed order, which defines their zero-based
indices. A row is a list of terms, pairs of a variable and a rational
coefficient, and stands for the inequality that the sum of the terms is at
most zero (up to the row error). The variables are \texttt{U},
\texttt{R}, and pairs \texttt{(w,c)} of a word and a layer, where the empty
string denotes $h$, \texttt{0} denotes $g$, and a string of block numbers
denotes $u_I$. For each word $w$ of length at most $l$, in increasing
length, and each layer within its length limit ($l$ for $h$, $l-1$ for
$g$, $l-2$ for $u_I$), the verifier generates, in this order: the
monotonicity rows \ref{knap:L1} for words of the maximal length, the rows
\ref{knap:L3} for the differences $g-h$ and $u_I-g$, the submodularity rows
\ref{knap:L2} for pairs of deleted positions (skipping deletions that give
the same word), the rows $h\le g\le u_I$ at the maximal length,
\eqref{eq:knap-chargeU} for the layer (with $I=\varnothing$ for $g$),
\eqref{eq:knap-chargeI}, and the two inequalities that express an
identity \ref{knap:L4}; then, once per word, the two inequalities of the
transfer \ref{knap:L5} if the word ends with an affordable letter, and
the caps of the family; and finally the row~\eqref{eq:knap-V} for
\kcode{V}. The function \texttt{minus\_charge} produces $-d_i(w)$
from~\eqref{eq:knap-sim} and~\eqref{eq:knap-ord}.

\paragraph{The multiplier file.} For each comparison the file
\texttt{knapsack\_weights.txt} contains the header, preceded by
\texttt{@}, followed by entries \texttt{gap:weight}. Starting from the
index $-1$, each entry advances the row index by \texttt{gap} and assigns
the multiplier \texttt{weight} to that row; rows that are not mentioned
have multiplier zero. For example, the first entries of the file,
\texttt{1:3 8:3 10:2}, give the rows $0$, $8$, and $18$ of $\kcmp1$ the
multipliers $3$, $3$, and $2$.

\paragraph{Running the verifier.} With Python $3.9$ or later, run
\begin{center}
\texttt{python3 knapsack\_check.py}
\end{center}
in a directory containing both ancillary files. The script prints one line
per comparison: its header, the number of selected rows, and the ratio
$(\beta+20J)/\alpha$, which is at most $2$; any violated condition raises
an assertion error. The check takes less than a second.

\paragraph{A worked example.} We give $\kcmp{12}$ in full. It is used in
Section~\ref{sec:knap-gap} when the final run of targets has length $t=2$
and cluster weight $Y$, and the preceding target has a smaller cluster
weight $X$. Block $1$ (letter $\kw a$) is the target of weight $X$, and
block $2$ (letter $\kw b$) consists of the two targets of weight $Y$;
both blocks are ordered, so $M=3$. The caps are the default caps (words
of at most two letters) and the words of three letters with at least two
letters $\kw a$, which save $Y-X\ge\gamma$. The combination uses the
following $17$ rows, given with their indices and multipliers, where
$h(\varnothing)=0$ has already been dropped.
\begin{center}
\small
\renewcommand{\arraystretch}{1.25}
\begin{tabular}{rrl}
\toprule
Row & Mult. & Inequality\\
\midrule
0 & 2 & $U\le g(\varnothing)+h(\kw a)+2h(\kw b)$ \quad\eqref{eq:knap-chargeU}\\
8 & 4 & $U\le g(\kw b)+h(\kw a)+\tfrac32h(\kw{bb})-h(\kw b)$ \quad\eqref{eq:knap-chargeU}\\
29 & 2 & $g(\kw{bb})-2g(\kw b)+g(\varnothing)\le0$ \quad\ref{knap:L2}\\
30 & 2 & $U\le g(\kw{bb})+h(\kw a)+\tfrac43h(\kw{bbb})-h(\kw{bb})$ \quad\eqref{eq:knap-chargeU}\\
39 & 4 & $h(\kw{bb})\le R$ \quad cap\\
40 & 12 & $g(\kw{bb})\le R$ \quad cap\\
61 & 3 & $U\le g(\kw{aa})+h(\kw{aaa})-h(\kw{aa})+2h(\kw{aab})-2h(\kw{aa})$ \quad\eqref{eq:knap-chargeU}\\
74 & 3 & $g(\kw{bbb})-2g(\kw{bb})+g(\kw b)\le0$ \quad\ref{knap:L2}\\
91 & 6 & $g(\kw{abb})-g(\kw{bb})-g(\kw{ab})+g(\kw b)\le0$ \quad\ref{knap:L2}\\
119 & 6 & $U\le g(\kw{aab})+h(\kw{aaa})-h(\kw{aa})+\tfrac32h(\kw{aabb})-h(\kw{aab})-\tfrac12h(\kw{aa})$ \quad\eqref{eq:knap-chargeU}\\
139 & 18 & $g(\kw{aab})\le R$ \quad cap\\
140 & 9 & $h(\kw{aaa})-2h(\kw{aa})+h(\kw a)\le0$ \quad\ref{knap:L2}\\
160 & 3 & $(g-h)(\kw{bbbb})\le(g-h)(\kw{bbb})$ \quad\ref{knap:L3}\\
162 & 3 & $h(\kw{bbbb})\le g(\kw{bbbb})$ \quad\ref{knap:L3}\\
180 & 6 & $g(\kw{aabb})-g(\kw{abb})-g(\kw{aab})+g(\kw{ab})\le0$ \quad\ref{knap:L2}\\
183 & 3 & $g(\kw{aabb})-2g(\kw{aab})+g(\kw{aa})\le0$ \quad\ref{knap:L2}\\
184 & 9 & $h(\kw{aabb})\le g(\kw{aabb})$ \quad\ref{knap:L3}\\
\bottomrule
\end{tabular}
\end{center}
In the charge rows, the coefficients come from~\eqref{eq:knap-ord}. For
instance, in row $8$ the word $\kw b$ has $v=p=\varnothing$ for block $1$,
which gives $d_1=h(\kw a)$, and $v=\varnothing$, $p=\kw b$, $s=1$ for
block $2$, which gives $d_2=\frac32(h(\kw{bb})-h(\varnothing))-
(h(\kw b)-h(\varnothing))$. Moving all terms to the left and adding the
rows with their multipliers, every layer variable cancels except three,
and the sum is
\[
  17\,U-34\,R+h(\kw a)+g(\kw b)+\tfrac13h(\kw{bbb})\le0
\]
up to the accumulated errors. The three remaining layer values are
nonnegative, so $J=0$ and $U\le2R$ up to $O(\Delta)$. The combination
never tests the full pattern of one representative of the target of
weight $X$ and two representatives of the targets of weight $Y$ together
with $D$, which need not be feasible. Note how the two orders inside the
block of weight $Y$ never have to be compared: the averaging over weak
compositions in~\eqref{eq:knap-ord} produces the coefficients $\frac32$
and $\frac43$.

\paragraph{All comparisons.} The table lists, for each comparison, its
header fields, the number of selected rows, and the coefficients
$\alpha$, $\beta$, and $J$ of the weighted sum. For the codes \kcode{H} and
\kcode{V} the number of additional words is given in parentheses; the
words are listed in Section~\ref{sec:knap-near}.
\begin{center}
\scriptsize
\renewcommand{\arraystretch}{1.12}
\setlength{\tabcolsep}{4pt}
\begin{tabular}{rllrlrrrrr}
\toprule
No. & Blocks & Sources & $l$ & Extra layers & Caps & Rows & $\alpha$ & $\beta$ & $J$\\
\midrule
1 & 111 & ooo & 5 & 1, 3 & \kcode{P112} & 54 & 23 & 46 & 0\\
2 & 111 & ooo & 5 & 1, 3 & \kcode{P121} & 72 & 4432 & 8795 & 0\\
3 & 111 & ooo & 5 & 1, 3 & \kcode{P134} & 46 & 28 & 52 & 0\\
4 & 111 & ooo & 5 & 1, 3 & \kcode{P143} & 73 & 1401 & 2646 & 7\\
5 & 111 & ooo & 5 & 1, 3 & \kcode{P314} & 82 & 1148 & 2164 & 3\\
6 & 111 & ooo & 5 & 1, 3 & \kcode{P341} & 79 & 2517 & 4854 & 9\\
7 & 111 & ooo & 5 & 1, 3 & \kcode{P413} & 67 & 4096 & 7921 & 8\\
8 & 111 & ooo & 5 & 1, 3 & \kcode{P431} & 61 & 4096 & 7985 & 7\\
9 & 111 & ooo & 5 & 1, 3 & \kcode{P233} & 39 & 53 & 102 & 0\\
10 & 111 & ooo & 5 & 1, 3 & \kcode{P323} & 64 & 956 & 1835 & 3\\
11 & 111 & ooo & 5 & 1, 3 & \kcode{P332} & 41 & 45 & 90 & 0\\
12 & 12 & oo & 5 & 1, 2 & \kcode{light} & 17 & 17 & 34 & 0\\
13 & 13 & oo & 6 & 1, 2 & \kcode{light} & 22 & 60 & 115 & 0\\
14 & 14 & oo & 7 & 1, 2 & \kcode{light} & 28 & 336 & 647 & 1\\
15 & 15 & oo & 8 & 1, 2 & \kcode{light} & 33 & 1260 & 2436 & 0\\
16 & 16 & oo & 9 & 1, 2 & \kcode{light} & 38 & 2880 & 5589 & $17/2$\\
17 & 111 & ooo & 5 & 1, 3 & \kcode{P322} & 63 & 823 & 1594 & 1\\
18 & 111 & ooo & 5 & 1, 3 & \kcode{border} & 72 & 8193 & 16111 & 7\\
19 & 1111 & oooo & 6 & 1, 4, 3, 2, 12, 34, 123, 234 & \kcode{P1211} & 273 & 65531 & 129890 & 32\\
20 & 112 & ooo & 6 & 1, 2, 3, 12, 23, 13 & \kcode{Q221} & 126 & 65533 & 130457 & 19\\
21 & 121 & ooo & 6 & 1, 3 & \kcode{P211} & 89 & 99998 & 199340 & $45/4$\\
22 & 122 & ooo & 7 & 1, 3 & \kcode{P211} & 158 & 99999 & 199249 & $403/15$\\
23 & 132 & ooo & 8 & 1, 3 & \kcode{P211} & 200 & 100003 & 198956 & $1049/21$\\
24 & 142 & ooo & 9 & 1, 3 & \kcode{P211} & 254 & 100000 & 198869 & $4493/105$\\
25 & 13 & oo & 6 & 1, 2 & \kcode{large} & 40 & 708 & 1410 & 0\\
26 & 14 & oo & 7 & 1, 2 & \kcode{large} & 55 & 32769 & 65210 & 12\\
27 & 15 & oo & 8 & 1, 2 & \kcode{large} & 70 & 52320 & 104160 & 0\\
28 & 16 & oo & 9 & 1, 2 & \kcode{large} & 86 & 65534 & 130544 & $787/36$\\
29 & 322 & ooo & 10 & 1, 3 & \kcode{plain} & 258 & 2097152 & 4192963 & $12547/210$\\
30 & 31 & so & 6 & 1, 2 & \kcode{plain} & 30 & 366 & 726 & 0\\
\bottomrule
\end{tabular}
\end{center}
\begin{center}
\scriptsize
\renewcommand{\arraystretch}{1.12}
\setlength{\tabcolsep}{4pt}
\begin{tabular}{rllrlrrrrr}
\toprule
No. & Blocks & Sources & $l$ & Extra layers & Caps & Rows & $\alpha$ & $\beta$ & $J$\\
\midrule
31 & 311 & soo & 7 & 1, 3 & \kcode{plain} & 146 & 65535 & 130119 & 22\\
32 & 22 & ss & 6 & 1, 2 & \kcode{plain} & 39 & 186 & 370 & 0\\
33 & 221 & sso & 7 & 1, 3 & \kcode{plain} & 120 & 32770 & 65103 & 18\\
34 & 212 & sos & 7 & 1, 3 & \kcode{plain} & 162 & 65535 & 129557 & 31\\
35 & 231 & soo & 8 & 1, 3 & \kcode{plain} & 221 & 1000001 & 1998828 & $598/15$\\
36 & 21 & so & 6 & 1, 2 & \kcode{H} (1) & 28 & 87 & 172 & 0\\
37 & 21 & wo & 6 & 1, 2 & \kcode{H} (2) & 47 & 366 & 728 & 0\\
38 & 21 & lo & 5 & -- & \kcode{Jxyz} & 59 & 736 & 1459 & 0\\
39 & 21 & lo & 5 & -- & \kcode{Jxzy} & 108 & 55312 & 110574 & 0\\
40 & 21 & lo & 5 & -- & \kcode{Jzxy} & 151 & 262145 & 523558 & 15\\
41 & 211 & soo & 8 & 1, 3 & \kcode{H} (1) & 117 & 32766 & 65345 & 9\\
42 & 211 & uoo & 8 & 1, 3 & \kcode{H} (5) & 480 & 999999 & 1998636 & 68\\
43 & 211 & uoo & 8 & 1, 3 & \kcode{H} (5) & 507 & 1048576 & 2095780 & 65\\
44 & 211 & wwo & 8 & 1, 3 & \kcode{H} (2) & 340 & 524290 & 1047860 & 30\\
45 & 211 & wwo & 8 & 1, 3 & \kcode{H} (4) & 312 & 524290 & 1047679 & 35\\
46 & 211 & rvo & 6 & 1, 3 & \kcode{H} (3) & 305 & 524288 & 1047202 & 32\\
47 & 211 & rvo & 6 & 1, 3 & \kcode{H} (2) & 322 & 65538 & 129678 & 45\\
48 & 211 & rvo & 7 & 1, 3 & \kcode{H} (5) & 462 & 1048574 & 2095620 & 62\\
49 & 211 & rvo & 7 & 1, 3 & \kcode{H} (2) & 609 & 16777217 & 33552390 & 88\\
50 & 211 & fvo & 7 & 1, 3 & \kcode{H} (4) & 752 & 999999 & 1996746 & 97\\
51 & 211 & tvo & 7 & 1, 3 & \kcode{H} (9) & 712 & 2097148 & 4192086 & 104\\
52 & 211 & rvo & 6 & 1, 3 & \kcode{H} (3) & 272 & 131068 & 261422 & 34\\
53 & 2111 & sooo & 8 & 1, 4 & \kcode{H} (1) & 406 & 524277 & 1045823 & 57\\
54 & 2111 & sooo & 8 & 1, 4 & \kcode{H} (1) & 532 & 2097152 & 4192714 & 77\\
55 & 2111 & sooo & 8 & 1, 4 & \kcode{H} (1) & 524 & 2097144 & 4192029 & 77\\
56 & 2111 & uooo & 7 & 1, 4 & \kcode{H} (6) & 971 & 67108863 & 134211503 & 149\\
57 & 2111 & wooo & 9 & 1, 4 & \kcode{H} (5) & 703 & 2097156 & 4191329 & 90\\
58 & 2111 & sooo & 8 & 1, 4 & \kcode{H} (3) & 560 & 4194303 & 8386669 & 87\\
59 & 2111 & uooo & 8 & 1, 4 & \kcode{V} (2) & 1117 & 4194302 & 8384333 & 173\\
\bottomrule
\end{tabular}
\end{center}

\section{The finite comparisons for the nonnegative knapsack algorithm}\label{app:kna-check}

The list comparison of Section~\ref{sec:kna-list} ends with a finite
family of inequalities in the averaged values of each case, and
Section~\ref{sec:kna-conclusion} needs a positive combination of them that
is impossible. This appendix explains what is computed, how the result is
checked, and works one comparison in full. The ancillary file
\texttt{anc/knapsack\_nonmono\_check.py} generates the inequalities and checks
the combinations exactly; the combinations are in
\texttt{anc/knapsack\_nonmono\_sums.txt.xz} and
\texttt{anc/knapsack\_nonmono\_high.txt}. The command
\begin{center}
\texttt{python3 -I knapsack\_nonmono\_check.py knapsack\_nonmono\_sums.txt.xz knapsack\_nonmono\_high.txt}
\end{center}
run in \texttt{anc/} checks all $118$ codes in under a minute.

\paragraph{Codes.} A case of the list comparison is described by a code
such as \texttt{40C10} or \texttt{q20W36}. Its first two characters give
the number $l$ of targets (with \texttt{0} for ten) and the price pattern:
for two digits the second is the number $n$ of higher labels; the patterns
\texttt{3C}, \texttt{4B}, \texttt{4C}, \texttt{4D}, and \texttt{4E} are those
of Section~\ref{sec:kna-pricetests}, and \texttt{4Z} is case 43 with
independent draws of the higher group. The third character is the mode,
determined by the later targets and the credit: \texttt{I} for high credit,
\texttt{N} for $l\ge6$ with distinct labels, \texttt{C} and \texttt{H} for no
later target or one stored later target, \texttt{B}, \texttt{L}, and
\texttt{X} for one unstored later target (\texttt{L} and \texttt{X} being the
two alternatives of the price cut), \texttt{D}, \texttt{A}, and \texttt{M} for
two, three, and at least four later targets, and \texttt{W} for rule W with
exactly four. The trailing number is the maximal word length. Optional
leading flags record the close case (\texttt{c}), the alternatives of case 31
(\texttt{u}, \texttt{v}) and of case 3C (\texttt{i}, \texttt{j}), the three
alternatives of Section~\ref{sec:kna-product} (\texttt{f}, \texttt{q},
\texttt{p}), and the first triple of rule W (\texttt{w}). The internal flag
\texttt{z} denotes the primed comparisons, which are generated inside the
codes that use them. The list of codes in the script covers every case: for
each $l\le10$ and price pattern of Section~\ref{sec:kna-pricetests}, every
mode allowed by the number of later targets occurs, the cases with
$|Y|\ge5$ use the code \texttt{M} with the largest allowed $d_0$, and the
alternatives of each comparison occur with their flags.

\paragraph{Variables.} All values are divided by the guess of the optimum.
A word $w$ stands for $h(w)$; for a split $w=xy$ the names
\texttt{F}$x$\texttt{.}$y$ and \texttt{V}$x$\texttt{.}$y$ stand for $F(x,y)$
and $V(x,y)$ of Section~\ref{sec:kna-rows}; \texttt{z}$w$ stands for the
charge $z_w$ of~\eqref{eq:kna-common}; and the other names stand for the
fields of Sections~\ref{sec:kna-rows}--\ref{sec:kna-six} (one true target,
the independent group means, $\Gamma$, the chain $\mathsf A_i$, $\mathsf G_i$,
$\mathsf Z_i$, the product fields, the bonuses $B_{r'}$ and their bundle
variants, and the primed quantities). The bare value and the credit are
written through the two variables
\[
  \mathtt e=b/q,\qquad \mathtt T=\delta-b/q ,
\]
so $b=q\,\mathtt e$, $\delta=\mathtt e+\mathtt T$, and $\bar e$ is the linear
form of the mode (for example $0.098\,b+0.043\,\delta$ for \texttt{C} with
$l=4$). Since $b\le q\delta$, both are nonnegative. Every other variable
lies in $[-O(\zeta),\,100000\,\delta+O(\zeta)]$. For the upper bound, every
evaluation involves fewer than $400$ elements of value at most one each,
together with the light set, and the shifts by a prefix value, by the
comparator value, or by at most ten individual gains have magnitude at most
$50$ by subadditivity; the fields that may be negative ($\mathsf G_i$,
$\mathsf Z_i-\mathsf A_i$, and the shifted completed values of the
products) carry the common offset $20000\,\delta>690$, and the bonuses are
bounded directly by their formula. For the lower bound, $h$ and the
individual means are nonnegative up to error by~\eqref{eq:kna-positive}
and matching; $V\gtrsim0$ by Section~\ref{sec:kna-rows}; $F(\varnothing,
\varnothing)\gtrsim0$, since the proper test at the empty word gives
$V(\varnothing,\varnothing)\lesssim S$, hence $f(M+J)\gtrsim f(M)$ and
$f(E+J)\gtrsim b$, and $F$ elsewhere by harmlessness; the charges are
nonnegative by definition; and the primed variables by the checks at the
empty word described in Sections~\ref{sec:kna-product}
and~\ref{sec:kna-six}.

\paragraph{What the check proves.} The script emits, for each code and in a
fixed order, every inequality ``$\text{form}\lesssim0$'' derived in
Section~\ref{sec:kna-list} for that case: the shape and charging
inequalities, the proper and full tests at all rates, the transfer lines,
the omission and deletion tests, the chains, the bonuses, and the product
and primed comparisons. Coefficients are exact rationals.
\begin{itemize}
\item For each of the $103$ codes with ordinary or terminal credit, the
data list row numbers with positive integer multipliers. The script adds
the selected rows exactly and checks that the coefficients of $\mathtt e$ and
of $\mathtt T$ both exceed $100000$ times the sum of the negative parts of all
other coefficients. Bounding each other term below by the range of its
variable, the combination is at least $\min(\cdot)\,\delta-
100000\,\delta\cdot(\text{negative parts})-O(\zeta)>0$, contradicting
``$\lesssim0$'' for small $\zeta$.
\item For each of the $15$ codes with high credit, the data list the rows in
full with positive multipliers. The script checks that each listed row is
emitted for the code, that the combination has only nonnegative
coefficients, and that the coefficient of $h(\mathtt a)$ is positive. Since
all variables except $h(\mathtt a)$ are bounded below by $-O(\zeta)$, this
gives $h(\mathtt a)\lesssim0$, which contradicts~\eqref{eq:kna-positive}.
\end{itemize}
The multipliers were found by linear programming and rounded to integers,
but the check does not depend on how they were found. The data contain
$35397$ multipliers, from $13$ to about $2300$ per code; they are basic
solutions of the linear programs, which keeps them sparse.

\paragraph{A worked comparison.} We check the code \texttt{40C10}: four
targets, all with low labels (so the draws are independent and $S=4h_1$),
no later target, and ordinary credit, for which $\bar e=0.098\,b+
0.043\,\delta$. Write $h_i=h(\mathtt a^i)$, $V_i=V(\mathtt a^i,\varnothing)$,
$z=z_{\mathtt a^4}$, and
\[
  L_t(h)=(1+t)h+tb+(1-a_t)\delta-\bar e,\qquad
  \beta_t=\bigl(t-0.098\bigr)b+\bigl(1-a_t-0.043\bigr)\delta ,
\]
so that $L_t(h)=(1+t)h+\beta_t$. For the two rates used,
$\beta_{1/10}=\frac{28369}{1025000}\mathtt e+\frac{341}{41000}\mathtt T$ and
$\beta_{9/100}=\frac{3133801}{111725000}\mathtt e+\frac{2357157}{22345000}
\mathtt T$; both coefficients of $\beta_{9/100}$ are positive although
$t<0.098$, since $1-a_{9/100}>0.148$ (Lemma~\ref{lem:kna-margin}). The
combination uses thirteen rows, listed with their exact integer
multipliers:
\begin{center}
\small
\begin{tabular}{rll}
mult. & row & origin\\\hline
$603951$ & $4h_1-V_1-4(h_2-h_1)\lesssim0$ & \eqref{eq:kna-T} at $x=\mathtt a$\\
$658251$ & $4h_1-V_2-4(h_3-h_2)\lesssim0$ & \eqref{eq:kna-T} at $x=\mathtt a^2$\\
$423247$ & $4h_1-V_3-4(h_4-h_3)\lesssim0$ & \eqref{eq:kna-T} at $x=\mathtt a^3$\\
$603951$ & $V_1-V_2\lesssim0$ & \eqref{eq:kna-shape}\\
$1262202$ & $V_2-V_3\lesssim0$ & \eqref{eq:kna-shape}\\
$880829$ & $V_3-V_4\lesssim0$ & \eqref{eq:kna-shape}\\
$54300$ & $F(\mathtt a,\mathtt a^2)-h_3-4(h_2-h_1)\lesssim0$ & \eqref{eq:kna-U}\\
$54300$ & $h_3+4h_1-V(\mathtt a,\mathtt a^2)-F(\mathtt a,\mathtt a^2)\lesssim0$ & \eqref{eq:kna-L}\\
$54300$ & $\frac{109}{100}h_3+\beta_{9/100}+V(\mathtt a,\mathtt a^2)-4h_1\lesssim0$ & \eqref{eq:kna-proper}, $t=\frac9{100}$\\
$658251$ & $\frac{11}{10}h_4+\beta_{1/10}+V(\varnothing,\mathtt a^4)-4h_1\lesssim0$ & \eqref{eq:kna-full}, $t=\frac1{10}$\\
$880829$ & $\frac{11}{10}h_4+\beta_{1/10}+V_4-4h_1-z\lesssim0$ & \eqref{eq:kna-common}, $d_0=1$\\
$425300$ & $\frac{109}{100}h_3+\beta_{9/100}+V_3-4h_1+\frac{109}{100}z\lesssim0$ & \eqref{eq:kna-common}, $\alpha=1+t$\\
$379320$ & $\frac{11}{10}h_3+\beta_{1/10}+V_3-4h_1+\frac{11}{10}z\lesssim0$ & \eqref{eq:kna-common}, $\alpha=1+t$
\end{tabular}
\end{center}
The full test at the all-late word $\mathtt a^4$ is used in its proper form,
which is allowed since there is no later target. In the last three rows the
deletion $v$ of the full word is $\mathtt a^3$, the same for every position
by homogeneity. Let us verify that the sum has the required form. The
charge $z$ cancels: $-880829+\frac{109}{100}\cdot425300+\frac{11}{10}\cdot
379320=-880829+463577+417252=0$. The fields $F(\mathtt a,\mathtt a^2)$ and
$V(\mathtt a,\mathtt a^2)$ cancel between the rows of multiplicity $54300$.
The coefficients of $V_1$, $V_2$, $V_3$, and $V_4$ are
$-603951+603951$, $-658251-603951+1262202$,
$-423247-1262202+880829+425300+379320$, and $-880829+880829$, all zero. The
coefficient of $h_4$ is $-4\cdot423247+\frac{11}{10}(658251+880829)=
-1692988+1692988=0$, that of $h_3$ is
\[
  -4(658251-423247)+\tfrac{109}{100}(54300+425300)
  +\tfrac{11}{10}\cdot379320=-940016+522764+417252=0
\]
(the rows of multiplicity $54300$ from~\eqref{eq:kna-U} and~\eqref{eq:kna-L}
cancel in $h_3$),
that of $h_2$ is $-4\cdot603951+4\cdot658251-4\cdot54300=0$, and that of
$h_1$ is $4\cdot(2\cdot603951+658251+423247)+4\cdot(54300+54300)-
4\cdot(54300+658251+880829+425300+379320)=4\cdot2398000-4\cdot2398000=0$.
What remains is
\[
  658251\,V(\varnothing,\mathtt a^4)+(54300+425300)\,\beta_{9/100}
  +(658251+880829+379320)\,\beta_{1/10}\lesssim0 ,
\]
and the coefficients of $\mathtt e$ and $\mathtt T$ in the last two terms are
both equal to $68211814/1025\approx66548$. Since $V(\varnothing,\mathtt a^4)
\gtrsim0$, this says $66548\,\delta\lesssim0$, which is false for small
$\zeta$. In words: the full purchase is not a transfer and earns too
little at rate $1/10$, so the completed value at the full word is small; the
charging inequalities pass this down the early words, where the deletion
tests at rates $9/100$ and $1/10$, with the charge of the omitted heavy
element, would earn more than the room left by the credit.

\paragraph{Where the constant enters.} The rows depend on $c$ only through
$\delta$, $q$, and $a_t$, where $c/\delta=52q/41$. Hence the codes certify
the hypothesis $c=(4/9)(1-\delta)$ with $\delta=1025/29339$ and the credit
functions of Section~\ref{sec:kna-conv}. The margins of
Lemma~\ref{lem:kna-margin} and of the credit enter only through these
rows, and the overview of Section~\ref{sec:kna-overview} explains which
comparison determines $\delta$.

\section{The finite part of the knapsack hardness}\label{app:knh-check}

This appendix describes the computation in the proof of
Lemma~\ref{lem:knh-table}. The table of fields and an exact verifier are
provided as the ancillary files \texttt{knapsack\_hardness\_table.txt.xz}
($0.8$\,MB compressed, $12.9$\,MB of text) and
\texttt{knapsack\_hardness\_check.py}. The verifier is run as
\begin{center}
\texttt{python3 -I knapsack\_hardness\_check.py knapsack\_hardness\_table.txt.xz}
\end{center}
and takes about half a minute. It uses only the Python standard library
and integer arithmetic, with exact fractions for the scores; no floating
point number enters a test. The table was found by linear programming,
but the check does not depend on how it was found.

\paragraph{The file.} The first line holds $s^*=173$, $J=12$, and
$N=10000085802492954$. It is followed by one line for each pair $(a,b)$
with $a+b\le s^*$, in order of increasing $a+b$ and then increasing $a$,
which makes $15{,}225$ lines. The line of $(a,b)$ lists the five fields
$A,E,V,Q_0,Q_3$ of Section~\ref{sec:knh-counts}, all integers, for
$c=0,1,\dots,J$ in turn, so $65$ integers.

\paragraph{What the verifier checks.} The verifier evaluates $X=3Nh$ and
$Y=3Ng$ at a count vector $p=(a,b,t,i,z)$ by the formulas of
Section~\ref{sec:knh-counts}, reading the fields at $(a,b)$ and column
$\min\{i+z,J\}$; on the row $a+b=s^*+1$ it uses the first step
of~\eqref{eq:knh-tail}, which consists of integers because the verifier
checks that $6$ divides $e^*$. It then checks the following.
\begin{enumerate}[label=(\roman*)]
  \item Every column of the row $a+b=s^*$ equals $(H^*,e^*,e^*,0,0)$,
  with $e^*\ge0$ and $H^*+2e^*\le2N$; here $H^*=19572289703427947$ and
  $e^*=1712270239212$.
  \item $X=0$ at $(0,0,0,0,0)$ and $Y=3N$ at $(0,0,3,0,1)$; the value
  $X$ at $(a,b,0,0,0)$ equals that at $(a+b,0,0,0,0)$, and the value $X$
  at $(a,0,1,0,0)$ equals that at $(a+1,0,0,0,0)$; the field $V$ does not
  depend on $c$; and $Q_0=Q_3=0$ in column $J$.
  \item At every $p$ with $a+b\le s^*$, $t\le3$, $i\le J$, and $z\le1$:
  $0\le X\le2Y\le6N$.
  \item At every such $p$ with $a+b<s^*$, for every direction $l$ with
  $p+e_l\in\mathcal G$: $X(p+e_l)-X(p)\ge Y(p+e_l)-Y(p)\ge0$; and for
  every pair of directions $l\le j$ with $p+e_l+e_j\in\mathcal G$, the
  second differences of $X$ and of $Y$ are nonpositive. These are
  $16{,}631{,}355$ pairs of second differences.
  \item For each of the $24$ triples $(a,b,c)\in\mathcal L$, with $X$ and
  $Y$ evaluated at $(a,b,0,c,0)$: $Y>X\ge0$ and $Y^2/(3N(2Y-X))\le C$,
  with equality only at $(0,3,1)$. Finally $C<0.431688$.
\end{enumerate}
Items (i)--(iv) are the conditions used in the proof of
Lemma~\ref{lem:knh-table} for the finite part of the grid, and item (v) is
its last step. Since $3Nh=X$ and $3Ng=Y$, the conditions on $X$ and $Y$
are those of Definition~\ref{def:knh-pair} on $h$ and $g$. The verifier
checks all four values of $t$ directly, although $X$ and $Y$ are affine in
$t$.

\paragraph{An example.} The largest score is attained at three block
elements after block $I$ and one unmarked selector, the count vector
$(0,3,0,1,0)$. The line of $(a,b)=(0,3)$ is the seventh row of the table,
and its column $c=1$ is
\[
  A=3458504324373813,\qquad E=3390243796438460,
\]
\[
  V=3390240157423110,\qquad Q_0=367919124605304 .
\]
At $t=z=0$ the formulas of Section~\ref{sec:knh-counts} give
\begin{align*}
  X&=3A=10375512973121439,\\
  Y&=3N-3V-3Q_0=3\cdot6241926520464540=18725779561393620,
\end{align*}
so that $h=X/(3N)\approx0.34585$ and $g=Y/(3N)\approx0.62419$. Here $Y>X\ge0$,
$2Y-X=27076046149665801$, and by Lemma~\ref{lem:knh-lambda}
\[
  \Lambda(h,g)=\frac{Y^2}{3N(2Y-X)}
  =\frac{18725779561393620^2}{3\cdot10000085802492954\cdot27076046149665801},
\]
which after division of numerator and denominator by their greatest common divisor $162$
is $C=2164535927048808860634299856200/5014125642387351645902217727151$.
The maximum is attained at $u=(Y-X)/(2Y-X)\approx0.3084$. The next
largest scores are $0.4316874\ldots$ at $(2,0,1)$ and $0.4316872\ldots$
at $(3,0,0)$, so several purchases of $\mathcal L$ are nearly tight.

\end{document}